%% file: main.tex
\documentclass[11pt]{amsart}

\usepackage[T1]{fontenc}
\usepackage{lmodern}
\usepackage{amsmath,amssymb,amsthm,mathtools}
\usepackage{bm}
\usepackage[margin=1.15in]{geometry}
\usepackage{enumitem}
\usepackage{tikz}
\usetikzlibrary{arrows.meta,positioning,decorations.pathreplacing,calc,patterns,shapes.geometric,fit}
\usepackage[colorlinks=true,linkcolor=black,citecolor=black,urlcolor=black]{hyperref}

\numberwithin{equation}{section}

\theoremstyle{plain}
\newtheorem{theorem}{Theorem}[section]
\newtheorem{lemma}[theorem]{Lemma}
\newtheorem{proposition}[theorem]{Proposition}
\newtheorem{corollary}[theorem]{Corollary}
\theoremstyle{definition}

\theoremstyle{remark}
\newtheorem{remark}[theorem]{Remark}

\newcommand{\Lam}{\Lambda}
\newcommand{\Z}{\mathbb{Z}}
\newcommand{\R}{\mathbb{R}}

\newcommand{\C}{\mathbb{C}}
\newcommand{\E}{\mathbb{E}}
\newcommand{\Prob}{\mathbb{P}}
\DeclareMathOperator{\Tr}{Tr}

\DeclareMathOperator{\spec}{spec}
\DeclareMathOperator{\supp}{supp}
\DeclareMathOperator{\Per}{Per}
\DeclareMathOperator{\diam}{diam}
\DeclareMathOperator{\ad}{ad}
\DeclareMathOperator{\Herm}{Re}
\newcommand{\dd}{\mathrm{d}}
\newcommand{\ii}{\mathrm{i}}
\newcommand{\eps}{\varepsilon}
\newcommand{\one}{\mathbf{1}}
\newcommand{\norm}[1]{\lVert #1\rVert}
\newcommand{\abs}[1]{\lvert #1\rvert}
\newcommand{\ip}[2]{\langle #1,#2\rangle}
\newcommand{\hsnorm}[1]{\lVert #1\rVert_{2}}
\newcommand{\insnorm}[1]{\lVert #1\rVert_{\mathrm{ins}}}
\newcommand{\opnorm}[1]{\lVert #1\rVert_{2\to2}}
\newcommand{\Ro}{R^{o(1)}}
\newcommand{\Lone}{L_1}
\newcommand{\Ltwo}{L_2}
\newcommand{\GU}{G_U}
\newcommand{\psiU}{\psi_U}
\newcommand{\Sp}{S^{+}}
\newcommand{\Sm}{S^{-}}
\newcommand{\dyadfloor}[1]{\lfloor #1\rfloor_{2}}

\begin{document}

\title[N\'eel order in the Hubbard model]{N\'eel order at strong coupling\\ in the half-filled Hubbard model}

\author[Ansh Mishra]{Ansh Mishra\textsuperscript{*}}
\address{Independent researcher}
\email{ansh.mishra2025@gmail.com}
\thanks{\textsuperscript{*}Corresponding author: Ansh Mishra, \texttt{ansh.mishra2025@gmail.com}.}
\thanks{Ansh Mishra: independent researcher, ORCID 0009-0009-0734-5208. Aryan Senthilkumar: Georgia Institute of Technology, Atlanta, GA, USA, \texttt{asenthil74@gatech.edu}, ORCID 0009-0005-3139-0878.}
\author{Aryan Senthilkumar}
\address{Georgia Institute of Technology, Atlanta, GA, USA}
\email{asenthil74@gatech.edu}

\begin{abstract}
We study the repulsive Hubbard model at half filling on $\Z^d$. For every $d\geq3$ and every fixed, sufficiently large $U/t$ we prove that the ground state has antiferromagnetic long-range order: the staggered structure factor on even periodic boxes is bounded below by a constant independent of the volume and of $d$. We use no external field, no added exchange term and no reflection positivity of the Hubbard Hamiltonian. Reflection positivity enters only through a Heisenberg system on a finite torus, which gives order on a finite but arbitrarily long range of scales. We carry this order to all scales at the original coupling with a volume-uniform estimate for sums of spin currents and a multiscale bound on directional fluctuations of local spin measurements. On the square lattice, as $U/t\to\infty$, the staggered structure factor lies between three times the smallest and three times the largest weight at $(\pi,\pi)$ among the energy-minimizing states of the Heisenberg antiferromagnet; with the theorem of Chadha, Wang, Nosov, Scheer and Khalaf this gives N\'eel order in two dimensions. The Shiba transformation turns these bounds into superconducting off-diagonal long-range order for the attractive model. The method does not need translation invariance. In three dimensions order persists for all hoppings close to uniform and, as $U/t\to\infty$, for the spin-$\frac12$ Heisenberg antiferromagnet with nearly uniform couplings. In dimensions $d\geq4$ we also prove N\'eel order in the Gibbs state at small positive temperature, for uniform and nearly uniform hoppings.
\end{abstract}

\maketitle
\setcounter{tocdepth}{1}
\tableofcontents

\input{sec1_intro}
\input{sec2_source}
\input{sec3_seed}
\input{sec4_currents}
\input{sec5_exchange}
\input{sec6_angular}
\input{sec7_exceptional}
\input{sec8_scales}
\input{part2_d4}
\input{part3a_square}

\input{part3b_square}
\input{part4_robust}
\input{part5_thermal}

\section*{Statements and Declarations}

\noindent\textbf{Competing interests.} The authors have no competing interests to declare that are relevant to the content of this article.

\smallskip
\noindent\textbf{Note added.} After this version was completed and submitted to a journal, we learned of a preprint of D.~Goel \cite{Goe26}, dated 17 December 2026. Starting from the ground-state methods of the second version of this paper, it states N\'eel order at positive temperature for the strongly coupled Hubbard model and for the spin-$\frac12$ Heisenberg antiferromagnet with nearly uniform couplings, in every dimension $d\geq3$. Part~V was obtained independently of that work and treats $d\geq4$. We have not checked the proof in \cite{Goe26}.

\medskip
\noindent\textbf{Funding.} The authors did not receive support from any organization for the submitted work.

\smallskip
\noindent\textbf{Data availability.} Data sharing is not applicable to this article, as no datasets were generated or analysed during the current study.

\end{document}

%% file: sec1_intro.tex
\section{Introduction}\label{sec:intro}

The Hubbard model is the basic lattice model of interacting electrons. At half filling on a bipartite lattice it is expected to have an antiferromagnetically ordered ground state, and proving this at any fixed coupling has been a well-known open problem since Lieb's work on the model \cite{Lie89,Lie95}. Proofs of continuous symmetry breaking for quantum antiferromagnets rest on reflection positivity and infrared bounds, and the Hubbard model has no such structure in its spin channel. In this paper we prove N\'eel order for the half-filled Hubbard model at strong coupling in every dimension $d\geq3$, without using reflection positivity of the Hubbard Hamiltonian. The same method gives a two-sided strong-coupling comparison with the Heisenberg model on the square lattice. It does not need translation invariance, and in dimensions $d\geq4$ it also works at small positive temperature.

\subsection{Main results}

Let $d\geq2$ and $L\geq 4$ even, and let $\Lam=(\Z/L\Z)^d$ be the discrete torus with $N=L^d$ sites. For $x\in\Lam$ write $\abs{x}_1$ for the $\ell^1$ norm of a representative and put $\eps_x=(-1)^{\abs{x}_1}$, which is well defined because $L$ is even. We count each unoriented nearest-neighbour edge $\langle xy\rangle$ once. The Hubbard Hamiltonian \cite{Hub63} on $\Lam$ is
\begin{equation}\label{eq:1-H}
H=H_U=-t\sum_{\langle xy\rangle,\sigma}\bigl(c^\dagger_{x\sigma}c_{y\sigma}+c^\dagger_{y\sigma}c_{x\sigma}\bigr)+U\sum_{x}n_{x\uparrow}n_{x\downarrow},
\end{equation}
acting on the space of states with exactly $N$ electrons, that is, at half filling. Here $t,U>0$, $c_{x\sigma}$ are the fermion annihilation operators, $n_{x\sigma}=c^\dagger_{x\sigma}c_{x\sigma}$, and $S_x=\tfrac12\sum_{\sigma,\sigma'}c^\dagger_{x\sigma}\bm\sigma_{\sigma\sigma'}c_{x\sigma'}$ is the spin at $x$, with $\bm\sigma$ the vector of Pauli matrices. We write
\[
r=t/U,\qquad J=t^2/U,
\]
$E=E_U$ for the ground-state energy, $\GU=H_U-E_U$, and $\psiU$ for a normalized ground state. The hopping graph is connected, real and bipartite with sublattices of equal size, and the interaction is strictly repulsive at every site. By the half-filling case of Lieb's theorem \cite{Lie89} the ground state is therefore a unique spin singlet. Our argument does not use uniqueness; when we write $\psiU$ we may take any ground state.

The quantity we control is the staggered structure factor
\begin{equation}\label{eq:1-q}
q_N(U)=\frac1{N^2}\sum_{\alpha=1}^3\Bigl\lVert\sum_{x\in\Lam}\eps_xS^\alpha_x\,\psiU\Bigr\rVert^2 .
\end{equation}
Since $\abs{S_x}^2=3/4$ on singly occupied sites, $q_N(U)$ is at most of order one, and a lower bound by a positive constant uniformly in $N$ is the usual definition of antiferromagnetic (N\'eel) long-range order in the ground state.

\begin{theorem}\label{thm:main}
Let $d\geq3$. There is a finite $U_0(d)$ such that for every fixed $U/t\geq U_0(d)$,
\[
\liminf_{\substack{L\to\infty\\ L\ \mathrm{even}}}\ q_{L^d}(U)\ \geq\ \frac{3}{1000}.
\]
\end{theorem}

More precisely, let $R$ denote the largest power of two not exceeding $L$. For $d=3$ and all sufficiently large even $L$ at the fixed coupling we obtain
\begin{equation}\label{eq:1-quant}
q_{L^3}(U)\geq (0.06)^2\bigl(1-e^{-R^{1.03}}\bigr)-\frac{9}{4L^3},
\end{equation}
and for $d\geq4$, with $\delta_d=1/(10d)$ and $\alpha_d=d-2+\delta_d/2$,
\begin{equation}\label{eq:1-quantd}
q_{L^d}(U)\geq (0.06)^2\bigl(1-e^{-R^{\alpha_d}}\bigr)-\frac{9}{4L^d}.
\end{equation}
The lower bound $3/1000$ does not depend on the dimension.

On the square lattice the method gives an exact comparison with the Heisenberg antiferromagnet. Let $\mathcal M$ be the set of translation-invariant states of the unit-exchange spin-$\frac12$ Heisenberg antiferromagnet on $\Z^2$ that minimize the energy density, averaged over spin rotations, the symmetries of the square and time reversal. For $\omega\in\mathcal M$ let $\mu_\omega$ be the measure on the torus $[-\pi,\pi)^2$ with Fourier coefficients $\omega(S^1_0S^1_x)$; it has total mass $1/4$. With $Q=(\pi,\pi)$ put
\[
\gamma_*=\inf_{\omega\in\mathcal M}\mu_\omega(\{Q\}),\qquad \gamma^*=\sup_{\omega\in\mathcal M}\mu_\omega(\{Q\}).
\]

\begin{theorem}\label{thm:comparison}
Let $d=2$. Along any sequence with $L\to\infty$ through even integers and $t/U\to0$,
\[
3\gamma_*\ \leq\ \liminf q_{L^2}(U)\ \leq\ \limsup q_{L^2}(U)\ \leq\ 3\gamma^*.
\]
Moreover, for every $0<v<3\gamma_*$ there are $r_*>0$ and $L_*<\infty$ such that for $0<t/U\leq r_*$ and even $L\geq L_*$,
\[
q_{L^2}(U)\geq v\bigl(1-e^{-R^{0.80}}\bigr)-\frac{9}{4L^2}.
\]
\end{theorem}

Theorem~\ref{thm:comparison} uses no numerical input. That $\gamma_*>0$, that is, that every energy-minimizing state of the square-lattice Heisenberg antiferromagnet has N\'eel order, follows from the theorem of Chadha, Wang, Nosov, Scheer and Khalaf \cite{CWNSK26}, whose hypotheses are satisfied by every state in $\mathcal M$ (Section~\ref{sq:sec-application}).

\begin{corollary}\label{cor:square}
By the theorem of \cite{CWNSK26}, $\gamma_*\geq 0.00076$. Consequently, for every sufficiently large fixed $U/t$,
\[
\liminf_{\substack{L\to\infty\\ L\ \mathrm{even}}}\ q_{L^2}(U)\ \geq\ 0.00227 .
\]
\end{corollary}

The method does not need translation invariance of the Hamiltonian. Lieb asked for proofs of continuous symmetry breaking in quantum spin systems that do not rely on exact translation invariance \cite{Lie99}, and the following results give a perturbative answer for the Hubbard model and for the spin-$\frac12$ Heisenberg antiferromagnet. For $0\leq\eps<1$ let $\mathcal T_\eps$ be the set of all families of nearest-neighbour hopping amplitudes $t_{xy}\in[t(1-\eps),t(1+\eps)]$ on $\Lam=(\Z/L\Z)^d$, with no relation between different edges.

\begin{theorem}\label{thm:robust}
Let $d=3$. There are $\eps_0>0$, $r_*>0$ and $L_*<\infty$ such that for every hopping pattern in $\mathcal T_{\eps_0}$, every $0<t/U\leq r_*$ and every even $L\geq L_*$, the ground state of the half-filled Hubbard model with these hoppings satisfies the bound \eqref{eq:1-quant}. The constants do not depend on the pattern, and $L_*$ does not depend on $t/U$.
\end{theorem}

\begin{corollary}\label{cor:robust}
For every even $L\geq L_*$ and every family of couplings $J_{xy}\in[J(1-\eps_0),J(1+\eps_0)]$ on $(\Z/L\Z)^3$, the ground state of the spin-$\frac12$ Heisenberg antiferromagnet $\sum_{\langle xy\rangle}J_{xy}S_x\cdot S_y$ satisfies the bound \eqref{eq:1-quant}.
\end{corollary}

\emph{Positive temperature.} In dimensions $d\geq4$ the whole argument can be run in the thermal equilibrium state. Let $\omega_\beta$ be the grand-canonical Gibbs state of \eqref{eq:1-H} on the fermionic Fock space, at inverse temperature $\beta=1/\theta$ and chemical potential $U/2$. This is the particle-hole symmetric point, at which the mean number of electrons is $N$. Let $q_N(U,\theta)$ be defined by \eqref{eq:1-q} with the ground-state expectation replaced by $\omega_\beta$.

\begin{theorem}\label{thm:thermal}
Let $d\geq4$. There are $\eps_0(d)>0$, $U_0(d)<\infty$, $\theta_0(d)>0$ and $L_*(d)<\infty$ such that for every hopping pattern in $\mathcal T_{\eps_0}$, every $U/t\geq U_0(d)$, every temperature $0<\theta\leq\theta_0(d)J$ and every even $L\geq L_*(d)$,
\[
q_{L^d}(U,\theta)\ \geq\ (0.06)^2\bigl(1-e^{-R^{d-2.3}}\bigr)-\frac{9}{4L^d}.
\]
In particular the lower limit as $L\to\infty$ is at least $3/1000$, for every temperature in this range.
\end{theorem}

\begin{corollary}\label{cor:thermal}
Let $d\geq4$ and let $\eps_0$, $\theta_0$ and $L_*$ be as in Theorem~\ref{thm:thermal}. For every even $L\geq L_*$, every family of couplings $J_{xy}\in[J(1-\eps_0),J(1+\eps_0)]$ on the edges of $(\Z/L\Z)^d$ and every temperature $0<\vartheta\leq\theta_0J/4$, the Gibbs state of the spin-$\frac12$ Heisenberg antiferromagnet $\sum_{\langle xy\rangle}J_{xy}S_x\cdot S_y$ at temperature $\vartheta$ satisfies the bound of Theorem~\ref{thm:thermal}.
\end{corollary}

For uniform couplings, N\'eel order of the Heisenberg antiferromagnet at low temperature in $d\geq3$ goes back to Dyson, Lieb and Simon \cite{DLS78} and Kennedy, Lieb and Shastry \cite{KLS88}; see \cite{Nac06,GUW11}. What Corollary~\ref{cor:thermal} adds is that the couplings need not be uniform. For the Hubbard model itself we do not know of an earlier proof of N\'eel order at positive temperature in any dimension. Three dimensions remain open; Section~\ref{th:subsec-remarks} explains where the argument breaks down.

\emph{Superconductivity in the attractive model.} Through the particle-hole transformation of Shiba \cite{Shi72}, these results give off-diagonal long-range order for the attractive Hubbard model. Let $H^-_U$ be the operator \eqref{eq:1-H} with $U$ replaced by $-U$, acting on the space of states with exactly $N$ electrons. By Lieb's theorem for the attractive model \cite{Lie89} its ground state $\Phi_U$ is unique and is a spin singlet. With the pair operators $\Delta_x=c_{x\downarrow}c_{x\uparrow}$ put
\[
p_N(U)=\frac1{N^2}\sum_{x,y\in\Lam}\langle\Phi_U,\Delta_x^\dagger\Delta_y\,\Phi_U\rangle=\frac1{N^2}\Bigl\lVert\sum_{x\in\Lam}\Delta_x\,\Phi_U\Bigr\rVert^2 .
\]

\begin{corollary}\label{cor:pairing}
For every $N$ we have $p_N(U)=\frac23q_N(U)$. Consequently, for $d\geq3$ and every fixed $U/t\geq U_0(d)$,
\[
\liminf_{\substack{L\to\infty\\ L\ \mathrm{even}}}\ p_{L^d}(U)\ \geq\ \frac1{500},
\]
and for $d=2$ and every sufficiently large fixed $U/t$ the same lower limit is at least $0.0015$.
\end{corollary}

\begin{proof}
Let $W$ be the unitary on Fock space with $Wc_{x\uparrow}W^*=c_{x\uparrow}$ and $Wc_{x\downarrow}W^*=\eps_xc^\dagger_{x\downarrow}$. Since $\eps_x\eps_y=-1$ on every edge, $W$ leaves the hopping term invariant, and $Wn_{x\downarrow}W^*=1-n_{x\downarrow}$. Hence $WH_UW^*=H^-_U+U\sum_xn_{x\uparrow}$. Moreover $W$ maps the electron number $\mathcal N$ to $N+2S^3_{\rm tot}$ and $S^3_{\rm tot}$ to $(\mathcal N-N)/2$, so it maps the subspace $\mathcal K=\{\mathcal N=N,\ S^3_{\rm tot}=0\}$ onto itself, and on $\mathcal K$ we have $\sum_xn_{x\uparrow}=N/2$. The ground states of $H_U$ and of $H^-_U$ with $N$ electrons are spin singlets and therefore lie in $\mathcal K$. It follows that $\Phi_U=W\psiU$ up to a phase. Since $WS^-_xW^*=\eps_x\Delta_x$, we get $\norm{\sum_x\Delta_x\Phi_U}^2=\norm{A_-\psiU}^2$ with $A_\pm=\sum_x\eps_xS^\pm_x$. Writing $A^\alpha=\sum_x\eps_xS^\alpha_x$, we have $A_+A_-=(A^1)^2+(A^2)^2+S^3_{\rm tot}$. Because $\psiU$ is a singlet, $S^3_{\rm tot}\psiU=0$ and $\norm{A^1\psiU}=\norm{A^2\psiU}=\norm{A^3\psiU}$, so $\norm{A_-\psiU}^2=\frac23N^2q_N(U)$. The lower bounds follow from Theorem~\ref{thm:main} and Corollary~\ref{cor:square}.
\end{proof}

The same transformation maps $\sum_x\eps_xS^3_x$ to $\frac12\sum_x\eps_x(n_x-1)$ with $n_x=n_{x\uparrow}+n_{x\downarrow}$, so the staggered charge-density correlations of $\Phi_U$ are long-ranged as well, as required by the $\eta$-pairing symmetry at half filling. Since $W$ only uses the bipartite structure, Theorem~\ref{thm:robust} gives the analogous statement for non-uniform hoppings in $\mathcal T_{\eps_0}$. The map $W$ also sends the Gibbs state of Theorem~\ref{thm:thermal} to the Gibbs state of the attractive model at its particle-hole symmetric point, since $W\bigl(H_U-\frac U2\mathcal N\bigr)W^*=H^-_U+\frac U2\mathcal N-\frac U2N$. That state is invariant under spin rotations, so the same computation gives $p_N=\frac23q_N$ there as well, and pairing order at small positive temperature in $d\geq4$. Off-diagonal long-range order in the ground state of an attractive Hubbard model was previously proved on bipartite lattices whose two sublattices have different sizes, where it follows from Lieb's theorem \cite{SQ93,GKY25}; we do not know of an earlier proof on $\Z^d$.

\begin{remark}
The thresholds $U_0(d)$ and $r_*$ are existential. The proofs use sequences of length scales that must be taken extremely large before the estimates close, and they give no practical bound on the coupling. The constants $3/1000$ and $0.00227$ have no significance beyond being explicit.
\end{remark}

\begin{remark}
No external field is applied at any stage of the argument, no exchange term is added to the Hamiltonian, and no reflection positivity of the Hubbard Hamiltonian in the spin channel is used. The only reflection positivity that enters is that of a Heisenberg antiferromagnet: on a finite torus in every part and, in Part~III, also for energy-minimizing states on $\Z^2$. In one dimension no N\'eel order is expected: the half-filled Hubbard chain is exactly solvable \cite{LW68} and is believed to be critical.
\end{remark}

\subsection{The difficulty and the new ingredients}\label{sec:hard}

For quantum spin systems, long-range order with a continuous symmetry is proved by the method of infrared bounds of Fr\"ohlich, Simon and Spencer \cite{FSS76} and Dyson, Lieb and Simon \cite{DLS78}, combined with the sum rule of Kennedy, Lieb and Shastry \cite{KLS88}. The method needs two things: reflection positivity of the Hamiltonian, and a bond interaction whose Gaussian domination yields an upper bound on the transverse susceptibility. The half-filled Hubbard model has neither in the spin channel. Reflection positivity is available only in the charge and pairing channels after a particle-hole transformation \cite{KK90}, and the interaction in \eqref{eq:1-H} is purely on-site. At strong coupling the model is close to the Heisenberg antiferromagnet with exchange $4J$ \cite{BDL11,Miy26}, but this closeness is controlled only with errors of relative size $r=t/U$ per site, while spontaneous order concerns collective modes whose energy per site tends to zero with the volume. A comparison with the Heisenberg model therefore controls the Hubbard ground state on any fixed finite range of length scales, and on no larger range.

The main new element of this paper is a way to carry order from a finite range of scales to the whole volume at the original coupling, without infrared bounds. It has two ingredients. The first is a form bound for sums of spin currents, the operators $\ii(\Sp_x\Sm_y-\Sp_y\Sm_x)$ with diagonal factors, that holds uniformly in the volume (Theorem~\ref{thm:currents}). The second is a large-deviation estimate for local spin measurements in the ground state, obtained from an exponential tilt and the ground-state equation (Lemma~\ref{lem:angular}). The differential of a stereographic coordinate of a local average of measured spins is a cross product of spins, and its quantization is exactly a sum of spin currents. A tilt that favours a change of direction across a region costs little energy, so by the current bound it cannot produce the currents that such a change requires. Everything else in the proof is either input on finitely many scales or multiscale bookkeeping.

\subsection{Tools of wider use}\label{sec:methods}

Some of the tools below do not depend on the Hubbard model, and we expect them to be useful elsewhere.

(i) \emph{A real-stability correlation inequality for interacting fermions} (Lemma~\ref{lem:stability}). Writing the partition function with transverse sources as a limit of squared free determinants and applying stability-preserving operations in the sense of Borcea and Br\"and\'en \cite{BB09}, we obtain $\abs{\chi^X_{ij}}\leq\chi^Y_{ij}$ for transverse susceptibilities, at every temperature and with arbitrary longitudinal fields. It replaces reflection positivity in the step where responses in different regions must be decoupled, and it holds for any real bipartite hopping.

(ii) \emph{Volume-uniform form bounds for non-commuting sums by phase interpolation} (Section~\ref{sec:currents}). In a positive path representation, multiplication by bounded phases of the path records preserves a contraction property. Interpolating between such phases and a Hermitian source, with a supremum over local exposures that lets each insertion be modified in the presence of all others, bounds a sum of many local operators by a small multiple of the Hamiltonian with an error linear in the number of terms. We expect the device to be useful for other operator inequalities for which no spectral information is available.

(iii) \emph{Large deviations for quantum measurements from the ground-state equation} (Sections~\ref{sec:seed} and~\ref{sec:angular}). For a positive operator $A$ diagonal in a product basis, the energy of $A\psi_U$ is a sum of off-diagonal matrix elements weighted by squared oscillations of $A$. Combined with relative entropy, this turns energy bounds into tail bounds for simultaneous outcomes of local measurements, without any classical representation of the quantum state.

(iv) \emph{Multiscale control of directions without infrared bounds} (Sections~\ref{sec:angular}--\ref{sec:scales}). Harmonic stereographic charts convert directional fluctuations of local averages into currents, and a dyadic induction controls simultaneous failures in many cells. Because only finite-volume comparisons enter, the argument survives small perturbations that break translation invariance (Part~IV). For the same reason it extends to positive temperature in $d\geq4$ (Part~V).

\subsection{Strategy}\label{sec:strategy}

We work with local spin measurements. At each site we measure the spin along an independently and uniformly chosen axis; the recorded vector $m_x$ has length $3/2$ and its first moment, as an operator, is $\eps_xS_x$. Products over distinct sites have the correct moments as well. Theorem~\ref{thm:main} follows once we show that, with high probability, smooth spatial averages of the $m_x$ have length bounded away from zero and directions that stay close to each other up to the size of the torus. It is not enough to control lengths. Concentration of spectral weight in a small ball around the ordering wave vector alone is compatible with arbitrarily soft modes that destroy order on the largest scale.

\begin{figure}[t]
\centering
\input{figs/fig_scheme}
\caption{Logical structure of the proof for $d=3$ (Part~I). The two boxes with heavy frames are the new ingredients described in Section~\ref{sec:hard}. The left column controls finitely many scales by comparison with a Heisenberg reference system; reflection positivity is used only there. The right column works at the original coupling and carries the control to the size of the torus.}
\label{fig:scheme}
\end{figure}
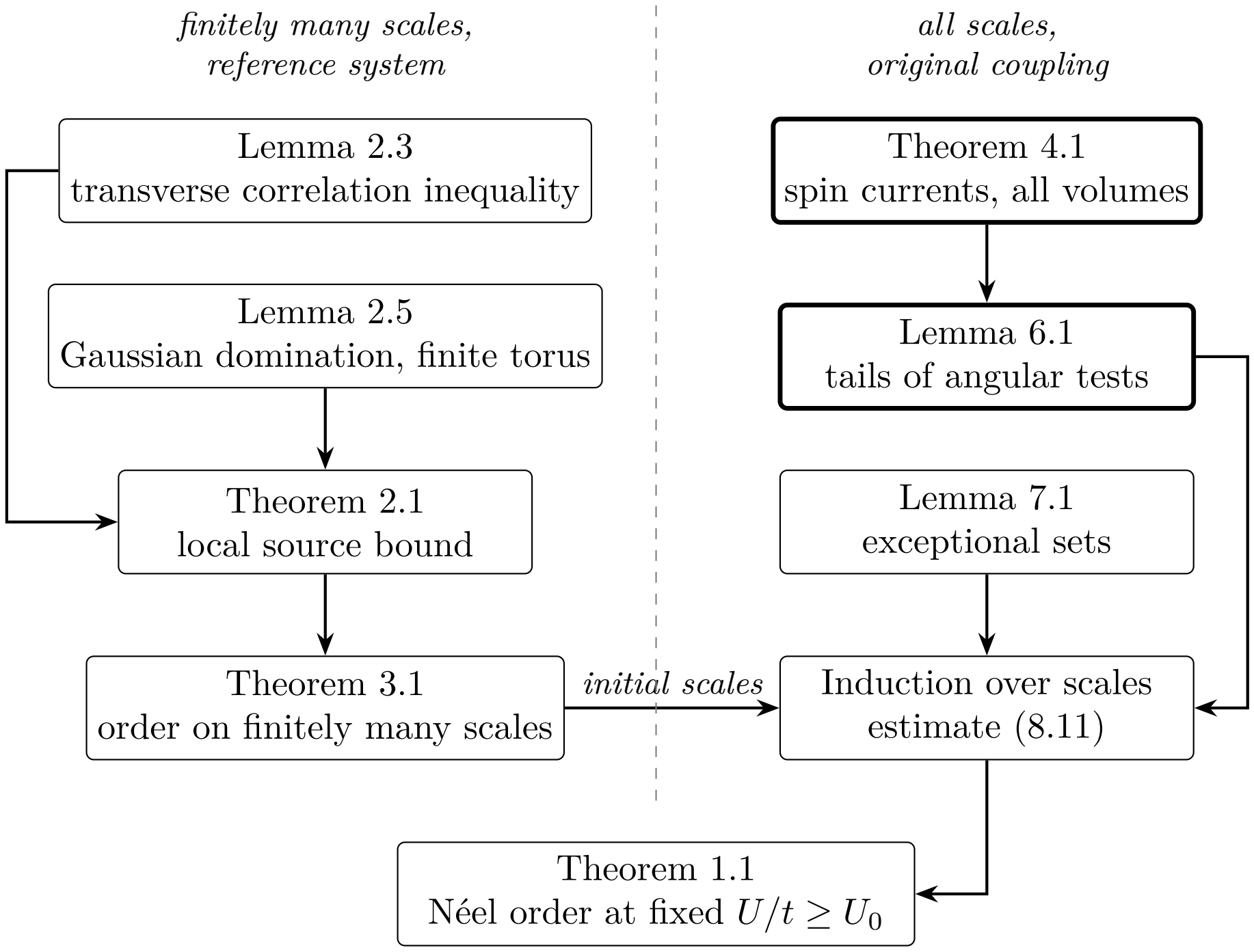

For $d=3$ the argument has two parts, connected as in Figure~\ref{fig:scheme}; the other dimensions follow the same pattern.

\emph{Finitely many scales.} Theorem~\ref{thm:source} is a lower bound for $H-E$ by a staggered field term on a union of disjoint boxes of a fixed side $T$, with a Gaussian price for the field and an additional price $O(JT\log^2T)$ paid once for each box, uniformly in the number of boxes and the volume. To obtain it we insert, temporarily, two strong transverse fields: one polarizes a wall around each box, and the other polarizes the box itself. A correlation inequality for the transverse susceptibilities (Lemma~\ref{lem:stability}), which we prove by a real-stability argument for a determinantal expansion, and an imaginary rotation bound the change of the response to the test field when the wall is added. Behind the wall a local Schrieffer--Wolff rotation replaces the Hubbard interior by a Heisenberg system on a finite torus, where Gaussian domination is available. Theorem~\ref{thm:seed} turns these bounds into a probabilistic statement: on a fixed but arbitrarily long range of scales, local averages of the measured spins have length at least $c_0=0.07$ and nearly constant direction, outside an event of probability $\exp(-cm\ell^{1.2})$ for $m$ specified cubes of side $\ell$. The proof combines a finite-wavelength estimate for low-energy spin states, an explicit sum-rule margin, and an exponential tilt of the ground state.

\emph{All scales.} The comparison with the Heisenberg model cannot be used beyond finitely many scales, because the coupling must be taken smaller as the largest scale grows. The second part therefore works with the Hubbard Hamiltonian itself. Theorem~\ref{thm:currents} is a form bound for sums of many signed spin currents, that is, operators of the form $\ii(\Sp_x\Sm_y-\Sp_y\Sm_x)$ multiplied by diagonal factors, by a small multiple of $\GU$, with an error proportional to the number of terms and uniform in the volume. Its proof uses a positive path representation of $e^{-u\GU}$ after a particle-hole transformation, in which bounded phases of the path records preserve the contraction property, and an interpolation between such phases and the Hermitian source; spin currents are written as time derivatives of diagonal operators. Lemma~\ref{lem:angular} uses this bound to show that large changes of direction between neighbouring regions, in the presence of local alignment, are improbable at rate $\exp(-kR^{1.035})$ for $k$ cells of side $R$. The reason is that the derivative of a stereographic coordinate of the local average is a cross product of measured spins, whose quantization is exactly a sum of spin currents, while an exponential tilt of the ground state that favours such changes costs very little energy. Section~\ref{sec:exceptional} controls the exceptional sets on which local alignment fails, and Section~\ref{sec:scales} proves, by induction over dyadic scales, that $k$ specified cells of side $R$ all fail to be regular with probability at most $\exp(-kR^{1.03})$. The induction starts from Theorem~\ref{thm:seed} on the finite range of scales where the Heisenberg comparison is available.

\emph{Other dimensions.} For $d\geq4$ the same scheme applies after the exponents are retuned (Part~II). The cost of separating a box of side $T$ grows like $T^{d-2}\log^2T$, the wall field must grow with $d$, and the induction runs with the exponent $\alpha_d=d-2+1/(20d)$ in place of $1.03$. The starting estimate on finitely many scales needs a sum-rule margin in every dimension; we obtain a single bound valid for all $d\geq4$ from a four-variable integral. On the square lattice (Part~III) the twist energy of a region does not grow with its size, and the margins become much thinner. There the input on finitely many scales is not the Kennedy--Lieb--Shastry sum rule, which fails in two dimensions, but an estimate valid for every low-energy spin state whose constant approaches $3\gamma_*$. To prove it we establish reflection positivity, the Marshall sign rule and a Gaussian-domination cap for every energy-minimizing state of the Heisenberg model. The spin currents are replaced by short spin exchanges, the angular tests are organized along crossing rows and columns of local averages, and the cost of excluded regions is charged scale by scale. No such statement can hold at positive temperature in two dimensions, by the Mermin--Wagner theorem \cite{MW66}; our results in two dimensions concern the ground state. In dimensions $d\geq4$ the method also gives N\'eel order in the Gibbs state at small positive temperature (Part~V).

\subsection{Relation to previous work}

Lieb's theorem \cite{Lie89} identifies the spin of the half-filled ground state but says nothing about correlations, and Lieb singled out the proof of N\'eel order as a basic open problem \cite{Lie95}; see also \cite{Tas98,Tas20}. For the Heisenberg antiferromagnet, infrared bounds give N\'eel order in $d\geq3$, including spin $\frac12$ \cite{DLS78,KLS88}; on $\Z^2$ the spin-$\frac12$ case was settled recently by a computer-assisted bootstrap argument \cite{CWNSK26}. Miyao \cite{Miy26} proved a volume-uniform comparison of the Hubbard and Heisenberg pressures at strong coupling in a fixed staggered field, which does not give spontaneous order at zero field. Goto and Koma \cite{GK26} proved antiferromagnetic order in a lattice fermion model with flux-type hopping and an added exchange interaction, where reflection positivity is available. For classical systems without translation invariance, continuous symmetry breaking was proved by Garban and Spencer on the Nishimori line \cite{GS22}; for quantum models, the results of Koteck\'y and Lees \cite{KL16} and Lees and Taggi \cite{LT20} rely on reflection positivity of the full system. We do not know of a previous proof of long-range order with continuous symmetry for the Hubbard model at fixed coupling, or for a quantum spin model without translation invariance.

\subsection{Organization}

Part~I (Sections~\ref{sec:source}--\ref{sec:scales}) proves Theorem~\ref{thm:main} for $d=3$. Section~\ref{sec:source} proves the local source bound, Theorem~\ref{thm:source}, including the stability inequality and the Gaussian domination bound for the reference spin system. Section~\ref{sec:seed} introduces the measurement and proves the estimate on finitely many scales, Theorem~\ref{thm:seed}. Sections~\ref{sec:currents} and~\ref{sec:exchange} prove the estimate for spin currents, Theorem~\ref{thm:currents}; Section~\ref{sec:exchange} treats the regime in which the coupling is small compared with the inverse of every power of $\log R$, where the construction has to be carried out on the exchange time scale $1/J$. Section~\ref{sec:angular} proves the tail bound for angular tests, Section~\ref{sec:exceptional} controls the exceptional set, and Section~\ref{sec:scales} carries out the induction over scales. Part~II gives the modifications for $d\geq4$ and completes the proof of Theorem~\ref{thm:main}. Part~III treats the square lattice and proves Theorem~\ref{thm:comparison} and Corollary~\ref{cor:square}. Part~IV proves Theorem~\ref{thm:robust} and Corollary~\ref{cor:robust}, by showing that every use of translation invariance in Part~I concerns a comparison system on a box of bounded size. Part~V proves Theorem~\ref{thm:thermal} and Corollary~\ref{cor:thermal}. Nothing in Parts~I--IV depends on Part~V.

The main steps of the argument are Theorem~\ref{thm:currents} (Section~\ref{sec:currents}, with the regime of very small $t/U$ in Section~\ref{sec:exchange}) and Lemma~\ref{lem:angular} (Section~\ref{sec:angular}). A reader who wants to see why the method works can start with the statements of Theorem~\ref{thm:seed}, Theorem~\ref{thm:currents} and Lemma~\ref{lem:angular}, then read the proof of Lemma~\ref{lem:angular}, which shows how the other two are used, and then Section~\ref{sec:currents}. Sections~\ref{sec:source} and~\ref{sec:seed} supply order on a finite range of scales by comparison with a Heisenberg system; Sections~\ref{sec:exceptional} and~\ref{sec:scales} are multiscale bookkeeping. Parts~II--IV state precisely what changes relative to Part~I and can be read independently of each other. Part~V uses Parts~I and~II.

\subsection{Notation and conventions}

Constants denoted by $C$ and $c$ are positive and may change from one occurrence to the next. Unless a dependence is indicated, they do not depend on the number of boxes or cells involved, on $L$, or on $r$ in the range considered. Numbered constants such as $c_0,C_1$ keep their values. A dyadic integer is a power of two. We write $\abs{\cdot}_\infty$ for the maximum norm on $\Z^d$ and on periodic lifts of $\Lam$; boxes and cubes are taken in this norm and may cross the seams of the torus. Operator norms are denoted $\norm{\cdot}$, and $\hsnorm{\cdot}$ is the Hilbert--Schmidt norm. Letters for auxiliary scales are local to each section: in particular $b$ denotes a tile size in Section~\ref{sec:seed}, a support radius of order $\log R/(\log\log R)^4$ in Sections~\ref{sec:currents} and~\ref{sec:exchange}, and a dyadically rounded width of the same order in Sections~\ref{sec:angular}--\ref{sec:scales}. The time $\tau$ of Theorem~\ref{thm:currents} and the angular tolerance $\tau_R$ of Lemma~\ref{lem:angular} play unrelated roles, and in the proof of Theorem~\ref{thm:seed} the letter $\tau$ denotes a small tolerance. Similarly, $\rho$ is a gate parameter in Section~\ref{sec:source}, a fixed constant in Theorem~\ref{thm:seed}, the number $\log(1/r)$ in Sections~\ref{sec:currents} and~\ref{sec:exchange}, and a density matrix in Section~\ref{sec:angular}; $h$ is a test field in Sections~\ref{sec:source} and~\ref{sec:seed} and the number $R^{-11/10}$ in Sections~\ref{sec:currents}--\ref{sec:angular}; and $M$ is a bound for the test field in Theorem~\ref{thm:source}, a number of cubes in Section~\ref{sec:seed}, a number of labels in Sections~\ref{sec:currents}--\ref{sec:angular}, and a mask in Sections~\ref{sec:exceptional} and~\ref{sec:scales}. The estimate on finitely many scales is the only step in which the smallness of $r$ depends on a chosen upper length scale; the order of all choices is fixed at the end of Section~\ref{sec:scales}. These conventions apply in Parts~II and~III as well, with constants allowed to depend on $d$; auxiliary symbols in Parts~II and~III are local to each section.

%% file: figs/fig_scheme.tex
\begin{tikzpicture}[
  box/.style={draw, rounded corners=2pt, align=center, font=\small, minimum width=40mm, minimum height=10mm, inner sep=3pt},
  arr/.style={-{Stealth[length=2.2mm]}, thick},
  lab/.style={font=\footnotesize\itshape, align=center}]
\node[box] (stab) at (0,0) {Lemma~\ref{lem:stability}\\ transverse correlation inequality};
\node[box] (gd) at (0,-1.6) {Lemma~\ref{lem:GD}\\ Gaussian domination, finite torus};
\node[box] (src) at (0,-3.4) {Theorem~\ref{thm:source}\\ local source bound};
\node[box] (seed) at (0,-5.2) {Theorem~\ref{thm:seed}\\ order on finitely many scales};
\node[box, line width=1.3pt] (cur) at (6.4,0) {Theorem~\ref{thm:currents}\\ spin currents, all volumes};
\node[box, line width=1.3pt] (ang) at (6.4,-1.8) {Lemma~\ref{lem:angular}\\ tails of angular tests};
\node[box] (exc) at (6.4,-3.4) {Lemma~\ref{lem:grids}\\ exceptional sets};
\node[box] (ind) at (6.4,-5.2) {Induction over scales\\ estimate \eqref{eq:8-prob}};
\node[box, minimum width=50mm] (main) at (3.2,-7.0) {Theorem~\ref{thm:main}\\ N\'eel order at fixed $U/t\geq U_0$};
\draw[arr] (stab.west) -- ++(-0.5,0) |- (src.west);
\draw[arr] (gd) -- (src);
\draw[arr] (src) -- (seed);
\draw[arr] (cur) -- (ang);
\draw[arr] (ang.east) -- ++(0.5,0) |- (ind.east);
\draw[arr] (exc) -- (ind);
\draw[arr] (seed) -- node[above=2pt, lab, fill=white, inner sep=1.5pt]{initial scales} (ind);
\draw[arr] (ind) |- (main);
\node[lab] at (0,1.2) {finitely many scales,\\ reference system};
\node[lab] at (6.4,1.2) {all scales,\\ original coupling};
\draw[dashed, gray] (3.2,1.6) -- (3.2,-6.1);
\end{tikzpicture}

%% file: sec2_source.tex
\part{The cubic lattice}

Throughout Part~I the dimension is $d=3$, so that $\Lam=(\Z/L\Z)^3$ and $N=L^3$. Parts~II and~III explain the changes needed in dimensions $d\geq4$ and $d=2$.

\section{Local source bounds}\label{sec:source}

In this section $S^a_i$ denotes the component of the spin at $i$ along a fixed unit vector $a$, and $\eps_i=(-1)^{\abs{i}_1}$. We prove the following form bound. It controls the response of the ground energy to a staggered field supported on a union of boxes of one fixed size, with a cost paid once for each box.

\begin{theorem}\label{thm:source}
Fix $M<\infty$. Let $4\leq S\leq B<\infty$ and let $L\geq 12B$ be even. Consider $k$ disjoint cubes of a common integer side $T\in[S,B]$. Inside these cubes take disjoint subcubes $Q$ of sides $\ell_Q$, and a real function $h$ supported on their union with
\[
\abs{h_i}\leq M,\qquad \sum_{i\in Q}h_i=0\quad\text{for each }Q.
\]
There are an absolute constant $C$, a constant $C_M$ depending only on $M$, and constants $C_{B,M}<\infty$ and $r_{B,M}>0$ independent of $k$ and $L$, such that for $0<r\leq r_{B,M}$, on the half-filled space,
\begin{equation}\label{eq:2-source}
H-E\ \geq\ J\sum_i h_i\eps_iS^a_i\ -\ CJ\sum_Q\ell_Q^2\sum_{i\in Q}h_i^2\ -\ C_MJkT\log^2T\ -\ C_{B,M}Jrk .
\end{equation}
\end{theorem}

The inequality holds in the sense of quadratic forms, that is, in every state. In particular the last error can be made at most $\eta_0Jk$ for any fixed $\eta_0>0$ by taking $r$ small after $B$, $M$ and $\eta_0$ have been fixed.

By rotation invariance we may take $a$ to be the third axis. It is convenient to work on the full fermionic Fock space $\mathcal F$ over $\Lam$, with
\begin{equation}\label{eq:2-fock}
H=tT+UD,\qquad T=-\sum_{\langle ij\rangle}K_{ij},\qquad K_{ij}=\sum_\sigma\bigl(c^\dagger_{i\sigma}c_{j\sigma}+c^\dagger_{j\sigma}c_{i\sigma}\bigr),\qquad D=\tfrac12\sum_id_i,
\end{equation}
where $d_i=(n_i-1)^2$ and $n_i=n_{i\uparrow}+n_{i\downarrow}$. Since $\tfrac12(n_i-1)^2=n_{i\uparrow}n_{i\downarrow}-\tfrac12 n_i+\tfrac12$, the operators $UD$ and $U\sum_in_{i\uparrow}n_{i\downarrow}$ coincide on the half-filled space, and \eqref{eq:2-fock} agrees with \eqref{eq:1-H} there. The kinetic operator $T$ and its partial sums $T_X$, $T_{\mathrm{out}}$ in Section~\ref{subsec:2-wallhop} should not be confused with the side length $T$ of the cubes. For a self-adjoint $V$ on $\mathcal F$ put
\[
P_\beta(V)=\beta^{-1}\log\Tr e^{\beta(-H+V)},\qquad P(V)=-\min\spec(H-V).
\]

\begin{lemma}\label{lem:fockmin}
$P(0)=-E$: the minimum of $H$ on $\mathcal F$ is attained at half filling.
\end{lemma}

\begin{proof}
Apply the particle-hole transformation $c_{i\downarrow}\mapsto\eps_ic^\dagger_{i\downarrow}$ to the down spins. A state is then a matrix $X$ whose rows are indexed by configurations of the up spins and whose columns are indexed by configurations of the transformed down spins, with the Hilbert--Schmidt norm. The two kinetic terms act by left and right multiplication by the same real spinless kinetic operator, because the signs $\eps_i\eps_j=-1$ on edges are compensated by the anticommutation of the transformed operators. Writing $n'_i$ for the spinless occupation, the interaction energy of a normalized matrix is $\tfrac U2\sum_i\hsnorm{n'_iX-Xn'_i}^2$. The particle numbers of the two legs split the matrix space into rectangular sectors; the square sectors correspond to half filling in the original variables.

Let $X=\sum_js_j\,u_jv_j^*$ be a singular value decomposition in a sector, and compare $X$ with the two positive matrices $(XX^*)^{1/2}$ and $(X^*X)^{1/2}$, which lie in square sectors and have the norm of $X$. The kinetic energy of $X$ is the average of the kinetic energies of these two moduli. Expanding the commutator squares, the interaction energy of $X$ minus the average of those of the moduli equals
\[
\frac U2\sum_{i,j,l}s_js_l\,\bigl\lvert\ip{u_j}{n'_iu_l}-\ip{v_j}{n'_iv_l}\bigr\rvert^2\ \geq\ 0 .
\]
Hence some state in a square sector has energy at most that of $X$.
\end{proof}

In the presence of fields we allow the minimizing particle-number sector to vary; Lemma~\ref{lem:fockmin} is used only to identify $P(0)$.

\subsection{Stable transverse insertions}

Let $V=\sum_iv_iS^3_i$ with arbitrary real $v_i$; we do not assume any sign pattern for $V$. For two families $z=(z_i)$, $w=(w_i)$ of complex variables put
\begin{equation}\label{eq:2-Z}
Z(z,w)=\Tr\exp\Bigl(\beta\Bigl[-H+V+\sum_i\eps_i\bigl(z_i\Sp_i+w_i\Sm_i\bigr)\Bigr]\Bigr).
\end{equation}
A polynomial with real coefficients is called stable if it does not vanish when all its variables have strictly positive imaginary part. The use of real stability for simultaneous spin observations was motivated by \cite{OAI26}; see \cite{BB09} for the general theory of stability preservers.

\begin{lemma}\label{lem:stability}
Let $X_i=\eps_iS^1_i$ and $Y_i=\eps_iS^2_i$. Consider the Gibbs state at inverse temperature $\beta$ of $H-V-2\sum_ib_iX_i$ with real $b_i$, and put
\[
\chi^X_{ij}=\int_0^\beta\bigl(\langle X_i(s)X_j\rangle-\langle X_i\rangle\langle X_j\rangle\bigr)\,\dd s,
\]
and similarly $\chi^Y_{ij}$. Then
\begin{equation}\label{eq:2-chi}
\abs{\chi^X_{ij}}\leq\chi^Y_{ij}\qquad\text{for all }i,j.
\end{equation}
Moreover $Z(z,w)>0$ for real $z,w\geq0$.
\end{lemma}

\begin{proof}
\emph{Step 1: two identical spinless copies.} We apply the particle-hole transformation from the proof of Lemma~\ref{lem:fockmin} and order all modes of the first copy (the up spins) before those of the second. Multiply by the phase $(-1)^{m(m-1)/2}$, where $m$ is the particle number of the first copy; this cancels the fermionic parity string in the creation and annihilation of a pair. With this convention $\eps_i\Sp_i$ becomes $c^\dagger_i\otimes c^\dagger_i$ and $\eps_i\Sm_i$ becomes $c_i\otimes c_i$, where now $c_i$ acts on the spinless Fock space, and
\[
v_iS^3_i\longmapsto\frac{v_i}2\Bigl((n'_i-\tfrac12)\otimes I+I\otimes(n'_i-\tfrac12)\Bigr).
\]
The kinetic terms of the two copies are the same real matrix. At a site, let $P_0=1-n'_i$ and $P_1=n'_i$. Then $d_i$ becomes $I-\Pi_i$ with $\Pi_i=P_0\otimes P_0+P_1\otimes P_1$.

\emph{Step 2: a mesh approximation.} Divide $[0,\beta]$ into $m_0$ steps of width $\delta=\beta/m_0$, each consisting of two substeps of width $\delta/2$. In each substep apply the same free propagation in both copies, including the one-body diagonal field in the free generator, followed by gates at the sites in a fixed order. The baseline gate is
\[
e^{-U\delta(I-\Pi_i)/4}=V_0\otimes V_0+V_1\otimes V_1,\qquad V_0=\frac{P_0+\rho P_1}{\sqrt{1+\rho^2}},\quad V_1=\frac{P_1+\rho P_0}{\sqrt{1+\rho^2}},
\]
where $0<\rho<1$ is defined by $2\rho/(1+\rho^2)=e^{-U\delta/4}$; indeed $V_0\otimes V_0+V_1\otimes V_1=\Pi_i+\frac{2\rho}{1+\rho^2}(I-\Pi_i)$. Add $\delta z_i\,c^\dagger_i\otimes c^\dagger_i$ to the gate at $i$ in the first substep and $\delta w_i\,c_i\otimes c_i$ to the gate in the second. We first give every gate its own variables. After identifying the variables that belong to the same site and type, each step has the correct term of first order in $\delta$, and by the finite-dimensional product formula the traces converge to $Z(z,w)$ as $m_0\to\infty$, locally uniformly in the variables and together with all derivatives of fixed order (by the Cauchy integral formula).

\emph{Step 3: squares of free traces.} Expanding every gate, each term of the resulting trace is, apart from the scalar weights of the sources, of the form $\Tr(\mathcal W\otimes\mathcal W)=(\Tr\mathcal W)^2$, where $\mathcal W$ is a word in the real free spinless propagators and the factors $V_0,V_1$, $c^\dagger_i$, $c_i$ chosen at the gates; the two copies always carry the same word because the gates and sources contain no terms coupling the copies asymmetrically. Each $\Tr\mathcal W$ is real. To evaluate it, number the gates chronologically, starting with the rightmost in the trace, write $c_i,c^\dagger_i$ for the operators at gate $i$ in the free interaction picture, and let $\langle\cdot\rangle_{\mathrm{fr}}$ be the normalized free trace. With annihilators indexing rows and creators indexing columns, the contraction matrix is
\[
\Gamma_{ij}=\begin{cases}\langle c^\dagger_jc_i\rangle_{\mathrm{fr}}, & i\leq j,\\ -\langle c_ic^\dagger_j\rangle_{\mathrm{fr}}, & i>j.\end{cases}
\]
The free Wick rule follows by diagonalizing the one-particle operator: moving an annihilator of an eigenmode of energy $e$ through the rest of the word with the anticommutation relations and using cyclicity, the last term carries the factor $-e^{-\beta e}$, which produces the two-point function $(1+e^{-\beta e})^{-1}$; for a creator the factor is $(1+e^{\beta e})^{-1}$. By recursion and linearity the trace is the signed sum over pairings of annihilators with creators, that is, a determinant built from $\Gamma$, with an overall sign that depends only on the types of the slots and their order. Words with unequal numbers of creators and annihilators have zero trace.

Write $e_i$ for the $i$th unit row. A gate carrying the occupation projection uses the row $\Gamma_i$, and an empty gate uses $e_i-\Gamma_i$. To see this, represent the identity in place of an occupation pair by a pair $d^\dagger d$ in an auxiliary filled mode assigned to that slot alone; its contraction is one at that slot and zero elsewhere, and the filled state is a limit of free states of the auxiliary mode. This proves the row rule, with the same overall sign, even in the presence of unpaired operators at other slots. An unpaired $c^\dagger_i$ removes row $i$ and keeps column $i$; an unpaired $c_i$ keeps row $\Gamma_i$ and removes column $i$, which is the same as adjoining the row $e_i$ before expanding the minor. All signs arising in these expansions disappear when the trace is squared, so only the absolute values of the minors matter below.

\emph{Step 4: a stable generating polynomial.} By the row rule the two baseline choices at slot $i$ correspond to the rows
\[
u_i=\frac{e_i-(1-\rho)\Gamma_i}{\sqrt{1+\rho^2}},\qquad v'_i=\frac{\rho e_i+(1-\rho)\Gamma_i}{\sqrt{1+\rho^2}},
\]
and the change of basis from $(e_i,\Gamma_i)$ to $(u_i,v'_i)$ has determinant of absolute value $\alpha=(1-\rho^2)/(1+\rho^2)\neq0$. Consider the multiaffine polynomial
\[
\Phi(x,y)=\det\Bigl(\sum_ix_i\,u_i^\top u_i+\sum_iy_i\,(v'_i)^\top v'_i\Bigr).
\]
It is stable: since the rows $u_i,v'_i$ span all coordinate rows, the imaginary part of the matrix is positive definite when all variables lie in the upper half plane, so the matrix is invertible. By the Cauchy--Binet formula the coefficients of $\Phi$ are the squared determinants of the corresponding minors, and these are, up to the factor $\alpha^2$ discussed below, the squared one-leg traces of Step~3.

At each gate identify $x_i=y_i=s$ and write the polynomial as $a_0+a_1s+a_2s^2$ in that variable. The linear coefficient selects one baseline row; the constant coefficient selects no row, which corresponds to a creator; the quadratic coefficient selects both rows, which corresponds to an annihilator after expanding along $e_i$, and the factor $\alpha^{-2}$ corrects the squared determinant for this use of both rows. We apply, with distinct variables until the end,
\[
a_1\mapsto a_1-\delta z_i\,a_0\quad\text{(first substep)},\qquad a_1\mapsto a_1+\delta w_i\,a_2/\alpha^2\quad\text{(second substep)}.
\]
Up to the positive square of the free partition function, the result is the mesh approximation of $Z(-z,w)$.

\emph{Step 5: the operations preserve stability.} Each operation maps a stable polynomial to a stable polynomial or to zero. For the first, fix the other variables in the upper half plane and let $p(s)=a_0+a_1s+a_2s^2$. Since the zeros of $p$ lie in the closed lower half plane, the logarithmic derivative $p'/p$ has nonpositive imaginary part at $s=\ii u$, $u>0$. Hence $p'(\ii u)-\delta z_ip(\ii u)$ cannot vanish when $\operatorname{Im}z_i>0$; letting $u\downarrow0$ and using Hurwitz's theorem on small complex lines through a putative zero, $a_1-\delta z_ia_0$ is stable or identically zero. For the second, if $a_2$ is not identically zero it does not vanish at interior points, as one sees from the limit of $p(\ii u)/(\ii u)^2$ as $u\to\infty$, and $-a_1/a_2$, the sum of the roots, has nonpositive imaginary part; hence $a_1+\delta w_ia_2/\alpha^2$ does not vanish when $\operatorname{Im}w_i>0$. If $a_2$ vanishes identically, the same argument applies to the leading coefficient in degree one. Identifying variables preserves stability \cite{BB09}.

The final polynomial is not identically zero, because its constant term is strictly positive. Indeed $V_0+V_1$ is a positive multiple of the identity, so the sum of all unweighted one-leg baseline traces is a positive multiple of the free trace, and at least one of their squares is positive. The unreflected mesh trace, with $z$ in place of $-z$, has nonnegative coefficients by the square expansion, and its constant term converges to $Z(0,0)>0$. This also shows $Z(z,w)>0$ for real $z,w\geq0$.

\emph{Step 6: the sign pattern of the Hessian.} Let $f$ be a multiaffine stable polynomial and fix all but two variables at real values; by Hurwitz's theorem, approaching from the upper half plane, the restriction $a+bx+cy+dxy$ is stable or zero. The imaginary part of the root $y=-(a+bx)/(c+dx)$ for $\operatorname{Im}x>0$ shows $bc-ad\geq0$, so the mixed logarithmic second derivative $(ad-bc)/f^2$ is nonpositive wherever $f\neq0$; the second derivative in a single variable is $-(\partial f/f)^2\leq0$ by affinity. Restoring the sign of $z$ and summing over slots, we obtain for the mesh approximation of $\log Z$ at real arguments nonpositive $(++)$ and $(--)$ Hessian entries and nonnegative $(+-)$ and $(-+)$ entries. These signs pass to the limit $m_0\to\infty$ at $z=w=b$, because the limiting trace is strictly positive, also for signed real $b$.

\emph{Step 7: identification.} Differentiating the exponential, the Hessian of $\beta^{-1}\log Z$ is the time-integrated connected covariance of the corresponding insertions. Since $\eps_i\Sp_i=X_i+\ii Y_i$ and $\eps_i\Sm_i=X_i-\ii Y_i$, the $(++)$ entry equals $\chi^X_{ij}-\chi^Y_{ij}$ and the $(+-)$ entry equals $\chi^X_{ij}+\chi^Y_{ij}$, provided the mixed covariances of $X$ and $Y$ vanish. They do: the Hamiltonian is real symmetric, $X_i$ is real symmetric and $Y_j$ is imaginary antisymmetric, so transposition changes the sign of the time-integrated mixed covariance while the substitution $s\mapsto\beta-s$ leaves it unchanged, and $\langle Y_j\rangle=0$. The two signs give \eqref{eq:2-chi}.
\end{proof}

\subsection{A weighted bound for the mixed derivative}

For a real function $g$ on the sites put $\mathcal E(g)=\sum_{\langle ij\rangle}(g_i-g_j)^2$.

\begin{lemma}\label{lem:imagrot}
For $b\geq0$ and $\abs{g_i-g_j}\leq1$ on all edges,
\begin{equation}\label{eq:2-imag}
\frac1\beta\log\frac{Z(be^{g},be^{-g})}{Z(b,b)}\ \leq\ 400\,(J+\beta^{-1})\,\mathcal E(g).
\end{equation}
\end{lemma}

\begin{proof}
Conjugating the generator in \eqref{eq:2-Z} by $\exp(-\sum_ig_iS^3_i)$ restores the symmetric source $(b,b)$ and leaves $V$ and $D$ unchanged; the hopping on an edge $ij$ acquires the factors $e^{\pm(g_i-g_j)/2}$, so the Hermitian part of the new generator has hopping amplitudes $t\cosh((g_i-g_j)/2)$. For a finite matrix $A$ one has $\abs{\Tr e^A}\leq\Tr e^{(A+A^*)/2}$; this follows by triangularizing $A$ in an orthonormal basis and applying Jensen's inequality to the diagonal of the Hermitian part. The numerator in \eqref{eq:2-imag} is positive by Lemma~\ref{lem:stability}, so it suffices to bound the change of pressure along the linear interpolation of the hopping amplitudes from $t$ to $t\cosh((g_i-g_j)/2)$.

We use a local bound on double occupancy. Consider any Hamiltonian of the form \eqref{eq:2-fock} with hopping amplitudes of absolute value at most $2t$ and arbitrary on-site Zeeman terms. Write $Z_i$ for the Zeeman energy at $i$, $z^*_i$ for its minimum, and $p_i=\langle d_i\rangle$ in the Gibbs state. Then
\begin{equation}\label{eq:2-defect}
\frac{Up_i}2+\langle Z_i\rangle-z^*_i\ \leq\ 48t\sqrt{p_i}+\beta^{-1}\log4 .
\end{equation}
To see this, compare the free energy with that of the product of a minimizing single spin at $i$ and the Gibbs state of the system with all hopping incident to $i$ removed; this trial state has zero expectation of the removed hopping. In the original Gibbs state use subadditivity of the entropy, the bound $\log4$ for the entropy at one site, and the variational principle on the complement; ordering the modes at $i$ first gives the needed tensor factorization. Finally $\abs{\langle K_{ij}\rangle}\leq4\sqrt{p_i}$ because $\norm{K_{ij}}\leq2$ and $(1-d_i)K_{ij}(1-d_i)=0$, and there are six edges at $i$. The same argument at zero temperature, by direct variation, gives \eqref{eq:2-defect} without the entropy term. Using $48t\sqrt{p_i}\leq Up_i/4+2304\,t^2/U$ we get $p_i\leq4(2304J+\beta^{-1}\log4)/U$ and hence $t\sqrt{p_i}\leq98(J+\beta^{-1})$.

The derivative of the pressure with respect to the amplitude of the edge $ij$ is the expectation of $-K_{ij}$ in the interpolating Gibbs state, of absolute value at most $4\sqrt{p_i}$. Since $\cosh(u/2)-1\leq u^2/4$ for $\abs u\leq1$, integrating along the interpolation gives \eqref{eq:2-imag}.
\end{proof}

Now take disjointly supported nonnegative profiles $a$ and $b$, and a real $g$ equal to one on $\supp a$ and to zero on $\supp b$. For $s,u>0$ put
\[
p(s,u)=P_\beta\Bigl(V+2\sum_i(sa_i+ub_i)X_i\Bigr),\qquad c=sa+ub,\qquad L_c(v)=\beta^{-1}\log Z(ce^{v},ce^{-v}).
\]
The function $L_c$ does not change when a constant is added to $v$, by conjugation with the exponential of the total spin in direction $3$, and it is even in $v$ by transposition. Its Hessian at $v=0$ therefore has zero row sums, and it has no entries outside the support of $c$. Differentiating, its entry between $i\in\supp a$ and $j\in\supp b$ is $-4su\,a_ib_j\chi^Y_{ij}$. By Lemma~\ref{lem:stability}, and by \eqref{eq:2-imag} applied to $\lambda g$ as $\lambda\to0$,
\[
su\,\abs{\partial_s\partial_up(s,u)}\ \leq\ 4su\sum_{i,j}a_ib_j\chi^Y_{ij}\ =\ \frac{\dd^2}{\dd\lambda^2}L_c(\lambda g)\Big|_{\lambda=0}\ \leq\ 800\,(J+\beta^{-1})\,\mathcal E(g).
\]
For $0<\eta<1$ integrate over $[\eta,1]^2$. The Lipschitz constants of $p$ in its two arguments are at most $\norm{a}_1$ and $\norm{b}_1$. Hence
\begin{equation}\label{eq:2-mixed}
\abs{p(1,1)-p(1,0)-p(0,1)+p(0,0)}\ \leq\ 800\,(J+\beta^{-1})\,\mathcal E(g)\log^2(1/\eta)+2\eta\bigl(\norm a_1+\norm b_1\bigr).
\end{equation}
Letting $\beta\to\infty$ at fixed volume, the same inequality holds for the ground pressures $P$, with $J$ in place of $J+\beta^{-1}$. We never use differentiability of the ground energy at zero field.

\subsection{A separating wall}

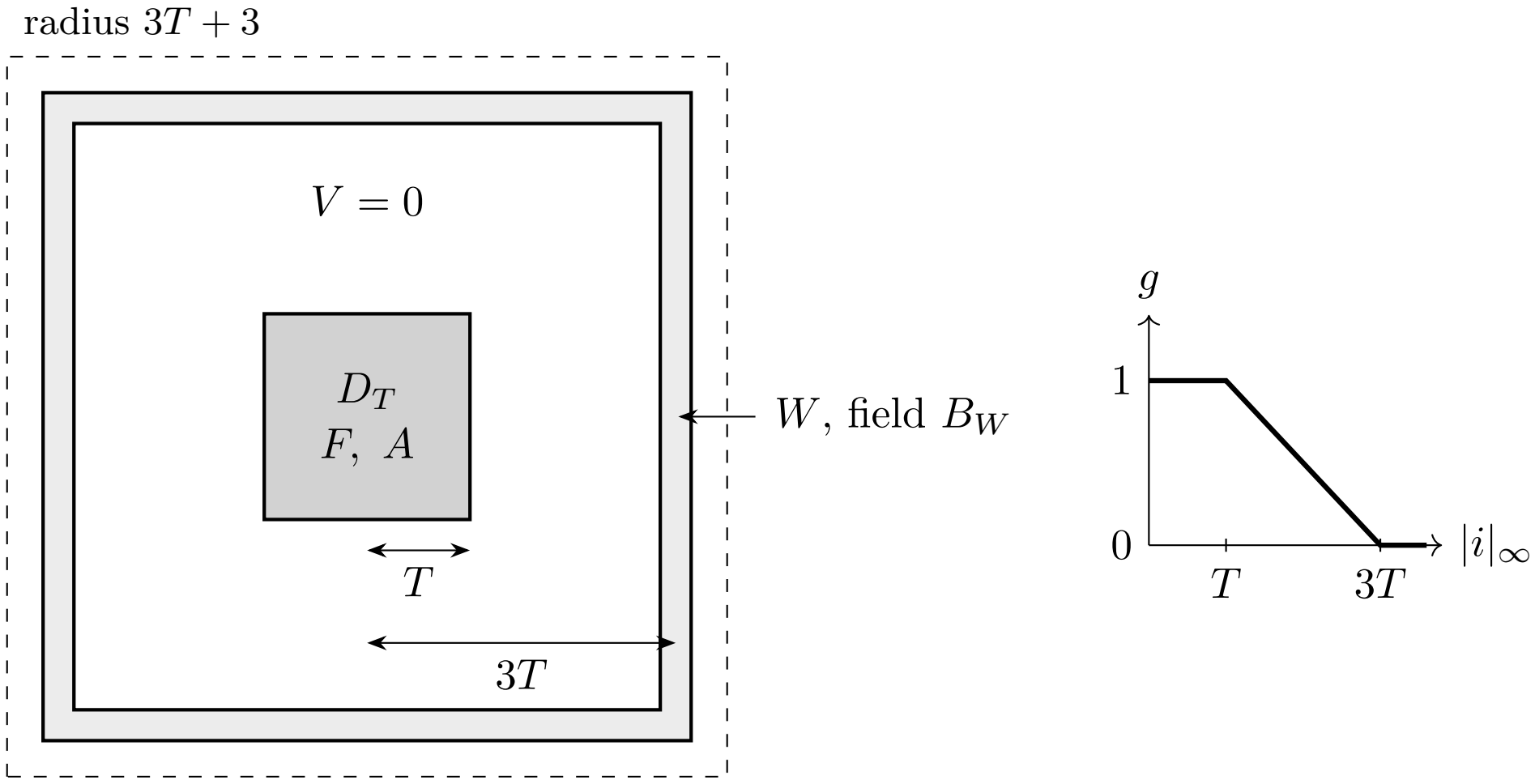
\begin{figure}[t]
\centering
\input{figs/fig_wall}
\caption{A cross-section of the geometry of Section~\ref{sec:source}. The test field $F$ is supported in the cube $D_T$ of radius $T$, where the auxiliary transverse field $A$ of strength $JT^{12}$ acts. The wall $W$ at distance $3T$ carries the transverse field $B_W$ of strength $JT^{10}$. The function $g$ interpolates linearly from one on $D_T$ to zero on $W$, so that $\mathcal E(g)\leq600T$. The background field $V$ vanishes inside radius $3T+3$.}
\label{fig:wall}
\end{figure}

Centre one cube of side $T$ at a lattice point, up to the rounding needed for even side lengths, and in coordinates relative to that point put $D_T=\{i:\abs{i}_\infty\leq T\}$ and $W=\{i:\abs{i}_\infty=3T\}$; see Figure~\ref{fig:wall}. Let $F=J\sum_i\eps_ih_iS^3_i$ with $\supp h\subset D_T$ and $\abs{h_i}\leq M$. In the rest of the comparison $V$ denotes an arbitrary on-site field along axis $3$ supported outside the cube of radius $3T+3$. Set
\[
a_i=JT^{12}\one_{D_T}(i),\qquad b_i=JT^{10}\one_W(i),\qquad A=2\sum_ia_iX_i,\qquad B_W=2\sum_ib_iX_i .
\]
Let $g$ equal one on $D_T$ and zero at and beyond $W$, and interpolate linearly in $\abs{i}_\infty$ in between. Then $\abs{g_i-g_j}\leq1/(2T)$ on edges and at most $3(6T+1)^3$ edges carry a nonzero difference, so $\mathcal E(g)\leq600T$. With $\eta=T^{-20}$ the last term in \eqref{eq:2-mixed} is at most $2T^{-20}\bigl(JT^{12}(2T+1)^3+JT^{10}\abs W\bigr)\leq30JT^{-5}$ for $T\geq4$, since $\abs W\leq216T^2+2$.

Write $\Delta_F(V')=P(V'+F)-P(V')$. Applying \eqref{eq:2-mixed} at zero temperature with the diagonal backgrounds $V+F$ and $V$, and subtracting, we obtain
\[
\abs{\Delta_F(V+B_W)-\Delta_F(V)-\Delta_F(V+A+B_W)+\Delta_F(V+A)}\ \leq\ CJT\log^2T .
\]
The two terms containing $A$ are small. In a ground state with $A$, with or without $B_W$ and with or without $F$, the bound \eqref{eq:2-defect} at zero temperature gives $\langle Z_i\rangle-z^*_i\leq\max_{p\geq0}(48t\sqrt p-Up/2)=1152J$ at each $i\in D_T$. Let $P^x_i$ be the projection onto the single-spin state with $X_i=\tfrac12$. Since $a_iI-2a_iX_i\geq a_i(1-P^x_i)$, taking that single spin as a trial gives $z^*_i\leq-a_i$, and since $\norm{Jh_iS^3_i}\leq MJ/2$ we obtain
\[
JT^{12}\langle1-P^x_i\rangle\leq(1152+M)J,\qquad \abs{\langle S^3_i\rangle}\leq\sqrt{\langle1-P^x_i\rangle},
\]
where the second inequality uses $P^x_iS^3_iP^x_i=0$. The variational principle applied in the ground states with and without $F$ now bounds each of the two increments containing $A$ by $C_MJT^{-3}$ in absolute value. Consequently
\begin{equation}\label{eq:2-wall}
\abs{\Delta_F(V+B_W)-\Delta_F(V)}\ \leq\ C_MJT\log^2T .
\end{equation}
The second transverse field $A$ is what allows the test field $F$ to have either sign.

\subsection{Replacing the hopping at the wall}\label{subsec:2-wallhop}

Only a bounded neighbourhood of $W$ needs a strong-coupling rotation. We first state the comparison for a set $X$ of edges of bounded cardinality. Write $T_X=-\sum_{ij\in X}K_{ij}$ and $T_{\mathrm{out}}=T-T_X$, and split $T_X=T_{X,0}+T_{X,*}$, where $T_{X,0}$ preserves $D$ and $T_{X,*}$ changes it. Each splitting is local to the two endpoints of the edge, and the nonzero changes of $D$ are $\pm1$. Let
\[
S_*=(\ad_D)^{-1}T_{X,*},\qquad \ad_D(O)=[D,O].
\]
This operator is anti-Hermitian, has norm at most $4\abs X$, and is supported on the endpoints of $X$. Let $Z_{\mathrm{loc}}$ be a sum of on-site spin energies whose total norm on the endpoints of $X$ is at most $\kappa J$; elsewhere its size is arbitrary. Conjugation of $H+Z_{\mathrm{loc}}$ by $e^{rS_*}$ gives
\begin{equation}\label{eq:2-SW}
UD+tT_{\mathrm{out}}+tT_{X,0}+Z_{\mathrm{loc}}+J\Bigl([S_*,T_{\mathrm{out}}+T_{X,0}]+\tfrac12[S_*,T_{X,*}]\Bigr)+O_{\abs X,\kappa}(Jr).
\end{equation}
Indeed $[S_*,D]=-T_{X,*}$. Only terms meeting the support of $S_*$ enter the commutators of positive order, and Taylor's formula with $\norm{[S_*,O]}\leq2\norm{S_*}\norm O$ bounds the third-order remainder for $UD$, the second-order remainder for the hopping, and the first-order remainder for the on-site terms as stated, independently of the total volume.

On the subspace with single occupancy at every endpoint of $X$ and at their neighbours, the compression of the coefficient of $J$ in \eqref{eq:2-SW} equals $-4\sum_{ij\in X}P_{ij}$, where $P_{ij}$ is the projection onto the spin singlet on $\{i,j\}$, set to zero off the two singles. The term with $T_{X,0}$ vanishes because it preserves the defect count, and the term with $T_{\mathrm{out}}$ vanishes because a hop on a different edge cannot remove the doublon and hole just created. In the remaining commutator the first hop from single occupancy always raises $D$ by one, so the compression is minus the compression of $T_{X,*}^2$, and only repeated use of the same edge survives. On two singles $K_{ij}$ annihilates the three triplets and maps the singlet to a vector of squared norm four, by the two-site anticommutation relations. Also $T_{X,0}$ annihilates the local all-singles subspace from either side.

It follows that the ground energy of \eqref{eq:2-SW} differs by $O_{\abs X,\kappa}(Jr)$ from the minimum of
\begin{equation}\label{eq:2-replaced}
UD+tT_{\mathrm{out}}+Z_{\mathrm{loc}}-4J\sum_{ij\in X}P_{ij}.
\end{equation}
To see both inequalities, compare the two operators in the rotated ground state of the original operator and in a minimizing state of \eqref{eq:2-replaced}. In the first, the local defect norms are $O_{\abs X}(r)$ by \eqref{eq:2-defect} at zero temperature, and $\norm{e^{rS_*}-I}\leq r\norm{S_*}$. In the second, the same deletion argument gives $Up_i/2\leq48t\sqrt{p_i}+48J$, since each added projection has bounded norm and the degree is at most six. In both states the probability of any defect in the finite support is $O_{\abs X}(r^2)$. The term $tT_{X,0}$ therefore costs $O_{\abs X}(tr^2)$, using that it vanishes on both sides of the all-singles subspace, and the error in replacing the coefficient of $J$ by its compression costs $O_{\abs X}(Jr)$ by the Cauchy--Schwarz inequality. This argument uses only a local defect estimate.

We apply \eqref{eq:2-replaced} to the set $X$ of all edges incident to $W$, with $Z_{\mathrm{loc}}=-V-B_W$ or $Z_{\mathrm{loc}}=-V-B_W-F$. Then $\abs X\leq6\abs W\leq1344T^2$, and $\kappa$ is bounded in terms of $T$ and $M$, independently of $V$. Before the singlet projections are added, the operator is a sum of an interior operator, a wall operator and an exterior operator. The wall operator alone has the unique product ground state with $\eps_iS^1_i=\tfrac12$ on $W$, with gap at least $JT^{10}$. The projection sum with its coefficient has norm at most $D_*=5376JT^2$, and $JT^{10}\geq4D_*$ for $T\geq4$. Compress \eqref{eq:2-replaced} to the product state on $W$, and let $e_*$ be the minimum of the compression. By comparison with the operator before the projections were added, the block orthogonal to the product state on $W$ is bounded below by $e_*+JT^{10}-2D_*$, while the off-diagonal block has norm at most $D_*$. Completing the square, the minimum differs from $e_*$ by at most $2D_*^2/(JT^{10})=O(JT^{-6})$.

After the compression the interior and exterior operators act on separate sets of modes, because every modified edge has at most one endpoint off the wall. For example, for $j\in W$ and $i\notin W$ the singlet projection compresses to $(1-d_i)/4-\eps_jS^1_i/2$. These are even fermion operators, so they factor in the ordered tensor representation. The exterior minimum and the scalar wall energy cancel in the difference of pressures with and without $F$. The interior operator is identical on the original torus and on the Hubbard torus of side $12T$ with $V=0$ and the same wall. Thus the two responses with the wall differ by at most $C_{T,M}Jr+CJT^{-6}$, and \eqref{eq:2-wall}, applied on both tori, removes the wall.

Finally apply \eqref{eq:2-replaced} on the torus of side $12T$ to all of its hopping. With no hopping left, the occupation pattern is conserved and the minimizing sector has all sites singly occupied: filling a defect with a single spin of nonpositive Zeeman energy removes $U/2$ and adds only nonpositive singlet terms. The resulting Hamiltonian without the test field is
\[
H_s=4J\sum_{\langle ij\rangle}\bigl(S_i\cdot S_j-\tfrac14\bigr).
\]
Writing $P_s(F)=-\min\spec(H_s-F)$ on this spin torus, we have proved
\begin{equation}\label{eq:2-compare}
\abs{\Delta_F(V)-P_s(F)+P_s(0)}\ \leq\ C_MJT\log^2T+C_{T,M}Jr .
\end{equation}
The remainders come from bounded neighbourhoods and are uniform in the volume of the original torus; they may depend on $T$.

\subsection{Gaussian domination on the reference torus}

We include the argument to fix the normalization. For a real function $u$ on the sites of the spin torus, replace each bond term of $H_s$ by
\[
2J\,\bigl\lvert\eps_iS_i-\eps_jS_j-(u_i-u_j)e_3\bigr\rvert^2-4J,
\]
where the square is the sum of the squares of the three components; at $u=0$ this is $4J(S_i\cdot S_j-\tfrac14)$, since $\eps_i\eps_j=-1$. Denote the resulting Hamiltonian by $H_s(u)$.

\begin{lemma}\label{lem:GD}
$\min\spec H_s(u)\geq\min\spec H_s(0)$ for every real $u$.
\end{lemma}

\begin{proof}
Cut the even spin torus by a pair of opposite bond-reflection planes orthogonal to a coordinate direction. The reflection exchanges the sublattices; compose it with spin time reversal, the antiunitary map sending every spin component to its negative. The three components of $\eps_iS_i-u_ie_3$ on one side are then mapped to the corresponding components on the other side, with the reflected values of $u$. Identify the two halves antiunitarily in this way. Put all internal bonds, and the two one-sided squares of each crossing bond, into the two half Hamiltonians, sharing the scalar constants equally. The remaining crossing terms have the form $-4J\sum_jA_j\otimes B_j$, where $j$ runs over crossing bonds and components and $A_j,B_j$ are the shifted components with their half values. Expanding the trace exponential in the crossing terms, the term of order $m$ is a sum and ordered time integral, with the positive factor $(4J)^m$, of a half trace with $m$ insertions between free half propagators, times the complex conjugate of the other half trace with the same labels and times. The series converges absolutely in finite dimension, and the Cauchy--Schwarz inequality gives
\[
\bigl(\Tr e^{-\beta H_s(u)}\bigr)^2\leq\Tr e^{-\beta H_s(u_L)}\,\Tr e^{-\beta H_s(u_R)},
\]
where $u_L$ and $u_R$ extend the left and right halves of $u$ by reflection.

A maximizer of $\Tr e^{-\beta H_s(u)}$ exists modulo constants, since the positive quadratic scalar contained in $H_s(u)$ dominates the linear operator part when $\mathcal E(u)$ is large. Among the maximizers choose one minimizing $\mathcal E(u)$. Both reflected fields are maximizers, and the average of their Dirichlet energies is the original energy minus the sum of the squared differences across the crossing bonds. Since every bond can be cut in this way, all differences vanish, so $u$ is constant and the maximum is attained at $u=0$. Letting $\beta\to\infty$ proves the lemma.
\end{proof}

Let $-\Delta$ be the unit-weight graph Laplacian of the spin torus and choose $u=(-\Delta)^+h/4$, with $h$ extended by zero. Since $h$ has zero sum on each subcube, $4(-\Delta)u=h$. Expanding the squares in $H_s(u)$ gives $H_s(u)=H_s-F+\frac J8(h,(-\Delta)^+h)$, and Lemma~\ref{lem:GD} yields
\begin{equation}\label{eq:2-GD}
P_s(F)-P_s(0)\ \leq\ \frac J8\,(h,(-\Delta)^+h)\ \leq\ J\sum_Q\ell_Q^2\sum_{i\in Q}h_i^2 .
\end{equation}
For the last inequality pair $h$ with a real test function $v$ and subtract from $v$ its mean on each subcube. On a line of $\ell$ sites the sum of the squared deviations from the mean is at most $\ell^2$ times the sum of the squared first differences, by telescoping and the Cauchy--Schwarz inequality. Applying this successively in the three coordinate directions gives the same inequality on a cube, by orthogonality of the successive averaging differences and the contraction property of averages. The Cauchy--Schwarz inequality over the disjoint subcubes then gives $(h,v)^2\leq\bigl(\sum_Q\ell_Q^2\sum_{i\in Q}h_i^2\bigr)\mathcal E(v)$, and with $v=(-\Delta)^+h$ this is the claim.

\subsection{Proof of Theorem~\ref{thm:source}}

Choose a centre in each cube of side $T$ as above. Colour the cubes, in any order, so that the cube of radius $3T+3$ about each centre avoids all earlier cubes of the same colour. At most $m=2000$ colours are needed: any earlier cube meeting this radius lies in the cube of radius $5T$ about the centre, the original cubes are disjoint, and $(10T+1)^3/T^3<2000$ for $T\geq4$.

Within one colour insert the tests one cube at a time, each multiplied by $m$. All previously inserted tests together form an admissible background $V$ in \eqref{eq:2-compare}, because they vanish within radius $3T+3$ of the current centre. The pressure increments therefore telescope, with one copy of the error for each cube irrespective of how many have already been inserted. Writing $F_{\mathrm{col}}$ for the sum of the original tests of a colour and $k_{\mathrm{col}}$ for its number of cubes, \eqref{eq:2-compare} and \eqref{eq:2-GD} give
\[
P(mF_{\mathrm{col}})-P(0)\ \leq\ m^2J\sum_{Q\text{ in colour}}\ell_Q^2\sum_{i\in Q}h_i^2+C_{mM}JTk_{\mathrm{col}}\log^2T+C_{T,mM}Jrk_{\mathrm{col}}.
\]
Equivalently, $H-E$ is bounded below by $mF_{\mathrm{col}}$ minus the right-hand side, as a form on $\mathcal F$. Averaging these inequalities over the $m$ colours, allowing empty colours, and restricting to the half-filled space gives \eqref{eq:2-source} with $C=m$. The range of integers $T\leq B$ is finite, so the largest of the constants $C_{T,mM}$ and a common small radius $r_{B,M}$ for $r$ can be chosen independently of $k$ and $L$. \qed

%% file: figs/fig_wall.tex
\begin{tikzpicture}[scale=0.42, font=\small]
\fill[gray!15] (-6.3,-6.3) rectangle (6.3,6.3);
\fill[white] (-5.7,-5.7) rectangle (5.7,5.7);
\draw[thick] (-6.3,-6.3) rectangle (6.3,6.3);
\draw[thick] (-5.7,-5.7) rectangle (5.7,5.7);
\draw[dashed] (-7,-7) rectangle (7,7);
\fill[gray!35] (-2,-2) rectangle (2,2);
\draw[thick] (-2,-2) rectangle (2,2);
\node at (0,0.5) {$D_T$};
\node at (0,-0.6) {$F,\ A$};
\node at (0,4.2) {$V=0$};
\node[anchor=west] at (7.6,0) {$W$, field $B_W$};
\draw[-{Stealth[length=1.6mm]}] (7.55,0) -- (6.05,0);
\draw[{Stealth[length=1.6mm]}-{Stealth[length=1.6mm]}] (0,-2.6) -- node[below]{$T$} (2,-2.6);
\draw[{Stealth[length=1.6mm]}-{Stealth[length=1.6mm]}] (0,-4.4) -- node[below]{$3T$} (6,-4.4);
\node[anchor=south west, font=\footnotesize] at (-7,7.05) {radius $3T+3$};
\begin{scope}[shift={(15.2,-2.5)}, xscale=0.75, yscale=3.2]
\draw[->] (0,0) -- (7.6,0) node[right]{$\abs{i}_\infty$};
\draw[->] (0,0) -- (0,1.4) node[above]{$g$};
\draw[very thick] (0,1) -- (2,1) -- (6,0) -- (7.2,0);
\draw (2,0.04) -- (2,-0.04) node[below]{$T$};
\draw (6,0.04) -- (6,-0.04) node[below]{$3T$};
\node[left] at (0,1) {$1$};
\node[left] at (0,0) {$0$};
\end{scope}
\end{tikzpicture}

%% file: sec3_seed.tex
\section{A simultaneous estimate at finitely many scales}\label{sec:seed}

\subsection{The measurement}\label{sec:measurement}

Throughout the rest of the paper the probability law of the measured spins is the one induced by the ground state $\psiU$. At each site $x$ choose an axis $a_x\in S^2$ uniformly at random and measure $a_x\cdot S_x$ on the singly occupied subspace at $x$; on its complement (empty or doubly occupied site) record either sign of $\tfrac12$ with probability $\tfrac12$. All auxiliary choices are independent. Write $\xi_x\in\{\pm\tfrac12\}$ for the recorded value and put
\[
m_x=3\eps_x\,a_x\,\xi_x,\qquad m_B=\abs B^{-1}\sum_{x\in B}m_x .
\]
Then $\abs{m_x}=3/2$, and the first moment of the measurement at $x$ is the operator $\eps_xS_x$: for every state, $\E[m_x]=\eps_x\langle S_x\rangle$, because $\int a\,(a\cdot v)\,\dd\sigma(a)=v/3$ for the uniform probability $\sigma$ on $S^2$. Products of components at distinct sites have the corresponding operator moments.

Fix a smooth function $\phi\geq0$ on $\R^3$ supported in the closed unit cube of the maximum norm, positive in its interior, and of integral one. For $s>0$ and $y\in\R^3$ put
\[
w_{s,y}(x)=\frac{s^{-3}\phi((x-y)/s)}{\sum_zs^{-3}\phi((z-y)/s)},\qquad u_s(y)=\sum_xw_{s,y}(x)\,m_x .
\]
Here and below we use periodic lifts: sums run over the lifted lattice $\Z^3$, each measurement being repeated periodically, so that local averages include all images within range. In particular $\abs{u_s(y)}\leq3/2$.

\begin{theorem}\label{thm:seed}
Fix constants $C_*\geq1$ and $\rho>0$. There are $c_0,c>0$ and $T_0<\infty$ with the following property, and one may take $c_0=0.07$. For any fixed $T\geq T_0$, let $r>0$ be sufficiently small depending on $T$, and let $L$ be even and sufficiently large compared with $T$. Let $k$ disjoint cubes of side $T$ be given. Consider $m$ disjoint cubes of a common side $\ell$ with centres in the concentric $C_*T$-enlargements of the given cubes, where
\[
(\log T)^{0.95}\leq\ell\leq T^{1/2},\qquad m\geq\rho\,k\,(T/\ell)^{1.03}.
\]
For a centre $z$ let $D_z$ be the set of pairs $(s,y)$ with $\ell/4\leq s\leq\ell$ and $\abs{y-z}_\infty\leq30\ell$, and call the cube centred at $z$ good if
\[
\inf_{D_z}\abs{u_s(y)}\geq c_0\qquad\text{and}\qquad\sup_{(s,y),(s',y')\in D_z}\abs{u_s(y)-u_{s'}(y')}\leq(\log\ell)^{-30}.
\]
Then
\[
\Prob(\text{all the specified cubes fail to be good})\leq\exp(-cm\ell^{1.2}).
\]
The constants may depend on $C_*$, $\rho$ and $\phi$. The choice of $r$ is uniform in $L$, $k$, $m$, the positions of the cubes, and $\ell$ in the indicated range.
\end{theorem}

\subsection{Local energy and a finite-wavelength spin estimate}

We use $d_i=(n_i-1)^2$ and the charge term $U\sum_id_i/2$ on the full Fock space; it agrees with $UD$ at half filling, and the minimum over the full space is $E_U$ by Lemma~\ref{lem:fockmin}.

\begin{lemma}\label{lem:local}
For every set $V$ of sites,
\begin{equation}\label{eq:3-local}
\GU\ \geq\ \frac U4\sum_{i\in V}d_i-CJ\abs V .
\end{equation}
For a partition of the torus into pieces $P$ with $\mathcal A$ crossing edges,
\begin{equation}\label{eq:3-partition}
\sum_P\langle H_P-E_P\rangle\ \leq\ 2\langle\GU\rangle+CJ\mathcal A,
\end{equation}
where $H_P$ is the Hubbard Hamiltonian of $P$ with open boundary conditions and $E_P$ its minimum on the full Fock space of $P$.
\end{lemma}

\begin{proof}
Remove all hopping incident to $V$. The resulting operator has minimum at least $E_U$: filling the sites of $V$ with single spins does not raise the energy. Each removed term has zero compression to single occupancy at either of its endpoints, so in any state its expectation is at most $Ct\sqrt{\langle d_i\rangle}$ at an endpoint $i\in V$. Young's inequality $Ct\sqrt{\langle d_i\rangle}\leq\frac U4\langle d_i\rangle+C^2J$ and the bounded degree give \eqref{eq:3-local}. For \eqref{eq:3-partition}, note that $E_U\leq\sum_PE_P$ by product trial states of fixed particle numbers, and that the expectation of the crossing hopping is at most $Ct\bigl(\mathcal A\sum_i\langle d_i\rangle\bigr)^{1/2}$, the sum running over the endpoints of crossing edges; \eqref{eq:3-local} bounds this by $\langle\GU\rangle+CJ\mathcal A$.
\end{proof}

On a cube $Q$ of even side $S$ and for $B\subset Q$ put
\[
M_B=\abs B^{-1}\sum_{x\in B}\eps_xS_x,\qquad A_B=M_B\cdot M_B .
\]
Let $H_0=\sum_{\langle ij\rangle}S_i\cdot S_j$ be the unit-exchange Heisenberg Hamiltonian on the periodic cube of side $S$, and $E_{0,S}$ its ground energy.

\begin{lemma}\label{lem:reset}
For every state on $Q$ there is a spin state $\sigma$ on the periodic cube of side $S$ such that
\begin{align}
\frac{\langle H_0\rangle_\sigma-E_{0,S}}{S^3}&\leq C\Bigl(\frac{\langle H_Q-E_Q\rangle}{JS^3}+r+S^{-1}\Bigr),\label{eq:3-energy}\\
\abs{\langle A_B\rangle_\sigma-\langle A_B\rangle}&\leq Cr+C\abs B^{-1}\sum_{i\in B}\langle d_i\rangle_{\mathrm{rot}},\qquad
S^{-3}\sum_{i\in Q}\langle d_i\rangle_{\mathrm{rot}}\leq Cr^2\Bigl(1+\frac{\langle H_Q-E_Q\rangle}{JS^3}\Bigr),\label{eq:3-reset}
\end{align}
where $\langle\cdot\rangle_{\mathrm{rot}}$ is the expectation in the rotated state defined in the proof.
\end{lemma}

\begin{proof}
Divide $H_Q$ by $U$; its charge operator is $D_Q=\sum_{i\in Q}d_i/2$ and its dimensionless hopping is denoted $K$. Decompose the bonds of $K$ according to their change of $D_Q$, $K=K_{-1}+K_0+K_1$, and conjugate by $\exp(r(K_1-K_{-1}))$. The first-order term becomes $rK_0$. At second order, keep the part commuting with $D_Q$ and remove the parts $B_j$ of charge change $j\neq0$ by a second conjugation with generator $r^2\sum_{j\neq0}B_j/j$. The result is
\[
D_Q+rK_0+r^2H_2+O(r^3S^3),\qquad H_2=[K_1,K_{-1}],
\]
with the remainder in operator norm; Taylor expansion with integral remainders through the displayed orders suffices, since every nested commutator of fixed order is a sum of $O(S^3)$ terms with bounded coefficients and overlapping finite supports. In the single-occupancy compression $K_0$ vanishes and $H_2$ equals $4\sum_{\langle ij\rangle\subset Q}(S_i\cdot S_j-\tfrac14)$: the second hop must undo the defects created by the first on the same edge, and the squared hopping on that edge is four times the singlet projection.

In the rotated state, measure the pattern of defects and replace each defect by a maximally mixed spin. Each retained interaction commutes with the defect count on its own support, so the comparison with its spin compression costs at most a constant times the probability of a defect on that support. The total error in the two interaction terms is at most $C(r+r^2)\langle D_Q\rangle_{\mathrm{rot}}$ and is absorbed by the charge term when $r$ is small. Using the inverse rotation of a spin ground state as the reverse trial state, and allowing an energy $O(S^2)$ in unit exchange for closing the boundary, we obtain \eqref{eq:3-energy} and the charge estimate in \eqref{eq:3-reset}. The change of $A_B$ under the rotations is $O(r)$, by summing the commutator bounds for each normalized pair, and the reset changes only pairs touching a defect. This proves the remaining assertion.
\end{proof}

The following consequence is the estimate at a single finite wavelength. Here and below, sums over the cells of a tiling count each cell once.

\begin{proposition}\label{prop:finitewave}
There are absolute constants $c_1,c_2>0$, and one may take $c_2=0.010$, such that the following holds. Let $Q$ be tiled by cubes $B$ of side $b$ dividing $S$, with $S$ large and $b\leq c_1\sqrt S$. Then
\begin{equation}\label{eq:3-finitewave}
\frac{\langle H_Q-E_Q\rangle}{JS^3}+r+S^{-1}\leq c_1b^{-2}\quad\Longrightarrow\quad\frac{b^3}{S^3}\sum_{B\subset Q}\langle A_B\rangle\geq c_2 .
\end{equation}
\end{proposition}

We give the spin estimate behind \eqref{eq:3-finitewave} in full, because the input state need not be a ground state, so that the usual infrared bounds do not apply to it directly.

\begin{proof}
By Lemma~\ref{lem:reset} it suffices to prove the corresponding statement for a spin state $\sigma$ on the periodic cube with small energy excess per site, up to the reset losses in \eqref{eq:3-reset}. Symmetrize $\sigma$ under translations, cubic symmetries and spin rotations; this does not change the mean of $\langle A_B\rangle$ over translates of a cube of given side. Put
\begin{gather*}
\delta=\frac{\langle H_0\rangle-E_{0,S}}{S^3},\qquad e=-\frac{\langle H_0\rangle}{S^3},\\
\gamma_q=\frac13\sum_{i=1}^3\cos q_i,\qquad \lambda_q=6(1-\gamma_q),\qquad X_q=S^{-3/2}\sum_x\eps_xe^{\ii q\cdot x}S^3_x,
\end{gather*}
for $q$ in the dual lattice of the periodic cube, and write $C_q=\langle X_q^*X_q\rangle$ and $d_q=\langle[X_q^*,[H_0,X_q]]\rangle$. A direct computation gives $d_q=\tfrac{4e}{3}(1+\gamma_q)$: summing the squared differences of the coefficients of $X_q$ across bonds against the mean transverse bond correlation, which equals $-2e/9$ by symmetry. Only small $\delta$ matters, and then $e\geq\tfrac34-\delta>0$ by the alternating product trial state.

\emph{A noisy measurement.} We use the unit-exchange version of Lemma~\ref{lem:GD} on the even periodic cube; for a zero-sum staggered source it gives an energy bound with inverse-Laplacian coefficient $\tfrac12$. Measure the commuting real orthonormal Fourier coordinates of the staggered third spin components with independent Gaussian noise of variances $v_q>0$, equal on each sine and cosine pair, using the positive square roots of the Gaussian likelihoods as measurement operators. Applying Gaussian domination to each posterior state and optimizing over the sources shows that the energy of a posterior state is at least that of the ground state minus half the squared gradient norm of its posterior mean. By linear regression the expected square of a posterior coordinate mean is at least $C_q^2/(C_q+v_q)$. On the other hand, a spin-exchange matrix element on any bond is multiplied by $\exp(-\sum_q\abs{\Delta X_q}^2/(8v_q))$, where $\Delta X_q$ is the change of the coordinate across that exchange; both exchange directions carry the same factor. Since the transverse bond correlations have the sign given above, $1-e^{-a}\leq a$ bounds the resulting increase of the energy by $\sum_qd_q/(8v_q)$. Consequently
\[
\sum_q\frac{\lambda_qC_q^2}{2(C_q+v_q)}\ \leq\ \delta S^3+\sum_q\frac{d_q}{8v_q}.
\]
Optimizing separately in each $v_q$ (the optimum is $v_q=I_qC_q/(C_q-I_q)$ when $C_q>I_q$, and otherwise one lets $v_q\to\infty$), and omitting the terms with $C_q=0$, we obtain
\begin{equation}\label{eq:3-avIR}
\sum_{q\neq0}\lambda_q\,\frac{(C_q-I_q)_+^2}{C_q}\ \leq\ 2\delta S^3,\qquad I_q=\sqrt{\frac e{18}}\sqrt{\frac{1+\gamma_q}{1-\gamma_q}},
\end{equation}
where we used $d_q/\lambda_q=4I_q^2$.

\emph{Sum rules.} The site and bond sum rules give $S^{-3}\sum_q(\gamma_q+\tfrac14)C_q=e/9+1/16$. For all sufficiently large $S$,
\begin{equation}\label{eq:3-integral}
S^{-3}\sum_{q\neq0}\bigl(\gamma_q+\tfrac14\bigr)_+\sqrt{\frac{1+\gamma_q}{1-\gamma_q}}<0.69 .
\end{equation}
To verify this, bound the normalized integral over $[0,\pi]^3$ by an upper sum on a grid of $24^3$ cells, treating the cell at the origin separately. The integrand is decreasing in each coordinate on $[0,\pi]$, so the left corners give an upper sum. The contribution of the cell at the origin is at most $3\sqrt3\,(5/4)/(2\cdot24^2)$, by $1-\cos t\geq2t^2/\pi^2$ and integration of $1/\abs q_\infty$. For the remaining cells, put $c_j=\sum_{a=0}^6(-1)^a(314159j/2400000)^{2a}/(2a)!$ for $0\leq j<24$, which are upper bounds for $\cos(\pi j/24)$ by the alternating Taylor remainder and $3.14159<\pi$; for every triple $(i,j,k)\neq(0,0,0)$ let $g=(c_i+c_j+c_k)/3$ and sum
\[
\bigl(g+\tfrac14\bigr)_+\,10^{-4}\Bigl(1+\bigl\lfloor\sqrt{10^8(1+g)/(1-g)}\bigr\rfloor\Bigr).
\]
Divided by $24^3$ this sum is less than $0.665$, a finite rational computation. The discrete averages converge to the integral, by omitting a neighbourhood of zero and using the integrable bound $C/\abs q_\infty$ there together with a count of lattice shells. (The integral itself is close to $0.575$.)

\emph{Low frequencies.} For $e\geq3/4$ the function $e/9+1/16-0.69\sqrt{e/18}$ is increasing and exceeds $0.0049$ at $e=3/4$; it stays above $0.0048$ for small $\delta$ and $e\geq3/4-\delta$. Write $C_q\leq I_q+(C_q-I_q)_+$. On the set $\lambda_q\geq w^2$ the Cauchy--Schwarz inequality and \eqref{eq:3-avIR} bound the normalized contribution of the excess $(C_q-I_q)_+$ by $C\sqrt\delta/w$, since $S^{-3}\sum_qC_q=1/4$. Combining with \eqref{eq:3-integral} and the sum rule, when $\delta\leq c'w^2$ for a sufficiently small $c'$ and $0<w\leq1$,
\[
3S^{-3}\sum_{\lambda_q<w^2}C_q\ \geq\ \frac{0.0048-0.0001}{1.25}\ >\ 0.0112,
\]
where $\gamma_q+\tfrac14\leq1.25$ and $0.0001$ bounds the excess at high frequency, and the factor $3$ accounts for the three spin components by isotropy.

\emph{Block averages.} Take $w=\alpha/h_0$ with a sufficiently small fixed $\alpha>0$. On the ball $\lambda_q<w^2$ the normalized Fourier transform of the indicator of a cube of side $h_0$ has squared modulus at least $0.99$, by $\abs{e^{\ii q\cdot x}-1}\leq\abs q\abs x$ and $\abs q\leq(\pi/2)\sqrt{\lambda_q}$ in the principal zone. By Parseval's identity and spin isotropy, the average of $\langle A_{B'}\rangle$ over all translates $B'$ of a cube of side $h_0$ is at least $0.011$.

Take $h_0=C_0b$ with a sufficiently large fixed integer $C_0$. Each translated window consists of complete cells of side $b$ together with a strip of relative volume $O(1/C_0)$, which contributes $O(1/C_0)$ in the root mean square norm of the vector average. By convexity of the squared norm, the squared contribution of the complete cells is at most $\sum_{B\subset B'}(b/h_0)^3\langle A_B\rangle$, and each cell lies in at most $h_0^3$ windows. Averaging over the windows gives the bound for the fixed tiling: the root mean square lower bound after the strip loss is $\sqrt{0.011}-O(1/C_0)$. Choose $C_0$ so that its square exceeds $0.0105$, and then choose $c_1$ so that the energy hypothesis in \eqref{eq:3-finitewave} ensures $\delta\leq c'\alpha^2/(C_0b)^2$ and the averaged reset loss from \eqref{eq:3-reset} is below $0.0005$. This gives \eqref{eq:3-finitewave} with $c_2=0.010$.
\end{proof}

\subsection{Two simultaneous concentration estimates}

\emph{Lengths.} Let $\mathcal Q$ be a family of $M$ disjoint cubes of dyadic side $S$ with union $V$. Tile each cube by cells $B$ of dyadic side $b$ comparable to $\kappa\sqrt S$, with a sufficiently small fixed $\kappa>0$, and put $Z=\sum_Bb^3A_B$, the sum running over all these cells. For $u\geq0$ let $\psi_u=e^{-uZ/2}\psiU/\norm{e^{-uZ/2}\psiU}$. Since $\GU\psiU=0$, the ground equation applied on both sides gives
\begin{equation}\label{eq:3-tilt}
\langle\GU\rangle_u=\bigl\langle H_U-\cosh\bigl(\tfrac u2\ad_Z\bigr)H_U\bigr\rangle_u,\qquad \ad_ZH=[Z,H].
\end{equation}
The charge term commutes with $Z$. The two-site spin decomposition of $Z$ has a bounded sum of norms per site, because each pair in a cell carries the weight $b^{-3}$. Starting from one hopping bond and summing over chains of successively overlapping interactions, the $n$th nested commutator is bounded by $tC^{n+1}(n+1)!$, and the support of each term grows by at most one site per commutator. Hence the correction in \eqref{eq:3-tilt} is at most $Ctu^2$ per touched hopping bond for small $u$. It still changes the charge parity at both endpoints of the bond, since $Z$ commutes with all local number operators. Choosing an endpoint in $V$ and using \eqref{eq:3-local}, we obtain for $x=\langle\GU\rangle_u/(J\abs V)$ the inequality $x\leq Cu^2\sqrt{1+x}$, and hence $x\leq C'u^2$.

Separating the cubes from each other and from their exterior cuts at most $CMS^2$ edges, so by \eqref{eq:3-partition} the mean of their individual normalized excesses is at most $C(u^2+S^{-1})$. For $0\leq u\leq c/b$ and $r\leq c/b^2$, choosing first $\kappa$ and then $c$ small, Markov's inequality applied to the nonnegative excesses shows that at least $95\%$ of the cubes satisfy the hypothesis of Proposition~\ref{prop:finitewave}. Hence $\langle Z\rangle_u\geq0.0095\abs V$. Integrating $-\partial_u\log\langle e^{-uZ}\rangle=\langle Z\rangle_u$ from $0$ to $c/b$ gives
\[
\Prob_{\mathrm{spectral}}\bigl(Z\leq0.009\abs V\bigr)\leq e^{-c\abs V/b},
\]
where $\Prob_{\mathrm{spectral}}$ is the spectral measure of $Z$ in the state $\psiU$.

We transfer this to the measured vectors. There are constants $a_0,\theta_0>0$ such that
\begin{equation}\label{eq:3-length}
\Prob\Bigl(\#\{B:\abs{m_B}\geq a_0\}<\theta_0\abs V/b^3\Bigr)\leq e^{-c\abs V/b}+e^{-c\abs Vb^{-3}\log b}.
\end{equation}
Let $E_B$ be the measurement effect of the event $\abs{m_B}^2\leq a$ with $a=0.0064$. It commutes with $A_B$. Indeed, $E_B$ is diagonal in the local charge patterns; within each pattern it is invariant under permutations of the single spins on either sublattice and under joint spin rotations. It therefore commutes with the squares of the two sublattice total spins and of the total spin, which determine $b^6A_B=2S_{\mathrm{even}}^2+2S_{\mathrm{odd}}^2-S_{\mathrm{total}}^2$, the sublattice spin squares being linear combinations of the identity and transpositions. The first two operator moments of $\abs{m_B}^2$ differ from $A_B$ and $A_B^2$ by $O(b^{-3})$ in norm, since only terms with repeated sites can disagree, including the random outcomes on defects. In any eigenvector of $A_B$ with eigenvalue $\lambda\geq0.008$, the mean of $(\abs{m_B}^2-\lambda)^2$ is therefore $O(b^{-3})$, and the probability of the event of $E_B$ is at most $C_ab^{-3}$. Diagonalize $A_B$ and $E_B$ simultaneously on every cell. The joint law of the binary outcomes of the $E_B$ is then a mixture of independent trials given the diagonal labels. Since $0\leq A_B\leq3/4$, on the event $Z\geq0.009\abs V$ a fixed positive fraction of the cells have eigenvalue at least $0.008$. A binomial bound on these cells proves \eqref{eq:3-length} with $a_0=\sqrt a=0.08$ and $\theta_0$ small.

\emph{Directions.} We next control selected directional increments within the $S$-cubes. Assume that the $S$-cubes lie in $k$ boxes of radius $R$ with $R\asymp T$, whose enlargements of radius $3R+3$ are mutually disjoint. Take $n$ disjoint parent cells $P$ of side $2j$ inside these cubes. For each parent specify a child $B\subset P$ of side $j$ and a sign $\eta_P\in\{-1,1\}$, and define weights $g_x$ and an operator $Y$ by
\[
\sum_xg_xv_x=\sum_P\eta_P\Bigl(j^{-3}\sum_{x\in B}v_x-(2j)^{-3}\sum_{x\in P}v_x\Bigr),\qquad Y=\sum_xg_x\eps_xS^3_x .
\]
Then $\sum_P\sum_{x\in P}g_x^2\leq Cnj^{-3}$, $\max\abs{g_x}\leq Cj^{-3}$, and $g$ has zero sum on each parent. For $0<a\leq1$, provided
\begin{equation}\label{eq:3-cond}
nja^2\ \geq\ CkT(\log T)^2,
\end{equation}
we claim that for each coordinate $\alpha$
\begin{equation}\label{eq:3-dir}
\Prob\Bigl(\sum_xg_xm^\alpha_x\geq na\Bigr)\leq2\exp(-cnj^2a^2).
\end{equation}
By spin symmetry we may take $\alpha=3$. For $h=c_4ja$ the field $hg_x$ is uniformly bounded and has zero sum on each parent. Theorem~\ref{thm:source}, applied to the enclosing boxes of side $2R+1$ with the parents as subcubes, gives
\begin{equation}\label{eq:3-applied}
\frac{\GU}J\ \geq\ hY-Cnh^2/j-CkT(\log T)^2,
\end{equation}
where we used $(2j)^2\sum_xg_x^2\leq Cn/j$, and the remainder depending on $r$ in \eqref{eq:2-source} is absorbed by choosing $r$ small depending on $T$. Now tilt the ground state once by the full sum: $\varphi=e^{uY/2}\psiU/\norm{e^{uY/2}\psiU}$ with $u=c_5j^2a$. For each hopping term the change of $Y$ is at most $Cj^{-3}$, so the even conjugation in \eqref{eq:3-tilt}, now with $Y$ in place of $Z$, changes that term by at most $Ctu^2j^{-6}$ in norm for small fixed $c_5$. This correction has zero single-occupancy compression at either endpoint, and \eqref{eq:3-local} applied to the union of the parents gives $\langle\GU\rangle_\varphi/J\leq Cnu^2/j^3$.

Suppose that $\Prob_{\mathrm{spectral}}(Y\geq na/2)>\exp(-una/4)$. Then $\log\langle e^{uY}\rangle>una/4$, and convexity gives $\langle Y\rangle_\varphi>na/4$. Inserting this into \eqref{eq:3-applied}, choosing first $c_4$ small and then the constant in \eqref{eq:3-cond} large, we get $\langle\GU\rangle_\varphi/J\geq cnja^2$, which contradicts the energy bound for $c_5$ small. Thus $\Prob_{\mathrm{spectral}}(Y\geq na/2)\leq\exp(-cnj^2a^2)$. The cost of the wall in Theorem~\ref{thm:source} was paid only once for the whole pattern of parents.

Finally, the marginal law of the third components of the measurements is diagonal in the basis of occupations and third spin components, by rotation invariance about the third axis. Conditional on a configuration in this basis, the recorded third components are independent, uniformly bounded, and have means $\eps_xS^3_x$ evaluated in the configuration. Hoeffding's inequality bounds the probability of a discrepancy of $na/2$ by $\exp(-cnj^3a^2)$. This proves \eqref{eq:3-dir}.

\subsection{Assembly of the seed event}

\begin{proof}[Proof of Theorem~\ref{thm:seed}]
Assign each specified centre to one of the $k$ enlarged $T$-cubes containing it. Choose nearby integer centres and a dyadic $S$ with $128\ell\leq S<256\ell$, and take around each specified centre a concentric lattice cube of side $S$, up to rounding; all smoothing supports in the statement lie in its interior. Around each $T$-cube take a box of integer radius $R=\lceil(C_*+10)T\rceil$, which contains all its assigned $S$-cubes when $T$ is large. Colour the $T$-cubes so that the boxes of radius $3R+3$ of each colour are disjoint, and colour the specified centres so that the $S$-cubes of each colour are disjoint. Both numbers of colours are bounded in terms of $C_*$, by volume packing of the original disjoint cubes. Keep a largest joint colour class, of size $M\geq cm$; it suffices to bound the probability of failure on this class. In the bounds above we may still use $k$ as an upper bound for the number of enclosing boxes.

Use the tiling of the previous subsection on every retained $S$-cube. At the dyadic levels $j=b,2b,\dots,S/2$ there are $N_j=M(S/j)^3$ children. Put $\tau=(\log\ell)^{-32}$. If more than $\tau N_j$ children have $\abs{m_B-m_P}>\tau$, then a common child position, coordinate and sign occur for at least $n=\lceil\tau N_j/48\rceil$ disjoint parents with signed increment at least $a=\tau/\sqrt3$. Uniformly in $j$,
\[
\frac{nja^2}{kT(\log T)^2}\ \geq\ c_\rho\,\frac{\tau^3}{(\log T)^2}\,(T/\ell)^{0.03}(\ell/j)^2\ \longrightarrow\ \infty,
\]
since $T/\ell\geq\sqrt T$ and $j\leq128\ell$; so \eqref{eq:3-cond} holds. For each level the number of choices is at most $\binom{N_j}{n}$, whose logarithm is at most $Cn\log(C/\tau)$; this is absorbed by $cnj^2a^2$ because $j\geq b\geq c\sqrt\ell$. Also $nj^2a^2\geq cM\ell^2\tau^3$. Summing \eqref{eq:3-dir} over the levels therefore costs at most $\exp(-cM\ell^2\tau^3)$ for large $\ell$.

On the complementary event, at each level the average increment over all children is at most $4\tau$, using $\abs{m_x}\leq3/2$. Telescoping along the ancestors of each fine cell and using that the cells of a level have equal volumes,
\[
\frac1M\sum_{Q\in\mathcal Q}D^{\mathrm{av}}_Q\leq C\tau\log\ell,\qquad D^{\mathrm{av}}_Q=\frac{b^3}{S^3}\sum_{B\subset Q}\abs{m_B-m_Q}.
\]
Outside the failure event in \eqref{eq:3-length}, a fixed positive fraction of the cubes $Q$ have at least a fraction $\theta_0/2$ of their cells with $\abs{m_B}\geq a_0$. By the averaged bound, at least one such $Q$ has $D^{\mathrm{av}}_Q\leq C'\tau\log\ell$, with $C'$ depending only on $\theta_0$. In this cube, averaging over the cells of magnitude at least $a_0=0.08$ gives $\abs{m_Q}\geq a_0-2D^{\mathrm{av}}_Q/\theta_0\geq0.075$ for large $\ell$. For every pair $(s,y)$ in the parameter set $D_z$ the discrete weights $w_{s,y}$ have supremum at most $C_\phi\ell^{-3}$ and first spatial differences at most $C_\phi\ell^{-4}$, because their normalizing denominators tend to one uniformly in the centre. Replacing the records by cell averages therefore costs at most $C_\phi b/\ell$, by subtracting the weight at one site of each cell. Consequently
\[
\sup_{D_z}\abs{u_s(y)-m_Q}\leq C_\phi\bigl(b/\ell+D^{\mathrm{av}}_Q\bigr)=o\bigl((\log\ell)^{-30}\bigr),
\]
and the specified cube centred in $Q$ is good with $c_0=0.07$.

The probabilities discarded in \eqref{eq:3-length} have exponents at least $cM\ell^{3/2}$, and $M\ell^2\tau^3\gg M\ell^{1.2}$. Since $M\geq cm$, the sum of these bounds and the bound for the directional failure give the assertion. All smallness requirements on $r$ concern only the fixed range of scales up to $CT$, so none of them depends on $k$ or $L$.
\end{proof}

%% file: sec4_currents.tex
\section{An extensive estimate for signed spin currents}\label{sec:currents}

In this section and the next we prove a form bound for sums of many signed spin currents in the Hubbard model at its original coupling. A signed spin current is an operator $\ii(\Sp_x\Sm_y-\Sp_y\Sm_x)$, multiplied by a real diagonal factor that depends on the spins of a polylogarithmic number of nearby sites. Theorem~\ref{thm:currents} below states that $h$ times the expectation of a sum of $M$ such terms is bounded by $\tau$ times the expectation of $\GU$, up to an error proportional to $M$ which is much smaller than $h$. Here $h=R^{-11/10}$ and $\tau$ is a time of order $1/U$ or $1/J$, slightly shortened by a factor $R^{-o(1)}$. The estimate does not depend on the volume or on the number of terms, and the currents may overlap in space with a polylogarithmic multiplicity.

The idea of the proof is as follows. After a particle-hole transformation of the down spins, the semigroup $e^{-u\GU}$ has a positive representation by paths: the interaction becomes a Poisson process of projections at each site, the hopping acts by conjugation, and every path transfer is a contraction in a suitable norm. A real bounded function of the records of the path in a small space-time region can be attached as a phase $e^{\ii\varphi}$, and phases of modulus one preserve the contraction bound. We interpolate between the evolution carrying such phases and the evolution with the Hermitian source $hQ/\tau$ added to the generator. The derivative in the interpolation parameter is a sum, over labels and time cells, of the difference between an insertion of the source term and an insertion of the corresponding phase function. Thus everything reduces to a local replacement estimate: in the presence of the full evolution and of every other source, a time-averaged insertion of one current can be replaced by multiplication with a bounded real function of the local records, with a small error. This estimate is formulated with a supremum over exposed records and extra insertions, see \eqref{eq:4-sup}, so that it can be applied inside an arbitrary environment.

The local replacement rests on the observation that spin currents are time derivatives of diagonal operators. For a nearest-neighbour bond, $[Z_j,[\GU/U,Z_i]]=-rK_{ij}$ with $Z_i=2S^3_i$, and nested commutators of hoppings along a path produce the current between its endpoints. A first commutator $[\GU,X]$ is the time derivative of $e^{u\GU}Xe^{-u\GU}$, and in the path representation diagonal operators $X$ are produced by sums over the Poisson rings. Inserting signed ring sums at several times near the target time, and extrapolating in the time separation by Chebyshev interpolation, yields the coincident-time word, hence the current, as an average of bounded record functions. When $r$ is not too small this is done on the time scale $s/U$ (Section~\ref{subsec:4-construction}). When $r$ is very small compared with every inverse power of $\log R$, negative powers of $r$ in the words would be too expensive, and the construction is carried out instead on the exchange time scale $s/J$ after a finite-order Schrieffer--Wolff rotation (Section~\ref{sec:exchange}).

\smallskip\noindent\emph{Statement.}
Recall from Section~\ref{sec:intro} that $r=t/U$ and $J=t^2/U$. Throughout Sections~\ref{sec:currents} and~\ref{sec:exchange} we write
\begin{equation}\label{eq:4-params}
L_1=\log R,\qquad L_2=\log L_1,\qquad b=\lfloor L_1/L_2^4\rfloor,\qquad h=R^{-11/10},\qquad \rho=\log(1/r).
\end{equation}
We use a single spin axis, denoted by $3$, with the associated operators $S^\pm_x$. For a diagonal operator $X$ in the occupation basis of this axis we write $\Herm X$ and $\operatorname{Im}X$ for the diagonal operators whose entries are the real and imaginary parts of those of $X$, and $\mathfrak r$ stands for either of these two operations.

\begin{theorem}\label{thm:currents}
Fix a constant $C_0$, a function $W_0(R)\geq1$ with $\log W_0(R)=o(\log R)$, and $A>0$. Consider the half-filled Hubbard Hamiltonian on an even cubic torus of side $L\geq4$, with real spin-independent nearest-neighbour hopping $-t$ and repulsion $U>0$. With the notation \eqref{eq:4-params}, define the time $\tau$ by
\[
\tau=s/U,\quad s=L_1^{-1/3}\qquad\text{if }\rho\leq L_2^3;\qquad\qquad
\tau=s/J,\quad s=\exp(-L_2^2)\qquad\text{if }\rho>L_2^3.
\]
Consider any finite family of $M$ labels $e$ with centres in the torus, at most $C_0L_1^{C_0}$ centres, counted with multiplicity, at any one site. For each $e$ let $T_e$ be a real linear combination or integral, of total absolute coefficient mass at most $W_0(R)$, of operators
\begin{equation}\label{eq:4-elem}
(\Sp_x\Sm_y-\Sp_y\Sm_x)\,\mathfrak r\Bigl(\prod_{i\in S}\bigl(a_iI+\ii c_iS^3_i\bigr)\Bigr),
\end{equation}
where $\mathfrak r\in\{\Herm,\operatorname{Im}\}$ may be chosen separately for each term, all the sites are within distance $C_0b$ of the centre of $e$, $x\neq y$, the set $S$ does not contain $x$ or $y$, $\abs S\leq C_0b^3$, and $a_i,c_i\in\R$ satisfy
\[
\abs{a_i\pm\ii c_i/2}\leq1,\qquad \abs{c_i}\leq C_0L_1^{9/8}/b^3.
\]
The parameters and sites may vary inside the integral. Put $Q_e=\ii T_e$ and $Q=\sum_eQ_e$. There are $R_0<\infty$, $r_0>0$ and a function $W_*(R)=\Ro$, depending only on $C_0$, $W_0$ and $A$, such that for $R\geq R_0$, $0<r\leq r_0$ and every unit vector $\psi$ in the half-filled space,
\begin{equation}\label{eq:4-main}
h\,\abs{\ip{\psi}{Q\psi}}\ \leq\ \tau\,\ip{\psi}{\GU\psi}+M\bigl(h^2W_*(R)+hR^{-A}\bigr).
\end{equation}
The bound does not depend on the number of labels or on the volume.
\end{theorem}

Each operator \eqref{eq:4-elem} is real and antisymmetric in the occupation basis: the first factor is, and the second is a real diagonal operator on sites different from $x,y$, hence commutes with it. Thus $T_e$ is real antisymmetric and $Q_e$ is Hermitian. At fixed $R$ and $L$ an integral as in the theorem may be replaced by a finite linear combination with the same bound on the total variation, by compactness of the set of allowed elementary operators and Carath\'eodory's theorem in the finite-dimensional space of operators; we use this freely.

\emph{Conventions for the proof.} In Sections~\ref{sec:currents} and~\ref{sec:exchange}, $\Ro$ denotes a positive quantity whose logarithm is $o(L_1)$ as $R\to\infty$, uniformly in all the other parameters in the ranges allowed by the theorem. A product of a fixed number of such quantities is again of this form, and we let the symbol change from line to line in this sense. A quantity is polylogarithmic if it is at most $CL_1^C$ for a fixed $C$. Constants $C,c$ depend only on $C_0$, $W_0$ and $A$, never on $M$, $L$, $r$ or the positions of the labels. Inside a local construction we may increase the accuracy exponent $A$ by a fixed amount.

\subsection{The two matrix legs and insertion costs}\label{subsec:4-legs}
Global spin rotations preserve the Hamiltonian, so we may work in the occupation basis of the chosen axis $3$. Let $\mathcal F$ be the full fermionic Fock space over $\Lam$, and let $T$, $K_{ij}$ and $D=\frac12\sum_i(n_i-1)^2$ be as in \eqref{eq:2-fock}. Put
\[
H_c=tT+UD,\qquad G=H_c-E_U,
\]
where $E_U$ is the ground energy of the half-filled problem. On the half-filled space $G$ coincides with $\GU$.

\emph{The matrix picture.} Apply the particle-hole transformation $c_{i\downarrow}\mapsto(-1)^{\abs i_1}c^\dagger_{i\downarrow}$ to the down spins. Since neighbouring sites carry opposite signs, the down-spin hopping is preserved. We realize $\mathcal F$ as the tensor product of two spinless Fock spaces, the up leg and the transformed down leg, with the Jordan--Wigner convention that the parity of the first leg multiplies the odd operators of the second. Identify the tensor product $\lvert u\rangle\otimes\lvert v\rangle$ of occupation basis vectors with the matrix unit $\lvert u\rangle\langle v\rvert$. In this way $\mathcal F$ becomes a space $\mathcal M$ of matrices with the Hilbert--Schmidt inner product. Let $n_i$ denote the spinless number operators and $K$ the real symmetric one-leg version of $T$, so that the physical hopping $tT$ acts by $\mathsf L_{tK}+\mathsf R_{tK}$; the down-spin hopping becomes right multiplication by $K^{\mathsf T}=K$. For operators $A$ on the one-leg space write $\mathsf L_AX=AX$ and $\mathsf R_AX=XA$. Put
\[
P_iX=n_iXn_i+(1-n_i)X(1-n_i).
\]
Then the two summands of $P_i$ are the physical projections onto single occupation with spin up and with spin down at $i$, which we denote $P_{i,+}$ and $P_{i,-}$; indeed after the transformation an up particle at $i$ with no down particle corresponds to $n_i=1$ in both legs, and so on. The operator $I-P_i$ is the physical projection onto the hole and doublon states at $i$, and $\frac12(n_i-1)^2$ takes the value $\frac12$ there and $0$ on single occupation. Consequently
\begin{equation}\label{eq:4-Gmatrix}
G=\mathsf L_{tK}+\mathsf R_{tK}-E_UI+\frac U2\sum_i(I-P_i),
\end{equation}
and in particular
\[
Z_i:=P_{i,+}-P_{i,-}=2S^3_i .
\]

\begin{lemma}\label{lem:4-Gpos}
$G\geq0$ on $\mathcal M$.
\end{lemma}

\begin{proof}
The particle numbers of the two legs are conserved, so $\mathcal M$ splits into rectangular sectors of matrices mapping a fixed particle number of the second leg to a fixed particle number of the first. Let $X$ lie in one sector and write $X=\sum_js_j\lvert u_j\rangle\langle v_j\rvert$ in a singular value expansion. Put $\abs{X}_L=(XX^\dagger)^{1/2}$ and $\abs X_R=(X^\dagger X)^{1/2}$; these are positive matrices in square sectors with the same Hilbert--Schmidt norm as $X$. The kinetic energy $\ip{X}{(\mathsf L_{tK}+\mathsf R_{tK})X}=\sum_js_j^2(\ip{u_j}{tKu_j}+\ip{v_j}{tKv_j})$ is the average of the kinetic energies of $\abs X_L$ and $\abs X_R$, since $\ip{\abs X_L}{(\mathsf L_{tK}+\mathsf R_{tK})\abs X_L}=2\sum_js_j^2\ip{u_j}{tKu_j}$ and similarly for $\abs X_R$. For the interaction, $(I-P_i)X=n_iX(1-n_i)+(1-n_i)Xn_i$, so that $\frac U2\ip{X}{(I-P_i)X}=\frac U2\hsnorm{n_iX-Xn_i}^2$, and expanding these commutator squares in the singular value basis shows that the interaction energy of $X$ minus the average of those of $\abs X_L$ and $\abs X_R$ equals
\[
\frac U2\sum_i\sum_{j,l}s_js_l\abs{\ip{u_j}{n_iu_l}-\ip{v_j}{n_iv_l}}^2\ \geq\ 0 .
\]
Hence $\ip{X}{GX}$ is at least the average of $\ip{\abs X_L}{G\abs X_L}$ and $\ip{\abs X_R}{G\abs X_R}$, each normalized by $\hsnorm X^2$. The square sectors containing $\abs X_L$ and $\abs X_R$ have equal particle numbers in the two legs, which is physical half filling, where $G=\GU\geq0$.
\end{proof}

The lemma also follows from Lemma~\ref{lem:fockmin}, which states that $H_c-E_U\geq0$ on all of $\mathcal F$; the argument above is recorded because the same splitting into two positive moduli underlies the norm estimates below.

\begin{figure}[t]\centering\input{figs/fig_records}\caption{The record representation. Sites are on the vertical axis and imaginary time runs horizontally. Each dot is a Poisson ring of rate $U/2$ at its site, carrying a branch $\pm$ that inserts the physical projection $P_{i,+}$ or $P_{i,-}$; between rings the path evolves by the hopping on both matrix legs. Dashed lines divide the time axis into cells of length $\tau$. For a label $e$ and an interior cell $j$, the record function $\varphi_{ej}$ depends only on the rings in the shaded cylinder: a ball of polylogarithmic radius about the centre of $e$, times the cells $j-1$, $j$, $j+1$. The local replacement estimate compares an insertion of $T_e$ at a time $\theta$ in cell $j$, averaged over $\theta$, with multiplication by $\varphi_{ej}$.}\label{fig:records}\end{figure}
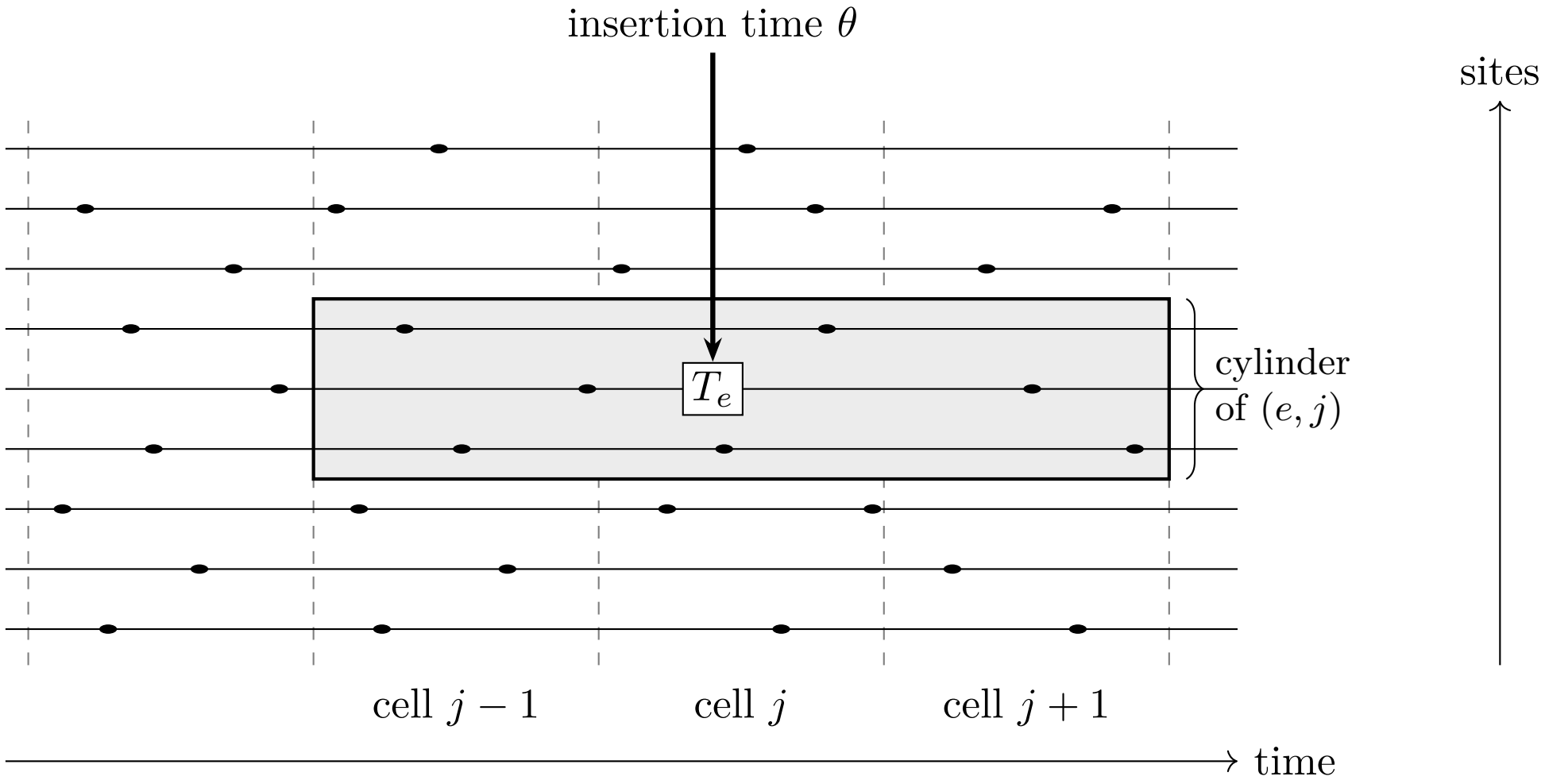

\emph{Poisson records.} At each site $i$ take an independent Poisson process of rings of rate $U/2$ on the time axis, and at each ring sum over its two branches $+$ and $-$ with counting measure. Write $\dd\nu(\eta)$ for the resulting positive measure on records $\eta$, which consist of the ring times at all sites together with their branches; the Poisson measure is normalized as a probability measure, so that the factor $e^{-U\abs I/2}$ for an interval $I$ without rings at a site is included in $\dd\nu$. Given a record, insert $P_{i,\pm}$ at each ring of branch $\pm$ at site $i$, and between rings apply the evolution generated by $-(\mathsf L_{tK}+\mathsf R_{tK}-E_UI)$. An individual transfer between rings acts by $X\mapsto VXV^\dagger$ with $V=e^{-u(tK-E_U/2)}$. Writing $\frac U2(I-P_i)=\frac U2I-\frac U2(P_{i,+}+P_{i,-})$ and expanding the exponential of \eqref{eq:4-Gmatrix} in the ordered exponential series in the projections, one obtains for every interval of length $u$
\begin{equation}\label{eq:4-poisson}
e^{-uG}=\int R_\eta\,\dd\nu(\eta),
\end{equation}
where $R_\eta$ is the ordered product of the transfers and the inserted projections along the record; see Figure~\ref{fig:records}. In particular the right side is a contraction in the Hilbert--Schmidt norm, by Lemma~\ref{lem:4-Gpos}.

\emph{The insertion norm.} We now define the norm in which local insertions are measured. Its unit ball is the closed absolutely convex hull of the maps
\[
X\longmapsto\sum_jA_jXB_j^\dagger
\]
on $\mathcal M$ for which both diagonal maps $X\mapsto\sum_jA_jXA_j^\dagger$ and $X\mapsto\sum_jB_jXB_j^\dagger$ have Hilbert--Schmidt operator norm at most one. We write $\insnorm{\cdot}$ for the corresponding gauge, and call $\insnorm{X}$ the cost of an insertion $X$. The norm is submultiplicative, since the composition of two admissible maps is admissible, the paired families being composed. It dominates the Hilbert--Schmidt operator norm $\opnorm{\cdot}$.

To see the last claim, let $X\in\mathcal M$ and consider the positive block matrix
\[
\begin{pmatrix}\abs{X^\dagger}&X\\ X^\dagger&\abs X\end{pmatrix}\ \geq\ 0 .
\]
Apply the block diagonal Kraus operators $\operatorname{diag}(A_j,B_j)$ and sum over $j$. The result is a positive block matrix with diagonal blocks $A=\sum_jA_j\abs{X^\dagger}A_j^\dagger$, $B=\sum_jB_j\abs XB_j^\dagger$ and upper right block $Y=\sum_jA_jXB_j^\dagger$. For a positive block matrix one has $Y=A^{1/2}DB^{1/2}$ with a contraction $D$; this is standard after replacing $A,B$ by $A+\delta I$, $B+\delta I$ and letting $\delta\to0$. H\"older's inequality for Schatten norms gives
\[
\hsnorm Y\leq\norm{A^{1/2}}_4\norm{B^{1/2}}_4=(\hsnorm A\hsnorm B)^{1/2}\leq\hsnorm X,
\]
because the diagonal maps have norm at most one and $\hsnorm{\abs{X^\dagger}}=\hsnorm{\abs X}=\hsnorm X$. The bound extends to the absolutely convex hull and its closure.

The same proof applies to integrated products of path transfers and of prescribed insertions of unit cost, with a scalar weight $w(\eta)$ of modulus at most one on each record. Indeed, multiply one Kraus leg by the weight. The corresponding diagonal map is then bounded in positive order by the unweighted diagonal map, and the latter is a composition of contractions $e^{-uG}$, by \eqref{eq:4-poisson}, and of the diagonal maps of the inserted operators. We shall use this observation repeatedly: \emph{an integral over records of path transfers with unit-cost insertions and a weight of modulus at most one has Hilbert--Schmidt operator norm at most one.}

We record the costs of the operators we use. The cost of $\mathsf L_A\mathsf R_B$ is at most $\norm A\norm B$. A physical operator supported on $\ell$ sites costs at most $C^\ell$ times its physical operator norm. To see this, expand it in the matrix units of the fermionic modes on its support; each matrix unit is a product of creation, annihilation, number and vacancy operators, and after the change of variables it becomes a product of a left and a right factor of norm at most one, including the parity factors of the first leg. There are at most $16^\ell$ such units, and each coefficient is bounded by the operator norm. Supports are always understood as supports in the physical fermion algebra. Disjointly supported homogeneous operators commute up to the sign determined by their parities; in particular the ring insertions commute with disjointly supported operators. The map $\alpha_+P_{i,+}+\alpha_-P_{i,-}$ has cost at most one for $\abs{\alpha_\pm}\leq1$, by its two diagonal transfers. The operator $a_iI+\ii c_iS^3_i$ has cost at most one: it is the average of left and right multiplication by $a_iI+\ii c_i(n_i-\frac12)$, each of norm $\max_\pm\abs{a_i\pm\ii c_i/2}\leq1$. Multiplying costs, we obtain
\begin{equation}\label{eq:4-Tcost}
\insnorm{T_e}\leq CW_0(R).
\end{equation}
This bound does not grow exponentially in the number of spectator sites.

\subsection{Interpolation with exposed records}\label{subsec:4-interp}
Fix an integer $n\geq3$ and divide the time interval $[0,n\tau]$ into $n$ consecutive cells of length $\tau$, numbered $1,\dots,n$. For each label $e$ and each interior cell $2\leq j\leq n-1$ we shall construct a real function $\varphi_{ej}$ of the record $\eta$ which depends only on the rings, and their branches, at the sites of a ball of polylogarithmic radius about the centre of $e$ and at times in the three cells $j-1$, $j$, $j+1$. Its supremum will be at most $W=\Ro$. Put
\[
\Phi=\sum_e\sum_{j=2}^{n-1}\varphi_{ej}.
\]
For $0\leq\lambda\leq1$ we replace the generator between rings by
\[
-(\mathsf L_{tK}+\mathsf R_{tK}-E_UI)+\lambda hQ/\tau ,
\]
where $Q$ acts on $\mathcal M$ through the identification of $\mathcal F$ with $\mathcal M$. Let $Z$ be a finite list of additional deterministic insertions at prescribed times, with a prescribed order for ties. Each element $z$ of $Z$ is required to have cost at most one, a definite physical parity, and a declared spatial support $\supp z$ containing its actual support. We write $R_{\lambda,\eta;Z}$ for the ordered transfer along the record $\eta$ with the modified generator and with the insertions of $Z$.

A \emph{site-cell pair} is a pair $(i,j)$ of a site and a time cell. For a set $Y$ of site-cell pairs let $\eta_Y$ denote the entire part of the record in $Y$, that is, the ring times at the sites of $Y$ in the corresponding cells together with their branches. We say that the coordinates in $Y$ are \emph{exposed}. For a complex measurable function $f$ of $\eta_Y$ with $\abs f\leq1$ put
\begin{equation}\label{eq:4-sup}
\begin{gathered}
c(Y,Z)=\abs Y+\sum_{z\in Z}\max\bigl(1,\abs{\supp z}\bigr),\qquad
B_\lambda(Y,Z,f)=\int f(\eta_Y)\,e^{\ii(1-\lambda)h\Phi(\eta)}R_{\lambda,\eta;Z}\,\dd\nu(\eta),\\
F(\lambda)=\sup_{Y,Z,f}e^{-a(\lambda)c(Y,Z)}\opnorm{B_\lambda(Y,Z,f)},\qquad a(\lambda)=h+\lambda hW_1 .
\end{gathered}
\end{equation}
The constant $W_1=\Ro$ will be chosen below. The penalty $e^{-a c(Y,Z)}$ is what allows us to change the integrand locally, by exposing further coordinates or inserting further operators, at a small multiplicative cost.

At $\lambda=0$ the generator is the unperturbed one, the weight $f e^{\ii h\Phi}$ has modulus at most one, and all insertions have unit cost, so the block argument of Section~\ref{subsec:4-legs} gives
\[
F(0)\leq1 .
\]
At $\lambda=1$ the phase disappears. Taking $Y=\emptyset$, $Z=\emptyset$ and $f=1$, and using the representation \eqref{eq:4-poisson} with the source included in the generator between rings (the Poisson expansion concerns only the projection terms, so it remains valid), we obtain
\begin{equation}\label{eq:4-F1}
F(1)\geq\opnorm{\exp(-n\tau G+nhQ)} .
\end{equation}

\emph{Exposure rule.} At a fixed $\lambda$, relative to the penalty for $(Y,Z)$, exposing $d_1$ further site-cell pairs and adding homogeneous insertions of total declared size $d_2$ costs at most $e^{a(d_1+d_2)}F(\lambda)$, times the product of the insertion norms of the added maps and the supremum of any additional scalar weight on the newly exposed coordinates. This follows by normalizing each added map to unit cost and the weight to modulus one, and by using the enlarged test in \eqref{eq:4-sup}. For polylogarithmic $d_1+d_2$ the factor $e^{a(d_1+d_2)}$ is $1+o(1)$, since $a\leq 2hW_1=R^{-11/10+o(1)}$.

\emph{Good and bad pairs.} For a label $e$ and an interior cell $j$, the \emph{neighbourhood} of $(e,j)$ is the set of site-cell pairs consisting of a ball of polylogarithmic radius about the centre of $e$ and the cells $j-6,\dots,j+6$ intersected with $\{1,\dots,n\}$. The radius is chosen large enough to contain the supports of all operators and record functions used in the local construction for $(e,j)$, and it is then enlarged once more to contain the supports of all the functions $\varphi_{e'j'}$ which meet them. We call $(e,j)$ \emph{good} for $(Y,Z)$ if its neighbourhood does not meet $Y$ and does not meet the support of any insertion of $Z$ at its prescribed time cell; otherwise $(e,j)$ is \emph{bad}. Since at most $C_0L_1^{C_0}$ centres lie at any site and balls have polynomial volume growth, the number of bad interior pairs is at most $CL_1^Cc(Y,Z)$.

We write $B_\lambda[X(\theta)]$ for the integral $B_\lambda(Y,Z,f)$ with an extra deterministic insertion $X$ at the time $\theta$, and $B_\lambda[\varphi]$ for the integral with the integrand multiplied by the function $\varphi$ of the record. The main step of the proof is the following local replacement estimate: for each good pair $(e,j)$,
\begin{equation}\label{eq:4-replace}
e^{-a(\lambda)c(Y,Z)}\,\Bigl\|\frac1\tau\int_{\text{cell }j}B_\lambda[T_e(\theta)]\,\dd\theta-B_\lambda[\varphi_{ej}]\Bigr\|_{2\to2}\ \leq\ \bigl(R^{-A-1}+h\Ro\bigr)F(\lambda).
\end{equation}
This bound is required for all $Y$, $Z$ and $f$ outside the neighbourhood of $(e,j)$. In particular it is applied inside the full evolution: it does not separate the parts of a long time evolution on either side of the local insertion. Its proof occupies the rest of this section for $\rho\leq L_2^3$, and Section~\ref{sec:exchange} for $\rho>L_2^3$.

\begin{proof}[Proof of Theorem~\ref{thm:currents}, assuming \eqref{eq:4-replace}]
Fix $(Y,Z,f)$. We differentiate $B_\lambda=B_\lambda(Y,Z,f)$ in $\lambda$. By Duhamel's formula, the derivative of the transfer inserts $h/\tau$ times $Q=\ii\sum_eT_e$ at a time integrated over $[0,n\tau]$; differentiation of the phase multiplies the integrand by $-\ii h\Phi$. Grouping the source insertions by label and cell gives
\[
\frac{\dd}{\dd\lambda}B_\lambda=\ii h\sum_e\sum_{j=2}^{n-1}\Bigl(\frac1\tau\int_{\text{cell }j}B_\lambda[T_e(\theta)]\,\dd\theta-B_\lambda[\varphi_{ej}]\Bigr)+\ii h\sum_e\sum_{j\in\{1,n\}}\frac1\tau\int_{\text{cell }j}B_\lambda[T_e(\theta)]\,\dd\theta .
\]
We bound the three kinds of terms after multiplication by $e^{-a(\lambda)c(Y,Z)}$.

(i) There are at most $nM$ good pairs, and by \eqref{eq:4-replace} each contributes at most $h(R^{-A-1}+h\Ro)F(\lambda)$.

(ii) For a boundary cell, an insertion of $T_e$ has cost at most $CW_0(R)$ by \eqref{eq:4-Tcost} and a polylogarithmic support, so by the exposure rule it costs at most $\Ro F(\lambda)$. The $2M$ boundary terms together contribute at most $Mh\Ro F(\lambda)$.

(iii) For a bad pair, the insertion of $T_e$ is bounded in the same way. The function $\varphi_{ej}$ is bounded by $W=\Ro$ and depends on a polylogarithmic set of site-cell pairs; exposing these coordinates and absorbing $\varphi_{ej}/W$ into $f$ shows that $B_\lambda[\varphi_{ej}]$ costs at most $\Ro F(\lambda)$. Hence each bad pair contributes at most $h\Ro F(\lambda)$, and all bad pairs together at most $h\Ro CL_1^Cc(Y,Z)F(\lambda)$.

We choose $W_1=\Ro$ larger than the coefficient $\Ro CL_1^C$ in (iii). This involves no circularity: the bounds in (ii) and (iii) use the exposure rule only for polylogarithmic enlargements, for which $e^{aCL_1^C}\leq2$ as soon as $hW_1CL_1^C\leq\log 2$; for any fixed choice of $W_1=\Ro$ this holds for $R\geq R_0$, and $R_0$ may be increased after $W_1$ has been fixed. The derivative of the penalty, $\frac{\dd}{\dd\lambda}e^{-a(\lambda)c}=-hW_1c\,e^{-a(\lambda)c}$, then compensates the bound in (iii) at any test which nearly attains the supremum in \eqref{eq:4-sup}. We claim that the upper right Dini derivative of $F$ satisfies
\begin{equation}\label{eq:4-dini}
D^+F(\lambda)\leq\Bigl(nM\bigl(hR^{-A-1}+h^2\Ro\bigr)+Mh\Ro\Bigr)F(\lambda).
\end{equation}

To prove \eqref{eq:4-dini} with full precision, fix $n$ and the volume. Expanding the extra generator $\lambda hQ/\tau$ by the time-ordered exponential series and using the block bound for the unperturbed transfer, we have $\opnorm{B_\lambda}\leq\exp(nh\sum_e\insnorm{Q_e})$ for all tests. Differentiating the series and the bounded phase gives bounds, uniform over all tests, on the first two $\lambda$-derivatives of $B_\lambda$. On the other hand, exposing all the records of the finitely many sites and cells and choosing $f$ to cancel the phase, we see that $F$ has a strictly positive lower bound on $[0,1]$ at these fixed parameters, because the unweighted evolution $\exp(-n\tau G+\lambda nhQ)$ is invertible. Since $a\geq h>0$, tests with $c(Y,Z)$ larger than a fixed bound cannot come close to the supremum, so it suffices to consider a bounded range of $c(Y,Z)$. In particular $F$ is Lipschitz on $[0,1]$. Now let $\delta>0$ and choose a test at $\lambda+\delta$ whose penalized norm is within $\delta^2$ of $F(\lambda+\delta)$. Its penalized norm at $\lambda$ is at most $F(\lambda)$. Expanding the scalar penalty to first order and estimating the change of the map by the norm of its derivative, bounded as in (i)--(iii), and using that $c$ stays bounded, we find that the penalty derivative contributes $-hW_1cF(\lambda)+o(1)$ to the difference quotient, which absorbs the contribution of the bad pairs. Letting $\delta\downarrow0$ proves \eqref{eq:4-dini}.

Integrating \eqref{eq:4-dini} over $[0,1]$ and using $F(0)\leq1$ and \eqref{eq:4-F1} we obtain
\[
\opnorm{\exp\bigl(n(-\tau G+hQ)\bigr)}\leq\exp\Bigl(nM\bigl(hR^{-A-1}+h^2\Ro\bigr)+Mh\Ro\Bigr).
\]
We take logarithms, divide by $n$ and let $n\to\infty$ at fixed volume. Since $-\tau G+hQ$ is self-adjoint on $\mathcal M=\mathcal F$, the left side gives its largest eigenvalue, and therefore
\[
\max\spec(-\tau G+hQ)\leq M\bigl(hR^{-A-1}+h^2\Ro\bigr).
\]
The half-filled space is invariant under $G$ and $Q$, and $G=\GU$ there; hence $h\ip{\psi}{Q\psi}\leq\tau\ip{\psi}{\GU\psi}+M(h^2W_*(R)+hR^{-A})$ for every unit vector $\psi$ of the half-filled space, with $W_*(R)=\Ro$. Replacing every $T_e$ by $-T_e$, which is allowed by the hypotheses, gives the same bound for $-Q$, and \eqref{eq:4-main} follows.
\end{proof}

It remains to construct the functions $\varphi_{ej}$ and to prove \eqref{eq:4-replace}.

\subsection{Rules for a local replacement}\label{subsec:4-rules}
Fix a good pair $(e,j)$ and an insertion time $\theta$ in the cell $j$. In this subsection we describe the rules by which the integrands in \eqref{eq:4-sup} may be manipulated near $(e,j)$. All estimates are understood with the factor $e^{-a(\lambda)c(Y,Z)}$ included.

\emph{Omitting nearby phases.} We work in a cylinder, contained in the neighbourhood of $(e,j)$, which contains every ring and every support used in the construction. First we omit the phases $e^{\ii(1-\lambda)h\varphi_{e'j'}}$ of all the functions $\varphi_{e'j'}$ whose record supports meet this cylinder. There are only polylogarithmically many such functions, and the union of their supports has polylogarithmic size. To estimate an integral with these phases omitted, we may restore the full phase in \eqref{eq:4-sup} and multiply $f$ by the inverse of the omitted phase, a function of modulus one on the enlarged exposure; the exposure rule then applies. Conversely, the difference between the original and the modified integrals costs $h\Ro F(\lambda)$, by $\abs{1-e^{\ii u}}\leq\abs u$ applied to the omitted phase, and this remains true with a bounded record function or the target operator inserted. During the identities below, the remaining scalar weight is independent of the rings and branches in the cylinder. The deterministic source $\lambda hQ/\tau$ in the generator between rings is retained throughout.

\emph{Averaging over rings.} Consider a time slot of duration $\Delta$ at a site $i$ and put $\ell=U\Delta/2$, the expected number of rings in the slot. A sum over the rings of a prescribed branch in the slot, divided by $\ell$, gives in the integral the corresponding physical projection $P_{i,\pm}$ inserted at a time uniformly distributed in the slot. A weight depending on the ring time multiplies the uniform density. To see this, write the integral over records as an ordered integral over the ring times. Distinguish one of the points of the sum and integrate it separately; summing over its possible positions among the other points gives the whole slot, and the rate contributes a factor $U/2$, while the remaining points keep their original measure. This is the Poisson insertion (Mecke) identity, and it holds also when the generator between rings contains the source. Distinguishing ordered tuples of different points gives the corresponding factorial identity. In particular, sums over both branches with weights $1,1$ or $1,-1$ give insertions of $P_i$ or of $Z_i$. The same identities hold jointly in disjoint slots and at distinct sites.

For later use we consider counts in several separate space-time slots. Let $k_v$ be the number of rings in slot $v$, before the branch sum, and let $\ell_v$ be its mean. Suppose that a scalar function of the local record is bounded in modulus by $P(k)$, where $P$ is a series with nonnegative coefficients in products of falling factorials $(k_v)_d=k_v(k_v-1)\cdots(k_v-d+1)$. In the transfer with the nearby phases omitted, divide the function by $P$ on the support of $P$, and put the quotient equal to zero where $P$ vanishes. In each factorial term insert the distinguished times and branches as above. The bounded quotient, evaluated on the augmented record, may depend jointly on all their branches; for fixed added points and branches it is a bounded function of the original local record. Expose the original local coordinates, and restore the original phase by a compensating factor on this record. A distinguished projection costs one and incurs a penalty $e^{a}$. Summing over both branch choices separately therefore yields the bound
\begin{equation}\label{eq:4-moment}
e^{aCL_1^C}F(\lambda)\,\E P(K),\qquad K_v\ \text{independent Poisson variables of means }2e^{a}\ell_v .
\end{equation}
Additional deterministic insertions incur their usual costs. The formula follows from the factorial moments $\E(K_v)_d=(2e^a\ell_v)^d$. The infinite series used below are justified by absolute convergence at fixed volume and time: a crude bound on each path transfer is exponential in the total time and does not depend on the number of rings, and the series have finite Poisson expectation at every finite mean. The factor $2$ in \eqref{eq:4-moment} matters for very large slot intensities. If the quotient depends only on the old counts shifted by the known numbers of distinguished points, we may sum over the branches at each distinguished point before restoring the phase; each such sum gives an insertion of $P_i$, of cost one, and then the factor $2$ is absent. The construction on the time scale $s/J$ in Section~\ref{sec:exchange} uses this distinction.

\emph{Moving deterministic insertions.} After averaging over the rings in the cylinder, consider an insertion $X(u)$ strictly supported in the cylinder and moved in time $u$ between other prescribed insertions. Its derivative in $u$ is represented by the insertion of
\begin{equation}\label{eq:4-move}
X'(u)+\bigl[G-\lambda hQ/\tau,\,X(u)\bigr].
\end{equation}
Indeed, condition on all the records outside the cylinder. The internal average over rings adds the local terms $\frac U2(I-P_i)$ to the positive generator. The omitted exterior ring terms commute with $X(u)$, as do the fixed exterior rings, by the support rule above. Differentiating the two adjacent exponentials gives \eqref{eq:4-move}. When $X$ is odd and crosses a disjointly supported odd insertion, we include the deterministic sign for exchanging two odd operators; equivalently, the signed insertion is transported so that the two one-sided transfers agree. Only the absolute value of this sign enters the bounds. Every operator moved in this way must have an actual finite declared support inside the clean region; in particular no infinite spatial tail is moved by this rule. If the support has polylogarithmic size, then
\[
\insnorm{[Q,X]}\leq\Ro\insnorm X
\]
by the multiplicity hypothesis and the even parity of each $Q_e$, since only the polylogarithmically many labels whose supports meet the support of $X$ contribute. An integrated error from the source commutator in \eqref{eq:4-move} therefore costs $h\Ro F(\lambda)$ over a time interval of length $O(\tau)$, whenever the insertion costs, including the variation of the coefficients, are $\Ro$. All these estimates use the supremum \eqref{eq:4-sup} for the entire transfer at each time.

\emph{Time extrapolation.} We place ordered slots of the form $\theta+\omega\tau I_v$ with $I_v\subset(0,1/3)$ and $\omega_0\leq\omega\leq1$. The condition that $j$ is an interior cell leaves room for this placement, including a buffer. Products are ordered with later times on the left. In the dimensionless coordinates $u_v\in I_v$ let $\beta_v$ be a nonnegative density with integral one. For an ordinary letter we sample its time with the density $\beta_v$. For a letter meant to produce the commutator $[G/E_*,X]$ at coincident times, where $E_*$ is the energy unit, we use instead the signed density $-\beta_v'/(\omega\tau E_*)$, with $\beta_v$ vanishing at both ends of $I_v$. We may take for $\beta_v$ a rescaled fixed smooth bump, so that $\int\abs{\beta_v'}\leq C/\abs{I_v}$ and $\sup\abs{\beta_v'}\leq C/\abs{I_v}^2$. In a normalized ring sum the multiplier of a ring is the desired density times $\abs{I_v}$.

At the level of Taylor polynomials, moving the letter $X$ from time $\theta+\omega\tau u_v$ to $\theta$ conjugates it by $\exp(\omega\tau u_v\ad_G)$, where $\ad_GX=[G,X]$; with this sign the derivative of the conjugate cancels the commutator in \eqref{eq:4-move} as it is moved. Consider a product of such conjugates truncated at total degree $p$ in the variables $\omega\tau u_v$. Integration against a differentiated density $-\beta_v'$ annihilates every term of degree zero in $u_v$ and maps the term of degree one, $\omega\tau u_v[G,X]$, to $\omega\tau[G,X]$. After division by the indicated powers of $\omega$ the result is a polynomial in $\omega$, and its constant coefficient is exactly the desired ordered product of letters and commutators at coincident times, provided $p$ is at least the number of differentiated letters. Differentiated slots are separated from every other slot. For a group of undifferentiated letters at different sites sharing an interval, we first order their sampled times; this ordering does not depend on $\omega>0$.

To evaluate the polynomial at $\omega=0$ we use the $p+1$ extremal points of the Chebyshev polynomial $T_p$ of degree $p$, mapped affinely to $[\omega_0,1]$. Their real interpolation weights $w_d$ for evaluation at $0$ satisfy
\begin{equation}\label{eq:4-cheb}
\sum_d\abs{w_d}=T_p\Bigl(\frac{1+\omega_0}{1-\omega_0}\Bigr)\leq\exp\bigl(Cp\sqrt{\omega_0}\bigr),\qquad 0<\omega_0\leq1/2 .
\end{equation}
Indeed, the Lagrange weights at a point outside the interval alternate in sign along the extremal points, so the polynomial of degree $p$ taking the alternating values $\pm1$ at the nodes, which is $\pm T_p$ in the affine coordinate, attains $\sum_d\abs{w_d}$ at that point; the affine image of $0$ is $-(1+\omega_0)/(1-\omega_0)$. The bound follows from $T_p(\cosh x)=\cosh(px)$ and $\operatorname{arccosh}(1+y)\leq\sqrt{2y}$. We apply the finite weights $w_d$ to the actual transfers, and justify the polynomial replacement in the presence of the supremum \eqref{eq:4-sup}. No derivative of a path at a coincidence of times is required.

\subsection{Construction on the time scale \texorpdfstring{$s/U$}{s/U}}\label{subsec:4-construction}
In this subsection we assume $\rho\leq L_2^3$, so that $\tau=s/U$. We take
\begin{equation}\label{eq:4-choice}
s=L_1^{-1/3},\qquad \omega_0=L_1^{-1/8},\qquad p=\lceil C_AL_1\rceil,\qquad q_0=\lceil C_A'L_1\rceil,\qquad \xi=L_1^{9/8},\qquad m_0=b^3 ,
\end{equation}
where $C_A$ and $C_A'$ are sufficiently large constants depending on $A$. Thus $\abs{c_i}\leq C_0\xi/m_0$ for the spectator coefficients, and $\abs S\leq C_0m_0$. By linearity it suffices to treat a single elementary operator \eqref{eq:4-elem}; the label coefficients, of total variation at most $W_0(R)=\Ro$, are integrated at the end.

\emph{Producing the endpoint operators.} For a nearest-neighbour edge $\{i,j\}$ recall the edge hopping $K_{ij}$ of \eqref{eq:2-fock}. The interaction $UD$ is diagonal and commutes with $Z_i$. Since $[n_{i\sigma},c^\dagger_{i\sigma}c_{j\sigma}]=c^\dagger_{i\sigma}c_{j\sigma}$ and $[n_{i\sigma},c^\dagger_{j\sigma}c_{i\sigma}]=-c^\dagger_{j\sigma}c_{i\sigma}$, and $Z_i=n_{i\uparrow}-n_{i\downarrow}$, a direct computation gives
\begin{equation}\label{eq:4-KZ}
[Z_j,[G/U,Z_i]]=-rK_{ij}.
\end{equation}
Indeed $[G/U,Z_i]=r\sum_{k\sim i}[Z_i,K_{ik}]$, and $[Z_j,[Z_i,K_{ik}]]$ vanishes for $k\neq j$ and equals $-K_{ij}$ for $k=j$, the two spin signs of $Z_i$ and $Z_j$ multiplying to one. (For $L\geq4$ distinct edges join distinct pairs of sites; in a convention counting a coincident parallel edge twice one would divide \eqref{eq:4-KZ} by the multiplicity.)

Let $x=i_0,i_1,\dots,i_l=y$ be a simple path. Starting with $K_{i_0i_1}$, take the commutator with the next edge hopping $K_{i_1i_2}$, commute the result with $K_{i_2i_3}$, and continue; for $l=1$ use the edge hopping itself. The bilinear identity $[c^\dagger_ac_b,c^\dagger_cc_d]=\delta_{bc}c^\dagger_ac_d-\delta_{ad}c^\dagger_cc_b$ and induction on $l$ show that the result is
\[
B_{xy}=\sum_\sigma\bigl(c^\dagger_{x\sigma}c_{y\sigma}+\zeta c^\dagger_{y\sigma}c_{x\sigma}\bigr),\qquad \zeta=(-1)^{l-1};
\]
at each step only the terms connecting the current endpoint to the new site survive, because the path is simple. Squaring and selecting opposite single occupations at the endpoints gives
\begin{equation}\label{eq:4-select}
P_{x,+}P_{y,-}\,B_{xy}^2\,P_{x,-}P_{y,+}=-2\zeta\,\Sp_x\Sm_y .
\end{equation}
Indeed, on a state with a down spin at $x$ and an up spin at $y$, the only terms of $B_{xy}^2$ producing an up spin at $x$ and a down spin at $y$ are the two orders of the hop of the up particle from $y$ to $x$ and of the down particle from $x$ to $y$; by the anticommutation relations each order contributes $-\zeta\Sp_x\Sm_y$. The reversed projections give the other orientation $\Sp_y\Sm_x$. These are identities on the whole Fock space.

We use a shortest path between $x$ and $y$, of length $O(b)$, and write each $K_{i_ki_{k+1}}$ by \eqref{eq:4-KZ}. Expanding the commutators, we have expressed $\Sp_x\Sm_y-\Sp_y\Sm_x$ as a real linear combination of words of length $O(b)$ in ordinary projections $P_{i,\pm}$, the operators $Z_i$, and first commutators $[G/U,Z_i]$, with total coefficient variation at most $C^{Cb}r^{-Cb}$. Since $b\rho\leq L_1/L_2$ in the present regime, this is $\exp(O(L_1/L_2))=\Ro$. All the sites of the path lie within $O(b)$ of the centre of the label.

\emph{The scalar function before truncation.} Fix a word as above. We place its letters in separated ordered slots of lengths comparable to $\omega\tau/b$, using unused space if the word is shorter, and a single later slot of length comparable to $\omega\tau$ for all the spectators; the whole configuration lies in $(\theta,\theta+\omega\tau/3)$. We use the signed ring sums of Section~\ref{subsec:4-rules} with $E_*=U$, so that each differentiated letter has the density factor $-\beta_v'/(\omega s)$. At each spectator site $i\in S$ let $k^\pm_i$ be the numbers of rings of branch $\pm$ in the common slot, $k_i=k^+_i+k^-_i$, and $\ell_0=U\Delta/2\asymp s\omega$ for that slot. The spectator part of the estimator is
\begin{equation}\label{eq:4-spect}
\prod_{i\in S}\Bigl(a_i+\ii c_i\,\frac{k^+_i-k^-_i}{2\ell_0}\Bigr).
\end{equation}
Expanding the product and applying the ring identity jointly at the distinct sites, the integral of \eqref{eq:4-spect} gives the product of the operators $a_iI+\ii c_iS^3_i$, inserted at independent uniformly distributed times in the slot and ordered chronologically; for the constant summands one may insert identities at the same independently chosen times. All the sites in this slot are distinct. The spectator product is placed entirely after the hopping words, even if some intermediate sites of the path are spectators; this is legitimate since in \eqref{eq:4-elem} the diagonal factor commutes with the current. We pair the expression with the one obtained by negating every $c_i$. The two scalars are complex conjugates, and their half sum, or their difference divided by $2\ii$, is real; by linearity this implements the operation $\mathfrak r$ in \eqref{eq:4-elem}, also inside the complex deformed transfer.

\emph{Truncation.} We set the estimator of the word equal to zero if the count in any endpoint or spectator slot exceeds $q_0$, or if
\[
\sum_{i\in S}k_i^2>B_0\bigl(m_0\ell_0+q_0^2\bigr),
\]
with a sufficiently large constant $B_0$. The function $\varphi_{ej}$ is the sum, or integral, of these clipped estimators, with the coefficients of the endpoint words, the Chebyshev weights \eqref{eq:4-cheb} over the nodes $\omega$, the label coefficients, and the normalized average of $\theta$ over the cell $j$. The cutoff is applied separately for each choice of these parameters. The dependence on the record has the support required in Section~\ref{subsec:4-interp}.

We now bound $\varphi_{ej}$. After clipping, the product of the endpoint factors, including the differentiated densities, is at most $(Cq_0b/(s\omega_0))^{Cb}$; the logarithm of this bound is $O(bL_2)=o(L_1)$. The Chebyshev weights have logarithm $O(p\sqrt{\omega_0})=O(L_1^{15/16})$. For the spectators, since $a_i^2+c_i^2/4\leq1$, we have $\abs{a_i+\ii c_ix}^2\leq1+c_i^2x^2$ for real $x$, and the modulus of \eqref{eq:4-spect} is at most
\[
\exp\Bigl(\frac{C\xi^2}{m_0^2\ell_0^2}\sum_{i\in S}k_i^2\Bigr).
\]
On the retained records this is $\exp(O(\xi^2/(m_0\ell_0)))$, because
\[
\frac{\xi^2}{m_0\ell_0}\leq CL_1^{-7/24}L_2^{12}=o(1),\qquad q_0^2=o(m_0\ell_0),
\]
uniformly over the extrapolation nodes; here we used $\ell_0\geq cs\omega_0=cL_1^{-11/24}$ and $m_0\geq cL_1^3L_2^{-12}$. Together with the coefficient bounds of the endpoint words and of the label, this proves that $\varphi_{ej}$ is real with $\sup\abs{\varphi_{ej}}\leq W=\Ro$.

\emph{Cost of removing the cutoffs.} We use \eqref{eq:4-moment} after the nearby phases have been omitted. The absolute value of the endpoint estimator is bounded by the product of the endpoint counts times $(Cb/(s\omega_0))^{Cb}=\Ro$. For \eqref{eq:4-spect} we take the majorant
\[
\prod_{i\in S}(1+\kappa k_i^2),\qquad \kappa=\frac{C\xi^2}{m_0^2\ell_0^2},
\]
which has nonnegative coefficients in falling factorials, since $k^2=(k)_2+(k)_1$. Under the Poisson comparison \eqref{eq:4-moment} each spectator mean is at most $C\ell_0\leq1$ for large $R$, so this product costs at most $\exp(Cm_0\kappa\ell_0)=1+o(1)$.

To test the overflow of a single count beyond $q_0$, we multiply the majorant by $2^{k-q_0}$ for that count and sum over the slots. This is an allowed series, since $2^k=\sum_d(k)_d/d!$. All means are bounded, so the changed one-slot moment costs at most a constant apart from the factor $2^{-q_0}$; the endpoint products and the number of slots cost $\Ro$.

For the quadratic overflow when all $k_i\leq q_0$ we multiply instead by
\[
\exp\bigl(-B_0(m_0\ell_0+q_0^2)/q_0\bigr)\prod_{i\in S}\bigl(1+k_i^2e^{k_i}/q_0\bigr).
\]
This dominates the indicator of the overflow event: on that event the exponential of $(\sum_ik_i^2-B_0(m_0\ell_0+q_0^2))/q_0$ is at least one, and $e^{k^2/q_0}\leq1+(k^2/q_0)e^{k^2/q_0}\leq1+k^2e^k/q_0$ for $k\leq q_0$. Again all coefficients in falling factorials are nonnegative, by the binomial expansion $e^k=(1+(e-1))^k=\sum_d(e-1)^d(k)_d/d!$ and the fact that products of falling factorials are nonnegative combinations of falling factorials. For a Poisson variable of mean $\mu\leq1$ the expectations of $k^2$, $k^2e^k$ and $k^4e^k$ are at most $C\mu$, by direct summation. Hence the logarithm of the comparison cost of the two spectator products is at most $C(m_0\ell_0/q_0+\xi^2/(m_0\ell_0))$. We choose $B_0$ larger than this constant $C$ plus one. The remaining cost is then at most $e^{-cq_0}\Ro$, including the other weights. Increasing $C_A'$ makes both truncation errors at most $R^{-A-3}F(\lambda)$. We may therefore apply the exact ring identity to the unclipped estimator.

\emph{The simultaneous motion and its error.} After the ring identities, we have an integral, over the ordinary and differentiated times, of transfers with deterministic insertions of the letters at their sampled times; we fix these times. For a letter $X$ supported on one site, the nested commutators satisfy
\begin{equation}\label{eq:4-nested}
\frac1{d!}\insnorm{\ad_{G/U}^dX}\leq C^d\insnorm X\qquad(d\geq0).
\end{equation}
Indeed, the scalar $E_U/U$ drops out, and $G/U$ is a sum of on-site terms and of edge terms $rK_{ik}$, each of bounded cost. Expanding $\ad^d_{G/U}X$, a successive commutator is nonzero only if it uses a term whose support meets the support accumulated so far in that term of the expansion. After $j$ steps that support has at most $1+j$ sites, so there are at most $C(1+j)$ choices at the next step, each of cost at most $2C$, including the factor $2$ of the commutator. Multiplying over $j=0,\dots,d-1$ gives \eqref{eq:4-nested}, and each term has enlarged its radius by at most $d$. For a spectator letter $a_iI+\ii c_iS^3_i$ the identity commutes with $G$, so at positive degrees we may use the bound $C^d\abs{c_i}$; the cost at degree zero is at most one.

We move the letters to $\theta$ one by one, starting with the latest. At the moving time $v$ we gather the letters $X_l$ already crossed, at times $t_l\geq v$, in their original order, and use the product, with later times on the left,
\[
\prod_l\sum_{d\geq0}\frac{(zU(t_l-v))^d}{d!}\ad_{G/U}^dX_l=\sum_{d\geq0}z^dA_d(v),
\]
where $z$ is a bookkeeping variable for the degree. Only $\sum_{d=0}^pA_d(v)$ is inserted. When the moving time reaches the next letter, the time difference of that letter is zero, so adjoining it on the right gives exactly the new truncated product. All partial products satisfy
\[
\sum_{d\geq0}2^d\insnorm{A_d(v)}\leq\exp(Cb+Cs\xi)=\Ro .
\]
In fact, since $U\abs{t_l-v}\leq s/3$, each endpoint letter contributes a bounded factor by \eqref{eq:4-nested}, and each spectator a factor at most $1+Cs\abs{c_i}$, whose product is at most $\exp(Cs\sum_i\abs{c_i})\leq\exp(Cs\xi)$; here $s\xi=L_1^{19/24}$. The letters still to be crossed have cost bounded in product by $\exp(Cb)$, since the spectator letters cost at most one. On each open interval between crossings the commutator product rule gives $A_0'=0$ and $A_d'=-[G,A_{d-1}]$ for $d\geq1$. Therefore \eqref{eq:4-move} leaves precisely the error
\[
[G,A_p(v)]-\frac{\lambda h}\tau\Bigl[Q,\sum_{d=0}^pA_d(v)\Bigr].
\]
All these operators are supported in a ball of polylogarithmic radius $O(p+b)$, which contains also the supports of the source terms involved. In the first commutator only the local terms of $G$ touching this support are needed, which gives a cost at most $UCL_1^C2^{-p}\exp(Cb+Cs\xi)$. We integrate over the disjoint intervals of motion, of total length at most $\tau$, and use \eqref{eq:4-sup} for each error together with all the still unmodified insertions. Since $U\tau=s\leq1$, the normalized error, including all the norms of the time densities and the coefficient weights, is bounded by
\[
\bigl(2^{-p}\Ro+h\Ro\bigr)F(\lambda).
\]
Here the differentiated densities have total variation at most $(Cb/(s\omega_0))^{Cb}$, and the enlargements of the exposure and of the deterministic supports are polylogarithmic.

At $v=\theta$ the resulting operator is a polynomial of total degree at most $p$ in $\omega$. The time integrals against the densities and the weights \eqref{eq:4-cheb} therefore give exactly the endpoint word and the spectator product at the time $\theta$, by the computation of the constant coefficient in Section~\ref{subsec:4-rules}. Summing over the words gives the elementary operator \eqref{eq:4-elem} at $\theta$. Taking $C_A$ so large that $2^{-p}\Ro\leq R^{-A-2}$, restoring the omitted phases and averaging over $\theta$ in the cell proves \eqref{eq:4-replace} when $\rho\leq L_2^3$.

When $\rho>L_2^3$ the negative powers $r^{-Cb}$ in the endpoint words may be much larger than $\Ro$. Proposition~\ref{prop:record} in the next section supplies the replacement \eqref{eq:4-replace} in that regime. Together with the interpolation argument of Section~\ref{subsec:4-interp}, this completes the proof of Theorem~\ref{thm:currents}.

%% file: figs/fig_records.tex
\begin{tikzpicture}[xscale=0.95, yscale=0.5, font=\small]
\foreach \x in {0,2.5,5,7.5,10} { \draw[gray, dashed] (\x,-0.6) -- (\x,8.6); }
\node at (3.75,-1.3) {cell $j-1$};
\node at (6.25,-1.3) {cell $j$};
\node at (8.75,-1.3) {cell $j+1$};
\fill[gray!15] (2.5,2.5) rectangle (10,5.5);
\draw[thick] (2.5,2.5) rectangle (10,5.5);
\foreach \y in {0,...,8} { \draw (-0.2,\y) -- (10.6,\y); }
\foreach \y/\xs in {0/{0.7,3.1,6.6,9.2}, 1/{1.5,4.2,8.1}, 2/{0.3,2.9,5.6,7.4}, 3/{1.1,3.8,6.1,9.7}, 4/{2.2,4.9,8.8}, 5/{0.9,3.3,7.0}, 6/{1.8,5.2,8.4}, 7/{0.5,2.7,6.9,9.5}, 8/{3.6,6.3}} {
  \foreach \x in \xs { \fill (\x,\y) circle (2.2pt); }
}
\draw[very thick, -{Stealth[length=2mm]}] (6.0,9.6) -- (6.0,4.45);
\node[above] at (6.0,9.6) {insertion time $\theta$};
\node[draw, fill=white, inner sep=2pt] at (6.0,4) {$T_e$};
\draw[->] (12.9,-0.6) -- (12.9,8.8) node[above]{sites};
\draw[->] (-0.2,-2.2) -- (10.6,-2.2) node[right]{time};
\draw[decorate, decoration={brace, amplitude=4pt}] (10.15,5.5) -- (10.15,2.5) node[midway, right=3pt, align=left, font=\footnotesize]{cylinder\\ of $(e,j)$};
\end{tikzpicture}

%% file: sec5_exchange.tex
\section{Dressed spin currents on the exchange time scale}\label{sec:exchange}

In this section and in Section~\ref{sec:currents} the letter $d$ is used as a degree or order index; it never denotes the dimension, which is $3$ throughout Part~I.

In this section we prove the local replacement estimate \eqref{eq:4-replace} in the regime $\rho=\log(1/r)\geq L_2^3$, where the time unit of Theorem~\ref{thm:currents} is $\tau=s/J$. The construction of Section~\ref{subsec:4-construction} cannot be used here, because the words producing a current between sites at distance of order $b$ carry a coefficient $r^{-Cb}$, which is not $\Ro$ when $\rho$ is large. Instead we work with the effective spin dynamics. A finite-order Schrieffer--Wolff rotation, constructed in Section~\ref{subsec:5-sw}, conjugates the Hubbard Hamiltonian, up to an error of order $(\mathcal Pr)^{q+1}$, into an operator which preserves the charge configuration and whose restriction to single occupation is $J$ times a spin Hamiltonian $H_s$ with leading term $4\sum(S_i\cdot S_j-\frac14)$. On the spin subspace a current is produced from diagonal letters by a single commutator with $H_s$, so that no inverse power of $r$ appears. Two facts are needed to transfer this to the physical evolution. First, charge defects created by the rotation decay on the time scale $1/U$, which is very short compared with $\tau$; this allows us to compress physical pulses to the spin subspace inside the tested transfer (Section~\ref{subsec:5-defect}). Second, the dressed one-site symbols differ from the ideal spin letters by corrections of order $r$, which we invert to order $q$ by an explicit word construction (Section~\ref{subsec:5-words}). The motion of the resulting insertions to a common time and the extrapolation in the time separation then proceed as in Section~\ref{sec:currents}, now on the exchange time scale (Sections~\ref{subsec:5-motion} and~\ref{subsec:5-record}).

\smallskip\noindent\emph{Parameters.}
We keep the notation \eqref{eq:4-params}, so that $L_1=\log R$, $L_2=\log L_1$, $b=\lfloor L_1/L_2^4\rfloor$ and $h=R^{-11/10}$, and we write $m=O(b^3)$ for the bound on the number of spectators. For a fixed error exponent $A$ we take
\begin{equation}\label{eq:5-params}
s=e^{-L_2^2},\qquad \tau=s/J,\qquad p=\lceil L_1^6\rceil,\qquad \omega_0=p^{-2},\qquad q=10+\lceil C_AL_1/\rho\rceil .
\end{equation}
Constants in the geometric and interaction bounds below do not depend on the number of labels, on the volume or on $r$. We write $\mathcal P$ for a bound of the form $CL_1^C$ on a support size, a number of slots, a neighbourhood multiplicity, or a product of a fixed number of such quantities. Its exponent can be chosen fixed throughout, and different occurrences of $\mathcal P$ may denote different such bounds; numbered bounds $\mathcal P_1,\mathcal P_2,\dots$ are fixed once chosen. We shall repeatedly use
\begin{equation}\label{eq:5-small}
\mathcal P(r+s)=o(1),\qquad (\mathcal Pr)^{q-2}\leq R^{-A-10},\qquad (q+b)\log(\mathcal P/s)=o(L_1).
\end{equation}
The first holds because $r\leq e^{-L_2^3}$ and $s=e^{-L_2^2}$ decay faster than any power of $L_1=e^{L_2}$. The second holds after increasing $C_A$: we have $\log\mathcal P=O(L_2)$ and $\rho\geq L_2^3$, so $(\mathcal Pr)^{q-2}\leq e^{-(q-2)\rho/2}\leq e^{-C_AL_1/2}$. For the third, $q\leq11+C_AL_1/L_2^3$ and $\log(1/s)=L_2^2$, so $(q+b)\log(\mathcal P/s)=O(L_1/L_2)$. Increasing $A$ by a fixed constant at intermediate stages leaves the last estimate valid. The bounds below on the expansion of a target are stated for one elementary endpoint pair and one phase product; a label with coefficient variation $W_0=\Ro$ is assembled by linearity at the end.

The time slots used in Sections~\ref{subsec:5-motion} and~\ref{subsec:5-record} have relative lengths comparable to $1/n_s$, where $n_s\leq C_s(m+b+q+1)$ is the number of slots of a word and $C_s$ is a fixed constant. We fix a polylogarithmic bound $\mathcal P_\Delta$ for the buffer lengths in \eqref{eq:5-buffer} below, and we require
\begin{equation}\label{eq:5-PDelta}
\mathcal P_\Delta\geq C_\Delta\,(m+b+q+1),
\end{equation}
with a fixed constant $C_\Delta$ chosen so that the gaps between consecutive slots are at least the buffer length $\Delta$ (see Section~\ref{subsec:5-motion}). This is compatible with the other requirements, since $m+b+q+1$ is itself polylogarithmic.

\subsection{Finite-order atomic rotation}\label{subsec:5-sw}
In this subsection we use $U$ as the unit of energy and put
\[
\widetilde H=D+rT,
\]
where $D=\frac12\sum_i(n_i-1)^2$ and $T=-\sum K_{ij}$ are as in \eqref{eq:2-fock}; the scalar $E_U/U$ is dropped, since it does not contribute to commutators. Write $\ad_{\mathcal S}X=[\mathcal S,X]$.

\emph{The averaging map.} Let $X$ be a number-preserving operator. We put
\[
\mathcal EX=\frac1{2\pi}\int_0^{2\pi}e^{\ii vD}Xe^{-\ii vD}\,\dd v,\qquad \mathcal L=(\ad_D)^{-1}(1-\mathcal E).
\]
These maps are well defined because the charge differences on number-preserving operators are integers. Indeed, on a configuration with $N_h$ holes and $N_d$ doublons the value of $D$ is $\frac12(N_h+N_d)$, and $N_h-N_d$ is fixed by the total particle number; a number-preserving operator therefore changes $D$ by $\frac12(\Delta N_h+\Delta N_d)=\Delta N_h\in\Z$. Decomposing $X=\sum_{k\in\Z}X_k$ with $\ad_DX_k=kX_k$, the map $\mathcal E$ selects $X_0$, and $\mathcal L$ is the Fourier multiplier $1/k$ for $k\neq0$ and $0$ for $k=0$. Its kernel is a bounded sawtooth:
\[
\mathcal LX=\frac1{2\pi}\int_0^{2\pi}g(v)\,e^{\ii vD}Xe^{-\ii vD}\,\dd v,\qquad g(v)=\sum_{k\neq0}\frac{e^{-\ii kv}}{k}=-\ii(\pi-v)\quad(0<v<2\pi),
\]
so that $\norm{\mathcal LX}\leq\pi\norm X$. Since $D$ is a sum of commuting on-site terms, conjugation by $e^{\ii vD}$ of an operator supported on a set $X$ coincides with conjugation by the part of $D$ on $X$. Hence both maps preserve supports and are bounded in the local operator norm. They preserve reality in the occupation basis, since they multiply matrix entries by real numbers, and $\mathcal L$ maps Hermitian operators to anti-Hermitian ones, since $(X_k)^\dagger=(X^\dagger)_{-k}$.

\emph{The rotation.} We define formal power series in $r$ with vanishing constant terms by $\mathcal S=\mathcal LA_*$ and
\begin{equation}\label{eq:5-recursion}
A_*=e^{\ad_{\mathcal S}}rT-\sum_{j\geq1}\frac{(\ad_{\mathcal S})^j(1-\mathcal E)A_*}{(j+1)!}.
\end{equation}
The coefficient of $r^l$ on the right side involves only the coefficients of $A_*$ of order less than $l$ and the known linear term $rT$, so \eqref{eq:5-recursion} determines $A_*=\sum_{l\geq1}r^lA_{*,l}$ recursively. Explicitly, $A_{*,1}=T$ and, for $l\geq2$,
\begin{equation}\label{eq:5-coeff}
A_{*,l}=\sum_{j\geq1}\frac1{j!}\sum_{l_1+\dots+l_j=l-1}\ad_{\mathcal S_{l_1}}\cdots\ad_{\mathcal S_{l_j}}T-\sum_{j\geq1}\frac1{(j+1)!}\sum_{l_1+\dots+l_j+l'=l}\ad_{\mathcal S_{l_1}}\cdots\ad_{\mathcal S_{l_j}}(1-\mathcal E)A_{*,l'},
\end{equation}
where $\mathcal S_l=\mathcal LA_{*,l}$ and all the indices are at least one. Since $\ad_D\mathcal S=(1-\mathcal E)A_*$, we have $[\mathcal S,D]=-(1-\mathcal E)A_*$, and therefore
\[
e^{\ad_{\mathcal S}}D=D-\sum_{j\geq1}\frac{(\ad_{\mathcal S})^{j-1}(1-\mathcal E)A_*}{j!}=D-(1-\mathcal E)A_*-\sum_{j\geq1}\frac{(\ad_{\mathcal S})^j(1-\mathcal E)A_*}{(j+1)!}.
\]
Adding $e^{\ad_{\mathcal S}}rT$ and using \eqref{eq:5-recursion} we obtain the formal identity
\begin{equation}\label{eq:5-conj}
e^{\ad_{\mathcal S}}\widetilde H=D+V,\qquad V=\mathcal EA_*=\sum_{l\geq1}r^lV_l .
\end{equation}
By induction on the order, the coefficients of $A_*$ and $V$ are real and Hermitian, and those of $\mathcal S$ are real and anti-Hermitian. The operator $V$ commutes with $D$.

\emph{Interactions and the tree count.} An interaction is a finite family $\Phi=(\Phi_\alpha)$ of even, number-preserving operators, each with a declared support $X_\alpha$, a finite connected set of sites containing the actual support of $\Phi_\alpha$; several terms may have the same support. Its sum is $\sum_\alpha\Phi_\alpha$. For $\kappa>0$ put
\[
\norm{\Phi}_\kappa=\sup_i\sum_{\alpha:\,X_\alpha\ni i}e^{\kappa\abs{X_\alpha}}\norm{\Phi_\alpha} .
\]
The commutator of two interactions is the family of the operators $[\Phi_\alpha,\Psi_\beta]$ over the pairs with $X_\alpha\cap X_\beta\neq\emptyset$, with declared supports $X_\alpha\cup X_\beta$; pairs with disjoint supports are omitted, since even operators with disjoint supports commute. The maps $\mathcal E$, $1-\mathcal E$ and $\mathcal L$ act termwise. In this way \eqref{eq:5-coeff} defines each $A_{*,l}$, $\mathcal S_l$ and $V_l$ as an interaction, with $T$ the family of the edge terms $-K_{ij}$.

\begin{lemma}\label{lem:5-commutator}
Let $\Phi,\Psi$ be interactions whose declared supports have at most $s_\Phi$ and $s_\Psi$ sites. Then
\[
\norm{[\Phi,\Psi]}_\kappa\leq2(s_\Phi+s_\Psi)\norm\Phi_\kappa\norm\Psi_\kappa .
\]
\end{lemma}

\begin{proof}
Fix a site $i$. Since $e^{\kappa\abs{X\cup Y}}\leq e^{\kappa\abs X}e^{\kappa\abs Y}$ and $\norm{[\Phi_\alpha,\Psi_\beta]}\leq2\norm{\Phi_\alpha}\norm{\Psi_\beta}$, the sum defining the norm at $i$ is at most $2\sum e^{\kappa\abs{X_\alpha}}e^{\kappa\abs{Y_\beta}}\norm{\Phi_\alpha}\norm{\Psi_\beta}$ over the pairs with $X_\alpha\cap Y_\beta\neq\emptyset$ and $i\in X_\alpha\cup Y_\beta$. The pairs with $i\in X_\alpha$ contribute at most
\begin{multline*}
2\sum_{\alpha:\,X_\alpha\ni i}e^{\kappa\abs{X_\alpha}}\norm{\Phi_\alpha}\sum_{k\in X_\alpha}\ \sum_{\beta:\,Y_\beta\ni k}e^{\kappa\abs{Y_\beta}}\norm{\Psi_\beta}\\
\leq2\sum_{\alpha:\,X_\alpha\ni i}e^{\kappa\abs{X_\alpha}}\norm{\Phi_\alpha}\,\abs{X_\alpha}\,\norm\Psi_\kappa\leq2s_\Phi\norm\Phi_\kappa\norm\Psi_\kappa ,
\end{multline*}
by choosing a point $k$ of the intersection. In the same way, the pairs with $i\in Y_\beta$ contribute at most $2s_\Psi\norm\Phi_\kappa\norm\Psi_\kappa$.
\end{proof}

\begin{lemma}\label{lem:5-tree}
Every term of $A_{*,l}$, $\mathcal S_l$ and $V_l$ has a connected declared support with at most $l+1$ sites, hence of diameter at most $l$. For every $\kappa>0$ there is a constant $C_\kappa$ such that for all $l\geq1$
\begin{equation}\label{eq:5-tree}
\norm{\mathcal S_l}_\kappa+\norm{V_l}_\kappa\leq(C_\kappa l)^l .
\end{equation}
The bound holds for the absolute sums of the terms, before any terms with equal supports are collected.
\end{lemma}

\begin{proof}
The support statement follows by induction on $l$ from \eqref{eq:5-coeff}. The terms of $T$ are edges, with two sites. A commutator of terms with connected supports of at most $l_1+1$ and $l_2+1$ sites is nonzero only if the supports meet, and then its support is connected with at most $l_1+l_2+1$ sites. In the first sum of \eqref{eq:5-coeff} the orders add up to $l-1$ and the edge contributes two sites, which gives at most $l+1$ sites; in the second sum the orders add up to $l$. The maps $\mathcal E$, $1-\mathcal E$ and $\mathcal L$ preserve supports. A connected set of $l+1$ sites has diameter at most $l$.

For the bound, write $\alpha_l=\norm{A_{*,l}}_\kappa$ and $t_0=\norm T_\kappa\leq12e^{2\kappa}$; each site lies on six edges and $\norm{K_{ij}}\leq2$. Since $\norm{\mathcal L\Phi}_\kappa\leq\pi\norm\Phi_\kappa$, $\norm{\mathcal E\Phi}_\kappa\leq\norm\Phi_\kappa$ and $\norm{(1-\mathcal E)\Phi}_\kappa\leq2\norm\Phi_\kappa$, it suffices to show $\alpha_l\leq(C_\kappa l)^l$.

Fix $N\geq1$. For $l\leq N$ all the interactions occurring in \eqref{eq:5-coeff} have supports of at most $N+1$ sites, so Lemma~\ref{lem:5-commutator} gives $\norm{\ad_{\mathcal S_k}\Psi}_\kappa\leq4(N+1)\pi\,\alpha_k\norm\Psi_\kappa$ for every intermediate interaction $\Psi$. Put $x=4\pi(N+1)$. Then for $2\leq l\leq N$
\[
\alpha_l\leq t_0\sum_{j\geq1}\frac{x^j}{j!}\sum_{l_1+\dots+l_j=l-1}\prod_{v=1}^j\alpha_{l_v}+2\sum_{j\geq1}\frac{x^j}{(j+1)!}\sum_{l_1+\dots+l_j+l'=l}\alpha_{l'}\prod_{v=1}^j\alpha_{l_v},
\]
and $\alpha_1=t_0$. Define a sequence $(a_l)_{l\geq1}$ by $a_1=t_0$ and, for $l\geq2$, by the right side of this inequality with every $\alpha$ replaced by $a$. The right side involves only indices smaller than $l$, so the sequence is well defined, its terms are nonnegative, and by induction $\alpha_l\leq a_l$ for $l\leq N$.

Expanding the recursion for $a_l$ completely writes $a_l$ as a weighted count of plane rooted trees: a node of the first kind carries a hopping leaf and an ordered list of $j\geq0$ subtrees, a node of the second kind has $j+1\geq2$ subtrees, and the leaves are the $l$ hopping edges. We evaluate this count with a generating function. Let $f(w)=\sum_{l\geq1}a_lw^l$ as a formal power series and put $\gamma=xf$. The recursion is equivalent to
\[
f=t_0w\,e^{xf}+2\sum_{j\geq1}\frac{x^jf^{j+1}}{(j+1)!},
\]
the term $j=0$ of the first sum being $a_1w$. Multiplying by $x$ and putting $u=xt_0w$ we obtain
\[
\gamma=u\,e^{\gamma}+2\bigl(e^\gamma-1-\gamma\bigr),\qquad\text{equivalently}\qquad u=\psi(\gamma):=e^{-\gamma}\bigl(3\gamma+2-2e^\gamma\bigr).
\]
The function $\psi$ is entire with $\psi(0)=0$ and $\psi'(0)=1$. By the analytic inverse function theorem there are absolute constants $0<u_1<u_0$ such that $\psi$ has an analytic inverse $\gamma_*$ on $\abs u<u_0$ with $\gamma_*(0)=0$. The formal solution $\gamma$ of the displayed equation is unique, because $2(e^\gamma-1-\gamma)$ is of order $\gamma^2$, so its coefficients are determined recursively; hence $\gamma$ is the Taylor series of $\gamma_*$. Writing $\gamma_*(u)=\sum_l g_lu^l$, Cauchy's estimate on the circle $\abs u=u_1$ gives $\abs{g_l}\leq G_0u_1^{-l}$ with $G_0=\max_{\abs u=u_1}\abs{\gamma_*(u)}$, an absolute constant. Comparing coefficients, $a_l=g_l(xt_0)^l/x$, and therefore
\[
\alpha_N\leq a_N\leq G_0\Bigl(\frac{4\pi(N+1)t_0}{u_1}\Bigr)^N\leq(C_\kappa N)^N,
\]
with $C_\kappa=C(1+t_0)$. Since $N$ was arbitrary, this proves \eqref{eq:5-tree}.
\end{proof}

We fix $\kappa=\kappa_0$ large enough to absorb all the factors $C^{\abs X}$ used below to convert local operator norms into insertion norms (Section~\ref{subsec:4-legs}), while retaining a fixed positive exponential weight $e^{\sigma_0\abs X}$.

\emph{Truncated rotations.} Let $[q]$ denote truncation of a polynomial or power series in $r$ to total degree at most $q$. We use the maps
\[
\mathcal U_\pm X=\bigl(e^{\pm\ad_{\mathcal S}}X\bigr)^{[q]},\qquad V^{[q]}=\sum_{l=1}^qr^lV_l .
\]
The maps $\mathcal U_\pm$ are defined on operators $X$ that do not depend on $r$, and are then applied linearly, coefficient by coefficient, to operators that are polynomials in $r$, at the chosen value of $r$. For a local operator, or an absolute sum of local pieces, supported on at most $\mathcal P$ sites let $K_X$ bound the sum of the insertion norms of the pieces; sites carrying additional projections are counted in the support. Then, as sums of local insertion norms,
\begin{equation}\label{eq:5-rot}
\begin{gathered}
\mathcal U_\pm X=X+O(\mathcal PrK_X),\qquad \mathcal U_-\mathcal U_+X=X+O(\epsilon K_X),\\
\mathcal U_-(XY)=(\mathcal U_-X)(\mathcal U_-Y)+O(\epsilon K_XK_Y),\qquad
[\widetilde H,\mathcal U_-X]=\mathcal U_-[D+V^{[q]},X]+O(\epsilon K_X),\\
\epsilon=(\mathcal Pr)^{q+1}.
\end{gathered}
\end{equation}
Enlargements of $\mathcal P$ are understood in $\epsilon$. The commutators with $\widetilde H$ are ordinary commutators and apply also to odd $X$.

\begin{proof}[Proof of \eqref{eq:5-rot}]
The coefficient of $r^k$ in $e^{\pm\ad_{\mathcal S}}X$ is a sum over $d\leq k$ and over compositions $l_1+\dots+l_d=k$ of $\pm$ the ordered applications $\frac1{d!}\ad_{\mathcal S_{l_1}}\cdots\ad_{\mathcal S_{l_d}}X$. After $j$ applications the support has grown by at most $l_1+\dots+l_j$ sites. Summing the next interaction over its terms meeting the current support costs at most $2(\mathcal P+k)(Cl_{j+1})^{l_{j+1}}$, by \eqref{eq:5-tree} with $\kappa=\kappa_0$, converting only the added term to insertion norm. Hence the coefficient is bounded by
\[
\sum_{d\leq k}\frac1{d!}\bigl(2(\mathcal P+k)\bigr)^d\,2^k(Ck)^k\,K_X\leq\mathcal P_1^kK_X\qquad(k\leq2q+2),
\]
with $\mathcal P_1$ another fixed power of $L_1$, since $k\leq2q+2$ is polylogarithmic. The same bound holds for the coefficients of the products and compositions occurring in \eqref{eq:5-rot}. One commutator with $D$ or with $T$ costs at most $C(\mathcal P+2q+2)$, by summing over the sites or incident edges of the support. The formal identities $e^{-\ad_{\mathcal S}}e^{\ad_{\mathcal S}}=1$, $e^{-\ad_{\mathcal S}}(XY)=(e^{-\ad_{\mathcal S}}X)(e^{-\ad_{\mathcal S}}Y)$ and $e^{-\ad_{\mathcal S}}(D+V)=\widetilde H$, the last one from \eqref{eq:5-conj}, show that in each relation of \eqref{eq:5-rot} the two sides have equal coefficients through order $q$; the truncations do not affect these coefficients, and only $V_l$ with $l\leq q$ enters them. The remaining coefficients have orders between $q+1$ and $2q+1$ and are bounded by $\mathcal P_1^kK_X$, or by $\mathcal P_1^kK_XK_Y$ for the product. Summing them with the powers $r^k$ gives \eqref{eq:5-rot} with an enlarged $\mathcal P$; the first relation follows by summing the coefficients of orders $1,\dots,q$. Every term is strictly supported within distance $O(q)$ of the original support.

For a product of $d\leq\mathcal P$ factors we truncate in total degree. If $\mathcal P_2\geq4d\mathcal P_1$, then on the circle $\abs z=1/\mathcal P_2$ the product of the majorants $1+\sum_{k\geq1}(\mathcal P_1/\mathcal P_2)^k$ is at most $e$ when the costs at order zero are at most one. By Cauchy's estimate the coefficients of order $k$ of the product are at most $e\mathcal P_2^k$, and the part of degree greater than $q$ is at most $C(\mathcal P_2r)^{q+1}$ at the physical value of $r$.
\end{proof}

\emph{The spin Hamiltonian.} Let $\pi$ denote restriction to the configurations in which every site of the support of a charge-preserving interaction term is singly occupied. Each term $V_Z$ of $V$ commutes with the local charge $D_Z$ and therefore preserves this spin subspace and its orthogonal complement. Put
\[
H_s=r^{-2}\pi V^{[q]}.
\]
The term of order $r$ vanishes on the spin subspace, because a single hop creates a hole and a doublon. At order $r^2$, keeping order two in \eqref{eq:5-recursion} gives $A_{*,2}=[\mathcal S_1,\mathcal ET]+\frac12[\mathcal S_1,(1-\mathcal E)T]$ with $\mathcal S_1=\mathcal LT$. Since $\mathcal ET$ annihilates the spin subspace and maps into its complement, $\pi V_2\pi=\frac12\pi[\mathcal S_1,T]\pi$. Writing $T_{\pm1}$ for the parts of $T$ raising and lowering $D$ by one, we have $\mathcal S_1=T_{+1}-T_{-1}$ on the relevant states, and hence $\pi V_2\pi=-\pi T_{-1}T_{+1}\pi=-\pi T(D|_\perp)^{-1}T\pi$: a first hop creates an adjacent hole and doublon, of energy one, and only the reversed hop on the same edge removes both. The resulting bond term vanishes on triplets and has the eigenvalue $-4$ on the singlet of the bond. Thus
\begin{equation}\label{eq:5-Hs}
H_s=4\sum_{\langle ij\rangle}\bigl(S_i\cdot S_j-\tfrac14\bigr)+\sum_{l=1}^{q-2}r^l\pi V_{l+2}.
\end{equation}
All sums can be indexed by the individual connected terms. In the fixed exponentially weighted local norm, with insertion costs for spin extensions taken on their own supports, we have $\norm{V^{[q]}}\leq Cr$ and $\norm{H_s}\leq C$. For the latter estimate we sum $C^2l^2(Cqr)^{l-2}\geq(Cl)^lr^{l-2}$ over $2\leq l\leq q$, using \eqref{eq:5-tree} and $qr=o(1)$; for the former we extract one power of $r$ in the same way.
EOF
\subsection{Moving a charge defect in the tested transfer}\label{subsec:5-defect}
All transfer bounds in this subsection include the factor $e^{-a(\lambda)c(Y,Z)}$ of \eqref{eq:4-sup}. As in Section~\ref{subsec:4-rules} we erase the phases meeting the enlarged neighbourhood of the good pair; the exterior record weight and $f$ are then independent of the rings inside. By the exposure rule, an extra insertion of cost $K$ is bounded by $Ke^{a\mathcal P}F(\lambda)$ if all the added supports and exposed coordinates have total size at most $\mathcal P$. Even after $O(q)$ iterations of the constructions below and $O(p)$ spin commutators this size is polynomial in $L_1$. We charge the factor $e^{a\mathcal P}=1+o(1)$ once to the entire list of added insertions in a term.

Let $p_i$ be the projection onto a hole or a doublon at $i$, and $P_D=\prod_{i\in D}(1-p_i)$ for a set $D$ of sites. (A set of sites denoted $D$ occurs only as a subscript or as a support, as here; elsewhere $D$ is the charge operator.) For $v\in\{\mathrm{hole},\mathrm{doublon}\}$ let $A_{iv}=\lvert\uparrow\rangle_i\langle v\rvert_i$ in the local CAR algebra at $i$. These are odd operators of bounded insertion norm, with
\[
\sum_vA_{iv}^*A_{iv}=p_i,\qquad [D,A_{iv}]=-\tfrac12A_{iv}.
\]
For $i\in Z$ and each term $V_Z$ of $V^{[q]}$ we have $[V_Z,A_{iv}]P_Z=0$. Indeed $A_{iv}P_Z=0$, and $V_Z$ commutes with the local charge $D_Z$, so it preserves the range of $P_Z$, which is the kernel of $D_Z$; hence also $A_{iv}V_ZP_Z=A_{iv}P_ZV_ZP_Z=0$. Fix an ordering of $Z$. Telescoping gives
\begin{equation}\label{eq:5-telescope}
1-P_Z=\sum_{j\in Z}P_{\{k\in Z:\,k<j\}}\sum_wA_{jw}^*A_{jw},
\end{equation}
and therefore
\begin{equation}\label{eq:5-Cfactor}
[V_Z,A_{iv}]=\sum_{j,w}C_{Zjw}A_{jw},\qquad C_{Zjw}=[V_Z,A_{iv}]\,P_{\{k\in Z:\,k<j\}}A_{jw}^* .
\end{equation}
The operators $C_{Zjw}$ are even. The insertion cost of $P_D$ is one, since each $1-p_i$ is the dephasing $P_i$ in the matrix representation. From \eqref{eq:5-tree}, paying for the factor $\abs Z\,C^{\abs Z}$ with the exponential weight,
\[
\sup_{i,v}\sum_{Z\ni i}\sum_{j,w}\Bigl(\insnorm{C_{Zjw}}+\insnorm{\mathcal U_-C_{Zjw}}\Bigr)\leq Cr .
\]
For the second term the factor $1+\mathcal Pr$ in \eqref{eq:5-rot} is bounded uniformly for $\abs Z\leq q+1$. For a general operator $B_0$ with $B_0P_D=0$ the same factorization,
\[
B_0=B_0(1-P_D)=\sum_{j\in D}\sum_w\bigl(B_0P_{\{k\in D:\,k<j\}}A_{jw}^*\bigr)A_{jw},
\]
costs at most $C\abs D\insnorm{B_0}$ in total. This estimate does not expand a matrix on the whole set $D$.

\begin{lemma}\label{lem:5-defect}
Consider a past interval of duration $u$, in units of $1/U$, which is clean, that is, contains no other insertion meeting the supports involved, and insert $\mathcal U_-A_{iv}$ at its later endpoint, with arbitrary further bounded factors on its later side. The transfer, divided by the costs of those other factors, is bounded by
\begin{equation}\label{eq:5-decay}
C\Bigl(e^{-u/4}+(Cr)^q+\epsilon+\Ro\,\frac h{U\tau}\Bigr)e^{a\mathcal P}F(\lambda).
\end{equation}
The same bound holds for $\mathcal U_-A_{iv}^*$ inserted at the earlier endpoint of a clean future interval of duration $u$.
\end{lemma}

\begin{proof}
Let $\mathcal W_A(v)$, $0\leq v\leq u$, denote the transfer with $\mathcal U_-A_{iv}$ inserted at distance $v$ after the earlier endpoint of the interval, all other factors being fixed; the transfer to be bounded is $\mathcal W_A(u)$. By \eqref{eq:4-move}, in units of $1/U$, the derivative in $v$ is represented by the insertion of the commutator of $\mathcal U_-A_{iv}$ with $G/U-\lambda hQ/(U\tau)$, with the sign corresponding to motion forward in time. By \eqref{eq:5-rot}, $[\widetilde H,\mathcal U_-A_{iv}]=\mathcal U_-[D+V^{[q]},A_{iv}]+O(\epsilon)$, and $[D,A_{iv}]=-\frac12A_{iv}$. The terms $V_Z$ with $i\notin Z$ commute with $A_{iv}$, since even and odd operators with disjoint supports commute, and the others are factored by \eqref{eq:5-Cfactor}. Using the product relation in \eqref{eq:5-rot} once more we obtain
\[
\mathcal W_A'(v)=-\tfrac12\mathcal W_A(v)+\sum_{Z\ni i}\sum_{j,w}\mathcal W(\mathcal U_-C_{Zjw},\mathcal U_-A_{jw})(v)+\mathcal N(v),
\]
where $\mathcal W(\mathcal U_-C,\mathcal U_-A)(v)$ denotes the transfer with the product $(\mathcal U_-C)(\mathcal U_-A)$ inserted in place of $\mathcal U_-A_{iv}$. The intertwining and product errors in $\mathcal N(v)$ have total cost $O(\epsilon)$. The extra Hamiltonian source contributes $O(\Ro h/(U\tau))$, because only the polylogarithmically many labels meeting the support of $\mathcal U_-A_{iv}$ occur. If the moving odd factor crosses a disjointly supported odd deterministic insertion, a known sign arises, which we include in $\mathcal W_A(v)$ on that time interval; the factors left behind are even, so the sign remains consistent at the next step.

We integrate this equation with the kernel $e^{-(v-w)/2}$ from the earlier endpoint. In each integral term we leave $\mathcal U_-C_{Zjw}$ at its time $w$ and move the rightmost factor $\mathcal U_-A_{jw}$ further into the past, applying the same equation to it. At depth $j$ the total coefficient cost is at most $(Cr)^j$. A boundary term at depth $j$ carries the kernel product $e^{-u/2}$ over a simplex of volume $u^j/j!$, so the boundary terms sum to at most $Ce^{-u/2}\sum_{j<q}(Cru)^j/j!\leq Ce^{-u/4}$, for $r$ small. We stop at depth $q$; the remaining integrals have mass at most $(2Cr)^q$, since each kernel has integral at most $2$. The inserted errors sum with kernel masses $\sum_{j<q}(2Cr)^j\leq2$. In $q$ recursions the supports grow strictly by $O(q^2)$ in radius, so all exposures remain polylogarithmic. This proves \eqref{eq:5-decay}. For $\mathcal U_-A^*_{iv}$ we take adjoints, or integrate the equation with $+\frac12\mathcal W_{A^*}$ backwards from the later endpoint of the future interval.
\end{proof}

Consequently, a factor $\mathcal U_-B_0$ with $B_0P_D=0$ can be removed at the price \eqref{eq:5-decay} using a clean past interval, and a factor with $P_DB_0=0$ using a clean future interval. By the factorization following \eqref{eq:5-Cfactor} and by \eqref{eq:5-rot}, the bounds are \eqref{eq:5-decay} multiplied by $\mathcal PK_{B_0}$. With clean intervals on both sides one can replace $\mathcal U_-B_0$ by $\mathcal U_-(P_DB_0P_D)$, using
\[
B_0-P_DB_0P_D=B_0(1-P_D)+(1-P_D)B_0P_D .
\]
We call this the \emph{two-buffer estimate}. The buffers have length
\begin{equation}\label{eq:5-buffer}
\Delta=c\,\tau\omega_0/\mathcal P_\Delta,\qquad\text{so that}\qquad U\Delta=c\,s\omega_0/(\mathcal P_\Delta r^2),
\end{equation}
since $U\tau=s/r^2$. Uniformly for $\rho\geq L_2^3$, the right side exceeds $C_1(\rho+L_1^{C_2})$ for any fixed $C_1,C_2$ once $R$ is large: indeed $s\omega_0/\mathcal P_\Delta=\exp(-O(L_2^2))$ while $r^{-2}=e^{2\rho}\geq e^{\rho}e^{L_2^3}$. Therefore the exponential, $(Cr)^q$ and $\epsilon$ in \eqref{eq:5-decay} still give $O(R^{-A-5})$ after multiplication by $\mathcal P(1+U\tau)$, by \eqref{eq:5-small}. The source error, after integration over a time of length at most $\tau$, is $h\Ro$. Without integration the same bound holds, since $(U\tau)^{-1}=r^2/s\leq1$.

\subsection{Dressed spin symbols and the coincident-time word}\label{subsec:5-words}
\emph{Tagged extensions.} For a spin operator $x$ supported on a set $D$ of sites, that is, an operator on the spin states of the singly occupied sites of $D$, we write $\iota_D(x)$ for its physical extension, which acts as $x$ on the configurations with single occupation on all of $D$ and as zero on their complement. If $D'\supset D$, then $\iota_{D'}(x)=\iota_D(x)P_{D'\setminus D}$. Products of extensions on different sets are the extensions of the spin product to the union, $\iota_D(x)\iota_{D''}(y)=\iota_{D\cup D''}(xy)$, since each factor preserves all the single-site charge sectors. In a single time comparison we use one fixed set $\Omega$ for every tag. It contains the sites of the target, all the effective spin supports arising through $p+1$ commutators with $H_s$, and all the clusters arising in the finite atomic computations; a ball of radius $C(b+(p+q+1)(q+2))$ about the centre of the label suffices. Its size, and the size of its $O(q^2)$-neighbourhood, are bounded by $\mathcal P$. A projection $P_\Omega$ costs one. A product expansion of spin symbols bounds the insertion norm of its extension by the product of the bounds for the individual factors, with padding by such projections. For an operator $X$ with support in $\Omega$ we write $\pi_\Omega X$ for its compression to the spin states of $\Omega$, so that $\iota_\Omega(\pi_\Omega X)=P_\Omega XP_\Omega$.

\emph{Pulses and their compressions.} The physical elementary pulses are $P_{i,+}$ and $P_{i,-}$ and their linear combinations, as in Section~\ref{sec:currents}; in the full space they act as $\lvert\uparrow\rangle\langle\uparrow\rvert$ and $\lvert\downarrow\rangle\langle\downarrow\rvert$ at $i$ and vanish on holes and doublons. An undifferentiated phase letter is $\alpha_+P_{i,+}+\alpha_-P_{i,-}$ with $\abs{\alpha_\pm}\leq1$; its insertion cost is at most one, and its spin symbol at order zero is the diagonal matrix with entries $\alpha_\pm$. For a spectator we take $\alpha_\pm=a_i\pm\ii c_i/2$. For a pulse $A$ we write
\[
x_A=\pi_\Omega\,\mathcal U_+A
\]
for the compressed dressed pulse. By \eqref{eq:5-rot} and the two-buffer estimate of Section~\ref{subsec:5-defect}, applied to $B_0=\mathcal U_+A$ and the set $\Omega$, a physical pulse $A$ inserted in the transfer with clean buffers \eqref{eq:5-buffer} on both sides can be replaced by $\mathcal U_-\iota_\Omega(x_A)$, up to an error $(R^{-A-4}+h\Ro)F(\lambda)$ times the other costs. Indeed $A=\mathcal U_-\mathcal U_+A+O(\epsilon)$, and $\mathcal U_+A$ differs from $P_\Omega(\mathcal U_+A)P_\Omega=\iota_\Omega(x_A)$ by terms removed by the buffers. The same statement holds for the physical target $T_e$ at the comparison time $\theta$. Here the target is the physical operator, including the values $a_i$ of its spectator factors on holes and doublons, and its dressed symbol $x_{T_e}=\pi_\Omega\mathcal U_+T_e$ is compressed as a whole.

\emph{Ideal and realized primitives.} We now give a quantitative word construction on the spin lattice. The \emph{ideal generators} are the one-site spin projections $\lvert\uparrow\rangle\langle\uparrow\rvert_i$ and $\lvert\downarrow\rangle\langle\downarrow\rvert_i$, the diagonal phase letters, and the two oriented nearest-neighbour exchanges $\Sp_i\Sm_j$ and $\Sp_j\Sm_i$ on each bond. The \emph{realized} one-site letters are the symbols $x_A$ of the corresponding pulses. We write $z_i=2S^3_i$, and $z'_i=x_{P_{i,+}}-x_{P_{i,-}}$ for its realized symbol, obtained from the difference pulse. On a bond $\{i,j\}$, with the leading term $H_s(0)=4\sum(S_k\cdot S_l-\frac14)$ of \eqref{eq:5-Hs},
\[
[z_j,[H_s(0),z_i]]=8\bigl(\Sp_i\Sm_j+\Sp_j\Sm_i\bigr),
\]
and multiplication on the left and on the right by opposite projections at $i$ selects one orientation:
\[
\lvert\uparrow\rangle\langle\uparrow\rvert_i\,[z_j,[H_s(0),z_i]]\,\lvert\downarrow\rangle\langle\downarrow\rvert_i=8\,\Sp_i\Sm_j .
\]
We define the realization of the oriented exchange $\Sp_i\Sm_j$ by the same formula, with the realized one-site factors and with $H_s$ in place of $H_s(0)$, divided by eight. Expanding the double commutator, this is a fixed real combination of words of bounded length in ordinary realized letters and a single differentiated letter $[H_s,z'_i]$. Its term of order zero is the chosen oriented exchange.

The following lemma is used to rewrite spin matrix units as words.

\begin{lemma}\label{lem:5-flow}
Let $X$ be a set of sites, and let $\xi,\eta$ be spin configurations on $X$. Suppose there is an integer flow $f$ on the oriented nearest-neighbour edges inside $X$ with total mass $\norm f_1=\sum_e\abs{f(e)}\leq k$ whose divergence is $n^\uparrow_\xi-n^\uparrow_\eta$, where $n^\uparrow_\xi(x)\in\{0,1\}$ indicates an up spin at $x$ in $\xi$. Then
\[
\lvert\eta\rangle\langle\xi\rvert=\Pi_\eta\,E_{k'}'\cdots E_1'\,\Pi_\xi ,
\]
where $\Pi_\xi$ is the product over $x\in X$ of the one-site projections onto $\xi(x)$, and $E_1',\dots,E_{k'}'$, $k'\leq k$, are oriented exchanges on edges inside $X$.
\end{lemma}

\begin{proof}
First delete cycles: if the support of $f$, oriented by the signs of $f$, contains a directed cycle, subtract one unit of flow around it. This preserves the divergence and decreases $\norm f_1$, so after finitely many steps $f$ is acyclic. We now argue by induction on $\norm f_1$. If $\norm f_1=0$, then the divergence vanishes, so $\xi=\eta$ and $\lvert\eta\rangle\langle\xi\rvert=\Pi_\xi$. Otherwise the divergence is not zero, since an acyclic flow with zero divergence vanishes. Choose a site with positive divergence, an up spin in $\xi$ and a down spin in $\eta$, and follow edges of positive flow; by acyclicity and finiteness the path $x_0,x_1,\dots,x_m$ so obtained ends at a site of negative divergence, which carries a down spin in $\xi$. Since $x_0$ carries an up spin and $x_m$ a down spin in $\xi$, there is an index $k$ with an up spin at $x_k$ and a down spin at $x_{k+1}$. The oriented exchange $E_1'=\Sp_{x_{k+1}}\Sm_{x_k}$ maps $\lvert\xi\rangle$ to $\lvert\xi_1\rangle$, where $\xi_1$ is obtained by moving the up spin from $x_k$ to $x_{k+1}$, with coefficient one. Subtract one unit of flow on the edge $(x_k,x_{k+1})$. The new flow is acyclic, has total mass $\norm f_1-1$, and its divergence is $n^\uparrow_{\xi_1}-n^\uparrow_\eta$. By induction $\lvert\eta\rangle\langle\xi_1\rvert=\Pi_\eta E'_{k'}\cdots E_2'\Pi_{\xi_1}$, and $\Pi_{\xi_1}E_1'\Pi_\xi=\lvert\xi_1\rangle\langle\xi\rvert$ gives the claim, after removing the intermediate projection $\Pi_{\xi_1}$, which acts as the identity on the range of $E_1'\Pi_\xi$.
\end{proof}

\begin{lemma}\label{lem:5-primitive}
For each ideal primitive $g$ its realization $g'$ has an expansion
\begin{equation}\label{eq:5-prim}
g'=g+\sum_{l\geq1}r^lE_{g,l},
\end{equation}
a polynomial in $r$ of degree at most $Cq$. Each $E_{g,l}$ is a sum of words of at most $C(l+1)$ ideal generators, with total coefficient variation at most $(Cl)^{Cl}$, on sites within distance $C(l+1)$ of the primitive.
\end{lemma}

\begin{proof}
We first count hopping leaves. By Lemma~\ref{lem:5-tree} and \eqref{eq:5-coeff}, a term of order $d$ in the rotated one-site symbol $\mathcal U_+A$ is a nested commutator containing at most $d$ elementary hopping leaves, and a term of order $d$ in $H_s$, that is, a term of $\pi V_{d+2}$, contains at most $d+2$ leaves. The maps $\mathcal E$ and $\mathcal L$ multiply occupation matrix elements by scalars depending on the charges of the two configurations; hence, after expanding each $K_{ij}$ into single hops, every term is a product of single-particle hops and of operators diagonal in the occupation basis. The unchanged letters of order zero are diagonal as well. A realized primitive is a product of a bounded number of such factors, with at most one factor $H_s$. Consequently every term of order $l$ in $g'$ contains at most $l+2$ single hops, and a nonzero spin matrix element $\langle\eta\vert\cdot\vert\xi\rangle$ of such a term requires a sequence of at most $l+2$ nearest-neighbour hops leading from $\xi$ to $\eta$ inside the support of the term. The net numbers of hops of up particles along the oriented edges define an integer flow of total mass at most $l+2$ whose divergence is $n^\uparrow_\xi-n^\uparrow_\eta$. By connectedness of the commutators, the support of the term is a connected cluster of $O(l+1)$ sites containing the root sites of the primitive, one site for a one-site letter and two neighbouring sites for an exchange.

The norms are bounded as follows. In the proof of \eqref{eq:5-rot} with a root of size $O(1)$ in place of $\mathcal P$, the coefficient of order $l$ of a rotated one-site symbol has anchored norm at most $\sum_{d\leq l}(C(l+1))^d2^l(Cl)^l/d!\leq(Cl)^{Cl}$. The same anchored bound, with the commutator taken with the terms of $H_s$ meeting the support of $z'_i$, applies to the realized exchange, which has a bounded number of factors. Now expand each term in occupation matrix units on its cluster. This costs at most $C^{C(l+1)}$ times its operator norm, since a cluster of $O(l+1)$ sites carries at most $4^{O(l+1)}$ spin matrix units. By Lemma~\ref{lem:5-flow}, each matrix unit $\lvert\eta\rangle\langle\xi\rvert$ with a nonzero coefficient is a word consisting of the initial and final configuration projectors, which are products of one-site projections on the cluster, and at most $l+2$ oriented exchanges. These words have length at most $C(l+1)$ and the total variation is at most $C^{C(l+1)}(Cl)^{Cl}\leq(Cl)^{C'l}$ for $l\geq1$. The word lengths, and not only the coefficient bound, are used below. Finally, $g'$ is a polynomial in $r$ of degree at most $Cq$, since it is a bounded product of factors truncated at degree $q$.
\end{proof}

\begin{lemma}\label{lem:5-inverse}
For every ideal primitive $g$ and every $d\geq0$ there is a real linear combination $\mathrm{Inv}_d(g)$ of words in realized primitives such that
\begin{equation}\label{eq:5-inv}
\sum_{d=0}^{q}r^d\,\mathrm{Inv}_d(g)=g+O(r^{q+1})
\end{equation}
as polynomials in $r$, where $O(r^{q+1})$ denotes terms of degree greater than $q$ after expanding each realized primitive by \eqref{eq:5-prim}. Here $\mathrm{Inv}_0(g)=g'$, each word of $\mathrm{Inv}_d(g)$ has at most $C(d+1)$ realized primitives, on sites within distance $C(d+1)$ of $g$, and the total coefficient variation of $\mathrm{Inv}_d(g)$ is at most $(C(d+1))^{C(d+1)}$.
\end{lemma}

\begin{proof}
We define $\mathrm{Inv}_d(g)$ inductively. Put $\mathrm{Inv}_0(g)=g'$ and, for $d\geq1$,
\[
\mathrm{Inv}_d(g)=-\sum_{l=1}^d\ \sum_{w}c_w\sum_{e_1+\dots+e_{\abs w}=d-l}\ \prod_{k=1}^{\abs w}\mathrm{Inv}_{e_k}(w_k),
\]
where $E_{g,l}=\sum_wc_ww$ is the decomposition of Lemma~\ref{lem:5-primitive} into words $w=w_1\cdots w_{\abs w}$ of ideal generators, the product is ordered as in $w$, and $e_k\geq0$. In words: we insert $g'$ and subtract each $r^lE_{g,l}$, replacing the ideal generators in each subtracted word recursively by realized ones, and we stop at total order $q$. A term of $\mathrm{Inv}_d(g)$ is described by a plane rooted tree: an internal node labelled by an ideal generator $h$ and an order $l\geq1$ has as children the at most $C(l+1)$ letters of a word of $E_{h,l}$, each of which is either a leaf, standing for the realized primitive, or again an internal node. The orders of the internal nodes add up to $d$; hence there are at most $d$ internal nodes and at most $1+C\sum(l+1)\leq C(d+1)$ leaves. The leaves are realized primitives, each with a bounded number of physical slots, including at most one differentiated slot. A one-site phase letter at a root which is not expanded remains a single phase pulse, without a decomposition into two separate words.

\emph{Identity \eqref{eq:5-inv}.} By induction on $q'$ we show that $\sum_{d\leq q'}r^d\mathrm{Inv}_d(h)=h+O(r^{q'+1})$ for all $h$. Assuming this for all $q''<q'$, the definition gives
\[
\sum_{d\leq q'}r^d\mathrm{Inv}_d(g)=g'-\sum_{l=1}^{q'}r^l\sum_wc_w\prod_k\Bigl(\sum_{e_k\leq q'-l}r^{e_k}\mathrm{Inv}_{e_k}(w_k)\Bigr)+O(r^{q'+1})
=g'-\sum_{l=1}^{q'}r^lE_{g,l}+O(r^{q'+1}),
\]
and the right side is $g+O(r^{q'+1})$ by \eqref{eq:5-prim}.

\emph{The variation bound.} Let $M_d$ be the supremum over $g$ of the total coefficient variation of $\mathrm{Inv}_d(g)$, so that $M_0=1$. Writing $v_l\leq(Cl)^{Cl}$ for the variation of $E_{g,l}$ and $w_l\leq C(l+1)$ for the maximal length of its words, the definition gives
\[
M_d\leq\sum_{l=1}^dv_l\sum_{e_1+\dots+e_{w_l}=d-l}\ \prod_kM_{e_k}.
\]
We claim that $M_d\leq(K(d+1))^{Kd}$ for a sufficiently large constant $K$. This holds for $d=0$. Let $d\geq1$ and assume the claim below $d$. In each term $e_k\leq d-1$, so $M_{e_k}\leq(Kd)^{Ke_k}$ and the product is at most $(Kd)^{K(d-l)}$. The number of choices of $(e_1,\dots,e_{w_l})$ is at most $\binom{d-l+w_l-1}{w_l-1}\leq(d+w_l)^{w_l}\leq(C(d+1))^{2Cl}$, using $l+1\leq2l$. Also $v_l\leq(C(d+1))^{Cl}$. Hence
\[
M_d\leq(Kd)^{Kd}\sum_{l=1}^d\Bigl(\frac{(C(d+1))^{3C}}{(Kd)^K}\Bigr)^l\leq(K(d+1))^{Kd}\sum_{l\geq1}2^{-l}\leq(K(d+1))^{Kd},
\]
provided $(2Cd)^{3C}\leq\frac12(Kd)^K$ for all $d\geq1$, which holds for $K\geq3C$ large enough. This gives the bound $(C(d+1))^{C(d+1)}$. The bounds on word lengths and supports follow from the tree description.
\end{proof}

\begin{lemma}\label{lem:5-target}
Write $x_{T_e}=\sum_{d=0}^qr^dX_d$ for the expansion of the dressed target. Each $X_d$ is a real combination, up to the specified phase coefficients, of words consisting of $O(b+d)$ ordinary projections and oriented exchanges together with the spectator phase letters of the sites not touched at order $d$, with total coefficient variation at most $C^{C(b+1)}\mathcal P^{Cd}$.
\end{lemma}

\begin{proof}
It suffices to treat one orientation $\Sp_x\Sm_y\prod_{i\in S}(a_iI+\ii c_iS^3_i)$; the operation $\mathfrak r$ is implemented at the end by pairing, as in Section~\ref{subsec:4-construction}. We factor the physical target into its pair of spin changes $\Sp_x$, $\Sm_y$ and its diagonal spectators. By the formal multiplicativity of $e^{\ad_{\mathcal S}}$, the coefficient of order $d$ of $\mathcal U_+T_e$ is the sum, over the distributions $d=\sum_kd_k$ of the order among the factors, of the products of the coefficients of order $d_k$ of the rotated factors, taken before compression. A factor with $d_k>0$ is called touched; its coefficient is supported on a connected cluster of at most $d_k+1$ sites containing its root, by Lemma~\ref{lem:5-tree}. The spectators of order zero whose sites lie off all touched clusters factor out as single spin phases. All the other factors are kept on the union of the touched clusters and the endpoints, even when two factors move charge away from the spin subspace and back. Besides the endpoints this union has at most $\sum_k(d_k+1)\leq2d$ sites, since there are at most $d$ touched factors. We add a nearest-neighbour path of $O(b)$ edges between the two endpoints and obtain a set $X_d^\sharp$ of $O(b+d)$ sites.

We expand the remaining operator, compressed to spin states, in matrix units on $X_d^\sharp$; this costs at most $C^{C(b+d)}$ times its norm. As in the proof of Lemma~\ref{lem:5-primitive}, a nonzero matrix element $\langle\eta\vert\cdot\vert\xi\rangle$ comes with an integer flow of up particles of total mass $O(b+d)$ and divergence $n^\uparrow_\xi-n^\uparrow_\eta$: the two original spin changes supply one unit of flow along the added path, from $y$ to $x$, and the remaining transport comes from at most $d$ actual hopping leaves. Lemma~\ref{lem:5-flow} writes each such matrix unit as a word of $O(b+d)$ ordinary projections and oriented exchanges inside $X_d^\sharp$, including projections on the intermediate sites of the path where needed. A spectator of order zero that was factored out is diagonal and disjoint from the touched sites; it multiplies the resulting spin word in its original position or, equivalently, outside the grouped matrix, and the operator identity is exact because a diagonal factor on an untouched site acts on a matrix unit by a scalar. At order zero the same argument costs $C^{Cb}$ and produces $O(b)$ slots besides the spectators.

For the variation, the anchored bound of the proof of \eqref{eq:5-rot} shows that the coefficient of order $d_k$ of a rotated one-site factor has norm at most $(Cd_k)^{Cd_k}$ for $d_k\geq1$, while the factors of order zero have cost at most one. The number of distributions of the order $d$ among at most $m+2$ factors is at most $(C(m+d+1))^d$. Since $m$, $b$ and $d\leq q$ are polylogarithmic, the total is at most $C^{C(b+1)}\mathcal P^{Cd}$.
\end{proof}

\begin{lemma}\label{lem:5-program}
There is a finite real linear combination $\mathfrak P$, up to the specified phase coefficients, of words in realized primitives, each term carrying its actual power $r^d$, $d\leq q$, with the following properties. Each word has at most $C(b+q+1)$ special slots, including all differentiated slots, and at most $m$ unchanged ordinary phase slots. The total unweighted coefficient variation of $\mathfrak P$ is at most $C^{C(b+1)}\mathcal P^{Cq}$. Finally, as a sum of insertion norms of extensions with the common tag $\Omega$,
\begin{equation}\label{eq:5-program}
\bigl\|\iota_\Omega(\mathfrak P)-\iota_\Omega(x_{T_e})\bigr\|\leq R^{-A-4}.
\end{equation}
\end{lemma}

\begin{proof}
\emph{Construction.} We combine Lemma~\ref{lem:5-target} with the inverses of Lemma~\ref{lem:5-inverse}, distributing a total budget $q$ of orders over the original factors and the inverse trees. Precisely, for each word $w=g_1\cdots g_N$ occurring in $X_d$ we replace $w$ by
\[
\sum_{e_1+\dots+e_N\leq q-d}r^{e_1+\dots+e_N}\prod_{k=1}^N\mathrm{Inv}_{e_k}(g_k),
\]
and $\mathfrak P$ is the sum of these expressions multiplied by $r^d$ and by the coefficients of $X_d$. By \eqref{eq:5-inv}, the product over $k$ equals $w+O(r^{q-d+1})$, so the coefficients of $\mathfrak P$ and of $x_{T_e}$ agree through order $q$.

\emph{Counting.} At total correction degree $e=e_1+\dots+e_N$ the positive $e_k$ are assigned to at most $m+C(b+d)$ possible roots. Listing the affected roots with repetitions, the number of assignments is at most $(C(m+b+d+1))^{Ce}$. By Lemma~\ref{lem:5-inverse} the variations of the inverse trees multiply to at most $\prod_{e_k>0}(C(e_k+1))^{C(e_k+1)}\leq(C(e+1))^{Ce}$. Together with Lemma~\ref{lem:5-target} the variation of all terms of degree $d+e$ is at most $C^{C(b+1)}\mathcal P^{C(d+e)}$, with a fixed polynomial $\mathcal P=CL_1^C$. Each word contains the unexpanded spectator phase pulses, at most $m$ of them, and at most $C(b+d+1)+C(e+1)\leq C(b+q+1)$ other slots. Summing over the degrees through $q$ gives the variation bound. All operators are real except for the specified phase coefficients.

\emph{The tail.} For a polynomial $X(z)=\sum_kX_kz^k$ whose coefficients are finite combinations of tagged spin words, let $\mathcal M_\delta(X)=\sum_k\norm{X_k}\delta^k$, where $\norm{X_k}$ is the sum of the insertion norms of the tagged pieces; this majorant is submultiplicative. For the original rotated factors and for every $g'$ used as a leaf, the coefficients of degree $k\geq1$ are bounded by $\mathcal P^{Ck}$, for $k\leq q$ by the proofs of Lemmas~\ref{lem:5-primitive} and~\ref{lem:5-target}. Beyond $q$ the same bound holds, because products and commutators in one realized exchange are finite polynomials of degree at most $Cq$, built from the finite expansions of $H_s$ and of a fixed number of one-site symbols. The ideal limiting symbols have insertion cost one when extended to their declared supports; a nearest-neighbour exchange may be charged a fixed constant instead.

Let $\delta=1/\mathcal P_3$, where $\mathcal P_3$ is a sufficiently large fixed power of $L_1$. A word of $\mathfrak P$ at correction degree $e$ has at most $C(b+e+1)$ special leaves, each with majorant at most $C$ at radius $\delta$, while all the other leaves are the original undifferentiated phase factors, each with majorant $1+O(\mathcal P^C\delta)$. By the product estimate following \eqref{eq:5-rot}, the word has majorant at most $C^{C(b+e+1)}(1+C\mathcal P^C\delta)^m\leq eC^{C(b+e+1)}$ once $\mathcal P_3\geq Cm\mathcal P^C$. Choosing $\mathcal P_3$ also so large that $\delta^{d+e}C^{C(d+e)}\mathcal P^{C(d+e)}\leq2^{-(d+e)}$, the variation bound gives
\[
\mathcal M_\delta(\mathfrak P)\leq C^{C(b+1)}\sum_{k\geq0}2^{-k}\leq\exp(C(b+1)).
\]
The actual target has the same majorant: $\mathcal M_\delta(x_{T_e})\leq\exp(C(b+1))$, either by multiplicativity through order $q$ or directly from the anchored bound for $\mathcal U_+T_e$ and the expansion of Lemma~\ref{lem:5-target}; its degree is $q$. Hence the difference $\mathfrak D=\mathfrak P-x_{T_e}$ satisfies $\mathcal M_\delta(\mathfrak D)\leq2\exp(C(b+1))$, and its coefficients vanish identically through order $q$ by the construction. Consequently $\norm{\mathfrak D_k}\leq2e^{C(b+1)}\mathcal P_3^k$ for every $k$, and at the physical value of $r$
\[
\sum_{k>q}\norm{\mathfrak D_k}r^k\leq2e^{C(b+1)}\sum_{k>q}(r\mathcal P_3)^k\leq4e^{C(b+1)}(r\mathcal P_3)^{q+1}\leq R^{-A-4},
\]
by \eqref{eq:5-small} and $e^{C(b+1)}=\Ro$. All comparisons here use the common tag $\Omega$, so that equal spin words have equal physical extensions even when their original declared supports differed.
\end{proof}

\subsection{Motion of the physical insertion}\label{subsec:5-motion}
We now relate the spin words to separated physical insertions. Fix the target time $\theta$ in the good cell and a word of $\mathfrak P$. We place all its selected times $t_j=\theta+\omega\tau v_j$ on the future side of $\theta$, with $0<v_j<1/4$ in ascending disjoint slots, separated by gaps comparable to their widths; the next time cell exists for every interior comparison, and $\omega_0\leq\omega\leq1$. The slots and gaps have relative lengths comparable to $1/n_s$ (see Section~\ref{subsec:5-record}), so each gap has physical length at least $c\,\omega_0\tau/n_s$. By \eqref{eq:5-PDelta} and $n_s\leq C_s(m+b+q+1)$, this is at least the buffer length $\Delta$ of \eqref{eq:5-buffer} once the constant $C_\Delta$ is large enough. Thus every pulse has clean intervals of length at least $\Delta$ on both sides, and so has the target time $\theta$ on its past side within the good cell and on its future side before the first slot.

We compress each pulse separately at its original time, using the two buffers. The total substitution error, before the scalar word coefficient and the derivative weights, is $(R^{-A-3}+h\Ro)F(\lambda)$. Indeed, all the other undifferentiated physical phase pulses have cost at most one, and their replacements cost at most $1+\mathcal Pr$; for $d_s\leq\mathcal P$ such factors the product satisfies $(1+\mathcal Pr)^{d_s}\leq e^{\mathcal P_4r}=1+o(1)$. Ordinary projections and normalized signed difference pulses likewise have cost at most one. The fixed coefficients in the realization of an oriented exchange are included in the word coefficient.

\emph{Spin commutators of tagged symbols.} We justify the spin motion inside the physical transfer. Write $v_Z$ for the spin term of $H_s$ associated with the term $V_Z$ of $V^{[q]}$, that is, $r^2v_Z=\pi V_Z\pi$, including the value zero if this compression vanishes. For a spin symbol $x$ and its extension to $\Omega$ we use the decomposition
\begin{equation}\label{eq:5-spincomm}
[V_Z,\iota_\Omega(x)]=r^2\iota_\Omega([v_Z,x])+N_{Z,x}.
\end{equation}
The actual spin support of $[v_Z,x]$ is contained in $\Omega$; the symbol $x$ will only be used through order $p$ in the commutators, so that the extra commutator fits. If $Z$ meets only the tag but not the spin support of $x$, the spin commutator is zero, and terms with $Z$ disjoint from $\Omega$ commute with $\iota_\Omega(x)$ and are omitted. For $D=\Omega\cup Z$ we have both $P_DN_{Z,x}=0$ and $N_{Z,x}P_D=0$: each term on the left and on the right side of \eqref{eq:5-spincomm} preserves the total atomic charge on $D$, and their compressions to the block of zero charge on $D$ coincide. If the tagged symbol has a product expansion of cost $K$, the sum of the insertion costs of the operators $N_{Z,x}$ is $O(\mathcal PK)$. Indeed, we sum the local norms of the terms $V_Z$, or $r^2v_Z$, touching $\Omega$, using the residual exponential weight in \eqref{eq:5-tree}, and multiply by the costs of the tagged factors. For the spin commutator we use the product rule on overlapping spin supports, and pad by $P_D$ or $P_\Omega$ after extending the result on its own support; this costs a further bounded power of $\mathcal P$. An extension of $[v_Z,x]$ to $\Omega$ uses only the spin operator on its actual support; if a redundant tag $Z$ crosses the boundary of $\Omega$, the nonzero commutator has $Z$ inside $\Omega$, by the choice of $\Omega$. The charge errors $N_{Z,x}$ can therefore be removed using a future buffer, by Lemma~\ref{lem:5-defect}.

\emph{An analytic bound for many phase slots.} For a rooted spin expansion we use the norm given by the sum of the costs of its local extensions times $e^{\sigma\abs D}$ on their individual supports $D$, before applying the common tag. If $\sigma$ is smaller than the exponential weight retained for $H_s$, a commutator with $H_s$ maps this norm at $\sigma$ to the norm at $\sigma-\delta$ with bound $C/\delta$, for $0<\delta<1$. Indeed, we sum the terms $v_Z$ touching the support $D$ of each local term, with a choice of an intersection point in $D$, and the factor $\abs De^{-\delta\abs D}$ is at most $1/(e\delta)$; an extension of a spin product on $D\cup Z$ is the product of its two extended factors, so the insertion costs multiply in this calculation. For each compressed site symbol the positive-order coefficients of its atomic rotation have weighted sum $O(\mathcal Pr)$: in the rooted proof of \eqref{eq:5-rot} we attach the factors $e^{\sigma(l+1)}C^{l+1}$ to the terms of degree $l$ with a root of one site. The spin symbol of order zero is kept at its actual unweighted cost, at most one. Distributing a fixed loss of $\sigma$ evenly among $k$ commutators proves the bound $(Ck)^k$ for their weighted cost on a unit rooted symbol. After division by $k!$, the absolute series for $e^{zs\ad_{H_s}}x_A$ has unweighted cost
\[
1+O(\mathcal Pr+s),\qquad\abs z\leq4 .
\]
Indeed, the term at $k=0$ is the single phase plus $O(\mathcal Pr)$, and the series over $k\geq1$ is $O(s)$, since $\sum_k(Ck)^k(4s)^k/k!\leq\sum_k(4Ces)^k$ and the original weighted cost is bounded. For at most $\mathcal P$ independent letters the product majorant is $\exp(O(\mathcal P^5(r+s)))=1+o(1)$. Padding the resulting products by $P_\Omega$ does not increase these bounds. In particular, the part of total time degree greater than $p$, at $\abs z\leq1$, has cost at most $C2^{-p}$, as follows by applying the same majorant at twice the moduli of all the times.

\emph{The motion.} We apply these bounds without composing physical evolutions of projected pulses. Start at the latest selected time and move the insertion towards $\theta$. If the set $I$ of later times has already been passed and the moving time is $t$, we insert $\mathcal U_-\iota_\Omega(x_{\leq p}(t))$, where
\begin{equation}\label{eq:5-front}
x_{\leq p}(t)=\sum_{\sum_{a\in I}k_a\leq p}\ \prod_{a\in I}\frac{(J(t_a-t))^{k_a}}{k_a!}\ad_{H_s}^{k_a}x_{A_a},
\end{equation}
with later times on the left in the product. At a crossing we append the next symbol on the right. Its time variable is then zero, so \eqref{eq:5-front} gives the exact spin product at the crossing; the product discrepancy after $\mathcal U_-$ costs $O(\epsilon)$ by \eqref{eq:5-rot}. Between crossings $\partial_tx_{\leq p}=-J[H_s,x_{\leq p-1}]$, by the product rule. On the other hand, by \eqref{eq:4-move}, \eqref{eq:5-rot} and \eqref{eq:5-spincomm}, the motion of the physical insertion produces $U\mathcal U_-[D+V^{[q]},\iota_\Omega(x_{\leq p})]$, in which $[D,\iota_\Omega(x)]=0$ and the spin part is $J\,\mathcal U_-\iota_\Omega([H_s,x_{\leq p}])$, since $Ur^2=J$. Hence the uncancelled spin derivative is $J[H_s,x_{\leq p}-x_{\leq p-1}]$, whose cost is at most $J\mathcal P2^{-p}$, by the absolute series bound and a sum over the interactions meeting the supports of degree $p$. These supports have size at most $C(m+b+q+(p+1)(q+2))$ per term, apart from padding within $\Omega$. The added physical source contributes $O(h\Ro/\tau)$ per unit time, and the intertwining error contributes $O(U\epsilon)$. For the charge errors we use the output-vanishing estimate following Lemma~\ref{lem:5-defect}, with cost $U\mathcal P$ times the absolute cost of the front. The future of the moving insertion is clean all the way to the buffer beyond the last slot: the factors already crossed are contained in the single insertion \eqref{eq:5-front}, and every remaining slot is earlier. This allows the use of the long future interval even when the front time approaches a crossing.

Integrating these errors over a total time of at most $\tau/4$ and summing the at most $\mathcal P$ crossing errors costs
\begin{equation}\label{eq:5-motion}
\bigl(R^{-A-3}+h\Ro\bigr)F(\lambda).
\end{equation}
Here $J\tau=s\leq1$, and the factor $U\tau=s/r^2$ was charged only once to the errors, as in the discussion following \eqref{eq:5-buffer}. This is an estimate in the original tested transfer; no inverses of compressed Hamiltonians are used.

\subsection{A bounded record function and extrapolation}\label{subsec:5-record}
Fix a word of $\mathfrak P$. Let $n_s\leq C_s(m+b+q+1)$ be its number of slots and $d\leq C(b+q+1)$ its number of differentiated slots. If needed, an empty word uses the constant record function one: at $\theta$ the two-buffer estimate, applied to the identity, compares this insertion with $\mathcal U_-P_\Omega$ with the same error. We give each nonempty slot and its adjacent gaps length comparable to $1/n_s$ in the coordinate $v$ of $t_j=\theta+\omega\tau v_j$. Ordinary phase slots are sampled uniformly over the full slot. To sample a differentiated letter we take a smooth nonnegative bump $\phi(v)$ in its slot, vanishing at the two ends, with integral one and with $\norm{\phi'}_1\leq Cn_s$ and $\norm{\phi'}_\infty\leq Cn_s^2$ (a rescaled fixed bump), and we use $-\phi'(v)/(s\omega)$ in place of the ordinary density. On a polynomial in $v$, a constant integrates to zero against this density in that slot, and a linear term $s\omega v$ integrates to one.

At $t=\theta$, \eqref{eq:5-front} is a polynomial in the ordered times $\omega v_a$ of total degree at most $p$. After the signed integrals the terms of degree below $d$ vanish, and division by $(s\omega)^d$ gives a polynomial in $\omega$ of degree at most $p$. Its value at $\omega=0$ is precisely the coincident word, with $[H_s,x_A]$ at each differentiated slot and $x_A$ at all the others. Indeed, the only surviving monomial of degree $d$ contains each differentiated slot exactly once and no other slot, and uniform slots have constant moment one. Multiplication is in chronological order, and we assign the letters accordingly. We apply \eqref{eq:4-cheb} on $[p^{-2},1]$, where the total interpolation variation is bounded by a constant, since $p\sqrt{\omega_0}=1$. All uses of \eqref{eq:5-motion} are at actual positive widths $\omega\geq\omega_0$, before the finite spin polynomial is extrapolated.

\emph{Time densities as record functions.} For a slot of physical duration $\Delta_j$ at its single site, write $\mu_j=U\Delta_j/2$ and let $k_j$ be the total number of rings of that site in the slot. We sum, over the rings in the slot, the prescribed branch coefficient of each ring times its time density relative to the uniform one, divide by $\mu_j$, and multiply over the disjoint slots of the word. This is initially an unbounded estimator. Under the erased exterior weights, the factorial Mecke identity for the site clocks turns it into the desired uniform or bump-averaged pulse in each slot: the distinguished point contributes its specified deterministic projection, or the signed or phase-weighted sum of the two projections, and the branch summation carries no factor two. Repeated sites cause no interaction among the distinguished points, because the slots are disjoint. For ordinary phase slots the modulus of the estimator on a record is at most $k_j/\mu_j$. For each differentiated slot the additional modulus and total variation are bounded by $Cn_s/(s\omega)$. The word coefficients, their number in absolute variation, the derivative denominators at positive widths and the interpolation weights together cost at most
\begin{equation}\label{eq:5-cost}
\exp\Bigl(C(b+1)+C(q+1)\log\mathcal P+C(b+q+1)\log(\mathcal Pp^2/s)\Bigr)=\Ro
\end{equation}
for one elementary target, by Lemma~\ref{lem:5-program} and \eqref{eq:5-small}. For a family of endpoints or phases the bound is multiplied by the actual coefficient variation $W_0$, and the product remains $\Ro$.

For each choice of the auxiliary parameters we set the estimator equal to zero when $k_j>\mu_j(1+1/n_s)$ for some slot $j$. On the retained records the product of the factors $k_j/\mu_j$ is at most $(1+1/n_s)^{n_s}\leq e$. Integration over the widths, the slot parameters, the word coefficients and $\theta$ therefore gives a bounded record function of modulus $\Ro$. The two conjugate choices of phase coefficients give conjugate scalar estimators; their half sum, or their difference divided by $2\ii$, gives a real function, which implements $\mathfrak r$ by linearity before the complex exterior transfer is applied. Real linear combinations of these choices obey the same variation bound.

\emph{Removing the truncation.} We prove the truncation error with the nominal rates $\mu_j$. First we keep the phase erased on every coordinate meeting the slots, so that the remaining record weight is independent of their counts and branches. We apply the Mecke identity to the distinguished point in each slot. The overflow condition for slot $j$ then reads $k_j+1>\mu_j(1+1/n_s)$, where $k_j$ now counts the remaining original rings. This condition does not depend on the branch of the distinguished point, so its branch sum is the deterministic pulse at the selected time, of cost at most one apart from the time-density factors already included in \eqref{eq:5-cost}. We split the overflow event into the disjoint events according to the first overflowing slot. For that slot put $d_*=\lceil Cn_sL_1^2\rceil$ and use
\[
\one_{\{k_j+1>\mu_j(1+1/n_s)\}}\leq\frac{(k_j)_{d_*}}{\bigl(\mu_j(1+1/n_s)-d_*-1\bigr)_{d_*}},\qquad(k)_d=k(k-1)\cdots(k-d+1).
\]
Here $\mu_j\geq cs\omega_0/(\mathcal Pr^2)$ by \eqref{eq:5-buffer}; in particular $\mu_j/n_s\gg d_*^2$. To apply this bound inside the complex transfer, we write the indicator as its factorial majorant times a bounded function of the remaining counts, equal to zero where the majorant vanishes, and apply the Mecke identity to the $d_*$ additional points of the factorial in slot $j$. The bounded ratio, including the conditions of first overflow in the other slots, depends only on the counts shifted by these fixed additions and on none of their branches. The sums over the extra branches therefore give deterministic dephasings $P_i$ of cost one at their individual ordered times. After these sums we expose the pertinent site-cell coordinates, include the bounded ratio in $f$, and reinsert the full phase on the original record by a local compensating scalar of modulus one; the latter never involves an added branch. The extra support penalty is $e^{a\mathcal P}$, since $d_*$ is polynomial in $L_1$. Dividing the resulting bound by \eqref{eq:5-cost} and by this penalty, the transfer norm is at most
\[
F(\lambda)\sum_{j=1}^{n_s}\Bigl(\frac{\mu_j}{\mu_j(1+1/n_s)-d_*-1}\Bigr)^{d_*}\leq n_se^{-cd_*/n_s}F(\lambda),
\]
which is at most $R^{-A-4}F(\lambda)$, including all the preceding weights, for $R$ large, since $d_*/n_s\geq CL_1^2$. This calculation uses no positivity of the deformed transfer: the large-count condition and the split according to the first overflow involve the counts alone.

\begin{proposition}\label{prop:record}
For $\rho\geq L_2^3$ there are real record functions $\varphi_{ej}$, with the support and the bound $\sup\abs{\varphi_{ej}}\leq W=\Ro$ required in Section~\ref{subsec:4-interp}, for which \eqref{eq:4-replace} holds uniformly on every good pair. The constants do not depend on the number of mutually disjoint source regions.
\end{proposition}

\begin{proof}
We take for $\varphi_{ej}$ the clipped, weighted sum just constructed, over the words of $\mathfrak P$, the elementary terms of $T_e$ with their coefficients, the extrapolation nodes and the average of $\theta$ over the cell $j$. Its original record coordinates occur only at the sites of the program words and within time $\tau/4$ of the target time, hence in the cells $j$ and $j+1$; all these sites are within distance $O(b+q)$ of the endpoints. The larger analysis neighbourhood contains $\Omega$ and its $O(q^2)$-neighbourhood and has size polynomial in $L_1$, so the fixed uniform overlap bounds for the labels apply. The bound $\sup\abs{\varphi_{ej}}=\Ro$ follows from \eqref{eq:5-cost} and the clipping.

In the erased transfer we discard the clipping with the factorial estimate above. The unclipped estimator is the time-averaged word of physical pulses. Compression, the motion \eqref{eq:5-front} and the extrapolation replace it by its coincident spin insertion $\mathcal U_-\iota_\Omega(\cdot)$, with error \eqref{eq:5-motion} multiplied by \eqref{eq:5-cost}. Summing over all the words gives $\mathcal U_-\iota_\Omega(\mathfrak P)$, and by Lemma~\ref{lem:5-program} this equals $\mathcal U_-\iota_\Omega(\pi_\Omega\mathcal U_+T_e)$ up to an additional error $O(R^{-A-3})F(\lambda)$. The two-buffer estimate at $\theta$ and \eqref{eq:5-rot} replace this by the original $T_e$. These steps are uniform in $\theta$, which is averaged over the cell. Finally we restore the erased phases in the two bounded expressions, using $\abs{e^{\ii x}-1}\leq\abs x$ and the exposure rule. The elementary errors and costs are integrated against the coefficients of a general label; their variation $W_0=\Ro$ absorbs at most one of the reserved powers of $R$ for $R$ large. The combined error is at most $(R^{-A-1}+h\Ro)F(\lambda)$, which is \eqref{eq:4-replace}. All the support, overlap and cost counts in this proof refer to the one good pair being replaced.
\end{proof}

%% file: sec6_angular.tex
\section{A tail bound for simultaneous angular tests}\label{sec:angular}

In this section we prove the probabilistic estimate that drives the induction of Section~\ref{sec:scales}. It concerns smoothed chart coordinates of the local spin averages in many disjoint cells of a common side $R$. Suppose that in every cell the averages stay in a fixed angular cap outside a small exceptional set. Then the probability that in all cells simultaneously the coordinate changes by more than a small amount $\tau_R$, either between two positions or between two smoothing widths, is at most $\exp(-kR^{1.035})$, where $k$ is the number of cells.

The proof is by contradiction. We tilt the measurement law by the exponential of the sum of the tests, and realize the tilted law by a physical trial state. The ground equation bounds the energy of this trial state from above. On the other hand the differential of a stereographic coordinate can be written as a spin cross product, see \eqref{eq:6-cap} below, so after quantization the tilted mean of the tests becomes the expectation of a sum of signed spin currents. Theorem~\ref{thm:currents} bounds this expectation by the energy, and the two bounds are incompatible.

\subsection{Notation}\label{subsec:6-notation}

Throughout, $\Lam=(\Z/L\Z)^3$ with $L\ge 4$ even. We recall the product measurement of Section~\ref{sec:measurement}. At each site $x$ an axis $a_x\in S^2$ is chosen uniformly at random. On the singly occupied subspace of the site one measures $a_x\cdot S_x$; on its complement, that is, if the site is empty or doubly occupied (we then call it a \emph{defect}), one chooses either sign of $1/2$ with equal probability. All these choices are independent. Writing $\xi_x\in\{\pm\frac12\}$ for the resulting signed half, the staggered outcome is
\[
m_x=3\eps_x a_x\xi_x,\qquad \abs{m_x}=\tfrac32 .
\]
The kernel $\phi$ is smooth, supported in the closed unit cube for the maximum norm, positive in its interior, and of integral one. For $s>0$ and a real centre $y\in\R^3$ we put
\[
w_{s,y}(x)=\frac{s^{-3}\phi((x-y)/s)}{\sum_{z}s^{-3}\phi((z-y)/s)},\qquad
u_s(y)=\sum_x w_{s,y}(x)\,m_x ,
\]
where the sums run over the lifted lattice $\Z^3$ and each site carries the outcome of its image in $\Lam$. Thus $u_s(y)$ is defined for every $y\in\R^3$ and depends smoothly on $(s,y)$. In continuous space we use the unnormalized kernel
\[
W_{t,y}(x)=t^{-3}\phi((x-y)/t),\qquad x\in\R^3,
\]
and for a bounded function $g$ on $\R^3$ we write
\[
V_g(t,y;s)=\int_{\R^3}W_{t,y}(x)\,g(u_s(x))\,\dd x .
\]
All logarithms are natural. The two scales used in this section are
\[
b=\dyadfloor{\frac{\log R}{(\log\log R)^4}},\qquad \tau_R=(\log R)^{-4},
\]
where $\dyadfloor{x}$, the dyadic floor of $x$, is the largest integral power of two not exceeding $x$. We write $R^{o(1)}$ for positive factors whose logarithm is $o(\log R)$; for instance $b$, $\tau_R^{-1}$ and every fixed power of $\log R$ are of this form. In exponents, $o(1)$ is uniform in all parameters other than $R$.

\subsection{Stereographic charts and their potentials}\label{subsec:6-charts}

Fix $c_0=0.07$ as in Theorem~\ref{thm:seed}. Let $e_1,e_2,e_3$ be the standard basis of $\R^3$. For every $a\in S^2$ fix a rotation $\mathcal R_a$ with $\mathcal R_a e_3=a$, and put $e^a_1=\mathcal R_ae_1$, $e^a_2=\mathcal R_ae_2$, so that $(e^a_1,e^a_2,a)$ is a positively oriented orthonormal basis. For a unit vector $n\ne -a$ let
\[
\gamma_a(n)=\bigl(\gamma_{a,1}(n),\gamma_{a,2}(n)\bigr)=\Bigl(\frac{2\,n\cdot e^a_1}{1+a\cdot n},\ \frac{2\,n\cdot e^a_2}{1+a\cdot n}\Bigr).
\]
This is the stereographic projection from the pole $-a$ onto the tangent plane at $a$, written in the basis $(e^a_1,e^a_2)$. It is conformal, and for a tangent vector $v$ at $n$ one has $\abs{d\gamma_a(n)v}=2\abs{v}/(1+a\cdot n)$. Its differential at $n=a$ is the identity in the given bases, and since $a\times e^a_1=e^a_2$ it is orientation preserving there, hence everywhere on $S^2\setminus\{-a\}$, if the sphere is oriented by its outer normal. In other words, $d\gamma_a(n)(n\times v)=\mathsf J\,d\gamma_a(n)v$, where $\mathsf J$ is the rotation of $\R^2$ by $+\pi/2$.

Write $\nabla_S$ for the gradient on the unit sphere. For a conformal orientation preserving chart the Cauchy--Riemann equations read
\begin{equation}\label{eq:6-CR}
\nabla_S\gamma_{a,2}=n\times\nabla_S\gamma_{a,1},\qquad n\times\nabla_S\gamma_{a,2}=-\nabla_S\gamma_{a,1}.
\end{equation}
Indeed $d\gamma_a(n)=\lambda O_n$ with $\lambda>0$ and $O_n$ an isometry of the tangent plane onto $\R^2$ satisfying $O_n(n\times w)=\mathsf JO_nw$. Hence $\nabla_S\gamma_{a,k}=\lambda O_n^{-1}e_k$, and $n\times O_n^{-1}e_1=O_n^{-1}\mathsf Je_1=O_n^{-1}e_2$, which is the first identity; the second follows from $n\times(n\times w)=-w$ for tangent $w$. Accordingly we define the conjugate functions
\[
\vartheta_{a,1}=\gamma_{a,2},\qquad \vartheta_{a,2}=-\gamma_{a,1},\qquad\text{so that}\qquad \nabla_S\vartheta_{a,k}=n\times\nabla_S\gamma_{a,k}\quad(k=1,2).
\]

For $u\in\R^3$ with $u\ne0$ and $u/\abs{u}\ne -a$ put
\[
g^0_{a,k}(u)=\gamma_{a,k}(u/\abs{u}),\qquad H^0_{a,k}(u)=\frac{\vartheta_{a,k}(u/\abs{u})}{\abs{u}} .
\]
We claim that
\begin{equation}\label{eq:6-cap0}
dg^0_{a,k}(u)[v]=\nabla H^0_{a,k}(u)\cdot(u\times v)\qquad(v\in\R^3).
\end{equation}
Write $n=u/\abs{u}$. Then $dg^0_{a,k}(u)[v]=\nabla_S\gamma_{a,k}(n)\cdot v/\abs{u}$, and $\nabla H^0_{a,k}(u)=\nabla_S\vartheta_{a,k}(n)/\abs{u}^2-\vartheta_{a,k}(n)\,u/\abs{u}^3$. The radial term drops out since $u\cdot(u\times v)=0$, and
\[
\nabla H^0_{a,k}(u)\cdot(u\times v)=\frac{\nabla_S\vartheta_{a,k}(n)\cdot(n\times v)}{\abs{u}}=\frac{\bigl(\nabla_S\vartheta_{a,k}(n)\times n\bigr)\cdot v}{\abs{u}}=\frac{\nabla_S\gamma_{a,k}(n)\cdot v}{\abs{u}},
\]
because $(n\times w)\times n=w$ for tangent $w$. This proves \eqref{eq:6-cap0}.

We now localize. Consider the compact good set, the buffered angular cap, and a slightly larger open set:
\begin{align*}
K_a&=\{u:\ c_0/3\le\abs{u}\le 1.6,\ \abs{u/\abs{u}-a}\le 1/2\},\\
\mathcal U_a&=\{u:\ c_0/4<\abs{u}<1.7,\ \abs{u/\abs{u}-a}<3/5\},\\
\mathcal U'_a&=\{u:\ c_0/5<\abs{u}<1.8,\ \abs{u/\abs{u}-a}<7/10\}.
\end{align*}
Thus $K_a\subset \mathcal U_a\subset\overline{\mathcal U_a}\subset \mathcal U'_a$. Since $\abs{n-a}+\abs{n+a}\ge2$ for unit $n$, the cap $\mathcal U'_a$ is disjoint from its reflection $-\mathcal U'_a$; in particular the cap separates $K_a$ from $-K_a$. On $\overline{\mathcal U'_a}$ one has $1+a\cdot n=2-\abs{n-a}^2/2\ge 1.75$, and $g^0_{a,k}$, $H^0_{a,k}$ are real analytic in a neighbourhood of $\overline{\mathcal U'_a}$.

\emph{Gevrey cutoffs.} Let $f(x)=\exp(-x^{-10})$ for $x>0$ and $f(x)=0$ for $x\le0$. For $x>0$ and $\abs{z-x}\le x/40$ one has $\operatorname{Re}z^{-10}\ge x^{-10}/2$, since $\abs{\arg z^{-10}}\le 10\arcsin(1/40)<1/4$ and $\abs{z}^{-10}\ge (41/40)^{-10}x^{-10}$. Cauchy's estimate on the disc of radius $x/40$ therefore gives $\abs{f^{(n)}(x)}\le n!\,(40/x)^{n}\exp(-x^{-10}/2)$. Maximizing $x^{-n}\exp(-x^{-10}/2)$ over $x>0$, that is, $y^{n/10}e^{-y/2}$ over $y=x^{-10}>0$, gives $(n/5)^{n/10}e^{-n/10}\le C^n(n!)^{1/10}$. Hence
\[
\abs{f^{(n)}(x)}\le C^{n+1}(n!)^{11/10}\qquad(x\in\R,\ n\ge0).
\]
The bump $\phi_1(x)=f(1+x)f(1-x)$ is supported in $[-1,1]$ and obeys the same type of bound by the Leibniz rule, since $\sum_k\binom nk^{-1/10}\le 2^n$. Let $\Phi(u)=\prod_{j=1}^3\phi_1(u_j)/(\int\phi_1)^3$ and $\Phi_\delta(u)=\delta^{-3}\Phi(u/\delta)$. For a set $E\subset\R^3$, the convolution $\one_E*\Phi_\delta$ takes values in $[0,1]$, equals one at points whose $\delta$-neighbourhood in the maximum norm lies in $E$, vanishes at points at distance more than $\delta$ from $E$, and satisfies $\abs{\partial_j^n(\one_E*\Phi_\delta)}\le\norm{\partial_j^n\Phi_\delta}_{L^1}\le C_\delta^{n+1}(n!)^{11/10}$. We say that a function with bounds of this form for all coordinate derivatives is Gevrey of order $11/10$. Products of such functions, and products with functions real analytic on a neighbourhood of the support, are again Gevrey of order $11/10$, by the Leibniz rule.

Choose $\delta>0$ smaller than a third of the distance from $\mathcal U_a$ to the complement of $\mathcal U'_a$, and let $\psi_a=\one_E*\Phi_\delta$ with $E$ the $\delta$-neighbourhood of $\mathcal U_a$. Then $0\le\psi_a\le1$, $\psi_a=1$ on $\mathcal U_a$, and $\supp\psi_a\subset \mathcal U'_a$. Similarly choose a smooth $\chi_a$ with the same three properties. Define
\[
g_{a,k}=\chi_a\,g^0_{a,k},\qquad H_{a,k}(u)=\psi_a(u)H^0_{a,k}(u)-\psi_a(-u)H^0_{a,k}(-u).
\]
Then $g_{a,k}$ is a bounded smooth function on $\R^3$ with bounded derivatives, and $H_{a,k}$ is real, odd, compactly supported and Gevrey of order $11/10$. On $\mathcal U_a$ we have $\psi_a(-u)=0$, because $-u\in-\mathcal U'_a$ lies outside $\mathcal U'_a\supset\supp\psi_a$; hence $H_{a,k}=H^0_{a,k}$ and $g_{a,k}=g^0_{a,k}$ on $\mathcal U_a$. By \eqref{eq:6-cap0} we obtain, on the open neighbourhood $\mathcal U_a$ of $K_a$,
\begin{equation}\label{eq:6-cap}
dg_{a,k}(u)[v]=\nabla H_{a,k}(u)\cdot(u\times v)\qquad(u\in \mathcal U_a,\ v\in\R^3).
\end{equation}
We take $\chi_a$, $\psi_a$ to be the rotations by $\mathcal R_a$ of the corresponding functions for $a=e_3$. Then $g_{a,k}(u)=g_{e_3,k}(\mathcal R_a^{-1}u)$ and $H_{a,k}(u)=H_{e_3,k}(\mathcal R_a^{-1}u)$, so every constant below is uniform over $a\in S^2$.

\begin{figure}[t]\centering\input{figs/fig_cap}\caption{A cross-section of the unit sphere through a chart centre $a$ and its antipode $-a$. The chart $g_a$ is the stereographic projection with pole at $-a$, here drawn onto the equatorial line. The compact good set $K_g$ (directions within chordal distance $1/2$ of $a$, lengths in $[c_0/3,1.6]$) lies inside the buffered angular cap, on which the identity \eqref{eq:6-cap} holds and which is disjoint from its reflection in the origin. The cutoff $\zeta$ used in the penalty vanishes near $K_g$ and equals one off the buffered cap.}\label{fig:cap}\end{figure}
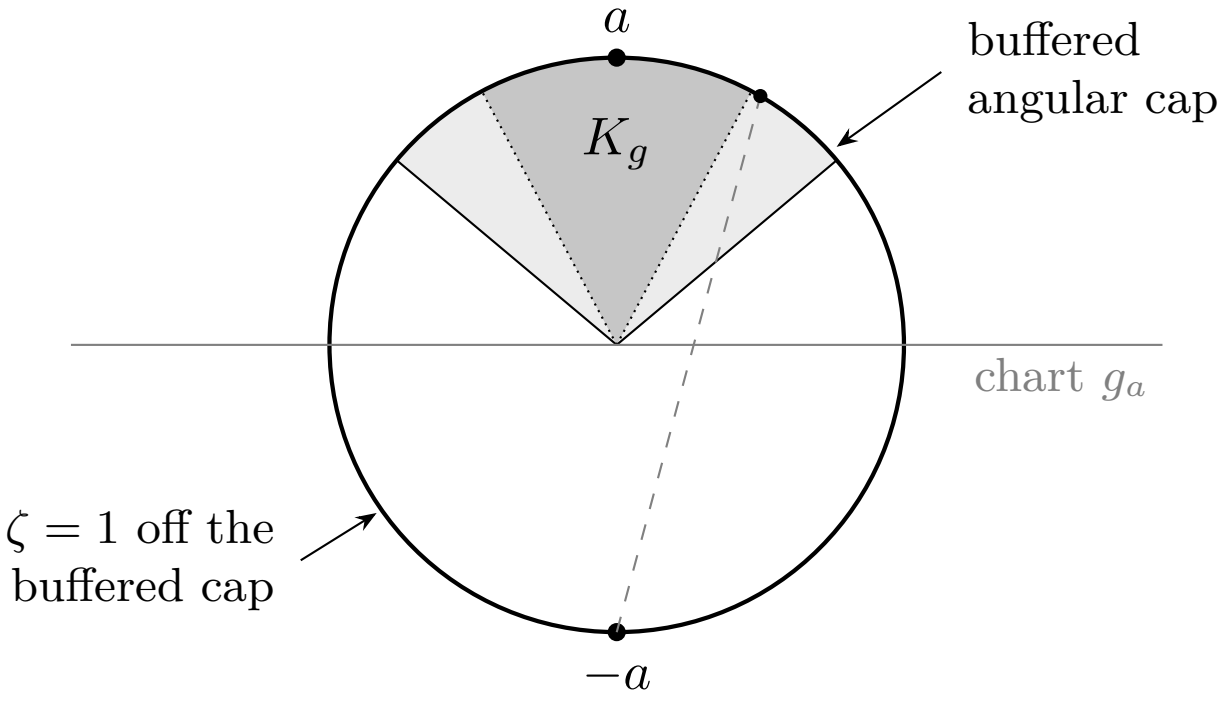

The pair $g_a=(g_{a,1},g_{a,2})$ is the \emph{chart} centred at $a$, and each $g_{a,k}$ is a \emph{chart component}. For a chart component $g=g_{a,k}$ we write $H=H_{a,k}$ for its potential, $K_g=K_a$ for its compact good set and $\mathcal U_g=\mathcal U_a$ for its buffered cap. The configuration is shown in Figure~\ref{fig:cap}.

\subsection{The statement}

\begin{lemma}\label{lem:angular}
Let $R\le L$ be dyadic, and let $e$ range over $k$ disjoint cells of side $R$ in the even torus $\Lam$. For each cell $e$ choose a chart component $g_e$, centres $y,y'\in\R^3$ within maximum distance $20R$ of the centre of the cell in periodic lifts, widths $t,t'\in[R/2,R]$, and a signed test given by one of the formulas
\[
Y_e=\pm\bigl(V_{g_e}(t,y;b)-V_{g_e}(t',y';b)\bigr),\qquad
Y_e=\pm\bigl(V_{g_e}(t,y;b)-V_{g_e}(t,y;b/2)\bigr).
\]
Let $D_e$ be the open box of radius $40R$ about the centre of $e$, and let $\Omega_e\subset D_e$ be a specified retained set. Assume that
\[
\sum_e\Per(\Omega_e;D_e)=o(kR^2\tau_R),\qquad \sum_e\abs{D_e\setminus\Omega_e}=o(kR^3\tau_R),
\]
with rates uniform in all other parameters. For a test of the first kind put $I_e=\{b\}$, and for a test of the second kind $I_e=[b/2,b]$. Fix $C>0$ and let $\mathcal A$ be the event
\[
\sum_e\abs{\{x\in\Omega_e:\ u_s(x)\notin K_{g_e}\ \text{for some } s\in I_e\}}\le CkR^{3-1.1}.
\]
Then for every fixed $c>0$, uniformly for all sufficiently large $R$ and for $0<r\le r_0$ as in Theorem~\ref{thm:currents},
\[
\Prob\Bigl(\mathcal A\ \text{and}\ \sum_eY_e\ge ck\tau_R\Bigr)\le\exp(-kR^{1.035}).
\]
The thresholds are independent of $k$, $L$, the positions and the signs. The cap condition and the mask estimates can throughout be restricted to the concentric open boxes of radius $\lambda R$ for any fixed $22\le\lambda\le40$, with perimeter taken relative to these boxes.
\end{lemma}

Here $\Prob$ is the law of the product measurement in the ground state $\psiU$, $\abs{\cdot}$ is Lebesgue measure on $\R^3$ (the cells and boxes are taken in periodic lifts), and $\Per(\Omega;D)$ is the perimeter of $\Omega$ relative to the open set $D$. The constant $r_0$ is that of Theorem~\ref{thm:currents} for the values of $C_0$, $W_0$ and $A$ fixed in Step~9 below; these values depend only on the kernel and the chart family.

\subsection{Proof of Lemma~\ref{lem:angular}}

\begin{proof}
Write $V_*=kR^3$. The boxes $D_e$, and any fixed enlargements of the cells, have bounded multiplicity: a point of $\Lam$ lies in at most a bounded number of them, counting all periodic images. Indeed, since $R\le L$, a box of radius $40R$ contains at most $82^3$ lifts of any given site, and at most $82^3$ of the disjoint cells meet a box of radius $40R$. We assume, as we may, that $R$ is larger than any threshold depending only on $c$, $C$, the kernel, the chart family and the rates in the hypotheses. We prove the lemma for the boxes $D_e$ and comment on the restricted version at the end of Step~1.

\medskip\noindent\emph{Step 1: the tests as currents, and removal of the missing set.}
For $s\in[b/2,b]$ the lattice weights satisfy
\begin{equation}\label{eq:6-weights}
\abs{w_{s,x}(i)}+b\abs{\nabla_xw_{s,x}(i)}+\abs{\partial_{\log s}w_{s,x}(i)}\le Cb^{-3},\qquad w_{s,x}(i)=0\ \text{ if }\abs{x-i}_\infty>b .
\end{equation}
Indeed the numerator $s^{-3}\phi((i-x)/s)$ and its derivatives $\nabla_x$ and $s\partial_s$ are bounded by $Cs^{-3}$, $Cs^{-4}$ and $Cs^{-3}$, and it vanishes unless $\abs{i-x}_\infty\le s$. The denominator is a Riemann sum of mesh $1/s$ for $\int\phi=1$; comparing each summand with the integral over the unit cube about $i$ shows that it differs from one by at most $C/s$, uniformly in the shift $x$, so it lies in $[1/2,2]$ for large $R$. Its derivatives are bounded by summing the absolute derivatives of the numerators, which gives $\abs{\nabla_x}\le Cs^{-1}$ and $\abs{\partial_{\log s}}\le C$. The quotient rule gives \eqref{eq:6-weights}. Since the weights are nonnegative with sum one and $\abs{m_i}=3/2$, and at most $Cb^3$ of them are nonzero,
\begin{equation}\label{eq:6-ubounds}
\abs{u_s(x)}\le\tfrac32,\qquad b\abs{\nabla_xu_s(x)}+\abs{\partial_{\log s}u_s(x)}\le C\qquad(s\in[b/2,b]).
\end{equation}

Consider a test of the first kind, $Y_e=\sigma_e\bigl(V_{g_e}(t,y;b)-V_{g_e}(t',y';b)\bigr)$ with $\sigma_e\in\{\pm1\}$. Interpolate linearly, $(t_\lambda,y_\lambda)=(t'+\lambda(t-t'),\,y'+\lambda(y-y'))$ for $\lambda\in[0,1]$. A direct computation gives
\[
\partial_\lambda W_{t_\lambda,y_\lambda}(x)=-\operatorname{div}_x\Bigl(W_{t_\lambda,y_\lambda}(x)\,X_\lambda(x)\Bigr),\qquad X_\lambda(x)=(y-y')+\frac{t-t'}{t_\lambda}(x-y_\lambda).
\]
Indeed $\operatorname{div}_x(W\,(y-y'))=-(y-y')\cdot\nabla_yW$, and $\operatorname{div}_x\bigl(W(x-y_\lambda)\bigr)/t_\lambda=-\partial_tW$ at $t=t_\lambda$, because $\partial_tW_{t,y}=-t^{-1}\bigl(3W_{t,y}+(x-y)\cdot\nabla_xW_{t,y}\bigr)$. Integrating in $\lambda$ and then by parts in $x$ we obtain
\begin{equation}\label{eq:6-Be}
Y_e=\int B_e\cdot\nabla_x\bigl[g_e(u_b(x))\bigr]\,\dd x,\qquad B_e=\sigma_e\int_0^1W_{t_\lambda,y_\lambda}X_\lambda\,\dd\lambda,
\end{equation}
with $\operatorname{div}B_e=-\sigma_e(W_{t,y}-W_{t',y'})$. Since $t_\lambda\ge R/2$, $\abs{y-y'}\le 40\sqrt3R$, $\abs{t-t'}\le R/2$ and $\abs{x-y_\lambda}\le\sqrt3t_\lambda$ on the support, we have $\abs{B_e}\le CR^{-2}$ and $\abs{\operatorname{div}B_e}\le CR^{-3}$. The field $B_e$ is smooth and supported in the box of radius $21R$ about the centre of $e$, hence compactly in $D_e$.

Let $f=g_e(u_b)$, a bounded smooth function of $x$. By the Gauss--Green formula for sets of finite perimeter in the open set $D_e$, applied to the compactly supported field $fB_e$ on $D_e\setminus\Omega_e$,
\begin{align*}
\Bigl|\int_{D_e\setminus\Omega_e}B_e\cdot\nabla f\,\dd x\Bigr|
&\le\Bigl|\int_{D_e\setminus\Omega_e}\operatorname{div}(fB_e)\,\dd x\Bigr|+\Bigl|\int_{D_e\setminus\Omega_e}f\operatorname{div}B_e\,\dd x\Bigr|\\
&\le C\bigl(R^{-2}\Per(\Omega_e;D_e)+R^{-3}\abs{D_e\setminus\Omega_e}\bigr),
\end{align*}
since $\Per(D_e\setminus\Omega_e;D_e)=\Per(\Omega_e;D_e)$. For a test of the second kind, $Y_e=\sigma_e\bigl(V_{g_e}(t,y;b)-V_{g_e}(t,y;b/2)\bigr)$, we write
\[
Y_e=\sigma_e\int W_{t,y}(x)\int_{b/2}^{b}\partial_{\log s}\bigl[g_e(u_s(x))\bigr]\,\dd\log s\,\dd x ,
\]
and removing $D_e\setminus\Omega_e$ from the $x$-integral costs at most $CR^{-3}\abs{D_e\setminus\Omega_e}$ by \eqref{eq:6-ubounds}. Define the retained tests $Y^\Omega_e$ by the same integrals with $x$ restricted to $\Omega_e$. By the hypotheses,
\begin{equation}\label{eq:6-retained}
\frac1k\sum_e\abs{Y_e-Y^\Omega_e}\le\frac Ck\sum_e\bigl(R^{-2}\Per(\Omega_e;D_e)+R^{-3}\abs{D_e\setminus\Omega_e}\bigr)=o(\tau_R),
\end{equation}
deterministically and uniformly. Note also the trivial bound $\abs{Y_e}\le 2\sup\abs{g_e}\le C$.

All weights used here are supported within radius $22R$ of the centres of the cells. For the restricted version one replaces $D_e$ by the open box of radius $\lambda R$, $22\le\lambda\le40$, in the integration by parts above, and intersects the domain of the penalty below with that box. No derivative of the penalty or of the mask enters the argument, so the proof is otherwise unchanged.

\medskip\noindent\emph{Step 2: the cap cutoff, the penalty and the tilted law.}
For each cell choose a smooth function $0\le\zeta_e\le1$ on $\R^3$ that vanishes on a neighbourhood of $K_{g_e}$, equals one outside $\mathcal U_{g_e}$ (that is, wherever \eqref{eq:6-cap} is not assured), and satisfies
\begin{equation}\label{eq:6-zeta}
\abs{\nabla\zeta_e}\le C\zeta_e\bigl(1+\abs{\log\zeta_e}\bigr)^{3/2}\qquad\text{where }\zeta_e>0 .
\end{equation}
For example, let $p$ be a smooth function with $p\le0$ near $K_{g_e}$ and $p\ge1$ outside $\mathcal U_{g_e}$, and let $\chi_0:\R\to[0,1]$ be smooth and nondecreasing with $\chi_0(q)=0$ for $q\le0$, $\chi_0(q)=\exp(-1/q^2)$ for $0<q\le q_0$ and $\chi_0(q)=1$ for $q\ge1$. Then $\zeta_e=\chi_0\circ p$ works: for $0<p\le q_0$ one has $\abs{\nabla\zeta_e}=2p^{-3}e^{-1/p^2}\abs{\nabla p}=2\zeta_e\abs{\log\zeta_e}^{3/2}\abs{\nabla p}$, and for $q_0\le p\le 1$ the function $\zeta_e$ is bounded below. We take these functions rotation covariant, as in Section~\ref{subsec:6-charts}, so that the constants are uniform.

Let $\nu_e$ be the unit mass at $b$ for a test of the first kind, and the normalized measure $\dd\log s/\log2$ on $[b/2,b]$ for a test of the second kind. Put
\[
\mathcal P=R^{-0.92}\sum_e\int_{\Omega_e}\int\zeta_e(u_s(x))\,\dd\nu_e(s)\,\dd x,\qquad t_*=\frac{R^{1.04}}{\tau_R},\qquad K=t_*\sum_eY_e-\mathcal P,\qquad Z=\E\,e^{K}.
\]
Suppose that the probability in the lemma exceeds $\exp(-kR^{1.035})$. Since $\zeta_e=0$ on $K_{g_e}$, the inner integral in $\mathcal P$ is at most the indicator that $u_s(x)\notin K_{g_e}$ for some $s\in I_e$, so on $\mathcal A$ we have $\mathcal P\le CkR^{0.98}$. On the event of the lemma therefore $K\ge ckR^{1.04}-CkR^{0.98}$, and
\[
\log Z\ge -kR^{1.035}+ckR^{1.04}-CkR^{0.98}\ge \tfrac c2kR^{1.04}
\]
for large $R$. Denote by $\E_K$ the expectation for the tilted law with density $e^K/Z$. Relative entropy is nonnegative, which means $\E_KK\ge\log Z$. Since $\mathcal P\ge0$ and $\abs{Y_e}\le C$, this gives $t_*\E_K\sum_eY_e\ge\log Z$ and $\E_K\mathcal P=t_*\E_K\sum_eY_e-\E_KK\le Ckt_*$. Hence
\begin{equation}\label{eq:6-tilt}
\E_K\sum_eY_e\ge\tfrac c2k\tau_R,\qquad \E_K\mathcal P\le\frac{CkR^{1.04}}{\tau_R},\qquad
\sum_e\int_{\Omega_e}\int\E_K\zeta_e(u_s(x))\,\dd\nu_e(s)\,\dd x\le\frac{CkR^{1.96}}{\tau_R}.
\end{equation}
The rest of the proof shows that the first inequality is false for large $R$.

\medskip\noindent\emph{Step 3: the physical trial state.}
Draw all the axes and, independently, one fair sign per site, to be used if the site is a defect. Denote the collection of these choices by $\alpha$ and its law by $\dd\alpha$. For fixed $\alpha$, let $\{|q\rangle\}$ be the product basis of the Fock space in which every site is empty, doubly occupied, or singly occupied with spin $\pm\frac12$ along its axis, with a fixed ordering of the sites for the fermionic signs. Given $\alpha$ and a basis configuration $q$, every outcome $m_i$ is determined, so the score is a function $K_\alpha(q)$, and we regard $K_\alpha$ as the diagonal operator with these entries. The law of the measurement is $\dd\alpha\,\abs{\langle q,\psiU\rangle}^2$. On the physical space put
\[
F_\alpha=e^{K_\alpha/2}\psiU,\qquad \rho=Z^{-1}\int|F_\alpha\rangle\langle F_\alpha|\,\dd\alpha,\qquad \mathcal D=\Tr(\rho\GU).
\]
Then $\Tr\rho=Z^{-1}\int\langle\psiU,e^{K_\alpha}\psiU\rangle\,\dd\alpha=Z^{-1}\E e^K=1$. Every $F_\alpha$ lies at half filling, since $K_\alpha$ is diagonal in an occupation basis. Sampling $\alpha$ and $q$ with weights $\abs{\langle q,F_\alpha\rangle}^2/Z=e^{K_\alpha(q)}\abs{\langle q,\psiU\rangle}^2/Z$ realizes the tilted law $\E_K$.

\medskip\noindent\emph{Step 4: oscillation of the score.}
For a site $i$, let $\omega_i(\alpha,q)$ be the maximum of $\abs{K_\alpha(q')-K_\alpha(q)}$ over all neighbours $j$ of $i$ and all configurations $q'$ that agree with $q$ outside $\{i,j\}$. Let $\mathcal V$ be the set of sites at which $\omega_i$ is not identically zero; it is contained in a bounded enlargement of the boxes $D_e$, so $\abs{\mathcal V}\le CV_*$.

Changing the configuration at $i$ and $j$ changes $m_i$, $m_j$ by $O(1)$, hence changes $u_s(x)$ by $O(b^{-3})$ for $\abs{x-i}_\infty\le b+1$ and not at all elsewhere. A value $V_g(t,y;s)$ therefore changes by at most $CR^{-3}\cdot b^3\cdot b^{-3}=CR^{-3}$, and only boundedly many tests are affected. The primitive part $t_*\sum_eY_e$ of the score thus oscillates by at most $Ct_*R^{-3}=R^{-1.96+o(1)}$.

For the penalty, fix $M_0\ge2$. We claim that, for $u,u'$ in the ball $\abs{u}\le 3/2+1$ with $\abs{u'-u}\le Cb^{-3}$,
\begin{equation}\label{eq:6-zetaosc}
\abs{\zeta_e(u')-\zeta_e(u)}\le C_{M_0}b^{-3}(\log R)^2\bigl(\zeta_e(u)+R^{-M_0}\bigr).
\end{equation}
Let $f=\zeta_e+R^{-M_0}$. Where $\zeta_e\ge R^{-2M_0}$, \eqref{eq:6-zeta} gives $\abs{\nabla\log f}\le C(1+2M_0\log R)^{3/2}\le C_{M_0}(\log R)^2$. Where $0<\zeta_e<R^{-2M_0}$, \eqref{eq:6-zeta} and the boundedness of $x^{1/2}(1+\abs{\log x})^{3/2}$ on $(0,1]$ give $\abs{\nabla\zeta_e}\le C\zeta_e^{1/2}\le CR^{-M_0}$, so $\abs{\nabla\log f}\le C$; where $\zeta_e=0$ its gradient vanishes. Integrating $\nabla\log f$ along the segment from $u$ to $u'$ and using $b^{-3}(\log R)^2=o(1)$ proves \eqref{eq:6-zetaosc}. Consequently the penalty oscillates at $i$ by at most $R^{-0.92+o(1)}\bigl(\bar\zeta_i+R^{-M_0}\bigr)$, where
\[
\bar\zeta_i=b^{-3}\sum_e\int_{\Omega_e\cap\{\abs{x-i}_\infty\le Cb\}}\int\zeta_e(u_s(x))\,\dd\nu_e(s)\,\dd x,
\]
the condition $\abs{x-i}_\infty\le Cb$ referring to all lifts of $i$. By bounded multiplicity, $\bar\zeta_i\le C$ and $\sum_i\bar\zeta_i\le CR^{0.92}\mathcal P$. In particular $\sup_{i,\alpha,q}\omega_i=o(1)$. Using $\bar\zeta_i^4\le C\bar\zeta_i$ and \eqref{eq:6-tilt},
\begin{equation}\label{eq:6-S4}
S_4:=\sum_i\E_K\omega_i^4\le CV_*R^{-7.84+o(1)}+R^{-3.68+o(1)}\Bigl(CR^{0.92}\E_K\mathcal P+CV_*R^{-4M_0}\Bigr)\le kR^{-1.72+o(1)} .
\end{equation}
The primitive part contributes $kR^{-4.84+o(1)}$, and the penalty exponent is $-4(0.92)+1.96=-1.72$.

\medskip\noindent\emph{Step 5: energy of the trial state.}
Fix $\alpha$ and write $A_\alpha=e^{K_\alpha/2}$, a positive diagonal operator with entries $A_p$. Let $G=\GU$ with matrix entries $G_{pq}$ in the basis of Step~3. Since $G\psiU=0$, we have $\langle\psiU,A_\alpha^2G\psiU\rangle=\langle\psiU,GA_\alpha^2\psiU\rangle=0$, and $[A_\alpha,[A_\alpha,G]]=A_\alpha^2G-2A_\alpha GA_\alpha+GA_\alpha^2$. Therefore
\[
\langle A_\alpha\psiU,G\,A_\alpha\psiU\rangle=-\tfrac12\langle\psiU,[A_\alpha,[A_\alpha,G]]\psiU\rangle=-\tfrac12\sum_{p,q}G_{pq}(A_p-A_q)^2\,\overline{\psi_p}\psi_q ,
\]
where $\psi_p=\langle p,\psiU\rangle$. Equivalently, the energy numerator at fixed $\alpha$ is the expectation in $F_\alpha$ of $\GU-\cosh(\ad_{K_\alpha/2})\GU$. Only the off-diagonal entries survive, and in the basis of Step~3 these come only from the hopping: the interaction is diagonal in every such basis. A hopping entry $G_{pq}$ on a bond $\{i,j\}$ connects configurations that differ only at $i$ and $j$; its modulus is at most $t$, and only boundedly many such entries lead from or into a given configuration, in every product spin basis. Writing $A_p=e^{K_p/2}$ we have $(A_p-A_q)^2\overline{\psi_p}\psi_q=4\sinh^2\bigl((K_p-K_q)/4\bigr)\overline{F_p}F_q$ with $F_p=\langle p,F_\alpha\rangle$, and $\abs{K_p-K_q}\le1$. Hence the new coefficient on the bond is at most $Ct$ times the squared oscillation of the score at either of the two configurations.

The hopping toggles the defect parity at $i$: it changes $n_i\in\{0,1,2\}$ by one, so exactly one of $p,q$ carries $d_i=(n_i-1)^2=1$. Split each pair according to this side, put the oscillation factor $\omega_i^2$ on the other side, and apply the Cauchy--Schwarz inequality in the configurations, the choices $\alpha$ and the bonds. Pairs with $i\notin\mathcal V$ do not contribute. Recalling that $\abs{F_{\alpha,q}}^2/Z$ is the tilted law, we obtain
\[
\mathcal D\le Ct\,S_4^{1/2}\Bigl(\sum_{i\in\mathcal V}\Tr(\rho\,d_i)\Bigr)^{1/2}.
\]
The local charge bound \eqref{eq:3-local} is an operator inequality on the half-filled space; applied to $\rho$ with $V=\mathcal V$ it gives $\sum_{i\in\mathcal V}\Tr(\rho d_i)\le 4U^{-1}(\mathcal D+CJ\abs{\mathcal V})\le Cr^2V_*+4\mathcal D/U$, since $J/U=r^2$. Hence $\mathcal D^2\le CJ^2S_4V_*+CJS_4\mathcal D$, using $t^2r^2=J^2$ and $t^2/U=J$. Since $S_4\le CV_*$ by Step~4, this quadratic inequality implies
\begin{equation}\label{eq:6-energy}
\frac{\mathcal D}J\le C(V_*S_4)^{1/2}\le kR^{0.64+o(1)} .
\end{equation}

\medskip\noindent\emph{Step 6: classical currents.}
On the retained set we replace each differential of $g_e$ by the right side of \eqref{eq:6-cap}. For a test of the first kind let
\[
\widetilde Y_e=\int_{\Omega_e}\sum_{j=1}^3B^j_e\,\nabla H_e(u_b)\cdot(u_b\times\partial_{x_j}u_b)\,\dd x,
\]
and for a test of the second kind let $\widetilde Y_e$ be $\sigma_e\int_{\Omega_e}W_{t,y}\int_{b/2}^{b}\nabla H_e(u_s)\cdot(u_s\times\partial_{\log s}u_s)\,\dd\log s\,\dd x$. Where $u\in \mathcal U_{g_e}$ the two integrands agree; elsewhere $\zeta_e(u)=1$, and the difference of the integrands is at most $C\abs{B_e}\abs{\nabla_xu_b}$, respectively $CW_{t,y}\abs{\partial_{\log s}u_s}$, because $g_e$, $H_e$ and their first derivatives are bounded on the ball $\abs{u}\le3/2$ of possible averages. By \eqref{eq:6-ubounds} and \eqref{eq:6-tilt}, the tilted mean error for tests of the first kind, divided by $k$, is at most
\[
\frac{C}{kbR^2}\sum_e\int_{\Omega_e}\int\E_K\zeta_e(u_s(x))\,\dd\nu_e(s)\,\dd x\le\frac{CR^{-0.04}}{b\tau_R}=o(\tau_R).
\]
For tests of the second kind the prefactor is $C/(kR^3)$, which is also sufficient.

Fold the retained integrals into the unit cubes $c(\tilde z)=\tilde z+[-\frac12,\frac12)^3$ about the points $\tilde z$ of the lifted lattice, counting lift multiplicities. A \emph{label} is a pair $(e,\tilde z)$ such that $c(\tilde z)$ meets the support of the integrand of $\widetilde Y_e$; we write $z$ for a label and also for the site of $\Lam$ onto which $\tilde z$ projects. There are $O(V_*)$ labels, and each site carries a bounded number of them. For a label of the first kind put
\[
\Phi_z=\int_{c(\tilde z)\cap\Omega_e}\sum_jR^2B^j_e(x)\,\nabla H_e(u_b(x))\cdot\bigl(u_b(x)\times b\,\partial_{x_j}u_b(x)\bigr)\,\dd x,
\]
and for a label of the second kind
\[
\Phi_z=\sigma_e\frac bR\int_{c(\tilde z)\cap\Omega_e}R^3W_{t,y}(x)\int_{b/2}^{b}\nabla H_e(u_s(x))\cdot\bigl(u_s(x)\times\partial_{\log s}u_s(x)\bigr)\,\dd\log s\,\dd x .
\]
These local real symbols satisfy $\abs{\Phi_z}\le C$ by \eqref{eq:6-ubounds}, and $\widetilde Y_e=(R/b)R^{-3}\sum_{z\text{ over }e}\Phi_z$ in both cases. By \eqref{eq:6-weights}, $\Phi_z$ depends only on the outcomes at the sites of
\[
X_z=\{i:\ \abs{i-\tilde z}_\infty\le Cb\},
\]
projected to $\Lam$; these are distinct sites of $\Lam$, since $Cb<L/2$ for large $R$. Together with \eqref{eq:6-retained} we have shown
\begin{equation}\label{eq:6-symbols}
\frac1k\E_K\sum_eY_e=\frac Rb\,V_*^{-1}\sum_z\E_K\Phi_z+o(\tau_R).
\end{equation}

\medskip\noindent\emph{Step 7: frozen scores.}
For a label $z$ let $K^{(z)}$ be obtained from $K$ by setting all outcomes in $X_z$ to zero in the averages $u_s$ entering the primitive part, and by deleting from $\mathcal P$ every summand, that is every integrand at a point $(e,x,s)$, whose smoothing support $\{i:\abs{i-x}_\infty\le s\}$ meets a lift of $X_z$. This score is independent of all outcomes, axes and coins on $X_z$. Put $\Delta_z=K^{(z)}-K$. The primitive part changes by at most $Cb^3t_*R^{-3}$, since the averages change only for $x$ in a set of volume $O(b^3)$. The deleted part $\mathcal P^{\mathrm{del}}_z$ of $\mathcal P$ is nonnegative and at most $Cb^3R^{-0.92}$, and each penalty integrand is deleted for at most $Cb^3$ labels, so $\sum_z\mathcal P^{\mathrm{del}}_z\le Cb^3\mathcal P$. From \eqref{eq:6-tilt} we obtain
\[
\sup_{z,\alpha,q}\abs{\Delta_z}\le R^{-0.92+o(1)},\qquad V_*^{-1}\sum_z\E_K\abs{\Delta_z}\le R^{-1.96+o(1)},\qquad V_*^{-1}\sum_z\E_K\abs{\Delta_z}^2\le R^{-2.88+o(1)},
\]
the last by combining the first two.

Let $\widehat\Phi_z$ be the quantization of $\Phi_z$ by the product measurement, that is, the operator $\int\Phi_z\prod_{i\in X_z}\dd\mathsf M_i$, where $\mathsf M_i$ is the local positive operator valued measure of the measurement at $i$, described explicitly in Step~8. Then $\norm{\widehat\Phi_z}\le\sup\abs{\Phi_z}\le C$. Put $F^{(z)}_\alpha=e^{K^{(z)}_\alpha/2}\psiU$. Since $e^{K^{(z)}_\alpha/2}$ acts only on the sites outside $X_z$, it commutes with the even local operator $\widehat\Phi_z$. Averaging the local measurement on $X_z$ independently of everything else therefore gives the exact equality of unnormalized means
\[
\E\bigl[e^{K^{(z)}}\Phi_z\bigr]=\int\langle F^{(z)}_\alpha,\widehat\Phi_zF^{(z)}_\alpha\rangle\,\dd\alpha .
\]
We now restore the score. Since $K_\alpha$ and $K^{(z)}_\alpha$ are diagonal in the same basis,
\[
Z^{-1}\int\norm{F^{(z)}_\alpha-F_\alpha}^2\dd\alpha=\E_K\bigl\lvert e^{\Delta_z/2}-1\bigr\rvert^2\le C\E_K\abs{\Delta_z}^2,
\]
while $Z^{-1}\int\norm{F_\alpha}^2\dd\alpha=1$ and $Z^{-1}\int\norm{F^{(z)}_\alpha}^2\dd\alpha=\E_Ke^{\Delta_z}\le C$. The differences
\[
\E\bigl[(e^K-e^{K^{(z)}})\Phi_z\bigr]=\int\sum_q\bigl(\abs{F_{\alpha,q}}^2-\abs{F^{(z)}_{\alpha,q}}^2\bigr)\Phi_z\,\dd\alpha
\]
and $\int(\langle F_\alpha,\widehat\Phi_zF_\alpha\rangle-\langle F^{(z)}_\alpha,\widehat\Phi_zF^{(z)}_\alpha\rangle)\dd\alpha$ are both bounded by $C\int\norm{F_\alpha-F^{(z)}_\alpha}(\norm{F_\alpha}+\norm{F^{(z)}_\alpha})\,\dd\alpha$. The Cauchy--Schwarz inequality in $\alpha$ gives $\abs{\E_K\Phi_z-\Tr(\rho\widehat\Phi_z)}\le C(\E_K\abs{\Delta_z}^2)^{1/2}$, and the Cauchy--Schwarz inequality over the $O(V_*)$ labels gives
\begin{equation}\label{eq:6-frozen}
V_*^{-1}\sum_z\abs{\E_K\Phi_z-\Tr(\rho\widehat\Phi_z)}\le R^{-1.44+o(1)} .
\end{equation}

\medskip\noindent\emph{Step 8: quantization of the symbols.}
At site $i$ write $m_i=\frac32n$ with a unit vector $n$, and let $\sigma$ be the uniform probability measure on $S^2$. The outcome $(a_i,\xi_i)$ has the operator valued law $\dd\sigma(a_i)(\frac12I+2\xi_ia_i\cdot S_i)$ on the singly occupied subspace, and $\dd\sigma(a_i)\frac12I$ on defects, where $S_i=0$. Since $n=2\eps_i\xi_ia_i$ and each $n$ arises from one axis for each of the two values of $\xi_i$, the local measurement of $n$ is
\[
\dd\mathsf M_i(n)=\dd\sigma(n)\bigl(I+2\eps_i\,n\cdot S_i\bigr)
\]
on the whole four-dimensional local space; the fair signs on defects give the same identity coefficient there. Local operators at distinct sites are even and commute, and the quantization of a product of functions of distinct sites is the product of the local quantizations.

Fix a unit vector $a$ and $\kappa\in\R$, and let $w_i$ be real numbers with $\abs{w_i}\le Cb^{-3}$. Put $q_i=3\kappa w_i/2$. Since $\int e^{\ii q_ia\cdot n}n\,\dd\sigma(n)$ is parallel to $a$ by symmetry, the factor $e^{\ii\kappa w_ia\cdot m_i}$ quantizes to
\[
A_iI+\ii C_iS^a_i,\qquad A_i=\int\cos(q_ia\cdot n)\,\dd\sigma(n),\qquad C_i=2\eps_i\int(a\cdot n)\sin(q_ia\cdot n)\,\dd\sigma(n),
\]
where $S^a_i=a\cdot S_i$. Thus $\abs{C_i}\le 2\abs{q_i}/3\le C\abs{\kappa}b^{-3}$. Moreover $\abs{A_i\pm\ii C_i/2}\le1$: in a state of the site polarized along $\pm a$ this operator acts as $A_i\pm\ii C_i/2$, which is the value of a characteristic function of a probability law; on defects it acts as $A_i$.

With a marked factor $m_i\cdot v$, where $v$ is a unit vector orthogonal to $a$, the quantization of $(m_i\cdot v)e^{\ii\kappa w_ia\cdot m_i}$ instead equals
\[
c_i\,S^v_i,\qquad c_i=3\eps_i\int(n\cdot v)^2\cos(q_ia\cdot n)\,\dd\sigma(n),\qquad \abs{c_i}\le1 .
\]
Indeed the identity term vanishes by the reflection $n\mapsto n-2(n\cdot v)v$, which fixes $a\cdot n$. Writing $n\cdot S_i=(n\cdot a)S^a_i+(n\cdot v)S^v_i+(n\cdot v')S^{v'}_i$ with $v'=a\times v$, the first and third components vanish by the reflections in $v$ and in $v'$, and the sine part of the second vanishes under $n\mapsto-n$. The coefficient $c_i$ is the same for the two transverse directions $v$, $v'$, and it is even in $\kappa$, as is $A_i$, while $C_i$ is odd in $\kappa$.

Let $(v_1,v_2,a)$ be a positively oriented orthonormal basis, and $S^\pm=S^{v_1}\pm\ii S^{v_2}$. For a symbol of the form $a\cdot(u\times\partial_\star u)$ with $u=\sum_iw_im_i$ and $\partial_\star u=\sum_jw'_jm_j$, where $\partial_\star$ denotes $b\partial_{x_j}$ or $\partial_{\log s}$ and $w'_j=\partial_\star w_j$, we have $a\cdot(u\times\partial_\star u)=\sum_{i\ne j}w_iw'_j\bigl((m_i\cdot v_1)(m_j\cdot v_2)-(m_i\cdot v_2)(m_j\cdot v_1)\bigr)$; same-site cross products vanish. Since $S^{v_1}_iS^{v_2}_j-S^{v_2}_iS^{v_1}_j=\frac\ii2(S^+_iS^-_j-S^+_jS^-_i)$, the quantization of $a\cdot(u\times\partial_\star u)$ times the Fourier factor $e^{\ii\kappa a\cdot u}=\prod_\ell e^{\ii\kappa w_\ell a\cdot m_\ell}$ is
\begin{equation}\label{eq:6-pair}
\sum_{i\ne j}\frac{\ii}{2}\,w_iw'_jc_ic_j\,\bigl(S^+_iS^-_j-S^+_jS^-_i\bigr)\prod_{\ell\ne i,j}\bigl(A_\ell I+\ii C_\ell S^a_\ell\bigr),
\end{equation}
a sum over distinct marked sites of real multiples of $\ii(S^+_iS^-_j-S^+_jS^-_i)\prod_{\ell\ne i,j}(A_\ell I+\ii C_\ell S^a_\ell)$ in the axis $a$. The sum of the absolute pair weights is at most $C\sum_i\abs{w_i}\sum_j\abs{w'_j}\le C$ by \eqref{eq:6-weights}.

We use these formulas in the Fourier representation of $\nabla H_e$. Write $\widehat H(\xi)=\int H(u)e^{-\ii\xi\cdot u}\dd u$. The Gevrey bound and $n$ integrations by parts in a coordinate $u_j$ with $\abs{\xi_j}\ge\abs{\xi}/\sqrt3$ give $\abs{\widehat H(\xi)}\le C^{n+1}(n!)^{11/10}(\abs\xi/\sqrt3)^{-n}$; optimizing in $n$ gives
\[
\abs{\widehat H(\xi)}\le C\exp(-c_1\abs\xi^{10/11}).
\]
Hence $\nabla H(u)=(2\pi)^{-3}\int\ii\xi\,\widehat H(\xi)e^{\ii\xi\cdot u}\dd\xi$ with an absolutely convergent integral, and the part of the integral with $\abs\xi>(\log R)^{9/8}$ is $O(R^{-A})$ for every fixed $A$, including the factor $\abs\xi$, since $(\log R)^{(9/8)(10/11)}/\log R\to\infty$. We truncate there; the error in each symbol is $O(R^{-A})$ in the supremum norm, hence also for its quantization. Since $H$ is real and odd, $\widehat H(-\xi)=\overline{\widehat H(\xi)}=-\widehat H(\xi)$, so $\ii\widehat H$ is real. We integrate over lines through the origin, writing $\xi=\kappa a$ with a signed radial coordinate $\kappa$ and a fixed axis $a$ on a hemisphere, so that $\dd\xi=\kappa^2\dd\kappa\,\dd\sigma_2(a)$ with surface measure $\sigma_2$. The paired coefficient $\ii\kappa\widehat H(\kappa a)$ is real and even in $\kappa$. Under $\kappa\mapsto-\kappa$ the coefficients $A_\ell$, $c_i$ are unchanged and $C_\ell$ changes sign, so the spectator product in \eqref{eq:6-pair} is replaced by its complex conjugate; in the eigenbasis of the $S^a_\ell$ it is diagonal. Pairing opposite Fourier vectors thus leaves only the real part of the diagonal entries of the spectator product, which is the operation $\mathfrak r$ in the definition of the elementary operators of Theorem~\ref{thm:currents}.

In conclusion, for each axis $a$ on the hemisphere there are operators $T_{z,a}$, real linear combinations and integrals of the elementary operators of Theorem~\ref{thm:currents} in the axis $a$, with coefficients $a_\ell=A_\ell$ and $c_\ell=C_\ell$, such that
\[
\widehat\Phi_z=\int\ii\,T_{z,a}\,\dd\sigma_2(a)+O(R^{-A})\qquad\text{in operator norm}.
\]
The radial integral over $\abs\kappa\le(\log R)^{9/8}$, the windows, the mask, the width integration and the site-pair weights have uniformly bounded total coefficient mass per label. The sites of $T_{z,a}$ lie in $X_z$, the marked pair is distinct and excluded from the spectator set, which has at most $Cb^3$ sites, and $\abs{C_\ell}\le C(\log R)^{9/8}b^{-3}$, $\abs{A_\ell\pm\ii C_\ell/2}\le1$. Our $b$ is within a factor two of the scale $\lfloor L_1/L_2^4\rfloor$ specified in Theorem~\ref{thm:currents}, so these support and spectator bounds fit that theorem.

\medskip\noindent\emph{Step 9: application of Theorem~\ref{thm:currents} and conclusion.}
Fix $C_0$ so large that the bounds just listed hold with $C_0$, a constant $W_0$ bounding the coefficient mass per label, and a large fixed $A$. For each axis $a$ the family of labels $z$ with the operators $T_{z,a}$ satisfies the hypotheses of Theorem~\ref{thm:currents}, with $M=O(V_*)$ labels and a bounded number of centres at each site. Put $Q_a=\sum_z\ii\,T_{z,a}$. The bound \eqref{eq:4-main} holds for every unit vector of the half-filled space, and $\rho$ is a convex combination of the unit vectors $F_\alpha/\norm{F_\alpha}$; by convexity
\[
h\,\abs{\Tr(\rho Q_a)}\le\tau\,\mathcal D+M\bigl(h^2W_*(R)+hR^{-A}\bigr),\qquad h=R^{-11/10},
\]
where $\tau$ is the time coefficient of that theorem. In both of its regimes $\tau\le 1/J$, because $s\le1$ there and $J\le U$. Integrating over $a$, dividing by $hV_*$ and using \eqref{eq:6-energy} and $W_*(R)=R^{o(1)}$ we obtain
\[
V_*^{-1}\Bigl|\sum_z\Tr(\rho\widehat\Phi_z)\Bigr|\le C\frac{\mathcal D}{JhV_*}+R^{-1.1+o(1)}+O(R^{-A})\le R^{-1.26+o(1)}+R^{-1.1+o(1)} .
\]
Together with \eqref{eq:6-frozen} this gives $V_*^{-1}\abs{\sum_z\E_K\Phi_z}\le R^{-1.1+o(1)}$, and then \eqref{eq:6-symbols} gives
\[
\frac1k\E_K\sum_eY_e\le\frac Rb\,R^{-1.1+o(1)}+o(\tau_R)=o(\tau_R).
\]
This contradicts the first inequality in \eqref{eq:6-tilt} for large $R$. Hence the probability in the lemma is at most $\exp(-kR^{1.035})$. All the thresholds for $R$ used above depend only on $c$, $C$, the kernel, the chart family and the rates in the hypotheses, and $r\le r_0$ entered only through Theorem~\ref{thm:currents}.
\end{proof}

%% file: figs/fig_cap.tex
\begin{tikzpicture}[scale=1.9, font=\small]
\fill[gray!15] (0,0) -- (40:1) arc (40:140:1) -- cycle;
\fill[gray!45] (0,0) -- (62:1) arc (62:118:1) -- cycle;
\draw[thick] (0,0) circle (1);
\draw (0,0) -- (40:1); \draw (0,0) -- (140:1);
\draw[densely dotted] (0,0) -- (62:1); \draw[densely dotted] (0,0) -- (118:1);
\fill (90:1) circle (0.9pt) node[above=1pt]{$a$};
\fill (270:1) circle (0.9pt) node[below=1pt]{$-a$};
\node at (90:0.7) {$K_g$};
\draw[gray] (-1.9,0) -- (1.9,0);
\coordinate (P) at (60:1);
\coordinate (S) at (270:1);
\draw[gray, dashed] (S) -- ($(S)!1.0!(P)$);
\fill (P) circle (0.7pt);
\node[gray, font=\footnotesize] at (1.55,-0.12) {chart $g_a$};
\node[anchor=west, align=left, font=\footnotesize] at (1.15,0.95) {buffered\\ angular cap};
\draw[-{Stealth[length=1.4mm]}] (1.13,0.95) -- (42:1.03);
\node[anchor=east, align=right, font=\footnotesize] at (-1.12,-0.75) {$\zeta=1$ off the\\ buffered cap};
\draw[-{Stealth[length=1.4mm]}] (-1.1,-0.75) -- (215:1.02);
\end{tikzpicture}

%% file: sec7_exceptional.tex
\section{Controlling the exceptional set}\label{sec:exceptional}

In the induction of Section~\ref{sec:scales} a cell of side $R$ is analysed through its subcells. Some subcells fail their conditions, and the tests of Lemma~\ref{lem:angular} must be applied on a retained set which avoids them. The following deterministic lemma organizes this. Bad cells at large subscales are covered by a mask of small volume and small boundary area; bad cells at small subscales are left in place, since their total volume is negligible. Two grids of intermediate scales provide good paths along which the conditions can be chained. The lemma also counts the possible masks, so that a union bound over them is affordable.

The grids are defined through a potential which is large near the bad cells. A cell is called low if the potential is small at its centre. Low cells are far from the bad cells in an averaged sense, and two low cells can be joined by a path of good cells along two random segments.

\begin{lemma}[Two spatial grids]\label{lem:grids}
Let $R$ be dyadic, let $Q$ be a cube of side $R$, and write $Q_j$ for the concentric cube of half-side $jR$. Use a common axis-aligned nested dyadic grid and lift periodic data to Euclidean space. Let $b$ be the dyadic floor of $\log R/(\log\log R)^4$. For each dyadic $s$ with $b/2\le s\le R/2$ mark a collection $\mathcal B_s$ of bad $s$-cells, and call the other $s$-cells good. Suppose that, for a constant $D$, at each such scale at most $D(R/s)^{1.06}$ cells of $\mathcal B_s$ lie in the cube $Q_{200}$ of half-side $200R$ about the centre of $Q$. Put
\[
\tau_R=(\log R)^{-4},\quad K_0=(\log R)^{3.2},\quad K_1=(\log R)^{4.8},\quad \ell_i=\dyadfloor{R/K_i},\quad n_i=R/\ell_i\quad(i=0,1).
\]
If $R$ is sufficiently large in terms of $D$, there are two nonnegative potentials $V_i$ on the grids of side $\ell_i$, thresholds $\vartheta_i$ bounded above and below by positive absolute constants, and a cubical mask $M$ with the following properties. Call an $\ell_i$-cell \emph{low} if $V_i\le\vartheta_i$ at its centre, and \emph{high} otherwise.
\begin{enumerate}[label=\textup{(\arabic*)}]
\item Any two low coarse cells whose centres belong to $Q_{46}$ can be joined by a face-adjacent path of $O(K_0)$ good coarse cells. For each unmasked fine cell centred in $Q_{45}$ there is a fine cell $z$ at distance at most $CRK_0^{-0.45}$ from its centre such that all ancestors of $z$ at dyadic scales from $\ell_1$ to $\ell_0$, including $z$ itself, are good. Both $z$ and its $\ell_0$-ancestor are low on their respective grids. There is a face-adjacent path from the given fine cell to $z$ consisting of $O(K_1K_0^{-0.45})$ good fine cells. All these paths stay in the working cube $Q_{200}$.
\item In $Q_{45}$, the mask $M$ covers all high fine cells and every marked bad cell at any dyadic scale $R^{0.4}\le s\le R/K_1$. Its relative volume and its boundary area in $Q_{45}$, divided by $R^3$ and $R^2$ respectively, are both $o(\tau_R)$. The union in $Q_{45}$ of the marked cells with $b/2\le s<R^{0.4}$ has relative volume at most $R^{-1.1}$.
\item For a prescribed $Q$ and grid, the number of possible masks is $\exp(o(R))$. The bounds in \textup{(1)}--\textup{(3)} and the two little-$o$ estimates are uniform in the marked configurations for each fixed $D$.
\end{enumerate}
The same conclusions hold if good paths must avoid a fixed number of additional layers of cells around each truly bad cell, if the ancestors in \textup{(1)} must avoid those layers, or if the mask must cover them. The constants may then depend on that fixed number. Boundary area in $Q_{45}$ means perimeter relative to the open cube $Q_{45}$, so that no artificial boundary created by a choice of fundamental domain is counted.
\end{lemma}

Here the coarse grid is the grid of side $\ell_0$, the fine grid that of side $\ell_1$; note $\ell_1<\ell_0$, $K_i\le n_i<2K_i$, and $\ell_1\le R/K_1<2\ell_1$, so that the dyadic scales $s\le R/K_1$ are exactly those with $s\le\ell_1$. A path is face-adjacent if consecutive cells share a face. The ancestor of a cell at a larger dyadic scale is the unique cell of that scale containing it.

\begin{proof}
Throughout, $C$ and $c$ denote constants that depend at most on $D$ and on the fixed number $\lambda$ of additional layers, if any; for $\lambda=0$ the statements are as given. We first fix the number of layers $\lambda$; the potentials, paths and mask below are formed with $\lambda$-layer enlargements of the bad cells wherever the variant of the lemma requires it.

\medskip\noindent\emph{Step 1: the potentials.}
Translate the centre of $Q$ to the origin. On the grid of side $\ell_i$ we measure positions in grid units, identifying the cell centres with $\Z^3$ after a fixed translation. Let $\mathcal B_i\subset\Z^3$ be the set of indices of the bad $\ell_i$-cells centred in $[-75R,75R]^3$. By hypothesis $\abs{\mathcal B_i}\le D(R/\ell_i)^{1.06}=Dn_i^{1.06}$. Fix a Lipschitz function $\chi$ on $[0,\infty)$ with values in $[0,1]$, equal to one on $[0,120]$ and to zero on $[124,\infty)$. Define
\[
w_n(v)=(1+\abs v_\infty)^{-2}\chi(\abs v_\infty/n),\qquad V_i(p)=\sum_{v\in\mathcal B_i}w_{n_i}(p-v)\qquad(p\in\Z^3).
\]
In particular $V_i\ge1$ at each index in $\mathcal B_i$. We claim that for every finite set $E\subset\Z^3$ and every $v\in\Z^3$,
\begin{equation}\label{eq:7-sumbound}
\sum_{p\in E}(1+\abs{p-v}_\infty)^{-2}\le C\abs E^{1/3}.
\end{equation}
Let $h=\lceil\abs E^{1/3}\rceil$. The points $p$ with $\abs{p-v}_\infty=j$ number at most $C(1+j)^2$, so the summands with $\abs{p-v}_\infty\le h$ contribute at most $\sum_{j\le h}C=C(h+1)$. The remaining summands are each less than $(1+h)^{-2}$, and there are at most $\abs E$ of them, so they contribute at most $\abs E(1+h)^{-2}\le\abs E^{1/3}$. This proves \eqref{eq:7-sumbound}.

Now let $\vartheta>0$ and $E=\{V_i>\vartheta\}$, a finite set. Then
\[
\vartheta\abs E\le\sum_{p\in E}V_i(p)=\sum_{v\in\mathcal B_i}\sum_{p\in E}w_{n_i}(p-v)\le C\abs{\mathcal B_i}\,\abs E^{1/3}
\]
by \eqref{eq:7-sumbound}, and therefore
\begin{equation}\label{eq:7-grid}
\#\{V_i>\vartheta\}\le C\vartheta^{-3/2}\abs{\mathcal B_i}^{3/2}.
\end{equation}

\medskip\noindent\emph{Step 2: total variation and the choice of thresholds.}
The discrete total variation of $w_n$ is at most $C\log(2n)$. Indeed $w_n(v)=f(\abs v_\infty)$ with $f(\varrho)=(1+\varrho)^{-2}\chi(\varrho/n)$, and a nearest-neighbour step changes $\abs v_\infty$ by at most one. At max-distance $j$ the difference is at most $C(1+j)^{-3}$ on the support, plus $Cn^{-1}(1+j)^{-2}$ in the annulus $120n-1\le j\le124n$ where the cutoff varies. There are $C(1+j)^2$ points at max-distance $j$, so the first contribution sums to $C\sum_{j\le 124n}(1+j)^{-1}\le C\log(2n)$ and the second to $Cn^{-1}\cdot n=C$. By the triangle inequality,
\begin{equation}\label{eq:7-TV}
\sum_{p\in\Z^3}\sum_{j=1}^3\abs{V_i(p+e_j)-V_i(p)}\le C\abs{\mathcal B_i}\log(2n_i).
\end{equation}

Choose a small fixed $\eta_0\in(0,1/4)$, as specified in Step~4, and put $\vartheta_0=\eta_0$. A grid edge $\{p,p+e_j\}$ crosses the level set of $V_1$ at height $\vartheta$, that is, has exactly one endpoint in $\{V_1>\vartheta\}$, only for $\vartheta$ between $V_1(p)$ and $V_1(p+e_j)$. Integrating the number of crossing edges over $\vartheta\in[\eta_0/2,\eta_0]$ therefore gives at most the left side of \eqref{eq:7-TV}. Since this number is a step function of $\vartheta$ with finitely many values, we may choose $\vartheta_1\in[\eta_0/2,\eta_0]$ minimizing it, and among the minimizers the smallest; then the high fine set $\{V_1>\vartheta_1\}$ has at most
\[
C\eta_0^{-1}\abs{\mathcal B_1}\log(2n_1)\le Cn_1^{1.06}\log(2n_1)
\]
boundary faces. For a fixed set $\mathcal B_1$ this is a deterministic choice of the high set. By \eqref{eq:7-grid} the number of high cells on either grid is at most $C\eta_0^{-3/2}D^{3/2}n_i^{1.59}$, and each has volume $\ell_i^3=R^3n_i^{-3}$. Hence the total volume of the high cells, divided by $R^3$, is at most
\begin{equation}\label{eq:7-highvol}
Cn_i^{-1.41}\qquad\text{on either grid.}
\end{equation}

\medskip\noindent\emph{Step 3: paths along two random segments.}
Fix $i\in\{0,1\}$ and consider two low cells whose centres $p,q$ lie in $Q_{46}$, measuring positions in grid units. Write $\Delta=\abs{p-q}_\infty$ and suppose $\Delta\ge1$. Choose a point $Z$ uniformly from the Euclidean ball of radius $\Delta/4$ about the midpoint of $p$ and $q$, and join $p$ and $q$ to $Z$ by straight segments.

The distribution of the direction of $Z-p$ has a density bounded by an absolute constant with respect to surface measure on the unit sphere. Indeed the sampling ball has volume $c\Delta^3$, it lies within distance $C\Delta$ of $p$, and on each ray from $p$ its contribution is bounded by $\int_0^{C\Delta}r^2\,\dd r$. The same holds from $q$. A cube of fixed side about a point $v$ subtends at $p$ a solid angle at most $C(1+\abs{p-v}_\infty)^{-2}$: at bounded distance we use the full sphere, and beyond twice the diameter of the cube its directions lie in a cap of angular radius $C/\abs{p-v}_\infty$. Consequently the probability that the segment from $p$ to $Z$ meets such a cube is at most $C(1+\abs{p-v}_\infty)^{-2}$, and similarly for $q$.

In physical coordinates the segments stay in $[-69R,69R]^3$, because $p,q\in[-46R,46R]^3$ and $Z$ lies within $\Delta/4\le 23R$ (in physical units) of the midpoint. Every bad $\ell_i$-cell that the segments could meet, even after enlargement by $\lambda$ layers, is centred in $[-70R,70R]^3$ for large $R$ and so belongs to $\mathcal B_i$. Its index $v$ satisfies $\abs{p-v}_\infty\le(69R+46R+(\lambda+1)\ell_i)/\ell_i\le 116n_i$, so $v$ lies in the region where the cutoff $\chi(\abs{p-v}_\infty/n_i)$ equals one, and likewise from $q$. Hence $w_{n_i}(p-v)=(1+\abs{p-v}_\infty)^{-2}$, and the union bound for all such obstacles on both segments is at most
\[
C\bigl(V_i(p)+V_i(q)\bigr)\le 2C\eta_0<1
\]
after choosing $\eta_0$ small enough. Here we used that $p$ and $q$ are low, $V_i\le\vartheta_i\le\eta_0$. For almost every $Z$ neither segment meets a grid edge or corner, and $Z$ lies in the interior of a cell. Therefore, with positive probability, the segments meet no enlarged bad cell and cross from cell to cell only through the interiors of faces. The cells visited, in order, then form a face-adjacent path of good cells from $p$ to $q$. Each segment has length at most $C\Delta$ in every coordinate, so it crosses at most $C(1+\Delta)$ coordinate grid planes, and the path has at most $C(1+\Delta)$ cells. If $p=q$ we use the single cell, which is good because low cells centred in $[-75R,75R]^3$ cannot be bad: bad cells have $V_i\ge1>\vartheta_i$. This proves the path estimate $C(1+\Delta)$ on either grid. Intermediate cells are only required to be good, not low. All visited cells lie in $[-70R,70R]^3\subset Q_{200}$.

For two low coarse cells with centres in $Q_{46}$ we have $\Delta\le 92n_0\le 184K_0$, which gives the first assertion of (1).

\medskip\noindent\emph{Step 4: anchors.}
Let $x$ be the centre of an unmasked fine cell in $Q_{45}$. Since the mask will cover all high fine cells, $V_1(x)\le\vartheta_1$. We exclude as possible anchor locations the high cells of either grid, and the bad cells at every dyadic scale $s$ from $\ell_1$ to $\ell_0$ that meet $Q_{46}$, together with their $\lambda$-layer enlargements about their centres. By nestedness each of these excluded sets is a union of fine cells. By \eqref{eq:7-highvol} and the hypothesis, the total excluded volume, divided by $R^3$, is at most
\[
C\Bigl(n_0^{-1.41}+n_1^{-1.41}+\sum_{\ell_1\le s\le\ell_0}D\Bigl(\frac Rs\Bigr)^{1.06}\Bigl(\frac sR\Bigr)^{3}\Bigr)\le C\bigl(n_0^{-1.41}+n_1^{-1.41}+n_0^{-1.94}\bigr)\le C(\log R)^{-4.51}.
\]
Here and below sums over $s$ are over dyadic values, and the geometric sum is bounded by a multiple of its largest term $(\ell_0/R)^{1.94}=n_0^{-1.94}$.

Consider the cube about $x$ of radius $RK_0^{-0.45}/2$. Since $RK_0^{-0.45}/\ell_1\ge K_1K_0^{-0.45}=(\log R)^{3.36}$ tends to infinity, the fine cells fully inside this cube have total volume at least $cR^3K_0^{-1.35}=cR^3(\log R)^{-4.32}$. This exceeds the excluded volume for all sufficiently large $R$. A remaining fine cell $z$ in this cube is therefore not high, its coarse ancestor is not high, and none of its ancestors at the scales from $\ell_1$ to $\ell_0$ is bad or within $\lambda$ layers of a bad cell; here we used that these ancestors meet $Q_{46}$. Thus $z$ and its $\ell_0$-ancestor are low on their grids, all the indicated ancestors are good, and both $z$ and its coarse ancestor have centres in $Q_{46}$. The distance from $x$ to the centre of $z$ is at most $CRK_0^{-0.45}$. Applying the path estimate of Step~3 to $x$ and $z$ on the fine grid gives a path of length $O(1+n_1K_0^{-0.45})=O(K_1K_0^{-0.45})$. This proves (1).

\medskip\noindent\emph{Step 5: the mask.}
Let $M$ be the union of the high fine cells and of the bad $s$-cells with $R^{0.4}\le s\le\ell_1$ centred in $[-75R,75R]^3$. If fixed layers are required, take the prescribed $\lambda$-layer enlargements before forming the union. A $\lambda$-layer enlargement of the fine high set is a union of at most $(2\lambda+1)^3$ translates of it, so its volume and perimeter increase at most by that factor. A marked cell of side at most $\ell_1$ that meets $Q_{45}$ is centred in $[-75R,75R]^3$, so in $Q_{45}$ the mask covers every relevant marked cell, as well as all high fine cells. From \eqref{eq:7-highvol} and summation over the bad cells,
\[
\frac{\abs M}{R^3}\le C\Bigl(n_1^{-1.41}+\sum_{R^{0.4}\le s\le\ell_1}\Bigl(\frac sR\Bigr)^{1.94}\Bigr)\le C\bigl(n_1^{-1.41}+n_1^{-1.94}\bigr).
\]
The perimeter of a union is at most the sum of the perimeters of its constituents. The fine high set contributes its number of boundary faces times $\ell_1^2$, which by Step~2 is at most $Cn_1^{1.06}\log(2n_1)\,R^2n_1^{-2}$, and an enlarged bad $s$-cell contributes at most $Cs^2$. Thus, even in the full lift,
\[
\frac{\Per(M)}{R^2}\le C\Bigl(n_1^{-0.94}\log(2n_1)+\sum_{R^{0.4}\le s\le\ell_1}\Bigl(\frac sR\Bigr)^{0.94}\Bigr)\le Cn_1^{-0.94}\log(2n_1).
\]
Since $n_1\ge K_1=(\log R)^{4.8}$ and $4.8\times0.94=4.512>4$, both bounds are $o(\tau_R)$, uniformly in the marked configuration. The smaller marked cells with $b/2\le s<R^{0.4}$, including fixed enlargements, have total volume in $Q_{200}$ at most
\[
CR^3\sum_{s<R^{0.4}}\Bigl(\frac sR\Bigr)^{1.94}\le CR^3R^{-0.6\times1.94}=CR^{3-1.164},
\]
which is at most $R^{-1.1}$ times the volume of $Q_{45}$ for large $R$. This proves (2).

\medskip\noindent\emph{Step 6: counting the masks.}
The mask is determined by the sets $\mathcal B_1$ and $\mathcal B_s$, $R^{0.4}\le s\le\ell_1$, restricted to cells centred in $[-75R,75R]^3$, together with the high fine set. The fine potential uses at most $Dn_1^{1.06}$ indices among $O(n_1^3)$ positions. For given data, the high set $\{V_1>\vartheta\}$ takes at most $O(n_1^3)+1$ values as $\vartheta$ varies, since $V_1$ is supported in a cube of side $O(n_1)$ in grid units and so takes at most that many values; this bound covers any choice of the threshold. At each masked scale there are at most $D(R/s)^{1.06}$ chosen positions among $O((R/s)^3)$. A choice of at most $m$ points among $m'$ positions can be encoded by an $m$-tuple of elements of the positions padded with a dummy element, so the number of such choices is at most $(1+m')^m$. Hence the logarithm of the number of possible masks is at most
\[
CDn_1^{1.06}\log(2n_1)+C\log(2n_1)+CD\log(2R)\sum_{R^{0.4}\le s\le\ell_1}\Bigl(\frac Rs\Bigr)^{1.06}.
\]
The dyadic sum is $O\bigl((R^{0.6})^{1.06}\bigr)=O(R^{0.636})$, and $n_1\le 2(\log R)^{4.8}$, so this bound is $o(R)$. This proves (3).

\medskip\noindent\emph{Step 7: periodic data.}
Periodic data are lifted throughout this construction. If $L/R$ has a positive lower bound, any site of the torus occurs in the working cube $Q_{200}$ at most a bounded number of times, and otherwise at most once. The hypothesis concerns bad cells in that lift, so neither winding nor a choice of coordinate seam enters the path argument. Finally, in all statements involving perimeter we may replace the perimeter of $M$ by its perimeter relative to $Q_{45}$, which is not larger.
\end{proof}

%% file: sec8_scales.tex
\section{Passage to arbitrary scales}\label{sec:scales}

In this section we combine Theorem~\ref{thm:seed}, Lemma~\ref{lem:angular} and Lemma~\ref{lem:grids} into a multiscale induction and prove Theorem~\ref{thm:main} for $d=3$. The induction controls, for every dyadic scale $R$ up to the size of the torus, the probability that many disjoint cells of side $R$ fail a regularity condition. At small scales the condition is the good condition of Theorem~\ref{thm:seed}, which we call the seed condition. At larger scales it is a regular condition, which requires that the local averages have a definite length and nearly constant direction, and that smoothed chart coordinates of the fine-scale averages vary little. The deterministic core of the induction (Section~\ref{subsec:8-step}) shows that a cell whose subcells mostly satisfy their conditions either satisfies its own regular condition, with a slightly smaller direction tolerance, or carries a large test of the kind treated in Lemma~\ref{lem:angular}. Section~\ref{subsec:8-prob} turns this into the probability estimate \eqref{eq:8-prob}, and Section~\ref{subsec:8-init} starts the induction and fixes the constants.

All constants in this section are independent of the volume. We work with the classical law of the product measurement of Section~\ref{sec:measurement}, and use the notation of Section~\ref{subsec:6-notation}: the outcomes $m_i$, the normalized lattice averages $u_t(y)$, the continuous kernel $W_{t,y}$, and the dyadic floor $\dyadfloor{\cdot}$. Put
\[
b(R)=\dyadfloor{\frac{\log R}{(\log\log R)^4}},\qquad \tau_R=(\log R)^{-4},\qquad W_{t,y}(x)=t^{-3}\phi((x-y)/t).
\]
Here $W$ is integrated in continuous space, while $u_t(y)$ uses the discrete normalization. We use periodic lifts throughout, and all centres may be real. For a cell of side $R$ we denote by $Q_j$ the concentric cube of half-side $jR$, as in Lemma~\ref{lem:grids}. A dyadic integer is an integral power of two.

\subsection{Local coordinates}\label{subsec:8-coord}

Write $n_t(y)=u_t(y)/\abs{u_t(y)}$ where $u_t(y)\ne0$. Choose a small $0<\eta<1/100$, as specified in Section~\ref{subsec:8-init}. Fix a finite net $\mathcal N_\eta\subset S^2$ of mesh $\eta/10$ in chordal distance, so that every unit vector lies within $\eta/10$ of a point of $\mathcal N_\eta$. About each $a\in\mathcal N_\eta$ take the oriented stereographic chart $g_a=(g_{a,1},g_{a,2})$ with pole at $-a$ constructed in Section~\ref{subsec:6-charts}. We regard $g_a$ as a pair of real scalar functions of $u\in\R^3$. On the compact set
\[
K_a=\{u:\ \abs u\in[c_0/3,1.6],\ \abs{u/\abs u-a}\le1/2\}
\]
it depends only on $u/\abs u$, and it is extended smoothly to all of $\R^3$ with bounded derivatives. Here $c_0=0.07$ is the constant of Theorem~\ref{thm:seed}. Each component $g$ of $g_a$ has, on the open neighbourhood $\mathcal U_a$ of $K_a$, the identity
\begin{equation}\label{eq:8-chart}
dg(u)[v]=\nabla H(u)\cdot(u\times v)\qquad(v\in\R^3),
\end{equation}
where $H$ is the potential of Section~\ref{subsec:6-charts}; this is \eqref{eq:6-cap}. Recall how it arises: in the conformal coordinates one takes the harmonic conjugate $\vartheta$, with sign chosen so that $\nabla_S\vartheta=n\times\nabla_Sg$, and puts $H(u)=\vartheta(n)/\abs u$; the radial derivative drops out. One then multiplies by a compactly supported Gevrey cutoff of order $11/10$ equal to one near $K_a$ and supported away from the opposite cap and the origin, and extends oddly by subtracting the reflected function. All constants of the chart family are fixed before the choice of scales, and are uniform over $a$ by rotation covariance. We use Euclidean norms also in the charts. All charts are identically scaled: the stereographic scale factor of $g_a$ at a direction $n$ equals $2/(1+a\cdot n)$. Let $\Lambda_0$ be a Lipschitz bound for the inverse coordinates $\gamma_a^{-1}$ on the images $\gamma_a(\{\abs{n-a}\le1/2\})$, which are discs; by rotation covariance it does not depend on $a$.

For a cell of side $R$ with centre $z$ write
\[
V^a_s(t,y)=\int W_{t,y}(x)\,g_a(u_s(x))\,\dd x\in\R^2,\qquad I_R(z)=\{(t,y):\ R/2\le t\le R,\ \abs{y-z}_\infty\le20R\},
\]
and we write $I_R=I_R(z)$ when the cell is clear from the context.

\emph{Seed condition.} A cell of side $s$ with centre $z$ satisfies the seed condition if it is good in the sense of Theorem~\ref{thm:seed}: with $D_z=\{(t,y):\ s/4\le t\le s,\ \abs{y-z}_\infty\le30s\}$,
\[
\inf_{D_z}\abs{u_t(y)}\ge c_0,\qquad \sup_{(t,y),(t',y')\in D_z}\abs{u_t(y)-u_{t'}(y')}\le(\log s)^{-30}.
\]
Note that $I_s(z)\subset D_z$.

\emph{Regular condition.} Let $m\ge c_0/2$ and $\sigma>0$. A cell of side $R$ with centre $z$ satisfies the regular condition with parameters $(m,\sigma)$ if, first, $\abs{u_t(y)}\ge m$ on $I_R$ and the set of directions $\{n_t(y):(t,y)\in I_R\}$ has diameter at most $C_1\sigma$; and second, for every $a\in\mathcal N_\eta$ within distance $\eta$ of at least one of these directions,
\begin{align}
\sup_{I_R}\bigl\lvert g_a(u_t(y))-V^a_{b(R)}(t,y)\bigr\rvert&\le\sigma,\label{eq:8-conv}\\
\diam_{I_R}V^a_{b(R)}&\le\tau_R,\label{eq:8-diam}\\
\sup_{I_R}\bigl\lvert V^a_{b(R)}(t,y)-V^a_{b(R)/2}(t,y)\bigr\rvert&\le\tau_R.\label{eq:8-width}
\end{align}
We say that such charts are \emph{required} at the cell. We fix $C_1>10\Lambda_0$, and we shall always have $C_1\sigma<1/100$.

Fix $\theta$ strictly between $1-c_0/3$ and $1$. Write $\sigma_j=\sigma_0\theta^j$, with $\sigma_0>0$ sufficiently small, and put
\begin{equation}\label{eq:8-mj}
m_j=c_0-C_2\sum_{i=0}^j\sigma_i^2\quad(j\ge0),\qquad m_{-1}=c_0 .
\end{equation}
The regular condition of index $j$ is the regular condition with parameters $(m_j,\sigma_j)$. The index will count iterations of the slowly growing function $b$.

\subsection{One step of the deterministic argument}\label{subsec:8-step}

Here are the precise scale rules for a cell $Q$ of side $R$. Subscales range over the dyadic integers $s$ with $b(R)/2\le s\le R/2$.
\begin{enumerate}[label=\textup{(\roman*)}]
\item The parent has index zero. All subscales at or below a specified cutoff use the seed condition, and all those above it use the regular condition with index zero. The cutoff is at least $b(R)$.
\item The parent has index $j\ge1$. All subscales use the regular condition, with indices nondecreasing as the scale increases. The index at $b(R)$ is $j-1$, and all indices are at most $j$.
\end{enumerate}
The indices will satisfy
\begin{equation}\label{eq:8-sigma}
(\log b(R))^{-1}+(\log R)^{-0.6}=o(\sigma_j^2).
\end{equation}
All small-error requirements below are uniform as the smallest allowed parent size tends to infinity.

Take the nested dyadic cells of a fixed grid in the lift at the subscales, and mark as bad those that fail their respective conditions. The following lemma is the deterministic alternative.

\begin{lemma}\label{lem:alternative}
Let $Q$ be a cell of side $R$ with index $j$, with subscale conditions assigned by \textup{(i)} or \textup{(ii)}, and assume \eqref{eq:8-sigma} with a rate that is uniform in $j$. Suppose that the marked subcells satisfy the count hypothesis of Lemma~\ref{lem:grids} for a fixed large $D$, and let $M$ be the mask of that lemma. Let $\mathcal T$ be the union of the marked cells in $Q_{45}$ with $b(R)/2\le s<R^{0.4}$. If $R$ is sufficiently large, then either $Q$ satisfies the regular condition of index $j$, or there are a chart $g_a$ required at $Q$, one of its components $g$ and a sign such that a test of Lemma~\ref{lem:angular} with $b=b(R)$, parameters in $I_R$ and this signed component has size at least $\tau_R/3$. In the second case $u_s(x)\in K_a$ for all $s\in[b(R)/2,b(R)]$ and all $x\in Q_{40}\setminus(M\cup\mathcal T)$.
\end{lemma}

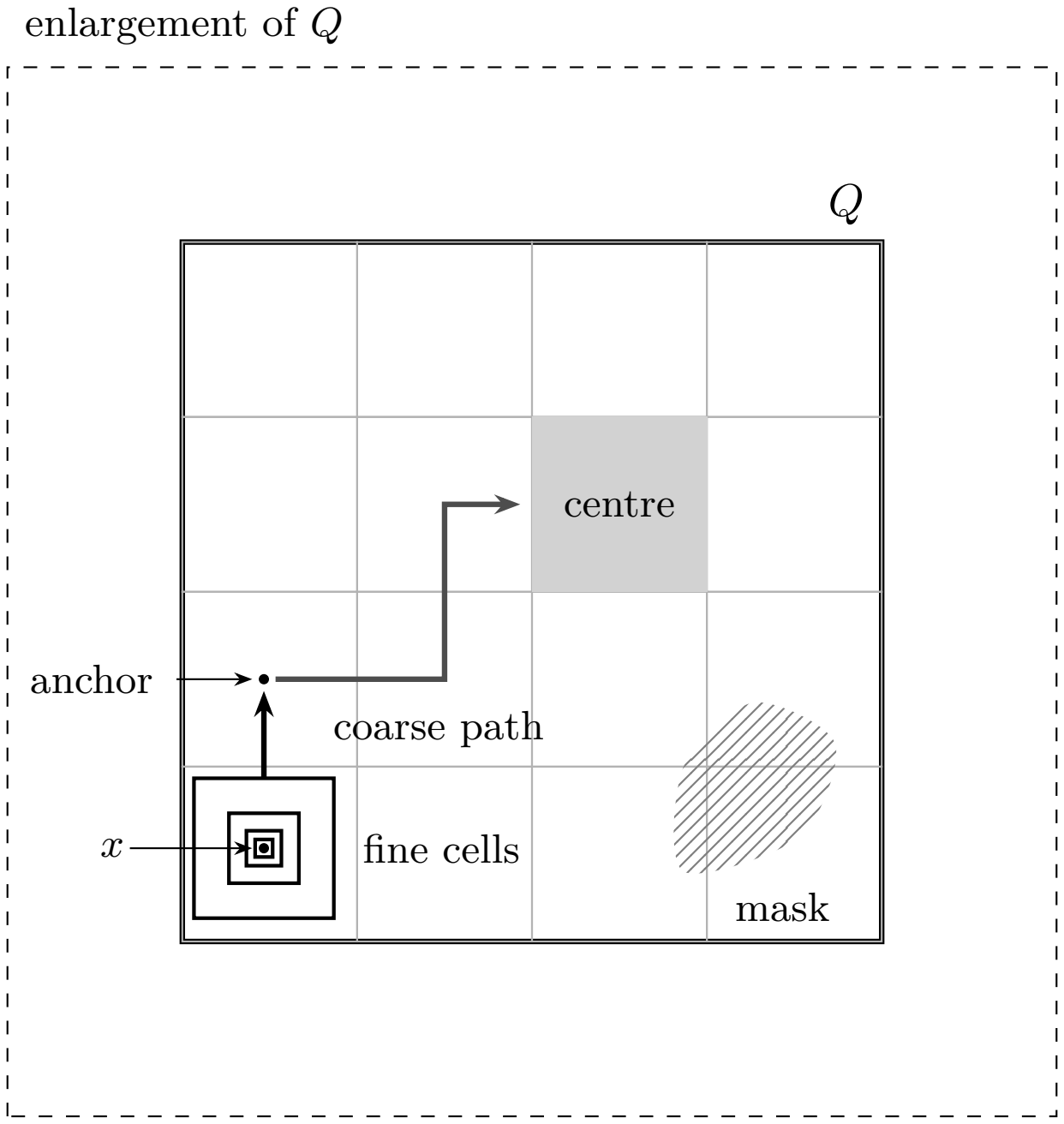
\begin{figure}[t]\centering\input{figs/fig_chains}\caption{A parent cell $Q$ of side $R$ with its enlargements, and nested dyadic subcells. Subcells at small scales are seed cells, those above the cutoff are regular cells. From a point $x$ outside the mask, the chain of the proof of Lemma~\ref{lem:alternative} runs through the nested cells containing $x$ up to a fine cell, along a fine path to an anchor, through the good ancestors of the anchor up to the coarse scale, and along a coarse path to a fixed low coarse cell near the centre. The hatched region is part of the mask, which covers the exceptional cells at large subscales.}\label{fig:chains}\end{figure}

Only points within $Q_{40}$ matter for the tests, and perimeter is understood relative to $Q_{45}$. The geometry of the proof is shown in Figure~\ref{fig:chains}.

\begin{proof}
Put $b=b(R)$ and use the two grids of Lemma~\ref{lem:grids}, with the potentials, the low cells and the mask $M$ provided there.

\medskip\noindent\emph{Chains.}
By \eqref{eq:7-grid} there are at most $Cn_0^{1.59}$ high coarse cells, fewer than the coarse cells centred in $Q_1$; fix a low coarse cell $c_*$ centred in $Q_1$, with centre $z_*$. Let $x\in Q_{40}\setminus(M\cup\mathcal T)$, and let $X$ be the fine cell containing $x$. Since $M$ contains every high fine cell, $X$ is not high, so it is an unmasked low fine cell centred in $Q_{45}$. Every cell containing $x$ at a dyadic scale between $b$ and $\ell_1$ is good: if it were bad and of side at least $R^{0.4}$, it would be part of $M$; if it were bad and of side less than $R^{0.4}$, it would be part of $\mathcal T$. Using Lemma~\ref{lem:grids}(1) we form the chain of $x$: the cells containing $x$ at the dyadic scales from $b$ to $\ell_1$, ending with $X$; the fine path from $X$ to the anchor $z$; the good ancestors of $z$ up to the scale $\ell_0$; and the coarse path from the low $\ell_0$-ancestor of $z$ to $c_*$. A chain can start with any $u_s(x)$, $b/2\le s\le b$, since $(s,x)$ lies in the parameter set $I_b$ of the $b$-cell containing $x$. Its final cell $c_*$ is independent of $x$. Consecutive cells in a chain either have the same side and share a face, or one is the parent of the other. The scales along a chain, read from $x$ to $c_*$, are nondecreasing. Each cell condition concerns the whole parameter set $I_s$, which contains the enlargement of radius $20s$ of the cell; in this sense all cell estimates hold on enlargements.

\medskip\noindent\emph{Coordinates along a chain.}
For a cell $c$ of side $s$ in a chain and a chart $g_a$ we define a coordinate on $I_s(c)$: at a seed cell it is $g_a(u_t(y))$, at any parameter $(t,y)\in I_s(c)$; at a regular cell it is $V^a_{b(s)}(t,y)$. Consecutive cells on a fixed grid have intersecting parameter sets, since their centres are at distance $s\le20s$, and there their coordinates agree. The same is true across a doubling from $s$ to $2s$ at the common width $t=s$, which belongs to both $[s/2,s]$ and $[s,2s]$, up to $\tau_{2s}$ if both cells are regular. Indeed $b(2s)/b(s)$ is either one or two, and in the second case \eqref{eq:8-width} on the larger cell bounds the difference. A single transition from a seed to a regular cell costs at most $\sigma_0$, by \eqref{eq:8-conv} on the regular cell. In case (ii) the initial conversion of an actual direction $g_a(u_s(x))$ to the regular coordinate of the $b$-cell costs at most $\sigma_{j-1}$, by \eqref{eq:8-conv} for that cell, which has index $j-1$. There is no other conversion cost until returning to an actual direction. In particular the initial conversion and the seed transition are never both charged: in case (i) the $b$-cell is a seed cell since the cutoff is at least $b$, and in case (ii) there are no seed cells. Within a regular cell the coordinate varies by at most $\tau_s$, by \eqref{eq:8-diam}. Within a seed cell it varies by at most a constant times $(\log s)^{-30}$, which is smaller than $\tau_s$, since $g_a$ is Lipschitz on the region $\abs u\ge c_0$ guaranteed by the seed lower bound on the magnitude. A chain has one cell at each dyadic scale between $b$ and $\ell_0$ apart from the two paths, the fine path has $O(K_1K_0^{-0.45})$ cells of side $\ell_1$, and the coarse path has $O(K_0)$ cells of side $\ell_0$. Hence the total remaining variation along a chain is bounded by a constant times
\begin{equation}\label{eq:8-chain}
\sum_{b\le s\le R}\tau_s+K_0\tau_{\ell_0}+K_1K_0^{-0.45}\tau_{\ell_1}\le C\bigl((\log b)^{-3}+(\log R)^{-0.64}\bigr),
\end{equation}
where the sum is over dyadic $s$. For the first term, $\sum_{s\ge b}(\log s)^{-4}=\sum_{p\ge\log_2b}(p\log2)^{-4}\le C(\log b)^{-3}$. For the others, $\log\ell_i\ge\frac12\log R$, so that $K_0\tau_{\ell_0}\le C(\log R)^{3.2-4}$ and $K_1K_0^{-0.45}\tau_{\ell_1}\le C(\log R)^{4.8-1.44-4}=C(\log R)^{-0.64}$.

\medskip\noindent\emph{A common direction.}
For clarity we traverse each chain backwards from the fixed coarse cell. Let $n_*=n_{\ell_0}(z_*)$, a direction of $c_*$ at its centre and full width, and choose $a_*\in\mathcal N_\eta$ within $\eta/10$ of $n_*$; then $g_{a_*}$ is required at $c_*$ if $c_*$ is regular. Up to any first exit of the directions from distance $\eta/2$ of $a_*$, every cell uses the chart $g_{a_*}$. This is legitimate: the parameter set of the next cell contains a parameter of the preceding cell's parameter set, at which the actual direction is within $\eta/2$ of $a_*$; so $g_{a_*}$ is required at the next cell if it is regular, and its oscillation estimate is available. The telescoping above, plus at most two endpoint conversions and one transition, each at most $\sigma_0$, bounds the displacement in the chart from $g_{a_*}(u_{\ell_0}(z_*))$ by $3\sigma_0$ plus the quantity \eqref{eq:8-chain}. By the inverse chart bound the corresponding directions are within $\Lambda_0\bigl(3\sigma_0+o(1)\bigr)$ of $n_*$, and these constants involve only the inverse chart bounds and \eqref{eq:8-chain}. Taking $\sigma_0$ small, so that $3\Lambda_0\sigma_0<\eta/4$, and $R$ large prevents an exit. In particular all retained directions, except in the tiny cells $\mathcal T$, are close to the common direction $n_*$, and every cell in these chains has all its directions within $C\sigma_0+o(1)$ of $n_*$. The same holds along coarse paths from $c_*$ to all low coarse cells centred in $Q_{46}$.

Let $g_*=g_{a_*}$ be this one fixed chart, and $A$ the coordinate of $c_*$ at its centre and full width, $(\ell_0,z_*)$. Write $\sigma_{\mathrm{in}}=\sigma_{j-1}$ in case (ii) and $\sigma_{\mathrm{in}}=\sigma_0$ in case (i). On the retained region $Q_{40}\setminus(M\cup\mathcal T)$, the preceding discussion and \eqref{eq:8-sigma} give
\begin{equation}\label{eq:8-retained}
\abs{g_*(u_s(x))-A}\le\sigma_{\mathrm{in}}+o(\sigma_j^2)\quad(b/2\le s\le b),\qquad
\abs{u_b(x)}\ge\begin{cases}c_0&\text{in case (i)},\\ m_{j-1}&\text{in case (ii)},\end{cases}
\end{equation}
since $(\log b)^{-3}+(\log R)^{-0.64}=o(\sigma_j^2)$. The magnitude bound is the seed bound, respectively the first part of the regular condition of index $j-1$, for the $b$-cell containing $x$; it holds for all $s\in[b/2,b]$. When $\ell_0$ is a seed scale every cell of every chain is a seed cell, no transition occurs, and the radius in \eqref{eq:8-retained} is just $o(\sigma_j^2)$. The total exceptional volume for \eqref{eq:8-retained}, including the mask, is $o(\tau_R)R^3$, by Lemma~\ref{lem:grids}(2). We write $n_A=\gamma_{a_*}^{-1}(A)$ for the unit vector corresponding to $A$; it is within $\Lambda_0\sigma_0$ of $n_*$.

\medskip\noindent\emph{The averaging identity.}
On $I_R$ we have
\begin{equation}\label{eq:8-average}
u_t(y)=\int W_{t,y}(x)\,u_b(x)\,\dd x+O\bigl((b+1)/R\bigr).
\end{equation}
Indeed each discrete kernel coefficient $w_{b,x}(i)$ on the infinite lift integrates to one in $x$: the functions $x\mapsto w_{b,x}(i)$, $i\in\Z^3$, form a partition of unity and are translates of each other, so integrating the partition of unity over a unit fundamental cube and translating gives $\int w_{b,x}(i)\,\dd x=1$. Since $w_{b,x}(i)=0$ for $\abs{x-i}_\infty>b$ and $\abs{\nabla W_{t,y}}\le CR^{-4}$, replacing $W_{t,y}(x)$ by $W_{t,y}(i)$ costs $O(b/R)$ after summation over the $O(R^3)$ relevant sites. Finally, the discrete kernel normalization $\sum_zW_{t,y}(z)$ for width $t$ differs from one by $O(1/R)$, by the first derivative bound for the Riemann sum, so $\sum_iW_{t,y}(i)m_i=u_t(y)+O(1/R)$.

\medskip\noindent\emph{Length and direction at the parent.}
Taking the component of \eqref{eq:8-average} in the direction $n_A$ costs at most $C\sigma_{\mathrm{in}}^2+o(\sigma_j^2)$ in the lower magnitude bound of \eqref{eq:8-retained}. Indeed on the retained region $\abs{n_b(x)-n_A}\le\Lambda_0(\sigma_{\mathrm{in}}+o(\sigma_j^2))$, and $1-v\cdot w=\abs{v-w}^2/2$ for unit vectors; the exceptional set has weight $o(\tau_R)=o(\sigma_j^2)$ for $W_{t,y}$, and $\abs{u_b}\le3/2$ there. Thus $\abs{u_t(y)}\ge u_t(y)\cdot n_A\ge c_0-C\sigma_0^2-o(\sigma_0^2)$ in case (i) and $\ge m_{j-1}-C\sigma_{j-1}^2-o(\sigma_j^2)$ in case (ii). Since $\sigma_{j-1}=\sigma_j/\theta$ and $\theta>0.97$, the required bound $\abs{u_t(y)}\ge m_j$ follows in both cases on taking $C_2$ sufficiently large in \eqref{eq:8-mj}. By the same computation the component of $u_t(y)$ orthogonal to $n_A$ is at most $C\sigma_{\mathrm{in}}+o(\sigma_j^2)$, so all directions on $I_R$ are within $C\sigma_{\mathrm{in}}+o(\sigma_j^2)$ of $n_A$. Every chart required at the parent has its centre within $\eta+C\sigma_0$ of $n_A$, and so does $g_*$. In particular, for every chart required at the parent and for $g_*$, the compact set $K_a$ of \eqref{eq:8-chart} contains all the $u_s(x)$ of \eqref{eq:8-retained}: their lengths lie in $[0.065,1.5]$ and their directions are within $2\eta+C\sigma_0<1/2$ of the chart centre.

If any test \eqref{eq:8-diam} or \eqref{eq:8-width} fails for one of these charts, we have the asserted alternative. A failure of \eqref{eq:8-diam} gives two parameters in $I_R$ at which $V^a_b$ differs by more than $\tau_R$ in Euclidean norm, so one component differs by more than $\tau_R/\sqrt2>\tau_R/3$; choosing that component and its sign gives a test of the first kind in Lemma~\ref{lem:angular}. A failure of \eqref{eq:8-width} gives a test of the second kind in the same way. The cap condition has just been verified. In what follows we assume that all these tests pass.

\medskip\noindent\emph{Centring.}
For $(t,y)\in I_R$ let $v=V^*_b(t,y)$, where $\ast$ refers to the fixed chart $g_*$. We claim
\begin{equation}\label{eq:8-center}
\abs{v-A}=o(\sigma_j^2).
\end{equation}
In the all-seed case, when $\ell_0$ is a seed scale, this follows immediately from \eqref{eq:8-retained} with radius $o(\sigma_j^2)$, the bounded extension of $g_*$ and the exceptional weight $o(\tau_R)$. Otherwise the coarse cells are regular. Since $\log\ell_0/\log R\to1$, the dyadic floor $b(\ell_0)$ is either $b$ or $b/2$. By \eqref{eq:8-width} for $g_*$ at the parent we can replace $b$ by $b(\ell_0)$ at a cost $\tau_R$. Convolving once more at width $\ell_0$ changes the result by $O(\ell_0/R)$, by the $L^1$ translation bound $\norm{W_{t,y}(\cdot-h)-W_{t,y}}_{L^1}\le C\abs h/t$. The new quantity is
\[
\int W_{t,y}(x)\,V^*_{b(\ell_0)}(\ell_0,x)\,\dd x .
\]
The support of $W_{t,y}$ lies in $Q_{21}$. For $x$ in a low coarse cell meeting the support, the pair $(\ell_0,x)$ lies in the parameter set of that cell, and $V^*_{b(\ell_0)}(\ell_0,x)$ is its coordinate there. By the coarse path argument this value is within $CK_0\tau_{\ell_0}$ of $A$, for all possible positions $x$ in the cell. The high coarse cells have relative volume $O_D(K_0^{-1.41})$ by \eqref{eq:7-grid}, and $g_*$ is bounded. These errors, $\tau_R+O(\ell_0/R)+CK_0\tau_{\ell_0}+O_D(K_0^{-1.41})$, are $o(\sigma_j^2)$ by \eqref{eq:8-sigma}, which proves \eqref{eq:8-center}.

\medskip\noindent\emph{Contraction.}
Fix $(t,y)\in I_R$. Write $\E$ here for averaging against the probability density $W_{t,y}$, and put $Z=g_*(u_b(x))$, $w=\abs{u_b(x)}$, $M_\ast=3/2$ and $m_\ast=c_0/2$. Then $\E Z=v$ exactly. Except on a set of weight $o(\tau_R)$ we have $m_\ast\le w\le M_\ast$ and, by \eqref{eq:8-retained} and \eqref{eq:8-center}, $\abs{Z-v}\le\sigma_{\mathrm{in}}+o(\sigma_j^2)$. Consequently
\[
\Bigl|\frac{\E(wZ)}{\E w}-v\Bigr|=\frac{\abs{\E((w-m_\ast)(Z-v))}}{\E w}\le\Bigl(1-\frac{m_\ast}{M_\ast}\Bigr)\sigma_{\mathrm{in}}+o(\sigma_j^2)=\Bigl(1-\frac{c_0}{3}\Bigr)\sigma_{\mathrm{in}}+o(\sigma_j^2).
\]
The subtraction of $m_\ast$ uses the exact centring $\E(Z-v)=0$, which is why \eqref{eq:8-center} was needed; the bound uses $0\le w-m_\ast$ on the good set and $\E w\le M_\ast$.

Next expand the inverse chart $\gamma_{a_*}^{-1}$ about $v$ on the good set: $n_b(x)=\gamma_{a_*}^{-1}(v)+d\gamma_{a_*}^{-1}(v)[Z-v]+O(\abs{Z-v}^2)$. Multiplying by $w$, averaging and applying \eqref{eq:8-average}, we get
\[
\frac{u_t(y)}{\E w}=\gamma_{a_*}^{-1}(v)+d\gamma_{a_*}^{-1}(v)\Bigl[\frac{\E(wZ)}{\E w}-v\Bigr]+O(\sigma_{\mathrm{in}}^2)+o(\sigma_j^2).
\]
The linear term is tangent to the sphere at $\gamma_{a_*}^{-1}(v)$ and $\E w$ is bounded away from zero, so normalizing the vector changes it only by $O(\sigma_{\mathrm{in}}^2)+o(\sigma_j^2)$. Applying $g_*$ back gives
\[
g_*(u_t(y))-v=\frac{\E(wZ)}{\E w}-v+O(\sigma_{\mathrm{in}}^2)+o(\sigma_j^2).
\]
For a chart $g_a$ required by the parent, Taylor expansion of the transition function $\gamma_a\circ\gamma_{a_*}^{-1}$ about $v$ gives the same difference multiplied by its differential, with error $O(\sigma_{\mathrm{in}}^2)+o(\sigma_j^2)$. In fact the linear term drops out of $\E g_a(u_b)=V^a_b(t,y)$ by the exact centring, and the discarded set costs $o(\tau_R)$ for the bounded extensions. The differential has norm at most $1+C\eta^2$: the stereographic scale is proportional to $(1+a\cdot n)^{-1}$, both chart centres are within $3\eta$ of the direction at $v$, and $1+a\cdot n=2-\abs{n-a}^2/2$. Therefore
\[
\sup_{I_R}\abs{g_a(u_t(y))-V^a_b(t,y)}\le(1+C\eta^2)\Bigl(1-\frac{c_0}3\Bigr)\sigma_{\mathrm{in}}+C\sigma_{\mathrm{in}}^2+o(\sigma_j^2).
\]
This argument uses no child test at the edge of its permitted chart range: every chart used is required at the cells where it is used, with a margin.

Choose $\eta$ small enough that $(1+C\eta^2)(1-c_0/3)<\theta$. Fix $C_2$ sufficiently large for the magnitude bound, and then $\sigma_0$ sufficiently small that $m_j\ge0.065$ for all $j$, that all chart margins above hold, and that the quadratic errors fit inside the strict contraction margin, that is, $C\sigma_0\le\theta-(1+C\eta^2)(1-c_0/3)$ up to the $o(\sigma_j^2)$ terms. Finally take the starting sizes sufficiently large. The bound \eqref{eq:8-conv} with $\sigma=\sigma_j$ now follows for every required chart, since $\theta\sigma_{\mathrm{in}}\le\sigma_j$ in both cases. The same bound holds in the fixed chart $g_*$, so \eqref{eq:8-diam} there and the inverse chart bound give the diameter requirement: the directions on $I_R$ have diameter at most $\Lambda_0(2\sigma_j+\tau_R)\le C_1\sigma_j$. Together with the magnitude bound this shows that $Q$ satisfies the regular condition of index $j$, which proves the deterministic alternative.
\end{proof}

\subsection{The probability estimates}\label{subsec:8-prob}

We now give the counting argument and specify the required simultaneous bounds. Every dyadic scale in the range under consideration is assigned a condition, seed or regular of some index, according to the rules of Section~\ref{subsec:8-init}. For $k$ specified disjoint cells of side $R\le L$ we aim for
\begin{equation}\label{eq:8-prob}
\Prob(\text{every cell fails its condition})\le\exp(-kR^{1.03}).
\end{equation}
We first consider the induction step, assuming that the corresponding bounds at the subscales are available for the families used below.

For each parent we use a deterministic nested grid in its lift, for example one with a vertex at a corner of the parent. The number of candidate $s$-cells in all the working cubes $Q_{200}$ is at most $Ck(R/s)^3$. These candidates, projected onto the torus, have an intersection graph of bounded degree when occurrences are counted separately. Indeed, within each lift they are grid cells, each parent enlargement has bounded winding for $R\le L$, and the original disjoint $R$-cells give a bounded packing number near any point. The same packing argument applies to cells with intersecting closures. Thus any $n$ of them contain at least $n/C_3$ pairwise disjoint cells, with an absolute constant $C_3$, by choosing greedily.

\emph{First alternative.} Suppose that at least half the parents violate the count hypothesis of Lemma~\ref{lem:grids}. Then there is a dyadic $s$ with at least
\[
10C_3\,k(R/s)^{1.03}\quad\text{bad occurrences}.
\]
Indeed, otherwise the sum over parents and scales of their counts divided by $(R/s)^{1.06}$ is bounded by $10C_3k\sum_{p\ge1}2^{-0.03p}$, where $R/s=2^p$. We fix $D$ larger than twice the constant $10C_3\sum_{p\ge1}2^{-0.03p}$; then at most half the parents can have a scale with more than $D(R/s)^{1.06}$ bad cells, a contradiction. Choose $n=\lceil5k(R/s)^{1.03}\rceil$ disjoint bad occurrences at that scale. The number of candidates is $N\le\lceil Ck(R/s)^3\rceil$, and $N/n\le C(R/s)^{1.97}\le CR^3$ independently of $k$. By the induction hypothesis at scale $s$, the union bound at fixed $s$ is at most
\[
\binom Nn\exp(-ns^{1.03})\le\Bigl(\frac{eN}{n}\Bigr)^n\exp(-ns^{1.03})\le\exp\bigl(3n\log(CR)-ns^{1.03}\bigr)\le\exp(-0.9ns^{1.03})
\]
for large $R$. Indeed $\log(CR)=o\bigl((b(R)/2)^{1.03}\bigr)$, uniformly in $k$, and $s\ge b(R)/2$. Since $ns^{1.03}\ge5kR^{1.03}$, summation over the $O(\log R)$ possible scales is harmless, and the first alternative has probability at most $C\log R\cdot\exp(-4.5kR^{1.03})$.

We record where the size of $R$ enters here. The relation $\log(CR)=o\bigl((b(R)/2)^{1.03}\bigr)$ is a true asymptotic statement, but it takes effect only at extremely large $R$. Since $b(R)/2$ is comparable to $\log R/(\log\log R)^4$, the inequality $3\log(CR)\le0.1\,(b(R)/2)^{1.03}$ amounts to $(\log R)^{0.03}\ge C'(\log\log R)^{4.12}$ with a moderate absolute constant $C'$, that is, to $0.03\log\log R\ge4.12\log\log\log R+\log C'$. This holds only once $\log\log R$ is of order $10^3$ or more. The requirement is imposed only on parent sizes, which are at least $\sqrt S$ in Section~\ref{subsec:8-init}, so it is met by taking the fixed dyadic integer $S$ large enough. This is harmless: $S$ is chosen before $B$ and $r_*$, and its size affects only the value of the threshold $U_0=1/r_*$, whose existence is all that is claimed.

\emph{Second alternative.} Otherwise, if all the parents fail, more than half of them satisfy the count hypothesis, and by Lemma~\ref{lem:alternative} each of these has a large signed test. Select $\lceil k/2\rceil$ such parents. Discretize the scaled parameters $\bigl(t/R,(y-z)/R\bigr)$ at mesh $c\tau_R$ for a sufficiently small fixed $c>0$, using a net inside the parameter set. The $L^1$ derivative bounds for $W$ and the bounded chart extensions show that a test of size at least $\tau_R/3$ at arbitrary parameters yields a test of size at least $\tau_R/5$ at net parameters. The cap condition holds on the retained set outside the tiny cells independently of this discretization. For each parent there are $\exp(O(\log\log R))$ choices of the chart, the component, the sign, the kind of test and the net parameters, and $\exp(o(R))$ choices of the mask by Lemma~\ref{lem:grids}(3). Including the choice of the selected parents, there are at most $2^k\exp(k\,o(R))$ choices in all. For each of them we apply Lemma~\ref{lem:angular} on the boxes of radius $40R$, with the retained sets $\Omega_e$ obtained by removing the masks from these boxes, with $c=1/5$, and with the tiny cells accounting for the event $\mathcal A$: by Lemma~\ref{lem:grids}(2) their volume in each box is at most a constant times $R^{3-1.1}$, and the perimeter and volume hypotheses hold with uniform rates. The failure probability for this alternative is therefore at most
\[
2^k\exp\bigl\{k\,o(R)-\lceil k/2\rceil R^{1.035}\bigr\}.
\]

Combining the two alternatives proves \eqref{eq:8-prob} for large $R$, since both bounds are at most $\frac12\exp(-kR^{1.03})$. No union over all positions on the torus has been taken.

\subsection{Initialization, choice of constants, and limits}\label{subsec:8-init}

We first list the order in which the constants are chosen; each choice depends only on the earlier ones. (1) The kernel $\phi$ and the chart family are fixed, and Theorem~\ref{thm:seed} is applied with the fixed enlargement $C_*=3000$ and $\rho=1$; this fixes $c_0=0.07$ together with the constants $c$ and $T_0$ of that theorem. (2) Next $\theta\in(1-c_0/3,1)$; then $\eta$, small enough that $(1+C\eta^2)(1-c_0/3)<\theta$, and with it the net $\mathcal N_\eta$; then $C_1>10\Lambda_0$; then $C_2$, large enough for the magnitude bound; then $\sigma_0$, small enough for all the requirements of Section~\ref{subsec:8-step}; and $D$, determined by the packing constant $C_3$ as in Section~\ref{subsec:8-prob}. The constant $\eta_0$ of Lemma~\ref{lem:grids} is absolute. (3) Then the dyadic integer $S$ is taken sufficiently large. (4) Then the dyadic integer $B$ is chosen. (5) Then $r_*>0$ is taken small enough. (6) Finally, the even side $L$ is taken sufficiently large; this threshold depends only on the earlier choices and not on $r\in(0,r_*]$.

Take $S$ a sufficiently large fixed dyadic integer. Choose a finite dyadic $B>S$ with $b(B)\ge4S$, in the range of monotonicity of $b$, that is, where $\log x/(\log\log x)^4$ is increasing. We first prove \eqref{eq:8-prob} at index zero for every dyadic $T\in[S,B]$.

\emph{Index zero.} For this proof alone fix $T$ and arbitrary $k_0$ disjoint $T$-cells. We work by ascending induction on dyadic $R$ with $(\log T)^{0.95}\le R\le T$. At $R\le\sqrt T$ we use seed conditions, and at $R>\sqrt T$ regular conditions of index zero. We demand \eqref{eq:8-prob} only for families of $k$ disjoint $R$-cells whose centres are within maximum distance $C_4(T-R)$ of the given centres, with
\[
k\ge k_0(T/R)^{1.03} .
\]
Here $C_4$ is a fixed sufficiently large constant, for instance $1000$. For $R\le\sqrt T$, Theorem~\ref{thm:seed} with the fixed enlargement $3000$ and $\rho=1$ proves these initial bounds: the side $\ell=R$ lies in its range $[(\log T)^{0.95},T^{1/2}]$, the centres lie in the $3000T$-enlargements of the given cubes, the number of cells satisfies $k\ge k_0(T/R)^{1.03}$, and the bound $\exp(-ckR^{1.2})$ is at most $\exp(-kR^{1.03})$ for large $S$, since $1.2>1.03$. For a regular step $R>\sqrt T$ we have
\[
(\log T)^{0.95}\le b(R)/2\le b(R)<\sqrt T
\]
for sufficiently large $S$; like the counting estimate of Section~\ref{subsec:8-prob}, this requires $S$ to be enormous, which is harmless for the same reason. Hence case (i) applies, with cutoff $\sqrt T$. Each selected family of $n$ subcells in the count argument satisfies $n\ge5k(R/s)^{1.03}\ge k_0(T/s)^{1.03}$. Its centres meet the required distance condition, since $s\le R/2$ and subcells were taken within $201R$ of the centres of their parents, so that $C_4(T-R)+201R\le C_4(T-s)$. Thus every invocation of the induction hypothesis is legitimate. In the second alternative, Lemma~\ref{lem:angular} applies to any disjoint parents, with no restriction. At $R=T$ the specified $k_0$ cells form an admissible family, and give the desired unrestricted estimate at scale $T$. In particular no seed estimate for arbitrarily sparse single defects was needed.

\emph{Positive indices.} For $R>B$ assign indices recursively by $j(R)=1+j(b(R))$, using zero on $[S,B]$. They are nondecreasing, and $b(R)/2\ge S$, since $b(R)\ge b(B)\ge4S$. Thus case (ii) applies at every $R>B$: the subscales $s\in[b(R)/2,R/2]$ carry the regular condition of index $j(s)$, which is nondecreasing in $s$, equal to $j(R)-1$ at $s=b(R)$, and at most $j(R)$. Ordinary ascending induction, starting from the unrestricted estimates at all dyadic $T\in[S,B]$, proves \eqref{eq:8-prob} for all dyadic $B<R\le L$.

To verify \eqref{eq:8-sigma} uniformly, note that for large $x$ we have $\log b(x)\le\frac12\log x$, and in fact $\log b(x)=o(\log x)$. Enlarge $S$ so that $\log b(x)\le\theta^4\log x$ for $x\ge S$. Then $\theta^{-2j(R)}\le(\log R/\log S)^{1/2}$, and for positive index the sharper bound
\[
\theta^{-2j(R)}\le\theta^{-2}\bigl(\log b(R)/\log S\bigr)^{1/2}
\]
follows by the recursion: if the first bound holds at $b(R)$, then
\[
\theta^{-2j(R)}=\theta^{-2}\theta^{-2j(b(R))}\le\theta^{-2}\bigl(\log b(R)/\log S\bigr)^{1/2}\le\bigl(\log R/\log S\bigr)^{1/2}.
\]
Since $\sigma_j^2=\sigma_0^2\theta^{2j}$, the two bounds give $(\log b(R))^{-1}\sigma_j^{-2}\le C(\log b(R))^{-1/2}$ and $(\log R)^{-0.6}\sigma_j^{-2}\le C(\log R)^{-0.1}$, where $C$ depends only on $\sigma_0$ and $\theta$. This proves the required uniform estimate, including the index-zero steps with $R\ge\sqrt S$.

\emph{Order of limits.} All the large-size requirements just used are absolute once the kernel, the packing constants and the chart family are chosen. In particular $c_0$ is fixed by the fixed-enlargement version of Theorem~\ref{thm:seed}, independently of $S$. We choose $S$ after these constants, and $B$ next. Then we take $r_*>0$ small enough for Theorem~\ref{thm:currents}, hence for Lemma~\ref{lem:angular}, and for all the finitely many applications of Theorem~\ref{thm:seed} with dyadic $T\in[S,B]$. The lower threshold on the even side $L$ can likewise be chosen to satisfy this finite list. It does not depend on $r\in(0,r_*]$: every condition on $L$ is either geometric (for instance $L\geq12$ times the side of each box to which Theorem~\ref{thm:source} is applied) or of the form $R\geq R_0$, where $R_0$ is the threshold of Theorem~\ref{thm:currents}, which holds uniformly for $0<r\leq r_0$. All later steps are uniform in the number of scales.

\subsection{Proof of Theorem~\ref{thm:main} for $d=3$}\label{subsec:8-main}

Recall the staggered structure factor $q_N(U)$ of \eqref{eq:1-q}, with $N=L^3$. Fix $0<r\le r_*$, that is, $U/t\ge U_0:=1/r_*$, and let $L$ be even and larger than the threshold of Section~\ref{subsec:8-init} and than $2B$. Let $R$ be the largest dyadic integer at most $L$, so $L/2<R\le L$ and $R>B$, and consider a single cell of that size. By \eqref{eq:8-prob} with $k=1$, its regular condition of index $j(R)$ holds with probability at least $1-\exp(-R^{1.03})$.

The domain of its centres at width $R$, $\{y:\abs{y-z}_\infty\le20R\}$, covers a fundamental cube of the torus. On this event all $u_R(y)$ there have length at least $m_{j(R)}\ge0.065$, and their directions have diameter at most $C_1\sigma_{j(R)}\le C_1\sigma_0<1/100$. The uniform spatial average of $u_R$ over a fundamental cube is exactly $N^{-1}\sum_{i\in\Lam}m_i$. Indeed, by translation covariance $w_{R,y}(i)=w_{R,y-i}(0)$, and by the normalization $\sum_iw_{R,y}(i)=1$; integrating over a fundamental cube and summing over the lifts of each site gives $\int_{\R^3}w_{R,y}(i)\,\dd y=1$ for every site. Taking the component in any one of the directions, say $n_R(y_0)$, and using $n_R(y)\cdot n_R(y_0)=1-\abs{n_R(y)-n_R(y_0)}^2/2\ge1-10^{-4}/2$, we obtain on this event
\[
\Bigl|N^{-1}\sum_im_i\Bigr|\ge0.065\,(1-10^{-4}/2)>0.06 .
\]
On the other hand, the local measurement choices are independent, and by the first-moment formula of Section~\ref{sec:measurement} the one-site measurement has mean $\eps_iS_i$; for distinct sites the product moments are $\E(m_i^\alpha m_j^\alpha)=\langle\psiU,\eps_iS^\alpha_i\,\eps_jS^\alpha_j\psiU\rangle$. Hence only equal-site terms differ between $\E\abs{N^{-1}\sum_im_i}^2$ and $q_N(U)$. Since $\abs{m_i}^2=9/4$ and $0\le\sum_\alpha\langle(S^\alpha_i)^2\rangle\le3/4$,
\[
\Bigl|\E\Bigl|N^{-1}\sum_im_i\Bigr|^2-q_N(U)\Bigr|\le\frac9{4N}.
\]
Combining the two displays,
\[
q_{L^3}(U)\ge(0.06)^2\bigl(1-e^{-R^{1.03}}\bigr)-\frac9{4L^3},
\]
which is \eqref{eq:1-quant}. Letting $L\to\infty$ through even values, $R\to\infty$, and therefore at each fixed $U/t\ge U_0$,
\[
\liminf_{L\to\infty,\ L\text{ even}}q_{L^3}(U)\ge(0.06)^2=\frac{36}{10000}>\frac3{1000}.
\]
This proves Theorem~\ref{thm:main} for $d=3$. \qed

%% file: figs/fig_chains.tex
\begin{tikzpicture}[scale=0.45, font=\small]
\draw[dashed] (-9,-9) rectangle (9,9);
\node[anchor=south west, font=\footnotesize] at (-9,9.1) {enlargement of $Q$};
\draw[very thick] (-6,-6) rectangle (6,6);
\node[anchor=south east] at (6,6) {$Q$};
\foreach \x in {-6,-3,0,3} { \foreach \y in {-6,-3,0,3} { \draw[gray!60] (\x,\y) rectangle (\x+3,\y+3);}}
\fill[pattern=north east lines, pattern color=gray] plot[smooth cycle] coordinates {(2.6,-4.8) (4.6,-4.2) (5.2,-2.6) (3.8,-1.9) (2.6,-3.0)};
\node[font=\footnotesize, fill=white, inner sep=1pt] at (4.3,-5.4) {mask};
\fill[gray!35] (0,0) rectangle (3,3);
\node[font=\footnotesize] at (1.5,1.5) {centre};
\draw[thick] (-4.75,-4.55) rectangle (-4.45,-4.25);
\draw[thick] (-4.9,-4.7) rectangle (-4.3,-4.1);
\draw[thick] (-5.2,-5.0) rectangle (-4.0,-3.8);
\draw[thick] (-5.8,-5.6) rectangle (-3.4,-3.2);
\fill (-4.6,-4.4) circle (2.5pt);
\node[font=\footnotesize] at (-7.2,-4.4) {$x$};
\draw[-{Stealth[length=1.4mm]}] (-6.9,-4.4) -- (-4.8,-4.4);
\node[anchor=west, font=\footnotesize] at (-3.2,-4.4) {fine cells};
\fill (-4.6,-1.5) circle (2.5pt);
\node[anchor=east, font=\footnotesize] at (-6.2,-1.5) {anchor};
\draw[-{Stealth[length=1.4mm]}] (-6.1,-1.5) -- (-4.8,-1.5);
\draw[-{Stealth[length=2mm]}, very thick] (-4.6,-3.2) -- (-4.6,-1.7);
\draw[-{Stealth[length=2mm]}, very thick, gray!60!black] (-4.4,-1.5) -- (-1.5,-1.5) -- (-1.5,1.5) -- (-0.2,1.5);
\node[anchor=north, font=\footnotesize] at (-1.6,-1.75) {coarse path};
\end{tikzpicture}

%% file: part2_d4.tex
\part{Dimensions four and higher}\label{d4:part}

\section{Parameters and outline}\label{d4:sec-outline}

Throughout this part $d\geq4$ is a fixed integer, $L\geq4$ is even, $\Lam=(\Z/L\Z)^d$ and $N=L^d$. We prove Theorem~\ref{thm:main} for $d\geq4$ in the quantitative form \eqref{eq:1-quantd}. The proof follows Part~I step by step. Spin vectors have three components in every dimension, so the charts, the Gevrey potentials, the measurement and all spin algebra are unchanged; what changes are the spatial counts. A field with zero mean on each subcube now costs $T^{d-2}\log^2T$ per enclosing cube of side $T$, a cell of side $R$ carries $R^d$ sites, and a surface carries $R^{d-1}$. Every exponent of Part~I that records one of these counts has to be replaced, and two choices of length scales (the tile size in the fixed-scale estimate and the fine grid in Lemma~\ref{lem:grids}) have to be adapted to the dimension.

\subsection{The exponents}
We use the exponents
\begin{equation}\label{d4:eq-exponents}
\delta_d=\frac1{10d},\qquad \alpha_d=d-2+\frac{\delta_d}2,\qquad \beta_d=d-2+\delta_d,\qquad a_d=\frac1{2d},\qquad \xi_d=\frac{d(1-\delta_d)}{d-1}.
\end{equation}
They satisfy the elementary relations
\begin{equation}\label{d4:eq-relations}
\begin{gathered}
\beta_d-\alpha_d=\frac1{20d}>0,\qquad \alpha_d<d-2+0.035<d-2+0.2,\qquad \xi_d>1,\\
\Bigl(4+\frac1d\Bigr)(1-\delta_d)=4+\frac3{5d}-\frac1{10d^2}>4,\qquad 0.6\,(2-\delta_d)>1.1,\qquad 0.6\,\beta_d<d-2 .
\end{gathered}
\end{equation}
Indeed $1/(20d)\leq1/80<0.035$; $\xi_d>1$ is equivalent to $d\delta_d<1$; $3/(5d)>1/(10d^2)$; $0.6(2-\delta_d)\geq0.6(2-1/40)=1.185$; and $0.6\beta_d<d-2$ is equivalent to $0.4(d-2)>0.06/d$, which holds for $d\geq4$.

The exponent $\alpha_d$ is the exponent of the multiscale probability estimate, the analogue of $1.03$ in Section~\ref{sec:scales}: for $k$ disjoint cells of side $R$, the probability that all of them fail their conditions will be at most $\exp(-kR^{\alpha_d})$. The exponent $\beta_d$ bounds the number of bad subcells allowed at ratio $R/s$ in Lemma~\ref{lem:grids}, the analogue of $1.06$. The strict inequality $\beta_d>\alpha_d$ makes the counts summable over dyadic ratios. The inequality $\alpha_d<d-2+0.035$ says that the tail bound for angular tests, which will be $\exp(-kR^{d-2+0.035})$, beats the induction exponent, and $\alpha_d<d-2+0.2$ does the same for the fixed-scale estimate, whose tail is $\exp(-cm\ell^{d-2+0.2})$. The exponent $a_d$ controls the distance from a fine cell to an anchor, and $\xi_d$ the relative volume of the cells where the grid potentials are large.

Table~\ref{d4:tab-exponents} lists the main quantities that change between the two parts.

\begin{table}[t]
\centering
\renewcommand{\arraystretch}{1.25}
\small
\begin{tabular}{lll}
 & Part I ($d=3$) & Part II ($d\geq4$)\\\hline
cost per box, Theorem~\ref{thm:source} & $JkT\log^2T$ & $JkT^{d-2}\log^2T$\\
colours, Theorem~\ref{thm:source} & $2000$ & $11^d$\\
wall and inner fields & $JT^{10}$, $JT^{12}$ & $C_WJT^{2d+4}$, $JT^{2d+6}$\\
families, Theorem~\ref{thm:seed} & $m\geq\rho k(T/\ell)^{1.03}$ & $m\geq\rho k(T/\ell)^{\alpha_d}$\\
tail, Theorem~\ref{thm:seed} & $\exp(-cm\ell^{1.2})$ & $\exp(-cm\ell^{d-2+0.2})$\\
tile side, fixed scales & $\kappa\sqrt S$ & $\kappa S^{1/d}$\\
spectators, Theorem~\ref{thm:currents} & $\abs S\leq C_0b^3$ & $\abs S\leq C_0b^d$\\
tilt, Lemma~\ref{lem:angular} & $R^{1.04}/\tau_R$ & $R^{d-1.96}/\tau_R$\\
tail, Lemma~\ref{lem:angular} & $\exp(-kR^{1.035})$ & $\exp(-kR^{d-2+0.035})$\\
$K_0$, $K_1$, Lemma~\ref{lem:grids} & $(\log R)^{3.2}$, $(\log R)^{4.8}$ & $(\log R)^{3}$, $(\log R)^{4+1/d}$\\
bad cells at ratio $R/s$ & $D(R/s)^{1.06}$ & $D(R/s)^{\beta_d}$\\
number of masks & $\exp(o(R))$ & $\exp(o(R^{d-2}))$\\
induction exponent & $1.03$ & $\alpha_d$
\end{tabular}
\caption{The quantities of Part I that change in dimension $d\geq4$.}
\label{d4:tab-exponents}
\end{table}

\subsection{Conventions}
Constants $C,c$ may depend on $d$, and so may the thresholds $T_0$, $R_0$ and $U_0$; we do not repeat this. When we say that a step of Part~I \emph{applies verbatim}, we mean its text with $\Z^3$, $\R^3$ and $[-1,1]^3$ replaced by $\Z^d$, $\R^d$ and $[-1,1]^d$ in the spatial variables, with every constant allowed to depend on $d$, and with no other change. Spin space is always $\R^3$. As in Part~I, letters for auxiliary scales and parameters are local to each section and, unless stated otherwise, have the meaning they have in the corresponding section of Part~I; for instance $b$ is a tile size in Section~\ref{d4:sec-seed} and a support radius in Sections~\ref{d4:sec-currents}--\ref{d4:sec-scales}, and $e_*$ in Section~\ref{d4:sec-source} is a minimum of a compressed operator, unrelated to the energy density of Part~III.

The measurement is that of Section~\ref{sec:measurement}: at each site an axis $a_x\in S^2$ is chosen uniformly, $a_x\cdot S_x$ is measured on single occupancy, a fair sign is recorded on defects, and $m_x=3\eps_xa_x\xi_x$, so that $\abs{m_x}=3/2$ and the first moment of the one-site measurement is $\eps_xS_x$. The kernel $\phi\geq0$ is a smooth function on $\R^d$ supported in the closed unit cube $[-1,1]^d$ of the maximum norm, positive in its interior and of integral one, and
\[
w_{s,y}(x)=\frac{s^{-d}\phi((x-y)/s)}{\sum_zs^{-d}\phi((z-y)/s)},\qquad u_s(y)=\sum_xw_{s,y}(x)\,m_x,\qquad W_{t,y}(x)=t^{-d}\phi((x-y)/t),
\]
with sums over the lifted lattice $\Z^d$ and $W_{t,y}$ integrated over $\R^d$. Thus $\abs{u_s(y)}\leq3/2$.

\subsection{Roadmap}
Sections~\ref{d4:sec-source}--\ref{d4:sec-scales} correspond to Sections~\ref{sec:source}--\ref{sec:scales} of Part~I, in the same order. In Section~\ref{d4:sec-source} we prove the $d$-dimensional source bound, Theorem~\ref{d4:thm-source}. The changes are the constant in the mixed-derivative bound, which becomes $C_g=32d+1$, the strengths of the two transverse fields, the counts of wall sites and wall edges, the compression to the polarized wall, and the number of colours. In Section~\ref{d4:sec-seed} we prove the $d$-dimensional fixed-scale estimate, Theorem~\ref{d4:thm-seed}. Its spin input is a sum-rule bound which, in Part~I, rested on a finite computation of a three-dimensional integral; here it rests on an analytic estimate for a four-variable integral, Lemma~\ref{d4:lem-fourvar}, which is uniform in $d\geq4$. The tiles of the concentration argument have side comparable to $S^{1/d}$, which keeps the tail exponent above $d-2$. Section~\ref{d4:sec-currents} treats Theorem~\ref{thm:currents}: the spectator counts become $b^d$, and the clip estimates of Section~\ref{subsec:4-construction} have to be redone; all other counts are polylogarithmic. In Section~\ref{d4:sec-angular} we prove the $d$-dimensional form of Lemma~\ref{lem:angular} with the tilt $t_*=R^{d-1.96}/\tau_R$; the exponents of the extensive quantities (the tilt, the penalty mass, the fourth moment of the oscillation and the energy of the trial state) shift by $d-3$, while those of the quantities normalized by the volume $kR^d$, in particular $R^{-1.26}$, $R^{-1.44}$ and $R^{-1.1}$, do not change. Section~\ref{d4:sec-grids} gives the $d$-dimensional form of Lemma~\ref{lem:grids}, where the fine grid ratio $(\log R)^{4+1/d}$ is needed for the perimeter bound. Section~\ref{d4:sec-scales} carries out the induction with the exponents $\alpha_d$ and $\beta_d$ and ends with the proof of Theorem~\ref{thm:main} for $d\geq4$.

\begin{remark}\label{d4:rem-thresholds}
As in Part~I, all thresholds are existential and astronomically large. For instance, the fixed-scale estimate gains a factor $(T/\ell)^{1/(20d)}\geq T^{1/(40d)}$ against $(\log T)^{98}$, see \eqref{d4:eq-gain} below, so that $\log T_0$ must be at least of the order of $4000\,d\log\log T_0$; at $d=4$ this means $\log_{10}T_0$ of the order of $10^5$. Similar requirements, with $\log\log R$ of size growing with $d$, arise from the polylogarithmic comparisons in Sections~\ref{d4:sec-grids} and~\ref{d4:sec-scales}. This affects only the value of $U_0(d)$, whose existence is all that is claimed.
\end{remark}

\section{Local source bounds}\label{d4:sec-source}

In this section $S^a_i$ is the spin component along a fixed unit vector $a$, $\eps_i=(-1)^{\abs i_1}$, and cubes may cross a seam of the torus.

\begin{theorem}\label{d4:thm-source}
Let $d\geq4$ and fix $M<\infty$. Let $4\leq S\leq B<\infty$ and let $L\geq12B$ be even. Consider $k$ disjoint cubes of a common integer side $T\in[S,B]$ in $\Lam=(\Z/L\Z)^d$. Inside these cubes take disjoint subcubes $Q$ of sides $\ell_Q$, and a real function $h$ supported on their union with
\[
\abs{h_i}\leq M,\qquad \sum_{i\in Q}h_i=0\quad\text{for each }Q.
\]
There are a constant $C$ depending only on $d$, a constant $C_M$ depending only on $d$ and $M$, and constants $C_{B,M}<\infty$ and $r_{B,M}>0$ independent of $k$ and $L$, such that for $0<r\leq r_{B,M}$, on the half-filled space,
\begin{equation}\label{d4:eq-source}
H-E\ \geq\ J\sum_ih_i\eps_iS^a_i\ -\ CJ\sum_Q\ell_Q^2\sum_{i\in Q}h_i^2\ -\ C_MJkT^{d-2}\log^2T\ -\ C_{B,M}Jrk .
\end{equation}
\end{theorem}

As in Part~I the inequality holds in every state, and the last error is at most $\eta_0Jk$ for any fixed $\eta_0>0$ once $r$ is small after $B$, $M$, $\eta_0$ have been fixed. We use the Fock space notation \eqref{eq:2-fock}, the pressures $P_\beta$ and $P$, and $P(0)=-E$ from Lemma~\ref{lem:fockmin}. The proof of Lemma~\ref{lem:fockmin} does not involve the lattice, and Lemma~\ref{lem:stability} with its proof uses only that the hopping graph is bipartite with a real kinetic term; both apply verbatim. The remaining steps of Section~\ref{sec:source} involve the coordination number $2d$ and the sizes of cubes and walls. We go through them in order.

\subsection{The mixed derivative}

For a real function $g$ on the sites put $\mathcal E(g)=\sum_{\langle ij\rangle}(g_i-g_j)^2$, and let
\[
C_g=32d+1 .
\]

\begin{lemma}\label{d4:lem-imagrot}
For $b\geq0$ and $\abs{g_i-g_j}\leq1$ on all edges,
\begin{equation}\label{d4:eq-imag}
\frac1\beta\log\frac{Z(be^{g},be^{-g})}{Z(b,b)}\ \leq\ C_g\,(J+\beta^{-1})\,\mathcal E(g).
\end{equation}
\end{lemma}

\begin{proof}
As in the proof of Lemma~\ref{lem:imagrot}, conjugation by $\exp(-\sum_ig_iS^3_i)$ restores the symmetric source, $\abs{\Tr e^A}\leq\Tr e^{(A+A^*)/2}$ for every finite matrix $A$, and the numerator is positive by Lemma~\ref{lem:stability}. It therefore suffices to bound the change of pressure along the linear interpolation of the hopping amplitudes from $t$ to $t\cosh((g_i-g_j)/2)$; all amplitudes along the interpolation are at most $t\cosh(1/2)\leq2t$.

Consider any Hamiltonian of the form \eqref{eq:2-fock} with hopping amplitudes of absolute value at most $2t$ and arbitrary on-site Zeeman terms. Write $Z_i$ for the Zeeman energy at $i$, $z^*_i$ for its minimum and $p_i=\langle d_i\rangle$ in the Gibbs state. We claim
\begin{equation}\label{d4:eq-defect}
\frac{Up_i}2+\langle Z_i\rangle-z^*_i\ \leq\ 16d\,t\sqrt{p_i}+\beta^{-1}\log4 .
\end{equation}
The comparison of free energies in the proof of \eqref{eq:2-defect} applies without change: the trial state is the product of a minimizing single spin at $i$ with the Gibbs state of the system with all hopping incident to $i$ removed, and subadditivity of the entropy, the bound $\log4$ for the entropy at one site and the variational principle on the complement compare it with the original Gibbs state. The removed hopping has zero expectation in the trial state. In the original state each removed edge term has expectation at most $2t\abs{\langle K_{ij}\rangle}\leq8t\sqrt{p_i}$, since $\norm{K_{ij}}\leq2$ and $(1-d_i)K_{ij}(1-d_i)=0$ give $\abs{\langle K_{ij}\rangle}\leq4\sqrt{p_i}$. There are $2d$ edges at $i$, which gives \eqref{d4:eq-defect}. At zero temperature the same argument by direct variation gives \eqref{d4:eq-defect} without the entropy term.

Since $\langle Z_i\rangle\geq z^*_i$, the bound \eqref{d4:eq-defect} gives for $x=t\sqrt{p_i}$, using $Up_i/2=x^2/(2J)$,
\begin{gather*}
x^2-32dJx-2J\beta^{-1}\log4\leq0,\qquad\text{hence}\\
x\leq32dJ+\sqrt{2\log4\,J\beta^{-1}}\leq32dJ+J+\beta^{-1}\leq C_g(J+\beta^{-1}),
\end{gather*}
where we used $\sqrt{2\log4\,J\beta^{-1}}\leq J+\tfrac12\log4\,\beta^{-1}$. The derivative of the pressure with respect to the amplitude of the edge $ij$ is the expectation of $-K_{ij}$ in the interpolating Gibbs state, of absolute value at most $4\sqrt{p_i}$. Along the interpolation the amplitude of the edge changes by $t(\cosh(u/2)-1)\leq tu^2/4$, with $u=g_i-g_j$, $\abs u\leq1$. Summing over the edges, the change of pressure is at most $\sum_{\langle ij\rangle}(g_i-g_j)^2\,t\sqrt{p_i}\leq C_g(J+\beta^{-1})\mathcal E(g)$.
\end{proof}

With Lemma~\ref{d4:lem-imagrot} in place of Lemma~\ref{lem:imagrot}, the derivation of \eqref{eq:2-mixed} applies verbatim; the constant $800$ there was twice the constant in \eqref{eq:2-imag}, and it becomes $2C_g$. Thus, with $p$, $a$, $b$, $g$ as in Section~\ref{sec:source},
\begin{equation}\label{d4:eq-mixed}
\abs{p(1,1)-p(1,0)-p(0,1)+p(0,0)}\ \leq\ 2C_g\,(J+\beta^{-1})\,\mathcal E(g)\log^2(1/\eta)+2\eta\bigl(\norm a_1+\norm b_1\bigr),
\end{equation}
and the same inequality holds for the ground pressures with $J$ in place of $J+\beta^{-1}$.

\subsection{A separating wall}

Centre one cube of side $T$ at a lattice point, up to the rounding needed for even sides, and put $D_T=\{i:\abs i_\infty\leq T\}$ and $W=\{i:\abs i_\infty=3T\}$ in coordinates relative to that point. Let $F=J\sum_i\eps_ih_iS^3_i$ with $\supp h\subset D_T$ and $\abs{h_i}\leq M$, and let $V$ be an arbitrary on-site field along axis $3$ supported outside the cube of radius $3T+3$. Put
\begin{gather*}
C_W=64\,d^2\,7^{d-1},\qquad a_i=JT^{2d+6}\one_{D_T}(i),\qquad b_i=C_WJT^{2d+4}\one_W(i),\\
A=2\sum_ia_iX_i,\qquad B_W=2\sum_ib_iX_i .
\end{gather*}
Let $g$ equal one on $D_T$, zero at and beyond $W$, and interpolate linearly in $\abs i_\infty$ in between. Then $\abs{g_i-g_j}\leq1/(2T)$ on edges, and only edges with an endpoint in $\{T<\abs i_\infty<3T\}$ carry a nonzero difference; there are at most $d(6T+1)^d\leq d\,7^dT^d$ of them. Hence
\[
\mathcal E(g)\leq\frac{d\,7^d}4\,T^{d-2}.
\]
The two supports satisfy $\abs{D_T}=(2T+1)^d\leq(3T)^d$ and
\[
\abs W=(6T+1)^d-(6T-1)^d\leq2d\,(6T+1)^{d-1}\leq2d\,(7T)^{d-1},
\]
by the mean value theorem. Take $\eta=T^{-(3d+12)}$. Then $\log^2(1/\eta)=(3d+12)^2\log^2T$, and the last term in \eqref{d4:eq-mixed} is at most
\[
2T^{-3d-12}\Bigl(JT^{2d+6}(3T)^d+C_WJT^{2d+4}\cdot2d\,(7T)^{d-1}\Bigr)\leq CJT^{-6}.
\]
Write $\Delta_F(V')=P(V'+F)-P(V')$. Applying \eqref{d4:eq-mixed} at zero temperature with the diagonal backgrounds $V+F$ and $V$, and subtracting, we obtain
\[
\abs{\Delta_F(V+B_W)-\Delta_F(V)-\Delta_F(V+A+B_W)+\Delta_F(V+A)}\ \leq\ CJT^{d-2}\log^2T .
\]

The two terms containing $A$ are small. In a ground state with $A$, with or without $B_W$ and with or without $F$, the zero-temperature form of \eqref{d4:eq-defect} gives at each $i\in D_T$
\[
\langle Z_i\rangle-z^*_i\leq\max_{p\geq0}\bigl(16d\,t\sqrt p-Up/2\bigr)=128\,d^2J,
\]
the maximum being attained at $\sqrt p=16dt/U$. Let $P^x_i$ be the projection onto the single-spin state with $X_i=\tfrac12$. The Zeeman energy at $i$ is $Z_i=-2a_iX_i-Jh_i\eps_iS^3_i$. Since $a_iI-2a_iX_i\geq a_i(1-P^x_i)$ (on defects both sides equal $a_iI$), taking the polarized single spin as a trial gives $z^*_i\leq-a_i$, and since $\norm{Jh_iS^3_i}\leq MJ/2$ we obtain $a_i\langle1-P^x_i\rangle\leq\langle Z_i\rangle-z^*_i+MJ/2$, that is,
\[
JT^{2d+6}\langle1-P^x_i\rangle\leq(128\,d^2+M)J .
\]
Moreover $\abs{\langle S^3_i\rangle}\leq\frac32\langle1-P^x_i\rangle^{1/2}$. Indeed $P^x_iS^3_iP^x_i=0$, so $S^3_i=P^x_iS^3_i(1-P^x_i)+(1-P^x_i)S^3_iP^x_i+(1-P^x_i)S^3_i(1-P^x_i)$; by the Cauchy--Schwarz inequality for the state each of the first two terms has expectation at most $\frac12\langle1-P^x_i\rangle^{1/2}$, and the third at most $\frac12\langle1-P^x_i\rangle$. Hence each longitudinal expectation on $D_T$ is at most $C_MT^{-d-3}$ in absolute value, and $\abs{\langle F\rangle}\leq MJ(3T)^dC_MT^{-d-3}\leq C_MJT^{-3}$ in each of these ground states. The variational principle in the ground states with and without $F$ bounds each of the two increments containing $A$ by $C_MJT^{-3}$. Consequently
\begin{equation}\label{d4:eq-wall}
\abs{\Delta_F(V+B_W)-\Delta_F(V)}\ \leq\ C_MJT^{d-2}\log^2T .
\end{equation}

\subsection{Replacing the hopping at the wall}

The local rotation \eqref{eq:2-SW} and the identification of its compression with the singlet projections, leading to \eqref{eq:2-replaced}, are local statements about a set $X$ of edges of bounded cardinality, and they apply verbatim. In the comparison of the two ground energies, the deletion argument in a minimizing state of \eqref{eq:2-replaced} now gives $Up_i/2\leq16d\,t\sqrt{p_i}+16dJ$: removing the projections incident to $i$, each of norm at most $4J$ and at most $2d$ in number, changes the energy by at most $8dJ$ in the original and in the trial state. As before, the probability of any defect on the finite support of the rotation is $O_{\abs X}(r^2)$ in both states, and the ground energies of \eqref{eq:2-SW} and \eqref{eq:2-replaced} differ by $O_{\abs X,\kappa}(Jr)$.

We apply \eqref{eq:2-replaced} to the set $X$ of all edges incident to $W$, with $Z_{\mathrm{loc}}=-V-B_W$ or $Z_{\mathrm{loc}}=-V-B_W-F$. Then
\[
\abs X\leq2d\abs W\leq4d^2(7T)^{d-1},
\]
and $\kappa$ is bounded in terms of $T$ and $M$, independently of $V$. Before the singlet projections are added, the operator is a sum $H_0=H_{\mathrm{int}}+H_{\mathrm{wall}}+H_{\mathrm{ext}}$ of an interior, a wall and an exterior operator acting on disjoint sets of modes, because no hopping incident to $W$ remains and $V$ vanishes near $W$. Each wall site carries the local operator $Ud_i/2-2b_iX_i$, with eigenvalues $\mp b_i$ on single occupancy and $U/2$ on defects. So $H_{\mathrm{wall}}$ has the unique product ground state with $X_i=\tfrac12$ on $W$, and its gap is at least
\[
\Delta_W=C_WJT^{2d+4}.
\]
The added term $Y=-4J\sum_{ij\in X}P_{ij}$ has norm at most
\[
D_*=4J\abs X\leq16\,d^2\,7^{d-1}JT^{d-1}=\frac{C_W}4\,JT^{d-1},
\]
and $\Delta_W\geq4D_*$. Let $\Pi$ be the projection onto the states in which every wall site is in the polarized state, and let $e_*$ be the minimum of the compression of $H_0+Y$ to the range of $\Pi$.

\begin{lemma}\label{d4:lem-schur}
$\abs{\min\spec(H_0+Y)-e_*}\leq2D_*^2/\Delta_W=\frac{C_W}8\,JT^{-6}$.
\end{lemma}

\begin{proof}
The upper bound $\min\spec(H_0+Y)\leq e_*$ is the variational principle. Write $\epsilon_0=\min\spec(H_{\mathrm{int}}+H_{\mathrm{ext}})+\min\spec H_{\mathrm{wall}}$. Since $\Pi$ commutes with $H_0$, the compression of $H_0$ to the range of $\Pi$ is at least $\epsilon_0$ and its compression to the range of $1-\Pi$ is at least $\epsilon_0+\Delta_W$. Hence $e_*\leq\epsilon_0+D_*$, and the compression of $H_0+Y$ to the range of $1-\Pi$ is at least $\epsilon_0+\Delta_W-D_*\geq e_*+\Delta_W-2D_*$. The off-diagonal block $(1-\Pi)Y\Pi$ has norm at most $D_*$. For a vector $\psi=\psi_1+\psi_2$ with $\psi_1=\Pi\psi$, we obtain
\[
\langle\psi,(H_0+Y)\psi\rangle\geq e_*\norm{\psi}^2+(\Delta_W-2D_*)\norm{\psi_2}^2-2D_*\norm{\psi_1}\norm{\psi_2}\geq\Bigl(e_*-\frac{D_*^2}{\Delta_W-2D_*}\Bigr)\norm\psi^2,
\]
by completing the square. Since $\Delta_W-2D_*\geq\Delta_W/2$, this gives the lower bound $e_*-2D_*^2/\Delta_W$, and $2D_*^2/\Delta_W=2(C_W/4)^2J^2T^{2d-2}/(C_WJT^{2d+4})=(C_W/8)JT^{-6}$.
\end{proof}

After the compression the interior and exterior operators act on separate sets of modes, because every modified edge has at most one endpoint off the wall; for $j\in W$ and $i\notin W$ the singlet projection compresses to $(1-d_i)/4-\eps_jS^1_i/2$, an even operator. The remaining part of the argument of Section~\ref{subsec:2-wallhop} applies verbatim: the exterior minimum and the scalar wall energy cancel in the difference of pressures with and without $F$, the interior operator is identical on the original torus and on the Hubbard torus $(\Z/12T\Z)^d$ with $V=0$ and the same wall, \eqref{d4:eq-wall} applied on both tori removes the wall, and on the torus of side $12T$ the full replacement leaves the Heisenberg Hamiltonian $H_s=4J\sum_{\langle ij\rangle}(S_i\cdot S_j-\frac14)$. Writing $P_s(F)=-\min\spec(H_s-F)$ on the spin torus of side $12T$, we have proved
\begin{equation}\label{d4:eq-compare}
\abs{\Delta_F(V)-P_s(F)+P_s(0)}\ \leq\ C_MJT^{d-2}\log^2T+C_{T,M}Jr .
\end{equation}

\subsection{Gaussian domination}

Lemma~\ref{lem:GD} and its proof apply verbatim on the even spin torus of side $12T$ in dimension $d$: the bond-reflection planes may be taken orthogonal to any of the $d$ coordinate directions, and every bond is cut by such a pair of planes. With $u=(-\Delta)^+h/4$ as in Part~I,
\begin{equation}\label{d4:eq-GD}
P_s(F)-P_s(0)\ \leq\ \frac J8\,(h,(-\Delta)^+h)\ \leq\ \frac J8\sum_Q\ell_Q^2\sum_{i\in Q}h_i^2 .
\end{equation}
For the second inequality we need, for a cube $Q$ of side $\ell$ and a real function $v$ on $Q$, the bound $\sum_{i\in Q}(v_i-\bar v_Q)^2\leq\ell^2\mathcal E_Q(v)$, where $\bar v_Q$ is the mean and $\mathcal E_Q$ the Dirichlet energy of the edges inside $Q$. Let $\mathsf A_k$ be the average over the first $k$ coordinates within $Q$, so that $\mathsf A_0v=v$ and $\mathsf A_dv=\bar v_Q$. The differences $\mathsf A_{k-1}v-\mathsf A_kv$, $k=1,\dots,d$, are orthogonal, and on each line in direction $k$ the one-dimensional bound $\sum(v_i-\bar v)^2\leq\ell^2\sum(v_{i+1}-v_i)^2$ applies; it follows from $\abs{v_i-\bar v}\leq\sum\abs{v_{i+1}-v_i}$ and the Cauchy--Schwarz inequality. Since $\mathsf A_{k-1}$ commutes with differences in direction $k$ and contracts the $\ell^2$ norm, $\norm{\mathsf A_{k-1}v-\mathsf A_kv}^2\leq\ell^2\norm{\partial_k\mathsf A_{k-1}v}^2\leq\ell^2\norm{\partial_kv}^2$, and summing over $k$ gives the claim. The Cauchy--Schwarz inequality over the disjoint subcubes and the choice $v=(-\Delta)^+h$ then give \eqref{d4:eq-GD} as in Part~I.

\subsection{Proof of Theorem~\ref{d4:thm-source}}

Choose a centre in each cube of side $T$ as above, and colour the cubes in any order so that the cube of radius $3T+3$ about each centre avoids all earlier cubes of the same colour. At most $m=11^d$ colours are needed. Indeed an earlier cube meeting this radius lies in the cube of radius $4T+3\leq5T$ about the centre; the original cubes are disjoint, so there are at most $(10T+1)^d/T^d<11^d$ of them, the current cube included, for $T\geq4$.

Within one colour insert the tests one cube at a time, each multiplied by $m$. All previously inserted tests form an admissible background $V$ in \eqref{d4:eq-compare}, since they vanish within radius $3T+3$ of the current centre. The increments telescope, with one copy of the error for each cube. Writing $F_{\mathrm{col}}$ for the sum of the original tests of a colour and $k_{\mathrm{col}}$ for its number of cubes, \eqref{d4:eq-compare} and \eqref{d4:eq-GD} give
\[
P(mF_{\mathrm{col}})-P(0)\ \leq\ \frac{m^2J}8\sum_{Q\text{ in colour}}\ell_Q^2\sum_{i\in Q}h_i^2+C_{mM}JT^{d-2}\log^2T\,k_{\mathrm{col}}+C_{T,mM}Jrk_{\mathrm{col}}.
\]
Equivalently $H-E\geq mF_{\mathrm{col}}$ minus the right side, as a form on $\mathcal F$. Averaging over the $m$ colours, allowing empty colours, and restricting to the half-filled space gives \eqref{d4:eq-source} with $C=11^d/8$. The integers $T\leq B$ form a finite range, so the largest of the constants $C_{T,mM}$ and a common radius $r_{B,M}$ can be chosen independently of $k$ and $L$. \qed

\section{A simultaneous estimate at finitely many scales}\label{d4:sec-seed}

The law of the measured spins is the one induced by $\psiU$, with the measurement and the averages $u_s(y)$ of Section~\ref{d4:sec-outline}.

\begin{theorem}\label{d4:thm-seed}
Let $d\geq4$ and fix constants $C_*\geq1$ and $\rho>0$. There are $c_0,c>0$ and $T_0<\infty$ with the following property, and one may take $c_0=0.07$. For any fixed $T\geq T_0$, let $r>0$ be sufficiently small depending on $T$, and let $L$ be even and sufficiently large compared with $T$. Let $k$ disjoint cubes of side $T$ be given. Consider $m$ disjoint cubes of a common side $\ell$ with centres in the concentric $C_*T$-enlargements of the given cubes, where
\[
(\log T)^{0.95}\leq\ell\leq T^{1/2},\qquad m\geq\rho\,k\,(T/\ell)^{\alpha_d}.
\]
For a centre $z$ let $D_z$ be the set of pairs $(s,y)$ with $\ell/4\leq s\leq\ell$ and $\abs{y-z}_\infty\leq30\ell$, and call the cube centred at $z$ good if
\[
\inf_{D_z}\abs{u_s(y)}\geq c_0\qquad\text{and}\qquad\sup_{(s,y),(s',y')\in D_z}\abs{u_s(y)-u_{s'}(y')}\leq(\log\ell)^{-30}.
\]
Then
\[
\Prob(\text{all the specified cubes fail to be good})\leq\exp\bigl(-cm\ell^{d-2+0.2}\bigr).
\]
The constants may depend on $d$, $C_*$, $\rho$ and $\phi$. The choice of $r$ is uniform in $L$, $k$, $m$, the positions of the cubes, and $\ell$ in the indicated range.
\end{theorem}

The threshold $T_0$ is extremely large; see Remark~\ref{d4:rem-thresholds} and \eqref{d4:eq-gain}.

\subsection{Local energy and a finite-wavelength estimate}

Lemma~\ref{lem:local} and its proof apply verbatim on $\Lam=(\Z/L\Z)^d$; the constant in \eqref{eq:3-local} depends on the degree $2d$ through Young's inequality. Lemma~\ref{lem:reset} applies with the obvious normalizations: for every state on a cube $Q$ of even side $S$ there is a spin state $\sigma$ on the periodic cube $(\Z/S\Z)^d$ with
\begin{align}
\frac{\langle H_0\rangle_\sigma-E_{0,S}}{S^d}&\leq C\Bigl(\frac{\langle H_Q-E_Q\rangle}{JS^d}+r+S^{-1}\Bigr),\label{d4:eq-energy}\\
\abs{\langle A_B\rangle_\sigma-\langle A_B\rangle}&\leq Cr+C\abs B^{-1}\sum_{i\in B}\langle d_i\rangle_{\mathrm{rot}},\qquad
S^{-d}\sum_{i\in Q}\langle d_i\rangle_{\mathrm{rot}}\leq Cr^2\Bigl(1+\frac{\langle H_Q-E_Q\rangle}{JS^d}\Bigr),\label{d4:eq-reset}
\end{align}
where $H_0=\sum_{\langle ij\rangle}S_i\cdot S_j$ on the periodic cube, $E_{0,S}$ is its ground energy, $M_B=\abs B^{-1}\sum_{x\in B}\eps_xS_x$ and $A_B=M_B\cdot M_B$. The proof of Lemma~\ref{lem:reset} applies verbatim: every nested commutator of fixed order is a sum of $O(S^d)$ terms with bounded coefficients, and closing the boundary costs an energy $O(S^{d-1})$ in unit exchange.

\begin{proposition}\label{d4:prop-finitewave}
There are constants $c_1,c_2>0$ depending only on $d$, and one may take $c_2=0.010$, such that the following holds. Let $Q$ be tiled by cubes $B$ of side $b$ dividing $S$, with $S$ large and $b\leq c_1\sqrt S$. Then
\begin{equation}\label{d4:eq-finitewave}
\frac{\langle H_Q-E_Q\rangle}{JS^d}+r+S^{-1}\leq c_1b^{-2}\quad\Longrightarrow\quad\frac{b^d}{S^d}\sum_{B\subset Q}\langle A_B\rangle\geq c_2 .
\end{equation}
\end{proposition}

The spin input is the following estimate. For $-1\leq u<1$ put
\[
f(u)=\bigl(u+\tfrac14\bigr)_+\sqrt{\frac{1+u}{1-u}} .
\]
For an integer $n\geq1$ let $\vartheta_1,\dots,\vartheta_n$ be independent and uniformly distributed on $[0,\pi]$, and put $X_n=\frac1n\sum_{i=1}^n\cos\vartheta_i$.

\begin{lemma}[A four-variable integral]\label{d4:lem-fourvar}
For every $d\geq4$,
\[
\E f(X_d)\ \leq\ \E f(X_4)\ <\ 0.65 .
\]
\end{lemma}

\begin{proof}
\emph{Step 1: convexity.} The function $f$ vanishes on $[-1,-\frac14]$. On $(-\frac14,1)$ write $f=(u+\frac14)\varphi$ with $\varphi(u)=\sqrt{(1+u)/(1-u)}$. Since $(\log\varphi)'=\frac12\bigl(\frac1{1+u}+\frac1{1-u}\bigr)=\frac1{1-u^2}$, we have $\varphi'=\varphi/(1-u^2)$ and $\varphi''=\varphi(1+2u)/(1-u^2)^2$, so
\[
f''(u)=2\varphi'+\bigl(u+\tfrac14\bigr)\varphi''=\varphi(u)\,\frac{2(1-u^2)+(u+\frac14)(1+2u)}{(1-u^2)^2}=\varphi(u)\,\frac{\frac94+\frac32u}{(1-u^2)^2}>0 .
\]
At $u=-\frac14$ the function is continuous and its derivative jumps from $0$ to $\varphi(-\frac14)>0$. Hence $f$ is convex on $[-1,1)$.

\emph{Step 2: reduction to four variables.} Let $d\geq4$. For a set $A\subset\{1,\dots,d\}$ with four elements put $X_A=\frac14\sum_{i\in A}\cos\vartheta_i$. Each index lies in $\binom{d-1}3$ of the $\binom d4$ such sets, and $\binom{d-1}3/\binom d4=4/d$, so the average of $X_A$ over all four-element sets $A$ equals $X_d$. By convexity $f(X_d)$ is at most the average of $f(X_A)$, and each $X_A$ has the law of $X_4$. Since $X_d<1$ and $X_A<1$ almost surely, taking expectations gives $\E f(X_d)\leq\E f(X_4)$.

\emph{Step 3: moments.} Write $X=X_4$. Since $\cos(\pi-\vartheta)=-\cos\vartheta$, the law of $X$ is symmetric. With $\E\cos^2\vartheta=\frac12$ and $\E\cos^4\vartheta=\frac38$, and odd moments zero,
\[
\E X^2=\frac1{16}\cdot4\cdot\frac12=\frac18,\qquad \E X^4=\frac1{256}\Bigl(4\cdot\frac38+3\cdot12\cdot\frac14\Bigr)=\frac{21}{512},
\]
where $3\cdot12$ counts the terms $\cos^2\vartheta_i\cos^2\vartheta_j$, $i\neq j$, in the expansion of $(\sum_i\cos\vartheta_i)^4$.

\emph{Step 4: a bound for $W=\E(1-X^2)^{-1}$.} Since $1-\cos t\geq2t^2/\pi^2$ on $[0,\pi]$, on the event $X\geq0$ we have $1-X=\frac14\sum_j(1-\cos\vartheta_j)\geq\frac1{2\pi^2}\sum_j\vartheta_j^2$, and $X^{2n}\leq e^{-2n(1-X)}\leq\exp\bigl(-\frac n{\pi^2}\sum_j\vartheta_j^2\bigr)$. By symmetry and independence, for $n\geq1$,
\[
\E X^{2n}=2\,\E\bigl[X^{2n};X\geq0\bigr]\leq2\Bigl(\frac1\pi\int_0^\pi e^{-n\vartheta^2/\pi^2}\,\dd\vartheta\Bigr)^4=2\Bigl(\int_0^1e^{-nt^2}\,\dd t\Bigr)^4\leq2\Bigl(\frac{\sqrt\pi}{2\sqrt n}\Bigr)^4=\frac{\pi^2}{8n^2}.
\]
By monotone convergence $W=\sum_{n\geq0}\E X^{2n}$. We use $\E X^0=1$, $\E X^2=\frac18$, the bound $\E X^{2n}\leq\E X^4=\frac{21}{512}$ for $2\leq n\leq5$ (since $\abs X\leq1$), and the bound just proved for $n\geq6$ together with $\sum_{n\geq6}n^{-2}<\int_5^\infty x^{-2}\,\dd x=\frac15$:
\[
W\leq1+\frac18+4\cdot\frac{21}{512}+\frac{\pi^2}{40}<1.536 .
\]
In particular $W<\infty$, and $\E\bigl[X^2/(1-X^2)\bigr]=W-1$.

\emph{Step 5: symmetrization.} For $0\leq u<1$ we claim
\[
\bigl[f(u)+f(-u)\bigr]\sqrt{1-u^2}\ \leq\ \frac12+\frac{41}{16}\,u^2 .
\]
Indeed $f(u)\sqrt{1-u^2}=(u+\frac14)_+(1+u)$ and $f(-u)\sqrt{1-u^2}=(\frac14-u)_+(1-u)$. For $0\leq u\leq\frac14$ the left side equals $(u+\frac14)(1+u)+(\frac14-u)(1-u)=\frac12+2u^2$. For $u>\frac14$ it equals $(u+\frac14)(1+u)=u^2+\frac54u+\frac14$, and the difference of the two sides is $\frac{25}{16}u^2-\frac54u+\frac14=(\frac54u-\frac12)^2\geq0$.

\emph{Step 6: conclusion.} By the symmetry of the law of $X$ and Step~5,
\[
\E f(X)=\frac12\,\E\bigl[f(\abs X)+f(-\abs X)\bigr]\leq\E\Bigl[\frac{\frac14+\frac{41}{32}X^2}{\sqrt{1-X^2}}\Bigr]=\frac14\,\E\frac1{\sqrt{1-X^2}}+\frac{41}{32}\,\E\Bigl[X\cdot\frac{X}{\sqrt{1-X^2}}\Bigr].
\]
The Cauchy--Schwarz inequality gives $\E(1-X^2)^{-1/2}\leq\sqrt W$ and $\E[X\cdot X(1-X^2)^{-1/2}]\leq(\E X^2)^{1/2}(W-1)^{1/2}$. Hence
\[
\E f(X)\leq\frac14\sqrt W+\frac{41}{32}\sqrt{\frac{W-1}8}.
\]
The right side is increasing in $W$; at $W=1.54$ it equals $0.6431\ldots$, and $W<1.536$ by Step~4. Therefore $\E f(X_4)<0.6432<0.65$.
\end{proof}

\begin{proof}[Proof of Proposition~\ref{d4:prop-finitewave}]
By \eqref{d4:eq-energy} and \eqref{d4:eq-reset} it suffices to prove the corresponding statement for a spin state $\sigma$ on the periodic cube with small energy excess per site, up to the reset losses in \eqref{d4:eq-reset}. Symmetrize $\sigma$ under translations, the symmetries of the hypercube and spin rotations; this does not change the mean of $\langle A_{B'}\rangle$ over the translates $B'$ of a cube of given side. Put
\begin{gather*}
\delta=\frac{\langle H_0\rangle-E_{0,S}}{S^d},\qquad e=-\frac{\langle H_0\rangle}{S^d},\qquad
\gamma_q=\frac1d\sum_{i=1}^d\cos q_i,\qquad \lambda_q=2d(1-\gamma_q),\\
X_q=S^{-d/2}\sum_x\eps_xe^{\ii q\cdot x}S^3_x,\qquad C_q=\langle X_q^*X_q\rangle,\qquad d_q=\langle[X_q^*,[H_0,X_q]]\rangle,
\end{gather*}
for $q$ in the dual lattice $(2\pi/S)\Z^d\cap(-\pi,\pi]^d$. By symmetry the mean bond correlation is $\langle S_x\cdot S_y\rangle=-e/d$ on every bond, and the transverse part $\langle S^1_xS^1_y+S^2_xS^2_y\rangle$ equals $-2e/(3d)$. The double commutator of $H_0$ with $X_q$ is the sum over bonds of minus the transverse bond operator times the squared difference of the coefficients of $X_q$ across the bond, and $\sum_{\langle xy\rangle}\abs{c_x-c_y}^2=S^{-d}\sum_x\sum_{j=1}^d\abs{1+e^{\ii q_j}}^2=2d(1+\gamma_q)$ for $c_x=S^{-d/2}\eps_xe^{\ii q\cdot x}$. Hence
\[
d_q=\frac{2e}{3d}\cdot2d(1+\gamma_q)=\frac{4e}3(1+\gamma_q).
\]
Only small $\delta$ matters. The alternating product state has energy $-dS^d/4$, so $E_{0,S}\leq-dS^d/4$ and $e\geq d/4-\delta>0$.

\emph{A noisy measurement.} The noisy measurement argument in the proof of Proposition~\ref{prop:finitewave}, based on the unit-exchange form of Lemma~\ref{lem:GD} on the even periodic cube with inverse Laplacian coefficient $\frac12$, applies verbatim and gives $\sum_q\lambda_qC_q^2/(2(C_q+v_q))\leq\delta S^d+\sum_qd_q/(8v_q)$ for all noise variances $v_q>0$. Now $d_q=4\lambda_qI_q^2$ with
\[
I_q=\sqrt{\frac e{6d}}\sqrt{\frac{1+\gamma_q}{1-\gamma_q}}\qquad(q\neq0).
\]
For $C_q>I_q$ the choice $v_q=C_qI_q/(C_q-I_q)$ gives $\frac{C_q^2}{2(C_q+v_q)}-\frac{I_q^2}{2v_q}=\frac{(C_q-I_q)^2}{2C_q}$, and for $C_q\leq I_q$ we let $v_q\to\infty$. Omitting the terms with $C_q=0$,
\begin{equation}\label{d4:eq-avIR}
\sum_{q\neq0}\lambda_q\,\frac{(C_q-I_q)_+^2}{C_q}\ \leq\ 2\delta S^d .
\end{equation}

\emph{Sum rules.} Since $(S^3_x)^2=\frac14$, the site sum rule is $S^{-d}\sum_qC_q=\frac14$. Since $S^{-d}\sum_q\cos q_j\,C_q=-\langle S^3_xS^3_{x+e_j}\rangle=e/(3d)$ by isotropy, the bond sum rule is $S^{-d}\sum_q\gamma_qC_q=e/(3d)$. Hence
\[
S^{-d}\sum_q\bigl(\gamma_q+\tfrac14\bigr)C_q=\frac e{3d}+\frac1{16}.
\]
We next claim that, for all sufficiently large $S$ (depending on $d$),
\begin{equation}\label{d4:eq-integral}
S^{-d}\sum_{q\neq0}f(\gamma_q)<0.66 .
\end{equation}
The function $q\mapsto f(\gamma_q)$ is continuous on $(-\pi,\pi]^d\setminus\{0\}$. Near the origin $1-\gamma_q=\frac1d\sum_i(1-\cos q_i)\geq\frac2{d\pi^2}\abs q_\infty^2$, so $f(\gamma_q)\leq\frac54\sqrt{2/(1-\gamma_q)}\leq C_d/\abs q_\infty$. The lattice points with $\abs q_\infty=2\pi j/S$ number at most $C_dj^{d-1}$, so the normalized sum over $0<\abs q_\infty\leq\eta$ is at most
\[
C_dS^{-d}\sum_{1\leq j\leq\eta S}j^{d-1}\cdot\frac Sj\leq C_d\eta^{d-1},
\]
and the same bound holds for the corresponding part of the integral. On $\abs q_\infty\geq\eta$ the normalized sums converge to the normalized integral. Since $\cos q_i$, for $q_i$ uniform on $(-\pi,\pi]$, has the law of $\cos\vartheta$ with $\vartheta$ uniform on $[0,\pi]$, the normalized integral over $(-\pi,\pi]^d$ equals $\E f(X_d)$. Letting $\eta\to0$, the left side of \eqref{d4:eq-integral} converges to $\E f(X_d)$, which is less than $0.65$ by Lemma~\ref{d4:lem-fourvar}.

\emph{Low frequencies.} Put $x=e/d$, so that $x\geq\frac14-\delta/d$. The function
\[
\varphi(x)=\frac x3+\frac1{16}-0.66\sqrt{\frac x6}
\]
has derivative $\frac13-0.66/(2\sqrt{6x})$, which is positive for $x>0.99^2/6=0.16335$; so $\varphi$ is increasing on $[0.17,\infty)$, and $\varphi(\frac14)=\frac1{12}+\frac1{16}-0.66/\sqrt{24}=0.01111\ldots>0.0111$. By continuity $\varphi(x)>0.010$ for $x\geq\frac14-\delta/d$ when $\delta$ is small. Let $0<w\leq1$. On the set $\lambda_q\geq w^2$ the Cauchy--Schwarz inequality, \eqref{d4:eq-avIR} and the site sum rule give
\[
S^{-d}\sum_{\lambda_q\geq w^2}(C_q-I_q)_+\leq S^{-d}\Bigl(\sum_q\lambda_q\frac{(C_q-I_q)_+^2}{C_q}\Bigr)^{1/2}\Bigl(\sum_{\lambda_q\geq w^2}\frac{C_q}{\lambda_q}\Bigr)^{1/2}\leq\frac{\sqrt{2\delta}}{2w}.
\]
We now split the bond sum rule according to $\lambda_q<w^2$ or $\lambda_q\geq w^2$. On the first set $0\leq\gamma_q+\frac14\leq1.25$. On the second, $q\neq0$; we drop the terms with $\gamma_q<-\frac14$, which are nonpositive, and write $C_q\leq I_q+(C_q-I_q)_+$. Using \eqref{d4:eq-integral},
\[
\frac e{3d}+\frac1{16}\leq1.25\,S^{-d}\sum_{\lambda_q<w^2}C_q+0.66\sqrt{\frac e{6d}}+1.25\,\frac{\sqrt{2\delta}}{2w}.
\]
If $\delta\leq c'w^2$ with $c'$ small enough that $1.25\sqrt{2c'}/2\leq0.0001$, we obtain $1.25\,S^{-d}\sum_{\lambda_q<w^2}C_q\geq\varphi(x)-0.0001>0.0099$, and by isotropy
\[
3S^{-d}\sum_{\lambda_q<w^2}C_q\ \geq\ \frac{3(0.010-0.0001)}{1.25}\ >\ 0.023 .
\]

\emph{Block averages.} Take $w=\alpha/h_0$ with a sufficiently small $\alpha=\alpha(d)>0$. In the principal zone $\lambda_q=2\sum_i(1-\cos q_i)\geq4\abs q^2/\pi^2$, that is $\abs q\leq(\pi/2)\sqrt{\lambda_q}$. For a cube of side $h_0$ and $\abs x\leq\sqrt d\,h_0$ in it, $\abs{e^{\ii q\cdot x}-1}\leq\abs q\abs x\leq\frac\pi2\sqrt d\,\alpha$ on the ball $\lambda_q<w^2$, so for $\alpha$ small the normalized Fourier transform of the indicator of the cube has squared modulus at least $0.99$ there. By Parseval's identity and spin isotropy the average of $\langle A_{B'}\rangle$ over all translates $B'$ of a cube of side $h_0$ is at least $0.99\cdot0.023>0.022$.

Take $h_0=C_0b$ with $C_0=100d$. Each translated window $B'$ consists of the complete cells of the fixed tiling contained in it and a strip of relative volume at most $1-(1-2/C_0)^d\leq2d/C_0$. Since the strip part of $M_{B'}$ is $\abs{B'}^{-1}\sum_{x\in\text{strip}}\eps_xS_x$ and $S_x\cdot S_x\leq\frac34$, the Cauchy--Schwarz inequality bounds its contribution to the root mean square norm $\langle M_{B'}\cdot M_{B'}\rangle^{1/2}$ by $\frac{\sqrt3}2\cdot\frac{2d}{C_0}=\sqrt3\,d/C_0=\sqrt3/100$. By convexity of the squared norm the squared contribution of the complete cells is at most $\sum_{B\subset B'}(b/h_0)^d\langle A_B\rangle$, and each cell lies in at most $h_0^d$ of the $S^d$ windows. By the triangle inequality in $L^2$ over windows and states,
\[
\Bigl(\frac{b^d}{S^d}\sum_{B\subset Q}\langle A_B\rangle_\sigma\Bigr)^{1/2}\geq\sqrt{0.022}-\frac{\sqrt3}{100}>0.131,
\]
and $0.131^2>0.0105$. Finally choose $c_1$ so small that the hypothesis in \eqref{d4:eq-finitewave}, through \eqref{d4:eq-energy}, ensures $\delta\leq c'\alpha^2/(C_0b)^2$, and that the averaged reset loss in \eqref{d4:eq-reset} is below $0.0005$. This gives \eqref{d4:eq-finitewave} with $c_2=0.010$.
\end{proof}

\subsection{Two simultaneous concentration estimates}

\emph{Lengths.} Let $\mathcal Q$ be a family of $M$ disjoint cubes of dyadic side $S$ with union $V$. Tile each cube by cells $B$ of dyadic side
\[
b=\dyadfloor{\kappa S^{1/d}},
\]
with a sufficiently small fixed $\kappa>0$. Then $b\leq c_1\sqrt S$ for large $S$, each cube contains $(S/b)^d$ cells, a number comparable to $\kappa^{-d}S^{d-1}$, and $b^{-2}\geq\kappa^{-2}S^{-2/d}$ is much larger than $S^{-1}$. This choice keeps the tail exponent above $d-2$ after the conversion to measurement outcomes below. Put $Z=\sum_Bb^dA_B$. The tilting identity \eqref{eq:3-tilt} and the commutator estimate following it apply verbatim: each pair in a cell carries the weight $b^{-d}$ in $b^dA_B$, so the two-site spin decomposition of $Z$ has a bounded sum of norms per site, and for $x=\langle\GU\rangle_u/(J\abs V)$ we obtain $x\leq C'u^2$ for small $u$. Separating the cubes from each other and from their exterior cuts at most $CMS^{d-1}$ edges, so by \eqref{eq:3-partition} the mean of their normalized excesses $\langle H_Q-E_Q\rangle/(JS^d)$ is at most $C(u^2+S^{-1})$. For $0\leq u\leq c/b$ and $r\leq c/b^2$, choosing first $\kappa$ and then $c$ small, Markov's inequality shows that at least $95\%$ of the cubes satisfy the hypothesis of Proposition~\ref{d4:prop-finitewave}. Hence $\langle Z\rangle_u\geq0.0095\abs V$, and integrating $-\partial_u\log\langle e^{-uZ}\rangle=\langle Z\rangle_u$ from $0$ to $c/b$ gives $\Prob_{\mathrm{spectral}}(Z\leq0.009\abs V)\leq e^{-c\abs V/b}$. The transfer to measured vectors in the proof of \eqref{eq:3-length} applies verbatim, with $b^{-3}$ replaced by $b^{-d}$ in the moment comparisons, and gives constants $a_0=0.08$ and $\theta_0>0$ with
\begin{equation}\label{d4:eq-length}
\Prob\Bigl(\#\{B:\abs{m_B}\geq a_0\}<\theta_0\abs V/b^d\Bigr)\leq e^{-c\abs V/b}+e^{-c\abs Vb^{-d}\log b}.
\end{equation}
Here we used that on $Z\geq0.009\abs V$ at least a fraction $(0.009-0.008)/\frac34$ of the cells have eigenvalue at least $0.008$ for $A_B$, since $0\leq A_B\leq\frac34$, a bound that does not depend on $d$. Both exponents in \eqref{d4:eq-length} are at least $cMS^{d-1}$, since $\abs V=MS^d$ and $b^d\leq\kappa^dS$.

\emph{Directions.} Assume that the $S$-cubes lie in $k$ boxes of radius $R\asymp T$ whose enlargements of radius $3R+3$ are mutually disjoint. Take $n$ disjoint parent cells $P$ of side $2j$ inside these cubes; for each specify a child $B\subset P$ of side $j$ and a sign $\eta_P\in\{-1,1\}$, and define $g_x$ and $Y$ by
\[
\sum_xg_xv_x=\sum_P\eta_P\Bigl(j^{-d}\sum_{x\in B}v_x-(2j)^{-d}\sum_{x\in P}v_x\Bigr),\qquad Y=\sum_xg_x\eps_xS^3_x .
\]
Then $\sum_P\sum_{x\in P}g_x^2\leq Cnj^{-d}$, $\max\abs{g_x}\leq Cj^{-d}$, and $g$ has zero sum on each parent. For $0<a\leq1$, provided
\begin{equation}\label{d4:eq-cond}
nj^{d-2}a^2\ \geq\ CkT^{d-2}(\log T)^2,
\end{equation}
we claim that for each coordinate $\alpha$
\begin{equation}\label{d4:eq-dir}
\Prob\Bigl(\sum_xg_xm^\alpha_x\geq na\Bigr)\leq2\exp\bigl(-cnj^{d-1}a^2\bigr).
\end{equation}
By spin symmetry we may take $\alpha=3$. For $h=c_4j^{d-2}a$ the field $hg_x$ is bounded by $Cc_4j^{-2}\leq C$ and has zero sum on each parent. Theorem~\ref{d4:thm-source}, applied to the enclosing boxes of side $2R+1$ with the parents as subcubes, gives
\begin{equation}\label{d4:eq-applied}
\frac{\GU}J\ \geq\ hY-Cnh^2j^{2-d}-CkT^{d-2}(\log T)^2,
\end{equation}
since $(2j)^2\sum_xg_x^2\leq Cnj^{2-d}$, and $(2R+1)^{d-2}\log^2(2R+1)\leq CT^{d-2}\log^2T$; the remainder depending on $r$ in \eqref{d4:eq-source} is absorbed by choosing $r$ small depending on $T$. Now tilt the ground state once by the full sum, $\varphi=e^{uY/2}\psiU/\norm{e^{uY/2}\psiU}$ with $u=c_5j^{d-1}a$. For each hopping term the change of $Y$ is at most $Cj^{-d}$, and $uj^{-d}=c_5a/j\leq c_5$, so the even conjugation in \eqref{eq:3-tilt}, now with $Y$ in place of $Z$, changes the term by at most $Ctu^2j^{-2d}$ in norm for small fixed $c_5$. This correction has zero single-occupancy compression at either endpoint. All affected bonds meet the union of the parents, which has $O(nj^d)$ sites. Its expectation is therefore at most $Ctu^2j^{-2d}\sqrt{\langle d_i\rangle}$ at an endpoint $i$ in the union, and the Cauchy--Schwarz inequality and \eqref{eq:3-local} give, for $x=\langle\GU\rangle_\varphi/(Jnj^d)$, the inequality $x\leq C(uj^{-d})^2\sqrt{1+x}$, hence
\[
\frac{\langle\GU\rangle_\varphi}J\leq C\,\frac{nu^2}{j^d}=Cc_5^2\,nj^{d-2}a^2 .
\]
Suppose that $\Prob_{\mathrm{spectral}}(Y\geq na/2)>\exp(-una/4)$. Then $\log\langle e^{uY}\rangle>una/4$, and convexity of $u\mapsto\log\langle e^{uY}\rangle$ gives $\langle Y\rangle_\varphi>na/4$. Inserting this into \eqref{d4:eq-applied},
\[
\frac{\langle\GU\rangle_\varphi}J\geq\Bigl(\frac{c_4}4-Cc_4^2\Bigr)nj^{d-2}a^2-CkT^{d-2}(\log T)^2\geq cnj^{d-2}a^2
\]
after choosing first $c_4$ small and then the constant in \eqref{d4:eq-cond} large. This contradicts the upper bound for $c_5$ small. Thus $\Prob_{\mathrm{spectral}}(Y\geq na/2)\leq\exp(-c_5nj^{d-1}a^2/4)$, and the cost of the wall in Theorem~\ref{d4:thm-source} was paid only once for the whole pattern. Finally, as in Part~I, conditionally on a configuration in the basis of occupations and third spin components the recorded third components are independent, bounded and have means $\eps_xS^3_x$ in the configuration. The sum $\sum_xg_xm^3_x$ has $O(nj^d)$ terms with ranges $O(j^{-d})$, so Hoeffding's inequality bounds the probability of a discrepancy $na/2$ by $\exp(-cn^2a^2/(nj^{-d}))=\exp(-cnj^da^2)$. This proves \eqref{d4:eq-dir}.

\subsection{Proof of Theorem~\ref{d4:thm-seed}}

\begin{proof}[Proof of Theorem~\ref{d4:thm-seed}]
The reduction in the proof of Theorem~\ref{thm:seed} applies verbatim: we choose a dyadic $S$ with $128\ell\leq S<256\ell$, concentric $S$-cubes about the specified centres, boxes of radius $R=\lceil(C_*+10)T\rceil$ about the $T$-cubes, colourings whose numbers of colours are bounded in terms of $d$ and $C_*$ by volume packing, and a largest joint colour class of size $M\geq cm$. We use the tiling of side $b=\dyadfloor{\kappa S^{1/d}}$ on every retained $S$-cube.

At the dyadic levels $j=b,2b,\dots,S/2$ there are $N_j=M(S/j)^d$ children. Put $\tau=(\log\ell)^{-32}$. If more than $\tau N_j$ children have $\abs{m_B-m_P}>\tau$, then some coordinate of $m_B-m_P$ exceeds $\tau/\sqrt3$ in absolute value, and a common child position (one of $2^d$), coordinate (one of $3$) and sign occur for at least $n=\lceil\tau N_j/(6\cdot2^d)\rceil$ disjoint parents with signed increment at least $a=\tau/\sqrt3$. Uniformly in $j$, using $M\geq c\rho k(T/\ell)^{\alpha_d}$, $S\geq128\ell$ and $\alpha_d-(d-2)=1/(20d)$,
\begin{equation}\label{d4:eq-gain}
\frac{nj^{d-2}a^2}{kT^{d-2}(\log T)^2}\ \geq\ c\,\frac{\tau^3MS^dj^{-2}}{kT^{d-2}(\log T)^2}\ \geq\ c_\rho\,\frac{\tau^3}{(\log T)^2}\,\Bigl(\frac T\ell\Bigr)^{1/(20d)}\Bigl(\frac\ell j\Bigr)^2\ \longrightarrow\ \infty,
\end{equation}
since $\ell/j>1/128$, $T/\ell\geq\sqrt T$ and $\tau^{-3}(\log T)^2\leq(\log T)^{98}$, so that the middle expression is at least $c_\rho T^{1/(40d)}(\log T)^{-98}$. Thus \eqref{d4:eq-cond} holds for $T\geq T_0$. For each level the number of choices is at most $\binom{6\cdot2^dN_j}{n}$, whose logarithm is at most $Cn\log(C/\tau)$. This is absorbed by $cnj^{d-1}a^2$, because $j\geq b\geq c\ell^{1/d}$ gives $j^{d-1}\tau^2\geq c\ell^{(d-1)/d}(\log\ell)^{-64}\gg\log(C/\tau)$. Also $nj^{d-1}a^2\geq c\tau^3MS^d/j\geq c\tau^3MS^{d-1}\geq cM\ell^{d-1}\tau^3$. Summing \eqref{d4:eq-dir} over the levels therefore costs at most $\exp(-cM\ell^{d-1}\tau^3)$ for large $\ell$.

On the complementary event the remaining argument of the proof of Theorem~\ref{thm:seed} applies verbatim with $b^3/S^3$ replaced by $b^d/S^d$: at each level the average increment over all children is at most $4\tau$, telescoping gives $M^{-1}\sum_QD^{\mathrm{av}}_Q\leq C\tau\log\ell$ for $D^{\mathrm{av}}_Q=(b/S)^d\sum_{B\subset Q}\abs{m_B-m_Q}$; outside the event in \eqref{d4:eq-length} a fixed positive fraction of the cubes have at least a fraction $\theta_0/2$ of their cells with $\abs{m_B}\geq a_0$, and among them one has $D^{\mathrm{av}}_Q\leq C\theta_0^{-1}\tau\log\ell$; in that cube $\abs{m_Q}\geq a_0-2D^{\mathrm{av}}_Q/\theta_0\geq0.075$ for large $\ell$. For $(s,y)\in D_z$ the weights $w_{s,y}$ have supremum at most $C_\phi\ell^{-d}$ and first differences at most $C_\phi\ell^{-d-1}$, so replacing records by cell averages costs at most $C_\phi b/\ell$, and $\sup_{D_z}\abs{u_s(y)-m_Q}\leq C_\phi(b/\ell+D^{\mathrm{av}}_Q)=o((\log\ell)^{-30})$. The specified cube centred in $Q$ is good with $c_0=0.07$.

The probabilities discarded in \eqref{d4:eq-length} have exponents at least $cMS^{d-1}$, hence at least $cM\ell^{d-1}$, and $M\ell^{d-1}\tau^3\gg M\ell^{d-2+0.2}$ because $\ell^{0.8}\tau^3\to\infty$. Since $M\geq cm$, the sum of all discarded probabilities is at most $\exp(-cm\ell^{d-2+0.2})$. All smallness requirements on $r$ concern only the fixed range of scales up to $CT$, so none depends on $k$ or $L$.
\end{proof}

\section{Signed spin currents}\label{d4:sec-currents}

We keep the notation \eqref{eq:4-params}: $L_1=\log R$, $L_2=\log L_1$, $b=\lfloor L_1/L_2^4\rfloor$, $h=R^{-11/10}$ and $\rho=\log(1/r)$, and the definition of $\Herm X$, $\operatorname{Im}X$ and $\mathfrak r$ for diagonal operators.

\begin{theorem}\label{d4:thm-currents}
Let $d\geq4$. Fix a constant $C_0$, a function $W_0(R)\geq1$ with $\log W_0(R)=o(\log R)$, and $A>0$. Consider the half-filled Hubbard Hamiltonian on the even torus $(\Z/L\Z)^d$, $L\geq4$, with real spin-independent nearest-neighbour hopping $-t$ and repulsion $U>0$, and define $\tau$ by
\[
\tau=s/U,\quad s=L_1^{-1/3}\qquad\text{if }\rho\leq L_2^3;\qquad\qquad
\tau=s/J,\quad s=\exp(-L_2^2)\qquad\text{if }\rho>L_2^3.
\]
Consider any finite family of $M$ labels $e$ with centres in the torus, at most $C_0L_1^{C_0}$ centres, counted with multiplicity, at any one site. For each $e$ let $T_e$ be a real linear combination or integral, of total absolute coefficient mass at most $W_0(R)$, of operators
\[
(\Sp_x\Sm_y-\Sp_y\Sm_x)\,\mathfrak r\Bigl(\prod_{i\in S}\bigl(a_iI+\ii c_iS^3_i\bigr)\Bigr),
\]
where $\mathfrak r\in\{\Herm,\operatorname{Im}\}$ may be chosen separately for each term, all the sites are within distance $C_0b$ of the centre of $e$, $x\neq y$, the set $S$ does not contain $x$ or $y$,
\[
\abs S\leq C_0b^d,\qquad a_i,c_i\in\R,\qquad \abs{a_i\pm\ii c_i/2}\leq1,\qquad \abs{c_i}\leq C_0L_1^{9/8}/b^d .
\]
The parameters and sites may vary inside the integral. Put $Q_e=\ii T_e$ and $Q=\sum_eQ_e$. There are $R_0<\infty$, $r_0>0$ and a function $W_*(R)=\Ro$, depending only on $d$, $C_0$, $W_0$ and $A$, such that for $R\geq R_0$, $0<r\leq r_0$ and every unit vector $\psi$ in the half-filled space,
\begin{equation}\label{d4:eq-main}
h\,\abs{\ip{\psi}{Q\psi}}\ \leq\ \tau\,\ip{\psi}{\GU\psi}+M\bigl(h^2W_*(R)+hR^{-A}\bigr).
\end{equation}
The bound does not depend on the number of labels or on the volume.
\end{theorem}

\subsection{What changes}

The proof of Theorem~\ref{thm:currents} occupies Sections~\ref{sec:currents} and~\ref{sec:exchange}. It is a construction in polylogarithmic neighbourhoods of the labels, and the dimension enters it only through the following facts. In each case we state what replaces the cubic fact; all quantities that were polylogarithmic in Part~I remain polylogarithmic, with exponents that may depend on $d$, and all quantities of the form $\Ro$ remain of that form. The convention of Part~I for $\Ro$ (positive quantities whose logarithm is $o(L_1)$, uniformly in the other parameters) is kept, with uniformity now also depending on $d$.

\begin{enumerate}[label=\textup{(\roman*)}]
\item \emph{Balls.} A ball of lattice radius $v$, in the torus or its lift, has at most $(2v+1)^d$ sites. Every count of sites, labels, slots or markers in a ball of polylogarithmic radius is therefore polylogarithmic. In particular the bound on the number of interior pairs that are not good, $CL_1^Cc(Y,Z)$ in Section~\ref{subsec:4-interp}, holds with $C$ depending on $d$, by the multiplicity hypothesis on the centres.
\item \emph{Degree.} Every site lies on $2d$ edges. In the nested commutator bound \eqref{eq:4-nested}, after $j$ steps the accumulated support has at most $1+j$ sites, and the number of on-site or edge terms meeting it is at most $(2d+1)(1+j)$; so \eqref{eq:4-nested} holds with a constant depending on $d$. In the weighted norm of Section~\ref{subsec:5-sw} the hopping satisfies $\norm T_\kappa\leq4d\,e^{2\kappa}$ in place of $12e^{2\kappa}$, and the tree estimate \eqref{eq:5-tree} holds with $C$ depending on $d$.
\item \emph{Paths.} The endpoints $x,y$ of an elementary operator are within distance $2C_0b$ in the maximum norm, hence joined by a lattice path of length at most $2dC_0b=O(b)$. The word construction of Section~\ref{subsec:4-construction} uses such a shortest path, so its words have length $O(b)$ and total coefficient variation $C^{Cb}r^{-Cb}=\Ro$ for $\rho\leq L_2^3$, as before. Path length enters the costs exponentially; the number of sites of a ball enters only through individual spectator bounds or polynomial prefactors.
\item \emph{Insertion costs.} The cost bounds of Section~\ref{subsec:4-legs} do not involve the dimension. Each spectator factor $a_iI+\ii c_iS^3_i$ costs at most one, so $\norm{T_e}_{\mathrm{ins}}\leq CW_0(R)$ does not grow with the number $\abs S\leq C_0b^d$ of spectators.
\item \emph{Spectator count and the clip.} In Section~\ref{subsec:4-construction} the spectator scale becomes $m_0=b^d$, the other parameters $s=L_1^{-1/3}$, $\omega_0=L_1^{-1/8}$, $p=\lceil C_AL_1\rceil$, $q_0=\lceil C'_AL_1\rceil$, $\xi=L_1^{9/8}$ being unchanged. The truncation and the bound on the clipped estimator are redone in Section~\ref{d4:subsec-clip} below.
\item \emph{Spectator mass.} $\sum_{i\in S}\abs{c_i}\leq C_0b^d\cdot C_0L_1^{9/8}/b^d=C\xi$, as in Part~I. Hence the bound $\sum_\ell2^\ell\norm{A_\ell(v)}_{\mathrm{ins}}\leq\exp(Cb+Cs\xi)=\Ro$ for the partial products in the simultaneous motion holds unchanged, with $s\xi=L_1^{19/24}$.
\item \emph{The exchange regime.} In Section~\ref{sec:exchange} the number of spectators is $m=O(b^d)$, which is polylogarithmic. The tag $\Omega$ is a ball of radius $C(b+(p+q+1)(q+2))$ with $p=\lceil L_1^6\rceil$ and $q\leq11+C_AL_1/L_2^3$, so $(p+q+1)(q+2)\leq L_1^7$ for large $R$, and $\Omega$ and its $O(q^2)$-neighbourhood have at most $(1+C L_1^7)^d\leq CL_1^{7d}$ sites; this is a bound of the form $\mathcal P$, with an exponent depending on $d$. The slot counts satisfy $n_s\leq C_s(m+b+q+1)$, again polylogarithmic, so the buffer requirement \eqref{eq:5-PDelta} can be met.
\item \emph{No relation between $m$ and $p$.} For $d\geq7$ the number $m=O(b^d)$ of ordinary phase slots of a word may exceed $p$. This is harmless. The degree truncation in the moving insertion of Section~\ref{subsec:5-motion} is in the total commutator degree, not in the number of slots, and the supports of the degree-$p$ terms have at most $C(m+b+q+p+1)(q+2)$ sites, which is polylogarithmic. The number of differentiated slots is at most $C(b+q+1)$, which is at most $p$ for large $R$ in every fixed dimension, and this is the only inequality the extrapolation of Section~\ref{subsec:5-record} needs. The ordinary phase slots are clipped at $k_j\leq\mu_j(1+1/n_s)$, so their product is at most $e$ whatever their number, and the overflow estimate with $\lceil Cn_sL_1^2\rceil$ distinguished points uses only $\mu_j/n_s\gg(n_sL_1^2)^2$, which holds since $\mu_j\geq cs\omega_0/(\mathcal Pr^2)$ and $r^{-2}$ exceeds every power of $L_1$ when $\rho\geq L_2^3$. In the tail bound at complex radius $1/\mathcal P_3$ one takes $\mathcal P_3\geq Cm\mathcal P^C$, as in Part~I.
\end{enumerate}

\subsection{The clipped estimator}\label{d4:subsec-clip}

We now redo the bound on the clipped estimator of Section~\ref{subsec:4-construction}, in the regime $\rho\leq L_2^3$, with $m_0=b^d$. Recall that $b=\lfloor L_1/L_2^4\rfloor$, so $m_0\geq cL_1^dL_2^{-4d}$, and that the spectator slot has $\ell_0=U\Delta/2\asymp s\omega\geq cs\omega_0=cL_1^{-11/24}$ uniformly over the extrapolation nodes. The spectator part of the estimator is \eqref{eq:4-spect}, and it is set to zero when a count exceeds $q_0$ or when $\sum_{i\in S}k_i^2>B_0(m_0\ell_0+q_0^2)$. Since $a_i^2+c_i^2/4\leq1$, we have $\abs{a_i+\ii c_ix}^2\leq1+c_i^2x^2$ for real $x$, and with $x=(k^+_i-k^-_i)/(2\ell_0)$ and $\abs{c_i}\leq C_0\xi/m_0$ the modulus of \eqref{eq:4-spect} is at most
\[
\exp\Bigl(\frac{C\xi^2}{m_0^2\ell_0^2}\sum_{i\in S}k_i^2\Bigr).
\]
On the retained records this is at most
\[
\exp\Bigl(CB_0\frac{\xi^2}{m_0\ell_0}+CB_0\frac{\xi^2}{m_0\ell_0}\cdot\frac{q_0^2}{m_0\ell_0}\Bigr),
\]
and
\begin{equation}\label{d4:eq-clip}
\begin{aligned}
\frac{\xi^2}{m_0\ell_0}&\leq C\,L_1^{9/4}\,L_1^{-d}L_2^{4d}\,L_1^{11/24}=C\,L_1^{65/24-d}L_2^{4d},\\
\frac{q_0^2}{m_0\ell_0}&\leq C\,L_1^{2}\,L_1^{-d}L_2^{4d}\,L_1^{11/24}=C\,L_1^{59/24-d}L_2^{4d}.
\end{aligned}
\end{equation}
Both are $o(1)$ because $d\geq4>65/24$. Together with the bounds $(Cq_0b/(s\omega_0))^{Cb}=\Ro$ for the clipped endpoint factors and $\exp(O(L_1^{15/16}))$ for the Chebyshev weights, which do not involve the dimension, this shows that $\varphi_{ej}$ is real with $\sup\abs{\varphi_{ej}}\leq W=\Ro$.

\emph{Cost of removing the cutoffs.} We use \eqref{eq:4-moment} after the nearby phases have been omitted. The majorant $\prod_{i\in S}(1+\kappa_0k_i^2)$ with $\kappa_0=C\xi^2/(m_0^2\ell_0^2)$ has nonnegative falling-factorial coefficients, and under the Poisson comparison each spectator mean is at most $C\ell_0\leq1$; since $\abs S\leq C_0m_0$, the product costs at most $\exp(Cm_0\kappa_0\ell_0)=\exp(C\xi^2/(m_0\ell_0))=1+o(1)$ by \eqref{d4:eq-clip}. An overflow of a single count is tested by the factor $2^{k-q_0}$ exactly as in Part~I, at a cost $2^{-q_0}\Ro$. For the quadratic overflow with all $k_i\leq q_0$ we multiply by $\exp(-B_0(m_0\ell_0+q_0^2)/q_0)\prod_{i\in S}(1+k_i^2e^{k_i/q_0})$, which dominates the indicator because $e^{k_i^2/q_0}\leq1+k_i^2e^{k_i/q_0}$ for $k_i\leq q_0$; for a Poisson variable of mean $\mu\leq1$ the expectations of $k^2$, $k^2e^k$ and $k^4e^k$ are at most $C\mu$, so the logarithm of the comparison cost of the two spectator products is at most $C(m_0\ell_0/q_0+\xi^2/(m_0\ell_0))$, and $B_0$ is chosen larger than this constant plus one. The remaining cost is at most $e^{-cq_0}\Ro$, and increasing $C'_A$ makes both truncation errors at most $R^{-A-3}F(\lambda)$. The remaining steps of Section~\ref{subsec:4-construction}, the interpolation of Section~\ref{subsec:4-interp} and the rules of Section~\ref{subsec:4-rules} apply verbatim, with the facts (i)--(vi) above.

\subsection{Conclusion}
With the replacements (i)--(viii) and the estimates of Section~\ref{d4:subsec-clip}, the text of Sections~\ref{sec:currents} and~\ref{sec:exchange} applies verbatim with $\Z^3$ replaced by $\Z^d$. In particular Proposition~\ref{prop:record} holds for $\rho\geq L_2^3$ with constants depending on $d$, the local replacement \eqref{eq:4-replace} holds on every good pair in both regimes, and the Dini argument of Section~\ref{subsec:4-interp} gives \eqref{d4:eq-main}. The threshold $R_0$ depends on $d$; it has to absorb, for instance, the polylogarithmic factors $L_2^{4d}$ in \eqref{d4:eq-clip}, but this is irrelevant for the existential statements we need. This proves Theorem~\ref{d4:thm-currents}.

\section{A tail bound for simultaneous angular tests}\label{d4:sec-angular}

We use the notation of Section~\ref{subsec:6-notation} with the $d$-dimensional kernels of Section~\ref{d4:sec-outline}: $V_g(t,y;s)=\int_{\R^d}W_{t,y}(x)g(u_s(x))\,\dd x$ with $W_{t,y}(x)=t^{-d}\phi((x-y)/t)$, and the scales
\[
b=\dyadfloor{\frac{\log R}{(\log\log R)^4}},\qquad \tau_R=(\log R)^{-4}.
\]
The stereographic charts, their potentials and the Gevrey cutoffs of Section~\ref{subsec:6-charts} live in spin space $\R^3$ and are used without change; in particular \eqref{eq:6-cap} holds on the buffered cap $\mathcal U_g$ of each chart component $g$, with the compact good set $K_g$. Perimeter and Lebesgue measure now refer to $\R^d$.

\begin{lemma}\label{d4:lem-angular}
Let $d\geq4$, let $R\le L$ be dyadic, and let $e$ range over $k$ disjoint cells of side $R$ in $\Lam$. For each cell $e$ choose a chart component $g_e$, centres $y,y'\in\R^d$ within maximum distance $20R$ of the centre of the cell in periodic lifts, widths $t,t'\in[R/2,R]$, and a signed test given by one of the formulas
\[
Y_e=\pm\bigl(V_{g_e}(t,y;b)-V_{g_e}(t',y';b)\bigr),\qquad
Y_e=\pm\bigl(V_{g_e}(t,y;b)-V_{g_e}(t,y;b/2)\bigr).
\]
Let $D_e$ be the open box of radius $40R$ about the centre of $e$, and let $\Omega_e\subset D_e$ be a specified retained set. Assume that
\[
\sum_e\Per(\Omega_e;D_e)=o(kR^{d-1}\tau_R),\qquad \sum_e\abs{D_e\setminus\Omega_e}=o(kR^d\tau_R),
\]
with rates uniform in all other parameters. For a test of the first kind put $I_e=\{b\}$, and for a test of the second kind $I_e=[b/2,b]$. Fix $C>0$ and let $\mathcal A$ be the event
\[
\sum_e\abs{\{x\in\Omega_e:\ u_s(x)\notin K_{g_e}\ \text{for some } s\in I_e\}}\le CkR^{d-1.1}.
\]
Then for every fixed $c>0$, uniformly for all sufficiently large $R$ and for $0<r\le r_0$ as in Theorem~\ref{d4:thm-currents},
\[
\Prob\Bigl(\mathcal A\ \text{and}\ \sum_eY_e\ge ck\tau_R\Bigr)\le\exp\bigl(-kR^{d-2+0.035}\bigr).
\]
The thresholds are independent of $k$, $L$, the positions and the signs. The cap condition and the mask estimates can throughout be restricted to the concentric open boxes of radius $\lambda R$ for any fixed $22\le\lambda\le40$, with perimeter taken relative to these boxes.
\end{lemma}

\begin{proof}
We follow the nine steps of the proof of Lemma~\ref{lem:angular} and give every changed estimate. Write
\[
V_*=kR^d .
\]
The boxes $D_e$ and fixed enlargements of the cells have bounded multiplicity: since $R\le L$, a box of radius $40R$ contains at most $82^d$ lifts of a given site and meets at most $82^d$ of the disjoint cells. We assume that $R$ is larger than any threshold depending only on $d$, $c$, $C$, the kernel, the chart family and the rates in the hypotheses.

\emph{Step 1: the tests as currents.} For $s\in[b/2,b]$ the argument for \eqref{eq:6-weights}, with the numerator $s^{-d}\phi((i-x)/s)$ and its derivatives bounded by $Cs^{-d}$, $Cs^{-d-1}$, $Cs^{-d}$, gives
\[
\abs{w_{s,x}(i)}+b\abs{\nabla_xw_{s,x}(i)}+\abs{\partial_{\log s}w_{s,x}(i)}\le Cb^{-d},\qquad w_{s,x}(i)=0\ \text{ if }\abs{x-i}_\infty>b,
\]
and since at most $Cb^d$ weights are nonzero, $\abs{u_s(x)}\le\frac32$ and $b\abs{\nabla_xu_s(x)}+\abs{\partial_{\log s}u_s(x)}\le C$, which is \eqref{eq:6-ubounds}. For a test of the first kind the interpolation of $(t,y)$ gives \eqref{eq:6-Be}, now with $\partial_tW_{t,y}=-t^{-1}(dW_{t,y}+(x-y)\cdot\nabla_xW_{t,y})$. Since $t_\lambda\ge R/2$, $\abs{y-y'}\le40\sqrt d\,R$, $\abs{t-t'}\le R/2$ and $\abs{x-y_\lambda}\le\sqrt d\,t_\lambda$ on the support, the field $B_e$ is smooth, supported in the box of radius $21R$, and
\[
\abs{B_e}\le CR^{1-d},\qquad\abs{\operatorname{div}B_e}\le CR^{-d}.
\]
The Gauss--Green formula on $D_e\setminus\Omega_e$ bounds the removal of the missing set by
\[
C\bigl(R^{1-d}\Per(\Omega_e;D_e)+R^{-d}\abs{D_e\setminus\Omega_e}\bigr),
\]
and for a test of the second kind the removal costs $CR^{-d}\abs{D_e\setminus\Omega_e}$. With the retained tests $Y^\Omega_e$ defined as in Part~I, the hypotheses give
\[
\frac1k\sum_e\abs{Y_e-Y^\Omega_e}\le\frac Ck\sum_e\bigl(R^{1-d}\Per(\Omega_e;D_e)+R^{-d}\abs{D_e\setminus\Omega_e}\bigr)=o(\tau_R).
\]
The remarks of Part~I on the restricted version apply verbatim.

\emph{Step 2: the penalty and the tilted law.} Choose the cutoffs $\zeta_e$ of \eqref{eq:6-zeta} and the measures $\nu_e$ as in Part~I, and put
\begin{gather*}
\mathcal P=R^{-0.92}\sum_e\int_{\Omega_e}\int\zeta_e(u_s(x))\,\dd\nu_e(s)\,\dd x,\qquad t_*=\frac{R^{d-2+0.04}}{\tau_R}=\frac{R^{d-1.96}}{\tau_R},\\
K=t_*\sum_eY_e-\mathcal P,\qquad Z=\E\,e^{K}.
\end{gather*}
Suppose that the probability in the lemma exceeds $\exp(-kR^{d-2+0.035})$. On $\mathcal A$ the inner integrals are bounded by the indicators of $\{u_s(x)\notin K_{g_e}\text{ for some }s\in I_e\}$, so that $\mathcal P\le CkR^{-0.92}R^{d-1.1}$, that is, $\mathcal P\le CkR^{d-2.02}$. On the event of the lemma therefore $K\ge ckR^{d-1.96}-CkR^{d-2.02}$, and
\[
\log Z\ge-kR^{d-1.965}+ckR^{d-1.96}-CkR^{d-2.02}\ge\tfrac c2kR^{d-1.96}
\]
for large $R$. Since $\E_KK\ge\log Z$ by nonnegativity of relative entropy, $\mathcal P\ge0$ and $\abs{Y_e}\le C$, we obtain
\begin{equation}\label{d4:eq-tilt}
\begin{gathered}
\E_K\sum_eY_e\ge\tfrac c2k\tau_R,\qquad \E_K\mathcal P\le Ckt_*=\frac{CkR^{d-1.96}}{\tau_R},\\
\sum_e\int_{\Omega_e}\int\E_K\zeta_e(u_s(x))\,\dd\nu_e(s)\,\dd x\le\frac{CkR^{d-1.04}}{\tau_R}.
\end{gathered}
\end{equation}
The rest of the proof shows that the first inequality is false for large $R$.

\emph{Step 3: the physical trial state.} The construction of $F_\alpha=e^{K_\alpha/2}\psiU$, $\rho=Z^{-1}\int\lvert F_\alpha\rangle\langle F_\alpha\rvert\,\dd\alpha$ and $\mathcal D=\Tr(\rho\GU)$ applies verbatim.

\emph{Step 4: oscillation of the score.} The set $\mathcal V$ of sites at which the oscillation $\omega_i$ is not identically zero has $\abs{\mathcal V}\le CV_*$. Changing the configuration at $i$ and a neighbour changes $u_s(x)$ by $O(b^{-d})$ for $\abs{x-i}_\infty\le b+1$ and not at all elsewhere, so a value $V_g(t,y;s)$ changes by at most $CR^{-d}\cdot b^d\cdot b^{-d}=CR^{-d}$, and boundedly many tests are affected. The primitive part of the score oscillates by at most
\[
Ct_*R^{-d}=CR^{-1.96}/\tau_R=R^{-1.96+o(1)}.
\]
For the penalty, the proof of \eqref{eq:6-zetaosc} applies with $b^{-3}$ replaced by $b^{-d}$, since $b^{-d}(\log R)^2=o(1)$: for $\abs{u'-u}\le Cb^{-d}$,
\[
\abs{\zeta_e(u')-\zeta_e(u)}\le C_{M_0}b^{-d}(\log R)^2\bigl(\zeta_e(u)+R^{-M_0}\bigr).
\]
Hence the penalty oscillates at $i$ by at most $R^{-0.92+o(1)}(\bar\zeta_i+R^{-M_0})$ with
\[
\bar\zeta_i=b^{-d}\sum_e\int_{\Omega_e\cap\{\abs{x-i}_\infty\le Cb\}}\int\zeta_e(u_s(x))\,\dd\nu_e(s)\,\dd x,
\]
and by bounded multiplicity $\bar\zeta_i\le C$ and $\sum_i\bar\zeta_i\le CR^{0.92}\mathcal P$. Using $\bar\zeta_i^4\le C\bar\zeta_i$ and \eqref{d4:eq-tilt},
\begin{equation}\label{d4:eq-S4}
\begin{aligned}
S_4:=\sum_i\E_K\omega_i^4&\le CV_*R^{-7.84+o(1)}+R^{-3.68+o(1)}\Bigl(CR^{0.92}\E_K\mathcal P+CV_*R^{-4M_0}\Bigr)\\
&\le kR^{d-4.72+o(1)} .
\end{aligned}
\end{equation}
Here the primitive part contributes $kR^{d-7.84+o(1)}$, and the penalty part contributes the product of $R^{-3.68+o(1)}$ and $kR^{d-1.04+o(1)}$, with exponent $d-1.04-4(0.92)=d-4.72$. In particular $\sup\omega_i=o(1)$ and $S_4\le CV_*$.

\emph{Step 5: energy of the trial state.} The argument of Step~5 of Part~I applies verbatim and gives $\mathcal D\le Ct\,S_4^{1/2}(\sum_{i\in\mathcal V}\Tr(\rho d_i))^{1/2}$, then, by \eqref{eq:3-local}, $\mathcal D^2\le CJ^2S_4V_*+CJS_4\mathcal D$. Hence
\begin{equation}\label{d4:eq-energy6}
\frac{\mathcal D}J\le C(V_*S_4)^{1/2}\le\bigl(kR^d\cdot kR^{d-4.72+o(1)}\bigr)^{1/2}=kR^{d-2.36+o(1)} .
\end{equation}

\emph{Step 6: classical currents.} Replace each differential of $g_e$ on the retained set by the right side of \eqref{eq:6-cap}, defining $\widetilde Y_e$ as in Part~I with the sum over $j=1,\dots,d$. The integrands agree where $u\in\mathcal U_{g_e}$, and elsewhere $\zeta_e=1$ and the difference is at most $C\abs{B_e}\abs{\nabla_xu_b}\le CR^{1-d}b^{-1}$, respectively $CW_{t,y}\abs{\partial_{\log s}u_s}\le CR^{-d}$. By \eqref{d4:eq-tilt} the tilted mean error for tests of the first kind, divided by $k$, is at most
\[
\frac C{kbR^{d-1}}\sum_e\int_{\Omega_e}\int\E_K\zeta_e(u_s(x))\,\dd\nu_e(s)\,\dd x\le\frac{CR^{-0.04}}{b\tau_R}=o(\tau_R),
\]
and for tests of the second kind the prefactor is $C/(kR^d)$, which gives $CR^{-1.04}/\tau_R=o(\tau_R)$. Fold the retained integrals into unit cubes $c(\tilde z)=\tilde z+[-\frac12,\frac12)^d$ about the points of the lifted lattice, and define for labels of the first kind
\[
\Phi_z=\int_{c(\tilde z)\cap\Omega_e}\sum_{j=1}^dR^{d-1}B^j_e\,\nabla H_e(u_b)\cdot\bigl(u_b\times b\,\partial_{x_j}u_b\bigr)\,\dd x,
\]
and for labels of the second kind
\[
\Phi_z=\sigma_e\frac bR\int_{c(\tilde z)\cap\Omega_e}R^dW_{t,y}\int_{b/2}^b\nabla H_e(u_s)\cdot\bigl(u_s\times\partial_{\log s}u_s\bigr)\,\dd\log s\,\dd x .
\]
Then $\abs{\Phi_z}\le C$, $\widetilde Y_e=(R/b)R^{-d}\sum_{z\text{ over }e}\Phi_z$, there are $O(V_*)$ labels with a bounded number at each site, $\Phi_z$ depends only on the outcomes in $X_z=\{i:\abs{i-\tilde z}_\infty\le Cb\}$, and
\begin{equation}\label{d4:eq-symbols}
\frac1k\E_K\sum_eY_e=\frac Rb\,V_*^{-1}\sum_z\E_K\Phi_z+o(\tau_R).
\end{equation}

\emph{Step 7: frozen scores.} Define $K^{(z)}$ and $\Delta_z=K^{(z)}-K$ as in Part~I. The averages change only for $x$ in a set of volume $O(b^d)$, so the primitive part changes by at most $Cb^dt_*R^{-d}=R^{-1.96+o(1)}$. The deleted part $\mathcal P^{\mathrm{del}}_z$ of the penalty is nonnegative and at most $Cb^dR^{-0.92}$, and each penalty integrand is deleted for at most $Cb^d$ labels, so $\sum_z\mathcal P^{\mathrm{del}}_z\le Cb^d\mathcal P$. With \eqref{d4:eq-tilt},
\[
\sup_{z,\alpha,q}\abs{\Delta_z}\le R^{-0.92+o(1)},\qquad V_*^{-1}\sum_z\E_K\abs{\Delta_z}\le R^{-1.96+o(1)}+Cb^dV_*^{-1}\E_K\mathcal P\le R^{-1.96+o(1)},
\]
and, combining the two, $V_*^{-1}\sum_z\E_K\abs{\Delta_z}^2\le R^{-2.88+o(1)}$. The comparison of the classical and quantized means in Part~I applies verbatim and gives
\begin{equation}\label{d4:eq-frozen}
V_*^{-1}\sum_z\abs{\E_K\Phi_z-\Tr(\rho\widehat\Phi_z)}\le\Bigl(V_*^{-1}\sum_z C\,\E_K\abs{\Delta_z}^2\Bigr)^{1/2}\le R^{-1.44+o(1)} .
\end{equation}

\emph{Step 8: quantization.} The local measurement and its quantization formulas are spin-space statements and apply verbatim. The only change is in the size of the weights: $\abs{w_i}\le Cb^{-d}$, so the coefficients satisfy $\abs{C_\ell}\le C\abs\kappa b^{-d}\le C(\log R)^{9/8}b^{-d}$ on the truncated Fourier range $\abs\kappa\le(\log R)^{9/8}$, and the spectator set, contained in $X_z$, has at most $Cb^d$ sites. The sum of the absolute pair weights in \eqref{eq:6-pair} is at most $C\sum_i\abs{w_i}\sum_j\abs{w'_j}\le C$. The Fourier representation of $\nabla H_e$ is an integral over $\xi\in\R^3$ and is unchanged. Hence, for each axis $a$ on a hemisphere, $\widehat\Phi_z=\int\ii\,T_{z,a}\,\dd\sigma_2(a)+O(R^{-A})$, where $T_{z,a}$ are real linear combinations and integrals of the elementary operators of Theorem~\ref{d4:thm-currents} in the axis $a$, with uniformly bounded total coefficient mass per label, sites in $X_z$, at most $Cb^d$ spectators, $\abs{C_\ell}\le C(\log R)^{9/8}b^{-d}$ and $\abs{A_\ell\pm\ii C_\ell/2}\le1$. Our $b$ is within a factor two of the scale $\lfloor L_1/L_2^4\rfloor$, so these bounds fit Theorem~\ref{d4:thm-currents} for a suitable $C_0$.

\emph{Step 9: conclusion.} Theorem~\ref{d4:thm-currents}, applied for each axis with $M=O(V_*)$ labels, a constant $W_0$, a large fixed $A$ and $h=R^{-11/10}$, gives by convexity $h\abs{\Tr(\rho Q_a)}\le\tau\mathcal D+M(h^2W_*(R)+hR^{-A})$, and $\tau\le1/J$ in both regimes. Integrating over $a$, dividing by $hV_*$ and using \eqref{d4:eq-energy6},
\begin{align*}
V_*^{-1}\Bigl|\sum_z\Tr(\rho\widehat\Phi_z)\Bigr|&\le C\frac{\mathcal D}{JhV_*}+R^{-1.1+o(1)}+O(R^{-A})\le\frac{kR^{d-2.36+o(1)}R^{1.1}}{kR^d}+R^{-1.1+o(1)}\\
&=R^{-1.26+o(1)}+R^{-1.1+o(1)} .
\end{align*}
Together with \eqref{d4:eq-frozen} this gives $V_*^{-1}\abs{\sum_z\E_K\Phi_z}\le R^{-1.1+o(1)}$, and \eqref{d4:eq-symbols} gives
\[
\frac1k\E_K\sum_eY_e\le\frac Rb\,R^{-1.1+o(1)}+o(\tau_R)=R^{-0.1+o(1)}+o(\tau_R)=o(\tau_R),
\]
contradicting \eqref{d4:eq-tilt}. Hence the probability in the lemma is at most $\exp(-kR^{d-2+0.035})$. All thresholds for $R$ depend only on $d$, $c$, $C$, the kernel, the chart family and the rates in the hypotheses, and $r\le r_0$ entered only through Theorem~\ref{d4:thm-currents}.
\end{proof}

We record that the tail exponent $d-2+0.035$ exceeds the induction exponent $\alpha_d=d-2+1/(20d)$, by \eqref{d4:eq-relations}; this is what Section~\ref{d4:sec-scales} uses.

\section{Controlling the exceptional set}\label{d4:sec-grids}

The structure of the argument of Section~\ref{sec:exceptional} is unchanged, but almost every exponent in it depends on the dimension, and the fine grid has to be chosen with the ratio $(\log R)^{4+1/d}$ so that the perimeter of the mask stays below $\tau_R$. We therefore give the statement and the proof in full.

\begin{lemma}[Two spatial grids]\label{d4:lem-grids}
Let $d\geq4$, let $R$ be dyadic, let $Q$ be a cube of side $R$, and write $Q_j$ for the concentric cube of half-side $jR$. Use a common axis-aligned nested dyadic grid and lift periodic data to $\R^d$. Let $b$ be the dyadic floor of $\log R/(\log\log R)^4$. For each dyadic $s$ with $b/2\le s\le R/2$ mark a collection $\mathcal B_s$ of bad $s$-cells, and call the other $s$-cells good. Suppose that, for a constant $D$, at each such scale at most $D(R/s)^{\beta_d}$ cells of $\mathcal B_s$ lie in $Q_{200}$. Put
\[
\tau_R=(\log R)^{-4},\ \ K_0=(\log R)^{3},\ \ K_1=(\log R)^{4+1/d},\ \ \ell_i=\dyadfloor{R/K_i},\ \ n_i=R/\ell_i\ \ (i=0,1).
\]
If $R$ is sufficiently large in terms of $d$ and $D$, there are two nonnegative potentials $V_i$ on the grids of side $\ell_i$, thresholds $\vartheta_i$ bounded above and below by positive constants depending only on $d$, and a cubical mask $M$ with the following properties. Call an $\ell_i$-cell \emph{low} if $V_i\le\vartheta_i$ at its centre, and \emph{high} otherwise.
\begin{enumerate}[label=\textup{(\arabic*)}]
\item Any two low coarse cells whose centres belong to $Q_{46}$ can be joined by a face-adjacent path of $O(K_0)$ good coarse cells. For each unmasked fine cell centred in $Q_{45}$ there is a fine cell $z$ at distance at most $CRK_0^{-a_d}$ from its centre such that all ancestors of $z$ at dyadic scales from $\ell_1$ to $\ell_0$, including $z$ itself, are good. Both $z$ and its $\ell_0$-ancestor are low on their respective grids. There is a face-adjacent path from the given fine cell to $z$ consisting of $O(K_1K_0^{-a_d})$ good fine cells. All these paths stay in $Q_{200}$.
\item In $Q_{45}$, the mask $M$ covers all high fine cells and every marked bad cell at any dyadic scale $R^{0.4}\le s\le R/K_1$. Its relative volume and its boundary area in $Q_{45}$, divided by $R^d$ and $R^{d-1}$ respectively, are both $o(\tau_R)$. The union in $Q_{45}$ of the marked cells with $b/2\le s<R^{0.4}$ has relative volume at most $R^{-1.1}$.
\item For a prescribed $Q$ and grid, the number of possible masks is $\exp(o(R^{d-2}))$. The bounds in \textup{(1)}--\textup{(3)} and the two little-$o$ estimates are uniform in the marked configurations for each fixed $d$ and $D$.
\end{enumerate}
The same conclusions hold if good paths must avoid a fixed number of additional layers of cells around each truly bad cell, if the ancestors in \textup{(1)} must avoid those layers, or if the mask must cover them; the constants may then depend on that fixed number. Boundary area in $Q_{45}$ means perimeter relative to the open cube $Q_{45}$.
\end{lemma}

As in Part~I, $\ell_1<\ell_0$, $K_i\le n_i<2K_i$, and the dyadic scales $s\le R/K_1$ are exactly those with $s\le\ell_1$.

\begin{proof}
Constants $C,c$ depend at most on $d$, $D$ and the number $\lambda$ of additional layers. The potentials, paths and mask are formed with $\lambda$-layer enlargements of the bad cells wherever the variant of the lemma requires it.

\emph{Step 1: the potentials.} Translate the centre of $Q$ to the origin and identify the cell centres of the grid of side $\ell_i$ with $\Z^d$. Let $\mathcal B_i\subset\Z^d$ be the set of indices of the bad $\ell_i$-cells centred in $[-75R,75R]^d$, so that $\abs{\mathcal B_i}\le Dn_i^{\beta_d}$. Fix a Lipschitz function $\chi$ on $[0,\infty)$ with values in $[0,1]$, equal to one on $[0,120]$ and to zero on $[124,\infty)$, and define
\[
w_n(v)=(1+\abs v_\infty)^{1-d}\chi(\abs v_\infty/n),\qquad V_i(p)=\sum_{v\in\mathcal B_i}w_{n_i}(p-v)\qquad(p\in\Z^d).
\]
Then $V_i\ge1$ at every index in $\mathcal B_i$. For every finite $E\subset\Z^d$ and $v\in\Z^d$,
\[
\sum_{p\in E}(1+\abs{p-v}_\infty)^{1-d}\le C\abs E^{1/d}.
\]
Indeed, let $h=\lceil\abs E^{1/d}\rceil$; there are at most $C(1+j)^{d-1}$ points at maximum distance $j$ from $v$, so the summands with $\abs{p-v}_\infty\le h$ contribute at most $C(h+1)$, and the remaining at most $\abs E$ summands are each less than $(1+h)^{1-d}\le\abs E^{-(d-1)/d}$. For $\vartheta>0$ and $E=\{V_i>\vartheta\}$ this gives $\vartheta\abs E\le\sum_{v\in\mathcal B_i}\sum_{p\in E}w_{n_i}(p-v)\le C\abs{\mathcal B_i}\abs E^{1/d}$, hence
\begin{equation}\label{d4:eq-grid}
\#\{V_i>\vartheta\}\le C\vartheta^{-d/(d-1)}\abs{\mathcal B_i}^{d/(d-1)} .
\end{equation}

\emph{Step 2: total variation and thresholds.} The discrete total variation of $w_n$ is at most $C\log(2n)$. Indeed a nearest-neighbour step changes $\abs v_\infty$ by at most one; at maximum distance $j$ the difference is at most $C(1+j)^{-d}$ on the support, plus $Cn^{-1}(1+j)^{1-d}$ in the annulus $120n-1\le j\le124n$ where the cutoff varies; and there are $C(1+j)^{d-1}$ points at distance $j$. The first contribution sums to $C\sum_{j\le124n}(1+j)^{-1}\le C\log(2n)$, the second to $C$. Hence
\begin{equation}\label{d4:eq-TV}
\sum_{p\in\Z^d}\sum_{j=1}^d\abs{V_i(p+e_j)-V_i(p)}\le C\abs{\mathcal B_i}\log(2n_i).
\end{equation}
Choose a small $\eta_0\in(0,1/4)$, depending only on $d$, as specified in Step~3, and put $\vartheta_0=\eta_0$. Integrating the number of grid edges crossing the level set $\{V_1>\vartheta\}$ over $\vartheta\in[\eta_0/2,\eta_0]$ gives at most the left side of \eqref{d4:eq-TV}; choose $\vartheta_1\in[\eta_0/2,\eta_0]$ minimizing this number, the smallest among the minimizers. Then the high fine set $\{V_1>\vartheta_1\}$ has at most
\[
2\eta_0^{-1}C\abs{\mathcal B_1}\log(2n_1)\le Cn_1^{\beta_d}\log(2n_1)
\]
boundary faces, and for a fixed $\mathcal B_1$ it is a deterministic set. By \eqref{d4:eq-grid} the number of high cells on either grid is at most $Cn_i^{d\beta_d/(d-1)}$, and each has volume $\ell_i^d=R^dn_i^{-d}$. Since $d-d\beta_d/(d-1)=d(1-\delta_d)/(d-1)=\xi_d$, the total volume of the high cells, divided by $R^d$, is at most
\begin{equation}\label{d4:eq-highvol}
Cn_i^{-\xi_d}\qquad\text{on either grid.}
\end{equation}

\emph{Step 3: paths along two random segments.} Fix $i$ and two low cells with centres $p,q$ in $Q_{46}$, positions measured in grid units. Write $h=\abs{p-q}_\infty$, suppose $h\ge1$, choose $Z$ uniformly in the Euclidean ball of radius $h/4$ about the midpoint of $p$ and $q$, and join $p$ and $q$ to $Z$ by straight segments. The direction of $Z-p$ has a density with respect to surface measure on $S^{d-1}$ bounded by a constant depending on $d$: the ball has volume $c_dh^d$, lies within distance $Ch$ of $p$, and on each ray from $p$ its contribution is at most $\int_0^{Ch}r^{d-1}\,\dd r=C'h^d$. The same holds from $q$. A cube of fixed side about $v$ subtends at $p$ a solid angle at most $C(1+\abs{p-v}_\infty)^{1-d}$: at bounded distance we use the whole sphere, and beyond twice the diameter of the cube its directions lie in a cap of angular radius $C/\abs{p-v}_\infty$, whose measure is at most $C\abs{p-v}_\infty^{1-d}$. Hence the probability that the segment from $p$ to $Z$ meets such a cube is at most $C(1+\abs{p-v}_\infty)^{1-d}$, and similarly for $q$.

In physical coordinates the segments stay in $[-69R,69R]^d$, because $p,q\in[-46R,46R]^d$ and $Z$ lies within Euclidean distance $h/4\le23R$ of the midpoint. Every bad $\ell_i$-cell they could meet, even after enlargement by $\lambda$ layers, is centred in $[-70R,70R]^d$ for large $R$, hence belongs to $\mathcal B_i$, and its index satisfies $\abs{p-v}_\infty\le(115R+(\lambda+1)\ell_i)/\ell_i\le116n_i$, so that $w_{n_i}(p-v)=(1+\abs{p-v}_\infty)^{1-d}$, and likewise from $q$. The union bound over all such obstacles on both segments is therefore at most
\[
C\bigl(V_i(p)+V_i(q)\bigr)\le2C\eta_0<1
\]
once $\eta_0$ is small, since $p$ and $q$ are low. For almost every $Z$ neither segment meets a face of the grid of codimension two or more, and $Z$ lies in the interior of a cell. With positive probability, therefore, the segments meet no enlarged bad cell and pass from cell to cell through the interiors of $(d-1)$-dimensional faces, so the visited cells form a face-adjacent path of good cells. Each segment crosses at most $C(1+h)$ coordinate grid planes, so the path has at most $C(1+h)$ cells, all in $[-70R,70R]^d\subset Q_{200}$. If $p=q$ the single cell is good, since bad cells centred in $[-75R,75R]^d$ have $V_i\ge1>\vartheta_i$; for the same reason, after reducing $\eta_0$, a low cell in $Q_{46}$ avoids every $\lambda$-layer enlargement of a bad cell. For two low coarse cells with centres in $Q_{46}$ we have $h\le92n_0\le184K_0$, which gives the first assertion of (1).

\emph{Step 4: anchors.} Let $x$ be the centre of an unmasked fine cell in $Q_{45}$; since the mask covers all high fine cells, $V_1(x)\le\vartheta_1$. Exclude as anchor locations the high cells of either grid, and the bad cells at every dyadic scale $s$ from $\ell_1$ to $\ell_0$ that meet $Q_{46}$, with their $\lambda$-layer enlargements. By nestedness each excluded set is a union of fine cells. By \eqref{d4:eq-highvol} and the hypothesis, the excluded volume divided by $R^d$ is at most
\[
C\Bigl(n_0^{-\xi_d}+n_1^{-\xi_d}+\sum_{\ell_1\le s\le\ell_0}D\Bigl(\frac Rs\Bigr)^{\beta_d}\Bigl(\frac sR\Bigr)^d\Bigr)\le C\bigl(n_0^{-\xi_d}+n_1^{-\xi_d}+n_0^{-(2-\delta_d)}\bigr)\le C(\log R)^{-3\xi_d},
\]
where the sum is over dyadic $s$ and is bounded by a multiple of its largest term, since $d-\beta_d=2-\delta_d$; we used $n_1\ge n_0\ge K_0=(\log R)^3$ and $\xi_d<2-\delta_d$. Consider the cube about $x$ of radius $RK_0^{-a_d}/2$. Since $RK_0^{-a_d}/\ell_1\ge K_1K_0^{-a_d}=(\log R)^{4-1/(2d)}\to\infty$, the fine cells fully inside this cube have total volume at least $cR^dK_0^{-da_d}=cR^d(\log R)^{-3/2}$, because $da_d=\frac12$. Since $3\xi_d>3>\frac32$, this exceeds the excluded volume for large $R$. A remaining fine cell $z$ in this cube is not high, its coarse ancestor is not high, and none of its ancestors from $\ell_1$ to $\ell_0$ is bad or within $\lambda$ layers of a bad cell. So $z$ and its $\ell_0$-ancestor are low, all the indicated ancestors are good, both have centres in $Q_{46}$, and the distance from $x$ to $z$ is at most $CRK_0^{-a_d}$. The path estimate of Step~3 on the fine grid gives a path of length $O(1+n_1K_0^{-a_d})=O(K_1K_0^{-a_d})$. This proves (1).

\emph{Step 5: the mask.} Let $M$ be the union of the high fine cells and of the bad $s$-cells with $R^{0.4}\le s\le\ell_1$ centred in $[-75R,75R]^d$, with the prescribed $\lambda$-layer enlargements if required. A $\lambda$-layer enlargement of the fine high set is a union of at most $(2\lambda+1)^d$ translates of it, so its volume and perimeter increase at most by that factor. A marked cell of side at most $\ell_1$ that meets $Q_{45}$ is centred in $[-75R,75R]^d$, so in $Q_{45}$ the mask covers every relevant marked cell and all high fine cells. From \eqref{d4:eq-highvol} and summation over the bad cells,
\[
\frac{\abs M}{R^d}\le C\Bigl(n_1^{-\xi_d}+\sum_{R^{0.4}\le s\le\ell_1}\Bigl(\frac sR\Bigr)^{2-\delta_d}\Bigr)\le C\bigl(n_1^{-\xi_d}+n_1^{-(2-\delta_d)}\bigr).
\]
The perimeter of a union is at most the sum of the perimeters. The fine high set contributes its number of boundary faces times $\ell_1^{d-1}$, at most $Cn_1^{\beta_d}\log(2n_1)R^{d-1}n_1^{1-d}$ by Step~2, and an enlarged bad $s$-cell contributes at most $Cs^{d-1}$, there being at most $D(R/s)^{\beta_d}$ of them at scale $s$. Since $d-1-\beta_d=1-\delta_d$, even in the full lift
\[
\frac{\Per(M)}{R^{d-1}}\le C\Bigl(n_1^{-(1-\delta_d)}\log(2n_1)+\sum_{R^{0.4}\le s\le\ell_1}\Bigl(\frac sR\Bigr)^{1-\delta_d}\Bigr)\le Cn_1^{-(1-\delta_d)}\log(2n_1).
\]
Since $n_1\ge K_1=(\log R)^{4+1/d}$, the perimeter bound is at most $C(\log R)^{-(4+1/d)(1-\delta_d)}\log\log R$, and $(4+1/d)(1-\delta_d)=4+\frac3{5d}-\frac1{10d^2}>4$ by \eqref{d4:eq-relations}; the volume bound is at most $C(\log R)^{-(4+1/d)\xi_d}$ with $(4+1/d)\xi_d>4$. Both are $o(\tau_R)$, uniformly in the marked configuration. The smaller marked cells with $b/2\le s<R^{0.4}$, including fixed enlargements, have total volume in $Q_{200}$ at most
\[
CR^d\sum_{s<R^{0.4}}\Bigl(\frac sR\Bigr)^{2-\delta_d}\le CR^{d-0.6(2-\delta_d)},
\]
and $0.6(2-\delta_d)>1.1$ by \eqref{d4:eq-relations}, so this is at most $R^{-1.1}$ times the volume of $Q_{45}$ for large $R$. This proves (2).

\emph{Step 6: counting the masks.} The mask is determined by $\mathcal B_1$, the sets $\mathcal B_s$ with $R^{0.4}\le s\le\ell_1$ restricted to cells centred in $[-75R,75R]^d$, and the high fine set. The fine potential uses at most $Dn_1^{\beta_d}$ indices among $O(n_1^d)$ positions; for given data the high set takes at most $O(n_1^d)+1$ values as the threshold varies, since $V_1$ is supported in a cube of side $O(n_1)$ in grid units. At each masked scale there are at most $D(R/s)^{\beta_d}$ chosen positions among $O((R/s)^d)$. Bounding the number of choices of at most $m$ points among $m'$ positions by $(1+m')^m$, the logarithm of the number of masks is at most
\[
CDn_1^{\beta_d}\log(2n_1)+C\log(2n_1)+CD\log(2R)\sum_{R^{0.4}\le s\le\ell_1}\Bigl(\frac Rs\Bigr)^{\beta_d}\le C(\log R)^{C}+CR^{0.6\beta_d}\log(2R).
\]
Since $0.6\beta_d<d-2$ by \eqref{d4:eq-relations}, this is $o(R^{d-2})$, which proves (3).

\emph{Step 7: periodic data.} Step~7 of the proof of Lemma~\ref{lem:grids} applies verbatim.
\end{proof}

\section{Passage to arbitrary scales}\label{d4:sec-scales}

All constants in this section are independent of the volume. We use the classical law of the measurement, the averages $u_t(y)$, the kernel $W_{t,y}(x)=t^{-d}\phi((x-y)/t)$ on $\R^d$, and
\[
b(R)=\dyadfloor{\frac{\log R}{(\log\log R)^4}},\qquad\tau_R=(\log R)^{-4}.
\]
Spin directions remain in $S^2$. For a cell of side $R$ we write $Q_j$ for the concentric cube of half-side $jR$.

\subsection{Local coordinates and the deterministic alternative}

Section~\ref{subsec:8-coord} applies verbatim: the net $\mathcal N_\eta\subset S^2$, the charts $g_a$ with the identity \eqref{eq:8-chart}, the Lipschitz bound $\Lambda_0$, the coordinates $V^a_s(t,y)=\int W_{t,y}(x)g_a(u_s(x))\,\dd x$ and the sets $I_R(z)=\{(t,y):R/2\le t\le R,\ \abs{y-z}_\infty\le20R\}$, now with $y\in\R^d$. The seed condition is the good condition of Theorem~\ref{d4:thm-seed}; the regular condition with parameters $(m,\sigma)$ consists of the magnitude and diameter conditions and \eqref{eq:8-conv}--\eqref{eq:8-width}; the constants $C_1>10\Lambda_0$, $\theta\in(1-c_0/3,1)$, $\sigma_j=\sigma_0\theta^j$ and $m_j$ of \eqref{eq:8-mj} are as in Part~I, with $c_0=0.07$. The scale rules (i) and (ii) of Section~\ref{subsec:8-step} are unchanged. In place of \eqref{eq:8-sigma} the indices will satisfy
\begin{equation}\label{d4:eq-sigma}
(\log b(R))^{-1}+(\log R)^{-a_d}=o(\sigma_j^2),\qquad a_d=\frac1{2d}.
\end{equation}

\begin{lemma}\label{d4:lem-alternative}
Let $Q$ be a cell of side $R$ with index $j$, with subscale conditions assigned by \textup{(i)} or \textup{(ii)} of Section~\ref{subsec:8-step}, and assume \eqref{d4:eq-sigma} with a rate that is uniform in $j$. Suppose that the marked subcells satisfy the count hypothesis of Lemma~\ref{d4:lem-grids} for a fixed large $D$, and let $M$ be the mask of that lemma. Let $\mathcal T$ be the union of the marked cells in $Q_{45}$ with $b(R)/2\le s<R^{0.4}$. If $R$ is sufficiently large, then either $Q$ satisfies the regular condition of index $j$, or there are a chart $g_a$ required at $Q$, one of its components $g$ and a sign such that a test of Lemma~\ref{d4:lem-angular} with $b=b(R)$, parameters in $I_R$ and this signed component has size at least $\tau_R/3$. In the second case $u_s(x)\in K_a$ for all $s\in[b(R)/2,b(R)]$ and all $x\in Q_{40}\setminus(M\cup\mathcal T)$.
\end{lemma}

\begin{proof}
The proof of Lemma~\ref{lem:alternative} applies verbatim, with Lemma~\ref{d4:lem-grids} in place of Lemma~\ref{lem:grids} and \eqref{d4:eq-sigma} in place of \eqref{eq:8-sigma}, except for the following four quantitative points.

(a) \emph{The fixed coarse cell.} By \eqref{d4:eq-grid} there are at most $Cn_0^{d\beta_d/(d-1)}$ high coarse cells. Since $\beta_d<d-1$, this is fewer than the number $cn_0^d$ of coarse cells centred in $Q_1$ for large $R$, so a low coarse cell $c_*$ centred in $Q_1$ exists.

(b) \emph{The variation along a chain.} A chain has one cell at each dyadic scale from $b$ to $\ell_0$ apart from the two paths, the fine path has $O(K_1K_0^{-a_d})$ cells of side $\ell_1$, and the coarse path $O(K_0)$ cells of side $\ell_0$. Since $\log\ell_i\ge\frac12\log R$, we have $\tau_{\ell_i}\le16\tau_R$, and the total remaining variation along a chain is bounded by a constant times
\begin{equation}\label{d4:eq-chain}
\sum_{b\le s\le R}\tau_s+K_0\tau_{\ell_0}+K_1K_0^{-a_d}\tau_{\ell_1}\le C\bigl((\log b)^{-3}+(\log R)^{-a_d}\bigr).
\end{equation}
Indeed the dyadic sum is at most $C(\log b)^{-3}$, next $K_0\tau_{\ell_0}\le C(\log R)^{-1}\le C(\log R)^{-a_d}$, and finally, since $\frac1d-3a_d=-\frac1{2d}$,
\[
K_1K_0^{-a_d}\tau_{\ell_1}\le C(\log R)^{4+\frac1d-\frac3{2d}-4}=C(\log R)^{-a_d}.
\]
By \eqref{d4:eq-sigma} this is $o(\sigma_j^2)$, so the retained bound \eqref{eq:8-retained} holds on $Q_{40}\setminus(M\cup\mathcal T)$ as in Part~I. Its exceptional volume, including the mask, is $o(\tau_R)R^d$ by Lemma~\ref{d4:lem-grids}(2).

(c) \emph{The averaging identity.} The identity \eqref{eq:8-average} holds with the same error $O((b+1)/R)$: now $\abs{\nabla W_{t,y}}\le CR^{-d-1}$ and $O(R^d)$ sites are relevant, so replacing $W_{t,y}(x)$ by $W_{t,y}(i)$ costs $O(b/R)$, and the Riemann sum normalization of the kernel of width $t$ differs from one by $O(1/R)$.

(d) \emph{Centring.} In the proof of \eqref{eq:8-center} the high coarse cells have relative volume $O_D(K_0^{-\xi_d})$ by \eqref{d4:eq-highvol}. The errors $\tau_R+O(\ell_0/R)+CK_0\tau_{\ell_0}+O_D(K_0^{-\xi_d})$ are bounded by $C((\log R)^{-1}+(\log R)^{-3\xi_d})\le C(\log R)^{-a_d}$, hence are $o(\sigma_j^2)$ by \eqref{d4:eq-sigma}.

The remaining parts of the proof (the common direction, the length and direction at the parent, the identification of a large test, the contraction and the choice of $\eta$, $C_2$, $\sigma_0$) do not involve the spatial dimension and apply verbatim.
\end{proof}

\subsection{The probability estimates}\label{d4:subsec-prob}

Every dyadic scale in the range under consideration is assigned a condition, seed or regular of some index, by the rules of Section~\ref{d4:subsec-init}. For $k$ specified disjoint cells of side $R\le L$ we aim for
\begin{equation}\label{d4:eq-prob}
\Prob(\text{every cell fails its condition})\le\exp(-kR^{\alpha_d}).
\end{equation}
Consider first the induction step, assuming the corresponding bounds at the subscales for the families used below. For each parent we use a deterministic nested grid in its lift. The number of candidate $s$-cells in all the working cubes $Q_{200}$ is at most $Ck(R/s)^d$, and, by the packing argument of Section~\ref{subsec:8-prob}, any $n$ of them contain at least $n/C_3$ pairwise disjoint cells, with a constant $C_3=C_3(d)$.

\emph{First alternative.} Suppose that at least half the parents violate the count hypothesis of Lemma~\ref{d4:lem-grids}. Then there is a dyadic $s$ with at least $10C_3k(R/s)^{\alpha_d}$ bad occurrences. Indeed, otherwise the sum over parents and scales of their counts divided by $(R/s)^{\beta_d}$ is at most
\[
10C_3k\sum_{p\ge1}2^{-p(\beta_d-\alpha_d)}=10C_3k\sum_{p\ge1}2^{-p/(20d)},\qquad R/s=2^p,
\]
and we fix $D$ larger than twice the constant $10C_3\sum_{p\ge1}2^{-p/(20d)}$, which is finite because $\beta_d>\alpha_d$; then fewer than half the parents could violate the count hypothesis. Choose $n=\lceil5k(R/s)^{\alpha_d}\rceil$ disjoint bad occurrences at that scale. The number of candidates is $N\le\lceil Ck(R/s)^d\rceil$, so $N/n\le C(R/s)^{d-\alpha_d}\le CR^2$, independently of $k$. By the induction hypothesis at scale $s$ and $s\ge b(R)/2$,
\[
\binom Nn\exp(-ns^{\alpha_d})\le\Bigl(\frac{eN}n\Bigr)^n\exp(-ns^{\alpha_d})\le\exp\bigl(3n\log(CR)-ns^{\alpha_d}\bigr)\le\exp(-0.9\,ns^{\alpha_d})
\]
as soon as $3\log(CR)\le0.1\,(b(R)/2)^{\alpha_d}$. Since $\alpha_d>2$ and the quantity $b(R)/2$ is comparable to $\log R/(\log\log R)^4$, this holds once
\[
(\log R)^{\alpha_d-1}\ge C(\log\log R)^{4\alpha_d};
\]
this requirement is much milder than the corresponding one in Part~I, and it is met by taking the parent sizes, which are at least $\sqrt S$, large. Since $ns^{\alpha_d}\ge5kR^{\alpha_d}$, summation over the $O(\log R)$ scales shows that the first alternative has probability at most $C\log R\cdot\exp(-4.5\,kR^{\alpha_d})$.

\emph{Second alternative.} Otherwise, if all the parents fail, more than half of them satisfy the count hypothesis, and by Lemma~\ref{d4:lem-alternative} each of these has a large signed test. Select $\lceil k/2\rceil$ such parents and discretize the scaled parameters $(t/R,(y-z)/R)$ at mesh $c\tau_R$, using a net inside the parameter set; as in Part~I a test of size $\tau_R/3$ yields one of size $\tau_R/5$ at net parameters. For each parent there are $\exp(O(\log\log R))$ choices of the chart, the component, the sign, the kind of test and the net parameters, and $\exp(o(R^{d-2}))$ choices of the mask by Lemma~\ref{d4:lem-grids}(3). Including the choice of the selected parents there are at most $2^k\exp(k\,o(R^{d-2}))$ choices. For each we apply Lemma~\ref{d4:lem-angular} on the boxes of radius $40R$, with $\Omega_e$ obtained by removing the masks, with $c=1/5$, and with the tiny cells accounting for the event $\mathcal A$: by Lemma~\ref{d4:lem-grids}(2) their volume in each box is at most a constant times $R^{d-1.1}$, and the perimeter and volume hypotheses hold with uniform rates. The failure probability of this alternative is at most
\[
2^k\exp\bigl\{k\,o(R^{d-2})-\lceil k/2\rceil R^{d-2+0.035}\bigr\}.
\]
Since $\alpha_d<d-2+0.035$ by \eqref{d4:eq-relations}, both alternatives have probability at most $\frac12\exp(-kR^{\alpha_d})$ for large $R$, which proves \eqref{d4:eq-prob}. No union over all positions on the torus has been taken.

\subsection{Initialization, choice of constants, and limits}\label{d4:subsec-init}

The order of the choices is that of Section~\ref{subsec:8-init}, with every constant allowed to depend on $d$. (1) The dimension $d$, the kernel $\phi$ and the chart family are fixed, and Theorem~\ref{d4:thm-seed} is applied with $C_*=3000$ and $\rho=1$; this fixes $c_0=0.07$ and the constants $c$ and $T_0$ of that theorem. (2) Then $\theta\in(1-c_0/3,1)$, $\eta$, the net $\mathcal N_\eta$, $C_1>10\Lambda_0$, $C_2$, $\sigma_0$, and $D$, determined by $C_3(d)$ as in Section~\ref{d4:subsec-prob}; the constant $\eta_0$ of Lemma~\ref{d4:lem-grids} depends only on $d$. (3) Then the dyadic integer $S$ is taken sufficiently large. (4) Then the dyadic integer $B>S$ is chosen with $b(B)\ge4S$, in the range where $\log x/(\log\log x)^4$ is increasing. (5) Then $r_*>0$ is taken small enough. (6) Finally, for each fixed $0<r\le r_*$, the even side $L$ is taken sufficiently large.

\emph{Index zero.} For each dyadic $T\in[S,B]$ we prove \eqref{d4:eq-prob} at index zero. Fix $T$ and arbitrary $k_0$ disjoint $T$-cells, and argue by ascending induction on dyadic $R$ with $(\log T)^{0.95}\le R\le T$, using seed conditions at $R\le\sqrt T$ and regular conditions of index zero at $R>\sqrt T$. We demand \eqref{d4:eq-prob} only for families of $k$ disjoint $R$-cells whose centres are within maximum distance $C_4(T-R)$ of the given centres, with $C_4=1000$, and with
\[
k\ge k_0(T/R)^{\alpha_d}.
\]
For $R\le\sqrt T$, Theorem~\ref{d4:thm-seed} with the enlargement $3000$ and $\rho=1$ gives these bounds: $\ell=R$ lies in $[(\log T)^{0.95},T^{1/2}]$, the centres lie in the $3000T$-enlargements of the given cubes, the number of cells satisfies $k\ge k_0(T/R)^{\alpha_d}$, and $\exp(-ckR^{d-2+0.2})\le\exp(-kR^{\alpha_d})$ since $d-2+0.2>\alpha_d$ and $cR^{0.2-1/(20d)}\ge1$ for $R\ge(\log S)^{0.95}$ when $S$ is large. Here the seed range $\ell\le T^{1/2}$ need not be shrunk: the gain $(T/\ell)^{1/(20d)}$ in \eqref{d4:eq-gain} dominates the logarithmic losses for every $\ell\le\sqrt T$. For a regular step $R>\sqrt T$ we have $(\log T)^{0.95}\le b(R)/2\le b(R)<\sqrt T$ for $S$ large, so case (i) applies with cutoff $\sqrt T$. Each family of $n$ subcells selected in the first alternative satisfies $n\ge5k(R/s)^{\alpha_d}\ge k_0(T/s)^{\alpha_d}$, and its centres satisfy the distance condition because subcells are taken within $201R$ of their parents and $C_4(T-R)+201R\le C_4(T-s)$. In the second alternative Lemma~\ref{d4:lem-angular} applies to any disjoint parents. At $R=T$ the given $k_0$ cells form an admissible family, which gives the unrestricted estimate at scale $T$.

\emph{Positive indices.} For $R>B$ put $j(R)=1+j(b(R))$, with $j=0$ on $[S,B]$. The indices are nondecreasing and $b(R)/2\ge2S$, so case (ii) applies at every $R>B$, and ascending induction from the unrestricted estimates at the dyadic $T\in[S,B]$ proves \eqref{d4:eq-prob} for all dyadic $B<R\le L$.

\emph{The condition \eqref{d4:eq-sigma}.} As in Part~I, enlarge $S$ so that $\log b(x)\le\theta^4\log x$ for $x\ge S$. Then $\theta^{-2j(R)}\le(\log R/\log S)^{1/2}$ for all $R$, and for positive index the recursion gives the sharper bound $\theta^{-2j(R)}\le\theta^{-2}(\log b(R)/\log S)^{1/2}$. Since $\sigma_j^2=\sigma_0^2\theta^{2j}$ and $\log b(R)\le\log\log R$, for positive index
\[
(\log b(R))^{-1}\sigma_{j(R)}^{-2}\le C(\log b(R))^{-1/2},\qquad(\log R)^{-a_d}\sigma_{j(R)}^{-2}\le C(\log\log R)^{1/2}(\log R)^{-1/(2d)},
\]
and both tend to zero; here the first, cruder bound would not suffice, since $(\log R)^{1/2-1/(2d)}$ does not tend to zero. For index zero $\sigma_0$ is fixed and the parents have size at least $\sqrt S$, so \eqref{d4:eq-sigma} holds once $S$ is large. The rates depend only on $d$, $\sigma_0$ and $\theta$.

\emph{Order of limits.} All the large-size requirements are fixed once $d$, the kernel, the packing constants and the chart family are chosen; in particular $c_0$ does not depend on $S$. We choose $S$ after these constants and $B$ next, then $r_*>0$ small enough for Theorem~\ref{d4:thm-currents}, hence for Lemma~\ref{d4:lem-angular}, and for the finitely many applications of Theorem~\ref{d4:thm-seed} with dyadic $T\in[S,B]$. The lower threshold on the even side $L$ is chosen to satisfy this finite list for each fixed $0<r\le r_*$. All later steps are uniform in the number of scales. As noted in Remark~\ref{d4:rem-thresholds}, $S$ and therefore $U_0(d)=1/r_*$ are enormous; only their existence is used.

\subsection{Proof of Theorem~\ref{thm:main} for $d\geq4$}\label{d4:subsec-main}

Fix $d\geq4$ and $0<r\le r_*$, that is, $U/t\ge U_0(d):=1/r_*$, and let $L$ be even and larger than the threshold of Section~\ref{d4:subsec-init} and than $2B$. Let $R$ be the largest dyadic integer at most $L$, so that $L/2<R\le L$ and $R>B$, and consider a single cell of side $R$. By \eqref{d4:eq-prob} with $k=1$, its regular condition of index $j(R)$ holds with probability at least $1-\exp(-R^{\alpha_d})$.

The set of centres $\{y:\abs{y-z}_\infty\le20R\}$ at width $R$ covers a fundamental cube of the torus. On the event just described all $u_R(y)$ there have length at least $m_{j(R)}\ge0.065$, and their directions have diameter at most $C_1\sigma_0<1/100$. The uniform spatial average of $u_R$ over a fundamental cube equals $N^{-1}\sum_{i\in\Lam}m_i$: by translation covariance $w_{R,y}(i)=w_{R,y-i}(0)$, by normalization $\sum_iw_{R,y}(i)=1$, and integrating over a fundamental cube and summing over the lifts of each site gives $\int_{\R^d}w_{R,y}(i)\,\dd y=1$ for every site. Taking the component in a fixed direction $n_R(y_0)$ and using $n_R(y)\cdot n_R(y_0)\ge1-10^{-4}/2$, we obtain on this event
\[
\Bigl|N^{-1}\sum_im_i\Bigr|\ge0.065\,(1-10^{-4}/2)>0.06 .
\]
The local measurement choices are independent, the one-site measurement has mean $\eps_iS_i$, and for distinct sites $\E(m^\alpha_im^\alpha_j)=\langle\psiU,\eps_iS^\alpha_i\,\eps_jS^\alpha_j\psiU\rangle$. Hence only the equal-site terms differ between $\E\abs{N^{-1}\sum_im_i}^2$ and $q_N(U)$ of \eqref{eq:1-q}, and since $\abs{m_i}^2=9/4$ and $0\le\sum_\alpha\langle(S^\alpha_i)^2\rangle\le3/4$,
\[
\Bigl|\E\Bigl|N^{-1}\sum_im_i\Bigr|^2-q_N(U)\Bigr|\le\frac9{4N},\qquad N=L^d .
\]
Combining the two displays,
\[
q_{L^d}(U)\ \ge\ (0.06)^2\bigl(1-e^{-R^{\alpha_d}}\bigr)-\frac9{4L^d},
\]
which is \eqref{eq:1-quantd}. As $L\to\infty$ through even values, $R\to\infty$, and the right side tends to $(0.06)^2=0.0036$; in particular it exceeds $3/1000$ for all sufficiently large even $L$. Therefore, at each fixed $U/t\ge U_0(d)$,
\[
\liminf_{\substack{L\to\infty\\ L\ \mathrm{even}}}q_{L^d}(U)\ \ge\ (0.06)^2=\frac{36}{10000}>\frac3{1000}.
\]
This proves Theorem~\ref{thm:main} for every $d\geq4$. \qed

%% file: part3a_square.tex
\part{The square lattice}

\section{Structure of Part III}\label{sq:sec-structure}

Throughout Part~III the dimension is $d=2$, so that $\Lam=(\Z/L\Z)^2$ with $L\geq4$ even, $N=L^2$ and $\eps_x=(-1)^{x_1+x_2}$. We prove Theorem~\ref{thm:comparison} and Corollary~\ref{cor:square}. The scheme of Part~I is kept: a simultaneous estimate on finitely many scales obtained by comparison with a Heisenberg reference system, an extensive form bound at the original coupling, a tail bound for angular tests, and an induction over dyadic scales. Three ingredients change in an essential way.

First, the Kennedy--Lieb--Shastry sum rule used in the proof of Proposition~\ref{prop:finitewave} fails on the square lattice, and no explicit sum-rule margin is available. We replace it by information on the whole set $\mathcal M$ of symmetrized energy-minimizing states of the spin-$\frac12$ Heisenberg antiferromagnet on $\Z^2$. In Section~\ref{sq:sec-heisenberg} we prove that every state in $\mathcal M$ is reflection positive and obeys the Marshall sign rule, that every minimizing state satisfies an operator inequality for local sources, and that, as a consequence, a block-average estimate holds for every spin state of small excess energy density with a constant arbitrarily close to $3\gamma_*$ (Lemma~\ref{sq:lem-uniform}). Section~\ref{sq:sec-seed} turns this into the simultaneous estimate on fixed scales, Theorem~\ref{sq:thm-seed}, which replaces Theorem~\ref{thm:seed}.

Second, in two dimensions the energy of a twist of a region does not grow with its size, and the exponents of Part~I leave no room. The form bound of Section~\ref{sq:sec-currents}, Theorem~\ref{sq:thm-currents}, concerns short spin exchanges $\Sp_x\Sm_y-\Sp_y\Sm_x$ between sites at distance $O((\log R)^{0.98})$, multiplied by diagonal factors spread over a much larger polylogarithmic region. It is the two-dimensional form of Theorem~\ref{thm:currents}, and we state precisely which steps of Sections~\ref{sec:currents} and~\ref{sec:exchange} change.

Third, angular coordinates are no longer differentiated directly. In Section~\ref{sq:sec-angular} the difference of two local angular coordinates is written as a sum of short spin pairs along crossing rows and columns of local averages, by a scalar representation of the stereographic chart and a holomorphic mean-value formula (Lemma~\ref{sq:lem-angle}). The rows and columns carry products that vanish at each of their vertices, so that no division by a possibly vanishing local quantity occurs.

The remaining sections of this part construct the planar paths and the induction over scales, prove the tilting estimate for the angular tests, and assemble the proofs of Theorem~\ref{thm:comparison} and Corollary~\ref{cor:square}.

\emph{The two lengths.} Write $\Lone=\log R$. Two length requirements compete. The two sites of an exchange must be close enough that an ordered product of hoppings producing the exchange has cost $\Ro$; and failures of the induction must be counted on squares large enough that the tail for a single failure absorbs the logarithm of the number of possible positions. We use
\[
b\asymp\Lone^{0.98}\qquad\text{and}\qquad B\asymp\Lone^{1.68}
\]
for these two requirements, so that $n=B/b\asymp\Lone^{0.70}$; Section~\ref{sq:sec-angular} connects them. The induction proves that $k$ specified squares of side $R$ all fail to be regular with probability at most $\exp(-kR^{0.80})$; this is the source of the tail $R^{0.80}$ in Theorem~\ref{thm:comparison}. An auxiliary exponent $0.81$ bounds the number of bad cells of side $s$ allowed inside a square of side $R$, by a constant times $(R/s)^{0.81}$, and the angular tolerance is $(\log R)^{-4}$. The following comparisons, in the limit $R\to\infty$, show where strict margins enter.
\begin{center}
\renewcommand{\arraystretch}{1.25}
\begin{tabular}{p{7.4cm}l}
Estimate & Comparison\\
\hline
Cost of counting failures at width $B$ & $B^{0.80}\asymp\Lone^{1.344}\gg\Lone$\\
Tail on a prescribed line or area at width $b/8$ & $\Lone^{0.784}\gg\Lone^{0.70}\gg\Lone^{0.61}$\\
Number of unusable array points outside the exceptional set & $O(\Lone^{0.54})=o(\Lone^{0.57})$\\
Power in the Fourier tail after truncation & $1.08\cdot\frac{19}{20}=1.026>1$\\
Coarea estimate for the boundary, divided by $R$ & $3.9+1.7(1-0.81)>4$\\
Logarithm of the number of lists of large failed cells & $O(R^{0.7776}\log R)=o(R^{0.80})$\\
Cost of a count violation under the changed law & $0.81-0.94(0.81-0.80)=0.8006>0.8002$\\
Energy from a score on a coarse square & $2+2(0.81-2\cdot0.94)=-0.14$
\end{tabular}
\end{center}
The small separations in the last two lines matter even at fixed coupling. In particular, charging the localization cost of the smallest scale against the area of a whole square would lose the estimate; in the tilting estimate this cost is charged, through a succession of differences of sums of exchanges, only against the area removed at the same step.

\emph{Conventions.} Constants $C,c$ are positive and independent of the volume, of the number of boxes or labels, and of the coupling in the ranges indicated, unless a dependence is stated. Auxiliary symbols are local to each section. In particular the letter $\tau$ denotes a small time in the proof of Lemma~\ref{sq:lem-rp}, a tolerance in the proof of Theorem~\ref{sq:thm-seed}, and the time unit of Theorem~\ref{sq:thm-currents}, and the letter $h$ denotes a field in Sections~\ref{sq:sec-heisenberg} and~\ref{sq:sec-seed} and a small number in Section~\ref{sq:sec-currents}. Several estimates hold only for extremely large values of $R$, for instance because a quantity such as $(\log\log R)^3(\log R)^{-0.02}$ must be small; we point this out where it happens. It is harmless, because the threshold $r_*$ in Theorem~\ref{thm:comparison} is only asserted to exist.

\section{The Heisenberg input}\label{sq:sec-heisenberg}

In this section $H_0=\sum_{\langle xy\rangle}h_{xy}$, $h_{xy}=S_x\cdot S_y$, is the unit-exchange spin-$\frac12$ Heisenberg antiferromagnet, either on $\Z^2$, where it is used only through commutators with local operators, or on an even periodic square of side $S$, where we write $E_{0,S}=\min\spec H_0$. We write $X_x=S^1_x$, $Q=(\pi,\pi)$, and
\[
K=-\Delta_{\mathrm{lat}},\qquad \lambda(k)=4-2\cos k_1-2\cos k_2 ,
\]
for the lattice Laplacian on $\Z^2$ and its symbol.

\subsection{Minimizing states}

Let $E^o_s$ be the minimum of the Heisenberg Hamiltonian of an open $s\times s$ square, with internal bonds only. Each bond operator $h_{xy}$ has spectrum $\{-\frac34,\frac14\}$, and in a product state its expectation is $\langle S_x\rangle\cdot\langle S_y\rangle\in[-\frac14,\frac14]$. If $s$ divides the even side $S$, the periodic square of side $S$ is a union of $(S/s)^2$ open $s$-squares and $2S^2/s$ cut bonds; comparing with a product of tile ground states from above and bounding the cut bonds below by $-\frac34$ gives
\[
\Bigl|\frac{E_{0,S}}{S^2}-\frac{E^o_s}{s^2}\Bigr|\leq\frac3{2s}.
\]
Applying this with $S=ss'$ to two even sides $s,s'$ shows that $E^o_s/s^2$ is a Cauchy sequence along even $s$. Its limit $e_*$ satisfies $\abs{E_{0,S}/S^2-e_*}\leq3/S$ for every even $S$.

A state $\omega$ on the quasi-local spin algebra of $\Z^2$ is called \emph{minimizing} if it is translation invariant and $\omega(h_{0,e_1}+h_{0,e_2})=e_*$, that is, if its energy per site is $e_*$. The set $\mathcal M$ of Section~\ref{sec:intro} consists of the minimizing states invariant under spin rotations, under the symmetries of the square fixing the origin and under time reversal; for the antilinear time reversal $\vartheta$, invariance means $\omega(\vartheta(A))=\overline{\omega(A)}$. Averaging a minimizing state over this compact group gives a state in $\mathcal M$, and every state of $\mathcal M$ arises in this way. In a state of $\mathcal M$ every nearest-neighbour bond has expectation $e_*/2$, and each spin component of a bond has expectation $e_*/6$.

Two facts follow by counting boundary bonds. If $\sigma_S$ are states on even periodic squares of sides $S\to\infty$ with $(\langle H_0\rangle_{\sigma_S}-E_{0,S})/S^2\to0$, then every local limit of their translation averages is translation invariant with energy per site $e_*$, hence minimizing; if the $\sigma_S$ are invariant under the symmetries above, the limit lies in $\mathcal M$. Conversely, the restriction of a minimizing state to an $S\times S$ square, regarded as a state on the periodic square of side $S$, has energy at most $S(S-1)e_*+S/2$, since there are $S(S-1)$ internal bonds in each direction and $2S$ wraparound bonds; together with $E_{0,S}\geq S^2e_*-3S$ its excess energy is $O(S)$, that is, $O(1/S)$ per site. The same holds on periodic rectangles whose sides are multiples of a fixed even period.

For brevity we write $\gamma=\gamma_*$. Thus $\mu_\omega(\{Q\})\geq\gamma$ for every $\omega\in\mathcal M$, by definition. The arguments of this part never use a numerical value of $\gamma$. If $\gamma=0$ the lower bound in Theorem~\ref{thm:comparison} is trivial, and whenever a positive threshold $0<v<3\gamma$ is fixed below we tacitly assume $\gamma>0$.

\subsection{A positive localization of the Hamiltonian}

We first localize $H_0$ in a way that keeps its lower bound, including the constant term. This allows us to test a minimizing state on a fixed finite patch, although the restriction of such a state to a large unweighted square may have large total excess energy.

\begin{lemma}\label{sq:lem-localize}
For every finitely supported function $f\geq0$ on $\Z^2$,
\begin{equation}\label{sq:eq-Gf}
G_f=\sum_{\langle xy\rangle}f_xf_yh_{xy}-e_*\sum_xf_x^2\,I\ \geq\ 0 .
\end{equation}
If $\omega$ is minimizing, then $\omega(G_f)=-\frac12\sum_{\langle xy\rangle}\omega(h_{xy})(f_x-f_y)^2$; if in addition $\omega$ is invariant under the symmetries of the square, then $\omega(G_f)=-\frac{e_*}4\sum_{\langle xy\rangle}(f_x-f_y)^2$. Given any axial bond reflection $r$ of $\Z^2$, there are functions $f=f_R$ with $f_R\circ r=f_R$ and $0\leq f_R\leq1$, equal to one on any fixed finite set for all large $R$, such that $\omega(G_{f_R})\to0$ as $R\to\infty$ for every minimizing $\omega$.
\end{lemma}

\begin{proof}
On an even periodic square of side $S$ containing the support of $f$ (identified with a subset of the torus), let $E(f)$ be the minimum eigenvalue of $\sum_{\langle xy\rangle}f_xf_yh_{xy}$, and $Z(f)=\Tr\exp(-\beta\sum f_xf_yh_{xy})$ for $\beta>0$. Cut the torus into two halves by a pair of opposite bond-reflection lines, and let $f^\ell$, $f^r$ be obtained by copying the values of $f$ on the left, respectively right, half to the other half by the reflection. We claim
\[
Z(f)^2\leq Z(f^\ell)\,Z(f^r).
\]
Let $\Theta$ be the reflection composed with spin time reversal; it is an antilinear isomorphism of the two half algebras with $\Theta(S^\alpha_x)=-S^\alpha_{r(x)}$. A crossing bond joins a site $x$ to its mirror image $r(x)$, and its term in $-\beta\sum f_xf_yh_{xy}$ equals $\beta\sum_\alpha(f_xS^\alpha_x)\,\Theta(f_xS^\alpha_x)$ when $f$ is reflection symmetric; in general it is $\beta\sum_\alpha(f_xS^\alpha_x)\,\Theta(f_{r(x)}S^\alpha_x)$ with the right factor written through the values on the right half. Expand the exponential in the crossing terms in increasing time order, leaving the two internal half Hamiltonians in the intervening evolutions. Each term is a sum, over the crossing labels, and an integral over the time simplex, with positive weights, of a product of a left half trace and the complex conjugate of a half trace of the same form computed from the right half through $\Theta$. Hence the trace is an inner product, with respect to counting measure on the labels and Lebesgue measure on the simplices, of two arrays whose squared norms are $Z(f^\ell)$ and $Z(f^r)$. The series converge absolutely by the factorial volume of the time simplices, and the Cauchy--Schwarz inequality proves the claim. Letting $\beta\to\infty$ gives $2E(f)\geq E(f^\ell)+E(f^r)$.

Fix a finite set of values containing the range of $f$, and minimize the objective $E(g)-(E_{0,S}/S^2)\sum_xg_x^2$ over all functions $g$ on the torus with values in this set. Among the minimizers choose one with the least number of neighbouring pairs carrying unequal values. For any cut as above both reflected functions are again minimizers, since the quadratic subtraction averages exactly under reflection and the inequality above holds. If two neighbouring values differ, cut through this pair. The reflected functions have equal values on every crossing pair, and on average they keep the unequal pairs inside the two halves; so the average number of unequal pairs strictly decreases, a contradiction. Hence a minimizer is constant, and a constant function has objective zero. Thus $\sum f_xf_yh_{xy}\geq(E_{0,S}/S^2)\sum_xf_x^2$ on every torus containing the support, and letting $S\to\infty$ gives $G_f\geq0$.

For the expectation, write $e_j=\omega(h_{0,e_j})$, so that $e_*=e_1+e_2$, and note that $\sum_xf_x^2$ equals the sum over the bonds in direction $j$ of $\frac12(f_x^2+f_y^2)$, for each $j$. Hence $\omega(G_f)=\sum_je_j\sum_{\langle xy\rangle\parallel e_j}(f_xf_y-\frac12f_x^2-\frac12f_y^2)$, which is the first formula; under square symmetry $e_j=e_*/2$. For the last assertion centre the maximum-norm distance $\delta(x)$ at a point of the reflection line and put
\[
f_R(x)=\min\Bigl\{1,\max\Bigl\{0,\frac{\log(R^2/\max\{1,\delta(x)\})}{\log R}\Bigr\}\Bigr\}.
\]
Then $f_R$ is reflection symmetric, equals one where $\delta\leq R$, and vanishes where $\delta\geq R^2$. On edges at distance $j$ in the transition region the differences are $O(1/(j\log R))$, and there are $O(j)$ such edges. Since the bond expectations are bounded, $\omega(G_{f_R})\leq C\sum_{R\leq j\leq R^2}j\,(j\log R)^{-2}=O(1/\log R)$.
\end{proof}

\subsection{Reflection positivity and Marshall signs}

\begin{lemma}\label{sq:lem-rp}
Let $\omega\in\mathcal M$. Let $r$ be an axial bond reflection of $\Z^2$ and let $\Theta$ be the antilinear automorphism of the quasi-local algebra with $\Theta(S^\alpha_x)=-S^\alpha_{r(x)}$. Then
\[
\omega(A\,\Theta(A))\geq0
\]
for every local operator $A$ supported in the half-plane on one side of the reflection line. Moreover, in the basis obtained from the standard basis of eigenvectors of the third spin components by rotating one sublattice by $\pi$ about the third spin axis, every local density matrix of $\omega$ has nonnegative entries.
\end{lemma}

\begin{proof}
Let $f_R$ be the functions of Lemma~\ref{sq:lem-localize} for the reflection $r$, and work on a finite reflection-symmetric rectangle containing the support of $f_R$ and every site used below. Put $D=-G_{f_R}$ and $T=e^{\tau D}$ with $\tau>0$; thus $0\leq T\leq I$. We use the following observation. If for some $s>0$, independent of $R$ at fixed $\tau$, an operator $B_R$ on the rectangle satisfies $\norm{T-sB_R}\leq1$, then
\begin{equation}\label{sq:eq-insertion}
s\,\operatorname{Re}\omega(B_R)\ \geq\ \omega(T)-1\ \geq\ -\tau\,\omega(G_{f_R}).
\end{equation}
Indeed $\operatorname{Re}\omega(T-sB_R)\leq1$, and $I-T\leq\tau G_{f_R}$ because $1-e^{-x}\leq x$. By Lemma~\ref{sq:lem-localize} the right side tends to zero, so $\operatorname{Re}\omega(B_R)$ has nonnegative lower limit.

\emph{Reflection positivity.} Let $J$ be the antiunitary map from the Hilbert space of the left half of the rectangle to that of the right half implementing $\Theta$, and identify the Hilbert space of the rectangle with the Hilbert--Schmidt matrices on the left half by sending $v\otimes Jw$ to $\lvert v\rangle\langle w\rvert$. This identification is unitary, and an operator $C\,\Theta(C)$ with $C$ on the left acts as $X\mapsto CXC^\dagger$. We use the following fact: \emph{if $\Phi$ and $\Psi$ are positive linear maps on matrices with $\Phi(P)\leq\Psi(P)$ for every $P\geq0$, then the Hilbert--Schmidt operator norm of $\Phi$ is at most that of $\Psi$.} For Hermitian $X=X_+-X_-$, the squared norm of $\Phi(X)$ is at most that of $\Phi(\abs X)$, because the trace of a product of two positive matrices is nonnegative; and $\hsnorm{\Phi(\abs X)}\leq\hsnorm{\Psi(\abs X)}$ by monotonicity of the Hilbert--Schmidt norm on positive matrices. For general $X$ the squared norms of the Hermitian and skew-Hermitian parts add, both before and after a positive map.

Since $f_R\circ r=f_R$, we may write $D=D_L+D_R+\sum_{x,\alpha}C_{x\alpha}\Theta(C_{x\alpha})$, where $D_L$ contains the bonds inside the left half and half of the scalar term, $D_R=\Theta(D_L)$, the sum runs over the left endpoints $x$ of crossing bonds and the three spin components, and $C_{x\alpha}=f_R(x)S^\alpha_x$. Fix a finite interval of crossing bonds on which $f_R=1$, called the patch. Expand $T$ in all the crossing terms, leaving the evolution by $D_L+D_R$ between the letters. Since $D_L$ and $D_R$ commute and $e^{uD_R}=\Theta(e^{uD_L})$ for real $u$, this exhibits $T$ as an integral of operators $C\,\Theta(C)$, where $C$ is the left evolution with the inserted left letters, with positive weights. Index the lists of crossing letters as $(p,q)$, where $p$ is the ordered list of letters on the patch, with their times, and $q$ the ordered list of the other letters; independent time simplices for $p$ and $q$ give the same expansion after merging the lists, and list integrals always include the empty list. For a square-integrable function $\varphi$ of patch lists, supported on lists of bounded length, put
\[
B_R=\int C_\varphi(q)\,\Theta(C_\varphi(q))\,\dd q,\qquad C_\varphi(q)=\int\varphi(p)\,C(p,q)\,\dd p .
\]
For a rank-one input $X=\lvert w\rangle\langle w\rvert$ and a vector $y$, the Cauchy--Schwarz inequality in $p$ gives $\abs{\int\varphi(p)\langle y,C(p,q)w\rangle\dd p}^2\leq\norm\varphi_2^2\int\abs{\langle y,C(p,q)w\rangle}^2\dd p$. Hence $T-sB_R$ is a positive map dominated by $T$ whenever $s\norm\varphi_2^2\leq1$, and by the fact above $\norm{T-sB_R}\leq\norm T\leq1$. Thus \eqref{sq:eq-insertion} applies to $B_R$.

We now choose $\varphi$, depending on $\tau$ and on $A$. Let $V=\sum_{\text{patch}}C_{x\alpha}\Theta(C_{x\alpha})$ and $D_0=D-V$. Integrating over $q$ first expresses $B_R$ as an integral over pairs $(p,p')$ of patch lists, with weight $\varphi(p)\overline{\varphi(p')}$, of the interlaced products of the left letters of $p$ and the reflected letters of $p'$, with the evolution $e^{uD_0}$ in the intervening intervals. Moving all evolutions to the right leaves the final factor $e^{\tau D_0}$ and replaces each letter $Y$ at the time $u$, measured from the right, by
\[
e^{(\tau-u)\ad_{D_0}}Y=\sum_{j\geq0}\frac{(\tau-u)^j}{j!}\ad_{D_0}^jY .
\]
For small $\tau$ this series converges in norm uniformly in $R$: in the expansion of $\ad^j_{D_0}Y$ for a one-site letter $Y$ only bonds meeting the support accumulated so far contribute, and that support has at most $j+1$ sites after $j$ steps, so the norm of the term of order $j$, divided by $j!$, is at most $\norm Y(C\tau)^j$. The scalar part of $D_0$ has zero commutator.

Let $D_{\mathrm L}$ be the negative exchange sum over the bonds of the infinite left half-plane, used only through commutators with local operators. The algebra generated by the operators $\ad^j_{D_{\mathrm L}}S^\alpha_x$, for $x$ in the column adjacent to the reflection line, $\alpha=1,2,3$ and $j\geq0$, is the full local algebra of the half-plane. It is stable under $\ad_{D_{\mathrm L}}$ by the product rule. Suppose that all spins of one column belong to it. For $x$ in this column, the commutator of $S^\alpha_x$ with $D_{\mathrm L}$, minus the commutators with the bonds inside the known columns, is a nonzero multiple of the $\alpha$ component of $S_x\times S_{x'}$, where $x'$ is the neighbour of $x$ in the next column. Multiplying on both sides by matrix units at $x$, which lie in the algebra, extracts each coefficient of this operator in the matrix units at $x$; summing the diagonal units gives the components of $S_{x'}$ tensored with the identity at $x$. Varying $\alpha$ we obtain all three components of $S_{x'}$, and by induction all spins of the half-plane.

Write $A$ as a finite linear combination of products of such generators, each product of total commutator order at most $n_A$. Choose the patch to contain the boundary sites used, with a margin of $2n_A+2$ sites at both ends. For large $R$ the cutoff equals one on the whole relevant neighbourhood. Through total order $2n_A$ in the interlaced series, no contributing chain of bonds starting at a patch site can reach a crossing bond outside the patch or a bond where $f_R<1$; the series therefore contains, through this order, only the commutators $\ad^j_{D_{\mathrm L}}$ of the left letters and their reflections, and the left and the right products commute with each other. For a fixed left word of $k$ letters, the coefficient functions on the rescaled simplex $0<v_1<\dots<v_k<1$, $v_i=u_i/\tau$, are the polynomials $\prod_i(1-v_i)^{a_i}/a_i!$ with $\sum_ia_i\leq2n_A$, multiplied by $\tau^{k+\sum a_i}$; these polynomials are linearly independent. Using the dual basis for their Gram matrix in $L^2$ of the simplex, we prescribe the coefficient of each word occurring in $A$ and set every other coefficient through order $2n_A$ equal to zero; to do so we multiply the prescribed coefficient of a word with exponents $(a_i)$ by $\tau^{-k-\sum a_i}$ in $\varphi$. We use zero weight on all unused words, and the empty list carries the constant term of $A$. Then $\int\abs\varphi\leq C_A\tau^{-n_A}$, and $\varphi$ has finite $L^2$ norm at fixed $\tau$. The right list carries the complex conjugate coefficients, since $\Theta$ is antilinear. All terms of total order at most $2n_A$ therefore combine to $A\,\Theta(A)$. The terms of higher total order are bounded by $\sum_{j>2n_A}(C\tau)^j\bigl(\int\abs\varphi\bigr)^2\leq C_A\tau^{2n_A+1}\tau^{-2n_A}$, using the uniform series bound and the bounded word length. Hence
\[
B_R=\bigl(A\,\Theta(A)+O_A(\tau)\bigr)e^{\tau D_0}.
\]
By Duhamel's formula and $D\leq0$, $\norm{e^{\tau D_0}-T}\leq\tau\norm Ve^{\tau\norm V}$. Moreover $\omega((I-T)^2)\leq\omega(I-T)\leq\tau\omega(G_{f_R})$, so for every fixed bounded $Y$ the Cauchy--Schwarz inequality gives $\abs{\omega(Y(I-T))}\leq\norm Y(\tau\omega(G_{f_R}))^{1/2}=o_R(1)$. Therefore $\omega(B_R)=\omega(A\Theta(A))+O_A(\tau)+o_R(1)$. Inserting this in \eqref{sq:eq-insertion}, first letting $R\to\infty$ at fixed $\tau$ and then $\tau\downarrow0$, we obtain $\operatorname{Re}\omega(A\Theta(A))\geq0$. Finally $\omega(A\Theta(A))$ is real: by the reflection and time-reversal invariance of $\omega$ we have $\omega(\Theta(Y))=\overline{\omega(Y)}$, and $\Theta(A\Theta(A))=\Theta(A)A=A\Theta(A)$, since the two half algebras commute. This proves reflection positivity.

\emph{Marshall signs.} Conjugate the state and $D$ by the rotation by $\pi$ about the third spin axis on one sublattice. This changes the signs of the transverse parts of all bonds, so the rotated $D$ has nonnegative off-diagonal entries in the standard basis. Fix a finite connected patch inside the region where $f_R=1$. On each internal edge $\{i,j\}$ of the patch take the two oriented exchange letters $\frac12\Sp_i\Sm_j$ and $\frac12\Sm_i\Sp_j$, and at each site of the patch the two one-site projections onto the eigenvectors of $S^3_i$. These letters are nonnegative matrices, and $D$ minus the sum of all of them still has nonnegative off-diagonal entries. Expanding $T$ in these letters, every term of the expansion is a nonnegative matrix.

Let $\mathsf a,\mathsf b$ be two configurations of the third spin components on the patch with the same number of up spins. Take the word that first projects onto $\mathsf b$, one site at a time, and then performs oriented nearest-neighbour exchanges leading from $\mathsf b$ to $\mathsf a$, omitting exchanges of equal spins; this is possible because transpositions along the edges of a connected graph generate all permutations. The product of the word is $c\,\lvert\mathsf a\rangle\langle\mathsf b\rvert$ with $c>0$. If $k$ is the length of the word, let $B_R$ be the term of the expansion of $T$ belonging to this word, integrated over the time simplex and multiplied by $k!/(c\tau^k)$. For $0<s\leq c\tau^k/k!$ the entries of $T-sB_R$ lie between zero and those of $T$, and applying these matrices to the vector of absolute values of the coordinates of a vector shows $\norm{T-sB_R}\leq\norm T\leq1$. The same motion of the evolutions as above, now with a fixed word and no prescription of coefficients, gives $\omega(B_R)=\omega(\lvert\mathsf a\rangle\langle\mathsf b\rvert)+O(\tau)+o_R(1)$ in the rotated state. The rotated state is real in this basis, by spin symmetry and time reversal, since the sublattice rotation is real up to a scalar on each finite region. Now \eqref{sq:eq-insertion} and the same order of limits show that the entry of the local density matrix belonging to $(\mathsf a,\mathsf b)$ is nonnegative. Entries between configurations with different numbers of up spins vanish by invariance under rotations about the third axis. Partial traces of entrywise nonnegative matrices are entrywise nonnegative, which extends the result from connected patches to all finite regions.
\end{proof}

\subsection{Local sources}

For a finitely supported real function $h$ on $\Z^2$ put $B_h=\sum_xh_x\eps_xX_x$.

\begin{lemma}\label{sq:lem-source}
Let $\omega$ be minimizing. For every finitely supported real function $g$, with $h=Kg$, and every local operator $A$,
\begin{equation}\label{sq:eq-sourceineq}
\omega\bigl(A^\dagger[H_0,A]\bigr)-2\operatorname{Re}\omega(B_hA)+\tfrac12(g,Kg)\ \geq\ 0 .
\end{equation}
In particular $\omega$ is stationary, $\omega([H_0,A])=0$, and $\omega(A^\dagger[H_0,A])\geq0$ for every local $A$.
\end{lemma}

\begin{proof}
\emph{A shifted reflection inequality.} On an even periodic square of side $S$ let $f\geq0$ and put $Y_x=f_x\eps_xX_x$. Choose an orientation of each edge once and for all, and let $a$ be a real edge field, $a_{xy}=-a_{yx}$. We claim that
\[
H_{f,a}=\sum_{\langle xy\rangle}\Bigl(f_xf_yh_{xy}-a_{xy}(Y_x-Y_y)+\tfrac12a_{xy}^2\Bigr)\ \geq\ \frac{E_{0,S}}{S^2}\sum_xf_x^2 .
\]
First we show the reflection inequality of the proof of Lemma~\ref{sq:lem-localize} for $H_{f,a}$, where both reflected systems copy $f$ and the internal edge fields of one half, the latter with their orientations, and where every crossing field is set to zero in both reflected systems. The antilinear map $\Theta$ satisfies $\Theta(\eps_xS^\alpha_x)=\eps_{r(x)}S^\alpha_{r(x)}$, because $\eps_{r(x)}=-\eps_x$; so it preserves the staggered convention, and the internal terms of one half are mapped to the reflected internal terms. Split the Boltzmann factor by the Lie product formula with time step $\delta$, using a fixed common order for the evolutions inside the halves and for the three components of the crossing exchanges. For a crossing bond, oriented from its left endpoint $x$ to $y=r(x)$, the shifted first component contributes the factor
\[
\exp\bigl(\delta\bigl[Y_xY_y+a_{xy}(Y_x-Y_y)-\tfrac12a_{xy}^2\bigr]\bigr),\qquad Y_y=\Theta(\widetilde Y_x),\quad \widetilde Y_x=f_y\eps_xX_x ,
\]
where $\widetilde Y_x$ acts on the left half. For real $z$ let $\mathsf v(z)=(z^j/\sqrt{j!})_{j\geq0}\in\ell^2$, so that $\langle\mathsf v(z),\mathsf v(w)\rangle=e^{zw}$. The map $W_c\mathsf v(w)=e^{-cw-c^2/2}\mathsf v(w+c)$ preserves these inner products, has the inverse $W_{-c}$ on their span, and the span is dense by uniqueness of power series; hence $W_c$ extends to a unitary operator. Since
\[
\langle\mathsf v(z),W_c\mathsf v(w)\rangle=e^{zw+c(z-w)-c^2/2},
\]
the displayed factor equals $\sum_{j,j'}\langle e_j,W_ce_{j'}\rangle\,(\sqrt\delta Y_x)^j/\sqrt{j!}\cdot\Theta\bigl((\sqrt\delta\,\widetilde Y_x)^{j'}/\sqrt{j'!}\bigr)$ with $c=\sqrt\delta a_{xy}$ and the standard basis $(e_j)$ of $\ell^2$, by the spectral calculus for the commuting operators $Y_x$ and $Y_y$. The other two components have the same form with $c=0$ and their own staggered spins. At fixed subdivision, the trace is therefore a pairing of a left array of half traces with the complex conjugate of a right array of half traces, through a tensor product of unitaries acting on the crossing indices. The arrays are square summable by the factorial denominators. The Cauchy--Schwarz inequality removes the unitaries and pairs each half with its own reflection, which gives precisely the two reflected expressions with zero crossing fields. Taking the product-formula limit and then the zero-temperature limit proves the reflection inequality.

Now minimize the energy minus $(E_{0,S}/S^2)\sum_xf_x^2$ over all $(f,a)$ with values in finite sets containing the given values, zero, and both signs of every edge field value. Among the minimizers choose one with the least number of nonzero edge fields. Both reflected configurations of any cut are minimizers, and cutting through a nonzero field strictly reduces the average number of nonzero fields; so all fields vanish at this minimizer, and the argument of Lemma~\ref{sq:lem-localize} shows that the minimum is nonnegative. This proves the claim.

\emph{The local inequality.} Take $a_{xy}=v(g_x-g_y)$ with $v\in\R$, and let $f$ equal one on the support of $g$ and its neighbours. Then $\sum_{\langle xy\rangle}a_{xy}(Y_x-Y_y)=v\sum_xY_x(Kg)_x=vB_h$ and $\frac12\sum a_{xy}^2=\frac12v^2(g,Kg)$. Letting $S\to\infty$ at fixed support gives the operator inequality
\[
G_f\ \geq\ vB_h-\tfrac12v^2(g,Kg)\,I .
\]
Let $f=f_R$ be the cutoffs of Lemma~\ref{sq:lem-localize}, centred anywhere; reflection symmetry is not needed here. By that lemma, $\omega(G_{f_R})\to0$, using only translation invariance and the energy density.

\emph{Local operators.} We claim that $\omega(CG_{f_R})\to0$ for every fixed local $C$. Consider the trace-preserving operation on the support of $C$ with Kraus operators $K_1=C^\dagger/(1+\norm C)$ and $K_2=(I-K_1^\dagger K_1)^{1/2}$. Its output state has expected $G_{f_R}$ at most $\omega(G_{f_R})+O_C(1)$, since all terms of $G_{f_R}$ disjoint from the support of $C$ are unchanged, as is the scalar subtraction, and the remaining terms have bounded norm. By positivity of $G_{f_R}$, the quantity $\omega(CG_{f_R}C^\dagger)$ is therefore bounded uniformly in $R$, and the Cauchy--Schwarz inequality gives $\abs{\omega(CG_{f_R})}^2\leq\omega(CG_{f_R}C^\dagger)\,\omega(G_{f_R})\to0$. For large $R$ we have $[G_{f_R},C]=[H_0,C]$, and taking adjoints we obtain $\omega([H_0,C])=0$, which is stationarity.

Apply the local inequality in the state tested by $I+vA$. Using $\omega(A^\dagger G_{f_R}A)=\omega(A^\dagger[H_0,A])+\omega(A^\dagger AG_{f_R})$ for large $R$ and the claim for $C=A$, $A^\dagger$ and $A^\dagger A$, the limit $R\to\infty$ gives
\[
v^2\omega\bigl(A^\dagger[H_0,A]\bigr)\ \geq\ v\,\omega\bigl((I+vA)^\dagger B_h(I+vA)\bigr)-\tfrac12v^2(g,Kg)\,\omega\bigl((I+vA)^\dagger(I+vA)\bigr).
\]
With $A=0$ this reads $v\,\omega(B_h)\leq\frac12v^2(g,Kg)$ for every real $v$. Dividing by $v>0$ and by $v<0$ and letting $v\to0$ gives $\omega(B_h)=0$. For general $A$ the right side therefore equals $2v^2\operatorname{Re}\omega(B_hA)-\frac12v^2(g,Kg)+O(v^3)$, since $B_h$ is Hermitian. Dividing by $v^2$ and letting $v\to0$ proves \eqref{sq:eq-sourceineq}. The case $g=0$ gives $\omega(A^\dagger[H_0,A])\geq0$.
\end{proof}

\subsection{The structure measure and its cap}

For $\omega\in\mathcal M$ let $\mu=\mu_\omega$ be the finite positive measure on $[-\pi,\pi)^2$ with Fourier coefficients $\omega(X_0X_r)$; the momentum is in the original, unstaggered convention, and the total mass is $\omega(X_0^2)=\frac14$. Equivalently, $\mu$ is the weak limit of the normalized structure-factor measures of finite-volume approximants whose translation-averaged correlations converge to those of $\omega$. By the definition of $\gamma$,
\begin{equation}\label{sq:eq-atomlower}
\mu(\{Q\})\geq\gamma .
\end{equation}

Let $g$ be finitely supported and real, $h=Kg$, and define a linear functional on real polynomials by
\[
\mathsf L(1)=\tfrac12(g,Kg),\qquad \mathsf L(x^j)=\omega\bigl(B_h\ad_{H_0}^{j-1}B_h\bigr)\quad(j\geq1),
\]
where $\ad_{H_0}Y=[H_0,Y]$. By stationarity, $\omega(Y^\dagger[H_0,Z])=\omega([H_0,Y]^\dagger Z)$ for local $Y,Z$, so $\ad_{H_0}$ is symmetric for the form $\omega(Y^\dagger Z)$; since $(\ad_{H_0}Y)^\dagger=-\ad_{H_0}(Y^\dagger)$, the numbers $\mathsf L(x^j)$ are real. For a real polynomial $F(x)=a+xf(x)$, take $A=f(\ad_{H_0})B_h$ and the source $-ah$ in \eqref{sq:eq-sourceineq}; this gives $\mathsf L(F^2)\geq0$. Every real polynomial that is nonnegative on $\R$ is a sum of two squares of real polynomials, by factoring its roots, so $\mathsf L(P)\geq0$ for all such $P$. Call a polynomial
\[
P(x)=c-x+\sum_{j=1}^{J_0}\alpha_{2j-1}x^{2j}
\]
\emph{admissible} if it is nonnegative for $x\geq0$. Then $P(-x)=P(x)+2x$ for $x\geq0$, so $P$ is nonnegative on $\R$ and $\mathsf L(P)\geq0$.

For odd $k$, stationarity gives $\omega(B_h\ad^k_{H_0}B_h)=\frac12\omega([B_h,\ad^k_{H_0}B_h])$. Let $m_k(q)$ be the trigonometric polynomial with coefficients $\frac12\omega([X_r,\ad^k_{H_0}X_0])$; these coefficients are real, they vanish for $\abs r_1>k$, and $m_k$ is even. Write $b_h(k')=\sum_xh_xe^{\ii k'\cdot x}$, so that $b_h=\lambda\,\widehat g$ with the unnormalized Fourier transform $\widehat g$, and $(g,Kg)=\int\abs{b_h}^2\lambda^{-1}\,\dd^2k'/(2\pi)^2$. Since $\eps_x\eps_y=e^{-\ii Q\cdot(x-y)}$, diagonalizing the quadratic forms in $\mathsf L(P)\geq0$ gives, for every admissible $P$,
\begin{equation}\label{sq:eq-cap}
\int\abs{b_h(q-Q)}^2\,\dd\mu(q)\ \leq\ \int\abs{b_h(q-Q)}^2f_P(q)\,\frac{\dd^2q}{(2\pi)^2},\qquad
f_P(q)=\frac c{2\lambda(q-Q)}+\sum_{j=1}^{J_0}\alpha_{2j-1}m_{2j-1}(q).
\end{equation}

The measure $\mu$ and the cap $f_P$ are even, by inversion symmetry. Let $\phi\geq0$ be continuous, even and supported away from $Q$. Approximating the continuous function $\phi(Q+\cdot)^{1/2}/\lambda$ uniformly by real even trigonometric polynomials $\widehat g_n$, the division being performed after taking the square root, we obtain $\abs{\lambda\widehat g_n}^2\to\phi(Q+\cdot)$ uniformly; both sides of \eqref{sq:eq-cap} converge, since $\lambda^2f_P$ is bounded. Even symmetrization extends the resulting inequality $\int\phi\,\dd\mu\leq\int\phi f_P\,\dd^2q/(2\pi)^2$ to every continuous $\phi\geq0$ supported away from $Q$. Hence, off $Q$, $\mu$ is absolutely continuous with respect to normalized Haar measure, with density at most $f_P$. Using a countable dense set of admissible coefficient vectors of each degree and the continuity of $f_P(q)$ in the coefficients at fixed $q\neq Q$, these bounds hold simultaneously, almost everywhere, for all admissible $P$.

We record two consequences. The first is used in the application of the bootstrap bound of \cite{CWNSK26}. Let $w$ be a real even trigonometric polynomial with $w(Q)>0$, and let $q\mapsto P_q$ be a measurable choice of admissible polynomials of degree at most six such that $w_+f_{P_q}(q)$ is integrable, where $w_+=\max(w,0)$. Then for every $\omega\in\mathcal M$,
\begin{equation}\label{sq:eq-atom}
w(Q)\,\mu_\omega(\{Q\})\ \geq\ \int w\,\dd\mu_\omega-\int w_+(q)f_{P_q}(q)\,\frac{\dd^2q}{(2\pi)^2}.
\end{equation}
Indeed, isolate the atom at $Q$ and bound the integral of $w$ over the complement of $Q$ by that of $w_+$, using the density bound at each $q$. Both terms on the right involve only finitely many local correlations of $\omega$, although $P_q$ may vary with $q$.

The second consequence compares the atom with block averages. For a square $B\subset\Z^2$ put $A_B=\bigl\lvert\abs B^{-1}\sum_{x\in B}\eps_xS_x\bigr\rvert^2$.

\begin{lemma}\label{sq:lem-block}
For every $\omega\in\mathcal M$, every integer $b\geq2$ and every $b\times b$ square $B$,
\begin{equation}\label{sq:eq-block}
0\ \leq\ \tfrac13\,\omega(A_B)-\mu_\omega(\{Q\})\ \leq\ \frac{63}{100\,b}.
\end{equation}
\end{lemma}

\begin{proof}
Let $W_b(k)=\bigl\lvert b^{-2}\sum_{x\in B}e^{\ii k\cdot x}\bigr\rvert^2$. Then $0\leq W_b\leq1$, $W_b(0)=1$, and $\int W_b\,\dd^2k/(2\pi)^2=b^{-2}$ by Parseval's identity. By spin isotropy and the definition of $\mu$, $\frac13\omega(A_B)=\int W_b(q-Q)\,\dd\mu(q)$, so the difference in \eqref{sq:eq-block} is the integral of $W_b(q-Q)$ over $q\neq Q$. This is nonnegative.

For the upper bound we use the density bound with the admissible polynomials $P(x)=\kappa-x+x^2/(4\kappa)$, $\kappa>0$, of degree two. The local star $S_0\cdot\sum_{x\sim0}S_x$ has minimum $-\frac32$, by addition of a spin $\frac12$ to a total neighbour spin of at most $2$; counting each bond twice gives $e_*\geq-\frac34$. A direct computation with $[S^a,S^b]=\ii\sum_c\varepsilon_{abc}S^c$, using that each transverse component of a bond has expectation $e_*/6$, gives
\[
m_1(q)=-\frac{e_*}3\sum_{j=1}^2(1-\cos q_j)\ \leq\ 1 .
\]
Hence $f_P(Q+k)\leq\kappa/(2\lambda(k))+1/(4\kappa)$, and the choice $\kappa=(\lambda(k)/2)^{1/2}$ shows that the density of $\mu$ at $Q+k$, $k\neq0$, is at most $(2\lambda(k))^{-1/2}$. In the principal zone $1-\cos t\geq2t^2/\pi^2$, so $\lambda(k)\geq4\abs k^2/\pi^2$ and the density is at most $\pi/(2\sqrt2\abs k)$. Among functions $W$ with $0\leq W\leq1$ and Haar integral $b^{-2}$, the integral of $W/\abs k$ is largest for the indicator of the centred disk of the same mass, of radius $2\sqrt\pi/b$, which lies in the zone; to see this, subtract the value of $1/\abs k$ on the boundary of the disk before comparing. The integral of $1/\abs k$ over this disk, with respect to $\dd^2k/(2\pi)^2$, is $1/(\sqrt\pi\,b)$. Including the prefactor, the difference in \eqref{sq:eq-block} is at most $\sqrt{\pi/8}/b<0.63/b$.
\end{proof}

\begin{remark}
By \eqref{sq:eq-block}, $\omega\mapsto\mu_\omega(\{Q\})$ is a uniform limit of the continuous functions $\omega\mapsto\frac13\omega(A_B)$ on $\mathcal M$. Since $\mathcal M$ is compact in the topology of local convergence, the infimum $\gamma_*$ and the supremum $\gamma^*$ are attained. The constant $\gamma_*$ also admits a characterization through eigenvalues of finite spin matrices, which we do not need.
\end{remark}

\subsection{A uniform estimate for states of small excess energy}

\begin{lemma}\label{sq:lem-uniform}
Fix $\lambda_{\mathrm{sp}}$ with $0<\lambda_{\mathrm{sp}}<3\gamma$. There are $c>0$ and $S_0<\infty$ with the following property. Let $S\geq S_0$ be even, let $b$ divide $S$ with $b\leq c\sqrt S$, and let $\sigma$ be a state of the spin system on the periodic square of side $S$ with
\[
\delta=\frac{\langle H_0\rangle_\sigma-E_{0,S}}{S^2}\ \leq\ cb^{-2}.
\]
Then for every tiling of the square by $b\times b$ cells $B$,
\[
\frac{b^2}{S^2}\sum_B\langle M_B^2\rangle_\sigma\ \geq\ \lambda_{\mathrm{sp}},\qquad M_B=\abs B^{-1}\sum_{x\in B}\eps_xS_x .
\]
\end{lemma}

\begin{proof}
We first derive an infrared estimate valid in every state. Average $\sigma$ over translations, the symmetries of the square, spin rotations and time reversal; this does not change $\delta$, nor the mean of $\langle M_{B'}^2\rangle$ over all translates $B'$ of a square of given side. For $k$ in the dual lattice of the periodic square put
\[
X^{\mathrm{st}}_k=S^{-1}\sum_x\eps_xe^{\ii k\cdot x}X_x,\qquad C_k=\bigl\langle(X^{\mathrm{st}}_k)^\dagger X^{\mathrm{st}}_k\bigr\rangle,\qquad d_k=\bigl\langle[(X^{\mathrm{st}}_k)^\dagger,[H_0,X^{\mathrm{st}}_k]]\bigr\rangle .
\]
Since $E_{0,S}\leq-S^2/2$ by the alternating product state, every bond of the symmetrized state has expectation at most $\frac12(-\frac12+\delta)$, and for small $\delta$ every transverse component of a bond has negative expectation. A direct computation, as in the proof of Lemma~\ref{sq:lem-block}, shows that $d_k$ equals $S^{-2}$ times the sum over the bonds $\langle xy\rangle$ of $\abs{\eps_xe^{\ii k\cdot x}-\eps_ye^{\ii k\cdot y}}^2$ times minus the expectation of $S^2_xS^2_y+S^3_xS^3_y$; in particular $0\leq d_k\leq C$.

Taking $f\equiv1$ in the shifted reflection inequality of the proof of Lemma~\ref{sq:lem-source}, and $a$ the gradient of a potential, gives Gaussian domination on the periodic square: for every real $h$ with zero sum,
\[
H_0-\sum_xh_x\eps_xX_x+\tfrac12(h,K^+h)\ \geq\ E_{0,S},
\]
where $K^+$ is the pseudo-inverse of the periodic Laplacian. Now measure simultaneously the real orthonormal Fourier coordinates of the commuting staggered spins $\eps_xX_x$ with independent Gaussian errors of variances $v_k>0$, equal on each sine and cosine pair, using the positive square roots of the Gaussian likelihoods as measurement operators. Applying Gaussian domination to each posterior state and optimizing over the source, the energy excess of a posterior state is at least half the squared gradient norm of its posterior mean, that is, $\frac12\sum_{k\neq0}\lambda(k)$ times the squared moduli of the posterior Fourier means. By projecting onto the corresponding noisy observation, the expected squared modulus of the posterior mean of the coordinate $k$ is at least $C_k^2/(C_k+v_k)$. On the other hand, the measurement multiplies the matrix element of a transverse exchange on a bond by the overlap of the square roots of the two Gaussian likelihoods, which is $\exp(-\sum_k\abs{\Delta X_k}^2/(8v_k))$, where $\Delta X_k$ is the change of the coordinate across the exchange; both directions of the exchange carry the same factor. Since the transverse bond expectations are negative, $1-e^{-x}\leq x$ bounds the increase of the energy by $\sum_kd_k/(8v_k)$. Hence
\[
\sum_k\Bigl(\frac{\lambda(k)C_k^2}{2(C_k+v_k)}-\frac{d_k}{8v_k}\Bigr)\leq S^2\delta .
\]
With $I_k=\frac12(d_k/\lambda(k))^{1/2}$ the summand equals $\frac{\lambda(k)}2\bigl(C_k^2/(C_k+v_k)-I_k^2/v_k\bigr)$; its supremum over $v_k>0$ is $\frac{\lambda(k)}2(C_k-I_k)_+^2/C_k$, attained at $v_k=I_kC_k/(C_k-I_k)$ if $C_k>I_k$ and approached as $v_k\to\infty$ otherwise. Omitting the terms with $C_k=0$ we obtain
\begin{equation}\label{sq:eq-avIR}
\frac1{S^2}\sum_{k\neq0}\lambda(k)\,\frac{(C_k-I_k)_+^2}{C_k}\ \leq\ 2\delta .
\end{equation}

Suppose now that the lemma fails. Then there are violating examples with $S\to\infty$ and $c\downarrow0$, so that $\delta\to0$, $b^2\delta\to0$ and $b/S\to0$. Pass to a local limit $\omega$ of the symmetrized states, by compactness. It is translation invariant, symmetrized, and has energy per site $e_*$, so $\omega\in\mathcal M$, and by \eqref{sq:eq-atomlower} its measure has mass at least $\gamma$ at $Q$. In the relative momentum $k=q-Q$, the finite measures $\nu_S=S^{-2}\sum_kC_k\delta_k$ converge weakly to the translate of $\mu_\omega$, since their Fourier coefficients converge and their masses equal $\frac14$.

Fix a large integer $D_1$, put $h_0=D_1b$, and let $w=\alpha/h_0$ with a small fixed $\alpha>0$. For every small fixed $\eta>0$,
\[
S^{-2}\sum_{w^2\leq\lambda(k)<\eta^2}C_k\ \leq\ C\eta+C\sqrt\delta/w .
\]
Indeed, write $C_k\leq I_k+(C_k-I_k)_+$. Since $I_k\leq C\lambda(k)^{-1/2}$, counting lattice points in shells gives $S^{-2}\sum_{0<\lambda(k)<\eta^2}I_k\leq C\eta$. By the Cauchy--Schwarz inequality, \eqref{sq:eq-avIR} and the site sum rule $S^{-2}\sum_kC_k=\frac14$, the contribution of the excess on $\{\lambda\geq w^2\}$ is at most $(2\delta)^{1/2}(4w^2)^{-1/2}$. The last error tends to zero, because $\sqrt\delta/w=\sqrt\delta\,D_1b/\alpha$. Applying the weak lower bound for the open set $\{\lambda<\eta^2\}$ and then letting $\eta\downarrow0$, we obtain
\[
\liminf S^{-2}\sum_{\lambda(k)<w^2}C_k\ \geq\ \gamma .
\]

Fix $0<\varepsilon<1$ with $3(1-\varepsilon)\gamma>\lambda_{\mathrm{sp}}$. Choose $\alpha$ so small that the squared modulus of the normalized Fourier transform of the indicator of a centred square of side $h_0$ is at least $1-\varepsilon$ on $\{\lambda<w^2\}$; this is possible since $\abs{e^{\ii k\cdot x}-1}\leq\abs k\abs x$ and $\abs k\leq\frac\pi2\lambda(k)^{1/2}$ in the principal zone. By Parseval's identity and spin isotropy, the mean of $\langle M_{B'}^2\rangle$ over all translates $B'$ of a square of side $h_0$ has lower limit at least $3(1-\varepsilon)\gamma$, in the symmetrized and hence in the original state.

Each such window consists of complete cells of the given tiling and a remainder of relative area at most $4/D_1$. In the root mean square norm of the vector $M_{B'}$, the remainder contributes at most $2\sqrt3/D_1$, since $\abs{S_x}=\sqrt3/2$. By convexity, the squared contribution of the complete cells is at most $\sum_{B\subset B'}(b/h_0)^2\langle M_B^2\rangle$, and each cell lies in at most $h_0^2$ windows. Averaging over the windows and using the triangle inequality for the root mean square, we find that the lower limit of the mean of $\langle M_B^2\rangle$ over the cells of the fixed tiling is at least $\bigl(\sqrt{3(1-\varepsilon)\gamma}-2\sqrt3/D_1\bigr)^2$. Choosing $D_1$ so large that this exceeds $\lambda_{\mathrm{sp}}$ contradicts the assumed violations. The choices are legitimate since the argument applies for every fixed $D_1$ and every fixed $\alpha>0$.
\end{proof}

\section{Joint estimates on fixed square-lattice scales}\label{sq:sec-seed}

In this section we prove the two-dimensional form of Theorem~\ref{thm:seed}. The two transverse fields of Section~\ref{sec:source} and the noisy measurement of Section~\ref{sec:seed} are used as there; we give the changes in the geometry and in the spin estimate, including the quantifiers on the low-energy states. Squares may cross the seams of the torus. Lattice tiles of integer side are half-open on their upper faces, and so are the translates of a fixed grid.

\emph{The margins.} Fix $0<v<3\gamma$, the threshold of Theorem~\ref{thm:comparison}. Before any length or coupling is chosen, fix constants with
\begin{equation}\label{sq:eq-margins}
v<c_0^2<a_0^2<\lambda_{\mathrm{bin}}<\lambda_{\mathrm{av}}<c_2<\lambda_{\mathrm{sp}}<3\gamma ,
\end{equation}
for instance the six interior division points of seven equal subintervals of $[v,3\gamma]$, with positive roots for $c_0$ and $a_0$. Since $\gamma\leq\frac14$ we have $0<c_0<1$. In the rest of this part, constants and size thresholds may depend on these fixed margins, and $\lambda_{\mathrm{sp}}$ is the number used in Lemma~\ref{sq:lem-uniform}.

\emph{The measurement.} We use the product measurement of Section~\ref{sec:measurement} on $\Lam=(\Z/L\Z)^2$: at each site an axis $a_x$ is chosen uniformly on the unit sphere and $a_x\cdot S_x$ is measured on the singly occupied subspace, a fair random sign of $\frac12$ being recorded on a defect. With $\xi_x$ the recorded half,
\[
m_x=3\eps_xa_x\xi_x,\qquad m_B=\abs B^{-1}\sum_{x\in B}m_x,\qquad u_s(y)=\sum_xw_{s,y}(x)\,m_x,
\]
with the normalized weights
\[
w_{s,y}(x)=\frac{s^{-2}\phi((x-y)/s)}{\sum_zs^{-2}\phi((z-y)/s)},
\]
where $\phi\geq0$ is smooth on $\R^2$, supported in the closed unit square of the maximum norm, positive in its interior and of integral one, and where sums run over the lifted lattice with periodically repeated records.

\begin{theorem}\label{sq:thm-seed}
Fix $C_*\geq1$, $\rho>0$, $p>0$, $0<\varsigma<1$ and $K\geq1$. For every sufficiently large fixed $T$, let $r>0$ be sufficiently small depending on $T$, and let $L$ be even and sufficiently large compared with $T$. Let $k$ disjoint squares of side $T$ be given, and specify $m$ disjoint squares of a common side $\ell$ with centres in the concentric $C_*T$-enlargements of the given squares, where
\[
(\log T)^p\leq\ell\leq\sqrt T,\qquad m\geq\rho\,k\,(T/\ell)^{\varsigma}.
\]
For a centre $z$ let $D_z=\{(s,y):\ \ell/4\leq s\leq\ell,\ \abs{y-z}_\infty\leq30\ell\}$, and call the square centred at $z$ good if
\[
\inf_{D_z}\abs{u_s(y)}\geq c_0\qquad\text{and}\qquad\sup_{(s,y),(s',y')\in D_z}\abs{u_s(y)-u_{s'}(y')}\leq(\log\ell)^{-K},
\]
with $c_0$ from \eqref{sq:eq-margins}. Then, in the law of the measurement in the ground state $\psiU$,
\[
\Prob(\text{all the specified squares fail to be good})\ \leq\ \exp(-m\ell^{0.93}).
\]
The thresholds for $r$ and $L$ are uniform in $k$, $m$, $\ell$ and the positions. The statement also holds for families of specified squares that are multisets with a fixed bound on the pointwise overlap at each of the two scales, counting repetitions; the thresholds may then depend on the overlap bound.
\end{theorem}

\subsection{The cost of the separating fields}

\begin{proposition}\label{sq:prop-source}
Fix $M<\infty$. Let $4\leq T'\leq B$ and let $L\geq12B$ be even. Consider $k$ disjoint squares of a common integer side $T'$, disjoint subsquares $P$ of sides $\ell_P$ inside them, and a real function $h$ supported on the union of the $P$ with $\abs{h_x}\leq M$ and $\sum_{x\in P}h_x=0$ for each $P$. There are an absolute constant $C$, a constant $C_M$, and constants $C_{B,M}<\infty$, $r_{B,M}>0$ independent of $k$ and $L$, such that for $0<r\leq r_{B,M}$, every unit vector $a$, and on the half-filled space,
\begin{equation}\label{sq:eq-source}
\GU\ \geq\ J\sum_xh_x\eps_xS^a_x-CJ\sum_P\ell_P^2\sum_{x\in P}h_x^2-C_MJk\log^2T'-C_{B,M}Jrk .
\end{equation}
\end{proposition}

\begin{proof}
We follow the proof of Theorem~\ref{thm:source} and record the changes; the only essential one is that the box cost $C_MJT\log^2T$ becomes $C_MJ\log^2T'$. Lemma~\ref{lem:fockmin}, Lemma~\ref{lem:stability} and the identification of the mixed derivative use only the real bipartite hopping and the on-site gate, and they allow an arbitrary signed background field along the third axis. Lemma~\ref{lem:imagrot}, the deletion estimate \eqref{eq:2-defect} and its consequences use only the upper bound six for the degree, and the degree is four here.

In the mixed derivative estimate \eqref{eq:2-mixed} we use the same fields as in Section~\ref{sec:source}: $JT'^{12}$ on the square $D_{T'}$ of maximum-norm radius $T'$ and $JT'^{10}$ on the wall $W$ of radius $3T'$, both along the transverse staggered axis with the factor two of that section. The linear interpolant $g$ between the two regions has slopes at most $1/(2T')$ on $O(T'^2)$ edges, so $\mathcal E(g)\leq C$; this is the source of the improvement. With $\eta=T'^{-20}$ the Lipschitz term in \eqref{eq:2-mixed} is at most $2T'^{-20}\bigl(JT'^{12}(2T'+1)^2+JT'^{10}\abs W\bigr)\leq CJT'^{-6}$, since $\abs W\leq24T'$. In the two increments containing the inner field, the bound $\abs{\langle S^3_x\rangle}\leq\frac32\langle1-P^x_x\rangle^{1/2}\leq C_MT'^{-6}$ at each of the $O(T'^2)$ sites of $D_{T'}$ shows that pinning on the inner square costs at most $C_MJT'^{-4}$. Hence \eqref{eq:2-wall} holds with the right side $C_MJ\log^2T'$.

There are $O(T')$ wall sites. The local rotation on the edges incident to them, \eqref{eq:2-SW} and \eqref{eq:2-replaced}, has the same error $C_{B,M}Jr$ as in Section~\ref{subsec:2-wallhop}. The singlet projection sum on these edges has norm $D_*=O(JT')$, so the compression to the polarized wall state, using the wall gap $JT'^{10}\geq4D_*$, costs $2D_*^2/(JT'^{10})=O(JT'^{-8})$. We use the periodic square of side $12T'$ for the reference system; the interior after compression is the same in the two systems, and the exterior contribution cancels in the difference of pressures. The final rotation on the reference square costs $C_{B,M}Jr$. This gives \eqref{eq:2-compare} with the first error replaced by $C_MJ\log^2T'$.

The reflection proof of Lemma~\ref{lem:GD} on the reference spin torus is unchanged, and the telescoping proof of \eqref{eq:2-GD} applies with two coordinate directions instead of three. In the colouring of Section~\ref{sec:source} only the packing bound for disjoint squares enters: $(10T'+1)^2/T'^2<2000$ for $T'\geq4$. The rest of the proof of Theorem~\ref{thm:source} is unchanged and gives \eqref{sq:eq-source}.
\end{proof}

\subsection{A uniform floor on finite Hubbard squares}

Fix an even side $S$ and a tiling of an $S\times S$ square by squares $B$ of side $s_0$ dividing $S$. Put $A_B=\abs B^{-2}\abs{\sum_{x\in B}\eps_xS_x}^2$. For an open Hubbard square $Q$ of side $S$ let $H_Q$ be the restricted Hamiltonian, with charge term $U\sum_id_i/2$, $d_i=(n_i-1)^2$, on the full Fock space, and $E_Q$ its minimum.

\begin{lemma}\label{sq:lem-floor}
There is $c_1>0$ such that for all sufficiently large even $S$, every $s_0$ dividing $S$, and every state on the Fock space of $Q$,
\begin{equation}\label{sq:eq-floor}
\frac{\langle H_Q-E_Q\rangle}{JS^2}+r+S^{-1}\ \leq\ c_1s_0^{-2}\quad\Longrightarrow\quad\frac{s_0^2}{S^2}\sum_{B\subset Q}\langle A_B\rangle\ \geq\ c_2 .
\end{equation}
\end{lemma}

\begin{proof}
Lemma~\ref{lem:local} and Lemma~\ref{lem:reset} hold on the square, with $S^2$ sites, $O(S)$ boundary edges and $\abs B=s_0^2$, and with the same proofs: the local rotation through second order has a remainder $O(r^3S^2)$ in units of $U$, the charge reset acts only on defects, and closing the boundary costs $O(S)$ in units of $J$. Thus there is a spin state $\sigma$ on the periodic square of side $S$ with
\[
\delta=\frac{\langle H_0\rangle_\sigma-E_{0,S}}{S^2}\leq C\Bigl(\frac{\langle H_Q-E_Q\rangle}{JS^2}+r+S^{-1}\Bigr),
\]
and the mean of $\langle A_B\rangle$ over the tiles changes by at most $Cr+Cr^2(1+\langle H_Q-E_Q\rangle/(JS^2))$ in passing to $\sigma$, by \eqref{eq:3-reset}. The premise of \eqref{sq:eq-floor} implies $S^{-1}\leq c_1s_0^{-2}$, that is, $s_0\leq\sqrt{c_1S}$. If $c_1$ is small, Lemma~\ref{sq:lem-uniform} therefore applies to $\sigma$ with the tiling by the cells $B$, and gives the tiling mean $\lambda_{\mathrm{sp}}$ in the state $\sigma$; moreover the reset error is then less than $\lambda_{\mathrm{sp}}-c_2$. No reflection positivity and no ground-state property is required of the input state.
\end{proof}

\subsection{Two concentration estimates}

\emph{Lengths.} Let $\mathcal Q$ be a family of $M$ disjoint squares $Q$ of dyadic side $S$, with union $V$. Tile each by dyadic cells $B$ of side $s_0$, the dyadic floor of $\kappa\sqrt S$ for a small fixed $\kappa>0$, and put $Z=\sum_Bs_0^2A_B$, the sum running over all these cells. For $u\geq0$ let $\langle\cdot\rangle_u$ be the expectation in the normalized vector $e^{-uZ/2}\psiU$. The even conjugation identity \eqref{eq:3-tilt} applies to $Z$: each term of $Z$ is a sum of two-site spin products with coefficients $O(s_0^{-2})$ inside one cell, with a bounded total coefficient per site, the nested commutator bound is unchanged, and the hopping correction still changes the charge parity at either endpoint of its bond. Using \eqref{eq:3-local} as in Section~\ref{sec:seed}, the quantity $x=\langle\GU\rangle_u/(J\abs V)$ satisfies $x\leq Cu^2\sqrt{1+x}$, hence $x\leq C'u^2$ for small $u$. Cutting the squares out of the torus costs $O(MS)$ edges, so by \eqref{eq:3-partition} the mean of the normalized excesses $\langle H_Q-E_Q\rangle_u/(JS^2)$ over $Q\in\mathcal Q$ is $O(u^2+S^{-1})$.

Put $\epsilon_0=(c_2-\lambda_{\mathrm{av}})/(2c_2)>0$. Choose $\kappa$ small, then $c$ small, and let $0\leq u\leq c/s_0$ and $r\leq c/s_0^2$. Since $S^{-1}\leq\kappa^2s_0^{-2}$, the mean over $\mathcal Q$ of the left side of the premise in \eqref{sq:eq-floor} is at most $C(c^2+c+\kappa^2)s_0^{-2}$, and we choose the constants so that this is less than $\epsilon_0c_1s_0^{-2}$. By Markov's inequality all but a fraction $\epsilon_0$ of the squares satisfy the premise, and therefore
\[
\langle Z\rangle_u\ \geq\ (1-\epsilon_0)c_2\abs V=\tfrac12(c_2+\lambda_{\mathrm{av}})\abs V .
\]
Integrating $-\partial_u\log\langle e^{-uZ}\rangle=\langle Z\rangle_u$ up to $u=c/s_0$ and applying the exponential Markov inequality, the strict margin gives
\[
\Prob_{\mathrm{spectral}}\bigl(Z\leq\lambda_{\mathrm{av}}\abs V\bigr)\ \leq\ \exp(-c\abs V/s_0),
\]
where $\Prob_{\mathrm{spectral}}$ is the spectral measure of $Z$ in $\psiU$. Here and below the positive constants $c$ may decrease from line to line.

We transfer this to the measured records. On each cell, the effect of the event $\abs{m_B}<a_0$ commutes with $A_B$, by invariance under spin rotations and under permutations within each sublattice at a fixed charge pattern, exactly as in the proof of \eqref{eq:3-length}. The first two operator moments of $\abs{m_B}^2$ differ from $A_B$ and $A_B^2$ by $O(s_0^{-2})$ in norm, by counting repeated sites. Hence in a joint eigenvector with eigenvalue $\lambda\geq\lambda_{\mathrm{bin}}$ of $A_B$, the second moment of $\abs{m_B}^2$ about $\lambda$ is $O(s_0^{-2})$, and the probability of the outcome $\abs{m_B}<a_0$ is at most $Cs_0^{-2}/(\lambda_{\mathrm{bin}}-a_0^2)^2$. Since $0\leq A_B\leq\frac34$, on the event $Z\geq\lambda_{\mathrm{av}}\abs V$ the fraction of cells with eigenvalue at least $\lambda_{\mathrm{bin}}$ is at least $(\lambda_{\mathrm{av}}-\lambda_{\mathrm{bin}})/(\frac34-\lambda_{\mathrm{bin}})>0$. Conditionally on the joint eigenvalue labels, the binary outcomes on different cells are independent, since the joint binary effects are products of commuting effects diagonal on the cells; we use the diagonal entries of the reduced state in the joint eigenbasis as mixing probabilities. A binomial bound gives, for some $\theta_0>0$,
\begin{equation}\label{sq:eq-length}
\Prob\Bigl(\#\{B:\abs{m_B}\geq a_0\}<\theta_0\abs V/s_0^2\Bigr)\ \leq\ e^{-c\abs V/s_0}+e^{-c\abs Vs_0^{-2}\log s_0}.
\end{equation}

\emph{Directions.} Suppose now that the squares of $\mathcal Q$ lie in $k$ disjoint enclosing squares of a common integer side $T'\asymp T$. Take $n$ disjoint parent cells $P$ of side $2j$ inside the squares of $\mathcal Q$, a child $B\subset P$ of side $j$ in each, and signs $\eta_P\in\{\pm1\}$, and define $g$ and $Y$ by
\[
\sum_xg_xv_x=\sum_P\eta_P\Bigl(j^{-2}\sum_{x\in B}v_x-(2j)^{-2}\sum_{x\in P}v_x\Bigr),\qquad Y=\sum_xg_x\eps_xS^3_x .
\]
Then $\sum_xg_x^2\leq Cn/j^2$, $\max\abs{g_x}\leq C/j^2$, and $g$ has zero sum on each parent. We claim that if $0<a\leq1$ and
\begin{equation}\label{sq:eq-cond}
na^2\ \geq\ Ck\log^2T
\end{equation}
with a sufficiently large constant $C$, then for each spin component $\alpha$
\begin{equation}\label{sq:eq-dir}
\Prob\Bigl(\sum_xg_xm^\alpha_x\geq na\Bigr)\ \leq\ 2\exp(-cnja^2).
\end{equation}
By spin symmetry we may take $\alpha=3$. Apply Proposition~\ref{sq:prop-source} with the field $h_0g$, $h_0=c_4a$, which is bounded and has zero sum on each parent; since $(2j)^2\sum_xh_0^2g_x^2\leq Cnh_0^2$ and $r$ is small at the fixed enclosing size,
\[
\GU/J\ \geq\ h_0Y-Cnh_0^2-Ck\log^2T .
\]
Tilt the ground state by the full sum: let $\varphi$ be the normalized vector $e^{uY/2}\psiU$ with $u=c_5ja$. A hop changes $Y$ by $O(j^{-2})$, so the even conjugation changes each touched hopping term by $O(tu^2j^{-4})$ in norm, and this correction has zero single-occupancy compression at either endpoint. Applying \eqref{eq:3-local} to the $O(nj^2)$ sites of the parents gives $\langle\GU\rangle_\varphi/J\leq Cnu^2/j^2=Cc_5^2na^2$. If $\Prob_{\mathrm{spectral}}(Y\geq na/2)$ exceeded $e^{-una/4}$, then $\log\langle e^{uY}\rangle>una/4$, and by convexity $\langle Y\rangle_\varphi>na/4$; the displayed lower bound would give $\langle\GU\rangle_\varphi/J\geq c_4na^2/4-Cc_4^2na^2-Ck\log^2T$. Choosing first $c_4$ small, then the constant in \eqref{sq:eq-cond} large, and then $c_5$ small, we reach a contradiction. Hence $\Prob_{\mathrm{spectral}}(Y\geq na/2)\leq\exp(-c_5jna^2/4)$. Finally, by invariance under rotations about the third axis, the marginal law of the third components of the records is diagonal in the basis of occupations and third spin components; conditionally on a basis configuration, the recorded third components are independent, bounded, and have the means $\eps_xS^3_x$ in that configuration. Hoeffding's inequality bounds the probability of a further deviation $na/2$ by $\exp(-cnj^2a^2)$. This proves \eqref{sq:eq-dir}.

\subsection{Proof of Theorem~\ref{sq:thm-seed}}

Around each specified centre, rounded to the lattice, take a lattice square of dyadic side $S$ with $128\ell\leq S<256\ell$; all the smoothing supports of $D_z$ lie inside it. Assign each centre to one of the $C_*T$-enlargements of the given squares containing it, and enlarge the given squares to squares of a common integer side $T'\asymp T$ containing all their assigned $S$-squares. Colour the given squares according to the intersections of their $T'$-enlargements, give each specified centre the colour of its assigned square, and combine this colour with a colour for the intersections of the $S$-squares. Both intersection graphs have bounded degree, since the squares corresponding to the neighbours of a vertex lie in a fixed enlargement of that vertex and have bounded overlap there; repeated squares are counted as separate vertices, and the bounds depend only on $C_*$ and on the overlap bound. We take $L$ large compared with $T'$. Keep a largest joint colour class, of size $M\geq cm$; it has at most $k$ enclosing squares, and it suffices to bound the probability that all of its squares fail. We use the tiling of the preceding subsection on its $S$-squares.

At the dyadic levels $j=s_0,2s_0,\dots,S/2$ there are $N_j=M(S/j)^2$ children. Put $\tau=(\log\ell)^{-K-2}$. If more than $\tau N_j$ children have $\abs{m_B-m_P}>\tau$, then a common child position, spin component and sign occur for at least $n=\lceil\tau N_j/24\rceil$ disjoint parents with signed increment at least $a=\tau/\sqrt3$. Uniformly over the levels,
\[
\frac{na^2}{k\log^2T}\ \geq\ c\rho\,(T/\ell)^{\varsigma}\,(S/j)^2\,\frac{\tau^3}{(\log T)^2}\ \longrightarrow\ \infty ,
\]
since $T/\ell\geq\sqrt T$ and $\tau\geq(\log T)^{-K-2}$; so \eqref{sq:eq-cond} holds. There are at most $24\binom{N_j}n$ choices, whose logarithm is at most $Cn\log(C/\tau)$; this is absorbed by $cnja^2$ because $j\geq s_0\geq c\sqrt\ell$. Also $nja^2\geq cM\ell\tau^3$, because $S^2/j\geq2S$. Summing \eqref{sq:eq-dir} over the choices and the levels therefore costs at most $\exp(-cM\ell\tau^3)$.

On the complementary event, at every level the mean increment over all children is at most $4\tau$, using $\abs{m_x}\leq\frac32$. Telescoping along the ancestors of each fine cell, and using that the cells of one level have equal areas,
\[
\frac1M\sum_{Q\in\mathcal Q}D_Q\ \leq\ C\tau\log\ell,\qquad D_Q=\frac{s_0^2}{S^2}\sum_{B\subset Q}\abs{m_B-m_Q}.
\]
Outside the event in \eqref{sq:eq-length}, at least a fraction $\theta_0/2$ of the squares $Q$ have at least a fraction $\theta_0/2$ of their fine cells with $\abs{m_B}\geq a_0$. By the averaged bound, at least one such $Q$ has $D_Q\leq C\theta_0^{-1}\tau\log\ell$. In this square, the cells with $\abs{m_B}\geq a_0$ give $D_Q\geq\frac{\theta_0}2(a_0-\abs{m_Q})$, so $\abs{m_Q}\geq a_0-2D_Q/\theta_0$. On the parameter set $D_z$ the weights $w_{s,y}$ are bounded by $C_\phi\ell^{-2}$ and their first differences by $C_\phi\ell^{-3}$. Replacing the records first by the fine cell means, at a cost $C_\phi s_0/\ell$, and then by $m_Q$, at a cost $C_\phi D_Q$, we obtain
\[
\sup_{D_z}\abs{u_s(y)-m_Q}\ \leq\ C_\phi\bigl(s_0/\ell+D_Q\bigr)=o\bigl((\log\ell)^{-K}\bigr).
\]
Since $a_0>c_0$, the specified square centred in $Q$ is good once $\ell$ is large; the factor two in comparing two averages is absorbed by the little-o bound.

The three discarded probabilities have exponents at least constant multiples of $M\ell^{3/2}$, $M\ell\log\ell$ and $M\ell(\log\ell)^{-3K-6}$; the first two come from \eqref{sq:eq-length} with $\abs V=MS^2$, and the third from the directional bound. Since $M\geq cm$ and $\ell\geq(\log T)^p\to\infty$, each dominates $m\ell^{0.93}$ uniformly over the admissible scales as $T\to\infty$. All smallness requirements on $r$ concern only the fixed range of sizes up to $T'$, and none depends on $k$, $m$ or $L$. \qed

\section{Short spin exchanges with many diagonal factors}\label{sq:sec-currents}

In this section we prove the two-dimensional form of Theorem~\ref{thm:currents}. The construction of Sections~\ref{sec:currents} and~\ref{sec:exchange} is used throughout, with three changes. The distance between the two transverse spin insertions is now of order $(\log R)^{0.98}$, which is larger than the support radius $\lfloor\Lone/\Ltwo^4\rfloor$ of Part~I. The diagonal factors may be spread over a polylogarithmic region much larger than this distance, their number is not restricted, and only the sum of their coefficients is controlled; a bounded number of additional factors may be arbitrary one-site projections. Finally, the small parameter $h$ may vary in a range instead of being fixed.

\emph{Notation.} As in \eqref{eq:4-params} we write $\Lone=\log R$, $\Ltwo=\log\Lone$ and $\rho=\log(1/r)$, and now
\[
b=\Lone^{0.98},\qquad \xi=\Lone^{1.08}.
\]
For a diagonal operator $X$ in the occupation basis of the spin axis $3$, $\mathfrak r X$ denotes $\Herm X$ or $\operatorname{Im}X$, as in Section~\ref{sec:currents}. At a site $j$, $P_{j,+}$ and $P_{j,-}$ are the projections onto single occupation with spin up and spin down.

\begin{theorem}\label{sq:thm-currents}
Fix $A>0$, $C_0<\infty$ and a function $W_0(R)\geq1$ with $\log W_0(R)=o(\Lone)$. On the even square torus of side $L\geq4$, with the half-filled Hubbard Hamiltonian, choose a common spin axis $3$ and a family of $M$ labels $e$ with centres at lattice sites, at most $C_0\Lone^{C_0}$ centres, counted with multiplicity, at any one site. For each label $e$ let $T_e$ be a real linear combination or integral, of total coefficient variation at most $W_0(R)$, of operators
\begin{equation}\label{sq:eq-elem}
(\Sp_x\Sm_y-\Sp_y\Sm_x)\,\mathfrak r\Bigl(\prod_{j\in S'}D_j\prod_{i\in S}\bigl(a_iI+\ii c_iS^3_i\bigr)\Bigr),
\end{equation}
where $\mathfrak r$ may be chosen separately for each term, the sites $x$, $y$, those of $S'$ and those of $S$ are all distinct and lie within distance $C_0\Lone^{C_0}$ of the centre of $e$, and $\abs{x-y}_\infty\leq C_0b$. There are at most $C_0$ special factors $D_j$; each has norm at most $C_0$ and lies in the complex span of $I$, $P_{j,+}$ and $P_{j,-}$. The ordinary factors have real coefficients with
\begin{equation}\label{sq:eq-coeff}
\abs{a_i\pm\ii c_i/2}\leq1,\qquad \max_i\abs{c_i}\leq C_0\xi/b^2,\qquad \sum_i\abs{c_i}\leq C_0\xi .
\end{equation}
Put $Q=\ii\sum_eT_e$. There are $R_0<\infty$, $r_0>0$ and a function $W_*(R)=\Ro$, depending only on $A$, $C_0$ and $W_0$, such that for $R\geq R_0$, $0<r\leq r_0$, $R^{-2}\leq h\leq R^{-0.04}$ and every density matrix $\varrho$ on the half-filled space,
\begin{equation}\label{sq:eq-main}
h\,\abs{\Tr(\varrho Q)}\ \leq\ \tau\Tr(\varrho\GU)+M\bigl(h^2W_*(R)+hR^{-A}\bigr),\qquad
\tau=\begin{cases}\Lone^{-1/3}/U,&\rho\leq\Ltwo^3,\\ e^{-\Ltwo^2}/J,&\rho>\Ltwo^3.\end{cases}
\end{equation}
In particular $\tau\leq J^{-1}$ when $r_0\leq1$.
\end{theorem}

As in Section~\ref{sec:currents}, each operator \eqref{sq:eq-elem} is real and antisymmetric in the occupation basis, because the diagonal factor acts on sites different from $x$ and $y$ and commutes with the exchange; hence $Q$ is Hermitian. We write $\mathcal P$ for positive bounds of the form $C\Lone^C$, with possibly different constants at each occurrence; the numbers of sites in a label, the multiplicities of fixed polynomial enlargements and the lengths of all lists of insertions below admit such bounds. In particular $\abs S\leq\mathcal P$. The symbol $\Ro$ is used as in Section~\ref{sec:currents}.

\begin{proof}
\emph{Step 1: the special factors.} Each special factor is a combination $D_j=\delta_0I+\delta_+P_{j,+}+\delta_-P_{j,-}$ of coefficient variation at most $5C_0$: take for $\delta_0$ its value on a charge defect, so that $\abs{\delta_0}\leq C_0$ and $\abs{\delta_\pm}\leq2C_0$. Expand the product of the special factors, omitting identity slots; this gives at most $3^{C_0}$ terms, each a complex multiple of a product of special projections $P_{j,\pm}$. The special projections are real diagonal operators, so for a complex coefficient $\delta$ we have $\mathfrak r(\delta\,\Pi X)=(\Herm\delta)\,\Pi\,\mathfrak rX\mp(\operatorname{Im}\delta)\,\Pi\,\mathfrak r'X$ for a product $\Pi$ of special projections and $X$ the product of the ordinary factors, where $\mathfrak r'$ is the other of the two operations. Pairing conjugate coefficients in this way costs a fixed factor. Thus it suffices to prove the theorem for elementary operators of the form \eqref{sq:eq-elem} in which every special factor is a single projection $P_{j,\pm}$.

\emph{Step 2: the representation.} We use the matrix representation, the Poisson records, the insertion norm and the interpolation of Sections~\ref{subsec:4-legs} and~\ref{subsec:4-interp} without change. After the particle-hole transformation of the down spins the centred generator is \eqref{eq:4-Gmatrix}, which is nonnegative on the whole matrix space by Lemma~\ref{lem:4-Gpos}; the even square torus is bipartite, so the hopping is the same on both legs, and the two branches of a rate $U/2$ clock at $i$ insert $P_{i,+}$ and $P_{i,-}$. These facts do not depend on the dimension. The block positivity estimate for unperturbed transfers holds with every scalar record weight of modulus at most one. Each ordinary diagonal factor has insertion cost at most one, being the average of left and right multiplication by $a_iI+\ii c_i(n_i-\frac12)$; each special projection has cost one; and each endpoint factor costs a fixed constant. Hence \eqref{eq:4-Tcost} holds.

In the interpolation of Section~\ref{subsec:4-interp} take $n\geq3$ cells of time length $\tau$, add $\lambda hQ/\tau$ to the generator between rings, and weight the records by $e^{\ii(1-\lambda)h\Phi}$, with the tested norm $F(\lambda)$ of \eqref{eq:4-sup} and the penalty $a(\lambda)=h+\lambda hW_1$, $W_1=\Ro$. The only place where the value of $h$ entered in Section~\ref{subsec:4-interp} is the exposure rule: increasing $c(Y,Z)$ by a polylogarithmic amount $\mathcal P$ costs $e^{a\mathcal P}$, and this is $1+o(1)$ uniformly for $h\leq R^{-0.04}$, since $a\mathcal P\leq2hW_1\mathcal P\leq R^{-0.04+o(1)}$. It therefore suffices to construct real record functions $\varphi_{ej}$, of supremum $\Ro$, depending only on the records in the three cells about $j$ at the sites of a ball of radius $\mathcal P$ about the centre of $e$, and to prove the replacement estimate \eqref{eq:4-replace},
\begin{equation}\label{sq:eq-replace}
e^{-a(\lambda)c(Y,Z)}\Bigl\|\frac1\tau\int_{\text{cell }j}B_\lambda[T_e(\theta)]\,\dd\theta-B_\lambda[\varphi_{ej}]\Bigr\|_{2\to2}\ \leq\ \bigl(R^{-A-1}+h\Ro\bigr)F(\lambda),
\end{equation}
for every good pair $(e,j)$. Indeed, the number of bad pairs is still at most $\mathcal Pc(Y,Z)$, because balls have polynomial volume and the labels have the stated multiplicity, and the proof of Theorem~\ref{thm:currents} assuming \eqref{eq:4-replace} goes through unchanged for each fixed $h>0$. It gives $\max\spec(-\tau G+hQ)\leq M(hR^{-A-1}+h^2\Ro)$ on the full matrix space; the half-filled space is invariant, and replacing $T_e$ by $-T_e$ and taking convex combinations of pure states gives \eqref{sq:eq-main} for density matrices.

The rules of Section~\ref{subsec:4-rules} are used without change: omitting the nearby phases, of which there are at most $\mathcal P$, with total exposure size at most $\mathcal P$, costs $h\Ro F(\lambda)$; the Poisson comparison \eqref{eq:4-moment} applies to majorants with nonnegative coefficients in products of falling factorials; deterministic insertions move by \eqref{eq:4-move}; and $\insnorm{[Q,X]}\leq\Ro\insnorm X$ for $X$ supported in a set of size $\mathcal P$.

\emph{Step 3: the time scale $s/U$.} Let $\rho\leq\Ltwo^3$ and take, as in \eqref{eq:4-choice},
\[
s=\Lone^{-1/3},\qquad \omega_0=\Lone^{-1/8},\qquad p=\lceil C_A\Lone\rceil,\qquad q_0=\lceil C'_A\Lone\rceil .
\]
Fix an elementary operator and a time $\theta$ in the cell. The endpoint words are constructed as in Section~\ref{subsec:4-construction}, from \eqref{eq:4-KZ} and \eqref{eq:4-select} along a shortest path from $x$ to $y$, now of length $l\leq2C_0b$. The special projections are added as further undifferentiated letters. Thus the words have $O(1+b)$ slots, filled with projections, operators $Z_i$ and first commutators $[G/U,Z_i]$, and total coefficient variation at most
\[
\exp\bigl(C(1+b)(1+\rho)\bigr)=\Ro .
\]
Here we use $b\rho\leq\Lone^{0.98}\Ltwo^3=o(\Lone)$. We note that $\Ltwo^3\Lone^{-0.02}$ tends to zero only when $\Ltwo=\log\log R$ exceeds about $10^3$; this is one of the places where $R_0$ must be taken very large. The positions of the ordinary diagonal factors do not change the path and add no hopping letters.

Use ordered slots at the times $\theta+\omega\tau v$, $0<v<\frac13$, and the time extrapolation at the Chebyshev extrema on $[\omega_0,1]$. Each endpoint or special slot has width comparable to $1/(1+b)$ in $v$, and a common later slot of constant width is reserved for the ordinary diagonal factors. For the differentiated slots use the negative derivative of the normalized bump density divided by $\omega s$. In the normalized clock sums the endpoint and special counts are clipped above $q_0$; including the derivative factors, the resulting bound is
\[
\bigl(Cq_0(1+b)/(s\omega_0)\bigr)^{C(1+b)}=\exp\bigl(O((1+b)\Ltwo)\bigr)=\Ro .
\]
The extrapolation weights have total variation at most $\exp(Cp\sqrt{\omega_0})=\exp(O(\Lone^{15/16}))=\Ro$, by \eqref{eq:4-cheb}.

\emph{Step 4: a weighted cutoff for the ordinary factors.} This step replaces the quadratic truncation of Section~\ref{subsec:4-construction}, which used a bound $\abs S\leq C_0b^3$ that is not available here. Let the common slot have clock mean $\ell\asymp s\omega$ per site, let $k^\pm_i$ be the numbers of rings of branch $\pm$ at $i\in S$ in this slot, and $k_i=k^+_i+k^-_i$. Before clipping we use the scalar
\[
\mathsf D=\prod_{i\in S}\Bigl(a_i+\ii c_i\,\frac{k^+_i-k^-_i}{2\ell}\Bigr),
\]
as in \eqref{eq:4-spect}. Since $a_i^2+c_i^2/4\leq1$ by \eqref{sq:eq-coeff}, we have $\abs{a_i+\ii c_iy}^2\leq1+c_i^2y^2$ for real $y$. With
\[
v_i=\frac{\abs{c_i}}{2\ell},\qquad \Upsilon(k)=\prod_{i\in S}(1+v_i^2k_i^2),
\]
this gives $\abs{\mathsf D}\leq\Upsilon(k)^{1/2}\leq\Upsilon(k)$. We discard the record in this estimator if $\log\Upsilon(k)>\Lone^{7/8}$; on the retained records the estimator is bounded by $\exp(\Lone^{7/8}/2)=\Ro$. Since $\ell\geq cs\omega_0=c\Lone^{-11/24}$, the bounds \eqref{sq:eq-coeff} give, uniformly in the width,
\[
\max_iv_i\leq C\Lone^{1.08-1.96+11/24},\qquad \ell\sum_iv_i^2\leq\frac{\max_i\abs{c_i}\sum_i\abs{c_i}}{4\ell}\leq C\Lone^{2(1.08)-1.96+11/24}\leq C\Lone^{0.659}.
\]
Put $D_0=\lfloor\Lone^{1/4}\rfloor$; then $D_0\max_iv_i=o(1)$, since $1.08-1.96+11/24<-0.42$.

For integers $1\leq j\leq D_0$ the power $\Upsilon^j$ has nonnegative coefficients in products of falling factorials of the counts $k_i$, because ordinary powers of $k$ are nonnegative combinations of falling factorials. Let $K'$ be a Poisson variable of mean at most $C\ell\leq1$. Using $(1+y)^j\leq1+jy(1+y)^{j-1}$ and $\log(1+x^2)\leq2x$ for $x\geq0$,
\[
\E\bigl(1+v_i^2K'^2\bigr)^j\ \leq\ 1+jv_i^2\,\E\bigl[K'^2e^{2jv_iK'}\bigr]\ \leq\ 1+Cjv_i^2\ell ;
\]
the second inequality follows by differentiating the Poisson generating function twice, since $2jv_i\leq1$ for large $R$. By independence of the counts at distinct sites, the comparison \eqref{eq:4-moment} bounds the cost of $\Upsilon^j$ by $\exp(Cj\Lone^{0.659})$, apart from the common transfer factor. For the discarded records we use the majorant
\[
\abs{\mathsf D}\,\one_{\{\log\Upsilon>\Lone^{7/8}\}}\ \leq\ e^{-(D_0-1)\Lone^{7/8}}\,\Upsilon^{D_0},
\]
valid because $\Upsilon\geq1$. Its comparison cost is at most $\exp(-(D_0-1)\Lone^{7/8}+CD_0\Lone^{0.659})\leq\exp(-c\Lone^{9/8})$. This absorbs all the word weights, which are $\Ro$, and any fixed power of $R^{-1}$.

For the overflow of an endpoint or special count $k$ beyond $q_0$ we use $\Upsilon$ as the majorant of the ordinary factors, of cost $\exp(C\Lone^{0.659})=\Ro$, and $2^{k-q_0}$ times the unclipped count majorant of the word, as in Section~\ref{subsec:4-construction}. The endpoint, special and ordinary slots are disjoint in time, even at repeated sites. The bounded Poisson means make the additional one-slot moment cost at most a constant times $2^{-q_0}$, so the combined error is at most $R^{-A-3}F(\lambda)$ after increasing $C'_A$. This removes the cutoffs in the tested transfer, uniformly in the number of ordinary factors.

\emph{Step 5: the motion.} The clock identity gives the indicated densities for the letters of the word, and the ordinary factors sampled at independent uniform times in their common slot. Conjugate symbols are paired to implement $\mathfrak r$ on the record itself, as in Section~\ref{subsec:4-construction}. During the simultaneous motion towards $\theta$, the Taylor coefficients of degree $k$ of each one-site letter have insertion cost at most $C^k$ times its initial cost, by \eqref{eq:4-nested}, with $\abs{c_i}$ in place of the initial cost at positive degrees for an ordinary factor. At twice the actual widths the product majorant for the motion is therefore at most
\[
\exp\Bigl(C(1+b)+Cs\sum_i\abs{c_i}\Bigr)\leq\exp\bigl(C(1+b)+C\Lone^{1.08-1/3}\bigr)=\Ro .
\]
Consequently, stopping at total time degree $p$ costs at most $(2^{-p}\Ro+h\Ro)F(\lambda)$, by the moving-product identity of Section~\ref{subsec:4-construction}: only the last commutator remains from the truncated series, at a cost at most $U\mathcal P2^{-p}\Ro$ per unit time, together with the source commutator, of cost $(h/\tau)\Ro$. The strict support radius needed is the original radius plus $O(p+b)$, still polylogarithmic. The normalized signed time integrals make the truncated expression a polynomial of degree at most $p$ in $\omega$ whose value at zero is the desired coincident word, the constant terms at the differentiated letters integrating to zero. Chebyshev extrapolation, an increase of $C_A$, and restoring the phases prove \eqref{sq:eq-replace} when $\rho\leq\Ltwo^3$.

\emph{Step 6: the time scale $s/J$.} Let $\rho>\Ltwo^3$. We use the construction of Section~\ref{sec:exchange} with the parameters \eqref{eq:5-params},
\[
s=e^{-\Ltwo^2},\qquad p=\lceil\Lone^6\rceil,\qquad \omega_0=p^{-2},\qquad q=10+\lceil C_A\Lone/\rho\rceil ,
\]
and specify the changes. For every fixed polylogarithmic bound $\mathcal P$,
\begin{equation}\label{sq:eq-small}
\mathcal P(r+s)=o(1),\qquad (\mathcal Pr)^{q-2}\leq R^{-A-10},\qquad (1+b+q)\log(\mathcal Pp^2/s)=o(\Lone).
\end{equation}
The first two are proved as \eqref{eq:5-small}, the second after increasing $C_A$. In the third the two growing contributions are $b\log(\mathcal Pp^2/s)=O(\Lone^{0.98}\Ltwo^2)$ and $q\log(\mathcal Pp^2/s)=O(\Lone/\Ltwo)$. The number $m$ of ordinary factors satisfies $m\leq\mathcal P$; in particular \eqref{eq:5-PDelta} can be met with a polylogarithmic $\mathcal P_\Delta$. For a product of separately rotated symbols we take $O((m+b+q+p+1)(q+2))$ sites per term of the time expansion before padding, since each rotated site adds at most $q$ sites and each spin commutator at most $q+2$; this bound is polylogarithmic even if $m>p$.

(i) The connected atomic rotation to degree $q$ of Section~\ref{subsec:5-sw} and the charge-defect estimate Lemma~\ref{lem:5-defect} use only the bounded vertex degree and sites within distance $O(q^2)$ of the sets tested. Their coefficient bounds in the exponentially weighted local norm and their anchored errors $(\mathcal Pr)^{q+1}$ apply unchanged. For the common tag $\Omega$ of Section~\ref{subsec:5-words} we take the all-singles projection on a ball containing the initial support of the elementary operator, the short path from $x$ to $y$, and their enlargement by $C(p+q+1)(q+2)$. This ball has radius $\mathcal P$, its projection has insertion cost one, and its larger diameter requires no transport of up spins to the centre of the label. The selected physical pulses are separated by buffers of length at least $c\tau\omega_0/\mathcal P$, whose lengths in units of $1/U$ are at least $cs\omega_0/(\mathcal Pr^2)$; this exceeds any fixed power of $\Lone$ plus any fixed multiple of $\rho$, by \eqref{eq:5-buffer}. Therefore the two-sided charge-defect estimate, including the terms $e^{-U\Delta/4}$, $(Cr)^q$ and $(\mathcal Pr)^{q+1}$ for a buffer $\Delta$, still gives $O(R^{-A-4})$ after multiplication by $\mathcal P(1+U\tau)$, by \eqref{sq:eq-small} and $U\tau=s/r^2$. The source error $h\Ro/(U\tau)$ costs $h\Ro$ after integration with the factor $U\tau$.

(ii) The compression of order zero of an ordinary factor is the diagonal spin symbol with entries $a_i\pm\ii c_i/2$, of cost one, realized by a single pulse with these branch coefficients; the special projections are single pulses as well. In the compressed expansion of the target at order $d\leq q$ (Lemma~\ref{lem:5-target}) the untouched ordinary factors are kept as single phase pulses. The touched clusters contain at most $Cd$ sites besides the two endpoints and the bounded list of special sites, but they may now lie far from the endpoints. For the matrix-unit expansion we join only the two endpoints by a path of length $O(b)$ and take for $X_d^\sharp$ the union of this path, the touched clusters and the special sites, a set of $O(b+d)$ sites that need not be connected. The required spin transport has length $O(b+d+1)$ regardless of where the touched clusters lie: the endpoint pair supplies one unit of flow along the path, the history of order $d$ of the atomic rotation supplies at most $d$ hopping edges inside the clusters, and all the other initial factors are diagonal. Hence every nonzero spin matrix element on $X_d^\sharp$ comes with an integer flow of total mass $O(b+d+1)$ on these edges, and Lemma~\ref{lem:5-flow} realizes it by oriented exchanges inside $X_d^\sharp$ without extra length; the lemma does not use connectedness of the set. The oriented exchange on an edge is realized by the projected double commutator with the spin Hamiltonian \eqref{eq:5-Hs}, whose leading term is $4\sum_{\langle ij\rangle}(S_i\cdot S_j-\frac14)$, and its inverse correction trees through degree $q$ (Lemma~\ref{lem:5-inverse}) have the same bounds, because each primitive is local. Selecting the touched roots costs at most $(C(m+b+d+1))^{Cd}\leq\mathcal P^{Cd}$. Thus the coincident spin program of Lemma~\ref{lem:5-program} has coefficient variation at most $e^{C(b+1)}\mathcal P^{Cq}$, at most $C(b+q+1)$ special or differentiated slots, and at most $m$ unchanged phase slots. The tail on the small circle of radius $1/\mathcal P_3$ used in the proof of Lemma~\ref{lem:5-program} is bounded by $Ce^{C(b+1)}(r\mathcal P_3)^{q+1}$ with a fixed polylogarithmic $\mathcal P_3\geq Cm\mathcal P^C$, and this is $O(R^{-A-4})$ by \eqref{sq:eq-small}. After dressing, each unchanged phase costs only $1+O(\mathcal Pr)$, and $(1+\mathcal Pr)^m=1+o(1)$.

(iii) In the motion of the pulse product, Section~\ref{subsec:5-motion}, the rooted spin commutator series at twice the actual widths has cost $\exp(O(\mathcal P(r+s)))=1+o(1)$ for the whole list, since the number of pulses is polylogarithmic, and its tail beyond total degree $p$ costs $O(2^{-p})$. The common tag and the future charge buffer apply to the moving product, so the integrated errors of the physical motion are $(R^{-A-3}+h\Ro)F(\lambda)$ before the word weights, as in \eqref{eq:5-motion}. As in Part~I this uses the motion of one tagged product and no semigroup property of a compressed evolution.

(iv) Finally, the $n_s\leq\mathcal P$ slots of a nonempty word are given widths and gaps comparable to $1/n_s$ in the scaled time variable. The differentiated densities cost $Cn_s/(s\omega)$ per differentiated slot, and together with the extrapolation weights and the word coefficients the bound \eqref{eq:5-cost} becomes
\[
\exp\Bigl(C(b+1)+C(q+1)\log\mathcal P+C(b+q+1)\log(\mathcal Pp^2/s)\Bigr)=\Ro ,
\]
by \eqref{sq:eq-small}. At the actual positive widths the clock mean $\mu_j$ of every slot is at least $cs\omega_0/(\mathcal Pr^2)$. We clip at $k_j>\mu_j(1+1/n_s)$ for any slot, so that the retained product of the factors $k_j/\mu_j$ is at most $e$. For the discarded part we distinguish one ring per slot and sum its branches first, so that the remaining cutoff depends only on the counts. With $d_*=\lceil Cn_s\Lone^2\rceil$, the falling-factorial comparison of Section~\ref{subsec:5-record} for the first overflowing slot costs at most
\[
e^{a\mathcal P}\sum_{j=1}^{n_s}\Bigl(\frac{\mu_j}{\mu_j(1+1/n_s)-d_*-1}\Bigr)^{d_*}\leq n_se^{-cd_*/n_s}e^{a\mathcal P}.
\]
Here the mean is the original $\mu_j$, because the additional distinguished branches are summed to a dephasing of cost one, and the exposure penalty is paid once for all the $d_*$ points; we used $\mu_j/n_s\gg d_*^2$. This error absorbs the entire weight bound. The extrapolation at zero, the coincident inverse program and the two buffers therefore give \eqref{sq:eq-replace} also when $\rho>\Ltwo^3$, after the nearby phases are restored, exactly as in the proof of Proposition~\ref{prop:record}. All bounds survive the average over $\theta$, the integration of the label coefficients, and an increase of the intermediate accuracy exponent by a fixed amount. This completes the proof.
\end{proof}

\subsection{Application to the product measurement}

We now express the quantizations of the symbols that occur in the angular estimates. Recall from Step~8 of the proof of Lemma~\ref{lem:angular} that, writing $m_i=\frac32n$ with a unit vector $n$, the measurement at a site $i$ has the operator-valued density $I+2\eps_i\,n\cdot S_i$ with respect to the uniform probability $\sigma$ on the sphere, on the whole four-dimensional local space; the quantization $\widehat F$ of a function $F$ of the records is the operator with $\E F=\Tr(\varrho\widehat F)$ for every state $\varrho$, and quantizations of functions of distinct sites multiply.

\begin{corollary}\label{sq:cor-quant}
Suppose that the symbol $\mathsf D_e$ of each label $e$ is a superposition of real or imaginary parts of functions
\begin{equation}\label{sq:eq-symbol}
d\cdot(m_x\times m_y)\exp\Bigl(\ii\sum_i\alpha_i\,d\cdot m_i\Bigr),
\end{equation}
with a real unit vector $d$, real $\alpha_i$ with $\sum_i\abs{\alpha_i}\leq C\xi$ and $\max_i\abs{\alpha_i}\leq C\xi/b^2$, sites $x\neq y$ with $\abs{x-y}_\infty\leq Cb$, and all sites within distance $C\Lone^C$ of the centre of the label. Suppose that the vectors $d$ are defined on a common probability space and that, conditionally on $d$, the total absolute coefficient mass of each label is $\Ro$, uniformly in the labels; it suffices that this hold separately for each of finitely many families of labels. Fix $A>3$, and let $R_0$, $r_0$ be the thresholds of Theorem~\ref{sq:thm-currents} for this $A$, for $C_0$ larger than the constants $C$ above, and for the function $W_0$ bounding the conditional masses. Then for every subfamily $I$ of the labels and every positive matrix $\varrho$ on the half-filled space, if $r\leq r_0$, $R\geq R_0$ and $R^{-2}\leq h\leq R^{-0.04}$,
\begin{equation}\label{sq:eq-quant}
\Bigl\lvert\Tr\Bigl(\varrho\sum_{e\in I}\widehat{\mathsf D}_e\Bigr)\Bigr\rvert\ \leq\ \Ro\Bigl(\frac{\Tr(\varrho\GU)}{Jh}+h\abs I\Tr\varrho\Bigr),
\end{equation}
with a factor $\Ro$ that does not depend on $I$.
\end{corollary}

\begin{proof}
Fix $d$ and a positively oriented orthonormal basis $(v_1,v_2,d)$. Put $q_i=3\alpha_i/2$. Since $\int e^{\ii q_id\cdot n}n\,\dd\sigma(n)$ is parallel to $d$, the factor $e^{\ii\alpha_id\cdot m_i}$ at an unmarked site quantizes to
\[
a_iI+\ii c_iS^d_i,\qquad a_i=\int\cos(q_id\cdot n)\,\dd\sigma(n),\qquad c_i=2\eps_i\int(d\cdot n)\sin(q_id\cdot n)\,\dd\sigma(n),
\]
where $S^d_i=d\cdot S_i$. Thus $\abs{c_i}\leq2\abs{q_i}\int(d\cdot n)^2\dd\sigma=\abs{\alpha_i}$. On a state of the site polarized along $\pm d$ this operator acts as $a_i\pm\ii c_i/2=\int e^{\ii q_id\cdot n}(1\pm\eps_id\cdot n)\,\dd\sigma(n)$, the integral of a function of modulus one against a probability density; on defects it acts as $a_i$. Hence the coefficients satisfy \eqref{sq:eq-coeff}. At a marked site with the additional factor $v\cdot m_i$, $v\perp d$ a unit vector, the quantization of $(v\cdot m_i)e^{\ii\alpha_id\cdot m_i}$ is
\[
c'_iS^v_i,\qquad c'_i=3\eps_i\int(v\cdot n)^2\cos(q_id\cdot n)\,\dd\sigma(n),\qquad \abs{c'_i}\leq1 .
\]
Indeed, the identity term and the components of $n\cdot S_i$ along $d$ and along $d\times v$ vanish by the reflections $n\mapsto n-2(n\cdot v)v$ and $n\mapsto n-2(n\cdot(d\times v))(d\times v)$, which fix $d\cdot n$, and the sine part vanishes under $n\mapsto-n$. The real multiplier $c'_i$ does not depend on the transverse direction $v$. Since $d\cdot(m_x\times m_y)=(m_x\cdot v_1)(m_y\cdot v_2)-(m_x\cdot v_2)(m_y\cdot v_1)$ and $S^{v_1}_xS^{v_2}_y-S^{v_2}_xS^{v_1}_y=\frac\ii2(\Sp_x\Sm_y-\Sp_y\Sm_x)$ with $S^\pm=S^{v_1}\pm\ii S^{v_2}$, the quantization of \eqref{sq:eq-symbol} is
\[
\frac\ii2\,c'_xc'_y\bigl(\Sp_x\Sm_y-\Sp_y\Sm_x\bigr)\prod_{i\neq x,y}\bigl(a_iI+\ii c_iS^d_i\bigr)
\]
in the axis $d$. Under $\alpha\mapsto-\alpha$ the numbers $a_i$, $c'_i$ are unchanged and $c_i$ changes sign, so the real and imaginary parts of the symbol quantize to the same expression with $\mathfrak r$ applied to the diagonal product. Hence, conditionally on $d$, $\sum_{e\in I}\widehat{\mathsf D}_e=\ii\sum_{e\in I}T_e$ with operators $T_e$ as in Theorem~\ref{sq:thm-currents}, in the axis $d$, without special factors and with $W_0=\Ro$. Applying the theorem for each fixed $d$, using $\tau\leq J^{-1}$, dividing by $h$, and noting that $R^{-A}\leq hR^{-1}$ for $A>3$ and $h\geq R^{-2}$, we obtain \eqref{sq:eq-quant} for each $d$. Integrating over $d$ with the uniform conditional mass bound, and summing over the finitely many families, gives the assertion.
\end{proof}

\section{Angular coordinates from short spin pairs}\label{sq:sec-angular}

In this section we work with the classical records, $\abs{m_x}\leq\frac32$, and the normalized averages $u_s(y)$ of Section~\ref{sq:sec-seed}; in particular $\abs{u_s(y)}\leq\frac32$. Distances in space are taken in the maximum norm. We compare two averaged angular coordinates at scales much larger than the distance allowed between the two spin factors of an exchange in Theorem~\ref{sq:thm-currents}. The difference is written along crossing rows and columns of local averages, which carry products vanishing at each of their vertices; this allows us to express it through short spin pairs without dividing by a possibly vanishing local quantity.

\emph{Charts.} Let $c_0$ be the constant of \eqref{sq:eq-margins}; the construction works for any $0<c_0\leq1$. Put $\delta=c_0/2000$. For a unit vector $a$ let
\begin{equation}\label{sq:eq-chart}
g_a(u)=\frac{u-(a\cdot u)a}{\abs u+a\cdot u}\ \in a^\perp .
\end{equation}
This is the stereographic coordinate of $u/\abs u$ with pole $-a$, scaled by one half. We use a bounded smooth extension of $g_a$ to all of $\R^3$ that agrees with \eqref{sq:eq-chart} on the set where $c_0/5\leq\abs u\leq\frac32$ and $\abs{u/\abs u-a}\leq\frac12$, on which $a\cdot u>0$; the extensions for different $a$ are obtained from one of them by rotation. Put
\[
K_a=\bigl\{u:\ c_0/3\leq\abs u\leq\tfrac32,\ \abs{u/\abs u-a}\leq\delta\bigr\}.
\]

\emph{Parameters.} With $\Lone=\log R$ put
\begin{equation}\label{sq:eq-params}
b(R)=2^{\lfloor0.98\log_2\Lone\rfloor},\qquad B(R)=2^{\lfloor1.68\log_2\Lone\rfloor},\qquad K_R=\lfloor\Lone^{0.57}\rfloor,\qquad H_R=\exp(\Lone^{0.61}).
\end{equation}
Take any dyadic $B$ and $b$ with $B(R)/4\leq B\leq B(R)$ and $b(R)/4\leq b\leq b(R)$. Then $n=B/b$ is an integer with $n\asymp\Lone^{0.70}$. The coordinates below depend on $(B,b)$ only, and not on which $R$ produced these parameters.

\emph{Arrays.} At a raw centre $z\in\R^2$ we use the array of $(4n+1)^2$ vectors
\[
u_{ij}=u_b\bigl(z+b(i,j)\bigr),\qquad -2n\leq i,j\leq2n .
\]
Put $I_n=\{i\in\Z:\ \abs i\leq\lfloor n/8\rfloor\}$, the central indices. An array is \emph{admissible} if at most $K_R$ of its vectors lie outside $K_a$. Fix a smooth probability density $\psi$ on $\R^2$ supported in the square of radius $1/256$, and put $\psi_B(y)=B^{-2}\psi(y/B)$. Functions of the record are measured in the supremum norm, and their first differentials in the dual norm, that is, with respect to the supremum norm on variations of the record.

\begin{lemma}\label{sq:lem-angle}
There is a smooth function $P^a_{B,b}(z)$ of the array at $z$, with values in $a^\perp$, such that
\[
G^a_{B,b}(x)=\int\psi_B(z-x)\,P^a_{B,b}(z)\,\dd z
\]
has the following properties, uniformly for all sufficiently large $R$.
\begin{enumerate}[label=(\arabic*)]
\item The function $G^a_{B,b}(x)$ depends only on the records within distance $3B$ of $x$, and the construction commutes with lattice translations. The raw function $P^a_{B,b}$, the averaged function $G^a_{B,b}$ and $B\nabla_xG^a_{B,b}$ have norms and first differentials in the record bounded by $H_R$. On arrays whose vectors all have length at least $c_0/3$ and whose directions $u_{ij}/\abs{u_{ij}}$ form a set of diameter at most $\delta$,
\begin{equation}\label{sq:eq-central}
P^a_{B,b}(z)=\abs{I_n}^{-2}\sum_{i,j\in I_n}g_a(u_{ij})+O(n^{-100}),
\end{equation}
and the same error bound holds for the first differential in the array. This holds for every chart centre $a$. In particular $G^a_{B,b}$ is uniformly bounded where this condition holds on all arrays in its integral.
\item Consider either a component of $B\partial_{x_j}G^a_{B,b}(x)$, or a component of $G^a_{B,b}(x)-G^a_{B',b'}(x)$ with both parameter pairs in the ranges above. There is a real symbol, defined on all records, which equals this component up to an error $O(R^{-A})$, for every fixed $A$, whenever all raw arrays used are admissible. The symbol is a superposition of real or imaginary parts of
\begin{equation}\label{sq:eq-pair}
d\cdot(m_p\times m_q)\exp\Bigl(\ii\sum_i\alpha_i\,d\cdot m_i\Bigr),
\end{equation}
with a real unit vector $d$, sites $p\neq q$ with $\abs{p-q}\leq Cb(R)$, and all sites within distance $3B(R)$ of $x$. Its total absolute coefficient mass is at most $H_R$, also conditionally on the two common angular variables $(e,\theta)$ of the proof, which determine $d$, and the real coefficients satisfy
\begin{equation}\label{sq:eq-alpha}
\sum_i\abs{\alpha_i}\leq C\Lone^{1.08},\qquad \max_i\abs{\alpha_i}\leq C\Lone^{1.08}b(R)^{-2}.
\end{equation}
The symbol and its first differential have the global bound $H_R$.
\end{enumerate}
Admissibility for almost every raw centre in the integrals suffices. At records for which all raw arrays used are admissible, the error estimate in part~(2) also holds for the first differential.
\end{lemma}

\begin{proof}
\emph{Step 1: a scalar representation of the chart.} Let $e$ be uniformly distributed on the unit circle of $a^\perp$, with law $\sigma$, and put
\[
\bm v=a+\ii e,\qquad \bm t=a\times e .
\]
Products of complex vectors below are bilinear, without complex conjugation. We claim that for $a\cdot u>0$, and for all vectors $p,q$ with $\bm v\cdot p$, $\bm v\cdot q\neq0$,
\begin{equation}\label{sq:eq-scalar}
g_a(u)=\int\bm t\,\frac{\bm t\cdot u}{\bm v\cdot u}\,\dd\sigma(e),\qquad
\frac{\bm t\cdot q}{\bm v\cdot q}-\frac{\bm t\cdot p}{\bm v\cdot p}=\ii\,\frac{\bm v\cdot(p\times q)}{(\bm v\cdot p)(\bm v\cdot q)} ,
\end{equation}
the first for the formula \eqref{sq:eq-chart}. For the first identity write $u=xa+yf$ with a unit vector $f\in a^\perp$, $x=a\cdot u>0$, $y\geq0$, and $e=\cos\vartheta\,f+\sin\vartheta\,(a\times f)$. Then $\bm v\cdot u=x+\ii y\cos\vartheta$, $\bm t=\cos\vartheta\,(a\times f)-\sin\vartheta\,f$ and $\bm t\cdot u=-y\sin\vartheta$. The component of the integral along $a\times f$ is $-y\int\sin\vartheta\cos\vartheta\,(x+\ii y\cos\vartheta)^{-1}\dd\vartheta/2\pi=0$, by the reflection $\vartheta\mapsto-\vartheta$. The component along $f$ is $y\int\sin^2\vartheta\,(x+\ii y\cos\vartheta)^{-1}\dd\vartheta/2\pi$. With $w=\ii y\cos\vartheta$ we have $y^2\sin^2\vartheta=y^2+w^2=(w-x)(x+w)+x^2+y^2$, and the tangent half-angle substitution gives $\int(x+\ii y\cos\vartheta)^{-1}\dd\vartheta/2\pi=(x^2+y^2)^{-1/2}$. Hence the component along $f$ is $y^{-1}\bigl((x^2+y^2)^{1/2}-x\bigr)=y/(x+\abs u)$, which is the $f$-component of $g_a(u)$. For the second identity, the Binet--Cauchy identity gives $(\bm t\cdot q)(\bm v\cdot p)-(\bm t\cdot p)(\bm v\cdot q)=(\bm t\times\bm v)\cdot(q\times p)$, and $\bm v\times\bm t=a\times(a\times e)+\ii\,e\times(a\times e)=-e+\ii a=\ii\bm v$.

\emph{Step 2: polynomials for the strips.} We use a single index $j$ for a vertex of an array when convenient, and write $s_j=\bm v\cdot u_j$ for the complex scalars. Call a vector $u$ with $\abs u\leq\frac32$ \emph{safe} if $\abs u\geq c_0/4$ and $\abs{u/\abs u-a}\leq4\delta$. For a safe vector, $x=\operatorname{Re}s=a\cdot u\geq c_0/5$ and $\abs{\operatorname{Im}s}=\abs{e\cdot u}\leq\frac32\cdot4\delta=6\delta$. Put $c=c_0/10$ and, for $\abs\zeta\leq1$,
\begin{equation}\label{sq:eq-disk}
s_j(\zeta)=s_j+\zeta\bigl(\overline{s_j}-c\bigr).
\end{equation}
Since $\abs{s_j}\leq\abs{u_j}\leq\frac32$, we have $\abs{s_j(\zeta)}\leq4$ for every vertex. For a safe vector, $\operatorname{Re}s_j(\zeta)\geq x-((x-c)^2+(6\delta)^2)^{1/2}>c/2$, because $x\geq2c$ and $36\delta^2\leq c(x-c)/2$. Choose $C_*$ large and $\rho_0<1$ such that $\abs{1-z/C_*}\leq\rho_0$ on the set $\mathcal G=\{z:\ \abs z\leq5,\ \operatorname{Re}z\geq c/3\}$, and use the polynomial
\[
g(z)=1-(1-z/C_*)^{d_n},\qquad d_n=\lceil A_0\log n\rceil ;
\]
in particular $g(0)=0$, and $g(z)/z$ is a polynomial.

We use two families of strips, the rows (horizontal) and the columns (vertical). In each family we use only the strips with central indices $i\in I_n$, but each strip contains all its vertices out to $\pm2n$. For a strip $i$ put
\[
\Xi_i=\prod_{j\in\text{strip }i}g(s_j),\qquad k_n=\lceil n^{0.82}\rceil,\qquad J_n=\lceil C_1k_n\rceil .
\]
For large $R$ we have $K_R<k_n$, since $n^{0.82}\geq c\Lone^{0.574}$, and $J_n<\abs{I_n}$. Draw an ordered sample $i_1,\dots,i_{J_n}$ of distinct strip indices from $I_n$ uniformly at random, write $\E_*$ for the corresponding finite average, and put
\begin{equation}\label{sq:eq-weights}
\mathcal D=1-\E_*\prod_{h=1}^{J_n}(1-\Xi_{i_h}),\qquad
N_i=\E_*\sum_{h=1}^{J_n}\one_{\{i_h=i\}}\,\Xi_{i_h}\prod_{h'<h}(1-\Xi_{i_{h'}}),\qquad W_i=N_i/\mathcal D .
\end{equation}
Since $\sum_h\Xi_{i_h}\prod_{h'<h}(1-\Xi_{i_{h'}})=1-\prod_h(1-\Xi_{i_h})$, we have $\sum_iN_i=\mathcal D$, and each summand of $N_i$ contains the factor $\Xi_i$. We use separate weights $W^{\mathrm h}_i$ and $W^{\mathrm v}_j$ for the rows and the columns, and give the central vertex $(i,j)$, $i,j\in I_n$, the weight $w_{ij}=W^{\mathrm h}_iW^{\mathrm v}_j$, the first index denoting the row. The row $i$ and the column $j$ together form the \emph{cross} of this vertex. The weights satisfy $\sum_{i,j\in I_n}w_{ij}=1$ wherever $\mathcal D\neq0$.

The constants are chosen first in terms of $c_0$, and then by increasing $A_0$ and $C_1$, in this order. Suppose that all but at most $k_n$ of the scalar variables lie in $\mathcal G$ and that the others have modulus at most $6$. On a strip without exceptional variables, $\abs{1-\Xi_i}\leq(1+\rho_0^{d_n})^{4n+1}-1\leq n^{-200}$. On a strip with $h_i\geq1$ exceptions, $\abs{1-\Xi_i}+\abs{\Xi_i}\leq\exp(Cd_nh_i)$, since $\abs{g(z)}\leq1+(1+6/C_*)^{d_n}$ for $\abs z\leq6$. The strips of one family are disjoint, so $\sum_ih_i\leq k_n$, and every sample contains at least $J_n-k_n$ strips free of exceptions. Hence $\abs{1-\mathcal D}\leq n^{-200(J_n-k_n)}\exp(Cd_nk_n)\leq n^{-200}$ after the choice of constants. In particular, for an admissible array the weights are holomorphic functions of $\zeta$ on a neighbourhood of the closed unit disk, when the $s_j$ are replaced by the $s_j(\zeta)$ of \eqref{sq:eq-disk}: the vectors in $K_a$ are safe, and at most $K_R<k_n$ vertices are not. On arrays whose vectors are all safe, $W_i=\abs{I_n}^{-1}+O(n^{-190})$, by keeping only the first sample in $N_i$; the later summands contain a factor $1-\Xi_{i_1}=O(n^{-200})$. The same bound holds for the first partial derivatives in the variables $s_j$, by Cauchy's estimate on polydisks of a fixed small radius.

\emph{Step 3: the raw value and crossing differences.} For an admissible array the intended raw value is
\begin{equation}\label{sq:eq-raw}
\operatorname{Re}\int\bm t\sum_{i,j\in I_n}w_{ij}\,\frac{\bm t\cdot u_{ij}}{s_{ij}}\,\dd\sigma(e),\qquad s_{ij}=\bm v\cdot u_{ij}.
\end{equation}
A zero of a denominator $s_{ij}$ is cancelled by the factor $g(s_{ij})$ of the strip products in the numerator of $w_{ij}$, so the coefficients $w_{ij}/s_{ij}$ are polynomials in the $s_j$ divided by the two denominators $\mathcal D$. On arrays whose vectors are all safe, \eqref{sq:eq-scalar} and the weight estimate show that \eqref{sq:eq-raw} equals $\abs{I_n}^{-2}\sum_{i,j\in I_n}g_a(u_{ij})+O(n^{-188})$.

For two arrays with spatial centres within distance $B(R)/8$ of each other, we write the difference of their raw values using the product of their weights, which sum to one in each array:
\[
\operatorname{Re}\int\bm t\sum_{i,j}\sum_{i',j'}w_{ij}w'_{i'j'}\Bigl(\frac{\bm t\cdot u_{ij}}{s_{ij}}-\frac{\bm t\cdot u'_{i'j'}}{s'_{i'j'}}\Bigr)\dd\sigma(e).
\]
Between the two tagged vertices $(i,j)$ of the first array and $(i',j')$ of the second we use the following path: along the row $i$ of the first array, then along the column $j'$ of the second. The two strips cross in continuous space, because their half-lengths are $2B$ and $2B'$, at least $B(R)/2$, while the offsets of the central strips are at most $B/8$ and $B'/8$ and the centres are within $B(R)/8$. At the crossing we join the two nearest vertices of the two strips by a single step. All steps have length at most $Cb(R)$. The two arrays are regarded as separate lists of variables even when they coincide in space, and each list uses a vertex of the path at most once. Telescoping the fractions along this path with \eqref{sq:eq-scalar}, each resulting term is, apart from the vector $\bm t$ and a sign,
\begin{equation}\label{sq:eq-step}
\ii\,\bm v\cdot(u_{\mathfrak p}\times u_{\mathfrak q})\,F(s),\qquad F(s)=\frac{w_{ij}\,w'_{i'j'}}{s_{\mathfrak p}\,s_{\mathfrak q}},
\end{equation}
for a step between the vertices $\mathfrak p$ and $\mathfrak q$. Both divisors are cancelled by strip factors in the numerator, one for each vertex of the step: a vertex on the row $i$ of the first array by a factor of $\Xi^{\mathrm h}_i$, and a vertex on the column $j'$ of the second by a factor of $\Xi'^{\mathrm v}_{j'}$. Hence the identities extend through the zeros of the scalars, and the only remaining denominators are the four functions $\mathcal D$. We call $F$, and the coefficients $w_{ij}/s_{ij}$ of \eqref{sq:eq-raw}, the \emph{cancelled coefficients}.

\emph{Step 4: a common real direction.} For $\zeta=e^{2\ii\theta}$ put $d=a\cos\theta+e\sin\theta$, a real unit vector. Then
\[
\bm v+\zeta\overline{\bm v}=2e^{\ii\theta}d,\qquad s_j(\zeta)=2e^{\ii\theta}r_j-ce^{2\ii\theta},\qquad r_j=d\cdot u_j .
\]
For an admissible array, or a pair of admissible arrays, the function $\zeta\mapsto(\bm v+\zeta\overline{\bm v})F((s_j(\zeta))_j)$ is holomorphic on a neighbourhood of the closed unit disk, and its value at $\zeta=0$ is $\bm vF(s)$. The mean-value property over the circle, parametrized by $\theta\in[0,2\pi)$, gives for every cancelled coefficient $F$ of \eqref{sq:eq-step}
\[
\bm v\,F(s)=\int_0^{2\pi}2e^{\ii\theta}d\;F\bigl((2e^{\ii\theta}r_j-ce^{2\ii\theta})_j\bigr)\,\frac{\dd\theta}{2\pi},
\]
and for the cancelled coefficients $w_{ij}/s_{ij}$ of \eqref{sq:eq-raw} the same identity without the vector factors. Consequently $\ii\bm v\cdot(u_{\mathfrak p}\times u_{\mathfrak q})F(s)$ is the average over $\theta$ of $2\ii e^{\ii\theta}\,d\cdot(u_{\mathfrak p}\times u_{\mathfrak q})$ times a function of the real scalars $r_j$. It remains to represent these functions of the $r_j$ on the boundary circle by expressions defined on all records.

\emph{Step 5: Fourier extension with few exceptions.} We regard functions of $M$ real variables as $16$-periodic in each variable. For their Fourier coefficients $\widehat f(\nu)$, $\nu\in\Z^M$, put
\[
\norm f_W=\sum_\nu\abs{\widehat f(\nu)}\exp\Bigl(\epsilon\sum_{j=1}^M\abs{\nu_j}^{19/20}\Bigr),
\]
with a sufficiently small fixed $\epsilon>0$. This norm is submultiplicative, by subadditivity of $t\mapsto t^{19/20}$, and it is multiplicative for products of functions of disjoint sets of variables.

Let $\tilde r$ be a smooth $16$-periodic function with values in $[-2,2]$ that equals the identity on $[-\frac32,\frac32]$. This gives the \emph{unrestricted} choice $z_{\mathrm u}(r)=2e^{\ii\theta}\tilde r(r)-ce^{2\ii\theta}$, with $\abs{z_{\mathrm u}}\leq5$. There is a second, \emph{safe}, choice $z_{\mathrm s}(r)$, obtained from a smooth clamp of the same real argument, which agrees with $z_{\mathrm u}$ on a neighbourhood of the projections $d\cdot u$ of all safe vectors $u$ and takes values in $\mathcal G$ everywhere. Indeed, by Step~2 the map $r\mapsto2e^{\ii\theta}r-ce^{2\ii\theta}$ sends the projections of safe vectors into the convex set $\{\abs z\leq4,\ \operatorname{Re}z\geq c/2\}$, whose preimage is an interval; so the convex hull of the projections, an interval, is mapped there as well. Enlarge this interval by a fixed small amount so that its image stays in $\mathcal G$, clip the argument into the enlargement, and convolve in the real argument with a smaller even probability bump; then compose with $\tilde r$. Both choices satisfy Gevrey bounds of order $20/19$, $\abs{\partial_r^jz(r)}\leq C^{j+1}(j!)^{20/19}$, uniformly in $(e,\theta)$. For instance, build all bumps and clamps from the smooth step equal to $\exp(-1/x^{19})$ for $x>0$ and to zero otherwise; Cauchy's estimate on circles of radius proportional to $x$, followed by optimizing $x^{-j}\exp(-c'/x^{19})$, gives the derivative bounds, exactly as for the exponent $10$ in Section~\ref{subsec:6-charts}. Translations, fixed rescalings, products and compositions preserve such bounds, by the Leibniz and Fa\`a di Bruno formulas.

We claim that for some $\rho_1<1$ and every integer $h\geq0$,
\[
\norm{(1-z_{\mathrm s}/C_*)^h}_W\leq C\rho_1^h,\qquad \norm{(1-z_{\mathrm u}/C_*)^h}_W\leq C^{h+1}.
\]
For the first, take a fixed complex neighbourhood of $\mathcal G$ on which $\abs{1-z/C_*}\leq\rho_1<1$. By Cauchy's estimate, the derivative of order $p$ of $(1-z/C_*)^h$ on $\mathcal G$ is at most $C^pp!\,\rho_1^h$. In the Taylor composition with $z_{\mathrm s}$, a term of order $p$ is the $p$th derivative divided by $p!$ times a product of inner derivatives divided by their factorials, of orders $j_1+\dots+j_p=j$; the product of the factors $(j_i!)^{1/19}$ is at most $(j!)^{1/19}$, and there are at most $2^j$ ordered compositions. Hence the $j$th derivative of the composition is at most $C^{j+1}(j!)^{20/19}\rho_1^h$. Integrating by parts $j$ times in one variable and optimizing $j$ gives the Fourier bound $C\rho_1^h\exp(-c'\abs\nu^{19/20})$, and we take $\epsilon<c'/2$. The unrestricted estimate follows in the same way, with a larger base.

Now use the unrestricted choice on a prescribed set $\mathcal J$ of at most $k_n$ vertices and the safe choice at all other vertices. Then $\norm{g(z_{\mathrm s})-1}_W\leq C\rho_1^{d_n}$ and $\norm{g(z_{\mathrm u})}_W\leq\exp(Cd_n)$. The cancellation of a divisor replaces one factor $g(z)$ by
\[
\frac{g(z)}z=C_*^{-1}\sum_{h=0}^{d_n-1}(1-z/C_*)^h,
\]
whose norm is bounded at the safe choice and at most $\exp(Cd_n)$ at the unrestricted choice. After increasing $A_0$ and $C_1$ if necessary, all the strip estimates of Step~2 hold in the norm $W$. Indeed, a product over a strip without unrestricted vertices differs from one by at most $(1+C\rho_1^{d_n})^{4n+1}-1\leq n^{-200}$ in this norm, and for a strip with $h_i$ unrestricted vertices the norm of the product plus one is at most $\exp(Cd_nh_i)$. Consequently
\[
\norm{1-\mathcal D}_W\leq n^{-200(J_n-k_n)}\exp(Cd_nk_n)\leq\tfrac12,\qquad \norm{1/\mathcal D}_W\leq2,
\]
the latter by the geometric series. The products of the $N_i$ with the specified cancellations have norm at most $\exp(Ck_n\log n)$, because in each family a summand visits each strip at most once. Therefore every cancelled coefficient, after this substitution, has norm at most $\exp(Ck_n\log n)$; we denote it by $F_{\mathcal J}$. For a second array we use a separate prescribed set.

For one array we extend a cancelled coefficient by the finite sum
\begin{equation}\label{sq:eq-incl}
\sum_{\abs{\mathcal A}\leq k_n}\ \sum_{\mathcal J\subset\mathcal A}(-1)^{\abs{\mathcal A}-\abs{\mathcal J}}F_{\mathcal J},
\end{equation}
and for two arrays we apply this operation in both lists of variables. Suppose that at the given real arguments the unrestricted and safe choices differ only on a set $\mathcal E$ of at most $k_n$ vertices. Then $F_{\mathcal J}=F_{\mathcal J\cap\mathcal E}$, so the inner sum vanishes for every $\mathcal A$ containing a vertex outside $\mathcal E$, by pairwise cancellation; and the remaining sum $\sum_{\mathcal A\subset\mathcal E}\sum_{\mathcal J\subset\mathcal A}(-1)^{\abs{\mathcal A}-\abs{\mathcal J}}F_{\mathcal J}$ equals $F_{\mathcal E}$, the unrestricted answer, by inclusion and exclusion. In particular \eqref{sq:eq-incl} is exact on a neighbourhood of every admissible array: there the vectors in $K_a$ are safe with a margin, the exceptional set can be kept fixed, and the unrestricted answer is the function of Step~4, since $\tilde r(r)=r$ for the actual projections. The number of terms in \eqref{sq:eq-incl} is at most $\exp(Ck_n\log n)$, because one array has $(4n+1)^2$ variables. Since $k_n\leq C\Lone^{0.574}$ and $\log n\leq C\log\Lone$, the extended coefficients, for one or two arrays, have globally bounded Fourier norms
\begin{equation}\label{sq:eq-fourier}
\exp\bigl(C\Lone^{0.574}\log\Lone\bigr).
\end{equation}
This bound absorbs a polynomial number of further summands in $n$, and it is $o(H_R)$ even after multiplication by any fixed power of $\Lone$.

\emph{Step 6: definition of the primitive, and part (1).} Inserting \eqref{sq:eq-incl} in the mean-value representation of the cancelled coefficients of \eqref{sq:eq-raw}, and integrating over $\theta$ and $e$, gives a globally smooth extension of the intended raw value, which we call the extended value. For an additional cutoff take a smooth function $\kappa$ of one vector with $0\leq\kappa\leq1$, equal to one on a neighbourhood of $K_a$ and zero unless $\abs u\geq c_0/4$ and $\abs{u/\abs u-a}\leq2\delta$. Average $\kappa$ over the whole array, and apply to this mean a smooth function that vanishes up to $\frac12$ and equals one from $\frac34$ on; call the result $\chi$. Define $P^a_{B,b}$ as $\chi$ times the extended value plus $1-\chi$ times the central average $\abs{I_n}^{-2}\sum_{i,j\in I_n}g_a(u_{ij})$.

On a neighbourhood of an admissible array, $\chi=1$, since at most $K_R=o(n^2)$ vectors lie outside $K_a$. Suppose that all vectors have length at least $c_0/3$ and that their directions have diameter at most $\delta$. Wherever $\chi$ or its differential is nonzero, the mean of $\kappa$ is positive, so some vector has direction within $2\delta$ of $a$; hence all directions are within $3\delta$ of $a$ and all vectors are safe. There the extended value equals the raw value \eqref{sq:eq-raw}, with an empty exceptional set, and the all-safe estimate of Step~3 gives \eqref{sq:eq-central}, including its differential: the number of terms and of partial derivatives involved is a fixed power of $n$, well within the margin $n^{-188}$. Where $\chi$ vanishes identically nearby, \eqref{sq:eq-central} holds without error. For the global bounds, the extended value and its first differential are bounded by \eqref{sq:eq-fourier} times a power of $n$, with a changed constant for the differential, because the Fourier weight absorbs the first moment of the frequencies; the normalized averages $u_b$ have differential of norm one in the record; and $\int B\abs{\nabla\psi_B}\leq C$. The support and translation properties follow from the construction, the array reaching distance $2B+b$ from its centre and $\psi_B$ being supported within $B/256$. This proves part~(1).

\emph{Step 7: short pairs, and part (2).} For the difference of two averages, write
\[
G^a_{B,b}(x)-G^a_{B',b'}(x)=\iint\psi_B(z-x)\psi_{B'}(z'-x)\bigl(P^a_{B,b}(z)-P^a_{B',b'}(z')\bigr)\dd z\,\dd z' ,
\]
using independent shifts. For the spatial derivative use instead the densities $-B\partial_j\psi_B(z-x)$ and $\psi_B(z'-x)$, with the same parameters in both; the subtracted second raw value integrates to zero, since $\int\partial_j\psi_B=0$. Thus each comparison has weights of bounded total mass and raw centres displaced by at most $B(R)/8$. If all raw arrays used are admissible, then $\chi=1$ and $P^a$ is the extended value at all of them, so the integrand is the difference of two raw values. Apply \eqref{sq:eq-step} and the vector mean-value formula of Step~4 to this difference, with the coefficient extensions \eqref{sq:eq-incl}. There are polynomially many terms in $\Lone$ for each pair of raw centres: the pairs of tagged vertices, the steps of each path, and the components. Expand each extended coefficient in its Fourier series and truncate at $\sum_j\abs{\nu_j}\leq\Lone^{1.08}$. Since $\sum_j\abs{\nu_j}^{19/20}\geq(\sum_j\abs{\nu_j})^{19/20}$, the omitted weight, including one derivative, is at most
\[
\exp\bigl(C\Lone^{0.574}\log\Lone-c'\Lone^{1.08\cdot19/20}\bigr),
\]
which is $O(R^{-A})$ for every fixed $A$, because $1.08\cdot\frac{19}{20}=1.026>1$. The remaining frequencies give phases $\exp\bigl(\ii\frac{2\pi}{16}\sum_j\nu_j\,d\cdot u_j\bigr)$. Each $u_j$ is a convex average $\sum_xw_j(x)m_x$ of records with individual weights $O(b(R)^{-2})$, by the uniform Riemann-sum bound for the normalizing denominators. Hence the phase equals $\exp(\ii\sum_x\alpha_x\,d\cdot m_x)$ with $\alpha_x=\frac{2\pi}{16}\sum_j\nu_jw_j(x)$, and \eqref{sq:eq-alpha} follows from $\sum_xw_j(x)=1$ and $\sum_j\abs{\nu_j}\leq\Lone^{1.08}$. Expanding the two marked averages, $d\cdot(u_{\mathfrak p}\times u_{\mathfrak q})=\sum_{p,q}w_{\mathfrak p}(p)w_{\mathfrak q}(q)\,d\cdot(m_p\times m_q)$, with total weight one. Coincident marked sites give zero, and all other marked pairs satisfy $\abs{p-q}\leq Cb(R)$, because the step has length at most $Cb(R)$ and the averages have support radius $b\leq b(R)$. All sites lie within $3B(R)$ of $x$. Taking real parts of the complex coefficients, multiplied by the real components of $\bm t$, gives a superposition of real and imaginary parts of the functions \eqref{sq:eq-pair}, for each fixed $(e,\theta)$, and the coefficient mass is bounded, conditionally on $(e,\theta)$, by \eqref{sq:eq-fourier} times a power of $\Lone$, hence by $H_R$. The same bounds hold for the first differential. Every formula up to the Fourier truncation is exact on a neighbourhood of admissible arrays; so the symbol and its differential agree with the component and its differential up to $O(R^{-A})$ at such records, and admissibility for almost every raw centre suffices for the identity of the integrals. This proves part~(2).
\end{proof}

%% file: part3b_square.tex
\section{Planar grids and passage to arbitrary scales}\label{sq:sec-grids}

In this section and the next we carry the fixed-scale estimate of Theorem~\ref{sq:thm-seed} to all scales up to the size of the torus. The scheme is that of Section~\ref{sec:scales}: a multiscale induction on the probability that many disjoint squares of a common side fail a regularity condition, driven by a deterministic alternative (Lemma~\ref{sq:lem-alternative}, the analogue of Lemma~\ref{lem:alternative}) and a tail bound for signed angular tests (Lemma~\ref{sq:lem-tilt}, the analogue of Lemma~\ref{lem:angular}). Three features are specific to the plane. The paths of good cells are built from rows and columns that contain no bad cell, in place of the potentials of Lemma~\ref{lem:grids}. The angular coordinates of Lemma~\ref{sq:lem-angle} involve two length scales, $b(R)\asymp(\log R)^{0.98}$ for the separation of the spin pairs and $B(R)\asymp(\log R)^{1.68}$ for the counting of failures, and the failures at intermediate scales cannot be enumerated at an affordable cost; they are selected from the measurement itself, and the selection is paid for by a localization estimate in Section~\ref{sq:sec-tilt}. Finally the count exponent is less than one, so that the margins between the exponents below are small.

Throughout, $\Prob$ denotes the law of the product measurement of Section~\ref{sq:sec-seed} in the ground state $\psiU$ of the square torus $\Lam=(\Z/L\Z)^2$, with outcomes $m_x$, $\abs{m_x}=3/2$, and normalized lattice averages $u_t(y)=\sum_xw_{t,y}(x)m_x$, $y\in\R^2$. All constants are independent of the volume and of the coupling. We write $\dyadfloor v$ for the largest integral power of two not exceeding $v$, and put
\begin{equation}\label{sq:eqb-params}
\kappa=0.80,\quad \beta=0.81,\quad B(R)=\dyadfloor{(\log R)^{1.68}},\quad b(R)=\dyadfloor{(\log R)^{0.98}},\quad \tau_R=(\log R)^{-4}.
\end{equation}
In continuous space we use the unnormalized kernel $W_{t,y}(x)=t^{-2}\phi((x-y)/t)$, $x\in\R^2$, integrated against Lebesgue measure, while $u_t(y)$ uses the discrete normalization. All centres may be real, and we use periodic lifts throughout. For a square $Q$ of side $R$ we write $Q_j$ for the concentric square of half-side $jR$. A dyadic integer is an integral power of two, and sums over $s$ are over dyadic values unless stated otherwise.

\subsection{Grid paths in the plane}\label{sq:subsec-paths}

Let $R$ be dyadic and $Q$ a square of side $R$. We use a nested dyadic grid based at one corner of $Q$. A path of cells is \emph{edge-adjacent} if consecutive cells have the same side and share an edge. For a fixed constant $D$ and each dyadic $s$ with $B(R)/2\le s\le R/2$ let a collection of \emph{marked} (or bad) $s$-cells be given; the other cells are good. Put
\[
\ell_0=\dyadfloor{R/(\log R)^{1.7}},\qquad \ell_1=\dyadfloor{R/(\log R)^{30}},\qquad n_i=R/\ell_i\quad(i=0,1),\qquad P_0=(\log R)^{3.9}.
\]
Cells of side $\ell_0$ are called coarse and cells of side $\ell_1$ fine. Note that $(\log R)^{1.7}\le n_0<2(\log R)^{1.7}$ and $(\log R)^{30}\le n_1<2(\log R)^{30}$, so that $n_0^2\le 4(\log R)^{3.4}\le P_0$ for large $R$.

\begin{lemma}[Planar grid paths]\label{sq:lem-paths}
Suppose that at each dyadic scale $B(R)/2\le s\le R/2$ at most $D(R/s)^\beta$ marked $s$-cells lie in $Q_{200}$. For all sufficiently large $R$, depending on $D$, there are a set $\Xi$, which is a union of grid squares and is called the mask, and a fixed good coarse cell $Q_*$ with the following properties.
\begin{enumerate}[label=\textup{(\arabic*)}]
\item All but an $O_D(n_0^{-0.38})$ fraction of the coarse cells in $Q_{46}$ can be joined to $Q_*$ by an edge-adjacent path of $O(n_0^2)$ good coarse cells. Every fine cell meeting $Q_{45}\setminus\Xi$ can be joined to $Q_*$ by a path of
\[
O\bigl((n_0^2+P_0)\log\log R\bigr)=O(P_0\log\log R)
\]
good cells of sides between $\ell_1$ and $\ell_0$, in which successive cells either have a common side and share an edge, or are child and parent. All these paths stay in $Q_{200}$.
\item In $Q_{45}$ the mask covers every marked cell of side $R^{0.04}\le s\le\ell_1$. Its area divided by $R^2$ and its perimeter relative to $Q_{45}$ divided by $R$ are both $o(\tau_R)$. The union of the marked cells of sides $B(R)/2\le s<R^{0.04}$ in $Q_{45}$ has area $O_D(R^{0.8576})$.
\item For a fixed grid and parent, the number of possible masks is $\exp(o(R^\kappa))$, uniformly in the marks.
\end{enumerate}
The rates in \textup{(1)}--\textup{(3)} are uniform in the marked configuration for fixed $D$. The same conclusions hold for marks enlarged by any fixed number of layers of cells at each scale, with $D$ changed by a constant factor.
\end{lemma}

\begin{proof}
We work in $Q_{64}$, which is a union of whole cells of all the grids involved. The constants $C$ may depend on $D$ and on the number of additional layers, if any.

\medskip\noindent\emph{Step 1: clean rows and columns.}
On the coarse grid call a row or a column of $Q_{64}$ \emph{clean} if it contains no marked coarse cell. Since there are at most $Dn_0^\beta$ marked coarse cells in $Q_{200}$, at most $Dn_0^\beta$ rows and at most $Dn_0^\beta$ columns are not clean. Choose as $Q_*$ a cell at the intersection of a clean row and a clean column, by a fixed deterministic rule, for instance the one closest to the centre of $Q$ in a fixed order. Every cell of a clean row or column is good. Any clean row meets any clean column in a good cell, so all cells lying on clean rows or clean columns belong to one edge-connected component of good coarse cells, which contains $Q_*$. A coarse cell not in this union lies on a row and a column that are both not clean, so there are at most $D^2n_0^{2\beta}$ of them. Since $Q_{46}$ contains $(92n_0)^2$ coarse cells, the excluded fraction is at most $CD^2n_0^{2\beta-2}=CD^2n_0^{-0.38}$. Joining a cell of the component to $Q_*$ by a simple path inside the component, which has at most $(128n_0)^2$ cells, proves the first assertion of (1).

\medskip\noindent\emph{Step 2: a cost function on several scales.}
Form a finite graph whose vertices are the good cells in $Q_{64}$ at every dyadic scale between $\ell_1$ and $\ell_0$. Join a cell to its parent by an edge of cost zero. Join two cells of a common side sharing an edge by an edge of cost one, except on the coarse grid, where such edges have cost zero. Let $\mathsf D(v)$ be the minimum total cost of a path from $v$ to $Q_*$, with $\mathsf D(v)=+\infty$ if no path exists. For a threshold $P_0\le\vartheta\le2P_0$ consider the temporary mask consisting of the marked fine cells and of the good fine cells $v$ with $\mathsf D(v)>\vartheta$. Every other fine cell in $Q_{64}$ admits a simple path of cost at most $2P_0$ to $Q_*$. Such a path contains at most $(128n_0)^2$ steps between coarse cells, since it visits each coarse cell at most once, and at most $2P_0$ other steps between cells of a common side. Between two consecutive steps of these kinds, and before the first and after the last, the path moves only between children and parents; being simple, such a portion is a simple path in the tree of dyadic ancestors and descendants of one cell, of depth $\log_2(\ell_0/\ell_1)=O(\log\log R)$, and so has length $O(\log\log R)$. Hence the path has $O((n_0^2+P_0)\log\log R)$ cells, which is $O(P_0\log\log R)$ since $n_0^2\le P_0$. This is the path bound in (1), once we have shown that the final mask contains the temporary mask in $Q_{45}$.

\medskip\noindent\emph{Step 3: the perimeter of the temporary mask.}
To each good fine cell $v$ assign the highest good ancestor $\hat v$ that is reached from $v$ by successive parent edges through good cells. Then $\hat v$ is either coarse or an immediate child of a marked cell, and $\mathsf D(v)=\mathsf D(\hat v)$, since parent edges have cost zero. Consider an edge of the fine grid separating two good fine cells $v,v'$ with $\mathsf D(v)\ne\mathsf D(v')$. They are joined by an edge of cost one, so both distances are finite, or both infinite, and in the first case they differ by at most one. The assigned cells $\hat v,\hat v'$ do not coincide, because their distances differ. If they are disjoint, the separating edge lies on the boundary of both. If they are nested, say $\hat v\subsetneq\hat v'$, then $v'\notin\hat v$: otherwise $\hat v$ would be an ancestor of $v'$ through good cells strictly below $\hat v'$, and its parent would be good, so $\hat v$ would not be the highest good ancestor of $v$. Hence the separating edge lies on the boundary of the smaller cell $\hat v$. Finally $\hat v$ and $\hat v'$ are not both coarse, for two coarse cells containing adjacent fine cells are equal or share an edge, and would then have equal distances. In all cases the separating edge lies on the boundary of an assigned cell which is an immediate child of a marked cell of side between $2\ell_1$ and $\ell_0$. The total length of such boundaries is at most
\[
C\sum_{\ell_1<s\le\ell_0}s\cdot D\Bigl(\frac Rs\Bigr)^\beta\le CDR\,n_0^{-(1-\beta)}=CDR\,n_0^{-0.19},
\]
the geometric sum being dominated by its term at $s=\ell_0$.

For an individual edge separating two good fine cells, the set of thresholds $\vartheta$ at which it separates the temporary mask from its complement is contained in the interval between the two distances, of length at most one. Integrating the number of separating edges over $\vartheta\in[P_0,2P_0]$ and dividing by $P_0$, we may choose a threshold, by a deterministic rule among the finitely many distinct temporary masks, for which the total length of these edges is at most $CDRn_0^{-0.19}/P_0$. The remaining boundary of the temporary mask lies on the boundary of marked fine cells, of total length at most $4\ell_1\cdot Dn_1^\beta=4DRn_1^{\beta-1}$. Hence the perimeter of the temporary mask relative to $Q_{64}$, divided by $R$, is at most
\begin{equation}\label{sq:eq-perimeter}
CD\bigl(P_0^{-1}n_0^{-0.19}+n_1^{-0.19}\bigr)=o(\tau_R),
\end{equation}
because $3.9+1.7\cdot0.19=4.223>4$ and $30\cdot0.19=5.7>4$.

\medskip\noindent\emph{Step 4: the mask and its area.}
Add to the temporary mask all marked cells in $Q_{64}$ at the dyadic scales $R^{0.04}\le s\le\ell_1$. Their perimeter divided by $R$ is at most $CD\sum_{s\le\ell_1}(s/R)^{1-\beta}=O_D(n_1^{-0.19})$. Call the resulting set $\Xi_0$; it is a union of squares of the grid of side $R^{0.04}$, more precisely of side $\dyadfloor{R^{0.04}}$ or larger, and its relative perimeter divided by $R$ is $o(\tau_R)$.

To bound its area, observe that a fine cell lying in a coarse cell of a clean row or column, and contained in no marked cell of side $R^{0.04}\le s\le\ell_0$, is not masked: all its ancestors up to the coarse scale are good, so it reaches the component of Step~1 through parent edges of cost zero, and then $Q_*$ at cost zero. Hence the area fraction of $\Xi_0$ in $Q_{64}$ is at most
\[
C\Bigl(n_0^{-0.38}+\sum_{s\le\ell_0}\Bigl(\frac sR\Bigr)^{2-\beta}\Bigr)=o(1),
\]
and in particular at most one half for large $R$. We now use the following elementary observation. Let $E$ be a union of squares of a grid of side $h$ in $Q_{64}$, with area at most half that of $Q_{64}$, and let $p$ be its perimeter relative to $Q_{64}$. If $p<64R$, then no row of the grid is entirely contained in $E$. Indeed, a full row meets every column; each column not contained in $E$ then has a horizontal boundary edge of $E$ of length $h$ inside it, and at least half of the $128R/h$ columns are not full, since otherwise the area of $E$ would exceed one half. This gives $p\ge64R$. Similarly no column is full. Consequently every column that meets $E$ contains a horizontal boundary edge of $E$, so the sum of the widths of the columns meeting $E$ is at most $p$, and likewise the sum of the heights of the rows meeting $E$ is at most $p$. Since $E$ is contained in the union of the cells at which these rows and columns intersect, its area is at most $p^2$. Applied to $\Xi_0$ on the grid of side $\dyadfloor{R^{0.04}}$, this shows that the area of $\Xi_0$ divided by $R^2$ is at most $(o(\tau_R))^2=o(\tau_R)$.

The marked cells of sides $B(R)/2\le s<R^{0.04}$ have total area, divided by $R^2$, at most
\[
CD\sum_{s<R^{0.04}}\Bigl(\frac sR\Bigr)^{2-\beta}\le C'DR^{-0.96\cdot1.19}=C'DR^{-1.1424},
\]
which gives the area bound $O_D(R^{0.8576})$ in (2).

All these bounds remain true after restriction to $Q_{45}$, with perimeter taken relative to $Q_{45}$. Later we thicken the mask by $10B(R)$ inside $Q_{45}$. This is harmless: every boundary edge of $\Xi_0$ has length at least $\dyadfloor{R^{0.04}}$, which is much larger than $B(R)$, so the thickening is contained in the union of strips of width $20B(R)$ along the boundary edges together with squares of side $20B(R)$ at their ends. It therefore adds area at most $CB(R)$ times the perimeter, which is $o(\tau_R)R^2$, and multiplies the perimeter by at most a bounded factor. We let $\Xi$ be $\Xi_0$, or its thickening when it is required. By construction $\Xi$ contains the temporary mask in $Q_{45}$ and covers the marked cells of side $R^{0.04}\le s\le\ell_1$ there, which completes (1) and (2).

\medskip\noindent\emph{Step 5: counting.}
The fixed cell and the threshold are chosen by deterministic rules. The mask is then a function of the marks at the scales $s\ge R^{0.04}$ alone. At each such scale there are $O((R/s)^2)$ possible positions in $Q_{200}$ and at most $D(R/s)^\beta$ marks. A choice of at most $m$ positions among $m'$ can be encoded by an $m$-tuple of positions padded with a dummy symbol, so there are at most $(1+m')^m$ choices. Hence the logarithm of the number of possible masks is at most
\[
CD\log(2R)\sum_{R^{0.04}\le s\le\ell_0}\Bigl(\frac Rs\Bigr)^\beta\le C'DR^{0.96\cdot0.81}\log(2R)=C'DR^{0.7776}\log(2R)=o(R^\kappa).
\]
For periodic lifts the same bound holds, since repeated cells can only reduce the number of choices. This proves (3).

For marks enlarged by a fixed number of layers, the enlarged cells at each scale are unions of a bounded number of cells of that scale, so the hypothesis holds with $D$ replaced by a constant multiple, and the argument is unchanged.
\end{proof}

When $\ell_1$ is a seed scale in the sense of Section~\ref{sq:subsec-conditions} below, we use paths on the fine grid alone.

\begin{lemma}[Single seed grid]\label{sq:lem-single}
Under the hypotheses of Lemma~\ref{sq:lem-paths} there is also a mask satisfying the area, perimeter, covering and counting conclusions of that lemma, for which the fixed cell $Q_*$ and all connecting paths lie on the $\ell_1$-grid alone. The paths are edge-adjacent, consist of good cells and have length $O(n_1^2)$. The cell $Q_*$ is reachable by such paths from every fine cell meeting $Q_{45}$ outside the mask, and from all but an $O_D(n_1^{-0.38})$ fraction of the $\ell_1$-cells in $Q_{46}$. In particular, if the $\ell_1$-cells satisfy the seed condition of Section~\ref{sq:subsec-conditions} with $K=120$, the total oscillation of $u$ along one such path is $O(n_1^2(\log\ell_1)^{-120})=O((\log R)^{-60})$.
\end{lemma}

\begin{proof}
Apply the clean row and column argument of Step~1 above to the $\ell_1$-grid in $Q_{64}$. Let $\mathcal C$ be the edge-connected component of good $\ell_1$-cells containing all the clean rows and columns, and fix a cell $Q_*$ of $\mathcal C$ by a deterministic rule. Every cell of $\mathcal C$ is joined to $Q_*$ by a simple path in $\mathcal C$, of length at most $(128n_1)^2$. The complement of $\mathcal C$ in $Q_{64}$ consists of cells lying on rows and columns that are both not clean, so its area fraction is at most $CD^2n_1^{2\beta-2}=CD^2n_1^{-0.38}$. Each edge separating a cell of $\mathcal C$ from a cell of the complement abuts a marked $\ell_1$-cell, since a good cell adjacent to $\mathcal C$ belongs to $\mathcal C$. Thus the perimeter of the complement relative to $Q_{64}$ is at most $4\ell_1Dn_1^\beta$, and divided by $R$ it is at most $CDn_1^{\beta-1}$. Both bounds are $o(\tau_R)$, since $30\cdot0.38>4$ and $30\cdot0.19>4$. Let the mask be the union of this complement and of all marked cells at the scales $R^{0.04}\le s<\ell_1$. The perimeter, area and counting estimates for the added cells, and the optional thickening, are exactly as in Steps~4 and~5 of the previous proof.

For the oscillation, consecutive cells of a path have common parameters: the parameter sets $D_z$ of two adjacent cells of side $\ell_1$ intersect. Along a path of $O(n_1^2)$ cells the oscillation of $u$ therefore adds up to at most $O(n_1^2(\log\ell_1)^{-120})$, and since $n_1\le2(\log R)^{30}$ and $\log\ell_1\ge\frac12\log R$, this is $O((\log R)^{-60})$.
\end{proof}

\subsection{Conditions at each scale}\label{sq:subsec-conditions}

We recall the charts of Section~\ref{sq:sec-angular}. Fix $c_0$ by \eqref{sq:eq-margins}, and let $\delta=c_0/2000$. For a unit vector $a$ the chart $g_a(u)=(u-(a\cdot u)a)/(\abs u+a\cdot u)$ takes values in the plane $a^\perp$; we identify $a^\perp$ with $\R^2$ by a positively oriented orthonormal frame, chosen by rotation from one fixed frame. For a unit vector $n$ we have $g_a(n)=n_\perp/(1+a\cdot n)$, which is one half of the stereographic projection from the pole $-a$. Thus the charts are conformal and identically scaled, with scale factor $(1+a\cdot n)^{-1}$ at the direction $n$. Let $\Lambda_0$ be a Lipschitz bound for the inverse of $n\mapsto g_a(n)$ on the image of the cap $\{\abs{n-a}\le1/2\}$; it does not depend on $a$. Distances between vectors are Euclidean.

Choose $0<\eta<\delta/100$, as specified below, and a finite net $\mathcal N_\eta$ of unit vectors of mesh $\eta/20$ in chordal distance. For $a\in\mathcal N_\eta$ and dyadic $B,b$ in the ranges of Lemma~\ref{sq:lem-angle} let $G^a_{B,b}$ be the averaged primitive of that lemma, and let $\widetilde G^a_{B,b}$ be $G^a_{B,b}$ composed with a smooth bounded componentwise map equal to the identity on a ball containing the range of the all-good expression \eqref{sq:eq-central}, including all its convex combinations. We call $\widetilde G$ the clipped primitive. Define
\[
V^a_{B,b}(t,y)=\int_{\R^2}W_{t,y}(x)\,\widetilde G^a_{B,b}(x)\,\dd x\in\R^2,\qquad V^a_s=V^a_{B(s),b(s)} .
\]
A single subscript $s$ thus specifies the pair $(B(s),b(s))$ independently of the arguments. For a cell of side $s$ with centre $z$ put
\[
I_s(z)=\{(t,y):\ s/2\le t\le s,\ \abs{y-z}_\infty\le20s\},\qquad n_t(y)=u_t(y)/\abs{u_t(y)} .
\]

\emph{Seed condition.} A cell of side $s$ with centre $z$ satisfies the seed condition if it is good in the sense of Theorem~\ref{sq:thm-seed} with $K=120$: on $D_z=\{(t,y):\ s/4\le t\le s,\ \abs{y-z}_\infty\le30s\}$,
\[
\inf_{D_z}\abs{u_t(y)}\ge c_0,\qquad \sup_{(t,y),(t',y')\in D_z}\abs{u_t(y)-u_{t'}(y')}\le(\log s)^{-120}.
\]
Note that $I_s(z)\subset D_z$.

\emph{Regular condition of index $j\ge0$.} Fix $\theta$ with $1-c_0/3<\theta<1$, and put
\[
\sigma_j=\sigma_0\theta^j,\qquad m_{-1}=c_0,\qquad m_j=c_0-C_2\sum_{i=0}^j\sigma_i^2\quad(j\ge0).
\]
Choose $C_1>10\Lambda_0$. The constants are fixed in the order: $\theta$, then $\eta$ sufficiently small, then $C_2$ sufficiently large, then $\sigma_0$ sufficiently small; in particular $m_j\ge0.9c_0$ for all $j$ and $C_1\sigma_0<\eta/100$. The precise requirements are collected at the end of the proof of Lemma~\ref{sq:lem-alternative}. A cell of side $s$ with centre $z$ satisfies the regular condition of index $j$ if $\abs{u_t(y)}\ge m_j$ on $I_s(z)$, the set of directions $\{n_t(y):(t,y)\in I_s(z)\}$ has diameter at most $C_1\sigma_j$, and for every net point $a\in\mathcal N_\eta$ within distance $\eta$ of at least one of these directions,
\begin{align}
\sup_{I_s(z)}\bigl\lvert g_a(u_t(y))-V^a_s(t,y)\bigr\rvert&\le\sigma_j,\label{sq:eq-conv}\\
\diam_{I_s(z)}V^a_s&\le\tau_s,\label{sq:eq-diam}\\
\sup_{I_s(z)}\bigl\lvert V^a_s(t,y)-V^a_{B',b'}(t,y)\bigr\rvert&\le\tau_s\qquad\bigl(B'\in\{B(s),B(s)/2\},\ b'\in\{b(s),b(s)/2\}\bigr).\label{sq:eq-width}
\end{align}
In \eqref{sq:eq-width} all four pairs are used. We say that such charts are \emph{required} at the cell.

\emph{Buffered conditions and scores.} The buffered version of a condition is obtained by relaxing each bound by the additive amount $(\log s)^{-8}$ for regular cells, or $(\log s)^{-120}$ for seed cells, and by requiring the chart tests only for net points within $\eta/2$ of a direction (rather than $\eta$). A buffered condition is implied by the condition itself. To each cell and condition we attach a score in $[0,1]$ which vanishes when the condition holds and equals one when the buffered condition fails. It is formed by applying linear ramps across the relaxation intervals to each defining inequality and taking the maximum of these violations; for a chart implication each violation is multiplied by a ramp in the minimum distance from the directions to the chart centre, equal to one up to $\eta/2$ and to zero beyond $\eta$. In normalizing directions we truncate the length below $c_0/3$, since a failure of the length bound is detected separately. A score depends only on the record within distance $O(s)$ of the cell. Its one-site oscillation, that is, the largest change caused by changing the outcome at a single site, is at most $s^{-2+o(1)}$. Indeed, a change at one site moves each $u_t(y)$ with $t\ge s/4$ by $O(s^{-2})$; by part~1 of Lemma~\ref{sq:lem-angle} it moves the primitive at a point by at most $H_s=\exp((\log s)^{0.61})$ times the change of the averages in a region of polylogarithmic area, so that each $V^a_{B',b'}$ moves by $s^{-2+o(1)}$; the clipping and the truncation are Lipschitz; and the reciprocals of the ramp widths are at most $(\log s)^{120}$. This applies equally to seed scores, including seed cells at scales above $R^{0.94}$ in a parent of side $R$; such scales occur in the steps of index zero with $R$ only slightly larger than the square root of the initial scale (Section~\ref{sq:subsec-init}), and their scores have the same one-site oscillation $s^{-2+o(1)}$.

\emph{Scale assignments.} In a step to a regular parent of side $R$ we use all dyadic subscales $b(R)/8\le s\le R/2$, assigned in one of the following two ways.
\begin{enumerate}[label=\textup{(\roman*)}]
\item The parent has index zero. The subscales up to a cutoff of at least $2B(R)$ carry the seed condition, and all higher subscales the regular condition of index zero.
\item The parent has index $j\ge1$. All subscales carry regular conditions, with indices in $\{j-1,j\}$, nondecreasing in $s$, and equal to $j-1$ at $s=b(R)/8$.
\end{enumerate}
The assignments will obey
\begin{equation}\label{sq:eq-sigma}
(\log b(R))^{-1}+(\log R)^{-0.05}=o(\sigma_j^2),
\end{equation}
and all errors below are uniform as the smallest parent side tends to infinity.

\subsection{Counting failed cells before and after a tilt}\label{sq:subsec-count}

Fix $k\ge1$ disjoint dyadic squares of common side $R\le L$ on the torus, called parents. We work in their lifts, with a nested grid based at a corner of each parent, and write $Q_j$ for the square of half-side $jR$ about the centre of the corresponding parent. All occurrences in the lifts are counted separately. Write $L_1=\log R$, $b=b(R)$ and $B=B(R)$. At each dyadic $s$ with $b/8\le s\le R/2$ consider the $s$-cells with centres in $Q_{200}$, and let a failure event be given for each. A unit grid cell in $Q_{45}$ is \emph{poor} if in its parent lift some failed cell of side $b/8\le s\le B$ has its centre at maximum distance at most $100B$ from the centre of the unit cell. It is \emph{exceptional} if at some one of these scales the number of such failed cells exceeds $C_4L_1/s^\kappa$; this threshold is used without rounding.

\begin{lemma}\label{sq:lem-count}
Suppose that at each of the indicated scales, and for every specified family of $m$ cells that are pairwise disjoint after projection to the torus,
\begin{equation}\label{sq:eq-hyp}
\Prob(\text{all these cells fail})\le e^{-ms^\kappa}\qquad\text{whenever }m\ge k(R/s)^\kappa .
\end{equation}
For absolute constants $D_0$ and $C_4$ sufficiently large the following hold uniformly for large $R$. Write $N_s$ for the total number of failed $s$-cells.
\begin{enumerate}[label=\textup{(\arabic*)}]
\item Simultaneously for all $B/2\le s\le R/2$ one has $N_s\le D_0k(R/s)^\kappa$.
\item There are at most $kR^2\exp(-L_1^{0.70})$ poor unit cells and at most $kR^{0.90}$ exceptional unit cells.
\end{enumerate}
The probability that \textup{(1)} or \textup{(2)} fails is at most $\exp(-3kR^\kappa)$. Moreover, under any probability law with density at most $\exp(kR^{0.8002+o(1)})$ relative to $\Prob$, the following hold: the expected value of $N_s$ is at most $Ck(R/s)^{0.81}$ for $B/2\le s\le R^{0.94}$; the expected number of exceptional unit cells is at most $CkR^{0.90}$; and in any fixed family of at most $C_*kR^i$ unit cells, $i\in\{1,2\}$, the expected number of poor cells is at most $CkR^i\exp(-L_1^{0.70})$, with $C$ depending on $C_*$. These statements allow bounded multiplicities, and the $o(1)$ in the density bound is required to have a uniform rate. All conclusions remain valid if \eqref{sq:eq-hyp} is assumed only when $m\ge5k(R/s)^\kappa$.
\end{lemma}

\begin{proof}
\emph{Packing.} There are at most $Ck(R/s)^2$ candidate $s$-cells. At fixed $s$ their intersection graph on the torus, including contacts of closures, has bounded degree. Indeed, disjoint parent squares have only boundedly many centres in any fixed enlargement measured in units of $R$; counting their lifts preserves this since $L\ge R$; and within each lifted grid only boundedly many $s$-squares meet a given $s$-square. Consequently from $n$ distinct occurrences one can extract at least $n/C_3$ pairwise disjoint cells, by a greedy choice, with an absolute constant $C_3$. The same packing argument shows that at most $C(1+v)^2$ unit occurrences lie within distance $v$ of any given one on the torus, for $1\le v\le R$.

\emph{Large scales.} Let $s\ge B/2$ and $\kappa'\in\{\kappa,0.81\}$. If $N_s>D_0k(R/s)^{\kappa'}$ with $D_0\ge12C_3$, there are at least $m=\lceil10k(R/s)^{\kappa'}\rceil$ disjoint failed cells; note $m\ge5k(R/s)^\kappa$. With $M=\lceil Ck(R/s)^2\rceil$ candidates, a union bound and \eqref{sq:eq-hyp} give
\[
\Prob\bigl(N_s>D_0k(R/s)^{\kappa'}\bigr)\le\binom Mme^{-ms^\kappa}\le\exp(-0.9ms^\kappa).
\]
In fact $\log\binom Mm\le m\log(eM/m)$ for $M\ge m$, and here $M/m\le CR^2$, so the cost per chosen cell is $O(L_1)$, which is $o(s^\kappa)$ because $s^\kappa\ge cL_1^{1.68\cdot0.8}=cL_1^{1.344}$. If there are fewer than $m$ candidates, the event is empty. For $\kappa'=\kappa$ the exponent is at least $9kR^\kappa$, and summation over the $O(\log R)$ dyadic scales leaves at most $e^{-8kR^\kappa}$ for large $R$. For $\kappa'=0.81$ and $s\le R^{0.94}$ the exponent is at least
\[
0.9\cdot10k(R/s)^{0.81}s^{0.80}=9kR^{0.81}s^{-0.01}\ge9kR^{0.81-0.0094}=9kR^{0.8006}.
\]
This dominates the logarithm $kR^{0.8002+o(1)}$ of the density bound. Multiplying the remaining tail probability by the deterministic bound $Ck(R/s)^2$ on $N_s$ proves the assertion on the expectation of $N_s$ under the changed law.

\emph{Small scales.} For $b/8\le s\le B$ there are $O(\log L_1)$ dyadic widths, and any one neighbourhood of radius $100B$ contains only polynomially many candidates in $L_1$. Throughout this range
\begin{equation}\label{sq:eq-sd}
s^\kappa\ge(b/8)^\kappa\ge cL_1^{0.98\cdot0.8}=cL_1^{0.784}.
\end{equation}

\emph{Poor cells.} Fix a family of at most $C_*kR^i$ unit cells. If more than $kR^i\exp(-L_1^{0.70})$ of them are poor, one scale accounts for at least this number divided by $C\log L_1$. Each failed cell can make at most $CB^2$ unit occurrences poor, by packing. Using also the extraction factor $C_3$, for a sufficiently large fixed $A$ there are at least
\[
m=\bigl\lceil kR^i\exp(-L_1^{0.70})L_1^{-A}\bigr\rceil
\]
disjoint failed cells at that scale, all from a prescribed list of at most $CkR^iL_1^A$ candidates, namely the cells near the given family. Since $i\ge1>\kappa$, we have $m\ge5k(R/s)^\kappa$, and indeed $m/(k(R/s)^\kappa)\to\infty$. The binomial bound costs at most $L_1^{0.70}+O(\log L_1)$ per chosen cell, which is $o(s^\kappa)$ by \eqref{sq:eq-sd}. After summing over the scales the tail is at most $\exp(-kR^{0.95})$ for large $R$. Taking the full family of all $O(kR^2)$ unit cells proves the poor-cell assertion in (2). Under a changed law, the density bound and the deterministic family size $C_*kR^i$ give the assertion on the expectation, since $kR^{0.8002+o(1)}-kR^{0.95}\to-\infty$ uniformly.

\emph{Exceptional cells.} Suppose there are more than $kR^{0.90}$ exceptional units. At one fixed scale $s$ there are then at least $kR^{0.90}/(C\log L_1)$ of them. Greedy extraction, discarding at most $CB^2$ units at each choice, gives
\[
j=\bigl\lceil kR^{0.90}L_1^{-A}\bigr\rceil
\]
such units at mutual torus distances greater than $300B$, after increasing $A$ if necessary. Each selected unit supplies $m_s=\lfloor C_4L_1/s^\kappa\rfloor+1$ distinct failed cells of side $s$ with centres within $100B$ of it. The lists for different selected units are disjoint, including across lifts. For a prescribed choice of the $j$ units and of all their lists, extract by a fixed rule at least $jm_s/C_3$ pairwise disjoint cells. Since $j\ge kR^{0.90-o(1)}$ and $(R/s)^\kappa\le R^{0.80}$, this number is at least $5k(R/s)^\kappa$ for large $R$, so by \eqref{sq:eq-hyp} the probability that all the specified failures occur is at most $\exp(-jm_ss^\kappa/C_3)$. Choosing the units among $CkR^2$ possibilities costs at most $2jL_1$ in the logarithm, by the same binomial bound. Choosing all lists costs $O(jm_s\log L_1)$, since each local candidate set is polynomial in $L_1$; this is $o(jm_ss^\kappa)$ by \eqref{sq:eq-sd}. The first cost is at most $jm_ss^\kappa/(4C_3)$ once $C_4\ge8C_3$, because $m_ss^\kappa>C_4L_1$. Including the choice of the scale, the union bound is therefore at most $\exp(-kR^{0.85})$ for large $R$. Multiplication by the density bound still leaves a negligible tail, even after weighting by the total number $O(kR^2)$ of units, which proves the assertion on the expected number of exceptional units.

The three tails add up to at most $\exp(-3kR^\kappa)$. Every application of \eqref{sq:eq-hyp} above involved at least $5k(R/s)^\kappa$ cells, which proves the last assertion.
\end{proof}

We record the consequence for the arrays of Lemma~\ref{sq:lem-angle}. Let a unit cell be not exceptional. If at some scale $b/8\le s\le B$ there is at least one failed cell with centre within $100B$ of it, then $1\le C_4L_1/s^\kappa$, that is, $s\le(C_4L_1)^{1/\kappa}$. In a raw array of spacing at least $b/4$, any one such failed cell, together with a fixed enlargement, covers at most $C(1+s/b)^2$ array points. Hence the total number of array points covered by these failures is at most
\begin{equation}\label{sq:eq-unusable}
C\sum_{b/8\le s\le(C_4L_1)^{1/\kappa}}\frac{L_1}{s^\kappa}\Bigl(1+\frac sb\Bigr)^2\le C'\Bigl(\frac{L_1}{b^\kappa}+\frac{L_1^{2/\kappa}}{b^2}\Bigr)=O(L_1^{0.54})=o(L_1^{0.57}),
\end{equation}
since $L_1/b^\kappa=O(L_1^{0.216})$ and $L_1^{2.5}/b^2=O(L_1^{0.54})$. The estimate applies whenever all the relevant failure centres lie in the specified neighbourhood of radius $100B$.

\subsection{The deterministic implication}\label{sq:subsec-alternative}

In this subsection we prove the planar analogue of Lemma~\ref{lem:alternative}. We use the admissibility threshold $K_R=\lfloor L_1^{0.57}\rfloor$ and the compact sets $K_a$ of Section~\ref{sq:sec-angular}.

\begin{lemma}\label{sq:lem-alternative}
Consider a parent of side $R$ with subscale conditions assigned as in Section~\ref{sq:subsec-conditions}, satisfying \eqref{sq:eq-sigma} with a rate uniform in the index. Put $B=B(R)$ and $b=b(R)$. Suppose that at each dyadic $B/2\le s\le R/2$ at most $D(R/s)^\beta$ cells with centres in $Q_{200}$ fail their conditions, and that the numbers of poor and of exceptional unit cells, in the sense of Section~\ref{sq:subsec-count}, are at most $16R^2\exp(-(\log R)^{0.70})$ and $16R^{0.90}$ respectively. If $R$ is sufficiently large, then either the parent satisfies the regular condition of its index, or for one chart required at the parent, or for the chart $g_{a_*}$ defined in the proof, one signed scalar component of a difference in \eqref{sq:eq-diam} or \eqref{sq:eq-width} at the parent is at least $\tau_R/3$. In the second case the chart centre, a coarse prescription and a mask can be chosen so that the following hold.
\begin{enumerate}[label=\textup{(\roman*)}]
\item The prescription consists of the list of failed cells at the scales $R^{0.94}\le s\le R/2$, the requirement that all other cells at these scales succeed, and the requirement that $a_*$ lie within $\eta/20$ of the direction $n_*$ defined in the proof. The mask is a function of the list and has area $o(\tau_R)R^2$ and perimeter $o(\tau_R)R$ in $Q_{40}$.
\item For every record satisfying the buffered prescription, remove from $Q_{40}$ the mask, the cells at scales $R^{0.04}\le s<R^{0.94}$ failing the buffered condition together with one neighbouring layer, the unit cells within $10B$ of a failed cell of side $B/2\le s<R^{0.04}$, and the exceptional unit cells. In every remaining unit cell, including its boundary, all arrays used for the parent are admissible for every chart centre within $3\eta$ of $a_*$; if the unit cell is moreover not poor, the hypotheses of the all-good expression \eqref{sq:eq-central} hold for all these arrays. Further cells may be removed without affecting this conclusion.
\end{enumerate}
\end{lemma}

The conclusion in (ii) uses only buffered successes, and the counts of failures entering it are computed from the current record at the small scales. In Lemma~\ref{sq:lem-tilt} it is applied to records drawn from a changed law.

\begin{proof}
\emph{The initial mask and the fixed cell.}
Prescribe the list of failed cells at the scales $s\ge R^{0.94}$, and require success at each unlisted cell at these scales. Apply Lemma~\ref{sq:lem-paths} with only the listed cells marked, or Lemma~\ref{sq:lem-single} instead if $\ell_1$ is a seed scale. For large $R$ we have $\ell_1>R^{0.94}$, so all cells used in these lemmas lie at prescribed scales. Thicken the resulting mask by $10B$ within $Q_{45}$, rounding to unit cells; in $Q_{40}$ this maintains the area and perimeter bounds, as shown at the end of Step~4 of the proof of Lemma~\ref{sq:lem-paths}. This is the mask of (i). Let $Q_*$ be the fixed good cell on the chosen grid, $s_*$ its side, $z_*$ its centre, $n_*=n_{s_*}(z_*)$, and let $a_*\in\mathcal N_\eta$ be a net point at distance at most $\eta/20$ from $n_*$, chosen by a fixed rule. We include this distance condition in the prescription; its buffered version allows distance $\eta/10$, and its score has the required one-site oscillation at side $s_*$ by the length cutoff and the kernel bound. The entire prescription concerns only the scales $s\ge R^{0.94}$.

\medskip\noindent\emph{Chains.}
The argument of this paragraph and the next applies to every record satisfying the buffered coarse prescriptions, with all successes at lower scales replaced by buffered successes. In addition to the mask, remove the cells at the scales $R^{0.04}\le s<R^{0.94}$ that fail the buffered form of their condition, together with one neighbouring layer of cells. For the moment also disregard the unit cells within distance $10B$ of a failed cell of side $B/2\le s<R^{0.04}$; each such failure costs at most $C(s+B)^2\le Cs^2$ unit cells. Take a remaining unit cell in $Q_{40}$, a point $x$ in its closure, and a point $p$ within distance $4B$ of $x$. We claim that the dyadic cell containing $p$ is good at each scale from $B$ through $\ell_1$. At the scales $R^{0.94}\le s\le\ell_1$ this holds because the thickened mask covers the listed cells and the unlisted cells succeed. At the scales $R^{0.04}\le s<R^{0.94}$ the cell containing $p$ is the cell containing $x$ or a neighbour of it, since $4B<s$, and these were not removed. At the scales $B/2\le s<R^{0.04}$ a failed cell containing $p$ would lie within $4B$ of $x$, which was excluded. By Lemma~\ref{sq:lem-paths}(1), or Lemma~\ref{sq:lem-single}, the fine cell containing $p$ is joined to $Q_*$ by a path of good cells. Boundary points are assigned to cells by using half-open cells. If moreover no failed cell of side $b/8\le s<B$ contains $p$, we obtain a chain from side $b/8$ to $Q_*$: the cells containing $p$ at the dyadic scales from $b/8$ to $\ell_1$, followed by the path from the fine cell to $Q_*$. We call it a complete chain at $p$. A chain may also be started at any of its intermediate scales.

\medskip\noindent\emph{Coordinates along a chain.}
At a seed cell of side $s$ we use $g_{a_*}(u_t(y))$, $(t,y)\in I_s$, as the cell coordinate, and at a regular cell $V^{a_*}_s(t,y)$. Adjacent cells on a common grid have intersecting parameter sets and the same coordinate function on the intersection. A parent and a child of sides $2s$ and $s$ have common parameters at width $t=s$. If both are regular, their coordinates there differ by at most $2\tau_{2s}$: each of $B(\cdot),b(\cdot)$ changes by a factor one or two from $s$ to $2s$, so the pair at $s$ is one of the four pairs in \eqref{sq:eq-width} at $2s$, and the buffer adds $(\log 2s)^{-8}\le\tau_{2s}$. At a transition from a seed child to a regular parent the cost is $\sigma_0+O((\log2s)^{-8})$, by the buffered \eqref{sq:eq-conv} at the parent. There is at most one such transition on a chain. Indeed, the portion of the chain beyond the fine cell lies entirely among seeds, in which case Lemma~\ref{sq:lem-single} was used and the path lies on the fine grid, or entirely among regular cells, and the indices are nondecreasing in the scale. This is the reason for using the single seed grid.

Within a regular cell the coordinate varies by at most $\tau_s+(\log s)^{-8}\le2\tau_s$ by the buffered \eqref{sq:eq-diam}. Within a seed cell the oscillation of $u$ is at most $2(\log s)^{-120}$, and since the length is at least $c_0/2$ there, the chart coordinate varies by at most $C(\log s)^{-120}$. In either grid, apart from the single transition and the conversions between regular coordinates and actual directions, the total drift along a chain is therefore at most
\[
\begin{aligned}
&C\sum_{s\ge b/8}\tau_s+C(\log R)^{3.9}\log\log R\cdot\tau_{\ell_1}+C(\log R)^{60}(\log\ell_1)^{-120}\\
&\qquad\le C'\bigl((\log b)^{-3}+(\log R)^{-0.1}\log\log R\bigr)=o(\sigma_j^2).
\end{aligned}
\]
The first term accounts for the vertical part of the chain, since $\sum_{s\ge b/8}(\log s)^{-4}\le C(\log b)^{-3}$; the second for the paths of Lemma~\ref{sq:lem-paths}, whose cells have sides at least $\ell_1$ and $\log\ell_1\ge\frac12\log R$; the third for the paths of Lemma~\ref{sq:lem-single}. The final bound is $o(\sigma_j^2)$ by \eqref{sq:eq-sigma}.

\medskip\noindent\emph{The common chart.}
To justify the use of the single chart $g_{a_*}$, traverse a chain from $Q_*$ and continue as long as the actual directions stay within $\eta/3$ of $a_*$. The next cell shares a parameter, and hence an actual direction, with the preceding one, so $a_*$ is within $\eta/3<\eta/2$ of one of its directions, and the buffered chart tests at that cell apply to $g_{a_*}$. Its own diameter bound, or the seed oscillation bound, keeps all its directions inside the cap on which the coordinates are smooth. Telescoping the coordinates so far, including at most two endpoint conversions between regular coordinates and actual directions, each costing at most $\sigma_0+o(1)$ by the buffered \eqref{sq:eq-conv}, and the inverse chart bound, all directions met are within $C\sigma_0+o(1)$ of $n_*$. For $\sigma_0$ small and $R$ large this distance is below $\eta/20$, so that the directions are within $\eta/10<\eta/3$ of $a_*$, and no first exit occurs. The same holds on all paths within the common coarse component of Lemma~\ref{sq:lem-paths}.

Write $A$ for the coordinate of $Q_*$ at $(s_*,z_*)$, and put $\sigma_{\mathrm{in}}=\sigma_0$ in case (i) of the scale assignment and $\sigma_{\mathrm{in}}=\sigma_{j-1}$ in case (ii). On a complete chain at $p$, for all dyadic $b/8\le v\le b$,
\begin{equation}\label{sq:eq-retained}
\bigl\lvert g_{a_*}(u_v(p))-A\bigr\rvert\le\sigma_{\mathrm{in}}+o(\sigma_j^2).
\end{equation}
Indeed, the cost beyond the drift is either that of one conversion at a regular cell of index $j-1$ at the bottom of the chain, at most $\sigma_{j-1}+(\log b)^{-8}$, in case (ii), or that of one seed transition, at most $\sigma_0+o(\sigma_j^2)$, in case (i), but never both; at the end $Q_*$ no conversion is needed since $A$ is its coordinate. In the single seed grid case there is no transition and the radius in \eqref{sq:eq-retained} is just $o(\sigma_j^2)$. Each length $\abs{u_v(p)}$ is at least $c_0/2$, and at $v=b/8$ we have the stronger bound $\abs{u_{b/8}(p)}\ge m_{j-1}-o(\sigma_j^2)$, including the seed case $m_{-1}=c_0$. The first subscale is used for this stronger bound because the indices may already increase below side $b$.

\medskip\noindent\emph{Retained sets.}
For the signed test below we use $g_{a_*}$ or any chart $g_a$ with $a$ within $3\eta$ of $a_*$. Take a unit cell as above which is not exceptional. All raw centres used for the parent, together with all the points of their arrays, lie within $4B$ of any point $x$ of the closure of the unit cell, by part~1 of Lemma~\ref{sq:lem-angle}. By \eqref{sq:eq-unusable}, at most $O((\log R)^{0.54})$ array points can lack a complete chain, which is fewer than $K_R$ for large $R$. At every other array point the vector $u_b$ has length at least $c_0/2$ and direction within $C\sigma_0+\eta/10+3\eta<\delta$ of $a$. Hence every array is admissible for each such $a$. In a unit cell that is not poor, every array point has a complete chain, and so the lengths are at least $c_0/3$ and the directions have diameter at most $\delta$, which are the hypotheses of \eqref{sq:eq-central}. These conclusions hold on the boundary of the unit cell as well. They use only buffered successes, with the failure counts computed from the current record at the small scales. Removing further cells does not affect them, and no path is required to stay within the retained set. This proves (ii).

\medskip\noindent\emph{Magnitude at the parent.}
From now on we use the original record, with the counts assumed in the lemma. The mask, the intermediate deletions, the cells near failures of side $B/2\le s<R^{0.04}$ (the tiny cells) and the poor cells together have area $o(\tau_R)R^2$ in $Q_{40}$. This follows from Lemma~\ref{sq:lem-paths} or~\ref{sq:lem-single}, from the geometric sum $CD\sum_{s<R^{0.94}}(s/R)^{2-\beta}$ over dyadic scales, and from the bound on poor cells. Write $\E$ locally for integration against $W_{t,y}$, for any parameter $(t,y)\in I_R$. Uniformly in these parameters,
\begin{align}
u_t(y)&=\E\,u_v(x)+O\bigl((b+1)/R\bigr)\qquad(v=b/8,\ b),\label{sq:eq-average}\\
V^a_R(t,y)&=\E\,g_a(u_b(x))+o(\sigma_j^2)\qquad(a\text{ within }3\eta\text{ of }a_*).\label{sq:eq-Vaverage}
\end{align}
The first is proved as \eqref{eq:8-average}: each discrete coefficient $w_{v,x}(i)$ on the infinite lift integrates to one in $x$, by integrating the partition of unity $\{w_{v,\cdot}(i)\}_i$ over a fundamental unit square and translating; replacing $W_{t,y}(x)$ by $W_{t,y}(i)$ costs $O(v/R)$ in total; and the discrete normalization at width $t$ differs from one by $O(1/R)$. For the second, note that $V^a_R$ uses the pair $(B,b)$. Outside the excluded area we use \eqref{sq:eq-central}, which expresses the raw primitive at a centre $z$ as the average of $g_a(u_{ij})$ over the central indices, up to $O(n^{-100})$ with $n=B/b$; inside it we use bounded clipping. The resulting integral is an average of $g_a(u_b)$ over translates by shifts of size $O(B)$, which costs $O(B/R)$ by the $L^1$ derivative bound for $W_{t,y}$. The exclusion cost $o(\tau_R)$, the error $O((B/b)^{-100})$ and $O(B/R)$ are all $o(\sigma_j^2)$.

Take the component of \eqref{sq:eq-average} with $v=b/8$ in the unit direction $n_A$ corresponding to $A$. By the length lower bound at $v=b/8$, \eqref{sq:eq-retained}, the inverse chart bound and $1-n\cdot n'=\abs{n-n'}^2/2$ for unit vectors, we obtain $\abs{u_t(y)}\ge m_{j-1}-C\sigma_{\mathrm{in}}^2-o(\sigma_j^2)$, the excluded area contributing $o(\tau_R)$. Since $\sigma_{\mathrm{in}}\le\sigma_j/\theta$, this gives $\abs{u_t(y)}\ge m_j$ once $C_2$ is large enough. By the same computation the direction of $u_t(y)$ is within $C\sigma_{\mathrm{in}}+o(1)$ of $n_A$, hence within $\eta/2$ of $a_*$ for small $\sigma_0$ and large starting sizes. Consequently every chart required at the parent has its centre within $3\eta/2$ of $a_*$, and is among those allowed in the retained-set argument. If \eqref{sq:eq-diam} or \eqref{sq:eq-width} fails for some required chart or for $g_{a_*}$, two values in $\R^2$ differ by more than $\tau_R$, so one of their two components differs by more than $\tau_R/\sqrt2>\tau_R/3$, and we take that component with the appropriate sign. This is the stated alternative. Assume from now on that all these tests pass.

\medskip\noindent\emph{Centring.}
For $(t,y)\in I_R$ let $v=V^{a_*}_R(t,y)$. We claim $\abs{v-A}=o(\sigma_j^2)$. In the single seed grid case this follows from \eqref{sq:eq-Vaverage} and the radius $o(\sigma_j^2)$ in \eqref{sq:eq-retained}. Otherwise $s_*=\ell_0$, and since $\log\ell_0/\log R\to1$ the pair $(B(\ell_0),b(\ell_0))$ has each entry equal to the corresponding entry of $(B,b)$ or to one half of it. By \eqref{sq:eq-width} at the parent we may replace $(B,b)$ by $(B(\ell_0),b(\ell_0))$ at a cost $\tau_R$. Convolving once more at width $\ell_0$ costs $O(\ell_0/R)$, by the $L^1$ translation bound $\norm{W_{t,y}(\cdot-h)-W_{t,y}}_{L^1}\le C\abs h/t$ and bounded clipping. The result is
\[
\int W_{t,y}(x)\,V^{a_*}_{\ell_0}(\ell_0,x)\,\dd x .
\]
For $x$ in a coarse cell of the common component of Lemma~\ref{sq:lem-paths}, $(\ell_0,x)$ lies in the parameter set of that cell, and the integrand is its coordinate, which is within $O(n_0^2\tau_{\ell_0})$ of $A$ by the coarse paths. The remaining coarse cells have fraction $O_D(n_0^{-0.38})$, and the integrand is bounded. The errors $\tau_R$, $O(\ell_0/R)$, $O(n_0^2\tau_{\ell_0})=O((\log R)^{-0.6})$ and $O_D(n_0^{-0.38})=O_D((\log R)^{-0.646})$ are all $o(\sigma_j^2)$ by \eqref{sq:eq-sigma}.

\medskip\noindent\emph{Contraction.}
Fix $(t,y)\in I_R$, let $\E$ denote averaging against $W_{t,y}$, and put $Z=g_{a_*}(u_b(x))$, $w=\abs{u_b(x)}$, $M_*=3/2$ and $m_*=c_0/2$. Then $\E Z=v+o(\sigma_j^2)$ by \eqref{sq:eq-Vaverage}. Except on a set of weight $o(\tau_R)$ we have $m_*\le w\le M_*$ and, by \eqref{sq:eq-retained} and the centring, $\abs{Z-v}\le\sigma_{\mathrm{in}}+o(\sigma_j^2)$. Consequently
\[
\Bigl\lvert\frac{\E(wZ)}{\E w}-v\Bigr\rvert\le\frac{\abs{\E((w-m_*)(Z-v))}}{\E w}+o(\sigma_j^2)\le\Bigl(1-\frac{m_*}{M_*}\Bigr)\sigma_{\mathrm{in}}+o(\sigma_j^2)=\Bigl(1-\frac{c_0}3\Bigr)\sigma_{\mathrm{in}}+o(\sigma_j^2).
\]
The subtraction of $m_*$ uses $\abs{\E(Z-v)}=o(\sigma_j^2)$, which is why the centring was needed; the second inequality uses $w-m_*\ge0$ on the good set and $\E w\le M_*$. Expanding the inverse chart about $v$ on the good set, multiplying by $w$, averaging and applying \eqref{sq:eq-average} with $v=b$, we obtain $u_t(y)/\E w$ as the inverse chart image of $v$ plus its differential applied to $\E(wZ)/\E w-v$, up to $O(\sigma_{\mathrm{in}}^2)+o(\sigma_j^2)$. The linear term is tangent to the sphere and $\E w$ is bounded away from zero, so normalizing changes the vector only by $O(\sigma_{\mathrm{in}}^2)+o(\sigma_j^2)$. Applying $g_{a_*}$ back gives
\[
g_{a_*}(u_t(y))-v=\frac{\E(wZ)}{\E w}-v+O(\sigma_{\mathrm{in}}^2)+o(\sigma_j^2).
\]
For a chart $g_a$ required at the parent, Taylor expansion of the transition map $g_a\circ g_{a_*}^{-1}$ about $v$ gives the same difference multiplied by its differential, with error $O(\sigma_{\mathrm{in}}^2)+o(\sigma_j^2)$. In fact the linear term drops out of $V^a_R(t,y)$ up to $o(\sigma_j^2)$, by \eqref{sq:eq-Vaverage} and the centring, and the discarded set costs $o(\tau_R)$ for the bounded extensions. Since the charts are identically scaled, with scale proportional to $(1+a\cdot n)^{-1}$, and both centres are within $4\eta$ of the direction at $v$, the differential of the transition map has norm at most $1+C\eta^2$. Therefore
\[
\sup_{I_R}\bigl\lvert g_a(u_t(y))-V^a_R(t,y)\bigr\rvert\le(1+C\eta^2)\Bigl(1-\frac{c_0}3\Bigr)\sigma_{\mathrm{in}}+C\sigma_{\mathrm{in}}^2+o(\sigma_j^2).
\]
This argument uses no child test at the edge of its permitted chart range.

\medskip\noindent\emph{Choice of constants.}
Choose $\eta$ so small that $(1+C\eta^2)(1-c_0/3)<\theta$. Fix $C_2$ sufficiently large for the magnitude bound, and then $\sigma_0$ so small that $m_j\ge0.9c_0$ for all $j$, that all the chart margins above hold, that the quadratic errors fit inside the strict contraction margin, $C\sigma_0\le\theta-(1+C\eta^2)(1-c_0/3)$, and that
\begin{equation}\label{sq:eq-finalmargin}
\Bigl(c_0-\frac{C_2\sigma_0^2}{1-\theta^2}\Bigr)\Bigl(1-\frac{C_1^2\sigma_0^2}2\Bigr)\ge\sqrt v .
\end{equation}
This is possible since $c_0>\sqrt v$ by \eqref{sq:eq-margins}, and the left side bounds $m_j(1-C_1^2\sigma_j^2/2)$ from below for every $j$, because $m_j\ge c_0-C_2\sigma_0^2\sum_i\theta^{2i}$. Finally take the starting sizes sufficiently large. Since $\theta\sigma_{\mathrm{in}}\le\sigma_j$ in both cases, the bound \eqref{sq:eq-conv} with $\sigma_j$ now follows for every required chart. The same bound holds in the fixed chart $g_{a_*}$, so \eqref{sq:eq-diam} there and the inverse chart bound give the diameter requirement: the directions on $I_R$ have diameter at most $\Lambda_0(2\sigma_j+\tau_R)\le C_1\sigma_j$. Together with the magnitude bound, the parent satisfies the regular condition of its index. This proves the deterministic alternative.
\end{proof}

\section{Tilting the angular tests in two dimensions}\label{sq:sec-tilt}

In the cubic proof the retained sets of the angular tests are fixed in advance, up to a union over affordably many masks. In the plane the cells that fail at the intermediate scales $R^{0.04}\le s<R^{0.94}$ are too numerous to be enumerated, and we select them from the measurement itself. The selection is paid for by a quadratic localization estimate. This estimate is applied separately at each scale, and only to the part of the current that is removed at that scale.

\subsection{A weighted bound on the defects}\label{sq:subsec-defects}

We give details, because replacing the weighted defect count below by the unweighted one would change the exponents. Keep the notation $\GU$, $\psiU$, $J=t^2/U$, $r=t/U$, and $d_i=(n_i-1)^2$. For every set $V$ of sites,
\begin{equation}\label{sq:eq-local}
\GU\ \ge\ \frac U4\sum_{i\in V}d_i-CJ\abs V .
\end{equation}
This is \eqref{eq:3-local}. Its proof in Lemma~\ref{lem:local} deletes all hopping incident on $V$, observes that the minimum of the remaining operator over the full Fock space is at least $E_U$ (fill the sites of $V$ with single spins), and bounds each deleted hopping term, which has zero compression to single occupancy at its endpoint in $V$, by $Ct\sqrt{\langle d_i\rangle}$; Young's inequality and the bounded degree conclude. It uses the centred Hamiltonian $tT+U\sum_id_i/2$ on the full Fock space, whose minimum equals $E_U$ by Lemma~\ref{lem:fockmin}. Both ingredients hold on the square torus without change, Lemma~\ref{lem:fockmin} because its proof uses only that the hopping graph is bipartite with $\eps_i\eps_j=-1$ on every edge.

For each choice $\alpha$ of the local axes and defect coins of the product measurement, let $\{|q\rangle\}$ be the product basis of the Fock space adapted to these axes, as in Step~3 of the proof of Lemma~\ref{lem:angular}, and denote configurations by $q$. We allow a probability mixture of vectors $F=(F_\alpha)$, possibly also indexed by further auxiliary labels, with total mean squared norm one, the integration over the axes and coins being included in the mixture. In diagonal expectations $\E_F$ a configuration $q$ carries the weight $\abs{F_\alpha(q)}^2$. Let $d_F=\int\langle F_\alpha,\GU F_\alpha\rangle$ be the integrated energy above the minimum. All diagonal functions below may depend on the axes and coins. A \emph{change at $j$} means a change of the configuration on the two endpoints of a bond incident on $j$. We write $R^{o(1)}$ for upper bounds that are uniform in the labels, the volume and the coupling.

\begin{lemma}\label{sq:lem-defects}
Let $M_i(q)$ be diagonal functions with $0\le M_i\le1/2$ such that, for every change $q\mapsto q'$ at $j$,
\begin{equation}\label{sq:eqb-weights}
M_j(q')\le R^{o(1)}M_j(q),\qquad \sum_i\bigl\lvert\sqrt{M_i(q')}-\sqrt{M_i(q)}\bigr\rvert^2\le R^{o(1)}M_j(q).
\end{equation}
Put $S=\E_F\sum_iM_i$ and $X=\E_F\sum_iM_id_i$. Then
\begin{equation}\label{sq:eq-weighted}
X\le\frac{Cd_F}U+R^{o(1)}r^2S .
\end{equation}
\end{lemma}

\begin{proof}
Fix $\alpha$. Use the diagonal partition of unity
\[
\chi_V=\prod_{i\in V}\sqrt{M_i}\prod_{i\notin V}\sqrt{1-M_i},\qquad\sum_V\chi_V^2=1,
\]
indexed by sets $V$ of sites. The vector $(\chi_V(q))_V$ is the tensor product of the two-component unit site vectors $(\sqrt{M_i(q)},\sqrt{1-M_i(q)})$. Hence the squared distance between the vectors at two configurations $q,q'$ is bounded by the sum of the squared distances of the site vectors: their inner product is $\prod_ia_i$ with $a_i\in[0,1]$ the inner products of the site vectors, and $2-2\prod_ia_i\le2\sum_i(1-a_i)$. Since $M_i\le1/2$, the derivative of $\sqrt{1-M}$ is at most that of $\sqrt M$ in absolute value, so the second components change by at most the change of $\sqrt{M_i}$. By \eqref{sq:eqb-weights}, for a change at $j$,
\begin{equation}\label{sq:eq-IMS}
\sum_V\abs{\chi_V(q')-\chi_V(q)}^2\le2\sum_i\bigl\lvert\sqrt{M_i(q')}-\sqrt{M_i(q)}\bigr\rvert^2\le R^{o(1)}M_j(q).
\end{equation}

Apply \eqref{sq:eq-local} to the vectors $\chi_VF_\alpha$ with the set $V$, sum over $V$ and integrate over $\alpha$. Since $\sum_V\chi_V^2\sum_{i\in V}d_i=\sum_iM_id_i$ and $\sum_V\chi_V^2\abs V=\sum_iM_i$, the right side gives $\frac U4X-CJS$. On the left, since the $\chi_V$ are diagonal and $\sum_V\chi_V^2=1$,
\[
\sum_V\chi_V\GU\chi_V=\GU-\frac12\sum_V[\chi_V,[\chi_V,\GU]] ,
\]
so the left side equals $d_F$ plus the error obtained by giving each off-diagonal matrix entry $G_{pq}$ of $\GU$ the multiplier $-\frac12\sum_V\abs{\chi_V(q)-\chi_V(p)}^2$. The interaction is diagonal in every product basis and does not contribute. The off-diagonal entries come from the hopping; an entry on the bond $\{j,j'\}$ connects configurations differing only at $j,j'$, has modulus at most $t$, and there are boundedly many such entries in each row and column, even when the axes at the two endpoints differ. Exactly one of the two end configurations of a hopping entry has $d_j=1$, since the hopping changes $n_j\in\{0,1,2\}$ by one. By \eqref{sq:eq-IMS} and the first bound in \eqref{sq:eqb-weights}, used in both directions, the multiplier of an entry between $p$ and $q$ is at most $R^{o(1)}\sqrt{M_j(p)M_j(q)}$. Place $\sqrt{M_j d_j}$ on the end configuration with $d_j=1$ and $\sqrt{M_j}$ on the other, and apply the Cauchy--Schwarz inequality over configurations, choices and bonds. The absolute error is at most $tR^{o(1)}\sqrt{SX}$. Thus
\[
\frac U4X\le d_F+CJS+tR^{o(1)}\sqrt{SX}\le d_F+CJS+\frac U8X+R^{o(1)}\frac{t^2}US,
\]
and \eqref{sq:eq-weighted} follows, since $t^2/U^2=r^2$ and $J/U=r^2$.
\end{proof}

We use two consequences. Let $K$ be a real diagonal score, let $Z=\E\exp K$ for the original measurement, and let $F=Z^{-1/2}e^{K/2}\psiU$, with the axes and coins integrated. Write $\E_K$ for its diagonal law, which is the law with density $e^K/Z$ relative to $\Prob$. Suppose that the oscillation of $K$ under a change at any site is at most $\omega=o(1)$, and vanishes outside a set of $V_*$ active sites. Then
\begin{equation}\label{sq:eq-dF}
d_F/J\le C\omega^2V_* .
\end{equation}
Indeed, as in Step~5 of the proof of Lemma~\ref{lem:angular}, the ground equation $\GU\psiU=0$ expresses $d_F$ as the expectation in $F$ of $\GU-\cosh(\ad_{K/2})\GU$, so only hopping entries contribute, with multipliers $4\sinh^2((K_p-K_q)/4)=O(\omega^2)$, and only on bonds with an active endpoint. Apply the bond estimate of the preceding proof with the constant weight $1/2$ on the active sites and on both endpoints of each active bond; the second condition in \eqref{sq:eqb-weights} then holds with zero on the right, and \eqref{sq:eq-weighted} gives $\E_F\sum_{i\text{ active}}d_i\le Cd_F/U+Cr^2V_*$. Hence $d_F\le C\omega^2t\sqrt{V_*}\,(d_F/U+r^2V_*)^{1/2}\le C\omega^2(\sqrt{JV_*d_F}+JV_*)$, and \eqref{sq:eq-dF} follows by Young's inequality, using $t/\sqrt U=\sqrt J$, $tr=J$ and $\omega\le1$.

Next introduce auxiliary binary decisions, independent of each other conditionally on the configuration $q$, the axes and the coins. Write $\chi_\sigma(q)$ for the square root of the product probability of the outcome $\sigma$ of all decisions. Suppose that for every change at $j$,
\[
\sum_\sigma\abs{\chi_\sigma(q')-\chi_\sigma(q)}^2\le R^{o(1)}\sum_va_v^2M^v_j(q),
\]
with $0\le a_v\le1$, at most polylogarithmically many indices $v$, and weights $M^v_i$ each satisfying \eqref{sq:eqb-weights}. Put $S_v=\E_K\sum_iM^v_i$. Then the energy of the whole resulting mixture satisfies
\begin{equation}\label{sq:eq-mixture}
\sum_\sigma\int\langle\chi_\sigma F,\GU\chi_\sigma F\rangle\le JR^{o(1)}\Bigl(\frac{d_F}J+\sum_va_v^2S_v\Bigr).
\end{equation}
Indeed, since $\sum_\sigma\chi_\sigma^2=1$, the left side is $d_F$ plus extra hopping terms as in the preceding proof, which cost at most $tR^{o(1)}\sum_va_v^2\sqrt{S_vX_v}$ with $X_v=\E_K\sum_iM^v_id_i$. Substitute \eqref{sq:eq-weighted} for $X_v$ and use $t/\sqrt U=\sqrt J$ and Young's inequality: $t\sqrt{S_vX_v}\le R^{o(1)}(\sqrt{Jd_FS_v}+JS_v)\le R^{o(1)}(d_F+JS_v)$. The integral always includes all exterior choices in the mixture.

\subsection{The events and the signed estimate}\label{sq:subsec-events}

Consider $k$ disjoint squares of side $R\le L$, called parents, and their working squares of half-side $40R$, with occurrences in the lifts counted separately. Fixed enlargements have bounded overlap, by packing. Let $b=b(R)$, $B=B(R)$ and $\tau_R$ be as in \eqref{sq:eqb-params}. For a parent $e$ use a component of $G^a_{B',b'}$ from Lemma~\ref{sq:lem-angle}, with $a\in\mathcal N_\eta$ and parameters in the ranges stated there, and denote it by $G$ when the parameters are understood; let $\widetilde G$ be the corresponding component of the clipped primitive of Section~\ref{sq:subsec-conditions}. All regular tests use $\widetilde G$.

A \emph{signed test} at the parent $e$ is a signed difference $Y_e$ of two averages $\int W_{t,y}(x)\widetilde G(x)\,\dd x$ with $R/2\le t\le R$ and centres $y$ within $20R$ of the centre of the parent. A spatial test uses a common primitive at two parameters $(t,y)$, and a scale test uses a common weight $W_{t,y}$ with two parameter pairs $(B',b')$. Thus $\abs{Y_e}\le C$. By part~1 of Lemma~\ref{sq:lem-angle}, the primitive and its first position derivatives are bounded by $\exp(C(\log R)^{0.61})=R^{o(1)}$, and a single change in the data affects the primitive only in a region of polylogarithmic area, so that $\sum_eY_e$ has one-site oscillation $R^{-2+o(1)}$.

Partition the working squares into unit lattice cells. In each parent an initial mask is fixed together with the test; we assume that the summed area and perimeter of the initial masks over the parents are $o(kR^2\tau_R)$ and $o(kR\tau_R)$. Only the perimeter in the interior of the working squares is used, since all the weights are supported strictly inside them. We use the following consequences of the geometry and of the estimates at the subscales.
\begin{enumerate}[label=\textup{(\alph*)}]
\item At the scales $R^{0.94}\le s\le R$ we use the prescribed successes and the prescribed chart condition of Lemma~\ref{sq:lem-alternative}(i). For these we need a bounded number of scores per $s$-cell on a fixed enlargement, with bounded overlap at each scale. We use scores $a\in[0,1]$ which vanish on the prescribed event and are at least $3/4$ when the buffered condition used in propagating the chart is violated. Their one-site oscillations are at most $s^{-2}R^{o(1)}$, for seed and regular cells alike.
\item At the scales $R^{0.04}\le s<R^{0.94}$ we use local scores which vanish on success and are at least $3/4$ for a buffered failure. Lemma~\ref{sq:lem-count} is used in the changed law below, both for these scales and for the smaller ones.
\item When the buffered coarse prescriptions hold, we remove the initial mask and the cells with buffered failures at the intermediate scales $R^{0.04}\le s<R^{0.94}$, with fixed-layer enlargements. By Lemma~\ref{sq:lem-alternative}(ii), the remaining unit cells qualify for the identities of Lemma~\ref{sq:lem-angle}, except the cells within $10B$ of a failure of size $B/2\le s<R^{0.04}$ (each such failure excludes at most $Cs^2$ unit cells) and the exceptional cells of Lemma~\ref{sq:lem-count} for the scales from $b/8$ through $B$. If no failure of side $b/8\le s<B$ lies in the prescribed neighbourhood of a remaining unit cell, the all-good bound \eqref{sq:eq-central} holds throughout the unit cell, including its boundary. These implications continue to hold on the retained side if further cells are removed.
\end{enumerate}
For definiteness, the scores are formed by interpolating each defining inequality linearly between the success threshold and the buffered threshold and taking the maximum; for a chart implication the score of the conclusion is multiplied by a cutoff on the hypothesis with a buffer towards its interior; and directions are normalized with a fixed lower cutoff on the length, since failure of the length bound is tested separately. A single change of the data changes an average of width $s$ by $O(s^{-2})$, and changes the smoothed primitive tests by $s^{-2}R^{o(1)}$, by locality and part~1 of Lemma~\ref{sq:lem-angle}. Maxima preserve oscillation bounds, and the reciprocals of the buffer widths are $R^{o(1)}$. The buffered conclusions need only imply the cap inclusion used in the geometric argument.

\emph{Local symbols.} We define local real symbols $D_z$ for all records. For a spatial test, interpolate $(t,y)$ linearly with a parameter $v\in[0,1]$. The difference of the two weights is $-\operatorname{div}B_e$ with
\[
B_e=\pm\int_0^1W_{t_v,y_v}(x)\Bigl[\dot y+\frac{\dot t}{t_v}(x-y_v)\Bigr]\dd v,\qquad\abs{B_e}\le\frac CR,\qquad\abs{\operatorname{div}B_e}\le\frac C{R^2},
\]
by the computation in Step~1 of the proof of Lemma~\ref{lem:angular} with $t^{-3}$ replaced by $t^{-2}$; the field $B_e$ is supported within $21R$ of the centre of the parent. For a unit cell $z$ let $D_z$ be the integral over $z$ of $RB_e\cdot\nabla G$, where each component $B\partial_{x_j}G$ is replaced by the real symbol of Lemma~\ref{sq:lem-angle}(2), built from the short currents \eqref{sq:eq-pair}; this is done even where the identity between the symbol and the primitive is not asserted. For a scale test, $D_z$ is the integral over $z$ of $\pm RW_{t,y}$ times the symbol for the corresponding difference $G-G'$. We label the symbols by the pair of the parent and the unit cell, and still write $z$ for such a label. Then $\abs{D_z}\le R^{o(1)}$, and $D_z$ is supported on polylogarithmically many sites within polylogarithmic distance of $z$.

Let $\widehat D_z$ be the quantization of $D_z$ by the product measurement. The tilting argument rests on the following signed estimate: for every fixed set $I$ of labels, every $h$ with $R^{-1.1}\le h\le R^{-0.07}$, and every $\rho\ge0$ supported on the half-filled sector, not necessarily normalized,
\begin{equation}\label{sq:eq-signed}
\Bigl\lvert\Tr\Bigl(\rho\sum_{z\in I}\widehat D_z\Bigr)\Bigr\rvert\le R^{o(1)}\Bigl(\frac{\Tr(\rho\GU)}{Jh}+h\abs I\Tr\rho\Bigr),
\end{equation}
for $0<r\le r_*$, with $r_*$ as in Theorem~\ref{sq:thm-currents}. All trial vectors below belong to the half-filled sector, because the diagonal multipliers preserve the local particle numbers.

To verify \eqref{sq:eq-signed}, recall from Step~8 of the proof of Lemma~\ref{lem:angular} that the site record $m_i=\frac32n$ has operator density $I+2\eps_in\cdot S_i$ with respect to the uniform probability measure on the sphere; this includes the fair outcomes on defects. A factor $\exp(\ii\alpha_id\cdot m_i)$, with $d$ a unit vector, quantizes to $a_iI+\ii c_iS^d_i$ with real $a_i,c_i$, $\abs{c_i}\le C\abs{\alpha_i}$ and $\abs{a_i\pm\ii c_i/2}\le1$, the last by evaluating in the two states polarized along $\pm d$. With the additional factor $w\cdot m_i$ for a unit vector $w\perp d$ the quantization is instead
\[
3\eps_iS^w_i\int_{S^2}(n\cdot w)^2\cos\bigl(\tfrac32\alpha_id\cdot n\bigr)\,\dd\sigma(n),
\]
and the coefficient is the same for both transverse directions. Hence the two marked factors of \eqref{sq:eq-pair}, $d\cdot(m_p\times m_q)$, give a bounded real multiple of $\ii(S^+_pS^-_q-S^+_qS^-_p)$ in the axis $d$, while the factors at the other sites satisfy \eqref{sq:eq-coeff} by \eqref{sq:eq-alpha}. Group the labels according to the chart centre $a$ in the fixed finite net. In each group use the common angular variables $d=a\cos\vartheta+e\sin\vartheta$, with $e$ on the unit circle orthogonal to $a$, from the proof of Lemma~\ref{sq:lem-angle}; the coefficient bounds there are uniform in these variables. For each common axis $d$ we apply Theorem~\ref{sq:thm-currents}, with total coefficient variation $W_0(R)=R^{o(1)}$ and with all subpower coefficient costs included, and then integrate over the angular variables. Since $\tau\le J^{-1}$ in both regimes of that theorem, and the range of $h$ in \eqref{sq:eq-signed} lies in its range $[R^{-2},R^{-0.04}]$, this gives \eqref{sq:eq-signed} for density matrices, and by homogeneity for all $\rho\ge0$; the errors $O(R^{-A})$ with $A>3$, from the truncations in Lemma~\ref{sq:lem-angle}, are included in the second term. The set $I$ may be determined by auxiliary decisions, since it is fixed for each individual trial in that estimate.

\begin{lemma}\label{sq:lem-tilt}
Let $k$ disjoint parents of side $R\le L$ be given, and for each parent $e$ a prescription as in Lemma~\ref{sq:lem-alternative}(i), the initial mask determined by it, and a signed test $Y_e$ as above, with the mask hypotheses stated above. Assume that the subscale bound \eqref{sq:eq-hyp} holds for the conditions assigned to the subscales, in the form required by the last assertion of Lemma~\ref{sq:lem-count}, and let $0<r\le r_*$. Then for every fixed $c>0$ and all sufficiently large $R$,
\[
\Prob\Bigl(\text{the prescriptions hold and }\sum_eY_e\ge ck\tau_R\Bigr)\le\exp(-kR^{0.8001}).
\]
The thresholds are uniform in $k$, $L$, $r$ and all the allowed choices.
\end{lemma}

\begin{proof}
\emph{Step 1: the tilt.}
The scores at the coarse scales enter only through the exponent. Define
\[
t_*=\frac{R^{0.8002}}{\tau_R},\qquad \mathcal P=R^{0.81}\sum_{\text{coarse}}a,\qquad K=t_*\sum_eY_e-\mathcal P,\qquad Z=\E\,e^K,
\]
where the sum in $\mathcal P$ runs over all coarse scores of all parents. Suppose that the assertion fails. Since $\mathcal P=0$ on the prescribed event, $\log Z\ge-kR^{0.8001}+ckR^{0.8002}\ge\frac c2kR^{0.8002}$ for large $R$. For the tilted law $\E_K$, with density $e^K/Z$, nonnegativity of the relative entropy gives $\E_KK\ge\log Z$. Since $\mathcal P\ge0$ and $\abs{Y_e}\le C$, it follows that
\begin{equation}\label{sq:eq-tilt}
\E_K\sum_eY_e\ge\frac c2k\tau_R,\qquad \E_K\sum_{\text{coarse}}a\le\frac{Ckt_*}{R^{0.81}}=kR^{-0.0098+o(1)}.
\end{equation}
Moreover the density $e^K/Z$ is at most $\exp(Ckt_*)=\exp(CkR^{0.8002}/\tau_R)$, since $Z\ge1$ here. Thus the estimates of Lemma~\ref{sq:lem-count} under a changed law apply to $\E_K$. At each site the oscillation of $K$ is at most $R^{-1.07+o(1)}$: the primitive part contributes $t_*R^{-2+o(1)}=R^{-1.1998+o(1)}$, and the penalty contributes $R^{0.81}s^{-2}R^{o(1)}$ with $s\ge R^{0.94}$ for each of the $O(\log R)$ coarse scales, by bounded overlap at each scale, and $0.81-2\cdot0.94=-1.07$. There are at most $CkR^2$ active sites. By \eqref{sq:eq-dF}, the mixture $F=Z^{-1/2}e^{K/2}\psiU$ satisfies
\begin{equation}\label{sq:eq-energy}
d_F/J\le CkR^2\cdot R^{-2.14+o(1)}=kR^{-0.14+o(1)} .
\end{equation}

\medskip\noindent\emph{Step 2: decisions.}
For every coarse and every intermediate score $a$ draw a binary flag, independently of all other flags given the configuration and the measurement choices, which is positive with probability
\[
p=\bigl(1+\exp\bigl(100\log R\,(\tfrac12-a)\bigr)\bigr)^{-1}.
\]
Delete the whole parent if any of its coarse flags is positive. In the remaining parents, add the cells with positive intermediate flags, with the fixed-layer enlargements of (c), to the initial mask. A buffered failure has $a\ge3/4$ and is missed with probability $1-p\le R^{-25}$, while on success $a=0$ and the flag is positive with probability at most $R^{-50}$. In estimates of area, perimeter, or numbers of unit cells we may discard an entire parent when any buffered failure in it is missed: there are at most $CR^2$ flags per parent and such a parent affects at most $CR^2$ unit cells, so the aggregate expected cost is at most $CkR^{-20}$, even after multiplication by $R^{o(1)}$. This convention is used only in error bounds; the actual decisions in the trial depend only on the flags.

In what follows $\E^*$ denotes expectation for the tilted law together with these decisions. At an intermediate scale $s$ put $n_s=k(R/s)^{0.81}$. Since a positive score requires a failure, the expected number of positive flags at scale $s$ is at most $Cn_s$ by Lemma~\ref{sq:lem-count}, including the negligible false positives. Since $p\le4a+R^{-25}$, the expected number of parents deleted by coarse flags is at most $kR^{-0.0098+o(1)}$ by \eqref{sq:eq-tilt}. Thus the expected extra perimeter and area produced by the intermediate flags are bounded by
\begin{equation}\label{sq:eq-flags}
C\sum_sn_ss\le CkR^{0.81+0.19\cdot0.94}=CkR^{0.9886},\qquad C\sum_sn_ss^2\le CkR^{0.81+1.19\cdot0.94}=CkR^{1.9286}.
\end{equation}
For the deleted parents we simply omit the corresponding bounded tests $Y_e$, at an expected cost $o(k\tau_R)$.

\medskip\noindent\emph{Step 3: restoring the unclipped primitive on the retained set.}
Let $I$ be the set of labels $z$ of retained unit cells after all the decisions, that is, the unit cells of $Q_{40}$ in parents that are not deleted, outside the initial mask and the cells added by intermediate flags. We claim
\begin{equation}\label{sq:eq-restore}
\E_K\sum_eY_e=R^{-1}\E^*\sum_{z\in I}D_z+o(k\tau_R).
\end{equation}
Omitting the masked interiors on the left costs $o(k\tau_R)$, by bounded clipping, $\abs{W_{t,y}}\le CR^{-2}$, the area hypothesis on the initial masks and \eqref{sq:eq-flags}. The expected number of tiny cells (those within $10B$ of failures of side $B/2\le s<R^{0.04}$) and exceptional cells is at most $kR^{0.9+o(1)}$. Indeed the tiny cells cost $C\sum_{s<R^{0.04}}k(R/s)^{0.81}s^2\le CkR^{0.81+0.04\cdot1.19}=CkR^{0.8576}$ by Lemma~\ref{sq:lem-count}, and the exceptional cells are bounded by the same lemma. All local contributions from these exceptions, including the constant number of edges per unit cell, are harmless even at cost $R^{-1+o(1)}$ per unit cell.

On the remaining retained cells we return to the unclipped primitive in the value integrals. Apart from the exceptions just estimated, $\widetilde G\ne G$ at a point of a retained unit cell only if there is a small-scale failure in the indicated neighbourhood, that is, only in a poor cell, and there the change costs at most $CR^{-2}\exp(C(\log R)^{0.61})$ per cell. The estimate of Lemma~\ref{sq:lem-count} for the full set of unit cells under the changed law gives the expected cost
\[
Ck\exp\bigl(C(\log R)^{0.61}-(\log R)^{0.70}\bigr)=o(k\tau_R).
\]
For a scale test we apply the short-current identity of Lemma~\ref{sq:lem-angle}(2) directly. For a spatial test we integrate by parts on the retained set, with $G$ itself: $\int_I(-\operatorname{div}B_e)G=\int_IB_e\cdot\nabla G-\oint_{\partial I}G\,B_e\cdot\nu$. The field $B_e$ vanishes near the outer boundary. The boundary contribution on the new interfaces created by intermediate flags is negligible by \eqref{sq:eq-flags}, even with the unrestricted bound $R^{o(1)}$ on $G$: it is at most $kR^{0.9886}\cdot R^{-1+o(1)}$ in expectation. For the initial masks, the possible interior boundary edges and their two incident unit cells form a predetermined family of size $O(kR)$, and the expected number of poor cells in it is at most $CkR\exp(-(\log R)^{0.70})$ by Lemma~\ref{sq:lem-count} with $i=1$. This absorbs the unrestricted primitive bound after multiplication by $C/R$. On the remaining edges of the initial masks we use the bounded all-good estimate from the retained side, and their contribution is $o(k\tau_R)$ by the perimeter hypothesis. Finally we use the short-current identities in the remaining volume integrals, which replace $R\int_zB_e\cdot\nabla G$ by $D_z$ up to $O(R^{-A})$ wherever the arrays are admissible. This proves \eqref{sq:eq-restore}, without differentiating the clipping or a random decision.

\medskip\noindent\emph{Step 4: a succession of differences.}
We write the retained sum as a succession of differences of sums of currents. Begin with the deterministic set $I_0$ of unit cells outside the initial masks. First subtract its cells in the parents deleted by coarse flags. Then, in decreasing order of the intermediate scales, subtract at scale $s$ only the cells newly deleted by the flags at that scale. For each of these subtractions call its selected set $I_\sigma$; it is determined by the flag decisions through that step. We include the initial sum over $I_0$ as a step with no decisions. Thus $\sum_{z\in I}D_z$ is the alternating sum of the step sums $\sum_{z\in I_\sigma}D_z$, and there are $O(\log R)$ steps. For each step let $\mathcal N=\E^*\abs{I_\sigma}$ be the expected size of the selected set and let $\mathcal A$ be the auxiliary cost below:
\[
\begin{array}{lll}
\text{initial or coarse step:}&\mathcal N\le CkR^2,&\mathcal A=kR^{-0.14},\\[2pt]
\text{step at intermediate }s:&\mathcal N\le Cn_ss^2,&\mathcal A=kR^{-0.14}+n_s/s^2.
\end{array}
\]
We claim that the physical trial for this step, with the vectors $F_\sigma=\chi_\sigma F$, where $\chi_\sigma$ is the square root of the conditional probability of the decisions made through that step, satisfies
\begin{equation}\label{sq:eqb-step}
\sum_\sigma\int\langle F_\sigma,\GU F_\sigma\rangle\le JR^{o(1)}\mathcal A .
\end{equation}
For a flag of width $v$, coarse or intermediate, both $\log p$ and $\log(1-p)$ change by at most $v^{-2}R^{o(1)}$ under a change at one site, since the score changes by $v^{-2}R^{o(1)}$ and is multiplied by $100\log R$. The squared distance between the two-component vectors $(\sqrt p,\sqrt{1-p})$ before and after the change is therefore at most $v^{-4}R^{o(1)}p$, also when $p$ is close to one. This follows by differentiating the square roots as functions of the log odds: the squared norm of the derivative is $p(1-p)/4\le p/4$, and $p$ changes by a bounded factor along the way. To apply \eqref{sq:eq-mixture} take $M^v_i$ to be a small constant times the sum of $p$ over all flags of width $v$ whose cells lie within $Cv$ of $i$, with $C$ large enough to include all flags affected by a change at $i$. By bounded overlap the small constant can ensure $M^v_i\le1/2$. The envelope satisfies \eqref{sq:eqb-weights}, by the reverse triangle inequality for the square root of a sum of squares: each changed flag occurs at most $Cv^2$ times in the sum over sites, so its factor $v^{-4}$ suffices, and the comparison of $M^v_j$ before and after the change follows from the bound on $\log p$. The squared distance of the product vectors of all decisions is bounded by the sum over flags, as in the proof of Lemma~\ref{sq:lem-defects}. We can therefore take $a_v=v^{-2}$ in \eqref{sq:eq-mixture}. At the coarse widths $S_v\le CkR^2$, since there are $Ck(R/v)^2$ flags of width $v$, and the cost over all such widths is at most $CkR^{2-4\cdot0.94}=CkR^{-1.76}$. At the intermediate widths $S_v\le Cv^2n_v$, by the bound on the expected number of positive flags. At the step $s$ the widths used are $v\ge s$, and they cost at most $C\sum_{v\ge s}n_v/v^2\le C'n_s/s^2$, since $n_v/v^2$ decreases geometrically in $v$. Together with \eqref{sq:eq-energy} this proves \eqref{sq:eqb-step}.

\medskip\noindent\emph{Step 5: removal of the local measurement.}
We work in the trial of a fixed step. For each label $z$ freeze all outcomes on the support of $D_z$ at fixed values, independent of the local choices, both in the score and in all the flag probabilities, keeping the same normalization $Z$. Denote the resulting vectors by $F^{(z)}_\sigma$. The same $\sigma$ decides membership in $I_\sigma$; once $\sigma$ is specified, this membership is deterministic. We claim
\begin{equation}\label{sq:eq-freeze}
\sum_z\sum_\sigma\int\norm{F^{(z)}_\sigma-F_\sigma}^2\le R^{o(1)}\mathcal A .
\end{equation}
Indeed, the change of the score is at most $R^{-1.07+o(1)}$, by telescoping over the polylogarithmically many sites of the support, and this costs $kR^{2-2.14+o(1)}=kR^{-0.14+o(1)}$ after squaring and summing over the $O(kR^2)$ labels. For the decisions we use the squared-distance estimate for the product probability factors. Each flag probability changes by a ratio at most two throughout the freezing, for large $R$, since $v\ge R^{0.04}$ makes the change of the log odds $o(1)$. A flag of width $v$ is affected for at most $Cv^2$ labels, apart from subpower factors. The summed bound is therefore at most $R^{o(1)}\sum_vv^{-2}\sum_{\text{flags at }v}\E_Kp$ over the widths used in the step, which is bounded as in the proof of \eqref{sq:eqb-step}. This argument applies to the vector norms because all multipliers are diagonal in the same basis, and the frozen exponential divided by the original one is uniformly bounded.

For the frozen vectors, integration over the local axes and coins gives exactly the same mean for the measured symbol as for its quantization $\widehat D_z$: the frozen multiplier acts outside the support of $D_z$, and the product measurement there is independent of the local measurement choices. Returning to the vectors $F_\sigma$, the sum of their squared norms over the selected pairs $(z,\sigma)$ with $z\in I_\sigma$, with the integral, is $\mathcal N$, and the same sum for the frozen vectors is at most $2\mathcal N+R^{o(1)}\mathcal A$ by \eqref{sq:eq-freeze}. The Cauchy--Schwarz inequality for the differences of the quadratic forms, using the bounds $R^{o(1)}$ on both the symbol and its quantization, therefore gives
\[
\Bigl\lvert\E^*\sum_{z\in I_\sigma}D_z-\sum_\sigma\int\Bigl\langle F_\sigma,\sum_{z\in I_\sigma}\widehat D_zF_\sigma\Bigr\rangle\Bigr\rvert\le R^{o(1)}\bigl(\sqrt{\mathcal A\mathcal N}+\mathcal A\bigr).
\]

\medskip\noindent\emph{Step 6: conclusion.}
Apply \eqref{sq:eq-signed} separately at each decision $\sigma$, with $\rho_\sigma=\int|F_\sigma\rangle\langle F_\sigma|$ and the fixed set $I_\sigma$, and use \eqref{sq:eqb-step}. Including the last error by Young's inequality, the absolute value of the classical mean at this step is at most $R^{o(1)}(\mathcal A/h+h\mathcal N)$. Choose $h=R^{-1.05}$ at the initial and coarse steps, and $h=\max(R^{-1.05},s^{-2})$ at the step $s$; these values lie in the range of \eqref{sq:eq-signed}, since $s\ge R^{0.04}$. The bound becomes
\[
R^{o(1)}\bigl(kR^{0.91}+kR^{0.95}+2n_s\bigr),
\]
with the last term omitted at the first two steps. Here $kR^{-0.14}/h\le kR^{0.91}$; $h\mathcal N\le CkR^{0.95}$ at the first two steps; and at the step $s$ we have $(n_s/s^2)/h\le n_s$, while
\[
h\mathcal N\le\max\bigl(R^{-1.05}Cn_ss^2,\,Cn_s\bigr)\le CkR^{0.8786}+Cn_s .
\]
In particular the localization term from the width $s$ is paired only with the area of the cells removed at that width. Charging it instead against the area of the whole parents, that is, using $h=s^{-2}$ with $\mathcal N\asymp kR^2$, would give a term of order $kR^{2-0.08}=kR^{1.92}$ at the smallest width $s=R^{0.04}$, and the estimate would be lost. Summing over the logarithmically many steps and using $n_s\le kR^{0.81}$ gives $\E^*\sum_{z\in I}D_z=o(kR\tau_R)$. By \eqref{sq:eq-restore}, $\E_K\sum_eY_e=o(k\tau_R)$, which contradicts \eqref{sq:eq-tilt} for large $R$.
\end{proof}

\subsection{Closing the probability estimates}\label{sq:subsec-closing}

For $k$ disjoint squares of side $R\le L$, $R$ dyadic, at their assigned conditions, we aim for
\begin{equation}\label{sq:eq-prob}
\Prob(\text{all $k$ squares fail})\le\exp(-kR^\kappa),\qquad\kappa=0.80 .
\end{equation}
In the initialization below we require this only for specified families.

\begin{lemma}\label{sq:lem-step}
Let $R$ be dyadic and sufficiently large, and let $k$ disjoint parents of side $R$ carry a regular condition, with the subscale conditions assigned as in Section~\ref{sq:subsec-conditions} and \eqref{sq:eq-sigma} satisfied with a uniform rate. Assume that the subscale bound \eqref{sq:eq-hyp} holds for every family of disjoint subcells, in the $k$ parent lifts, of the sizes required in Lemma~\ref{sq:lem-count}. Then \eqref{sq:eq-prob} holds for the $k$ parents, for $0<r\le r_*$.
\end{lemma}

\begin{proof}
The grids are deterministic for each parent. Repeated occurrences are counted separately in the geometric estimates, while the probabilistic input concerns families that are disjoint after projection to the torus. Apply Lemma~\ref{sq:lem-count} in the original law. Outside its exceptional event, of probability at most $\exp(-3kR^\kappa)$, the aggregate counts of bad $s$-cells are at most $D_0k(R/s)^\kappa$ for each dyadic $B(R)/2\le s\le R/2$, and the aggregate numbers of poor and exceptional cells are at most $kR^2\exp(-(\log R)^{0.7})$ and $kR^{0.90}$. To impose all the individual count bounds at once, divide the number of bad $s$-cells of each parent by $(R/s)^{0.81}$ and sum over $s$ and over the parents. The result is at most
\[
D_0k\sum_{j\ge1}2^{-0.01j}.
\]
Choose $D$ larger than sixteen times the coefficient of $k$ here. Then at most $k/16$ parents can violate one of the bounds $D(R/s)^{0.81}$. At most $k/16$ parents have more than sixteen times the per-parent average of poor cells, that is, more than $16R^2\exp(-(\log R)^{0.7})$, and similarly at most $k/16$ have more than $16R^{0.90}$ exceptional cells. Thus at least $3k/4$ parents meet all the count requirements of Lemma~\ref{sq:lem-alternative}. All fixed enlargement and multiplicity factors are included in the constants before the starting scale is chosen.

Suppose that all parents fail. Select $k'=\lceil k/2\rceil$ of the parents with the count bounds. By Lemma~\ref{sq:lem-alternative} each of them has a signed test of size at least $\tau_R/3$, with the prescribed successes, mask and chart condition required in Lemma~\ref{sq:lem-tilt}. The following enumeration allows these choices to depend on the record.
\begin{enumerate}[label=\textup{(\roman*)}]
\item There are at most $2^k$ choices of the selected parents. For each selected parent the chart centre belongs to the fixed finite net; the component, the sign and the type of the test have boundedly many choices; and the dyadic parameters in the indicated ranges, which are fixed factors of $B(R)$ and $b(R)$, also have boundedly many choices.
\item In the scaled variables $(t/R,(y-z)/R)$, $z$ the centre of the parent, take a net of mesh $c\tau_R$ in the allowed parameter set, using one parameter for a scale test and a pair for a spatial test. The $L^1$ norms of the derivatives of $W_{t,y}$ in these variables are bounded, by a change of variables in its integral, and the clipped primitives are uniformly bounded. Thus a sufficiently small fixed $c$ leaves a test of size at least $\tau_R/4$ at the net parameters. This changes only the weights in the test. The original chart prescriptions can be kept, since the geometric conclusions concern the entire working square. The logarithm of the number of parameter choices per parent is $O(\log(2/\tau_R))$.
\item The possible masks of Lemmas~\ref{sq:lem-paths} and~\ref{sq:lem-single} have logarithmic count $o(R^\kappa)$. Even recording the lists of bad cells at all the scales $R^{0.04}\le s\le R/2$ costs at most
\[
CD\log(2R)\sum_{R^{0.04}\le s\le R/2}\Bigl(\frac Rs\Bigr)^{0.81}\le C'DR^{0.7776}\log(2R)=o(R^\kappa)
\]
per selected parent, using the $O((R/s)^2)$ candidate positions at each scale. No enumeration of the smaller bad cells, or of the auxiliary decisions of Lemma~\ref{sq:lem-tilt}, is needed.
\end{enumerate}
For the counting estimates under the changed law in Lemma~\ref{sq:lem-tilt}, we use the last assertion of Lemma~\ref{sq:lem-count} for the $k'$ selected parents. It suffices to know the subscale bound for disjoint families of size at least $5k'(R/s)^\kappa$; since $5k'\ge k$, each such family is covered by the hypothesis \eqref{sq:eq-hyp} for the $k$ parents. The tilted density bound is $\exp(Ck'R^{0.8002}/\tau_R)$, within the range of Lemma~\ref{sq:lem-count}. This verifies the hypothesis of Lemma~\ref{sq:lem-tilt} even though only the selected parents enter the tests.

For each fixed choice, the sum of the signed tests over the selected parents is at least $k'\tau_R/4$. The preceding estimates and Lemma~\ref{sq:lem-tilt} with $c=1/4$ bound the probability that all parents fail by
\[
e^{-3kR^\kappa}+2^k\exp\bigl\{k\,o(R^\kappa)+kO(\log(2/\tau_R))-\lceil k/2\rceil R^{0.8001}\bigr\}\le e^{-kR^\kappa}
\]
for all sufficiently large $R$. All rates are uniform in $k$, $L$ and the positions. This proves the lemma.
\end{proof}

We record where the size of $R$ enters in the last display. It requires $\frac12R^{0.8001}$ to exceed $R^{0.80}$ by a margin absorbing the terms $o(R^\kappa)$, $\log2$ and $O(\log\log R)$, that is, $R^{0.0001}>2(1+o(1))$. This holds only for $R$ somewhat beyond $2^{10000}$, at which point the mask count $O(R^{0.7776}\log R)$ is indeed negligible against $R^{0.80}$. Similar size requirements, equally extreme, enter the threshold $R_0$ of Theorem~\ref{sq:thm-currents} and the asymptotic comparisons of exponents in Lemmas~\ref{sq:lem-count} and~\ref{sq:lem-tilt}. They are imposed only on parent sizes, which are at least the square root of the large initial scale $S$ chosen in Section~\ref{sq:subsec-init}, so they are met by taking $S$ large enough. This does no harm, since $S$ is chosen before $B_*$ and $r_*$, and its size affects only the value of the threshold $U_0=1/r_*$, whose existence is all that is claimed.

\subsection{Initialization and the order of choices}\label{sq:subsec-init}

The constants are chosen in the following order; each choice depends only on the earlier ones. (1) The kernel $\phi$, the chart family and the constructions of Lemma~\ref{sq:lem-angle} are fixed; given $0<v<3\gamma_*$, the margins \eqref{sq:eq-margins}, and with them $c_0$, are fixed independently of all scales. (2) Next $\theta\in(1-c_0/3,1)$; then $\eta$ and the net $\mathcal N_\eta$; then $C_1>10\Lambda_0$; then $C_2$; then $\sigma_0$, subject to the requirements at the end of the proof of Lemma~\ref{sq:lem-alternative}, including \eqref{sq:eq-finalmargin}; and the count constants $D_0$, $C_4$, $D$ and all packing and enlargement constants. (3) Then a dyadic integer $S$, sufficiently large for every large-scale estimate above. (4) Then a finite dyadic $B_*>S$ with $b(B_*)/8\ge S$. (5) Then $r_*>0$. (6) Finally, for $0<r\le r_*$, the even side $L$ is taken large.

\emph{Index zero.} We first establish \eqref{sq:eq-prob} at regular index zero for every dyadic $T\in[S,B_*]$. Fix such a $T$ and any $k_0$ disjoint squares of side $T$. We proceed in increasing dyadic order over $(\log T)^{0.90}\le R\le T$, using the seed condition for $R\le\sqrt T$ and the regular condition of index zero for $R>\sqrt T$. At side $R$ we require \eqref{sq:eq-prob} for every family of $k$ disjoint squares whose centres lie within maximum distance $C_5(T-R)$ of the given centres and whose cardinality satisfies
\[
k\ge k_0(T/R)^\kappa ,
\]
with $C_5=1000$. For $R\le\sqrt T$, Theorem~\ref{sq:thm-seed} with $C_*=3000$, $\rho=1$, $p=0.90$, count exponent $0.80$ and $K=120$ proves this bound, since its tail $\exp(-kR^{0.93})$ is at most $\exp(-kR^\kappa)$. For $\sqrt T<R\le T$ the definitions give, uniformly for large $S$,
\[
(\log T)^{0.90}\le b(R)/8,\qquad 2B(R)<\sqrt T .
\]
Indeed $\log R\ge\frac12\log T$ and $0.98>0.90$, while $B(R)\le(\log T)^{1.68}$. Hence the assignment (i) of Section~\ref{sq:subsec-conditions} applies with the cutoff $\sqrt T$, and the step uses the seed-to-regular case of Lemma~\ref{sq:lem-alternative}. To verify \eqref{sq:eq-hyp}, note that any disjoint family of $s$-cells requested in Lemma~\ref{sq:lem-step} has $b(R)/8\le s\le R/2$ and size
\[
m\ge k(R/s)^\kappa\ge k_0(T/s)^\kappa .
\]
The centres of its cells lie within $201R$ of the centres of their parents, so their distances to the original centres are at most $C_5(T-R)+201R\le C_5(T-s)$. This applies also to centres obtained by projection from periodic lifts. Thus every requested family is covered by the preceding steps of this induction, and Lemma~\ref{sq:lem-step} proves the claim at $R$. At $R=T$ the original family of $k_0$ squares is admissible, which gives the unrestricted bound at scale $T$.

\emph{Positive indices.} Put $j(R)=0$ for $S\le R\le B_*$, and recursively
\[
j(R)=1+j\bigl(b(R)/8\bigr)\qquad(R>B_*).
\]
The function $b$ is nondecreasing, and $S\le b(R)/8<R$ on the recursive range. Hence the indices are nondecreasing, the first subscale $b(R)/8$ carries the index $j(R)-1$, and all subscales carry indices in $\{j(R)-1,j(R)\}$, so that the assignment (ii) applies. Across all later steps the slow-error requirement \eqref{sq:eq-sigma} holds uniformly. In detail, increase $S$ so that
\[
\log(b(x)/8)\le\theta^4\log x\qquad(x\ge S).
\]
Iterating gives $\theta^{-2j(R)}\le(\log R/\log S)^{1/2}$, and for positive index the sharper form
\[
\theta^{-2j(R)}=\theta^{-2}\theta^{-2j(b(R)/8)}\le\theta^{-2}\Bigl(\frac{\log(b(R)/8)}{\log S}\Bigr)^{1/2}\le\Bigl(\frac{\log R}{\log S}\Bigr)^{1/2}.
\]
Since $\sigma_j^2=\sigma_0^2\theta^{2j}$ and $\log b(R)\asymp\log\log R$, we obtain $\sigma_{j(R)}^{-2}\le C(\log\log R)^{1/2}$ with $C$ depending on $\sigma_0,\theta,S$, so that both $(\log b(R))^{-1}$ and every fixed negative power of $\log R$ are $o(\sigma_{j(R)}^2)$ as the smallest starting size tends to infinity. At index zero this is immediate, including the steps with $R>\sqrt T\ge\sqrt S$. The all-regular case of Lemma~\ref{sq:lem-alternative} and Lemma~\ref{sq:lem-step} now prove \eqref{sq:eq-prob} by ordinary ascending induction over all dyadic $B_*<R\le L$, starting from the unrestricted bounds at the scales in $[S,B_*]$.

\emph{Order of limits.} All the large-size requirements above are absolute once the constants in (1) and (2) are chosen; in particular $c_0$ is fixed by \eqref{sq:eq-margins}, independently of $S$. We choose $S$ after these constants and $B_*$ next. Then we take $r_*>0$ small enough for Theorem~\ref{sq:thm-currents}, hence for \eqref{sq:eq-signed}, and for the finitely many applications of Theorem~\ref{sq:thm-seed} with dyadic $S\le T\le B_*$. The lower size requirements in the initialization are $L\ge12T'$ for the enclosing squares used there, the fixed geometric packing requirements, and lower bounds in the spin estimates on fixed reference squares; none of them increases as $r$ decreases. Thus we can take one even $L_*\ge B_*$ that serves this finite list simultaneously for all $0<r\le r_*$. All subsequent estimates for the currents are uniform in $0<r\le r_*$, by the two time regimes of Theorem~\ref{sq:thm-currents}. No later induction step makes $r$ smaller, and none requires a cutoff on the number of scales.

\subsection{Proof of Theorem~\ref{thm:comparison}}\label{sq:subsec-proof-comparison}

\emph{The quantitative lower bound.} Fix $0<v<3\gamma_*$, choose all constants as in Section~\ref{sq:subsec-init}, and let $0<t/U\le r_*$ and $L\ge L_*$ be even, with $L_*$ also larger than $2B_*$. Let $R$ be the largest dyadic integer at most $L$, so that $L/2<R\le L$ and $R>B_*$, and consider a single square of side $R$. By \eqref{sq:eq-prob} with $k=1$ it satisfies its regular condition of index $j(R)$ with probability at least $1-e^{-R^{0.80}}$. Since $L<2R$, its domain of centres at width $R$, $\{y:\abs{y-z}_\infty\le20R\}$, covers a fundamental square of the torus. On this event all the $u_R(y)$ there have length at least $m_{j(R)}$, and their directions have diameter at most $C_1\sigma_{j(R)}$. The spatial average of $u_R$ over a fundamental square is exactly $N^{-1}\sum_{x\in\Lam}m_x$, $N=L^2$: by translation covariance $w_{R,y}(x)=w_{R,y-x}(0)$, the normalized weights sum to one, and integrating over a fundamental square and summing over the lifts of each site gives $\int_{\R^2}w_{R,y}(x)\,\dd y=1$. Taking the component along any one of the directions $n_0$, and using $n\cdot n_0=1-\abs{n-n_0}^2/2\ge1-C_1^2\sigma_{j(R)}^2/2$, we obtain on this event, by \eqref{sq:eq-finalmargin},
\[
\Bigl\lvert N^{-1}\sum_xm_x\Bigr\rvert\ge m_{j(R)}\bigl(1-C_1^2\sigma_{j(R)}^2/2\bigr)\ge\sqrt v .
\]
For distinct sites the product measurement reproduces the staggered spin products, by its first moment and the independence of the local choices: $\E(m_x^\alpha m_y^\alpha)=\langle\psiU,\eps_xS^\alpha_x\eps_yS^\alpha_y\psiU\rangle$ for $x\ne y$. The equal-site contributions differ by at most $9/4$ at each site, since $\abs{m_x}^2=9/4$ and $0\le\sum_\alpha\langle(S^\alpha_x)^2\rangle\le3/4$. Hence $\abs{\E\abs{N^{-1}\sum_xm_x}^2-q_N(U)}\le9/(4N)$, while the preceding display gives $\E\abs{N^{-1}\sum_xm_x}^2\ge v(1-e^{-R^{0.80}})$. Therefore
\begin{equation}\label{sq:eqb-quant}
q_{L^2}(U)\ge v\bigl(1-e^{-R^{0.80}}\bigr)-\frac9{4L^2}\qquad(0<t/U\le r_*,\ L\ge L_*\text{ even}).
\end{equation}
This is the second assertion of Theorem~\ref{thm:comparison}.

\emph{The lower comparison along joint limits.} Let $(L_n,U_n)$ be any sequence with $L_n$ even, $L_n\to\infty$ and $t/U_n\to0$. For each fixed $0<v<3\gamma_*$ we have eventually $t/U_n\le r_*(v)$ and $L_n\ge L_*(v)$, so \eqref{sq:eqb-quant} applies, and its right side tends to $v$. Hence $\liminf_nq_{L_n^2}(U_n)\ge v$, and taking the supremum over $v<3\gamma_*$ gives $\liminf_nq_{L_n^2}(U_n)\ge3\gamma_*$. If $\gamma_*=0$ this is the trivial bound $q\ge0$. In particular, at each fixed $U/t\ge1/r_*(v)$, $\liminf_{L}q_{L^2}(U)\ge v$.

\emph{The upper comparison.} We use the following consequence of the cap bound of Lemma~\ref{sq:lem-source}, proved as Lemma~\ref{sq:lem-block}. For a square $B$ put $M_B=\abs B^{-1}\sum_{x\in B}\eps_xS_x$ and $A_B=M_B\cdot M_B$.

By Lemma~\ref{sq:lem-block}, for every $\omega\in\mathcal M$ and every square $B_b$ of side $b\geq2$,
\begin{equation}\label{sq:eqb-offpeak}
0\le\frac{\omega(A_{B_b})}3-\mu_\omega(\{Q\})\le\frac{63}{100\,b}.
\end{equation}

Let $(L_n,U_n)$ be a sequence with $L_n$ even, $L_n\to\infty$ and $r_n=t/U_n\to0$, and pass to a subsequence along which $q_{L_n^2}(U_n)$ converges to its upper limit. We drop the index $n$; all errors below are uniform and tend to zero along the joint sequence.

\emph{Step 1: the open square.} Regard the torus as one open square $\mathsf Q$ of side $L$ by deleting the $2L$ wraparound edges, and let $H_{\mathsf Q}$ be the corresponding open Hubbard operator, with charge term $U\sum_id_i/2$ on the full Fock space and minimum $E_{\mathsf Q}$ there. In the Hubbard ground state the total expected hopping on the wraparound edges has absolute value at most $CJL$. Indeed \eqref{sq:eq-local} with $V=\{i\}$ and $\langle\GU\rangle_{\psiU}=0$ give $\langle d_i\rangle\le Cr^2$ at every site, and each bond expectation is bounded in absolute value by $Ct\sqrt{\langle d_i\rangle}\le Ctr=CJ$, since a hopping term has zero compression to single occupancy at its endpoint. Hence $\langle H_{\mathsf Q}\rangle_{\psiU}\le E_U+CJL$. Conversely, the full-space ground state of $H_{\mathsf Q}$ satisfies the same estimates, by the same argument applied to the open square, whose degree is at most four, and testing the centred periodic operator $tT+U\sum_id_i/2$ in it gives
\[
\min_{\mathcal F}\Bigl(tT+\frac U2\sum_id_i\Bigr)\le E_{\mathsf Q}+CJL ,
\]
where $\mathcal F$ is the full Fock space of the torus. The left side equals $E_U$. This is Lemma~\ref{lem:fockmin}, whose proof uses only that the even square torus is bipartite with $\eps_i\eps_j=-1$ on every edge and carries the same repulsion at every site; in the variables obtained by the particle--hole transformation of the down spins it is the argument of Lieb's theorem \cite{Lie89}, and it compares the sectors of either parity of the particle number with the half-filled sector. Only the weaker statement that the two minima differ by $O(rJL^2)$ is needed below, since such a difference changes the excess energy density by $O(rJ)$ and is absorbed in the error $O(r+L^{-1})$ of Step~2. Thus $E_U\le E_{\mathsf Q}+CJL$, and the open excess of the Hubbard ground state is
\[
\langle H_{\mathsf Q}-E_{\mathsf Q}\rangle_{\psiU}\le CJL .
\]

\emph{Step 2: the spin state.} Apply the rotation and charge reset of Lemma~\ref{lem:reset}, in its planar form used in Section~\ref{sq:sec-seed}, with $S=L$ and a single tile of side $L$, to $\psiU$ regarded as a state of $\mathsf Q$. By \eqref{eq:3-energy} and \eqref{eq:3-reset} this gives a spin state $\sigma_L$ on the periodic square of side $L$ with
\[
\frac{\sigma_L(H_0)-E_{0,L}}{L^2}\le C\Bigl(\frac{CJL}{JL^2}+r+L^{-1}\Bigr)=O(r+L^{-1}),\qquad\bigl\lvert q_{L^2}(U)-\sigma_L(A_\Lam)\bigr\rvert=O(r),
\]
since $\langle A_\Lam\rangle_{\psiU}=q_{L^2}(U)$ and the defect term in \eqref{eq:3-reset} is $O(r^2(1+L^{-1}))$. Averaging $\sigma_L$ over the translations of the torus, the symmetries of the square, the spin rotations and time reversal preserves both $\sigma_L(H_0)$ and $\sigma_L(A_\Lam)$, since $A_\Lam$ is invariant under all of these (an odd translation or a sublattice-exchanging symmetry changes only the sign of $M_\Lam$). We replace $\sigma_L$ by this average.

\emph{Step 3: local limits.} Along a further subsequence the states $\sigma_L$ converge locally to a state $\omega$ on the quasi-local algebra of $\Z^2$: for every finite region the restrictions, transported to the torus once $L$ exceeds twice its diameter, converge, by compactness and a diagonal argument. The limit is translation invariant and symmetrized, and its energy density is $\lim\sigma_L(H_0)/L^2=e_*$, since $E_{0,L}/L^2\to e_*$ and the excess density is $O(r+L^{-1})\to0$ along the joint sequence. As recorded in Section~\ref{sq:sec-heisenberg}, every local limit of translation-averaged states of vanishing excess energy density is minimizing; hence $\omega\in\mathcal M$.

\emph{Step 4: from the torus to a fixed square.} Fix $b\ge2$. For $L\ge b$, the average of $M_{B}$ over all $N$ translates $B$ of a $b$-square on the torus is exactly $M_\Lam$, since every site lies in exactly $b^2$ translates. The operator inequality $\bigl(\sum_Bc_BX_B\bigr)^2\le\sum_Bc_BX_B^2$ for Hermitian $X_B$ and convex weights $c_B$, applied to each component, gives $A_\Lam\le N^{-1}\sum_BA_B$, and by translation invariance $\sigma_L(A_\Lam)\le\sigma_L(A_{B_b})$ for a fixed $b$-square $B_b$. Passing first to the local limit and then letting $b\to\infty$ in \eqref{sq:eqb-offpeak}, we obtain
\[
\limsup q_{L^2}(U)=\lim\sigma_L(A_\Lam)\le\omega(A_{B_b})\le3\mu_\omega(\{Q\})+\frac{189}{100\,b}\ \longrightarrow\ 3\mu_\omega(\{Q\})\le3\gamma^* .
\]
This proves the upper comparison, without invoking any numerical estimate, and completes the proof of Theorem~\ref{thm:comparison}. \qed

\section{Application of the bound of Chadha et al.}\label{sq:sec-application}

In this section we prove Corollary~\ref{cor:square}. By Theorem~\ref{thm:comparison} it suffices to show $\gamma_*\ge0.00076$, that is, that every state $\omega\in\mathcal M$ carries an atom of mass at least $0.00076$ at $Q=(\pi,\pi)$. This follows from the bootstrap theorem of Chadha, Wang, Nosov, Scheer and Khalaf \cite{CWNSK26}, once we check that every symmetrized minimizer satisfies all the constraints entering their optimization.

\subsection{The input}

We first fix conventions. As in \cite{CWNSK26}, a real even trigonometric polynomial $w(q)=a_0+\sum_na_n\cos(n\cdot q)$ is integrated against the one-component structure measure,
\[
\int w\,\dd\mu_\omega=\frac{a_0}4+\sum_na_n\,\omega(S^1_0S^1_n),
\]
with the same averaging over each lattice orbit of $n$. Thus their normalization agrees with ours: $\mu_\omega$ has total mass $1/4$ and is built from one spin component. Their spatial momentum is unstaggered, as is ours, and their dispersion factor is $4\bigl(1+\frac12(\cos q_1+\cos q_2)\bigr)=\lambda(q-Q)$, with $\lambda(k)=4-2\cos k_1-2\cos k_2$. Hence the constant term of their cap polynomial $P_q$ carries the multiplier $1/(2\lambda(q-Q))$, exactly as in \eqref{sq:eq-cap}, and the remaining terms use the first, third and fifth frequency moments $m_1,m_3,m_5$ and the susceptibility term. This also covers their first-moment tangent near $Q$.

Let $y$ denote the finite vector of expectations of the local Pauli strings used in the largest optimization problem of \cite{CWNSK26} at the isotropic point $\Delta=1$; these strings cover all $80$ symmetry classes of separations up to taxicab distance $16$. Let $\mathcal K$ be the set of real vectors $y$ satisfying the following constraints, which are the rows of their optimization problem.
\begin{enumerate}[label=\textup{(\alph*)}]
\item Normalization, the Pauli product identities, the bounds $\abs{y_\alpha}\le1$, and positive semidefiniteness of the moment matrices $(\omega(A_i^\dagger A_j))_{ij}$ on the chosen local words.
\item Invariance under the lattice symmetries and the spin symmetries, and reality in the standard spin basis.
\item Stationarity, $\omega([H_0,A])=0$, and perturbative positivity, $\omega(A^\dagger[H_0,A])\ge0$, for the chosen local words $A$, in matrix form.
\item Positive semidefiniteness of the reflection matrices for the axial bond reflections, and the Marshall sign inequalities.
\item The energy row: $4\omega(S^1_0S^1_{e_1})+2\omega(S^3_0S^3_{e_1})$ is at most $-0.668047$.
\end{enumerate}
No singlet constraint, no constraint on the total spin and no uniqueness assumption on the minimizing state enters these rows. For their final choice of the weight $w$ and of the measurable family of cap polynomials $P_q$ of degree at most six, let
\[
F(y)=\int w\,\dd\mu-\int w_+(q)\,f_{P_q}(q)\,\frac{\dd^2q}{(2\pi)^2}
\]
be the right side of \eqref{sq:eq-atom}, regarded as an affine function of $y$ with the exact integral coefficients; both terms involve only finitely many local moments.

\begin{theorem}[Chadha, Wang, Nosov, Scheer and Khalaf \cite{CWNSK26}]\label{sq:thm-CWNSK}
The ground energy density of the unit-exchange square-lattice Heisenberg antiferromagnet satisfies
\begin{equation}\label{sq:eq-ceiling}
e_*\le-0.668047 .
\end{equation}
For the final weight $w$ and cap polynomials $P_q$ of \cite{CWNSK26} one has $w(Q)>0$ and
\begin{equation}\label{sq:eq-cert}
\inf_{y\in\mathcal K}\frac{F(y)}{w(Q)}\ge7.63\cdot10^{-4}.
\end{equation}
\end{theorem}

The bound \eqref{sq:eq-ceiling} is their variational energy (25). The bound \eqref{sq:eq-cert} is their certified value (26) for the fixed isotropic optimization (20). Its scope is the whole feasible set $\mathcal K$, which is the form we need: the set $\mathcal M$ may contain states that are not limits of periodic ground states, and a statement only about such limits would not control $\gamma_*$. Replacing the momentum-integral coefficients of $F$ by rational midpoints gives an affine function $F_{\mathrm{mid}}$, and since every coordinate of $y$ has modulus at most one, $F(y)\ge F_{\mathrm{mid}}(y)-\ell$ on $\mathcal K$, with $\ell$ the enclosure loss. Their coefficient identity (A9), after absorption of the residuals, reads
\[
F_{\mathrm{mid}}(y)-L_{\mathrm{exact}}=\sum_j\Tr\bigl(Z_jA_j(y)\bigr)+\sum_ku_kg_k(y)+\sum_av_ae_a(y),
\]
with $Z_j\succeq0$ and $u_k\ge0$, where the feasible rows are $A_j(y)\succeq0$, $g_k(y)\ge0$ and $e_a(y)=0$. Every term on the right is nonnegative or zero for $y\in\mathcal K$, so $(L_{\mathrm{exact}}-\ell)/w(Q)$, which is the value $7.63\cdot10^{-4}$, bounds $F(y)/w(Q)$ from below at every feasible $y$, independently of the choice of a thermodynamic state.

\subsection{Every symmetrized minimizer is feasible}

Fix $\omega\in\mathcal M$, and let $y$ be the vector of expectations in $\omega$ of the selected Pauli strings. We check the constraints (a)--(e).

(a) Normalization, the Pauli identities, the bounds $\abs{y_\alpha}\le1$ and the positivity of $\omega(A^\dagger A)$ hold because $\omega$ is a state on the spin algebra.

(b) The prescribed lattice and spin symmetries hold by construction, since the states in $\mathcal M$ are averaged over the symmetries of the square, the spin rotations and time reversal. Spin rotation and time reversal together give reality of all the expectations in the standard spin basis.

(c) Stationarity and $\omega(A^\dagger[H_0,A])\ge0$ for every local $A$ follow from Lemma~\ref{sq:lem-source}: setting $g=0$ there gives the positivity assertion, and stationarity is part of that lemma. Taking all linear combinations of the chosen words gives the required matrix inequalities.

(d) Lemma~\ref{sq:lem-rp} gives $\omega(A\Theta(A))\ge0$ for the antilinear axial bond reflection $\Theta$ and every local $A$ on one side of the reflection plane; testing all linear combinations of words on one side gives the positive semidefinite reflection matrices. The same lemma states that after the rotation of one sublattice by $\pi$ about the third spin axis all local density matrices are entrywise nonnegative. In this basis every word of ladder matrices has nonnegative expectation apart from the sign acquired by the rotation, which counts the occurrences on the rotated sublattice with multiplicity; these are precisely the Marshall sign inequalities.

(e) By isotropy and since there are two bonds per site, the energy density of $\omega$ is $e_*=2\omega(S_0\cdot S_{e_1})=6\omega(S^1_0S^1_{e_1})=4\omega(S^1_0S^1_{e_1})+2\omega(S^3_0S^3_{e_1})$. Since $\omega$ is minimizing, \eqref{sq:eq-ceiling} gives the energy row.

Thus $y\in\mathcal K$ for every $\omega\in\mathcal M$; no uniqueness of minimizing states is used.

\subsection{Proof of Corollary~\ref{cor:square}}

Let $\omega\in\mathcal M$ and let $y$ be as above. By \eqref{sq:eq-atom}, applied with the weight $w$ and the cap polynomials $P_q$ of \cite{CWNSK26}, and by \eqref{sq:eq-cert},
\[
\mu_\omega(\{Q\})\ge\frac{F(y)}{w(Q)}\ge7.63\cdot10^{-4}\ge0.00076 .
\]
Taking the infimum over $\mathcal M$ gives $\gamma_*\ge0.00076$, and hence
\[
3\gamma_*\ge3\times0.00076=0.00228>0.00227 .
\]
Apply Theorem~\ref{thm:comparison} with $v=0.00227<3\gamma_*$, and put $U_0=1/r_*$ for the resulting $r_*$. For every fixed $U/t\ge U_0$ and every even $L\ge L_*$, \eqref{sq:eqb-quant} gives
\[
q_{L^2}(U)\ge0.00227\bigl(1-e^{-R^{0.80}}\bigr)-\frac9{4L^2},
\]
with $R$ the largest dyadic integer at most $L$. Letting $L\to\infty$ through even integers,
\[
\liminf_{\substack{L\to\infty\\ L\ \mathrm{even}}}q_{L^2}(U)\ge0.00227\qquad(U/t\ge U_0).
\]
This proves Corollary~\ref{cor:square}. The analytic comparison, Theorem~\ref{thm:comparison}, and its proof in Sections~\ref{sq:sec-grids} and~\ref{sq:sec-tilt} do not use Theorem~\ref{sq:thm-CWNSK}. \qed

%% file: part4_robust.tex
\part{Non-uniform couplings}

\section{N\'eel order without translation invariance}\label{rb:sec}

In this part we show that the proof of Part~I does not need translation invariance of the Hamiltonian. Reflection positivity and translation invariance enter Part~I only through comparison systems on boxes of bounded size: the reference spin torus of side $12T$ in Section~\ref{sec:source}, and the periodic cube in Lemma~\ref{lem:reset} and Proposition~\ref{prop:finitewave}. The cost of replacing non-uniform couplings by uniform ones in such a comparison is of order $\eps JT^3$ for a box of side $T$, and it is paid once for each box. Since these comparisons are only needed on the finite range of scales $T\in[S,B]$, the cost is absorbed by requiring the couplings to be uniform up to a fixed relative error $\eps_0$ depending on $B$. The rest of the argument, from the estimate for spin currents to the induction over scales, never uses uniformity.

Throughout this part $d=3$, $\Lam=(\Z/L\Z)^3$ with $L$ even, and $t,U>0$, $r=t/U$, $J=t^2/U$ are as in Part~I. For $0\leq\eps<1$ let $\mathcal T_\eps$ be the set of families $(t_{xy})$, indexed by the nearest-neighbour edges of $\Lam$, with
\[
t(1-\eps)\leq t_{xy}\leq t(1+\eps).
\]
No relation between different edges is assumed. We consider
\begin{equation}\label{rb:eq-H}
H=-\sum_{\langle xy\rangle,\sigma}t_{xy}\bigl(c^\dagger_{x\sigma}c_{y\sigma}+c^\dagger_{y\sigma}c_{x\sigma}\bigr)+U\sum_xn_{x\uparrow}n_{x\downarrow}
\end{equation}
on the half-filled space, and put $w_{xy}=(t_{xy}/t)^2$ and $J_{xy}=t_{xy}^2/U=w_{xy}J$. For $\eps\leq1/3$ we have $\abs{w_{xy}-1}\leq3\eps$. The staggered structure factor $q_N$ is defined by \eqref{eq:1-q} for any ground state of \eqref{rb:eq-H}.

\begin{theorem}\label{rb:thm-hubbard}
There are $\eps_0>0$, $r_*>0$ and $L_*<\infty$ such that for every hopping pattern in $\mathcal T_{\eps_0}$, every $0<t/U\leq r_*$, every even $L\geq L_*$ and every ground state of \eqref{rb:eq-H},
\[
q_{L^3}(U)\ \geq\ (0.06)^2\bigl(1-e^{-R^{1.03}}\bigr)-\frac{9}{4L^3},
\]
where $R$ is the largest power of two not exceeding $L$. The constants $\eps_0$, $r_*$, $L_*$ do not depend on the pattern, and $L_*$ does not depend on $r$.
\end{theorem}

\begin{corollary}\label{rb:cor-heisenberg}
Let $\eps_0$ and $L_*$ be as in Theorem~\ref{rb:thm-hubbard}. For every even $L\geq L_*$, every $J>0$ and every family $J_{xy}\in[J(1-\eps_0),J(1+\eps_0)]$ on the nearest-neighbour edges of $\Lam$, the ground state $\varphi$ of the spin-$\frac12$ Hamiltonian $H^{\mathrm{Heis}}=\sum_{\langle xy\rangle}J_{xy}\,S_x\cdot S_y$ satisfies
\[
\frac1{N^2}\sum_{\alpha=1}^3\Bigl\lVert\sum_x\eps_xS^\alpha_x\,\varphi\Bigr\rVert^2\ \geq\ (0.06)^2\bigl(1-e^{-R^{1.03}}\bigr)-\frac{9}{4L^3}.
\]
\end{corollary}

The ground state in Corollary~\ref{rb:cor-heisenberg} is unique by the theorem of Lieb and Mattis \cite{LM62}. The constant $\eps_0$ is existential and, like the other thresholds of Part~I, extremely small; the result is a perturbative form of robustness. We return to this point in Section~\ref{rb:subsec-remarks}.

\subsection{Where uniformity is used in Part I}\label{rb:subsec-inventory}

We go through Part~I and list every place where uniform couplings, translation invariance or reflection positivity are used. For a step that uses only bounds on finitely many terms near a point we say that the step is \emph{local}; such a step holds for every pattern in $\mathcal T_\eps$ after replacing $t$ by $(1+\eps)t$ in upper bounds and by $(1-\eps)t$ in lower bounds.

\emph{Section~\ref{sec:source}.} Global spin rotation invariance holds for \eqref{rb:eq-H}. In Lemma~\ref{lem:fockmin} and Lemma~\ref{lem:stability} the particle-hole transformation $c_{i\downarrow}\mapsto\eps_ic^\dagger_{i\downarrow}$ sends the down-spin hopping on an edge to the same spinless hopping with the same amplitude $t_{ij}$, because $\eps_i\eps_j=-1$ on every edge, whatever the value of $t_{ij}$. Hence the two legs carry the same real spinless kinetic matrix $(t_{ij})$, which is all that these proofs use; the free Wick rule holds for any real one-body operator. In Lemma~\ref{lem:imagrot} the conjugated amplitudes are $t_{ij}\cosh((g_i-g_j)/2)\leq(1+\eps)\cosh(\frac12)t\leq2t$ for $\eps\leq1/20$, so \eqref{eq:2-defect} applies as stated, and \eqref{eq:2-imag} holds with $400$ replaced by $440$. The wall comparison \eqref{eq:2-wall} is local. The strong-coupling rotation near the wall is local and is treated in Section~\ref{rb:subsec-wall}. The first actual use of uniformity is the statement that the interior operator is the same on the original torus and on the Hubbard torus of side $12T$; the second is the uniform spin torus on which Lemma~\ref{lem:GD} is applied. Both are treated in Section~\ref{rb:subsec-reference}.

\emph{Section~\ref{sec:seed}.} The measurement and the kernels $w_{s,y}$ are translation covariant, which is a property of the kernels and not of the state. Lemma~\ref{lem:local} is local. Lemma~\ref{lem:reset} compares a state on a cube with a spin state on the uniform periodic cube; this is treated in Section~\ref{rb:subsec-seed}. In Proposition~\ref{prop:finitewave} the symmetrization under translations, cubic symmetries and spin rotations is applied to the comparison spin state $\sigma$ on the uniform periodic cube, and the sum rules and Gaussian domination are used for $\sigma$ and the uniform Hamiltonian $H_0$; the input state is never symmetrized. The tilt \eqref{eq:3-tilt}, the length estimate \eqref{eq:3-length}, Hoeffding's inequality and the assembly use only local bounds and global rotation invariance about the third axis.

\emph{Sections~\ref{sec:currents}--\ref{sec:scales}.} The estimate for spin currents uses the positive path representation, which requires both legs to carry the same real kinetic matrix and the on-site rings to have rate $U/2$; both hold with uniform $U$ and arbitrary real hopping on bipartite edges. The amplitudes enter only through the identity \eqref{eq:4-KZ}, the bound \eqref{eq:4-nested}, and in Section~\ref{sec:exchange} through the leading term of the effective spin Hamiltonian and the normalization of the realized exchange; these are treated in Section~\ref{rb:subsec-currents}. Lemma~\ref{lem:angular} uses hopping entries of modulus at most $t$ and \eqref{eq:3-local}; both are local. Section~\ref{sec:exceptional} contains no Hamiltonian, and the averaging in Section~\ref{subsec:8-main} uses translation covariance of the kernel $w_{R,y}$, not of the state.

\subsection{The rotation at the wall}\label{rb:subsec-wall}

Write $T^w=-\sum_{\langle ij\rangle}(t_{ij}/t)K_{ij}$, so that $H=tT^w+UD$ on the Fock space. For a bounded set $X$ of edges split $T^w_X=T^w_{X,0}+T^w_{X,*}$ according to the change of $D$; the nonzero changes are $\pm1$ as before, since $D$ is unchanged. With $S_*=(\ad_D)^{-1}T^w_{X,*}$ we have $\norm{S_*}\leq4(1+\eps)\abs X$ and $[S_*,D]=-T^w_{X,*}$, and the Taylor argument for \eqref{eq:2-SW} applies with the weighted operators. The compression to single occupation is computed edge by edge: on two singles, $(t_{ij}/t)^2K_{ij}^2$ annihilates the triplets and equals $4(t_{ij}/t)^2$ on the singlet. Hence \eqref{eq:2-replaced} becomes
\begin{equation}\label{rb:eq-replaced}
UD+tT^w_{\mathrm{out}}+Z_{\mathrm{loc}}-4\sum_{ij\in X}J_{ij}P_{ij},
\end{equation}
with the same error, the local defect estimates holding with $t$ replaced by $(1+\eps)t$. In the compression at the wall the projection sum has norm at most $5376(1+\eps)^2JT^2$, and the gap $JT^{10}$ still exceeds four times this for $T\geq4$.

\subsection{The reference torus}\label{rb:subsec-reference}

Let $\Lam'$ be the torus of side $12T$ centred at the centre of the current cube, and $Q_*=\{\abs i_\infty\leq3T+1\}$, which embeds in $\Lam'$ without wrapping. Define reference amplitudes on $\Lam'$ by $t'_{ij}=t_{ij}$ if the edge $ij$ has an endpoint in $Q_*$, and $t'_{ij}=t$ otherwise; then $(t'_{ij})\in\mathcal T_\eps$. These edges include every edge inside the wall, every edge meeting the wall, and every edge between wall sites. Consequently, after compression to the polarized wall, the interior operator and the wall operator are literally the same on $\Lam$ and on $\Lam'$, and the argument of Section~\ref{subsec:2-wallhop} carries over without change. The bound \eqref{eq:2-wall} is applied on $\Lam'$, which is legitimate since it holds for every pattern in $\mathcal T_\eps$.

Applying \eqref{rb:eq-replaced} to all edges of $\Lam'$ and filling the defects as before gives the spin Hamiltonian $H^w_s=4\sum_{\langle ij\rangle\subset\Lam'}J'_{ij}(S_i\cdot S_j-\frac14)$, $J'_{ij}=t'^2_{ij}/U$. Writing $P^w_s(F)=-\min\spec(H^w_s-F)$, the argument leading to \eqref{eq:2-compare} gives
\begin{equation}\label{rb:eq-compare}
\abs{\Delta_F(V)-P^w_s(F)+P^w_s(0)}\leq C_MJT\log^2T+C_{T,M}Jr .
\end{equation}
Since $\norm{S_i\cdot S_j-\frac14}=1$ and $J'_{ij}\neq J$ only on the at most $3(6T+5)^3\leq1536\,T^3$ edges meeting $Q_*$, the uniform Hamiltonian $H_s$ of Section~\ref{sec:source} satisfies $\norm{H^w_s-H_s}\leq4\cdot3\eps J\cdot1536\,T^3\leq20000\,\eps JT^3$. Ground energies are $1$-Lipschitz in the operator norm, so
\begin{equation}\label{rb:eq-epscost}
\Bigl\lvert\bigl(P^w_s(F)-P^w_s(0)\bigr)-\bigl(P_s(F)-P_s(0)\bigr)\Bigr\rvert\leq2\norm{H^w_s-H_s}\leq C_1\eps JT^3,\qquad C_1=40000.
\end{equation}
Gaussian domination, Lemma~\ref{lem:GD} and \eqref{eq:2-GD}, is then used on the uniform torus exactly as in Section~\ref{sec:source}.

\begin{proposition}\label{rb:prop-source}
In the setting of Theorem~\ref{thm:source}, for every pattern in $\mathcal T_\eps$ with $\eps\leq1/20$ and every $0<r\leq r_{B,M}$,
\[
H-E\ \geq\ J\sum_ih_i\eps_iS^a_i-CJ\sum_Q\ell_Q^2\sum_{i\in Q}h_i^2-C_MJkT\log^2T-C_{B,M}Jrk-C_1\eps JT^3k ,
\]
with $C$, $C_M$, $C_{B,M}$, $r_{B,M}$ independent of the pattern, $k$ and $L$.
\end{proposition}

\begin{proof}
The proof of Theorem~\ref{thm:source} applies with \eqref{rb:eq-compare} and \eqref{rb:eq-epscost} in place of \eqref{eq:2-compare}. In the telescoping each inserted cube costs one copy of the right side of \eqref{rb:eq-epscost}, which does not depend on the test field and hence not on the factor $m$ multiplying it. After averaging over the $m$ colours the new error is at most $C_1\eps JT^3k$.
\end{proof}

\subsection{The estimate on finitely many scales}\label{rb:subsec-seed}

In Lemma~\ref{lem:reset} the charge operator $D_Q$ and its integer spectrum are unchanged, the dimensionless hopping is weighted, and the two conjugations are defined as before, with all commutator bounds multiplied by powers of $(1+\eps)$. The compression of the second-order term to single occupation is $H_2^w=4\sum_{\langle ij\rangle\subset Q}w_{ij}(S_i\cdot S_j-\frac14)$, by the edge-by-edge computation of Section~\ref{rb:subsec-wall}. Since $\norm{\frac14H_2^w-\frac14H_2^1}\leq\sum_{ij}\abs{w_{ij}-1}\leq9\eps S^3$, where $H_2^1$ is the uniform operator on the open cube, the comparison state $\sigma$ on the uniform periodic cube satisfies
\begin{equation}\label{rb:eq-energy}
\frac{\langle H_0\rangle_\sigma-E_{0,S}}{S^3}\leq C\Bigl(\frac{\langle H_Q-E_Q\rangle}{JS^3}+r+S^{-1}\Bigr)+18\eps ,
\end{equation}
together with \eqref{eq:3-reset}. As noted in Section~\ref{rb:subsec-inventory}, the proof of Proposition~\ref{prop:finitewave} uses symmetry only for $\sigma$. Therefore Proposition~\ref{prop:finitewave} holds for every pattern in $\mathcal T_\eps$, with hypothesis
\begin{equation}\label{rb:eq-finitewave}
\frac{\langle H_Q-E_Q\rangle}{JS^3}+r+S^{-1}+C_2\eps\leq c_1b^{-2}
\end{equation}
for an absolute constant $C_2$, and with the same conclusion.

In the proof of Theorem~\ref{thm:seed}, the length estimate requires $C_2\eps\leq\frac12c_1b^{-2}$; since $S<256\ell\leq256T^{1/2}$ and $b\leq\kappa\sqrt S$, this holds when $\eps\leq cT^{-1/2}$. In the directional estimate, Proposition~\ref{rb:prop-source} applied to the $k$ enclosing boxes of side $2R+1$, $R=\lceil(C_*+10)T\rceil$, adds $C_1\eps J(2R+1)^3k$ to the right side of \eqref{eq:3-applied}, which is at most $JkT$ when
\[
\eps\leq\eps_1(T):=\min\Bigl\{\bigl(C_1(2(C_*+10)+3)^3T^2\bigr)^{-1},\,cT^{-1/2}\Bigr\}.
\]
The rest of the proof is unchanged. Thus Theorem~\ref{thm:seed} holds for every pattern in $\mathcal T_\eps$ provided $\eps\leq\eps_1(T)$ and $r$ is sufficiently small depending on $T$. The function $\eps_1$ does not depend on $r$, $L$, $k$, $m$, the positions or the pattern.

\subsection{Spin currents}\label{rb:subsec-currents}

In Theorem~\ref{thm:currents} the matrix representation and Lemma~\ref{lem:4-Gpos} hold as noted above, and the Poisson representation \eqref{eq:4-poisson} involves only the on-site projections with rate $U/2$ and the one-leg evolution with kinetic matrix $(t_{ij})$. The insertion norm, the exposure rule, the Dini argument and the moment bounds do not involve the hopping. The identity \eqref{eq:4-KZ} becomes
\[
[Z_j,[G/U,Z_i]]=-r_{ij}K_{ij},\qquad r_{ij}=t_{ij}/U\in[r(1-\eps),r(1+\eps)],
\]
and writing each hopping operator along a path with the coefficient $-r_{ij}^{-1}$ multiplies the total coefficient variation by at most $(1-\eps)^{-Cb}=\Ro$. The bound \eqref{eq:4-nested} holds with $C$ replaced by $(1+\eps)C$. In Section~\ref{sec:exchange} the averaging map uses the integer spectrum of $\ad_D$, which depends only on $D$; the rotation is built from the weighted hopping, and the norm bounds of Lemma~\ref{lem:5-tree} hold with an extra factor $(1+\eps)$. The leading term of the effective spin Hamiltonian is $4\sum w_{ij}(S_i\cdot S_j-\frac14)$, and the realized exchange is normalized by dividing by $8w_{ij}\geq8(1-\eps)^2$, so its order-zero term is again the oriented exchange, while the variation bounds of Lemmas~\ref{lem:5-primitive}--\ref{lem:5-program} change by bounded factors per primitive. The defect decay of Lemma~\ref{lem:5-defect} uses only $D$ and charge conservation. Hence all bounds of Sections~\ref{sec:currents} and~\ref{sec:exchange} hold uniformly over $\mathcal T_\eps$, $\eps\leq1/20$, including the uniformity of $R_0$ in $0<r\leq r_0$.

\subsection{Proof of Theorem~\ref{rb:thm-hubbard}}

We follow the order of choices in Section~\ref{subsec:8-init} and insert one step. The kernel, the charts and the constants $c_0$, $\theta$, $\eta$, $C_1$, $C_2$, $\sigma_0$, $D$ are chosen as there, then $S$, then $B$. Next we put
\[
\eps_0=\min\bigl\{\eps_1(T):\ T\in[S,B]\ \text{dyadic}\bigr\},
\]
which depends only on $S$, $B$ and absolute constants. Then $r_*$ is chosen small enough for Theorem~\ref{thm:currents}, Lemma~\ref{lem:angular}, and the finitely many applications of Theorem~\ref{thm:seed} with $T\in[S,B]$, now for all patterns in $\mathcal T_{\eps_0}$; this is possible because all these requirements depend on the hopping only through the bounds $(1\pm\eps_0)t$. Finally $L_*$ is chosen as in Section~\ref{subsec:8-init}; it does not depend on $r$. With these choices the proof of Section~\ref{subsec:8-main} holds as written. \qed

\subsection{The limit $U\to\infty$}\label{rb:subsec-limit}

Fix $L$ and a pattern in $\mathcal T_{\eps_0}$. Let $\mathcal S$ be the subspace of the half-filled space on which every site is singly occupied, $P$ its projection, and identify $\mathcal S$ with $(\C^2)^{\otimes N}$; the spin operators restrict to the usual spin-$\frac12$ operators. Put
\[
H_{\mathrm{eff}}=4\sum_{\langle xy\rangle}w_{xy}\bigl(S_x\cdot S_y-\tfrac14\bigr)\qquad\text{on }\mathcal S .
\]
The couplings are positive and live on the edges of a connected bipartite graph with sublattices of equal size, so by the Lieb--Mattis theorem \cite{LM62} $H_{\mathrm{eff}}$ has a unique ground state $\varphi$, of total spin zero. Let $g>0$ be its spectral gap.

\begin{lemma}\label{rb:lem-limit}
Let $\psiU$ be a normalized ground state of \eqref{rb:eq-H}. Then $\abs{\ip{\varphi}{\psiU}}\geq1-C_Lr/g$ for $0<r\leq r_L$, where $C_L$ and $r_L$ depend only on $L$ and $\eps_0$. In particular $q_N(U)$ converges, as $r\to0$ at fixed $L$, to the staggered structure factor of $\varphi$.
\end{lemma}

\begin{proof}
In units of $J$ we have $H/J=r^{-2}D+r^{-1}T^w$ on the half-filled space. We use three facts: (a) $DP=0$, and $D\geq1$ on the range of $1-P$ at half filling, since a configuration with a defect has as many holes as doublons and $D$ equals their number; (b) $T^w_0P=PT^w_0=0$, since a hop from a configuration in $\mathcal S$ creates a hole and a doublon; (c) with $S=(\ad_D)^{-1}T^w_*$ and $W=[S,T^w_0]+\frac12[S,T^w_*]$ one has $PWP=H_{\mathrm{eff}}$, by the computation of Section~\ref{rb:subsec-wall} applied to all edges. In finite dimension, Taylor's formula gives
\[
H':=e^{rS}(H/J)e^{-rS}=r^{-2}D+r^{-1}T^w_0+W+rR_r,\qquad\norm{R_r}\leq C_L\quad(0<r\leq1),
\]
because $[S,D]=-T^w_*$ cancels the term $r^{-1}T^w_*$ and turns the second-order terms into $W$. Let $e_0=\min\spec H'$ and $E_{\mathrm{eff}}=\min\spec H_{\mathrm{eff}}$. Testing $H'$ with $\varphi$ and using (a), (b), (c) gives $e_0\leq E_{\mathrm{eff}}+C_Lr$.

Let $\psi'=e^{rS}\psiU$, a ground state of $H'$, and write $\psi'=a+b$ with $a=P\psi'$ and $b=(1-P)\psi'$. By (a) and (b) the cross terms of $r^{-2}D$ and $r^{-1}T^w_0$ between $a$ and $b$ vanish, so
\[
e_0\ \geq\ r^{-2}\norm b^2-r^{-1}C_L\norm b^2+\ip a{Wa}-2C_L\norm b-C_L\norm b^2-C_Lr .
\]
Since $\ip a{Wa}=\ip a{H_{\mathrm{eff}}a}\geq E_{\mathrm{eff}}\norm a^2\geq E_{\mathrm{eff}}-\abs{E_{\mathrm{eff}}}\norm b^2$, comparison with the upper bound gives $\frac12r^{-2}\norm b^2\leq2C_L\norm b+2C_Lr$ for small $r$, hence $\norm b\leq C_Lr$, and then $\ip a{(H_{\mathrm{eff}}-E_{\mathrm{eff}})a}\leq C_Lr$. As $H_{\mathrm{eff}}-E_{\mathrm{eff}}\geq g(1-\lvert\varphi\rangle\langle\varphi\rvert)$ on $\mathcal S$, it follows that $g(\norm a^2-\abs{\ip\varphi a}^2)\leq C_Lr$ and $\abs{\ip\varphi{\psi'}}^2\geq1-C_Lr/g-C_L^2r^2$. Finally $\norm{\psiU-\psi'}\leq\norm{e^{rS}-1}\leq C_Lr$. The structure factor is a bounded quadratic form, invariant under phases, and $\sum_x\eps_xS^\alpha_x$ acts on $\mathcal S$ as the corresponding spin operator; this gives the convergence.
\end{proof}

\begin{proof}[Proof of Corollary~\ref{rb:cor-heisenberg}]
Given $J_{xy}\in[J(1-\eps_0),J(1+\eps_0)]$, put $t_{xy}=t\sqrt{J_{xy}/J}$. Then $t_{xy}\in[t(1-\eps_0),t(1+\eps_0)]$ and $4Jw_{xy}=4J_{xy}$, so $H_{\mathrm{eff}}$ is a positive multiple of $H^{\mathrm{Heis}}$ plus a constant and has the same ground state. Fix an even $L\geq L_*$. By Theorem~\ref{rb:thm-hubbard} the bound holds for $q_{L^3}(U)$ for all $0<r\leq r_*$, and $L_*$ does not depend on $r$. Letting $r\to0$ and using Lemma~\ref{rb:lem-limit} gives the bound for $\varphi$.
\end{proof}

\subsection{Remarks}\label{rb:subsec-remarks}

Lieb \cite{Lie99} observed that all proofs of long-range order for quantum Heisenberg models with continuous symmetry rely on infrared bounds, which require exact translation invariance, while the Peierls argument for discrete symmetries needs only lower bounds on the exchange energies, and asked for a robust proof. Theorem~\ref{rb:thm-hubbard} and Corollary~\ref{rb:cor-heisenberg} provide such a statement in a perturbative form. They give N\'eel order in the ground state for every pattern of couplings within a fixed relative distance $\eps_0$ of a uniform one, with a lower bound independent of the pattern. Translation invariance and reflection positivity are still used, but only for uniform comparison systems on boxes of bounded size. We do not obtain order for couplings with large relative fluctuations, and some restriction of this kind is necessary for the spin-$\frac12$ antiferromagnet, since strongly dimerized couplings produce a disordered valence-bond ground state. In dimensions $d\geq4$ the argument extends to small positive temperature (Part~V, Theorem~\ref{th:thm-robust} and Corollary~\ref{th:cor-heisenberg}); it does not cover positive temperature in $d=3$, other spins, or the classical Heisenberg model. Non-uniform on-site repulsions $U_x$ would require changing the averaging map of Section~\ref{subsec:5-sw}, which uses the integrality of charge differences; we do not pursue this.

For classical $O(2)$ ferromagnets, monotonicity of correlations in the couplings gives a robust form of order by comparison with the uniform case. Garban and Spencer \cite{GS22} proved continuous symmetry breaking for disordered classical models on the Nishimori line, without reflection positivity. For quantum models, Koteck\'y and Lees \cite{KL16} proved staggered order for an annealed site-diluted model, and Lees and Taggi \cite{LT20} established monotonicity properties of reflection-positive measures with applications to quantum spin systems; both rely on reflection positivity of the full system. We are not aware of a previous proof of long-range order for a quantum spin model with continuous symmetry and non-translation-invariant couplings.

%% file: part5_thermal.tex
\part{Positive temperature}

\section{N\'eel order at positive temperature in dimensions $d\geq4$}\label{th:sec}

In this part we run the method of Parts~I and~II in the thermal equilibrium state and prove Theorem~\ref{thm:thermal} and Corollary~\ref{cor:thermal}. Nothing in Parts~I--IV uses this part. We write $\theta>0$ for the temperature and $\beta=1/\theta$; the letter $T$ keeps its meaning as a cube side. We work with the grand-canonical Gibbs state at the particle-hole symmetric chemical potential, which is the usual half-filled thermal state.

Let $\mathcal F$ be the fermionic Fock space over $\Lam=(\Z/L\Z)^d$, $L$ even, and let $H_c=tT+UD$ be the operator \eqref{eq:2-fock} on $\mathcal F$, with $D=\frac12\sum_i(n_i-1)^2$. Put
\[
\omega_\beta=\frac{e^{-\beta H_c}}{\Tr_{\mathcal F}e^{-\beta H_c}},\qquad
q_N(U,\theta)=\frac1{N^2}\sum_{\alpha=1}^3\Tr\Bigl(\omega_\beta\Bigl(\sum_{x\in\Lam}\eps_xS^\alpha_x\Bigr)^2\Bigr).
\]
The particle-hole transformation $c_{i\sigma}\mapsto\eps_ic^\dagger_{i\sigma}$ preserves $H_c$ and maps $\mathcal N$ to $2N-\mathcal N$, so $\Tr(\omega_\beta\mathcal N)=N$. The state $\omega_\beta$ is invariant under global spin rotations and under time reversal.

\begin{theorem}\label{th:thm-main}
Let $d\geq4$. There are $U_0(d)<\infty$, $\theta_0(d)>0$ and $L_*(d)<\infty$ such that for every $U/t\geq U_0(d)$, every temperature $0<\theta\leq\theta_0(d)J$ and every even $L\geq L_*(d)$,
\[
q_{L^d}(U,\theta)\ \geq\ (0.06)^2\bigl(1-e^{-R^{d-2.3}}\bigr)-\frac9{4L^d},
\]
where $R$ is the largest power of two not exceeding $L$. In particular $\liminf_{L\to\infty}q_{L^d}(U,\theta)\geq 3/1000$.
\end{theorem}

As with every threshold in this paper, the constants are existential, with $\theta_0$ extremely small and $L_*$ extremely large. The lower bound $3/1000$ is the one of Theorem~\ref{thm:main} and does not depend on $\theta$. Theorem~\ref{thm:thermal} is Theorem~\ref{th:thm-main} together with its version for non-uniform hoppings, Theorem~\ref{th:thm-robust}, and Corollary~\ref{cor:thermal} is Corollary~\ref{th:cor-heisenberg}.

\emph{Structure of the proof.} Every ground-state energy estimate of Parts~I and~II is replaced by a free-energy estimate for the Gibbs state. For this we use three tools: the Gibbs variational principle, an identity for the free energy of a state obtained by tilting the Gibbs state with a positive diagonal operator (Lemma~\ref{th:lem-tilt}), and a thermal form of the local defect bound (Lemma~\ref{th:lem-local}). The estimate for spin currents becomes a bound on a logarithmic moment generating function, proved by running the interpolation of Section~\ref{sec:currents} on a periodic imaginary-time circle (Theorem~\ref{th:thm-currents}). The finite-scale input of Sections~\ref{sec:source} and~\ref{sec:seed} survives at temperatures $\theta\leq J B^{-C}$, which depend on the largest seed scale $B$. The main change is in the exponents of the multiscale induction: at positive temperature the probability that $k$ cells of side $R$ all fail can be bounded only by $\exp(-kR^{\alpha})$ with $\alpha<d-2$, because a thermal twist of the direction across a cell costs free energy of order $JR^{d-2}$. In dimension $d\geq4$ there is room to lower the exponent below $d-2$ while keeping it above $1$, which the induction needs; in $d=3$ there is not.

Throughout this part constants may depend on $d$. We use the notation of Parts~I and~II.

\subsection{Free energies}\label{th:subsec-free}

For a state $\rho$ on $\mathcal F$ (a density matrix) put
\[
\mathcal F_\theta(\rho)=\Tr(\rho H_c)-\theta S(\rho),\qquad S(\rho)=-\Tr\rho\log\rho,
\]
and $F_\theta=-\theta\log\Tr_{\mathcal F}e^{-\beta H_c}$. The Gibbs variational principle says $\mathcal F_\theta(\rho)\geq F_\theta$, with
\begin{equation}\label{th:eq-relent}
\mathcal F_\theta(\rho)-F_\theta=\theta\,D(\rho\Vert\omega_\beta),
\end{equation}
where $D$ is the relative entropy, and more generally, for a Hermitian $X$,
\begin{equation}\label{th:eq-gvp}
\Tr(\rho X)\leq\mathcal F_\theta(\rho)-F_\theta+\theta\log\frac{\Tr e^{-\beta(H_c-X)}}{\Tr e^{-\beta H_c}} .
\end{equation}
Thus an operator inequality $H_c-E\geq X-c$ of Parts~I and~II is replaced by a bound $\theta\log(\Tr e^{-\beta(H_c-X)}/\Tr e^{-\beta H_c})\leq c$, which then gives $\Tr(\rho X)\leq\mathcal F_\theta(\rho)-F_\theta+c$ for every state. Pressures $\theta\log\Tr e^{-\beta H}$ are $1$-Lipschitz in the operator norm of $H$, like ground energies, and they are additive over tensor products of commuting even operators on disjoint sets of sites.

In several places we tilt a state by a random diagonal operator. Let $\dd\alpha$ be a probability measure on a parameter space, $w$ a probability density with respect to it, and $\alpha\mapsto\rho_\alpha$ a measurable family of states on $\mathcal F$. We call the pair $\widetilde\rho=(w,(\rho_\alpha))$ an extended state, think of it as the classical-quantum state $\int\dd\alpha\,w(\alpha)\lvert\alpha\rangle\langle\alpha\rvert\otimes\rho_\alpha$, and define its free-energy excess with respect to the reference $\widetilde\omega=(1,(\omega_\beta))$ by
\begin{equation}\label{th:eq-ext}
\theta D(\widetilde\rho\Vert\widetilde\omega):=\theta D(w\Vert1)+\int w(\alpha)\bigl(\mathcal F_\theta(\rho_\alpha)-F_\theta\bigr)\dd\alpha,\qquad D(w\Vert1)=\int w\log w\,\dd\alpha\geq0 .
\end{equation}
For an operator $X$ on $\mathcal F$ write $\Tr(\widetilde\rho X)=\int w\Tr(\rho_\alpha X)\dd\alpha$. Applying \eqref{th:eq-gvp} to each $\rho_\alpha$ and integrating shows that \eqref{th:eq-gvp} holds for $\widetilde\rho$ with $\mathcal F_\theta(\rho)-F_\theta$ replaced by $\theta D(\widetilde\rho\Vert\widetilde\omega)$, since $D(w\Vert1)\geq0$. All states to which we apply the results below are even, that is, they commute with the fermion parity; this holds for $\omega_\beta$ and for its tilts by even operators.

\begin{lemma}[Diagonal tilt]\label{th:lem-tilt}
Let $\{\lvert q\rangle\}$ be an orthonormal basis of $\mathcal F$, let $K$ be a real function of $q$, regarded as a diagonal operator, and put $A=e^{K/2}$, $Z=\Tr(\omega_\beta A^2)$, $\rho=A\omega_\beta A/Z$. Write $p(q)=\langle q,\omega_\beta q\rangle$ and $p_K(q)=e^{K(q)}p(q)/Z$. Then
\[
\mathcal F_\theta(\rho)-F_\theta=-\frac1{2Z}\Tr\bigl(\omega_\beta[A,[A,H_c]]\bigr)+\theta D(\tau\Vert\omega_\beta),\qquad
\tau=\frac{\omega_\beta^{1/2}A^2\omega_\beta^{1/2}}Z,
\]
and $0\leq D(\tau\Vert\omega_\beta)\leq\sum_qp_K(q)\log\frac{p_K(q)}{p(q)}=\E_KK-\log\E e^K$, where $\E$ and $\E_K$ are expectations for $p$ and $p_K$. Moreover
\[
-\frac1{2}\Tr\bigl(\omega_\beta[A,[A,H_c]]\bigr)=-\frac12\sum_{p,q}(H_c)_{pq}\,(\omega_\beta)_{qp}\,(A_p-A_q)^2,\qquad
\abs{(\omega_\beta)_{qp}}\leq\sqrt{p(p)p(q)} .
\]
\end{lemma}

\begin{proof}
Put $X=Z^{-1/2}A\omega_\beta^{1/2}$. Then $\rho=XX^*$ and $\tau=X^*X$ have the same nonzero spectrum, so $S(\rho)=S(\tau)$. Since $\omega_\beta$ commutes with $H_c$, cyclicity gives $\Tr(\tau H_c)=Z^{-1}\Tr(\omega_\beta H_cA^2)=Z^{-1}\Tr(\omega_\beta\frac12(H_cA^2+A^2H_c))$, while $\Tr(\rho H_c)=Z^{-1}\Tr(\omega_\beta AH_cA)$. As $AH_cA-\frac12(H_cA^2+A^2H_c)=-\frac12[A,[A,H_c]]$, the energy difference is the stated commutator term, and $\mathcal F_\theta(\tau)-F_\theta=\theta D(\tau\Vert\omega_\beta)$ by \eqref{th:eq-relent}. For the entropy bound let $\sigma_q=\omega_\beta^{1/2}\lvert q\rangle\langle q\rvert\omega_\beta^{1/2}/p(q)$ for $p(q)>0$. Then $\omega_\beta=\sum_qp(q)\sigma_q$ and $\tau=\sum_qp_K(q)\sigma_q$, and the data-processing inequality for the classical-to-quantum channel $q\mapsto\sigma_q$ gives the bound. The matrix formula follows from $[A,[A,H_c]]_{pq}=(A_p-A_q)^2(H_c)_{pq}$, and the last inequality from positivity of $\omega_\beta$.
\end{proof}

The quantity $\E_KK-\log\E e^K$ is the classical relative entropy of the tilted law $p_K$ with respect to $p$. In applications $K$ will be a function of the outcomes of a product measurement, and the basis $\lvert q\rangle$ will be the product basis adapted to the measurement axes, as in Step~3 of the proof of Lemma~\ref{lem:angular}.

\begin{lemma}[Thermal local defect bound]\label{th:lem-local}
For every set $V$ of sites, every state $\rho$ on $\mathcal F$ and every $0<\theta\leq J$,
\[
\mathcal F_\theta(\rho)-F_\theta\ \geq\ \frac U4\sum_{i\in V}\Tr(\rho d_i)-CJ\abs V,\qquad d_i=(n_i-1)^2 .
\]
The same holds for extended states, with $\theta D(\widetilde\rho\Vert\widetilde\omega)$ on the left and $\Tr(\rho_\alpha d_i)$ averaged with $w$ on the right.
\end{lemma}

\begin{proof}
Let $T_V$ be the sum of the hopping terms incident to $V$ and $H'=H_c-tT_V$. In $H'$ the sites of $V$ are decoupled: $H'=H_{\Lam\setminus V}+\frac U2\sum_{i\in V}d_i$, with each term acting on its own sites. Its Gibbs state is a product, diagonal in the occupation numbers of the sites of $V$, while every term of $T_V$ changes such an occupation number; hence $\Tr(\omega'T_V)=0$ for the Gibbs state $\omega'$ of $H'$, and the variational principle gives $F_\theta\leq F'_\theta$. Let $H''=H_{\Lam\setminus V}$, acting trivially on $V$. A site of $V$ has two singly occupied states with $d_i=0$ and two defect states with $d_i=1$, so $F''_\theta=F'_\theta-\theta\abs V\log\frac{4}{2+2e^{-\beta U/2}}\geq F_\theta-\theta\abs V\log2$. Now for any state
\[
\mathcal F_\theta(\rho)=\Tr(\rho H'')-\theta S(\rho)+\frac U2\sum_{i\in V}\Tr(\rho d_i)+t\Tr(\rho T_V)\geq F''_\theta+\frac U2\sum_{i\in V}\Tr(\rho d_i)-t\abs{\Tr(\rho T_V)} .
\]
Each hopping term $K$ at an endpoint $i\in V$ has zero compression to single occupation at $i$, so $K=d_iK+(1-d_i)Kd_i$ and $\abs{\Tr(\rho K)}\leq C\Tr(\rho d_i)^{1/2}$ by the Cauchy--Schwarz inequality for the state. By bounded degree and Young's inequality $t\abs{\Tr(\rho T_V)}\leq\frac U4\sum_{i\in V}\Tr(\rho d_i)+C\frac{t^2}U\abs V$. Since $\theta\leq J$, the term $\theta\abs V\log2$ is absorbed in $CJ\abs V$. The extended version follows from \eqref{th:eq-ext}, since $D(w\Vert1)\geq0$.
\end{proof}

\begin{lemma}[Pieces]\label{th:lem-pieces}
Let $\rho$ be an even state. For a partition of $\Lam$ into pieces $P$ with $\mathcal A$ crossing edges, let $H_P$ be the Hubbard operator of $P$ with open boundary conditions on the Fock space of $P$, $F_{P,\theta}$ its free energy, and $\rho_P$ the marginal of a state $\rho$. Then for $0<\theta\leq J$
\[
\sum_P\bigl(\Tr(\rho_PH_P)-\theta S(\rho_P)-F_{P,\theta}\bigr)\leq2\bigl(\mathcal F_\theta(\rho)-F_\theta\bigr)+CJ\mathcal A,
\]
every summand on the left is nonnegative, and $\Tr(\rho_PH_P)-E_P\leq\Tr(\rho_PH_P)-\theta S(\rho_P)-F_{P,\theta}+\theta\abs P\log4$, where $E_P$ is the minimum of $H_P$ on the Fock space of $P$.
\end{lemma}

\begin{proof}
The product of the Gibbs states of the pieces gives the crossing hopping zero mean, so $F_\theta\leq\sum_PF_{P,\theta}$; subadditivity of the entropy for even fermionic states gives $S(\rho)\leq\sum_PS(\rho_P)$. The crossing hopping has expectation at most $Ct(\mathcal A\sum_i\Tr(\rho d_i))^{1/2}$ over the endpoints of crossing edges, which Lemma~\ref{th:lem-local} and Young's inequality bound by $\mathcal F_\theta(\rho)-F_\theta+CJ\mathcal A$. This gives the first claim. The summands are nonnegative by the variational principle for $H_P$, and the last claim follows from $F_{P,\theta}\leq E_P$ and $S(\rho_P)\leq\abs P\log4$.
\end{proof}

\subsection{Spin currents at positive temperature}\label{th:subsec-currents}

\begin{theorem}\label{th:thm-currents}
Let $d\geq4$, and let $C_0$, $W_0$, $A$, the labels $e$, the operators $Q_e$, $Q=\sum_eQ_e$, the number $M$ of labels and the time $\tau$ be as in Theorem~\ref{thm:currents} and its $d$-dimensional form in Section~\ref{d4:sec-currents}, and put $\tau_\theta=\beta/\lceil\beta/\tau\rceil\in[\frac{12}{13}\tau,\tau]$. There are $R_0$, $r_0$ and $W_*(R)=\Ro$, depending only on $C_0$, $W_0$, $A$ and $d$, such that for $R\geq R_0$, $0<r\leq r_0$ and every $0<\theta\leq J$,
\begin{equation}\label{th:eq-currents}
\theta\log\frac{\Tr_{\mathcal F}e^{-\beta(H_c-hQ/\tau_\theta)}}{\Tr_{\mathcal F}e^{-\beta H_c}}\ \leq\ \frac M{\tau_\theta}\bigl(hR^{-A-1}+h^2W_*(R)\bigr).
\end{equation}
Consequently, for every state $\rho$ on $\mathcal F$ and for every extended state,
\begin{equation}\label{th:eq-currents-state}
h\,\abs{\Tr(\rho Q)}\ \leq\ \tau_\theta\bigl(\mathcal F_\theta(\rho)-F_\theta\bigr)+M\bigl(h^2W_*(R)+hR^{-A}\bigr).
\end{equation}
\end{theorem}

The second statement follows from the first by \eqref{th:eq-gvp} with $X=hQ/\tau_\theta$, multiplied by $\tau_\theta$, and by replacing every $T_e$ by $-T_e$. For the first we follow Section~\ref{sec:currents} with three changes.

\emph{(i) The time circle.} Since $\theta\leq J$ and $\tau\leq s/J$ with $s\leq1/13$ for $R\geq R_0$, we have $\beta\geq13\tau$. Put $n=\lceil\beta/\tau\rceil\geq13$. We run the constructions of Sections~\ref{sec:currents} and~\ref{sec:exchange} with $\tau_\theta=\beta/n$ in place of $\tau$, that is, with $s$ replaced by $s'=s\tau_\theta/\tau\in[\frac{12}{13}s,s]$. The parameter $s$ enters those constructions only through the bounds $s\leq1$ (for instance $U\tau=s\leq1$ in the error bounds of Section~\ref{subsec:4-construction}), through $\log(1/s)$ (polylogarithmic in all choices of Section~\ref{d4:sec-currents}), and through lower bounds of the form $\ell_0\geq cs\omega$ whose constants may be decreased by the factor $\frac{12}{13}$; so every estimate holds with $s'$ and the same thresholds. Below we write $\tau$ for $\tau_\theta$. We divide the circle $\R/\beta\Z$ into the $n$ cells of length $\tau$, all of which are interior: the neighbourhoods $j-6,\dots,j+6$ are taken modulo $n$. Since $n\geq13$ they do not wrap onto themselves. The Poisson records are taken on the circle, and the transfer $R_{\lambda,\eta;Z}$ is the ordered product around the circle starting at time $0$. With the functions $\varphi_{ej}$ constructed as in Sections~\ref{sec:currents} and~\ref{sec:exchange} for every cell $j\in\Z/n\Z$, we put
\[
F_{\mathrm{tr}}(\lambda)=\sup_{Y,Z,f}e^{-a(\lambda)c(Y,Z)}\frac{\abs{\Tr_{\mathcal M}B_\lambda(Y,Z,f)}}{\Tr_{\mathcal M}e^{-\beta G}},
\]
with $B_\lambda$ as in \eqref{eq:4-sup}, $G=H_c-E_U$ on $\mathcal M=\mathcal F$, and $\Tr_{\mathcal M}$ the trace of operators on $\mathcal M$; for a map $X\mapsto AXB^\dagger$ it equals $\Tr A\,\overline{\Tr B}$. By cyclicity of the trace, an insertion may be moved across the time $0=\beta$; no fermionic sign arises since the trace is the ordinary trace of an operator on $\mathcal M$.

\emph{(ii) The initial bound.} We claim $F_{\mathrm{tr}}(0)\leq1$. Fix a test. By the convexity built into the insertion norm it suffices to take each insertion $z\in Z$ of the form $X\mapsto\sum_jA_{z,j}XB_{z,j}^\dagger$ with $\norm{\mathcal A_z},\norm{\mathcal B_z}\leq1$, where $\mathcal A_z X=\sum_jA_{z,j}XA_{z,j}^\dagger$ and $\mathcal B_z$ is defined likewise, the norms being operator norms on $\mathcal M$. For a fixed record $\eta$ the transfer then has the form $X\mapsto\sum_J\mathbf A_{\eta,J}X\mathbf B_{\eta,J}^\dagger$, where $J$ runs over the choices of one index $j$ for each insertion and $\mathbf A_{\eta,J}$, $\mathbf B_{\eta,J}$ are the ordered products of the one-leg transfers $V$, the projections $n_i$ or $1-n_i$ prescribed by the record, and the $A_{z,j}$, respectively the $B_{z,j}$. The same projections and the same $V$ act on both legs. Hence
\[
\abs{\Tr_{\mathcal M}B_0(Y,Z,f)}\leq\int\sum_J\abs{\Tr\mathbf A_{\eta,J}}\abs{\Tr\mathbf B_{\eta,J}}\dd\nu(\eta)\leq\Bigl(\int\sum_J\abs{\Tr\mathbf A_{\eta,J}}^2\dd\nu\Bigr)^{1/2}\Bigl(\int\sum_J\abs{\Tr\mathbf B_{\eta,J}}^2\dd\nu\Bigr)^{1/2},
\]
using $\abs{fe^{\ii h\Phi}}\leq1$. Now $\sum_J\abs{\Tr\mathbf A_{\eta,J}}^2$ is the $\mathcal M$-trace of the record transfer in which each insertion $z$ is replaced by $\mathcal A_z$, and integrating over the records reassembles the semigroup: the integral equals $\Tr_{\mathcal M}(e^{-u_mG}\mathcal A_{z_m}e^{-u_{m-1}G}\cdots\mathcal A_{z_1}e^{-u_0G})$ with the time gaps $u_i\geq0$ summing to $\beta$ (the first and last gap joined around the circle). Since $e^{-u_iG}\geq0$ on $\mathcal M$, H\"older's inequality for traces gives
\[
\abs{\Tr_{\mathcal M}\bigl(e^{-u_mG}\mathcal A_{z_m}\cdots\mathcal A_{z_1}e^{-u_0G}\bigr)}\leq\prod_z\norm{\mathcal A_z}\prod_i\norm{e^{-u_iG}}_{\beta/u_i}\leq\Tr_{\mathcal M}e^{-\beta G},
\]
where $\norm{\cdot}_p$ is the Schatten norm and $\norm{e^{-uG}}_{\beta/u}=(\Tr e^{-\beta G})^{u/\beta}$. The same holds for the $\mathbf B$ factor, and the claim follows. Nothing here uses half filling. The trace is over all of $\mathcal M=\mathcal F$, and the insertions need not conserve particle numbers.

\emph{(iii) Regularity and the conclusion.} At fixed $n$ and volume the $\lambda$-derivatives of $B_\lambda$ are bounded uniformly over tests, as in Section~\ref{subsec:4-interp}, and $\abs{\cdot}$ is $1$-Lipschitz, so $F_{\mathrm{tr}}$ is Lipschitz. A positive lower bound for $F_{\mathrm{tr}}$ on $[0,1]$ is obtained by exposing all site-cell pairs and choosing $f$ to cancel the phase: then $B_\lambda=e^{-\beta(G-\lambda hQ/\tau)}$, whose trace is positive since $G-\lambda hQ/\tau$ is self-adjoint, so $F_{\mathrm{tr}}(\lambda)\geq e^{-a\,n\abs\Lam}\Tr e^{-\beta(G-\lambda hQ/\tau)}/\Tr e^{-\beta G}>0$. Intermediate traces of tests need not be positive, but only their absolute values enter.

We now check that the remaining steps of Sections~\ref{sec:currents} and~\ref{sec:exchange}, and of their $d$-dimensional form in Section~\ref{d4:sec-currents}, apply to $F_{\mathrm{tr}}$. Every estimate there after Section~\ref{subsec:4-interp} has the following form: a test $B_\lambda(Y,Z,f)$, possibly with one additional insertion or record function, is written by an exact linear identity as a finite sum, a record integral, or a combination with real (Chebyshev or Lagrange) weights of other tests, each of which carries additional exposures or insertions of explicitly bounded cost, and each of these is bounded by the supremum through the exposure rule. This includes the exposure rule itself, the omission of nearby phases, the moving identity \eqref{eq:4-move} and the Mecke identities, the Chebyshev extrapolation, the local replacement estimate \eqref{eq:4-replace}, the constructions on the time scales $s/U$ and $s/J$, the clipped estimator of Section~\ref{d4:subsec-clip}, and the defect decay \eqref{eq:5-decay}. Since $B\mapsto\abs{\Tr_{\mathcal M}B}$ is a seminorm, every such estimate holds without change with $\abs{\Tr_{\mathcal M}\cdot}/\Tr_{\mathcal M}e^{-\beta G}$ in place of $\opnorm{\cdot}$. The zero-temperature text uses operator-norm or vector structure in exactly five places: the absolute convergence of the Poisson series at fixed volume (end of Section~\ref{subsec:4-legs}), which carries over since $\abs{\Tr_{\mathcal M}B}\leq\dim\mathcal M\,\opnorm B$; the initial bound $F(0)\leq1$ by the block argument, replaced by (ii); the a~priori bound $\opnorm{B_\lambda}\leq\exp(nh\sum_e\insnorm{Q_e})$ and the invertibility of the unweighted evolution used for the Dini argument, replaced by the Lipschitz bound and the positive lower bound above (the a~priori bound remains a true operator-norm fact and gives $\abs{\Tr_{\mathcal M}B_\lambda}\leq\dim\mathcal M\cdot\opnorm{B_\lambda}$ at fixed volume); the passage $n\to\infty$ to the top of the spectrum, which is not needed; and the sentence ``we take adjoints'' at the end of the proof of \eqref{eq:5-decay}, where the adjoint of a test is not a test and we use instead the alternative given there, integrating the equation with $+\frac12\mathcal W_{A^*}$ backwards from the later endpoint. On the circle an insertion is moved across the seam $0=\beta$ by cyclicity. Since all cells are interior, the boundary terms (ii) of the proof of Theorem~\ref{thm:currents} are absent, and the Dini bound \eqref{eq:4-dini} becomes $D^+F_{\mathrm{tr}}\leq nM(hR^{-A-1}+h^2\Ro)F_{\mathrm{tr}}$. Integrating, $F_{\mathrm{tr}}(1)\leq\exp(nM(hR^{-A-1}+h^2\Ro))$, and $F_{\mathrm{tr}}(1)\geq\Tr e^{-\beta(G-hQ/\tau)}/\Tr e^{-\beta G}$ by the test with $Y=\emptyset$, $Z=\emptyset$, $f=1$. Taking logarithms and multiplying by $\theta=\beta^{-1}=(n\tau_\theta)^{-1}$ gives \eqref{th:eq-currents}. \qed

\subsection{The finite-scale input}\label{th:subsec-seed}

\begin{theorem}\label{th:thm-source}
In the setting of Theorem~\ref{d4:thm-source}, for every $0<\theta\leq J$, every $0<r\leq r_{B,M}$ and every state $\rho$ on $\mathcal F$,
\[
\mathcal F_\theta(\rho)-F_\theta\geq J\sum_ih_i\eps_i\Tr(\rho S^a_i)-CJ\sum_Q\ell_Q^2\sum_{i\in Q}h_i^2-C_MJkT^{d-2}\log^2T-C_{B,M}Jrk-C\theta kT^de^{-cJ/\theta},
\]
with the constants of Theorem~\ref{d4:thm-source} and $C,c$ depending only on $d$ and $M$, and similarly for extended states. For $\theta\leq cJ/\log T$ the last term is at most $JkT^{d-2}$; for $T\leq B$ this holds once $\theta\leq JB^{-2}$.
\end{theorem}

\begin{proof}
We follow Section~\ref{d4:sec-source}, which follows Section~\ref{sec:source}, and list the changes. The pressures $P_\beta$ there are thermal objects already, and the target \eqref{d4:eq-source} is replaced, through \eqref{th:eq-gvp}, by the bound $\theta\log(\Tr e^{-\beta(H_c-F)}/\Tr e^{-\beta H_c})\leq$ (the error terms) for the colour fields $F$; we do not pass to the half-filled space, so Lemma~\ref{lem:fockmin} is not used. Lemma~\ref{lem:stability}, Lemma~\ref{d4:lem-imagrot} with the defect bound \eqref{d4:eq-defect}, and the mixed-derivative bound are proved at finite $\beta$ on the full Fock space at chemical potential $U/2$, which is our ensemble; for $\theta\leq J$ their constants are unchanged up to a factor two. The wall comparison is applied at the given $\beta$, with error $C(J+\theta)T^{d-2}\log^2T$ per cube.

Three steps were carried out in ground states and are replaced as follows. First, the increments containing the strong transverse field $A$ are compared by the Peierls--Bogoliubov inequality: $P_\beta(V+A+F)-P_\beta(V+A)$ lies between the expectations of $F$ in the Gibbs states of $V+A$ and $V+A+F$; the thermal defect bound gives the same bound $C_MJT^{-3}$ for these expectations, with $\theta\log4$ added to the polarization deficit. Second, the comparison of the rotated and replaced operators, \eqref{eq:2-SW} with \eqref{eq:2-replaced}, uses the Peierls--Bogoliubov inequality in both directions, with defect probabilities $O(r^2(1+\theta/J))$ from \eqref{d4:eq-defect} in both Gibbs states; for the rotated state the bound $\norm{d_ie^{rS}\omega^{1/2}}_2\leq\norm{d_i\omega^{1/2}}_2+Cr$ is used in the Hilbert--Schmidt norm. Third, the compression to the polarized wall (Lemma~\ref{d4:lem-schur}) is replaced by the local argument below. Finally the full replacement on the reference torus selects the all-singles sector up to a factor: configurations with defect set $A$ have relative weight at most $e^{-\beta(U/2-CJ-MJ)\abs A}$, so summing over $A$ changes the logarithm of the reference trace by at most $(12T)^de^{-U/(4\theta)}$, an error per cube. Gaussian domination, Lemma~\ref{lem:GD}, is the thermal inequality of Dyson, Lieb and Simon, and its proof gives \eqref{eq:2-GD} at every $\beta$. The colouring and telescoping argument is a statement about increments of pressures and is unchanged; each cube contributes one error.

\emph{Compression at positive temperature.} We use the notation of Lemma~\ref{d4:lem-schur}: $H_0=H_{\mathrm{int}}+H_{\mathrm{wall}}+H_{\mathrm{ext}}$, and $Y=\sum_{e\in X}Y_e$ with $Y_e=-4JP_e^{\mathrm{s}}$ the singlet projections on the edges $e$ incident to the wall $W$, $\norm{Y_e}\leq4J$; these are the only terms that do not commute with the projections $P_j$ onto the polarized state at the wall sites $j\in W$, since $UD$, the wall fields and the remaining fields act diagonally there. Put $Q_j=1-P_j$ and, for an edge $e$, $P_e=\prod_{j\in e\cap W}P_j$, so that $1-P_e\leq\sum_{j\in e\cap W}Q_j$. Writing $Y_e-P_eY_eP_e=P_eY_e(1-P_e)+(1-P_e)Y_eP_e+(1-P_e)Y_e(1-P_e)$, we have for every $\epsilon>0$
\[
Y_e\geq P_eY_eP_e-\epsilon\norm{Y_e}^2-(\epsilon^{-1}+\norm{Y_e})(1-P_e)\geq P_eY_eP_e-16\epsilon J^2-(\epsilon^{-1}+4J)\sum_{j\in e\cap W}Q_j .
\]
Each wall site lies on at most $2d$ edges. The local wall operator $Ud_j/2-2b_jX_j$ has eigenvalue $-b_j$ on the polarized state, $+b_j$ on the other single state and $U/2\geq0$ on defects, so $H_{\mathrm{wall}}\geq\min\spec H_{\mathrm{wall}}+2b\sum_{j\in W}Q_j$ with $b=\Delta_W/2$. Choosing $\epsilon^{-1}=b/(4d)$ and using $8dJ\leq b/2$ we obtain
\[
H_0+Y\geq H_{\mathrm{eff}}-CJ^2\abs W/b,\qquad H_{\mathrm{eff}}=H_{\mathrm{int}}+H_{\mathrm{ext}}+H_{\mathrm{wall}}-b\sum_{j\in W}Q_j+\sum_{e\in X}P_eY_eP_e .
\]
Every term of $H_{\mathrm{eff}}$ commutes with every $P_j$: for $j\in e$ because $P_jP_e=P_e$, and otherwise because the supports are disjoint. Decompose $\mathcal F$ according to the set $\sigma\subset W$ of flipped wall sites, $\Pi_\sigma=\prod_{j\in\sigma}Q_j\prod_{j\in W\setminus\sigma}P_j$, $\Pi=\Pi_\emptyset$. On the range of $\Pi_\sigma$ the terms $P_eY_eP_e$ with $e\cap\sigma\neq\emptyset$ vanish, each flipped site has three states with local energy at least $b$ above the polarized one, and the remaining operator coincides with the compression $\Pi H_{\mathrm{eff}}\Pi$ with the at most $2d\abs\sigma$ terms $P_eY_eP_e$ meeting $\sigma$ removed, which changes the pressure by at most $8dJ\abs\sigma$. Hence
\[
\Tr e^{-\beta(H_0+Y)}\leq e^{\beta CJ^2\abs W/b}\sum_{\sigma\subset W}3^{\abs\sigma}e^{-\beta(b-8dJ)\abs\sigma}\Tr_\Pi e^{-\beta\Pi H_{\mathrm{eff}}\Pi}\leq e^{\beta CJ^2\abs W/b}\bigl(1+3e^{-\beta b/2}\bigr)^{\abs W}\Tr_\Pi e^{-\beta\Pi(H_0+Y)\Pi},
\]
since $\Pi H_{\mathrm{eff}}\Pi=\Pi(H_0+Y)\Pi$, as $\Pi P_e=\Pi$. Conversely $\Tr_\Pi e^{-\beta\Pi(H_0+Y)\Pi}\leq\Tr e^{-\beta(H_0+Y)}$, by the variational principle with the Gibbs state of the compression as trial state. With $b\geq cJT^{2d+4}$ and $\abs W\leq CT^{d-1}$ the difference of the logarithms, multiplied by $\theta$, is at most $CJT^{-d-5}+C\theta T^{d-1}e^{-cJT^{2d+4}/\theta}$ per cube, and it is included in the stated errors. After the compression the trace factorizes exactly into the interior and exterior of the wall, and the remaining steps of Section~\ref{d4:sec-source} are identities between pressures.
\end{proof}

\begin{theorem}\label{th:thm-seed}
Theorem~\ref{d4:thm-seed} holds for the law of the product measurement in the Gibbs state $\omega_\beta$, with the same constants $c_0=0.07$, $c$ and tail $\exp(-cm\ell^{d-2+0.2})$, for all temperatures $0<\theta\leq c_*JT^{-1/2}$, with a constant $c_*=c_*(d)>0$, and $r$ sufficiently small depending on $T$.
\end{theorem}

\begin{proof}
We go through Section~\ref{d4:sec-seed}, which follows Section~\ref{sec:seed}. The measurement is defined on the whole local space of a site, so its law in $\omega_\beta$ is defined, and the one-site means are $\eps_xS_x$ in every state. The local bound \eqref{eq:3-local} and the partition bound \eqref{eq:3-partition} are replaced by Lemmas~\ref{th:lem-local} and~\ref{th:lem-pieces}; the $d$-dimensional reset bound \eqref{d4:eq-reset} and Proposition~\ref{d4:prop-finitewave} concern arbitrary states and use only their energy excess, which Lemma~\ref{th:lem-pieces} bounds by the free-energy excess plus $\theta\log4$ per site. The hypothesis of Proposition~\ref{d4:prop-finitewave}, an energy excess per site at most $c_1b^{-2}$, therefore requires in addition $\theta\leq c\,Jb^{-2}$, which holds since $b\leq\kappa S^{1/d}\leq CT^{1/(2d)}$.

The tilt \eqref{eq:3-tilt} uses the ground-state equation. At positive temperature we apply Lemma~\ref{th:lem-tilt}, which is valid in any orthonormal basis, in an eigenbasis of the operator $Z=\sum_Bb^dA_B$ there, with $K=-uZ$, and put $\rho_u=e^{-uZ/2}\omega_\beta e^{-uZ/2}/\Tr(\omega_\beta e^{-uZ})$. Since $AH_cA-\frac12(A^2H_c+H_cA^2)=A\bigl(H_c-\cosh(\tfrac u2\ad_Z)H_c\bigr)A$ for $A=e^{-uZ/2}$, the oscillation term of the lemma is exactly the right side of \eqref{eq:3-tilt} with the expectation taken in $\rho_u$, and it is bounded by the commutator estimate of Section~\ref{sec:seed}. The entropy term is $\theta D$ with $D\leq u\E_pZ\leq\frac34u\abs V$, by Lemma~\ref{th:lem-tilt}, Jensen's inequality and $0\leq A_B\leq\frac34$. Write $x$ for the oscillation term divided by $J\abs V$. With Lemma~\ref{th:lem-local} the quadratic inequality of Section~\ref{sec:seed} becomes $x\leq Cu^2\sqrt{1+x+\theta/J+\theta u/J}$, hence $x\leq C'u^2$ for $\theta\leq J$, and the normalized free-energy excess of $\rho_u$ is at most $C'u^2+\frac34\theta u/J$. In the Markov step this enters together with the thermal energy $\theta\log4$ per site from Lemma~\ref{th:lem-pieces}; both are below the hypothesis $c_1b^{-2}$ of Proposition~\ref{d4:prop-finitewave} when $\theta\leq cJb^{-2}$, since $u\leq c/b\leq1$. The Chernoff identity $-\partial_u\log\Tr(\omega_\beta e^{-uZ})=\Tr(\rho_uZ)$ and the factorization of the joint law of the cell measurements hold for the mixed state $\omega_\beta$ without change, as does the Hoeffding step, since the $U(1)$-averaged one-site effects are functions of $S^3_x$ and $n_x$.

In the directional estimate the tilted state is $\phi=e^{uY/2}\omega_\beta e^{uY/2}/\Tr(\omega_\beta e^{uY})$ with $u=c_5j^{d-1}a$, and Theorem~\ref{th:thm-source} replaces the operator inequality \eqref{d4:eq-applied}: $\mathcal F_\theta(\phi)-F_\theta\geq Jh\Tr(\phi Y)-CJnh^2j^{2-d}-CJkT^{d-2}\log^2T-$(errors per enclosing box), with $h=c_4j^{d-2}a$. By Lemma~\ref{th:lem-tilt} the left side is the oscillation term, bounded as at zero temperature, plus $\theta$ times a relative entropy at most $u\Tr(\phi Y)-\log\Tr(\omega_\beta e^{uY})\leq u\Tr(\phi Y)$, since $\Tr(\omega_\beta Y)=0$ by spin-flip symmetry. Since $\theta u\leq\frac12Jh$ when $\theta\leq(c_4/2c_5)J/j$, this entropy term is absorbed by half the gain, and the contradiction of Section~\ref{d4:sec-seed} goes through. As $j\leq S/2<128\ell\leq128T^{1/2}$, the condition holds for $\theta\leq c_*JT^{-1/2}$. The assembly is a statement about the measurement law and is unchanged. All requirements on $r$ and $\theta$ concern the fixed range of scales up to $CT$ and do not depend on $k$, $m$ or $L$.
\end{proof}

The restriction $\theta\leq c_*JT^{-1/2}$ is forced by the form of the seed estimate. The seed tail $\exp(-cm\ell^{d-2+0.2})$ can hold only if it is not smaller than the thermal Gaussian tail $\exp(-cm\ell^{d-2}J/\theta)$, that is, only if $\ell^{0.2}\lesssim J/\theta$, and $\ell\leq T^{1/2}$ in the seed. Since the seed is used only for $T\leq B$, a fixed but very large scale, it suffices to take $\theta\leq c_*JB^{-1/2}$.

\subsection{Angular tests at positive temperature}\label{th:subsec-angular}

We use the notation of Section~\ref{d4:sec-angular} and the following exponents:
\begin{equation}\label{th:eq-exponents}
\gamma=d-2.2,\qquad \alpha_L=d-2.25,\qquad t_*=\frac{R^{\gamma}}{\tau_R},\qquad \mathcal P=R^{-1.15}\sum_e\int_{\Omega_e}\int\zeta_e(u_s(x))\,\dd\nu_e(s)\,\dd x,
\end{equation}
with $h=R^{-11/10}$ and $\tau_R=(\log R)^{-4}$ as before. Compared with Part~II, the tilt and the tail exponent are lowered below $d-2$, and the penalty weight is lowered from $R^{-0.92}$ to $R^{-1.15}$.

\begin{lemma}\label{th:lem-angular}
Lemma~\ref{d4:lem-angular} holds for the law of the product measurement in $\omega_\beta$, for every $0<\theta\leq J$, with the tail $\exp(-kR^{d-2+0.035})$ replaced by $\exp(-kR^{\alpha_L})$. The thresholds are independent of $\theta$, $k$, $L$, the positions and the signs.
\end{lemma}

\begin{proof}
Step~1 is unchanged. In Step~2 we use $t_*$ and $\mathcal P$ from \eqref{th:eq-exponents}. On the event $\mathcal A$ the penalty is at most $R^{-1.15}CkR^{d-1.1}=CkR^{d-2.25}$, so if the probability exceeds $\exp(-kR^{\alpha_L})$ then
\[
\log Z\geq ck\tau_Rt_*-kR^{\alpha_L}-CkR^{d-2.25}\geq\tfrac c2kR^{\gamma}
\]
for large $R$, since $\gamma>\alpha_L$. The consequences \eqref{d4:eq-tilt} hold with $\E_K\mathcal P\leq Ckt_*$ and $\sum_e\int\int\E_K\zeta_e\leq Ckt_*R^{1.15}=kR^{d-1.05+o(1)}$.

Step~3: the trial state is the extended state $\widetilde\rho=Z^{-1}\int\dd\alpha\,\lvert\alpha\rangle\langle\alpha\rvert\otimes A_\alpha\omega_\beta A_\alpha$ with $A_\alpha=e^{K_\alpha/2}$, in the product basis adapted to the axes $\alpha$. Sampling $\alpha$ and a basis vector from it realizes the tilted law $\E_K$, exactly as at zero temperature. Put $\Delta=\theta D(\widetilde\rho\Vert\widetilde\omega)$.

Step~4: the primitive part of the score oscillates by at most $Ct_*R^{-d}=R^{-2.2+o(1)}$ and the penalty by at most $R^{-1.15+o(1)}(\bar\zeta_i+R^{-M_0})$, so $S_4=\sum_i\E_K\omega_i^4\leq kR^dR^{4(\gamma-d)}+R^{-3.45+o(1)}Ckt_*\leq kR^{d-5.65+o(1)}$.

Step~5: by \eqref{th:eq-ext}, Lemma~\ref{th:lem-tilt} for each $\alpha$, and $D(w\Vert1)=\E_KK-\log Z$ for the density $w$ of $\alpha$ (which combines with the per-$\alpha$ classical entropies into the classical relative entropy of the joint tilted law),
\[
\Delta=\mathcal D_{\mathrm{osc}}+\theta D_{\mathrm{cl}},\qquad 0\leq D_{\mathrm{cl}}\leq\E_KK-\log Z\leq\E_KK\leq Ckt_*,
\]
where $\mathcal D_{\mathrm{osc}}=-\frac1{2Z}\int\Tr(\omega_\beta[A_\alpha,[A_\alpha,H_c]])\dd\alpha$. In the matrix formula of Lemma~\ref{th:lem-tilt} only hopping entries contribute, $\abs{(\omega_\beta)_{qp}}\leq\sqrt{p(p)p(q)}$, and $(A_p-A_q)^2\leq C\abs{K_p-K_q}^2A_pA_q$ for $\abs{K_p-K_q}\leq1$; hence $A_pA_q\sqrt{p(p)p(q)}/Z=\sqrt{p_K(p)p_K(q)}$ takes the place of $\overline{F_p}F_q$ in Step~5 of the proof of Lemma~\ref{lem:angular}. The Cauchy--Schwarz argument of that step, with Lemma~\ref{th:lem-local} for the extended state in place of \eqref{eq:3-local}, gives
\[
\mathcal D_{\mathrm{osc}}^2\leq CJS_4\bigl(\Delta+CJV_*\bigr),\qquad V_*=kR^d .
\]
Since $\theta D_{\mathrm{cl}}\leq CJkt_*\leq JV_*$, this yields $\mathcal D_{\mathrm{osc}}\leq CJ(S_4V_*)^{1/2}+CJS_4\leq JkR^{d-2.82+o(1)}$, and
\[
\Delta\leq JkR^{d-2.82+o(1)}+\theta kR^{d-2.2+o(1)} .
\]

Step~6: the tilted mean error for tests of the first kind, divided by $k$, is at most $C(kbR^{d-1})^{-1}\cdot kR^{d-1.05+o(1)}=R^{-0.05+o(1)}=o(\tau_R)$; for tests of the second kind the prefactor is $C/(kR^d)$. The rest of Step~6 is unchanged.

Step~7: now $\sup\abs{\Delta_z}\leq R^{-1.15+o(1)}$, $V_*^{-1}\sum_z\E_K\abs{\Delta_z}\leq R^{-2.2+o(1)}$, hence $V_*^{-1}\sum_z\E_K\abs{\Delta_z}^2\leq R^{-3.35+o(1)}$, and the frozen-score error is at most $R^{-1.67+o(1)}$. The commutation of $e^{K^{(z)}_\alpha/2}$ with the local quantized symbol is unchanged, and the equality of unnormalized means holds with $\omega_\beta$ in place of $\lvert\psiU\rangle\langle\psiU\rvert$, by the same averaging over the local measurement.

Step~8 is unchanged.

Step~9: we apply \eqref{th:eq-currents-state} to the extended state $\widetilde\rho$ and the operators $Q_a$. With $\tau\leq1/J$,
\[
V_*^{-1}\Bigl|\sum_z\Tr(\widetilde\rho\,\widehat\Phi_z)\Bigr|\leq C\frac{\Delta}{JhV_*}+R^{-1.1+o(1)}\leq R^{-1.72+o(1)}+\frac\theta JR^{-1.1+o(1)}+R^{-1.1+o(1)} .
\]
With the frozen-score error and \eqref{eq:6-symbols} we obtain $\frac1k\E_K\sum_eY_e\leq\frac Rb(1+\theta/J)R^{-1.1+o(1)}+o(\tau_R)=o(\tau_R)$, contradicting \eqref{d4:eq-tilt}.
\end{proof}

\subsection{The induction at positive temperature}\label{th:subsec-induction}

We keep the deterministic part of Section~\ref{d4:sec-scales}, Lemma~\ref{d4:lem-grids} and Lemma~\ref{d4:lem-alternative}, unchanged; they contain no state. We also keep the two counting exponents of Part~II,
\[
\alpha'_d=d-2+\frac1{20d},\qquad \beta_d=d-2+\frac1{10d},
\]
which govern the number of bad subcells: $\beta_d$ in the count hypothesis of Lemma~\ref{d4:lem-grids}, and $\alpha'_d$ for the families selected in the first alternative. Only the exponent of the probability changes: in place of \eqref{d4:eq-prob} we prove
\begin{equation}\label{th:eq-prob}
\Prob(\text{every cell fails its condition})\leq\exp(-kR^{\alpha_p}),\qquad \alpha_p=d-2.3,
\end{equation}
for $k$ specified disjoint cells of side $R>B$, and the index-zero bounds of Section~\ref{d4:subsec-init} on $[S,B]$ with their exponent $\alpha'_d$, for families with $k\geq k_0(T/R)^{\alpha'_d}$, exactly as in Part~II.

\emph{Index zero.} For dyadic $T\in[S,B]$ the proof of Section~\ref{d4:subsec-init} carries over without change, with Theorem~\ref{th:thm-seed} in place of Theorem~\ref{d4:thm-seed}, and with Lemma~\ref{d4:lem-angular} replaced by the following version at scales $R\leq B$: the proof of Lemma~\ref{th:lem-angular} with the zero-temperature exponents of Section~\ref{d4:sec-angular} ($t_*=R^{d-1.96}/\tau_R$, penalty weight $R^{-0.92}$) gives the tail $\exp(-kR^{d-2+0.035})$, because the additional thermal term in Step~9 is $\frac\theta J\,t_*R^{1.1-d}\frac Rb=\frac\theta JR^{0.14+o(1)}\leq\frac\theta JB^{0.15}$, and this is $o(\tau_R)$ uniformly for $R\leq B$ once $\theta\leq JB^{-2}$. Thus at index zero every estimate of Part~II holds, for $\theta\leq\theta_0(B):=\min(c_*B^{-1/2},B^{-2})J$.

\emph{Positive index.} For $R>B$ the step of Section~\ref{d4:subsec-prob} is repeated with two changes. In the first alternative we select $n=\lceil5k(R/s)^{\alpha'_d}\rceil$ disjoint bad occurrences at a scale $s$, as in Part~II, and use the induction hypothesis at scale $s$ with the exponent of that scale: $\exp(-ns^{\alpha_p})$ if $s>B$, and the stronger index-zero bound otherwise. Since $\alpha'_d>\alpha_p$,
\[
ns^{\alpha_p}\geq5kR^{\alpha'_d}s^{\alpha_p-\alpha'_d}\geq5kR^{\alpha_p},
\]
and the union bound $\binom Nn\exp(-ns^{\alpha_p})\leq\exp(3n\log(CR)-ns^{\alpha_p})\leq\exp(-0.9ns^{\alpha_p})$ holds for $s\geq b(R)/2$ because $\alpha_p\geq1.7>1$, so that $3\log(CR)\leq0.1(b(R)/2)^{\alpha_p}$ for large $R$. In the second alternative Lemma~\ref{th:lem-angular} gives $2^k\exp\{kR^{0.6\beta_d+o(1)}-\lceil k/2\rceil R^{\alpha_L}\}$; here the number of masks is $\exp(R^{0.6\beta_d+o(1)})$ per parent by Step~6 of the proof of Lemma~\ref{d4:lem-grids}, since the marked cells at scales $s\geq R^{0.4}$ number at most $D(R/s)^{\beta_d}$, and $0.6\beta_d<\alpha_L$ for $d\geq4$. Both alternatives are at most $\frac12\exp(-kR^{\alpha_p})$ for large $R$, since $\alpha_L>\alpha_p$. This proves \eqref{th:eq-prob} for all dyadic $B<R\leq L$.

\emph{Order of choices.} The kernel, the charts, $c_0$, the contraction factor of Section~\ref{d4:sec-scales} (denoted $\theta$ there; it is unrelated to the temperature), $\eta$, $C_1$, $C_2$, $\sigma_0$ and $D$ are chosen as in Part~II; then $S$; then $B$; then the temperature bound $\theta_0(B)$ and $r_*$; finally the threshold for $L$. None of the thresholds for large $R$ in Theorem~\ref{th:thm-currents} and Lemma~\ref{th:lem-angular} depends on the temperature.

\begin{proof}[Proof of Theorem~\ref{th:thm-main}]
Let $R$ be the largest dyadic integer at most $L$. By \eqref{th:eq-prob} with $k=1$, a single cell of side $R$ satisfies its regular condition with probability at least $1-\exp(-R^{\alpha_p})$. On this event $\abs{N^{-1}\sum_im_i}>0.06$, as in Section~\ref{d4:subsec-main}. The measurement outcomes at distinct sites have product moments $\E(m^\alpha_im^\alpha_j)=\Tr(\omega_\beta\eps_iS^\alpha_i\eps_jS^\alpha_j)$ for $i\neq j$, by the first-moment formula of Section~\ref{sec:measurement}, which holds in every state. Hence $\abs{\E\abs{N^{-1}\sum_im_i}^2-q_N(U,\theta)}\leq9/(4N)$, using $\abs{m_i}^2=9/4$ and $0\leq\sum_\alpha\Tr(\omega_\beta(S^\alpha_i)^2)\leq3/4$, and the bound follows.
\end{proof}

\subsection{Non-uniform couplings}\label{th:subsec-robust}

Let $\mathcal T_\eps$ be the set of nearest-neighbour hopping patterns $t_{xy}\in[t(1-\eps),t(1+\eps)]$ on $(\Z/L\Z)^d$, as in Part~IV, and let $H_c$ now carry the hopping $(t_{xy})$.

\begin{theorem}\label{th:thm-robust}
Let $d\geq4$. There are $\eps_0(d)>0$, $U_0(d)$, $\theta_0(d)>0$ and $L_*(d)$ such that the conclusion of Theorem~\ref{th:thm-main} holds for every pattern in $\mathcal T_{\eps_0}$, every $U/t\geq U_0$, every $0<\theta\leq\theta_0J$ and every even $L\geq L_*$, with the same lower bound. The constants do not depend on the pattern, and $L_*$ does not depend on $t/U$.
\end{theorem}

\begin{proof}
We go through Part~IV and record what changes in dimension $d\geq4$ and at positive temperature. The inventory of Section~\ref{rb:subsec-inventory} is a list of properties of the arguments, and its classification of steps as local or as using uniformity is the same for Part~II, which follows Part~I step by step, and for the thermal replacements of the present part: Lemmas~\ref{th:lem-tilt}, \ref{th:lem-local}, \ref{th:lem-pieces}, Theorem~\ref{th:thm-currents} and the compression above use only bounds on finitely many terms near a point, after replacing $t$ by $(1+\eps)t$ in upper bounds. The particle-hole transformation and the stability lemma use only the bipartite structure and the reality of the hopping, and Lemma~\ref{d4:lem-imagrot} holds with conjugated amplitudes at most $(1+\eps)\cosh(\frac12)t\leq2t$ for $\eps\leq1/20$, the constant $C_g$ of the edge-derivative step acquiring a factor $1+\eps$. The positive path representation behind Theorem~\ref{th:thm-currents} requires both legs to carry the same real kinetic matrix, which holds for every pattern, and the changes listed in Section~\ref{rb:subsec-currents} are dimension-free.

Uniformity enters only through the comparison systems on boxes of bounded size, and these are handled as in Sections~\ref{rb:subsec-wall}--\ref{rb:subsec-seed} with pressures in place of ground energies. At the wall the compression to single occupation is computed edge by edge and gives $4\sum J_{ij}P_{ij}$; the compression argument above applies with $\norm{Y_e}\leq4(1+\eps)^2J$. On the reference torus of side $12T$ the reference amplitudes $t'_{ij}$ agree with $t_{ij}$ on the edges meeting $Q_*=\{\abs i_\infty\leq3T+1\}$ and equal $t$ otherwise, and the uniform spin Hamiltonian differs from the reference one on at most $d(6T+5)^d$ edges, so
\[
\bigl\lvert(P^w_{s,\beta}(F)-P^w_{s,\beta}(0))-(P_{s,\beta}(F)-P_{s,\beta}(0))\bigr\rvert\leq2\norm{H^w_s-H_s}\leq C_1\eps JT^d,
\]
because pressures, like ground energies, are $1$-Lipschitz in the operator norm. Gaussian domination is then applied on the uniform torus at the given $\beta$. Thus Theorem~\ref{th:thm-source} holds for every pattern in $\mathcal T_\eps$, $\eps\leq1/20$, with the additional error $C_1\eps JT^dk$. In the seed, the reset bound \eqref{d4:eq-reset} compares the state on a cube with a spin state on the uniform periodic cube; the weighted and uniform second-order operators differ in norm by at most $C\eps S^d$, which adds $C\eps$ to the energy excess per site, so Proposition~\ref{d4:prop-finitewave} applies under the additional condition $C_2\eps\leq\frac12c_1b^{-2}$, and the source bound for the enclosing boxes of side $2R+1$, $R=\lceil(C_*+10)T\rceil$, adds $C_1\eps J(2R+1)^dk$ to the right side of \eqref{d4:eq-applied}, which is at most $JkT^{d-2}$ when $\eps\leq cT^{-2}$. Since $b\leq CT^{1/(2d)}$, both conditions hold for
\[
\eps\leq\eps_1(T):=c\,T^{-2},
\]
with $c=c(d,C_*)$, and Theorem~\ref{th:thm-seed} holds for every pattern in $\mathcal T_\eps$ with $\eps\leq\eps_1(T)$. The angular lemma, the grids and the induction contain no Hamiltonian beyond Theorem~\ref{th:thm-currents} and Lemmas~\ref{th:lem-tilt}--\ref{th:lem-local}, and their averaging uses translation covariance of the kernels only.

We choose the constants in the order of Section~\ref{th:subsec-induction}, inserting $\eps_0=\min\{\eps_1(T):T\in[S,B]\text{ dyadic}\}$ after $B$, and then $\theta_0(B)$, $r_*$ and the threshold for $L$. All requirements on $r$ and $\theta$ depend on the hopping only through the bounds $(1\pm\eps_0)t$.
\end{proof}

\subsection{The Heisenberg antiferromagnet}\label{th:subsec-heisenberg}

Fix $L$ and a pattern in $\mathcal T_{\eps_0}$, put $w_{xy}=(t_{xy}/t)^2$ and $J_{xy}=w_{xy}J$, let $\mathcal S\subset\mathcal F$ be the subspace in which every site is singly occupied, $P$ its projection, and
\[
H_{\mathrm{eff}}=4\sum_{\langle xy\rangle}w_{xy}\bigl(S_x\cdot S_y-\tfrac14\bigr)\qquad\text{on }\mathcal S .
\]

\begin{lemma}\label{th:lem-limit}
Parametrize by $J$ fixed, $t=J/r$ and $U=J/r^2$. Fix $\kappa>0$ and let $\theta=\kappa J$. For every operator $O$ on $\mathcal F$ which preserves $\mathcal S$,
\[
\lim_{r\to0}\Tr(\omega_\beta O)=\frac{\Tr_{\mathcal S}\bigl(e^{-H_{\mathrm{eff}}/\kappa}PO P\bigr)}{\Tr_{\mathcal S}e^{-H_{\mathrm{eff}}/\kappa}} .
\]
\end{lemma}

\begin{proof}
In units of $J$ we have $\beta H_c=\kappa^{-1}H_c/J$ and $H_c/J=r^{-2}D+r^{-1}T^w$ on $\mathcal F$, with $D=\frac12\sum_i(n_i-1)^2$. The operator $D$ has spectrum in $\frac12\Z_{\geq0}$, vanishes exactly on $\mathcal S$, and $D\geq\frac12$ on the range of $1-P$. Each hop changes $D$ by $0$ or $\pm1$; split $T^w=T^w_0+T^w_*$ accordingly. A hop from a configuration in $\mathcal S$ creates a hole and a doublon, so $T^w_0P=PT^w_0=0$. With $S=(\ad_D)^{-1}T^w_*$ and $W=[S,T^w_0]+\frac12[S,T^w_*]$ one has $PWP=H_{\mathrm{eff}}$, by the edge-by-edge computation of Section~\ref{rb:subsec-wall}, and in finite dimension
\[
H':=e^{rS}(H_c/J)e^{-rS}=r^{-2}D+r^{-1}T^w_0+W+rR_r,\qquad\norm{R_r}\leq C_L\quad(0<r\leq1),
\]
exactly as in the proof of Lemma~\ref{rb:lem-limit}; the computation there does not use the particle number. In the decomposition $\mathcal F=\mathcal S\oplus\mathcal S^\perp$ the diagonal block of $H'$ on $\mathcal S$ is $H_{\mathrm{eff}}+O_L(r)$, the block on $\mathcal S^\perp$ is at least $\frac12r^{-2}-C_Lr^{-1}-C_L$, and the off-diagonal blocks are $P(W+rR_r)(1-P)$ and its adjoint, of norm at most $C_L$, because $r^{-2}D$ is block diagonal and $PT^w_0=T^w_0P=0$. A second conjugation removes the off-diagonal blocks: with $X$ the solution of $[X,r^{-2}D]=-(PW(1-P)+(1-P)WP)$, which exists since $\ad_D$ is invertible on operators mapping $\mathcal S$ to $\mathcal S^\perp$ ($D=0$ on $\mathcal S$ and $D\geq\frac12$ on $\mathcal S^\perp$) and satisfies $\norm X\leq C_Lr^2$, one has $e^{X}H'e^{-X}=H''+O_L(r)$ with $H''$ block diagonal, $PH''P=H_{\mathrm{eff}}$ and $(1-P)H''(1-P)\geq\frac12r^{-2}-C_Lr^{-1}$; the remainder is $O_L(r)$ because $[X,r^{-1}T^w_0+W+rR_r]=O_L(r)$ and the second-order terms in $X$ are $O_L(r^2)$. The Gibbs state $A\mapsto\Tr(e^{-B}A)/\Tr e^{-B}$ changes by at most $2\norm{B-B'}\norm A$ when $B$ is replaced by $B'$, by Duhamel's formula. Hence, writing $V=e^Xe^{rS}$ and $O'=VOV^{-1}=O+O_L(r)$,
\[
\Tr(\omega_\beta O)=\frac{\Tr(e^{-H''/\kappa}O')}{\Tr e^{-H''/\kappa}}+O_{L,\kappa}(r),
\]
where we used $\Tr(e^{-\beta H_c}O)=\Tr(e^{-(VH_cV^{-1})/(J\kappa)}VOV^{-1})$; both conjugations are unitary, since $[D,S]=T^w_*$ and $[D,X]=r^2(PW(1-P)+(1-P)WP)$ with Hermitian right sides force $S$ and $X$ to be anti-Hermitian. Finally the weight of $\mathcal S^\perp$ in the block-diagonal Gibbs state of $H''$ is at most $4^Ne^{-(r^{-2}/2-C_Lr^{-1})/\kappa}e^{\norm{H_{\mathrm{eff}}}/\kappa}\to0$, and on $\mathcal S$ the state is the Gibbs state of $H_{\mathrm{eff}}/\kappa$. Letting $r\to0$ proves the lemma.
\end{proof}

\begin{corollary}\label{th:cor-heisenberg}
Let $d\geq4$ and let $\eps_0$, $\theta_0$, $L_*$ be as in Theorem~\ref{th:thm-robust}. For every even $L\geq L_*$, every family $J_{xy}\in[J(1-\eps_0),J(1+\eps_0)]$ on the nearest-neighbour edges of $(\Z/L\Z)^d$ and every temperature $0<\vartheta\leq\frac14\theta_0J$, the Gibbs state $\omega$ of the spin-$\frac12$ Heisenberg antiferromagnet $\sum_{\langle xy\rangle}J_{xy}S_x\cdot S_y$ at temperature $\vartheta$ satisfies
\[
\frac1{N^2}\sum_{\alpha=1}^3\omega\Bigl(\Bigl(\sum_x\eps_xS^\alpha_x\Bigr)^2\Bigr)\ \geq\ (0.06)^2\bigl(1-e^{-R^{d-2.3}}\bigr)-\frac9{4L^d}.
\]
\end{corollary}

\begin{proof}
Put $t_{xy}=t\sqrt{J_{xy}/J}$, so the pattern lies in $\mathcal T_{\eps_0}$ and $4Jw_{xy}=4J_{xy}$. The Gibbs state of $JH_{\mathrm{eff}}=4\sum J_{xy}(S_x\cdot S_y-\frac14)$ at temperature $\theta=4\vartheta\leq\theta_0J$ is the Gibbs state of $\sum J_{xy}S_x\cdot S_y$ at temperature $\vartheta$. Apply Theorem~\ref{th:thm-robust} at the fixed temperature $\theta$ for all $0<r\leq r_*:=t/U_0$; since $L_*$ does not depend on $r$, the bound holds uniformly as $r\to0$. The operator $O=(\sum_x\eps_xS^\alpha_x)^2$ preserves $\mathcal S$ and acts there as the corresponding spin operator, so Lemma~\ref{th:lem-limit} with $\kappa=\theta/J$ gives the bound for $\omega$.
\end{proof}

For uniform couplings low-temperature N\'eel order of the spin-$\frac12$ antiferromagnet in $d\geq3$ follows from Gaussian domination \cite{DLS78} combined with the sum rule of \cite{KLS88}; see the account in \cite{Nac06} and the positive-temperature argument written out in \cite{GUW11}. Lieb asked for proofs of these results that do not need exact translation invariance \cite{Lie99}. Corollary~\ref{th:cor-heisenberg} gives such a statement at positive temperature for the spin-$\frac12$ antiferromagnet, in dimensions $d\geq4$ and for couplings close to uniform.

\subsection{Remarks}\label{th:subsec-remarks}

\emph{Three dimensions.} In $d=3$ the argument breaks down at the bottom of each induction step, not at the top. In the first alternative of the induction, bad subcells are selected among about $R^3$ candidates at scales down to $b(R)/2$, so a bad cell must cost more than $3\log R$ in probability. At positive temperature a twist of the direction across a cell of side $s$ costs free energy of order $Js^{d-2}$, and the tail can be at most of order $(J/\theta)s^{d-2}$. In $d=3$ this is linear in $s$, so at every level of the induction the cells and the smoothing widths must have size at least $c(\theta/J)\log R$. The local constructions of Sections~\ref{sec:currents} and~\ref{sec:exchange} cost $e^{Cb}$ in the support radius $b$, and with that cost the two requirements cannot be met together; a fixed small loss $R^{\epsilon}$ at the top scale, which the angular lemma could absorb, does not help at the bottom. A proof along these lines would need an estimate for spin currents of range $\ell$ with a loss of order $\exp(\ell^{1-\delta})$ for some $\delta>0$. Transporting a spin flip over $\ell$ sites within an imaginary-time window of length $w$ has amplitude at most $(CJw)^\ell/\ell!$ in the path representation, and the windows cannot be made longer than the radius of convergence of the Taylor expansions in Section~\ref{sec:currents}, so we expect this to need a new idea. This discussion is heuristic; it does not show that no variant of the method works in $d=3$.

\emph{Ensemble.} The result concerns the grand-canonical state at the particle-hole symmetric chemical potential. The stability lemma and the thermal local bounds use the full Fock trace, and passing to a fixed particle number costs $\theta\log(1/\omega_\beta(\mathcal N=N))$, which grows with the volume.